\documentclass[pdflatex,sn-mathphys-num]{sn-jnl}%

\usepackage{algorithm}%
\usepackage{algorithmicx}%
\usepackage{algpseudocode}%
\algrenewcommand\algorithmicrequire{\textbf{Data:}}
\algrenewcommand\algorithmicensure{\textbf{Result:}}
\algrenewcommand\algorithmicforall{\textbf{for each}}

\newcommand{\lIf}[2]{\State \algorithmicif\ #1 \algorithmicthen\ #2}
\newcommand{\leIf}[3]{\State \algorithmicif\ #1 \algorithmicthen\ #2 \algorithmicelse\ #3}
\newcommand{\lForEach}[2]{\State \algorithmicforall\ #1 \algorithmicdo\ #2}

\algrenewcommand\algorithmiccomment[1]{\(\triangleright\) #1}

\makeatletter
\newenvironment{breakablealgorithm}
  {%
   \begin{center}
     \refstepcounter{algorithm}%
     \hrule height .8pt depth 0pt \kern 2pt%
     \renewcommand{\caption}[2][\relax]{%
       {\raggedright\textbf{\ALG@name~\thealgorithm} ##2\par}%
       \ifx\relax##1\relax
         \addcontentsline{loa}{algorithm}{\protect\numberline{\thealgorithm}##2}%
       \else
         \addcontentsline{loa}{algorithm}{\protect\numberline{\thealgorithm}##1}%
       \fi
       \kern 2pt\hrule\kern 2pt
     }%
  }
  {%
     \kern 2pt\hrule\relax%
   \end{center}
  }
\makeatother
\usepackage{soul}
\usepackage{dcolumn}%
\usepackage{bm}%
\usepackage{epsfig}
\usepackage{amsmath}
\usepackage{amssymb} 
\usepackage{amsfonts}
\usepackage{pifont} 
\usepackage{multirow}
\usepackage[caption=false,font=small]{subfig}
\usepackage{etoolbox}
\robustify{\subref}
\usepackage{float}
\usepackage[utf8]{inputenc} 
\usepackage{epstopdf}
\usepackage{dsfont}
\usepackage{MnSymbol}
\usepackage{xspace}
\usepackage[most]{tcolorbox}
\tcbuselibrary{breakable}
\usepackage{multirow}
\usepackage{enumitem}

\newlength{\proofindent}
\newlength{\proofitemsep}
\newcommand{\proofheadingfont}{\normalfont\itshape}
\newcommand{\proofcasefont}{\normalfont\bfseries}
\newcommand{\conditionfont}{\normalfont}
\DeclareRobustCommand{\conditionref}[1]{{\conditionfont(\ref{#1})}}
\newcommand{\argmarker}[1]{{\proofheadingfont #1}}
\newcommand{\argpart}[1]{%
  \par\addvspace{\proofitemsep}\noindent
  \argmarker{#1.}\nobreak\hspace{0.5em}\ignorespaces}
\newcounter{argdivision}
\renewcommand{\theargdivision}{\Roman{argdivision}}
\AddToHook{env/proof/begin}{\setcounter{argdivision}{0}}
\newcommand{\argdivision}[1]{%
  \par\addvspace{\proofitemsep}\refstepcounter{argdivision}%
  \noindent{\proofcasefont Part \theargdivision. #1.}\par\nobreak
  \noindent\ignorespaces}
\newcounter{proofbranch}

\newcommand{\proofbranchanchor}[1]{%
  \renewcommand{\theproofbranch}{#1}\refstepcounter{proofbranch}}
\newcommand{\namedproofitem}[2]{%
  \item[#2]\proofbranchanchor{#1}\ignorespaces}
\newcommand{\conditionitem}[1]{%
  \namedproofitem{\getrefnumber{#1}}{Negating condition~\conditionref{#1}.}}
\newcounter{theoremcondition}
\renewcommand{\thetheoremcondition}{%
  \ifnum\value{theoremcondition}=0 0\else\roman{theoremcondition}\fi}
\newcommand{\conditionmark}{%
  \refstepcounter{theoremcondition}{\conditionfont(\thetheoremcondition)}}
\newlist{argbranches}{enumerate}{4}
\newlist{argcases}{enumerate}{4}
\newlist{argclaims}{enumerate}{4}
\newlist{argsteps}{enumerate}{4}
\newlist{argitems}{itemize}{4}
\newlist{argconditions}{enumerate}{1}
\makeatletter
\newcommand{\argroman}[1]{\expandafter\@argroman\csname c@#1\endcsname}
\newcommand{\@argroman}[1]{\ifnum#1=0 0\else\@roman{#1}\fi}
\AddEnumerateCounter{\argroman}{\@argroman}{viii}
\makeatother
\newcount\argdepth
\newcommand{\arglistindent}{\ifnum\argdepth=2 \proofindent\else 0pt\fi}
\AddToHook{env/argconditions/begin}{\advance\argdepth by 1\relax}
\AddToHook{env/argbranches/begin}{\advance\argdepth by 1\relax}
\AddToHook{env/argcases/begin}{\advance\argdepth by 1\relax}
\AddToHook{env/argclaims/begin}{\advance\argdepth by 1\relax}
\AddToHook{env/argsteps/begin}{\advance\argdepth by 1\relax}
\AddToHook{env/argitems/begin}{\advance\argdepth by 1\relax}
\setlist[argconditions]{wide=0pt,leftmargin=\arglistindent,labelindent=\arglistindent,
  label=(\argroman*),ref=\argroman*,font=\conditionfont,
  labelsep=0.5em,listparindent=1em,
  topsep=\proofitemsep,itemsep=\proofitemsep,parsep=0pt,partopsep=0pt}

\setlist[argbranches,argcases,argclaims,argsteps,argitems]{%
  wide=0pt,leftmargin=\arglistindent,labelindent=\arglistindent,
  labelsep=0.5em,listparindent=1em,
  font=\proofheadingfont,
  topsep=\proofitemsep,itemsep=\proofitemsep,parsep=0pt,partopsep=0pt}
\setlist*[argbranches]{label={}}
\setlist*[argitems]{label={},labelsep=0pt}
\setlist*[argbranches,argcases,argclaims]{font=\proofcasefont}
\setlist[argcases,1]{label={Case \Alph*.},ref=\Alph*,resume}
\setlist[argcases,2]{label={Case \theargcasesi.\arabic*.},ref=\theargcasesi.\arabic*}
\setlist[argcases,3]{label={Case \theargcasesii.\arabic*.},ref=\theargcasesii.\arabic*}
\setlist[argcases,4]{label={Case \theargcasesiii.\arabic*.},ref=\theargcasesiii.\arabic*}
\AddToHook{env/proof/begin}{\restartlist{argcases}}
\setlist[argclaims,1]{label={Claim \Alph*.},ref=\Alph*,resume}
\setlist[argclaims,2]{label={Claim \theargclaimsi.\arabic*.},ref=\theargclaimsi.\arabic*}
\setlist[argclaims,3]{label={Claim \theargclaimsii.\arabic*.},ref=\theargclaimsii.\arabic*}
\setlist[argclaims,4]{label={Claim \theargclaimsiii.\arabic*.},ref=\theargclaimsiii.\arabic*}
\AddToHook{env/proof/begin}{\restartlist{argclaims}}

\setlist[argsteps,1]{label={Step \arabic*.},ref=\arabic*}
\setlist[argsteps,2]{label={Step \theargstepsi.\arabic*.},ref=\theargstepsi.\arabic*}
\setlist[argsteps,3]{label={Step \theargstepsii.\arabic*.},ref=\theargstepsii.\arabic*}
\setlist[argsteps,4]{label={Step \theargstepsiii.\arabic*.},ref=\theargstepsiii.\arabic*}

\usepackage{csquotes}
\usepackage{tabularray}
\usepackage{booktabs}
\UseTblrLibrary{booktabs}

\usepackage[title]{appendix}%
\usepackage{textcomp}%
\usepackage{manyfoot}%
\usepackage{titletoc}

\usepackage[dvipsnames]{xcolor}

\usepackage{amsthm}

\newtcbtheorem[]{tcexample}{Example}{breakable, colback=orange!3!white,colframe=ForestGreen!85!black, fonttitle=\bfseries}{Exa}
\newtcolorbox[]{testbox}[1][]{breakable,colback=RoyalBlue!5!white,colframe=white,#1}
\newtcolorbox[]{thmbox}[1][]{breakable,colback=NavyBlue!15!white,colframe=white,#1}

\def\g{\mathfrak{g}}
\def\gc{\mathfrak{c}}

\def\su{\mathfrak{su}}
\def\sl{\mathfrak{sl}}
\newcommand{\tn}{\mathfrak{tn}}
\newcommand{\ttn}{\widetilde{\tn}}

\def\Z{\mathbb{Z}}
\def\N{\mathbb{N}}
\def\C{\mathbb{C}}
\def\R{\mathbb{R}}
\def\Q{\mathbb{Q}}

\newcommand{\Np}[1]{\N^{#1}_{\geq 0}}
\newcommand{\x}[2]{\chi_{#1}(#2)}
\newcommand{\xmap}[1]{\chi_{#1}}
\newcommand{\p}[1]{\Pi(#1)}
\newcommand{\y}[2]{\Gamma(#1,#2)}
\newcommand{\yk}[3]{\Gamma_{#1}(#2,#3)}

\newcommand{\ydag}[2]{\Gamma^\dag(#1,#2)}

\newcommand{\Smax}[2]{S_\mathrm{max}^{#1}(#2)}
\newcommand{\Smin}[2]{S_\mathrm{min}^{#1}(#2)}

\newcommand{\mdeg}{\mathrm{mdeg}}
\newcommand{\abs}[1]{|#1|}

\usepackage{xparse}

\NewDocumentCommand{\vspan}{s m}{%
  \operatorname{span}%
  \IfBooleanTF{#1}
    {\left\{ #2 \right\}}
    {\{ #2 \}}%
}
\newcommand{\lie}[1]{\langle #1 \rangle_{\mathrm{Lie}}{}}

\newcommand{\PP}[2]{\mathcal{P}_{#2}(#1)}

\usepackage{bbm}

\newcommand{\upto}[1]{\simeq_{#1}}

\hypersetup{hypertexnames=false}

\usepackage{tikz,xcolor}
\usetikzlibrary{patterns,patterns.meta,decorations.pathreplacing,angles,quotes}
\usetikzlibrary{shapes.geometric}
\usetikzlibrary{cd, babel} %
\definecolor{lime}{HTML}{A6CE39}
\DeclareRobustCommand{\orcidicon}{%
	\begin{tikzpicture}
	\draw[lime, fill=lime] (0,0) 
	circle [radius=0.16] 
	node[white] {{\fontfamily{qag}\selectfont \tiny ID}};
	\draw[white, fill=white] (-0.0625,0.095) 
	circle [radius=0.007];
	\end{tikzpicture}
	\hspace{-2mm}
}
\foreach \x in {A, ..., Z}{%
	\expandafter\xdef\csname orcid\x\endcsname{\noexpand\href{https://orcid.org/\csname orcidauthor\x\endcsname}{\noexpand\orcidicon}}
}

\NewDocumentCommand{\BookDOI}{m t. e{\bcomment}}{\IfValueT{#3}{\bcomment{#3}. }\OriginalBookDOI{#1}\IfNoValueT{#3}{\IfBooleanT{#2}{.}}}
\AddToHook{env/bbook/begin}{\let\OriginalBookDOI\doiurl\let\doiurl\BookDOI}

\theoremstyle{thmstyleone}

\newtheorem{theorem}{Theorem}%
\newtheorem*{theorem*}{Theorem}%
\newtheorem{lemma}[theorem]{Lemma}%
\newtheorem*{lemma*}{Lemma}%
\newtheorem{corollary}[theorem]{Corollary}%
\newtheorem*{corollary*}{Corollary}%
\newtheorem{proposition}[theorem]{Proposition}%
\newtheorem*{proposition*}{Proposition}%
\newtheorem{conjecture}{Conjecture}
\newtheorem*{conjecture*}{Conjecture}
\theoremstyle{thmstylethree}
\newtheorem{algo}[theorem]{Algorithm}%
\newtheorem*{algo*}{Algorithm}%
\newtheorem{procedure}[theorem]{Procedure}%
\newtheorem{procedure*}{Procedure}%

\theoremstyle{thmstyleone}
\makeatletter
\newtheorem*{rep@theorem}{\rep@title}
\newcommand{\newreptheorem}[2]{%
  \newenvironment{rep#1}[2][]{%
    \def\rep@title{#2~\ref{##2}}%
    \begin{rep@theorem}[##1]%
    \phantomsection
    \edef\@currentlabel{\getrefnumber{##2}}%
    \def\@currentlabelname{##1}%
    \label{rep:##2}}%
    {\end{rep@theorem}}}
\makeatother
\newreptheorem{theorem}{Theorem}
\newreptheorem{corollary}{Corollary}

\theoremstyle{thmstyletwo}
\newtheorem{remark}[theorem]{Remark}
\newtheorem{example}[theorem]{Example}
\newtheorem*{example*}{Example}

\theoremstyle{thmstylethree}
\newtheorem{definition}[theorem]{Definition}%
\newtheorem*{definition*}{Definition}%

\makeatletter
\AddToHook{cmd/ps@headings/after}{\let\@oddhead\@empty\let\@evenhead\@empty}
\AddToHook{cmd/ps@titlepage/after}{\let\@oddhead\@empty\let\@evenhead\@empty}
\AddToHook{begindocument/end}{\pagestyle{headings}}
\makeatother

\newlength{\footnoteruleextraspace}
\let\originalfootnoterule\footnoterule
\renewcommand{\footnoterule}{\kern-\footnoteruleextraspace\originalfootnoterule}

\begin{document}

\title[Dimensional classification of bosonic dynamical Lie algebras]{Dimensional classification of bosonic dynamical Lie algebras}

\author*[1,2,3]{\fnm{Tim} \sur{Heib\orcidH{}}}\email{t.heib@fz-juelich.de}

\author[4]{\fnm{Robert} \sur{Zeier\orcidZ{}}}\email{r.zeier@fz-juelich.de}

\author[1,2,3]{\fnm{David Edward} \sur{Bruschi\orcidB{}}}\email{david.edward.bruschi@posteo.net}\email{d.e.bruschi@fz-juelich.de}

\affil[1]{\orgname{Forschungszentrum J\"ulich GmbH}, \orgdiv{Peter Grünberg Institute, Institute for Quantum Computing Analytics (PGI-12)}, \orgaddress{\postcode{52425} \city{J\"ulich}, \country{Germany}}}

\affil[2]{\orgdiv{Theoretical Physics}, \orgname{Universit\"at des Saarlandes}, \orgaddress{\postcode{66123} \city{Saarbr\"ucken}, \country{Germany}}}

\affil[3]{\orgdiv{Center for Quantum Technologies (QuTe)}, \orgname{Universit\"at des Saarlandes}, \orgaddress{ \postcode{66123}~\city{Saarbr\"ucken}, \country{Germany}}}

\affil[4]{\orgname{Forschungszentrum J\"ulich GmbH}, \orgdiv{Peter Grünberg Institute, Quantum Control (PGI-8)},    \orgaddress{\postcode{52425} \city{J\"ulich}, \country{Germany}}}

\abstract{
We study dynamical Lie algebras of interacting continuous-variable (CV) systems in connection with factorization methods for bosonic quantum dynamics. We provide necessary and sufficient criteria to decide whether these algebras are finite-dimensional given the Hamiltonian as the only input. This result assumes that the dynamics are determined by finitely many independent control terms, constituted by individual basis generators of the skew-hermitian Weyl algebra, together with a family of free Hamiltonians with arbitrary positive mode frequencies. The given criteria also extend to polynomial controls, for which their application to the input basis generators yields a sufficient condition for finite-dimensionality. Furthermore, we translate these criteria into an efficient and readily available visual mode-matching algorithm that either establishes that the dynamical Lie algebra is finite- or infinite-dimensional, or decomposes it into the sum of a finite-dimensional component and a commuting residual part of undetermined dimension. The operators of the residual algebra commute with every free Hamiltonian and are therefore directly connected to symmetries of the free dynamics. The computational cost of this decision algorithm scales at most polynomially in the numbers of modes, free Hamiltonian terms, and controls.  Finally, we also identify an encompassing algebraic structure for the full dynamical Lie algebra in the finite-dimensional case and for its finite-dimensional component in the undetermined case. This structure is expressed in terms of well-understood Lie algebras, which include the Jacobi algebra of Gaussian dynamics and a two-step nilpotent algebra associated with optomechanical-type interactions. Our work provides a significant step forward in the classification and understanding of bosonic dynamical Lie algebras.
}


\maketitle

\clearpage

\section*{Introduction}

The ambition to control the time evolution of a physical system motivates the quest to achieve a detailed understanding of its dynamics. Once the state of a system is known at all times, quantities of interest can be computed. Moreover, a detailed understanding of the dynamics can help identify which processes are realizable with the available controls, and how they can be engineered. In quantum mechanics, the complexity of controlling the dynamics is dramatically increased by the formal properties of operators, in particular their failure to commute in general~\cite{Messiah:1999}. For this reason, analytic solutions for the time evolution of a quantum system are extremely difficult to obtain. Notable exceptions are bosonic Gaussian states evolving via linear quantum optics circuits~\cite{Adesso:Ragy:2014}, optomechanical systems~\cite{Bose:Jacobs:1997,Bruschi:Xuereb:2017}, hybrid light-matter Jaynes-Cummings models in the rotating-wave approximation~\cite{Larson:2021}, or certain systems possessing dynamical symmetries~\cite{Meiler:2008}.
In the vast majority of cases, however, ad-hoc solutions, perturbative methods, and brute-force computational approaches must be employed in order to obtain explicit expressions for quantities of interest. Standard approximate methods include perturbation theory~\cite{Picasso:Bracci:2022}, the Baker-Campbell-Hausdorff (BCH) formula~\cite{Rossmann:2002}, the Dyson series~\cite{Dyson:1949}, the Magnus expansion~\cite{Magnus:1954,Blanes:2009}, and Suzuki-Trotter-type product formulas~\cite{Trotter:1959,Suzuki:1976,Suzuki:1991}. Such approaches, while often indispensable, are not devoid of problems: for example, there are issues about convergence, truncation errors, or other limiting procedures~\cite{Moan:2007,Childs:2021}. Given the foundational nature of the question of dynamical control, it is therefore of fundamental as well as practical interest to identify structural conditions under which large classes of quantum dynamics admit exact, finite-dimensional, or otherwise analytically tractable descriptions. Success in this endeavour can help not only to determine the evolution of a system with a desired high precision, but also to reveal structural properties that may be obscured by approximate treatments.

The time evolution of any closed quantum system is governed by the Schrödinger equation, which is equivalent to the differential equation 
\begin{align}\label{eqn:schroedinger:equation}
    \frac{\mathrm{d}}{\mathrm{d} t}U(t)=-i H(t) U(t),
\end{align}
where $U(t)$ is the unitary time-evolution operator,\footnote{We hereby employ units where $\hbar=1$.} and $H(t)$ is the hermitian Hamiltonian of the system~\cite{Thyagarajan:2025}. The fundamental equation~\eqref{eqn:schroedinger:equation} must be supplemented by the boundary condition $U(0)=\mathds{1}$. If $H(t)$ is time-dependent, then it does not in general commute at different times, i.e., $[H(t_1),H(t_2)]\neq0$ for at least two times $t_1\neq t_2$. Consequently, the solution to~\eqref{eqn:schroedinger:equation} is not given by the ordinary exponential $U(t)=\exp[-i H t]$, and exact closed-form solutions are at best rare, as mentioned above.

The time-evolution operator $U(t)$ cannot in general be employed directly. In fact, complex dynamics, usually driven by Hamiltonians modeling large systems with many interacting components, can be challenging to design and implement, both in theory and in practice~\cite{Glaser:2015tm,Koch2022,Koch2025,Jensen:2021}. The question that therefore arises naturally is: \emph{can the same evolution implemented by $U(t)$ be obtained as a sequence of simpler, ideally elementary, operations}? In other words, is there an easier way to implement the time evolution? This question is closely related to problems encountered in resource theories, where a set of free operations is given a priori and the task becomes that of investigating whether a desired transformation can be realized, at least approximately, using such operations~\cite{Chitambar:Gour:2019}.

A natural way to tackle this problem exactly is provided by a \emph{Lie-algebraic} approach that shifts the focus from tackling directly the specific dynamics of a system in its full complexity to studying the algebraic properties of the Hamiltonian alone. The concrete task to be undertaken therefore becomes that of providing a full characterization of the space of Hamiltonians, a problem that to date remains unsolved.
Such a generic Lie-algebraic approach starts from decomposing the Hamiltonian $H(t)$ as
\begin{align*}
    H(t)=H_\mathrm{drift}+i\sum_{j\in\mathcal{J}}u_j(t) g_j,
\end{align*}
where $H_\mathrm{drift}$ is a constant term known in quantum control as the \emph{drift}, the real-valued functions $u_j(t)$ are known as the \emph{controls}, $\mathcal{J}$ is an appropriate (finite) index set, and the skew-hermitian operators $g_j$ are linearly independent~\cite{Wilhelm:Mauch:2020,Arenz:2017,Wu:Tarn:2006,Khaneja:2005,Rasulov:2023,Boradjiev:2013,Albertini:2001,schulte2018,Schulte:Dirr:Zeier:2017}. The algebraic complexity of the dynamics can be captured by considering the real Lie algebra $\g=\lie{\mathcal{G}}$ generated by the set $\mathcal{G}:=\{i H_\mathrm{drift}, g_j\}_{j\in \mathcal{J}}$ of time-independent skew-hermitian operators, also known as the \emph{dynamical Lie algebra} (DLA) of the system, which provides an advantageous point of view that is agnostic on studying the properties of the algebra of instantaneous skew-hermitian Hamiltonians $\lie{\{-iH(t)\,:\,t\in I\subseteq\R\}}$ for an appropriate time interval $I$. Here, we may emphasize that generally $\lie{\{-iH(t)\,:\,t\in I\subseteq\R\}}\subseteq\g$, and equality holds if the control functions $u_j$, together with the constant function 1, are linearly independent on $I$.  Note that unitary time-evolution operators are exponentials of real skew-hermitian operators. Thus, our work focuses solely on the resulting real skew-hermitian Lie algebras and we adopt here the convention that the operators of interest are skew-hermitian rather than hermitian. Nevertheless, we retain the convention that a Hamiltonian $H$ is hermitian, whereas a skew-hermitian Hamiltonian refers in this work simply to a product of the form $iH$.

\begin{figure}[t]
    \centering
    \includegraphics[width=0.85\linewidth]{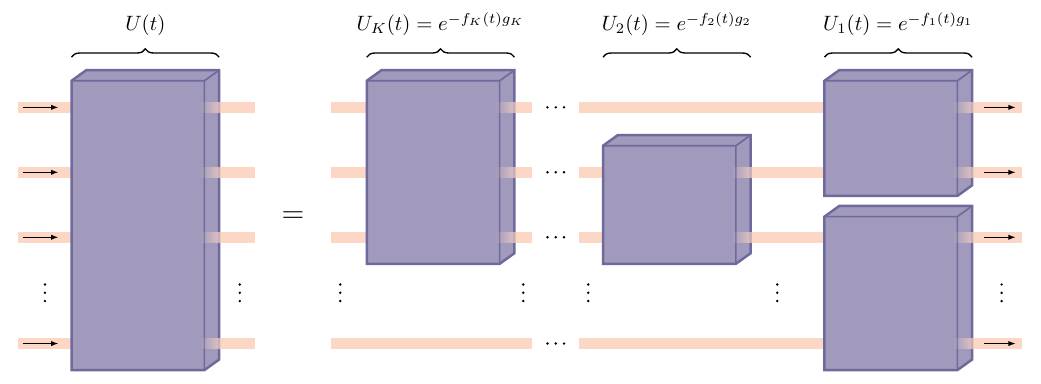}%
    \caption{Illustration of the factorization idea for decomposing the time-evolution operator $U(t)$ into a product of simpler unitaries $U_j(t)$ in the style of an optical circuit. The horizontal lines represent bosonic modes, and, for each $j\in\{1,2,\ldots,K\}$, the operators $U_j(t)=\exp(-f_j(t)g_j)$ form a one-parameter family of unitaries generated by the skew-hermitian elements $g_j$. The circuit on the right is to be read from left to right, so that the unitary $U_K(t)$ is encountered first and $U_1(t)$ last, yielding $U(t)=U_1(t)\ldots U_K(t)$
    }
    \label{fig:Hamiltonian:sketch:00}
\end{figure}

If $\g$ is finite dimensional, one may then identify a suitable basis $\mathcal{B}=\{g_k\}_{k\in \mathcal{K}}$ of $\g$ with the index-set inclusion property $\mathcal{J}\subseteq \mathcal{K}$, which occurs since additional elements labeled by indices in $\mathcal{K}$ that do not appear in the set of elements labeled by indices in $\mathcal{J}$ will either be supplied by the drift or will be generated by the process of taking commutators of the generating elements in $\mathcal{G}$.
One then seeks a solution of the problem posed above in terms of a \emph{factorization} of the time evolution $U(t)$ \emph{\`a la Wei-Norman}~\cite{Wei:Norman:1963,Wei:Norman:1964}, a procedure that takes the general form
\begin{align*}
    U(t)=\prod_{k\in\mathcal{K}}U_k(t)\qquad\text{with}\qquad U_k(t)=\exp(- f_k(t) g_k),
\end{align*}
where the scalar functions $f_k(t)$ satisfy a finite system of generally nonlinear differential equations determined by the structure constants of $\g$~\cite{Wei:Norman:1963,Wei:Norman:1964,Charzynski:2013}. The initial condition $U(0)=\mathds{1}$ for the time-evolution operator translates into $f_k(0)=0$ for these functions. In general, such factorization is local in time and depends on the chosen ordering of the basis elements~\cite{Wei:Norman:1963,Wei:Norman:1964}. See Figure~\ref{fig:Hamiltonian:sketch:00} for a pictorial representation.

The idea of factorization can be found across many scientific fields, from quantum computing and quantum simulation~\cite{Nielsen:Chuang:2000,Lloyed:1996} to numerical integration of differential equations~\cite{Blanco:2023} and geometric control theory~\cite{Jurdjevic:1996}. Ideally, a finite sequence of appropriate elementary operations can reproduce the dynamics of interest exactly, thereby requiring in principle only a finite amount of resources. When this is not possible, the next best approach is to design a finite sequence of operations that is obtained by a truncation procedure, thereby inducing an error that must be estimated or controlled. From this viewpoint, the cost of implementing the dynamics might be naturally related to the number and type of elementary operations required, which in turn is directly related to the necessity of controlling the error introduced by the approximation~\cite{Childs:2021}.
Consequently, before attempting to construct an exact factorization, or to quantify the error of a truncated one, it is necessary to first understand the algebraic properties of the underlying Hamiltonian. The resulting task therefore becomes that of providing a full characterization of the space of Hamiltonians, a quest that has remained to date unsolved in the case of infinite-dimensional systems.
The key question that we tackle in this work is:

\medskip

\begin{thmbox}[boxsep=0pt,left=1em,right=1em]{}
    \noindent \textbf{Q}: \emph{Which properties of the generating set $\mathcal{G}$ of a Hamiltonian $H$ guarantee that its dynamical Lie algebra $\g$ is finite dimensional}?
\end{thmbox}

\medskip

\noindent Answering this question has profound implications, since the identification of instances of finite-dimensional \emph{Lie closures} $\lie{\mathcal{G}}$ (i.e., the smallest Lie algebra $\g$ that contains $\mathcal{G}$ and is closed under finite linear combinations and commutators) can lead to a finite-dimensional reduction of the dynamics and analytically or numerically accessible solutions, at least locally in time~\cite{Wei:Norman:1963,Wei:Norman:1964}. More concretely, in many instances the evolution of a system is specified by an initial family of elementary generators, such as vector fields in classical dynamics~\cite{Marsden:1999}, control generators in control theory~\cite{Jurdjevic:1996,dalessandro:2022,Schirmer:2002,Brockett:1972}, or Hamiltonian terms in quantum mechanics~\cite{Woit:2017,Fecko:2006,Simms:1968}, which are all directly related to Lie algebras. Such a Lie-algebraic approach also finds applications in the general theory of differential equations~\cite{Ibragimov:1993,Olver:1993} and geometric mechanics~\cite{Abraham:2008}. When the generators induce a finite-dimensional Lie algebra, the dynamics can consequently be studied using finite-dimensional Lie-group methods, rather than by attempting to track a potentially infinite hierarchy of elements generated via nested commutators (for example, as in the BCH procedure~\cite{Rossmann:2002}).

This Lie-algebraic perspective also underlies many questions in quantum information science, where algebraic structures play an increasingly prominent role~\cite{Google:2024,Kim:2023,Bärligea:2026,Chabaud:2026}. For example, Lie algebras appear in the analysis of controllability and universality of quantum dynamics~\cite{Koch2022,Dirr:2008,Zeier:Symmetry:2011,Zeier:Zimboras:2015,Zimboras:Simulability:2015,Zimboras:Fermions:2014,DiVincenzo:1995,Heib:2026:SSRC:Universality,Xue:2026,Gutman:2024,Sawicki:2017,Gargiulo:Obstructions:2026,Gargiulo:Pauli:2026,KZSH:2014}, where they have been linked to crucial phenomena such as barren plateaus~\cite{Ragone:2024,Kazi:2025}, variational ansätze~\cite{Goh:2025,Meyer:2023,Kazi:2025,Singh:Reachability:2026}, the design of quantum circuits~\cite{Mansky:2023}, quantum machine-learning models~\cite{Ohno:2025,Nguyen:2024}, and circuit-complexity measures~\cite{Haferkamp:2022,Brandao:2021,Patramanis:2024}. In each of these settings, structural information about the generated Lie algebra can provide direct insight into reachability, expressivity, simulability, or analytic solvability. For instance, finite-dimensional Lie closure can reduce a time-dependent evolution problem to a finite-dimensional geometric or algebraic one. However, the classification of Lie algebras generated by physically motivated Hamiltonians is generally difficult, and explicit results are usually restricted to special cases, such as induced by Pauli-strings, or particular physical settings as a driven asymmetric top rotor~\cite{Aguilar:2024,Wiersema:2024,Gargiulo:Pauli:2026,Pozzoli:2022}.

It is crucial to note that the algebraic approach taken here does not require choosing a particular Hilbert-space representation of the dynamics. This distinction is essential for bosonic systems, where the relevant operators are typically unbounded, since it allows us to separate the algebraic finiteness problem from key functional-analytic aspects of the theory, therefore avoiding the need to address questions concerning domains, self-adjointness, and the existence of the corresponding propagators~\cite{Hall:Lie:quantum:theory:16,Reed:1980,KZSH:2014,Fischer:2026,Fischer:Burgarth:2026}. Such issues are essential for a complete analytic treatment of the dynamics, but they are distinct from the finiteness problem addressed in this work.

Recently, a novel program has been put forward to tackle factorization of the dynamics of bosonic systems in full generality by attacking the problem of finding the conditions that determine \emph{a priori} the finite-dimensionality of bosonic dynamical Lie algebras within the full skew-hermitian Weyl algebra~\cite{Bruschi:Xuereb:2024}. The main idea was to provide an algorithm that takes the generating set $\mathcal{G}$ as input and checks necessary-and-sufficient finiteness conditions, thereby deciding whether the dynamical Lie algebra $\lie{\mathcal{G}}$ is finite dimensional. Subsequent work focused on the case of a single quantum harmonic oscillator, thus not only providing a first understanding of the conditions that can determine the dimensionality of bosonic dynamical Lie algebras, but also determining their almost complete classification in terms of key algebraic properties, such as solvability and nilpotence~\cite{Heib:A1:2025}. In addition, it was noted that the single-mode and multimode settings differ in an essential way: (generalized) optomechanical-like Hamiltonians, which are those that naturally appear when studying the interaction of radiation pressure on a cavity wall with a quantum degree of freedom~\cite{Aspelmeyer:Kippenberg:2014}, have no genuine single-mode analogue. This key difference already indicates that the multimode classification will contain structural properties that are not found in the one-mode case. In these preliminary works, necessary-and-sufficient conditions were determined to algorithmically verify when the induced algebra is expected to be finite dimensional.

In the original work, a constraint was imposed: each oscillator frequency was assumed to be independently tunable, which in turn implied that all free-Hamiltonian contributions $ia_j^\dag a_j$ were independent generators of the dynamical Lie algebra~\cite{Bruschi:Xuereb:2024}. In other words, only Hamiltonians with no drift (i.e., $H_\mathrm{drift}=0$) were considered, which limited the scope of applicability of the results. In fact, in many systems of interest, a free Hamiltonian of the form $H_0=\sum_{j=1}^n \omega_j a_j^\dag a_j$ is present~\cite{Walls:2025}, and it can occur that either all of the frequencies $\omega_j$ are constant, making the full $H_0$ part of the drift~\cite{Rangan:2004}, or a subset of the frequencies $\omega_j$ can be tuned as a function of time, for example varying the optical trap of an atom~\cite{Bohnmann:2025}. In the latter case, the part of $H_0$ with constant frequencies would constitute the drift~\cite{Eriksson:2024,FerreiroVelez:2026}, while the part with time-dependent frequencies would be an element of the control~\cite{Beringer:2024}. The particular situation (i.e., how many frequencies are time-dependent) modifies significantly the construction of the associated dynamical Lie algebra.

In this work we take the next step in this research program and extend the original general result by relaxing the key assumption that all frequencies must be tunable. Here, the frequencies $\omega_j$ are arbitrary functions of time, including constant functions, thereby covering any possible scenario with regards to the free Hamiltonian $H_0$.
More precisely, we consider Hamiltonians $H(t)=H_\textrm{drift}+i\sum_{j\in\mathcal{J}}u_j(t) g_j$ whose generating set $\mathcal{G}$ is composed of a constant free-Hamiltonian drift term $iH_\textrm{drift}$, determined by those frequencies that are constant, together with all other terms $g_j$ that can be controlled independently. Our main result gives necessary-and-sufficient conditions for the induced dynamical Lie algebra to be finite dimensional. When this Lie algebra is finite dimensional, we further identify an explicit finite-dimensional encompassing algebra whose components, which include Gaussian, nilpotent, abelian, and special unitary sectors, are composed of familiar algebras. Finally, we translate the resulting criterion into an operational algorithm that certifies finite-dimensionality, certifies infinite-dimensionality or yields a finite-dimensional component together with a commuting residual algebra of undetermined dimension, without the need of computing an open-ended sequence of iterated commutators.
In this sense, our work provides, for the first time, an explicit encompassing Lie algebra of arbitrarily interacting bosonic systems modulo the constraints given above, therefore significantly contributing to the ultimate quest of fully controlling quantum dynamics.

This work is organised as follows. In Section~\ref{sec:formalsim}, we introduce the background formalism. In Section~\ref{sec:main:results}, we present the main results of this work. In Section~\ref{sec:implications}, we discuss consequences and several special regimes of the main theorem. In Section~\ref{sec:considerations}, we discuss the scope and limitations of the present classification, together with several open directions. We conclude in Section~\ref{sec:conclusion}. The appendices collect all rigorous proofs, auxiliary definitions, constructions, algorithmic details, technical corollaries, and extended examples.

\section{Background formalism}\label{sec:formalsim}
The foundational material used in this work was collected, systematized, and developed in the original work on this topic~\cite{Bruschi:Xuereb:2024}, and it was subsequently refined in a more focused follow-up work~\cite{Heib:A1:2025}. In this section we introduce the algebraic framework and the essential technical tools needed to formulate the main statements and state the main results of the present manuscript. This section is intended primarily to fix notation, identify relevant Lie-algebraic substructures, and explain the role they play in the classification problem, and therefore all detailed proofs and auxiliary constructions are deferred to the appendix. For a more detailed discussion of the underlying formalism and technical tools, we refer to the literature~\cite{Bruschi:Xuereb:2024,Heib:A1:2025}, as well as to Appendices~\ref{app:bacground:formalism} and~\ref{app:basic:defs:and:maps}.

\subsection{Bosonic operators and the Weyl algebra}

\begin{figure}[t]
    \centering
    \includegraphics[width=0.75\linewidth]{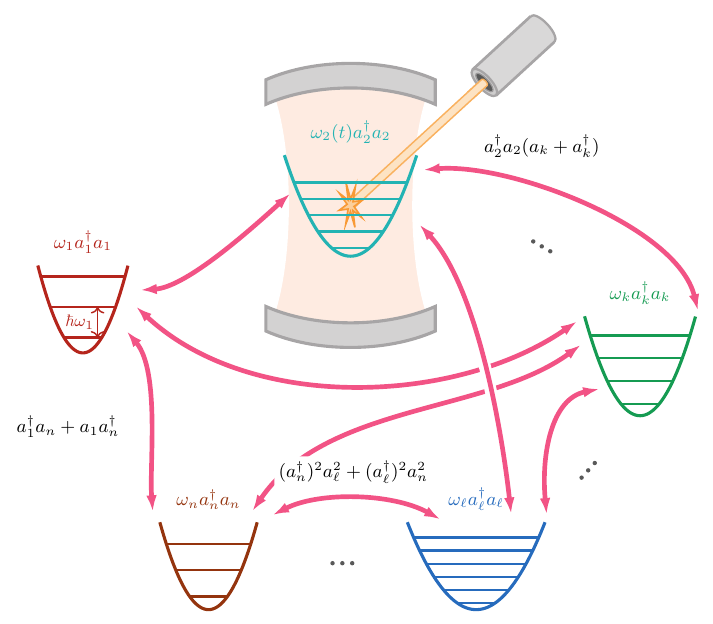}%
    \caption{A schematic visualization of $n$ interacting bosonic modes. Each mode is represented by a harmonic potential and its corresponding energy levels $\omega_j(p+1/2)$, with $p\in\Np{}$, and is annotated with its corresponding free Hamiltonian $\omega_j a_j^\dag a_j$. Note that in the remainder of this manuscript we neglect the zero-point energy of the free Hamiltonian terms, as its contribution to the total Hamiltonian is proportional to the identity operator and therefore merely gives rise to a physically unobservable global phase in the time evolution. The interactions are indicated by red arrows, some of which are annotated with exemplary interaction terms such as $a_1^\dag a_n+ a_1a_n^\dag$ describing the exchange of a single excitation between the first and $n$-th mode. As illustrated by the second mode, a bosonic mode can, for instance, describe a laser-driven cavity mode
    }
    \label{fig:Hamiltonian:sketch}
\end{figure}

In the present work, we study Lie algebras that arise naturally in bosonic systems. Such systems are described in terms of the bosonic creation operators $a_j^\dagger$ and annihilation operators $a_j$, which satisfy the canonical commutation relations $[a_j,a_k^\dag]=\delta_{jk}$, while all other commutators vanish. Together with the identity operator $1$, these operators generate the infinite-dimensional unital associative (complex) \emph{Weyl algebra} ${A}_n$, where $n$ denotes the number of bosonic modes under consideration~\cite{Dixmier:1968}. An illustrative example of an interacting bosonic system can be found in Figure~\ref{fig:Hamiltonian:sketch}.

A vector-space basis of ${A}_n$ is given by the \emph{normal-ordered monomials} $(a_1^\dag)^{\alpha_1}\ldots (a_n^\dag)^{\alpha_n}a_1^{\beta_1}\ldots a_n^{\beta_n}$, where all creation operators are placed to the left of all annihilation operators, and both families of operators are ordered according to their mode indices~\cite{Bourbaki:Lie:algebra:1971,Hall:Lie:groups:16}. We abbreviate such a monomial by $a^\gamma\equiv a^{(\alpha,\beta)}$, where $\gamma=(\alpha,\beta)\in\Np{2n}$, and where $\alpha,\beta\in\Np{n}$ are non-negative integer vectors encoding the multiplicities with which the creation and annihilation operators of each mode appear in $a^\gamma$. We refer to such vectors $\gamma\in\Np{2n}$ as \emph{multi-indices}. Finally, we denote the standard basis vectors of $\Np{n}$ by $\iota_k$, defined componentwise via $(\iota_k)_\ell=\delta_{k\ell}$.

\subsection{The skew-hermitian Weyl algebra}

The Lie-algebraic formulation of quantum dynamics naturally leads to skew-hermitian operators. Indeed, in the Wei-Norman approach, a central motivation for this work, one seeks to factorize the evolution generated by the skew-hermitian Hamiltonian operator $-iH(t)$~\cite{Wei:Norman:1963,Wei:Norman:1964}. We therefore exclusively focus on the real Lie subalgebra $\hat{A}_n:=\{p\in A_n\,:\,p^\dag =-p\}$ of the Weyl algebra, denoted as the \emph{skew-hermitian Weyl algebra}~\cite{Bruschi:Xuereb:2024,Heib:A1:2025}. A convenient basis of this space is given by the following elements, which we refer to as \emph{generators}:
\begin{align*}
    g_+^\gamma\equiv g_+^{(\alpha,\beta)}:=&i\left((a^\gamma)^\dag+a^\gamma\right)=i\left(a^{(\beta,\alpha)}+a^{(\alpha,\beta)}\right),\\
    g_-^\eta\equiv g_-^{(\mu,\nu)}:=&(a^\eta)^\dag -a^\eta=a^{(\nu,\mu)}-a^{(\mu,\nu)}.
\end{align*}
Here $\alpha\geq \beta$ and $\mu>\nu$, with both inequalities understood with respect to the usual lexicographical ordering of integer vectors.

The complete information specifying a generator $g_\sigma^\gamma$ is therefore encoded by its multi-index $\operatorname{mdeg}(g_\sigma^\gamma)=\gamma\in\Np{2n}$ together with its sign index $\sigma\in\{\pm\}$.
Since the multi-index records the multiplicities of the creation and annihilation operators appearing in each mode, it provides precisely the information needed for many commutation criteria. It is therefore useful to classify the mode indices according to whether no operator is present, whether creation and annihilation operators appear in the same number, i.e., a \emph{diagonal fashion}, or whether they occur with unequal multiplicities. Indices belonging to these three cases are collected in the sets $S^0(\gamma)$, $S^=(\gamma)$, and $S^\neq(\gamma)$, respectively. This notion naturally extends from individual multi-indices to sets of generators. For instance, $\Smax{\neq}{\mathcal{G}}$ denotes the set of all mode indices for which at least one generator $g_\sigma^\gamma\in \mathcal{G}$ has unequal multiplicity. By contrast, $\Smin{0}{\mathcal{G}}$ denotes the intersection of all sets of mode indices for which a generator $g_\sigma^\gamma\in\mathcal{G}$ contains neither creation nor annihilation operators. The remaining maximal and minimal index sets are defined analogously.

\begin{tcolorbox}[breakable, colback=orange!0!white,colframe=ForestGreen!75!black,title=Example: Index-set classification]
    \begin{example}
        Consider the set $\mathcal{G}=\{(a_1-a_1^\dag)a_3^\dag a_3=g_-^{(\iota_1+\iota_3,\iota_3)}, a_1a_2^\dag-a_1^\dag a_2=g_-^{(\iota_1,\iota_2)}\}\subseteq\hat{A}_4$. For the first generator, one has $S^0((\iota_1+\iota_3,\iota_3))=\{2,4\}$, $S^=((\iota_1+\iota_3,\iota_3))=\{3\}$, and $S^\neq((\iota_1+\iota_3,\iota_3))=\{1\}$, while, for the second generator, one has $S^0((\iota_1,\iota_2))=\{3,4\}$, $S^=((\iota_1,\iota_2))=\emptyset$, and $S^\neq((\iota_1,\iota_2))=\{1,2\}$. Consequently, $\Smin{0}{\mathcal{G}}=\{2,4\}\cap\{3,4\}=\{4\}$, whereas $\Smax{\neq}{\mathcal{G}}=\{1\}\cup\{1,2\}=\{1,2\}$, and $\Smax{=}{\mathcal{G}}=\{3\}$.
    \end{example}
\end{tcolorbox}

It is further helpful to decompose $\hat{A}_n$ into operationally meaningful subspaces. The space $\hat{A}_n^0$ is spanned by $i$ times the identity and diagonal degree-two elements, i.e., by terms such as $2i$ and the skew-hermitian number operators $2i a_j^\dagger a_j$. The space $\hat{A}_n^1$ is spanned by all degree-one generators, i.e., the quadrature-type generators $i(a_j+a_j^\dag)$ and $a_j-a_j^\dag$ that induce displacement operators~\cite{Lapierre:2022,KEGGZ:2023}, while $\hat{A}_n^2$ is spanned by the remaining non-diagonal degree-two elements, including single-mode squeezing terms $i(a_j^2+(a_j^\dag)^2)$, two-mode squeezing terms $i(a_ja_k+a_j^\dag a_k^\dag)$, and mode-mixing or beam-splitting terms $a_ja_k^\dag-a_j^\dag a_k$~\cite{Adesso:Ragy:2014}. Together, these spaces allow for the construction of arbitrary quadratic Hamiltonians. These lead to the familiar finite-dimensional Gaussian sector~\cite{Weedbrook:2012}, governed by the Jacobi algebra~\cite{Berceanu:2007}, i.e., by a semidirect combination of the Heisenberg and symplectic Lie algebras. On the other hand, the space $\hat{A}_n^=$ is spanned by the remaining diagonal generators of degree four or higher, such as Kerr-type nonlinearities $2i(a_j^\dag)^2 a_j^2$~\cite{Damas:2025}, whereas $\hat{A}_n^{\mathrm{om}}$ is spanned by all optomechanical-like generators, namely products of a degree-one quadrature-type generator in one mode with a non-trivial diagonal operator acting on different modes~\cite{Bose:Jacobs:1997,Bruschi:Xuereb:2017}. Basic examples are $i(a_1+a_1^\dag)a_2^\dag a_2$ and $(a_1-a_1^\dag)a_2^\dag a_3^\dag a_2 a_3$. Finally, the complementary space $\hat{A}_n^\perp$ collects all remaining elements, and examples include spontaneous-parametric-down-conversion-type terms such as $a_1a_2^\dag a_3^\dag-a_1^\dag a_2 a_3$~\cite{Couteau:2018}.

A particularly important class of elements is given by the free Hamiltonians $H_0$. Such elements appear either as fixed drift terms or as frequency-resolved control terms in many bosonic and quantum-control settings~\cite{Schirmer:2002,Wu:Tarn:2006,Eriksson:2024,Beringer:2024}. They are also the contributions to the Hamiltonian with respect to which the interaction picture is defined~\cite{Messiah:1999}, and with respect to which the rotating-wave approximation is invoked~\cite{Heib:2025:RWA}. In the present skew-hermitian convention, free Hamiltonians are elements of $\hat{A}_n^0$ of the form $ X=\sum_{k=1}^n x_k (ia_k^\dag a_k)$, where the coefficients $x_k\in\R$ represent the mode frequencies, and must therefore be positive. These elements are the skew-hermitian counterparts of the usual hermitian free Hamiltonians $H_0=\sum_{k=1}^n \omega_k a_k^\dag a_k$, up to the physically irrelevant scalar contribution from the zero-point energy.

A final central tool is the map $\chi:\R^n\to (\Z^{2n})^*$, defined by its action $\vec{X}\mapsto \chi_{\vec{X}}$, which is itself a linear map between $\Z^{2n}\to \R$ with concrete action
\begin{align*}
    \chi_{\vec{X}}:\gamma=(\alpha,\beta)\mapsto \x{\vec{X}}{\gamma}:=\sum_{k=1}^n x_k(\alpha_k-\beta_k).
\end{align*}
Maps of this type are closely related to the resonance relations introduced, for example, by G. D. Birkhoff almost exactly one hundred years ago in the study of classical dynamical systems~\cite{Birkhoff:1927}.

This map measures the frequency-weighted imbalance between creation and annihilation operators. It is therefore the natural quantity controlling commutation with a free Hamiltonian: in fact, given $X=\sum_{k=1}^nx_k(ia_k^\dag a_k)$ one has $[X,g_\sigma^\gamma]=\sigma \x{\vec{X}}{\gamma}g_{-\sigma}^\gamma$ at the level of generators. Thus, $g_\sigma^\gamma$ commutes with $X$ precisely when $\x{\vec{X}}{\gamma}=0$. This observation is used repeatedly in the finiteness criteria below because it converts commutator conditions into explicit arithmetic conditions on multi-indices. For a more detailed discussion see Appendix~\ref{app:basic:defs:and:maps}.

\section{Main constitutive results}\label{sec:main:results}

We now present the main results of this work. These theorems concern the dynamical Lie algebra induced by a bosonic Hamiltonian which contains a free Hamiltonian and a set of control generators. Any number of frequencies in the free Hamiltonian can be time-dependent. In our language, this is equivalent to saying that the associated Lie algebra is generated by a family of free Hamiltonians (where there is at least one free Hamiltonian) together with finitely many generators $g_\sigma^\gamma$ of the skew-hermitian Weyl algebra.

\vspace{0.2cm}

For the rest of this work we consider the following objects:
\begin{argbranches}
    \item[Free Hamiltonians.] The non-empty set $\mathcal{F}=\left\{X^{(\ell)}:=\sum_{k=1}^n x^{(\ell)}_k(i a^\dag_k a_k)\,:\;\ell\in\mathcal{L},\,\mathcal{L}\subseteq\Np{}\right\}\subseteq\hat{A}_n^0$, where $x^{(\ell)}_k>0$ for all $\ell\in\mathcal{L}$ since they are the frequencies of the harmonic oscillators.
    \item[Control generators.] The finite set $\mathcal{G}=\left\{g_{\sigma_p}^{\gamma_p} \text{ for } p \in \mathcal{P} \text{ with } \abs{\mathcal{P}} < \infty,\text{ and } \gamma_p=(\alpha^{(p)},\beta^{(p)})\in\Np{2n}\right\}\subseteq\hat{A}_n$.
\end{argbranches}
The object of interest is the induced dynamical Lie algebra $\g:=\lie{\mathcal{F}\cup\mathcal{G}}$. We ask whether $\g$ is finite dimensional and, if so, what structural form it can have.

\vspace{0.2cm}

This presentation is organised into three distinct parts. First, assuming that $\g$ is finite dimensional, we identify a finite-dimensional encompassing algebra that captures its possible structural components. Second, we state necessary-and-sufficient conditions for deciding whether $\g$ is finite dimensional or infinite-dimensional. These criteria are an encompassing extension of those obtained in the literature~\cite{Bruschi:Xuereb:2024} and they can be verified more efficiently since they can be formulated directly in terms of the sign and multi-index data used to define the elements of $\mathcal{G}$, together with the frequencies of each free Hamiltonian in $\mathcal{F}$. Finally, we present an operational algorithm that either certifies finite or infinite-dimensionality from this data alone or confirms that $\g$ can be expressed as the sum of a finite-dimensional subalgebra and a commuting residual Lie algebra of undetermined dimension. The finite-dimensional subalgebra is contained in a Lie algebra of the form described in Theorem~\ref{thm:mt:structural:encompassing:algebra}.

\subsection{Main Lie-algebraic structural result}\label{sec:sub:structur:encomassing:result}
We begin by presenting and discussing the main structural result of this work. Assuming that the induced dynamical Lie algebra $\g=\lie{\mathcal{F}\cup\mathcal{G}}$ is finite dimensional (for which we give conditions in the next subsection), the theorem below identifies the family of most general explicit finite-dimensional encompassing algebras $\tilde{\g}$ that contains $\g$, which are parameterized by an appropriate set of non-negative integers $m_j$. This encompassing algebra splits, as a sum of vector spaces, into mutually commuting components, where the building blocks of the first component can be identified with familiar Lie-theoretic structures. In particular, its constituent parts include the Jacobi algebra $\mathfrak{sp}(2m_1,\R)\ltimes\mathfrak{h}_{m_1}$, nilpotent extensions associated with admissible optomechanical-type terms, abelian diagonal sectors, and possible compact mode-mixing components of $\mathfrak{su}(m_2)$-type.
Concretely, we can prove the following:

\begin{thmbox}[boxsep=0pt,left=1em,right=1em]{}
    \begin{theorem}[Structural Decomposition]\label{thm:mt:structural:encompassing:algebra}
    Let $\g:=\lie{\mathcal{F}\cup\mathcal{G}}$ be a finite-dimensional Lie algebra. Then, $\g$ is a subalgebra of the Lie algebra $\tilde{\g}=\g_\mathrm{good}+\g_\mathrm{bad}$, where $[\g_\mathrm{good},\g_\mathrm{bad}]=\{0\}$ and $\g_\mathrm{good}$ is isomorphic to
    \begin{align}\label{eqn:main:corollary}
        \g_\mathrm{ugly}=\left[\left(\mathfrak{sp}(2m_1,\R)\ltimes\mathfrak{h}_{m_1}\right)\ltimes\ttn_{m_1}(\mathcal{M}^=(\mathcal{G}^\mathrm{om}))\right]\oplus\mathfrak{su}(m_2)\oplus\R^{m_3},
    \end{align}
    for appropriate integers $m_1,m_2,m_3\in\N_{\geq0}$.
    \end{theorem}
\end{thmbox}

\noindent We here discuss this result in more detail. Theorem~\ref{thm:mt:structural:encompassing:algebra} shows that, whenever the dynamical Lie algebra $\g=\lie{\mathcal{F}\cup \mathcal{G}}$ induced by a non-empty set of free Hamiltonians $\mathcal{F}$ and a finite set of generators $\mathcal{G}$ is finite dimensional, it is contained in an encompassing algebra $\tilde{\g}$ that decomposes into several mutually commuting components. In the explicit construction provided in Theorem~\ref{main:theorem} in Appendix~\ref{app:main:finiteness:theorem}, the component $\g_\mathrm{bad}$ is identified with the residual Lie algebra $\mathfrak{h}=\lie{\mathcal{G}_\mathcal{F}^\perp\cup\mathcal{T}(\mathcal{G}_\mathcal{F}^2)}$, where $\mathcal{T}(\mathcal{G}_\mathcal{F}^2)$ denotes the transport set introduced in Definition~\ref{def:transport:set}.

We now focus on the component $\g_\mathrm{good}$ of this
encompassing algebra, which is built from four basic Lie algebras. The first one is the Jacobi Lie algebra $\mathfrak{sp}(2m_1,\R)\ltimes\mathfrak{h}_{m_1}$, that is, the semidirect sum of the symplectic algebra $\mathfrak{sp}(2m_1,\R)$ with the Heisenberg algebra $\mathfrak{h}_{m_1}$. The second is the two-step nilpotent Lie algebra $\ttn_{m_1}(\mathcal{M}^=(\mathcal{G}^\mathrm{om}))$. The third is the compact component $\mathfrak{su}(m_2)$. The fourth is the abelian sector $\R^{m_3}$, generated by mutually commuting contributions, such as admissible Kerr-type and free-Hamiltonian terms, as well as isolated commuting mode-mixing generators. Note that the Jacobi component has dimension $\dim(\mathfrak{sp}(2m_1,\R)\ltimes\mathfrak{h}_{m_1})=(2m_1^2+3m_1+1)$, and exists only for $m_1\leq n$. {The integers $m_1,m_2,m_3$ are determined by the initial set $\mathcal{F}\cup\mathcal{G}$. For example, $m_1$ counts the number of distinct active modes of the linear, quadratic, and optomechanical-like generators that do not commute with every free Hamiltonian together with the active modes of all remaining quadratic generators that can be reached by repeated commutations. Here, active modes refer to modes for which the generator in question does not commute with the number operator counting the excitations in that mode. On the other hand, $m_2$ counts the modes of the remaining non-commuting compact mode-mixing generators that commute with all free Hamiltonians in $\mathcal{F}$. Thus, it holds that $0\leq m_1+m_2\leq n$, and $m_2\neq 1$, since a mode-mixing operator necessarily occupies two modes. The integer $m_3$ counts the independent commuting directions left from the free Hamiltonians and the remaining controls and is therefore not bounded by the number of modes alone. Nonetheless, it satisfies $m_3\leq (n+\lfloor d/2\rfloor)!/(n!(\lfloor d/2\rfloor)!) -1 $, where $d$ is the maximal degree of an element in $\mathcal{F}\cup\mathcal{G}$. We provide explicit formulas for these integers near the end of the proof of Theorem~\ref{main:theorem} in Appendix~\ref{app:main:finiteness:theorem}. }

\vspace{0.2cm}

\noindent We now proceed to discuss each term appearing in the Lie algebra $\g_\mathrm{ugly}$:

\argpart{The Jacobi algebra $\mathfrak{sp}(2m_1,\R)\ltimes\mathfrak{h}_{m_1}$} This first algebra, which in some parts of the literature is also referred to as the symplectic oscillator algebra~\cite{Khare:2005}, while in the single-mode case it is isomorphic to the Schrödinger algebra $\mathfrak{sl}(2,\R)\ltimes\mathfrak{h}_1$~\cite{Heib:A1:2025}, is naturally realized within the skew-hermitian Weyl algebra by all elements of degree at most two. In this realization, the Heisenberg component $\mathfrak{h}_{m_1}$ is generated by the scalar and degree-one quadrature-type generators (i.e., position and momentum operators), while the symplectic component $\mathfrak{sp}(2m_1,\R)$ is generated by quadratic squeezing, mode-mixing, and shifted number-operator terms. This is precisely the infinitesimal algebra of affine symplectic Gaussian unitary dynamics: its associated unitary transformations are generated by Hamiltonians at most quadratic in the canonical operators, and therefore map Gaussian states to Gaussian states~\cite{Weedbrook:2012}. For this reason, it plays a central role in quantum optics, linear optics, and continuous-variable quantum information~\cite{Adesso:Ragy:2014,Braunstein:Loock:2005,Ferraro:2005}.

\argpart{Two-step nilpotent algebra}The Jacobi algebra is combined via semidirect sum with the Lie algebra $\ttn_{m_1}(\mathcal{M}^=(\mathcal{G}^\mathrm{om}))$, whose dimension is not fixed solely by $m_1$ but depends on the admissible diagonal multi-indices contained in $\mathcal{M}^=(\mathcal{G}^\mathrm{om})$, see Definition~\ref{def:M:equal}. This two-step nilpotent algebra contains, in the usual representation inside $\hat{A}_n$, the Lie closure of the admissible optomechanical-type generators and is non-trivial only when there are modes outside the Jacobi sector, in particular when $m_1<n$. For non-trivial cases, this inclusion is always strict, as shown in Remark~\ref{rem:strict:rrn:inclusion} in Appendix~\ref{app:infinity:conditions}. Nonetheless, the additional central directions may be supplied by diagonal generators from $\mathcal{G}$ or obtained by taking commutators with other generators. Consequently, the inclusion $\g\subseteq\tilde{\g}$ can be an equality, as illustrated by the four-mode example in Appendix~\ref{app:main:finiteness:theorem}. The semidirect-sum structure of the decomposition manifests itself in the fact that the commutator of an element from the Jacobi algebra with an element from $\ttn_{m_1}(\mathcal{M}^=(\mathcal{G}^\mathrm{om}))$ remains inside $\ttn_{m_1}(\mathcal{M}^=(\mathcal{G}^\mathrm{om}))$. In addition to optomechanical-type generators, this nilpotent algebra may, in its usual realization within $\hat{A}_n$, also contain central diagonal elements  including Kerr-type terms such as $2i(a_k^\dagger a_k)^2$.

\argpart{Second direct component}The remaining non-abelian direct component of $\g_\mathrm{ugly}$ is the special unitary Lie algebra $\mathfrak{su}(m_2)$. Its realization requires $m_2\leq n$, and, because it acts on modes disjoint from those supporting the Jacobi sector, the stronger compatibility condition $m_1+m_2\leq n$ holds in the decomposition above. It is important to emphasize, however, that the theorem gives an encompassing algebra: in general, $\g\subseteq \tilde{\g}$, and $\g$ need not contain a full $\mathfrak{su}(m_2)$-subalgebra. In particular instances, the corresponding compact sector may instead be a proper subalgebra of $\mathfrak{su}(m_2)$. For example, real mode-mixing generators of the form $a_pa_q^\dag-a_p^\dag a_q$ span an orthogonal Lie algebra. More precisely, on any $m_4$ of these modes with $2\leq m_4\leq m_2$ and the modes relabeled accordingly, we have $\lie{\left\{ a_pa_q^\dag-a_p^\dag a_q\,:\,1\leq p<q\leq m_4\right\}}\cong \mathfrak{so}(m_4)$.

\argpart{Third direct component}The third direct component of $\g_\mathrm{ugly}$ is the abelian Lie algebra $\R^{m_3}$. In the usual realization inside $\hat{A}_n$, this sector is generated by mutually commuting contributions, including additional Kerr-like elements from $\hat{A}_n^=$, isolated commuting mode-mixing generators, and abelian free-Hamiltonian contributions from $\hat{A}_n^0$.

\vspace{0.2cm}

The decomposition provided above allows one to analyze the finite-dimensional encompassing algebra component by component. Since the individual constituents are well-understood Lie algebras, the structural result provides a way to transfer established methods and classification results to the bosonic Lie algebras considered here.  Moreover, by applying the Levi-Mal'tsev decomposition~\cite{Levi:1905,Kuzmin:1977}, one can identify the semisimple part of $\g_\mathrm{ugly}$ as $\mathfrak{sp}(2m_1,\R)\oplus\mathfrak{su}(m_2)$, while its radical $\mathfrak{r}$, namely the largest solvable ideal, is given by $\mathfrak{r}=\mathfrak{h}_{m_1}\ltimes\ttn_{m_1}(\mathcal{M}^=(\mathcal{G}^\mathrm{om}))\oplus\R^{m_3}$, which is two-step nilpotent. This places the finite-dimensional dynamical Lie algebra obtained in Theorem~\ref{thm:mt:structural:encompassing:algebra} within a familiar structural framework and connects it to the broader classification theory of solvable and nilpotent Lie algebras~\cite{Mubarakzyanov:1963,Popovych:2003,DeGraaf:2004,DeGraaf:2007,DelBarco:2025,Ladra:2025,Ladra:2025:correction}.

{
The dimension of finite-dimensional subalgebras of the skew-hermitian Weyl algebra can be relevant to Lie-algebraic approaches to classical simulation of quantum systems, where a given observable of interest is evolved with respect to unitary evolutions induced by operators from such algebras~\cite{Somma:2006,Goh:2025,Bärligea:Sims-Goh:2026,Bärligea:2026}. In this context, it is instructive to discuss how the dimension of $\g_\mathrm{ugly}$ depends on the number of modes $n$, see \cite{Bärligea:2026}. By virtue of equation~\eqref{eqn:main:corollary}, it generally holds that $\dim(\g_\mathrm{ugly})=d_1+d_2+d_3+d_4$, where
\begin{align*}
    d_1&=\dim\left(\mathfrak{sp}(2m_1,\R)\ltimes\mathfrak{h}_{m_1}\right)=(m_1+1)(2m_1+1),\;&\; d_2&=\dim\left(\ttn_{m_1}(\mathcal{M}^=(\mathcal{G}^\mathrm{om}))\right),\\
    d_3&=\dim\left(\R^{m_3}\right)=m_3,\;&\;d_4&=\dim(\mathfrak{su}(m_2))=\max\{0,m_2^2-1\}.
\end{align*}
Providing a concrete formula for the dimensions $d_2$ and $d_3$ is generally possible. However, it is easier and still insightful to obtain bounds for these instead. By construction of $\R^{m_3}$, it suffices to count the independent directions contributed by the free Hamiltonians and the remaining controls in $\mathcal{G}$. This yields $d_3=m_3\leq |\mathcal{G}|+\dim(\vspan{\mathcal{F}})\leq |\mathcal{G}|+n$. To bound $d_2$, let $d=2s+1$ be the maximal degree of a generator in $\mathcal{G}^\mathrm{om}$. Each optomechanical-like generator is of the form $g_\sigma^{\gamma^\neq} a^{\gamma^=}$ with a degree-one generator $g_\sigma^{\gamma^\neq}$ and a non-trivial diagonal factor $a^{\gamma^=}$ of degree $|\gamma^=|\leq 2s$. The linear factor acts non-trivially on one of the $m_1$ modes of the Jacobi sector, while the diagonal factor acts non-trivially at most on the modes outside both the Jacobi and compact sectors. Thus, each diagonal factor contains at most $s$ creation-annihilation pairs on the remaining $n-(m_1+m_2)$ modes. This yields at most $(n-m_1-m_2+s)!/((n-m_1-m_2)!s!)-1$ distinct non-trivial diagonal factors. Each diagonal factor can be combined with any of the $2m_1$ possible linear factors. The remaining central basis elements of $\ttn_{m_1}(\mathcal{M}^=(\mathcal{G}^\mathrm{om}))$ are indexed by non-zero diagonal multi-indices obtained from pairs of diagonal factors. These contain therefore at most $2s$ creation-annihilation pairs acting on $n-(m_1+m_2)$ modes and therefore contribute at most $(n-m_1-m_2+2s)!/((n-m_1-m_2)!(2s)!)-1$ independent directions. Thus
\begin{align*}
    d_2\leq 2m_1\left(\binom{n-m_1-m_2+s}{s}-1\right)+\binom{n-m_1-m_2+2s}{2s}-1 \leq2m_1\binom{n-m_1-m_2+s}{s}+\binom{n-m_1-m_2+2s}{2s}.
\end{align*}
If $\mathcal{G}^\mathrm{om}$ is empty, then $d_2=0$ and we set $s=0$. Thus, combining these bounds, we find that
\begin{align*}
    \dim(\g_\mathrm{ugly})\leq m_1\left(2m_1+1+2\binom{n-m_1-m_2+s}{s}\right)+\binom{n-m_1-m_2+2s}{2s}+\max\{0,m_2^2-1\}+n+|\mathcal{G}|.
\end{align*}
In particular, since $m_1+m_2\leq n$, it follows that for fixed $d\geq 3$ the dimension of $\g_\mathrm{ugly}$ grows at most as $\mathcal{O}(n^{d-1}+|\mathcal{G}|)$. If $\mathcal{G}^\mathrm{om}=\emptyset$, it holds instead that the dimension of $\g_\mathrm{ugly}$ grows at most as $\mathcal{O}(n^2+|\mathcal{G}|)$. Thus, in both cases, for fixed $|\mathcal{G}|$ and, where applicable, fixed $d$, the dimension of $\g_\mathrm{ugly}$ grows at most polynomially in the number of modes $n$.}

It is important to make explicit the scope of Theorem~\ref{thm:mt:structural:encompassing:algebra}. The theorem applies to Lie closures generated by an initial set that contains at least one free Hamiltonian, while all remaining generators are assumed to be basis elements of the form $g_\sigma^\gamma,$ with $\sigma\in\{\pm\}$ and $\gamma\in\Np{2n}$. This setting is broader than the one considered in the original work on this topic~\cite{Bruschi:Xuereb:2024}, and covers Hamiltonians whose skew-hermitian terms lie in $\hat{A}_n$ and for which the generators $g_\sigma^\gamma$ occurring outside the free-Hamiltonian terms have independent coefficients.  However, it does not cover completely arbitrary generating sets. In particular, several classes of solvable finite-dimensional Lie algebras may be realized inside $\hat{A}_n$ by finite linear combinations of generators, in realizations that do not satisfy the hypotheses of the theorem and therefore need not be contained in one of the components appearing in the encompassing algebra $\tilde{\g}$.

\begin{tcolorbox}[breakable, colback=orange!0!white,colframe=ForestGreen!75!black,title=Example: Solvable Lie algebras within $\hat{A}_n$]
    We now present examples of classes of solvable Lie algebras that can be realized within the skew-hermitian Weyl algebra
    $\hat{A}_n$.\footnote{Ado's theorem guarantees that every finite-dimensional, and therefore also every finite-dimensional solvable Lie algebra, admits a faithful finite-dimensional matrix representation; see, for example~\cite{Knapp:1996}. Together with the standard embedding of matrix Lie algebras into symplectic Lie algebras, $\mathfrak{gl}(m,\R)\hookrightarrow\mathfrak{sp}(2m,\R)$, see~\cite{Marsden:1999}, this implies that every finite-dimensional real Lie algebra can be realized within a sufficiently large skew-hermitian Weyl algebra $\hat{A}_n$. Here, however, we are interested in realizations for a fixed number of $n$ modes.}
    \begin{argbranches}
        \item[Almost abelian algebras.] The Lie algebra $\R\ltimes\R^{m+1}$ is generated by the $m+2$ elements $\{H,X_{k}\,:\,k\in\{0,1,\ldots,m\}\}$, with non-trivial Lie brackets of the form
        \begin{align*}
            [H,X_{k}]=(m-k)X_{k+1}+k X_{k-1},
        \end{align*}
        where the terms with indices outside the range $\{0,1,\ldots,m\}$ are omitted.
        More background on this class of Lie algebras is left to the literature~\cite{Avetisyan:2022}. One possible realization of this Lie algebra inside the skew-hermitian Weyl algebra is obtained from the identification
        \begin{align*}
            H&\leftrightarrow -a_1a_2+a_1^\dag a_2^\dag,\qquad X_k\leftrightarrow \varsigma_m\left(a_1-a_1^\dag\right)^{m-k}\left(a_2-a_2^\dag\right)^k,
        \end{align*}
        where $\varsigma_m=1$ for odd $m$, and $\varsigma_m=i$ for even $m$.
        \item[Filiform algebras.] The $(m+1)$-dimensional filiform Lie algebra is generated by elements $\{X_k\,:\,k\in\{0,1,\ldots,m\}\}$, with non-trivial Lie brackets $[X_0,X_k]= X_{k+1}$ for all $k\in\{1,\ldots,m-1\}$. Background on filiform Lie algebras can be found in the literature~\cite{Remm:2018}. One possible realization in the single-mode skew-hermitian Weyl algebra $\hat{A}_1$ is given, for $k\in\{1,\ldots,m\}$, by the identification
        \begin{align*}
            X_0\leftrightarrow\frac{1}{2}(a-a^\dagger),\qquad X_k\leftrightarrow \frac{i}{(m-k)!}\left(a+a^\dagger\right)^{m-k}.
        \end{align*}
    \end{argbranches}
    For further details on realizations of these classes of Lie algebras within the single-mode (skew-hermitian) Weyl algebra $\hat{A}_1$, we refer to~\cite{Heib:A1:2025,TST:2006}.
\end{tcolorbox}

A final remark concerns the concrete realization of $\g$ and of the encompassing algebra $\g_\mathrm{ugly}$. Theorem~\ref{thm:mt:structural:encompassing:algebra} describes the abstract structural form of the finite-dimensional encompassing algebra, but it does not, by itself, specify a faithful realization of $\g$ or $\g_\mathrm{ugly}$ inside the skew-hermitian Weyl algebra. Such a realization is provided by virtue of Theorem~\ref{main:theorem} in Appendix~\ref{app:main:finiteness:theorem}. However, the present work does not address whether this realization is unique, or whether it is canonical in a natural Lie-algebraic or physical sense.

\vspace{0.2cm}

\begin{figure}[htpb]
    \centering
    \includegraphics[width=0.9\linewidth]{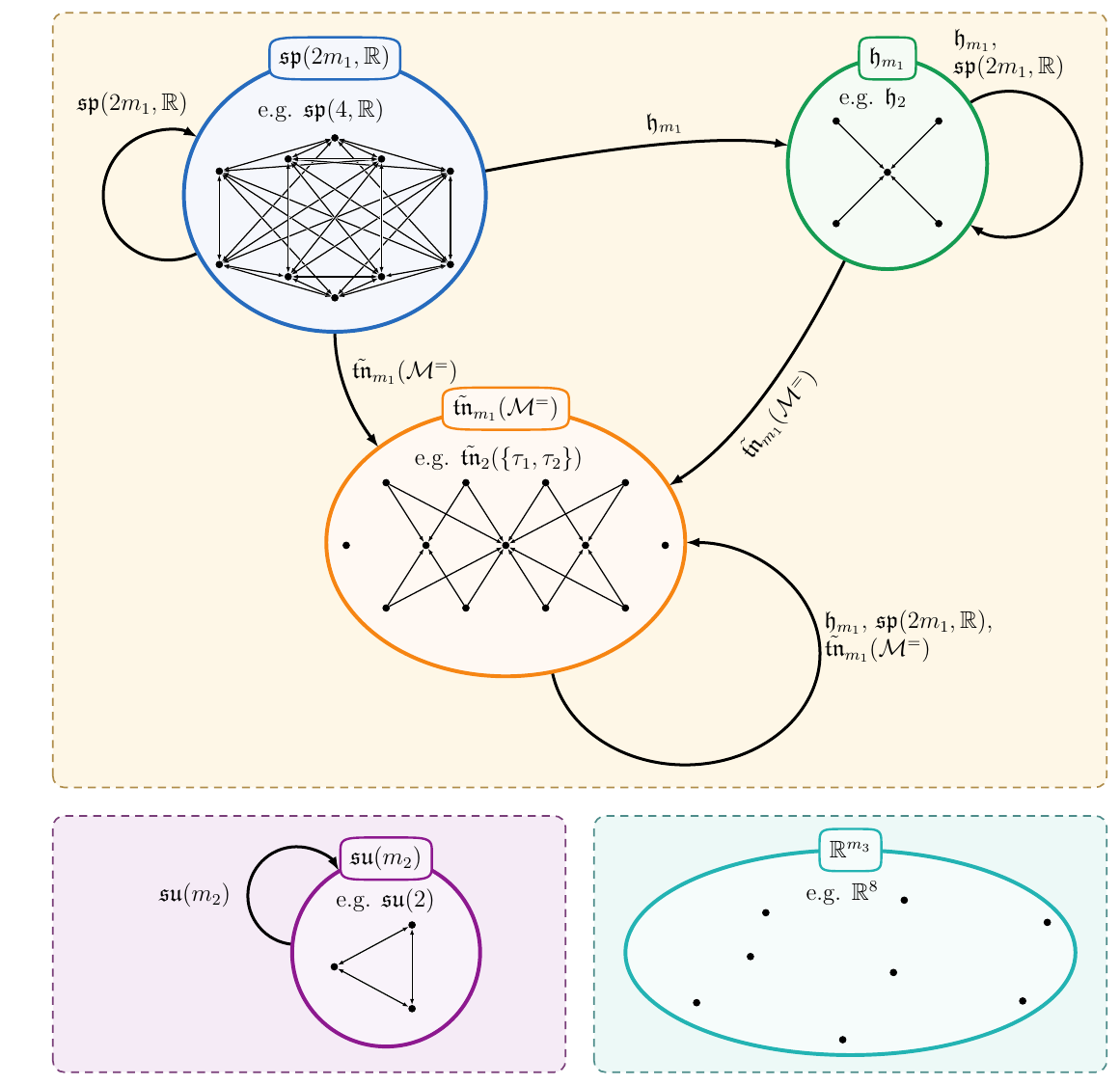}%
    \caption{Schematic representation of the finite-dimensional encompassing algebra $\g_\mathrm{ugly}$ from Theorem~\ref{thm:mt:structural:encompassing:algebra}. The coarse-grained graph depicts the generic interaction pattern between the Lie-algebraic components appearing in the decomposition: the symplectic algebra $\mathfrak{sp}(2m_1,\R)$, the Heisenberg algebra $\mathfrak{h}_{m_1}$, the two-step nilpotent extension $\ttn_{m_1}(\mathcal{M}^=(\mathcal{G}^\mathrm{om}))$, the abelian algebra $\R^{m_3}$, and the compact special unitary algebra $\mathfrak{su}(m_2)$. Each vertex represents one of these components, while the graphs displayed inside each vertex give a concrete example of the corresponding Lie algebra, again using the graph formalism of~\cite{Heib:Graphs:2026}. Directed edges between vertices indicate non-trivial commutators, corresponding to semidirect-product couplings in the coarse-grained graph and to adjoint actions in the examples. The direction of an edge indicates the component into which the commutator is mapped. Disconnected components represent mutually commuting direct-sum sectors. Further details on the graphical construction and the conventions used in this figure are provided in Definition~\ref{def:assocaited:graph} in Appendix~\ref{app:bacground:formalism}.}
    \label{fig:encompassing:algebra}
\end{figure}

A schematic visualization of the Lie-algebraic components appearing in the subalgebra $\g_\mathrm{ugly}$ of the encompassing Lie algebra $\tilde{\g}$ is shown in Figure~\ref{fig:encompassing:algebra}. The figure uses associated labeled directed graphs, based on a new method developed in recent literature~\cite{Heib:Graphs:2026}, to visualize the internal structure of the relevant subalgebras, as well as the way in which they are related through direct and semidirect products.

\subsection{Main operational finiteness criterion}
In the previous subsection, we described the structure of the generic finite-dimensional encompassing Lie algebra $\tilde{\g}$ that contains our induced dynamical Lie algebra $\g$ of interest whenever it is finite dimensional. We now turn to the central decision problem: given our starting sets $\mathcal{F}$ and $\mathcal{G}$, can we uniquely determine if the induced Lie algebra $\g=\lie{\mathcal{F}\cup\mathcal{G}}$ is finite dimensional? This question addresses, in particular, a key constraint found in the original work~\cite{Bruschi:Xuereb:2024} whose lifting was identified as a natural next step: namely, the need for inclusion of drift terms in the dynamical Lie algebra of the form $X=\sum_{k=1}^{n} x_k(ia_k^\dag a_k)$ with \emph{constant} coefficients $x_k$. Ideally, such a result should provide necessary-and-sufficient conditions that are both conceptually transparent and efficient to verify. The following theorem gives precisely such a criterion.

\begin{thmbox}[boxsep=0pt,left=1em,right=1em]{}
    \begin{theorem}[Finiteness Condition Theorem]\label{theorem:main:result:final}
    Let $\mathcal{F}$ be a non-empty set of free Hamiltonians and let 
       $ \mathcal{G}$
    be a set of generators.
    Then, the dynamical Lie algebra $\mathfrak{g}:=\lie{\mathcal{F}\cup\mathcal{G}}$ is finite dimensional if and only if all of the following conditions are observed:
    \begin{argconditions}[start=0]
        \item\label{cond:main:0}$\lie{\mathcal{G}_\mathcal{F}}$ is finite dimensional,
        \item\label{cond:main:1}$\mathcal{G}_{\mathrm{co}}^\perp=\emptyset$,
        \item\label{cond:main:2}$\Smax{\neq}{\mathcal{G}^\mathrm{om}\cup \mathcal{G}_\mathrm{co}^2\cup \mathcal{T}_\mathrm{co}(\mathcal{G}_\mathcal{F}^2)\cup\mathcal{G}^1\cup \mathcal{G}^0}\subseteq\Smin{0}{\mathcal{G}_\mathcal{F}^{d>2}\cup\mathcal{T}(\mathcal{G}_\mathcal{F}^2)}$,
        \item\label{cond:main:3}$\Smax{\neq}{\mathcal{G}_\mathcal{F}^{d>2}\cup\mathcal{T}(\mathcal{G}_\mathcal{F}^2)}\subseteq\Smin{0}{\mathcal{G}^\mathrm{om}\cup \mathcal{G}_\mathrm{co}^2\cup \mathcal{T}_\mathrm{co}(\mathcal{G}_\mathcal{F}^2)\cup\mathcal{G}^1\cup\mathcal{G}^0}$,
        \item\label{cond:main:4}$\Smax{\neq}{\mathcal{G}^\mathrm{om}\cup \mathcal{G}_\mathrm{co}^2\cup \mathcal{T}_\mathrm{co}(\mathcal{G}_\mathcal{F}^2)\cup\mathcal{G}^1}\cap \Smax{=}{\mathcal{G}^\mathrm{om}}=\emptyset$.
    \end{argconditions}
    The sets of generators $\mathcal{G}_\mathcal{F}$, $\mathcal{G}_\mathrm{co}^\perp$, $\mathcal{G}^\mathrm{om}$, $\mathcal{G}_\mathrm{co}^2$, $\mathcal{G}_\mathcal{F}^2$, $\mathcal{G}^1$, $\mathcal{G}^0$, and $\mathcal{G}_\mathcal{F}^{d>2}$ are introduced in Definitions~\ref{def:sector:families},~\ref{def:centralizing:and:co:centralizing:families}, and~\ref{def:more:sectors}, while the sets of generators $\mathcal{T}(\mathcal{G}_\mathcal{F}^2)$ and $\mathcal{T}_\mathrm{co}(\mathcal{G}_\mathcal{F}^2)$ are explained in Definition~\ref{def:transport:set}. The index sets $\Smax{\neq}{\cdot}$, $\Smin{0}{\cdot}$, and $\Smax{=}{\cdot}$ are defined in Definition~\ref{definition:index:sets:2}.
\end{theorem}
\end{thmbox}

The technical details of the criteria listed in Theorem~\ref{theorem:main:result:final} are not the main focus of the present discussion. For a complete statement, including the precise definitions of all auxiliary sets appearing in the conditions above, we advise the interested reader to consult the appendices, especially Appendix~\ref{app:basic:defs:and:maps} for the definitions of the sets and Theorem~\ref{main:theorem} in Appendix~\ref{app:main:finiteness:theorem} for the conditions.
Nevertheless, it is useful to discuss the five necessary-and-sufficient conditions appearing in Theorem~\ref{theorem:main:result:final} at a conceptual level. We do this below:

\argpart{Condition~\conditionref{cond:main:0}}The first condition concerns the subset $\mathcal{G}_\mathcal{F}$ of generators in $\mathcal{G}$ that all commute with each free Hamiltonian in $\mathcal{F}$. In physical terms, such generators may be regarded as resonant with respect to the free-Hamiltonian sector, where \enquote{resonant} here means simply that their commutator with each $X\in\mathcal{F}$ vanishes.\footnote{In this regard, recall the discussion about the $\chi$ map presented in the previous section.} The theorem requires the Lie algebra generated by this distinguished subset to be finite dimensional. The condition for finiteness of the Lie algebra generated by this set of operators has not yet been resolved, and will be subject of future work. The generators in $\lie{\mathcal{G}_\mathcal{F}}$ can include certain nonlinear terms of degree three or higher, i.e., elements of $\hat{A}_n^\perp$, such as elements that can be used to model spontaneous parametric-down-conversion~\cite{Couteau:2018}, as well as some mode-mixers.

\argpart{Condition~\conditionref{cond:main:1}}This condition concerns generators from the complementary sector $\hat{A}_n^\perp$, i.e., higher degree generators that are neither diagonal nor of optomechanical type. It requires that each such generator in $\mathcal{G}$ must commute with every free Hamiltonian in $\mathcal{F}$ (and thus be part of the set $\mathcal{G}_\mathcal{F}$, see the point above). Generators from $\hat{A}_n$ that never satisfy this condition arise, for instance, in noise models or higher-order nonlinear processes~\cite{Marios:2016,Mundhada:2017}. A simple example is the higher-order squeezing operator $a_1^3-(a_1^\dag)^3$~\cite{Fischer:2026}. Failure of this condition provides a typical mechanism for generating infinite-dimensional Lie closures as discussed in~\cite{Bruschi:Xuereb:2024,Heib:A1:2025}.

\argpart{Conditions~\conditionref{cond:main:2}-\conditionref{cond:main:4}}The remaining conditions control the allowed commutation patterns between specific subsets of $\mathcal{G}$. For instance, they ensure that admissible diagonal Kerr-type generators lie in the center of the induced Lie algebra. As another example, take an optomechanical-type generator and a non-diagonal quadratic generator that does not commute with at least one free Hamiltonian in $\mathcal{F}$. Then only certain pairs of such generators are permitted to have non-trivial commutators. More precisely, let $g_\sigma^\gamma$ be an optomechanical-type generator and $g_{\sigma'}^{\gamma'}$ be a quadratic element that is not of the form $i a^\dag_k a_k$ and does not commute with at least one free Hamiltonian. Then, $S^=(\gamma)\cap S^\neq(\gamma')=\emptyset$. If these compatibility requirements fail, the resulting dynamical Lie algebra is infinite-dimensional.

\vspace{0.2cm}

The advantage of the present formulation is that these compatibility requirements, and therefore necessary commutation structure, are expressed solely in terms of the mode indices of the generators involved. This makes the necessary checks not only more transparent than the conditions in~\cite{Bruschi:Xuereb:2024}, where one has to evaluate explicit commutators and then project the resulting expressions onto specified subspaces, but also more efficient. More concretely, the earlier criterion generally requires pairwise operations involving commutators and projections, leading to  $\mathcal{O}(|\mathcal{G}|^2)$ verifications at the generator level. By contrast, after reducing $\mathcal{F}$ to a linearly independent basis, conditions~\conditionref{cond:main:2}-\conditionref{cond:main:4} of Theorem~\ref{theorem:main:result:final} can be checked by a single verification of all elements of the generating set $\mathcal{G}$ by simply computing multi-index classifications and set intersections. This different approach requires only $\mathcal{O}(|\mathcal{G}|)$ verifications at the generator level.
Hence, the improvement is twofold: the number of generator-level checks is reduced, and the individual checks are substantially simpler. The improved procedure also requires determining which generators commute with every free Hamiltonian in $\mathcal{F}$. Using the map $\chi$, this step is again straightforward in the present formalism, as such verification reduces to a single linear check per generator for each independent free Hamiltonian in $\mathcal{F}$. See Appendix~\ref{app:algorithm} for the algorithmic implementation and complexity discussion.

The proof of the main theorem has a clear conceptual structure. To prove the necessity of the listed conditions, one shows that whenever one of the compatibility requirements fails, there exist sequences of nested commutators (Commutator Chains in the language of the original work~\cite{Bruschi:Xuereb:2024}) built from the initial generators in $\mathcal{G}$ and a suitable free Hamiltonian $X\in \mathcal{F}$ whose elements have degrees that increase unboundedly. Since all such Commutator Chains belong to the Lie closure $\g=\lie{\mathcal{F}\cup\mathcal{G}}$, this proves that $\g$ is infinite-dimensional. Conversely, when all conditions are satisfied, the generators can be separated into mutually commuting sectors, each of which is contained in one of the finite-dimensional components described in Theorem~\ref{thm:mt:structural:encompassing:algebra}. Their overall combination therefore yields a finite-dimensional Lie algebra.

\subsection{A visual mode-matching algorithm for deciding finite-dimensionality}

The finiteness criterion of Theorem~\ref{theorem:main:result:final} can be turned into a concrete, efficient, and convenient visual mode-matching algorithm. Given a finite non-empty set of free Hamiltonians $\mathcal{F}$ and a finite set of generators $\mathcal{G}$, the algorithm decides whether the induced dynamical Lie algebra $\g:=\lie{\mathcal{F}\cup\mathcal{G}}$ is finite dimensional or infinite-dimensional, without computing the full Lie closure, modulo a yet unresolved residual check related to a subspace of the space $\vspan{\mathcal{G}_\mathcal{F}^\perp\cup\mathcal{R}(\mathcal{G}_\mathcal{F}^2)\cup \mathcal{T}(\mathcal{G}_\mathcal{F}^2)}$. It is useful both for computational verification and, when the number of generators is small, for verification by hand. Illustrative examples of the procedure are provided in Appendix~\ref{app:sub:examples:alg}.

The algorithm is summarized in the flow diagram shown in Figure~\ref{fig:visual:mode:matching:algorithm}. A detailed formulation is presented in Algorithm~\ref{alg:main:alg} in Appendix~\ref{app:algorithm}, where we also provide a justification of the procedure. A pseudocode implementation is included in Appendix~\ref{app:subsection:app:pseudocode}.
The algorithm consists of three distinct steps that we list below:

\begin{figure}[htpb]
    \centering
    \includegraphics[width=0.9\linewidth]{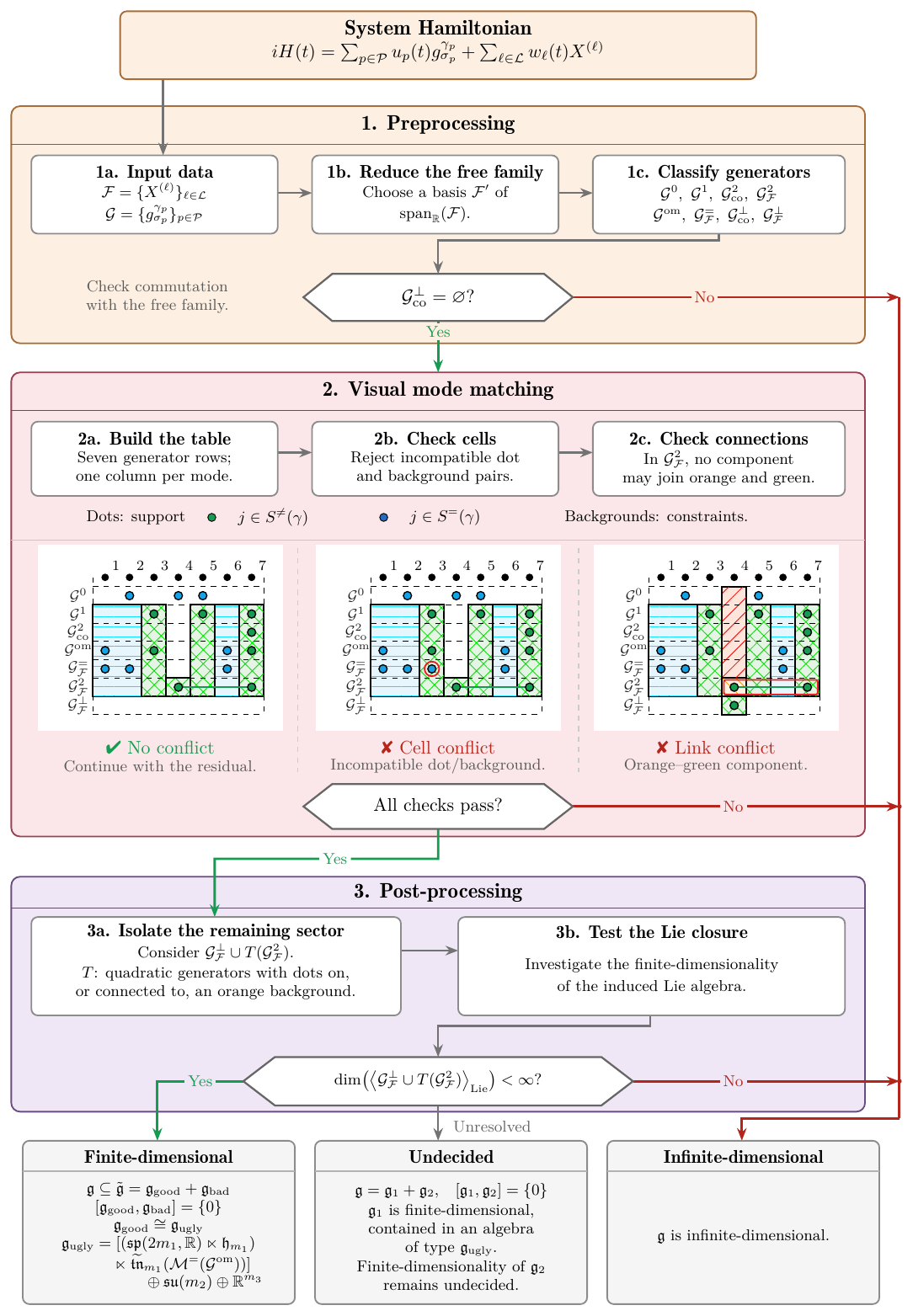}%
    \caption{Flow diagram of the visual mode-matching algorithm derived from Theorem~\ref{theorem:main:result:final}. The procedure consists of three stages: (Step~\ref{step:algorithm:1}) a preprocessing step, in which the free-Hamiltonian sector is reduced and the generating set is decomposed; (Step~\ref{step:algorithm:2}) a visual mode-matching step, in which the relevant multi-index support data are encoded by colored markers and by background colors in a $7\times n$ table, and then checked against specific color-matching rules; (Step~\ref{step:algorithm:3}) a post-processing step, in which the remaining unresolved sector of $\mathcal{G}_\mathcal{F}^2\cup \mathcal{G}_\mathcal{F}^\perp$ is tested separately. Failure at any decision point certifies that the induced dynamical Lie algebra is infinite-dimensional, whereas successful completion of all verifications certifies finite-dimensionality. If the residual test is inconclusive, the dimensionality of the residual Lie algebra $\g_2=\lie{\mathcal{G}_\mathcal{F}^\perp\cup T(\mathcal{G}_\mathcal{F}^2)}$ remains undetermined. For more details, we refer to Appendix~\ref{app:algorithm}.}
    \label{fig:visual:mode:matching:algorithm}
\end{figure}

\argpart{Preprocessing}The algorithm starts with a preprocessing step, in which the set of free Hamiltonians $\mathcal{F}$ is reduced to a suitable linearly independent basis $\mathcal{F}'$ of its span. Since commutation with all elements of $\mathcal{F}$ is equivalent to commutation with all elements of $\mathcal{F}'$, all subsequent centralizer checks can be performed using this reduced set. In the same  step, the set of initial generators $\mathcal{G}$ is decomposed into particular disjoint components. The map $\chi$ is then employed to determine which relevant generators commute with all free Hamiltonians in $\mathcal{F}'$. This already checks a first exclusion condition of Theorem~\ref{theorem:main:result:final}, namely condition~\conditionref{cond:main:1}; if the check fails, the induced dynamical Lie algebra is infinite-dimensional, and the procedure terminates.

\argpart{Visual matching routine}The second step is the visual mode-matching part.  Here, one considers each generator $g_\sigma^\gamma\in\mathcal{G}$, reads off its multi-index $\gamma$, and records the corresponding mode-support information in a prepared $7\times n$ table  by placing colored markers and assigning the background colors to the table entries. For the sector $\mathcal{G}_\mathcal{F}^2$, the assignment of background colors is replaced by drawing connections between certain markers. The resulting marker-background configuration, together with these connections, is then checked against the color-matching rules derived from Theorem~\ref{theorem:main:result:final}. If any of these rules is violated, the induced dynamical Lie algebra is infinite-dimensional and the algorithm terminates. If no violation occurs, conditions~\conditionref{cond:main:2}-\conditionref{cond:main:4} have been verified, and the algorithm proceeds to the third and final step.

\argpart{Post-processing}Once the algorithm reaches the post-processing step, all mode-support compatibility conditions of Theorem~\ref{theorem:main:result:final} have been verified. At this point, one has confirmed that the induced dynamical Lie algebra $\g$ separates, as a vector sum, into two components, $\g_1$ and $\g_2$, whose intersection is contained in the center of $\g$. The first part, the Lie algebra $\g_1$, is contained in an encompassing Lie algebra of type $\g_\mathrm{ugly}$ described in Theorem~\ref{thm:mt:structural:encompassing:algebra}. The remaining Lie algebra $\g_2$ is contained in the residual Lie algebra $\lie{\mathcal{G}_\mathcal{F}^\perp\cup\mathcal{T}(\mathcal{G}_\mathcal{F}^2)\cup\mathcal{R}(\mathcal{G}_\mathcal{F}^2)\cup(\mathcal{G}^0\setminus C_{\mathcal{G}^0}(\mathcal{R}(\mathcal{G}_\mathcal{F}^2)))}\subseteq\lie{\mathcal{G}_{\mathcal{F}}}$ which, by the discussion found in Appendix~\ref{app:algorithm}, splits into the mutually commuting components $\lie{\mathcal{G}_\mathcal{F}^\perp\cup\mathcal{T}(\mathcal{G}_\mathcal{F}^2)}$ and $\lie{\mathcal{R}(\mathcal{G}_\mathcal{F}^2)\cup(\mathcal{G}^0\setminus C_{\mathcal{G}^0}(\mathcal{R}(\mathcal{G}_\mathcal{F}^2)))}$, where only $\lie{\mathcal{G}_\mathcal{F}^\perp\cup\mathcal{T}(\mathcal{G}_\mathcal{F}^2)}$ can yield an infinite-dimensional Lie closure. For more details, see the proofs of Theorem~\ref{main:theorem} and Theorem~\ref{thm:justification:for:alg}. The post-processing step therefore consists of deciding whether the Lie algebra $\g_2$ is finite dimensional. Several necessary conditions for this final check are given in the appendices; see, for example Lemma~\ref{lem:g:pm:perp:infinite:dimensional} or Corollary~\ref{cor:lemma:infinite:algbera:A2:A:perp} in Appendix~\ref{app:infinity:conditions}. A technically equivalent formulation of the main theorem could therefore replace condition~\conditionref{cond:main:0} by the residual test of the Lie closure $\lie{\mathcal{G}_\mathcal{F}^\perp\cup\mathcal{T}(\mathcal{G}_\mathcal{F}^2)}$ at the cost of adding further mode-support calculations, such as $\Smax{=}{\mathcal{G}^=}\cap \Smax{\neq}{\mathcal{G}_\mathcal{F}^\perp\cup\mathcal{T}(\mathcal{G}_\mathcal{F}^2)\cup\mathcal{R}(\mathcal{G}_\mathcal{F}^2)}=\emptyset$, directly into the list of conditions. However, a complete classification of this residual sector is elusive and is left as the subject of future work.

In summary, the visual mode-matching algorithm turns Theorem~\ref{theorem:main:result:final} into an operational procedure. After reducing the free-Hamiltonian sector and decomposing the input generators, the algorithm checks the relevant mode-support conditions through a finite table construction. The remaining post-processing step isolates the residual sector whose finite-dimensionality requires separate analysis. A ready-to-use Python-based implementation of this procedure can be found in~\cite{Heib:2026:DFA:Alg}.

\section{Implications for mathematical physics and Lie theory}\label{sec:implications}

We now discuss several consequences and useful specializations of the main theorem. The purpose of this section is to show how Theorem~\ref{theorem:main:result:final} simplifies when considering physically or structurally important setups, and not to prove the full technical corollaries, which are left to Appendix~\ref{app:implications}. We first consider the fully frequency-resolved setting, in which each coefficient $x_k$ of a free-Hamiltonian term $i a^\dag_k a_k$ is controllable. We then turn to a maximal-support regime, where the non-diagonal low-degree generators already involve all modes and finite-dimensionality becomes highly restrictive. Finally, we discuss the physically common case of a single free Hamiltonian $X=\sum_{k=1}^{n} x_k\,i a^\dag_k a_k$ with constant coefficients $x_k$, and explain how Hamiltonians with polynomial control terms can be treated.

\subsection{The case of \texorpdfstring{$n$}{n} linearly independent free Hamiltonians}
We first consider the fully frequency-resolved regime, in which the free-Hamiltonian sector is maximally resolved. This means that the set of free Hamiltonians $\mathcal{F}$ spans the full $n$-dimensional space generated by the diagonal degree-two skew-hermitian number operators $ia_k^\dag a_k$. Equivalently, after an invertible change of basis in $\vspan{\mathcal{F}}$, one may regard the individual mode frequencies as independently tunable controls, rather than as fixed contributions contained in a single drift Hamiltonian. This is precisely the setting considered in the foundational work~\cite{Bruschi:Xuereb:2024}, where the free Hamiltonians are taken to be the individual skew-hermitian number-operator-type generators $ia_k^\dag a_k$.

In this restrictive but structurally important regime, the general finiteness criterion simplifies substantially. Since the free Hamiltonians distinguish all modes independently, a generator can commute with every free Hamiltonian if and only if it is diagonal. Consequently, the centralizer structure that appears in the general theorem collapses to the diagonal sector: the potentially problematic non-diagonal components of $\mathcal{G}$ that commute with all free Hamiltonians in $\mathcal{F}$ are absent. For instance, sets like $\mathcal{G}_\mathcal{F}^\perp$ or the transport set $\mathcal{T}(\mathcal{G}_\mathcal{F}^2)$, built from quadratic generators commuting with $\mathcal{F}$, are empty in this case. The finiteness problem therefore reduces to two transparent requirements. First, no generator may belong to the complementary nonlinear space $\hat{A}_n^\perp$. Second, the modes appearing in the diagonal components of generators of degree three or higher must be disjoint from the active modes on which the non-diagonal generators act. In particular, higher-order diagonal nonlinearities can be compatible with finite-dimensionality only when their mode support is disjoint from the active modes of the non-diagonal dynamical terms. We now present a finiteness criterion for the case of $n$ linearly independent free Hamiltonians.

\begin{thmbox}[boxsep=0pt,left=1em,right=1em]{}
\begin{corollary}[Finiteness criterion for controllable frequencies]\label{cor:mt:n:free:indep:Ham}
    Let $\mathcal{F}$ be a non-empty set of free Hamiltonians such that $\dim(\vspan{\mathcal{F}})=n$, and let $\mathcal{G}$ be a finite set of generators. 
   Then, $\mathfrak{g}:=\lie{\mathcal{F}\cup\mathcal{G}}$ is finite dimensional if and only if all of the following conditions are observed:
    \begin{argconditions}[start=1]
        \item\label{cond:control-main:1} $\mathcal{G}^\perp=\emptyset$, and
        \item\label{cond:control-main:2} $\Smax{\neq}{\mathcal{G}^1\cup\mathcal{G}^2\cup\mathcal{G}^\mathrm{om}}\cap\Smax{=}{\mathcal{G}^\mathrm{om}\cup\mathcal{G}^=}=\emptyset$.
    \end{argconditions}
\end{corollary}
\end{thmbox}

This case precisely recovers the original setting~\cite{Bruschi:Xuereb:2024}, as expected, but it also improves on the earlier formulation in two ways. First, generators of degree-one are now also allowed to be elements of $\mathcal{G}$. Second, several conditions in the previous criterion that involved the explicit  computation of (many) commutators followed by projections onto specified subspaces are replaced by a single condition defined solely on sets of mode support. In this sense, the present formulation provides a more efficient and transparent version of the previous finiteness criterion. The interested reader may find the proof of Corollary~\ref{cor:mt:n:free:indep:Ham} in Appendix~\ref{app:sub:old:setting}.

The structural interpretation given in Theorem~\ref{thm:mt:structural:encompassing:algebra} is also clear in this regime. Whenever the induced dynamical Lie algebra is finite dimensional, it is contained within an explicit finite-dimensional encompassing algebra of the type $\g_\mathrm{ugly}$. This algebra is assembled from familiar components: a Jacobi sector, generated by linear and quadratic terms, a nilpotent extension containing the Lie closure of the admissible optomechanical-type terms, and an abelian sector generated by diagonal free-Hamiltonian and Kerr-type contributions. Note, however, that the special unitary component $\mathfrak{su}(m_2)$ of $\g_\mathrm{ugly}$ is trivial in this fully frequency-resolved case, since each mode-mixing generator fails to commute with at least one free Hamiltonian.
Nevertheless, mode-mixing generators can still generate a special unitary subalgebra of $\g$, which is contained in the symplectic part of the Jacobi sector of $\g_\mathrm{ugly}$. Thus, finite-dimensional Lie closures in the fully resolved case are not arbitrary finite-dimensional subalgebras of the Weyl algebra. Rather, they are forced into a constrained algebraic form built from well-understood components, a property that can be of great utility in practical applications.

\subsection{The maximal-support regime}
We next consider a second restrictive regime, which we call the \emph{maximal-support} regime. In this regime, the relevant non-diagonal support exhausts all modes. This can happen directly, when the degree-one and the non-diagonal degree-two generators that do not commute with at least one free Hamiltonian already involve all modes. More generally, it could also occur indirectly: additional degree-two generators, i.e., mode-mixing operators, that commute with all free Hamiltonians in $\mathcal{F}$ may transport this support through chains of non-trivial commutators so that it exhausts all modes. Thus, a mode is counted as part of the maximal-support regime not only when it appears in a degree-one or degree-two generator that fails to commute with the free-Hamiltonian sector, but also when it is connected to such a generator through an appropriate chain of mode-mixing terms that commute with the free Hamiltonians. For example, consider the singleton set $\mathcal{F}=\{X:=i(a_1^\dag a_1+a_2^\dag a_2+a_3^\dag a_3)\}$. The single-mode squeezing generator $g_-^{(2\iota_1,0)}=a_1^2-(a_1^\dag)^2$ does not commute with $X$, whereas the mode-mixing generators $g_-^{(\iota_1,\iota_2)}=a_1a_2^\dag-a_1^\dag a_2$ and $g_-^{(\iota_2,\iota_3)}=a_2a_3^\dag-a_2^\dag a_3$ do commute with $X$. Nevertheless, these quadratic generators transport the initially affected mode $a_1$ first to $a_2$ via the commutator $[g_-^{(\iota_1,\iota_2)},g_-^{(2\iota_1,0)}]=2(a_1a_2-a_1^\dag a_2^\dag)$ and then to $a_3$ via the nested commutator $[g_-^{(\iota_2,\iota_3)},[g_-^{(\iota_1,\iota_2)},g_-^{(2\iota_1,0)}]]=2g_-^{(\iota_1+\iota_3,0)}=2(a_1a_3-a_1^\dag a_3^\dag)$, because both generators $g_-^{(\iota_1+\iota_2,0)}=a_1a_2-a_1^\dag a_2^\dag$ and $g_-^{(\iota_1+\iota_3,0)}=a_1a_3-a_1^\dag a_3^\dag$ do clearly not commute with $X$, so that the transported support exhausts all three modes. In the maximal-support regime, there are therefore no remaining modes on which higher-order diagonal, optomechanical-type, or complementary nonlinear generators can be placed without violating the finiteness conditions of Theorem~\ref{theorem:main:result:final}. Consequently, every admissible finite-dimensional case collapses to the sector of at most quadratic terms.
This leads us to prove the following result:

\begin{thmbox}[boxsep=0pt,left=1em,right=1em]{}
\begin{corollary}[Maximal-support Jacobi algebra]\label{cor:max:s:neq:jacobi:algebra}
    Let $\mathcal{F}$ be a non-empty set of free Hamiltonians, and let $\mathcal{G}$ be a finite set of generators such that $\Smax{\neq}{\mathcal{G}^1\cup\mathcal{G}_\mathrm{co}^2\cup\mathcal{T}_\mathrm{co}(\mathcal{G}_\mathcal{F}^2)}=\{1,\ldots,n\}$. Then, $\g:=\lie{\mathcal{F}\cup\mathcal{G}}$ is finite dimensional if and only if $\mathcal{G}\subseteq\hat{A}_n^0\oplus\hat{A}_n^1\oplus\hat{A}_n^2$.
    Moreover, if $\g$ is finite dimensional, then 
    \begin{align*}
        \g\subseteq\hat{A}_n^0\oplus\hat{A}_n^1\oplus\hat{A}_n^2\cong\mathfrak{sp}(2n,\R)\ltimes \mathfrak{h}_n.
    \end{align*}
\end{corollary}
\end{thmbox}

Thus, in the maximal-support regime, finite-dimensionality is equivalent to the absence of genuinely higher-order generators: all Hamiltonian generators can be at most quadratic in the mode operators. If the induced dynamical Lie algebra is finite dimensional it is therefore contained in the full Lie algebra of Gaussian dynamics, i.e., the Jacobi algebra $\mathfrak{sp}(2n,\R)\ltimes\mathfrak{h}_n$.
This result provides a clear structural interpretation of the maximal-support case. Once the transported non-diagonal support exhausts all modes, the only finite-dimensional Lie algebras that can occur are essentially those underlying Gaussian dynamics: they are generated by degree-one quadratures, which induce linear displacements, quadratic squeezing and mode-mixing terms, free Hamiltonians, and the scalar generator. Any genuinely higher-order bosonic interaction necessarily drives the Lie closure out of the finite-dimensional Jacobi sector. The precise statement and proof of this reduction are provided in Appendix~\ref{app:sub:max:support:regime}.

\subsection{Single free Hamiltonian: a case of physical relevance}
We now contrast the preceding scenarios with the physically common and relevant setup where no mode frequency is controllable~\cite{Schirmer:2001}, and thus we have a single free Hamiltonian $X=\sum_{k=1}^nx_k(ia_k^\dag a_k)$. This covers, for instance, the standard drift setting, where the mode frequencies are fixed by the system, but also the case in which the free Hamiltonian is controllable only through an overall scalar prefactor, while the relative frequency ratios remain fixed. This latter case is related to the consequences of time parameter rescaling in the Hamiltonian formalism~\cite{BertulioDeLima:2020}. Thus, in contrast to the fully frequency-resolved regime, when considering the genuine multimode case with $n\geq 2$, the number operators $ia_k^\dag a_k$ are no longer individually contained in $\vspan{\mathcal{F}}$. Consequently, the single free Hamiltonian $X$ determines very different resonance conditions that are captured by the map $\chi_{\vec{X}}$.

This fundamental difference changes the character of the finiteness problem. In the case of $n$ independent free Hamiltonians, the fact that a generator commutes with the full set $\mathcal{F}$ forces a generator to be diagonal (namely, $\alpha=\beta$). In the case of a single free Hamiltonian $X$, however, non-diagonal generators may commute with $X$ if the resonance condition $\x{\vec{X}}{\gamma}=\sum_{k=1}^n x_k(\alpha_k-\beta_k)=0$ is satisfied. Thus, finite-dimensionality is no longer determined solely by the algebraic type of a generator, but also by arithmetic relations among the mode frequencies.

The observation above gives the single-free-Hamiltonian case a direct physical interpretation: The centralizer $C_{\hat{A}_n}(X)$ of a free Hamiltonian $X$ consists precisely of the vector-space span of all non-zero generators $g_\sigma^\gamma$ for which $\x{\vec{X}}{\gamma}=0$, which in turn implies that these terms may remain compatible with finite-dimensional Lie closure. On the contrary, non-optomechanical-like, nonlinear detuned terms (i.e., those for which $\x{\vec{X}}{\gamma}\neq0$) are then expected to be responsible for infinite-dimensional closures, a phenomenon that can be encountered, for example, in spontaneous parametric-down-conversion~\cite{Couteau:2018}. The finiteness criterion of the main theorem therefore connects naturally to resonance phenomena and to the algebraic structure underlying rotating-wave-type approximations~\cite{Heib:2025:RWA,Richter:2026}.

This case also illustrates an important limitation of purely algebraic finiteness results. Since the resonance condition is exact, a small perturbation of the frequency vector may move the system out of resonance and thereby change a finite-dimensional induced dynamical Lie algebra into an infinite-dimensional one. Conversely, a resonant approximation to a detuned Hamiltonian may admit a finite Wei-Norman factorization even when the original detuned Hamiltonian does not. Thus, a relation can in principle be sought between the resonance condition, the direction of deviation from resonance in the space of mode frequencies, as well as the distance (or error) introduced in the Hilbert space with respect to exact factorization. Understanding and quantifying the resulting approximation error lies beyond the purely algebraic classification developed here. However, this observation points towards natural connections with resonance theory, Birkhoff normalization and perturbative questions in quantum dynamics~\cite{Tuwankotta:2000,Broer:2022,Gaeta:2023,Kato:1995}. Appendix~\ref{app:sub:single:free:Hamiltonian} makes this discussion precise by analyzing more precisely the resonance condition formulated in terms of the frequency-weighted mode-imbalance $\chi_{\vec{X}}$.

\subsection{Hamiltonians with polynomial control terms}
The main theorem is formulated for Hamiltonians whose control terms, excluding the potential free-Hamiltonian terms, are individual generators of the skew-hermitian Weyl algebra $\hat{A}_n$. This motivates us to introduce the following terminology. We call a skew-hermitian Hamiltonian \emph{generator-resolved} if, after separating off all possible free-Hamiltonian contributions, it is of the form  
\begin{align*}
    iH_\mathrm{nf}(t)=iH(t)-\sum_{\ell\in\mathcal{L}}f_\ell(t)X^{(\ell)}=\sum_{j=1}^m u_j(t) g_{\sigma_j}^{\gamma_j},
\end{align*}
where $u_j$ represent independently adjustable control functions and $f_\ell$ are arbitrary and possibly time-dependent functions (summed over the finite set $\mathcal{L}$).
An example of this concept is given below.

\begin{tcolorbox}[breakable, colback=orange!0!white,colframe=ForestGreen!75!black,title=Example: Generator-resolved Hamiltonians]
    \begin{example}
        Let $X^{(1)}$ be a free Hamiltonian. Then, the skew-hermitian Hamiltonian $iH(t)=f_1(t)X^{(1)}+u_1(t)(g_+^{(\iota_1,\iota_2)}+g_-^{(\iota_3,\iota_4)})$ is not generator-resolved, because the coefficients multiplying the two generators $g_{+}^{(\iota_1,\iota_2)}$ and $g_-^{(\iota_3,\iota_4)}$ coincide and therefore cannot be varied independently. By contrast, the skew-hermitian Hamiltonian $iH(t)=f_1(t)X^{(1)}+u_1(t)g_+^{(\iota_1,\iota_2)}+u_2(t)g_-^{(\iota_3,\iota_4)}$ is generator-resolved whenever $u_1$ and $u_2$ are independently adjustable.
    \end{example}
\end{tcolorbox}

The assumption of working only with generator-resolved Hamiltonians is natural from the algebraic point of view, because it allows the Lie closure to be tested directly in terms of the sign and multi-index data  of the generating set $\mathcal{G}$ and the frequencies of each free Hamiltonian in $\mathcal{F}$. However, many physically relevant Hamiltonians are not of this form~\cite{Jensen:2021,Lewis:1969}. Instead, a single control function may multiply an entire polynomial expression, i.e., a fixed finite linear combination of several skew-hermitian Weyl-algebra generators. 

This distinction is important operationally. If a control term $g=\sum_{p:\,c_p\ne0} c_p g_{\sigma_p}^{\gamma_p}$ is not a single generator, i.e., there are at least two non-zero coefficients $c_p,c_{p'}$ in the sum, then its individual generator components $g_{\sigma_p}^{\gamma_p}$ are not independent controls. We can then compare the algebras generated by $g$ alone and that generated by the set $\{g_{\sigma_p}^{\gamma_p}\}$, which we call $\g'$ and $\g$ respectively. The Lie algebra $\g$ clearly contains the dynamical Lie algebra $\g'$ generated by the original polynomial control $g$, and this is true for any $\g'$ generated by one or more polynomials of the form $g=\sum_{p:\,c_p\ne0} c_p g_{\sigma_p}^{\gamma_p}$.
Nevertheless, this enlargement yields a useful and immediately applicable sufficient criterion for the generated algebras. 

\begin{thmbox}[boxsep=0pt,left=1em,right=1em]{}
\begin{corollary}[Finiteness with polynomial control terms]\label{cor:polynomial:control}
    Let $\mathcal{F}$ be a non-empty set of free Hamiltonians, and let $\mathcal{C}:=\{g_n\}$ be a finite set of polynomial control terms $g_n=\sum_{p:\,c^{(n)}_p\ne0} c^{(n)}_p g_{\sigma_{p,n}}^{\gamma_{p,n}}$. We define $\mathcal{G}:=\{g_{\sigma_{p,n}}^{\gamma_{p,n}}\}$ as the family of all generator components of every $g_n\in \mathcal{C}$ with non-zero coefficients $c^{(n)}_p$. Then, if the enlarged Lie algebra $\g:=\lie{\mathcal{F}\cup\mathcal{G}}$ is finite dimensional, the original Lie algebra $\g_0:=\lie{\mathcal{F}\cup\mathcal{C}}\subseteq\g$ generated by the polynomial control terms is necessarily finite dimensional as well.
\end{corollary}
\end{thmbox}

\noindent Here, one may apply Theorem~\ref{theorem:main:result:final} to the set $\mathcal{F}\cup\mathcal{G}$ to test whether $\g$ is finite dimensional.

\vspace{0.2cm}

The converse need not hold at this level of generality. Two polynomial control terms $g_1=\sum_{p:\,c^{(1)}_p\ne0} c^{(1)}_p g_{\sigma_{p,1}}^{\gamma_{p,1}}$ and $g_2=\sum_{p:\,c^{(2)}_p\ne0} c^{(2)}_p g_{\sigma_{p,2}}^{\gamma_{p,2}}$ may generate a finite-dimensional Lie algebra $\g_0:=\lie{\{g_1,g_2\}}$ because of cancellations due to special algebraic relations between the terms in their expansions, even though the Lie algebra $\g:=\lie{\{g_{\sigma_{p,k}}^{\gamma_{p,k}},k=1,2\}}$ generated by all of its individual generator components is infinite-dimensional. Thus, shifting the attention to the set of individual generators provides a sufficient condition for the finiteness of the original algebra $\g_0$ of interest. Nonetheless, the counterexamples in Appendix~\ref{app:sub:not:generator:resolved} show that even in the presence of a free Hamiltonian $X=\sum_{k=1}^n x_k i(a^\dag_k a_k)$ of the type considered here, this sufficient condition is not necessary. A converse criterion for the single-mode setting with a free term is given in Theorem~56 of~\cite{Heib:A1:2025}. A multimode converse requires additional hypotheses. A possible route to the extension of this result to the multimode case could be provided by an Igusa-type construction~\cite{Igusa1981,Heib:A1:2025}, in which polynomial elements are transformed into suitable forms for which an appropriately modified version of the proof of the main Theorem~\ref{theorem:main:result:final} may be applied.
The precise formulation of this sufficient condition, together with examples showing that it is not necessary (especially in the absence of a free Hamiltonian), is presented in Appendix~\ref{app:sub:not:generator:resolved}.

\section{Considerations}\label{sec:considerations}
The results presented here can be understood within the broader program of classifying finite-dimensional Lie algebras. This effort began with the classification of semisimple Lie algebras initiated by Killing and Cartan more than a century ago~\cite{Cartan:1894,Killing:erster:1888,Killing:zweiter:1888,Killing:dritter:1889,Killing:vierter:1890}, and was subsequently extended beyond the semisimple case through the work of Bianchi~\cite{Bianchi:1903}, Levi~\cite{Levi:1905}, Mal'tsev~\cite{Matltsev:1942}, as well as later modern classification approaches~\cite{Qi:2019,DelBarco:2025,Oeh:2023,DeGraaf:2007,Ancocha:2015,Choriyeva:2024}. In addition, finite-dimensional subalgebras of the single-mode Weyl algebra have also been studied in both algebraic and mathematical-physics context~\cite{TST:2006,Tanasa:2005,Heib:A1:2025}. A related classification in the universal enveloping algebra of $\mathfrak{sl}(2,\mathbb{C})$ and its connection to the single- and two-mode Weyl algebras are discussed in~\cite{heib2026finitedimensionalliesubalgebrasuniversal}. The present work does not aim at a classification of the algebra in full generality. Instead, it tackles the case of physically motivated and algorithmically tractable dynamical Lie algebras associated to bosonic Hamiltonians where a free Hamiltonian must be present.

The main restriction of Theorem~\ref{theorem:main:result:final}, and of related results such as the algorithm illustrated in Figure~\ref{fig:visual:mode:matching:algorithm}, is that the dynamical Lie algebra under consideration is assumed to be generated by a non-empty set of free Hamiltonians and a finite set of generators. Equivalently, the dynamical Lie algebra is generated by a skew-hermitian Hamiltonian that is assumed to be fully generator-resolved apart from its free-Hamiltonian sector. This assumption keeps the present discussion firmly within a physically relevant and operationally accessible class of Lie algebras, but it also prevents the results from constituting a classification of all finite-dimensional subalgebras of the skew-hermitian Weyl algebra $\hat{A}_n$. Such a classification, ideally supplemented by a classification of all faithful realizations, would be a more substantial goal from a purely formal perspective. In particular, the present work does not classify all dynamical Lie algebras generated by polynomials of generators rather than by generators alone, nor does it classify all simple, semisimple, reductive, solvable or even nilpotent subalgebras of $\hat{A}_n$, including examples of the type discussed in Subsection~\ref{sec:sub:structur:encomassing:result}.

Theorem~\ref{theorem:main:result:final} must be supplemented by the a-priori knowledge of the applicability of condition~\conditionref{cond:main:0}. A unique determination of the validity of this condition remains outstanding and has been left to future work. Treating this condition requires the identification of all possible Lie algebras of the form $\lie{\mathcal{G}_\mathcal{F}^\perp\cup\mathcal{T}(\mathcal{G}_\mathcal{F}^2)}$. The corresponding subspace of $\hat{A}_n$ is difficult to control because it consists of non-diagonal generators that nevertheless commute with all free Hamiltonians in $\mathcal{F}$, together with quadratic centralizer elements that are obtained through non-trivial commutator relations. In this work we provide only partial criteria for deciding whether a Lie algebra of the form $\lie{\mathcal{G}_\mathcal{F}^\perp\cup\mathcal{T}(\mathcal{G}_\mathcal{F}^2)}$ is finite dimensional or infinite-dimensional, which offers some structural insight but does not yet yield a general characterization. Nevertheless, motivated by the absence of counterexamples in the cases analyzed so far, we conjecture the following:

\begin{thmbox}[boxsep=0pt,left=1em,right=1em]{}
    \begin{conjecture}[Centralizer Conjecture]\label{conj:centralizer}
    The dynamical Lie algebra $\lie{\mathcal{G}_\mathcal{F}^\perp\cup\mathcal{T}(\mathcal{G}_\mathcal{F}^2)}$ is finite dimensional if and only if it is abelian.
    \end{conjecture}
\end{thmbox}

\noindent Several questions concerning the exact Lie closure and its optimal algorithmic construction also remain open or only partially addressed. Theorem~\ref{theorem:main:result:final} provides necessary-and-sufficient conditions for an induced dynamical Lie algebra to be finite dimensional, while Theorem~\ref{thm:mt:structural:encompassing:algebra} provides an encompassing algebra whenever finite-dimensionality holds. However, these results do not, in general, determine the exact Lie closure itself. Natural questions therefore arise: if the Lie algebra is finite dimensional, how many commutator steps are needed to generate its exact closure? Under which additional assumptions is the encompassing algebra $\mathfrak{g}_\mathrm{good}$ minimal? More broadly, is there a useful notion of canonical realization for finite-dimensional Lie subalgebras of $\hat{A}_n$? These questions appear to be treatable in a straightforward fashion at least in part by using the tools developed in the appendices. However they are beyond the scope and focus of the present manuscript. For a detailed realization of the current understanding of the encompassing algebra see Theorem~\ref{main:theorem} in Appendix~\ref{app:main:finiteness:theorem}.

A related open direction concerns the nullity of the finite-dimensional Lie algebras identified by the present framework. Recall that the nullity $\operatorname{Nul}(\g)$ of a finite-dimensional Lie algebra $\g$ is the minimal number of elements required to generate $\g$ as its Lie closure~\cite{Knebelman:1935,Alburquerque:1992}. In the single-mode case, this quantity was shown to be particularly ``rigid'': by combining the classification of finite-dimensional subalgebras of the complex Weyl algebra ${A}_1$~\cite{TST:2006,Tanasa:2005} with Theorem~1 from~\cite{Sato:1974} and the corresponding real skew-hermitian analysis in~\cite{Heib:A1:2025}, one concludes that all non-abelian finite-dimensional Lie subalgebras occurring in the skew-hermitian Weyl algebra $\hat{A}_1$ have nullity two. For the present multimode setting, an analogous analysis is still missing and is expected to be more subtle due to the possible presence of abelian components and commuting summands. Obtaining such a result would be relevant both structurally and operationally since it would quantify how many independent Hamiltonian terms are needed, in principle, to generate a given finite-dimensional dynamical Lie algebra. At the same time, the generators available in a concrete physical implementation will in general be constrained by the drift-control decomposition of any given experimental setup. This, in turn, can imply that additional terms and perhaps ancillary modes might be required in order to practically implement the desired dynamics. Thus, the nullity of an encompassing Lie algebra need not coincide with the minimal number of experimentally available control and drift Hamiltonian terms required to realize it.

Further interesting questions concern near-resonance regimes, in which the mode frequencies are tuned close to exact resonance conditions. In such scenarios, the exact dynamical Lie algebra may be infinite-dimensional, while a resonant approximation of the available free-Hamiltonian frequencies may induce a finite-dimensional Lie algebra and hence admit a Wei-Norman-type factorization. This raises two complementary problems. First, one may ask how accurately the infinite-dimensional dynamics generated by a weakly detuned Hamiltonian can be approximated by the dynamics of its resonant, finite-dimensional counterpart. Second, if the free-Hamiltonian frequencies are experimentally controllable, one may ask whether they can be engineered to have specific functional dependencies on time that preserve the finite-dimensionality of the algebra, even though arbitrary frequency control may generate an infinite-dimensional Lie closure. These questions connect the exact algebraic classification developed here to resonance theory, averaging and perturbative normal-form methods~\cite{Arnold:1989,Sanders:2007,Murdock:2003,Bambusi:2004}, as well as to rotating-wave approximations familiar from quantum optics and light-matter interaction~\cite{Burgarth:2024,Heib:2025:RWA,Richter:2026}.

\begin{tcolorbox}[breakable, colback=orange!3!white,colframe=ForestGreen!85!black,title=Example: Restoring finite-dimensionality via control-function engineering]
\begin{example}
    Consider the skew-hermitian Hamiltonian $iH(t)=\omega_1(t)\,ia_1^\dag a_1+\omega_2(t)\,ia_2^\dag a_2+g(a_1^2 a_2^\dag-(a_1^\dag)^2a_2)$, which can model degenerate parametric-down-conversion~\cite{Gerry:Knight:2004}. If the two free-Hamiltonian contributions are treated as independently tunable generators, the induced dynamical Lie algebra $\g=\lie{\{ia_1^\dag a_1,ia_2^\dag a_2,a_1^2 a_2^\dag-(a_1^\dag)^2a_2\}}$ is, according to Theorem~\ref{theorem:main:result:final}, infinite-dimensional. However, if the frequencies $\omega_1(t)$ and $\omega_2(t)$ satisfy the resonance condition $\omega_2(t)=2\omega_1(t)$, then Theorem~\ref{theorem:main:result:final} guarantees that the corresponding induced dynamical Lie algebra $\g'=\lie{\{ia_1^\dag a_1+2\,i a_2^\dag a_2,a_1^2 a_2^\dag-(a_1^\dag)^2a_2\}}$ is finite dimensional. Thus, by imposing a resonant constraint on the free-Hamiltonian controls one can transform an otherwise infinite-dimensional Lie closure into a finite-dimensional one. This, in turn, renders the resulting dynamics amenable to a Wei-Norman-type factorization, at least in principle.
\end{example}
\end{tcolorbox}

Another possible extension of this work is to enlarge the algebraic setting beyond the finite-polynomial skew-hermitian Weyl algebra by considering suitable completions that admit formal power series or operator-valued functions of bosonic creation and annihilation operators. This would make it possible to treat expressions such as trigonometric functions or square-root functions of operators that occur naturally, for instance, in superconducting circuits with Josephson-junction nonlinearities~\cite{Wendin:2007,Kockum:2019} and in bosonic realizations of spin systems through the Holstein-Primakoff transformation~\cite{Holstein:1940,Klein:1991}. A different, but related, direction is to modify the Lie bracket itself and study deformed Lie-algebraic structures. Such deformations are relevant when idealized commutation relations are replaced by continuous modifications, which is important for modeling realistic physical systems beyond idealized algebraic limits~\cite{Karassiov:1991,Karassiov:1992,Karassiov:1998}. 

We must also comment on a central motivating aspect of the present work, namely the restriction from the full complex Weyl algebra to its skew-hermitian real form. The main motivation for this restriction is dynamical: the solution of the Schrödinger equation~\eqref{eqn:schroedinger:equation} is unitary and is generated by exponentiating skew-hermitian terms. However, this is not the only possible algebraic viewpoint. In quantum optics and Gaussian dynamics, unitary operators are often disentangled into products of exponentials whose individual exponents are not themselves skew-hermitian, even though the full product is unitary~\cite{Truax:1985,Lo:1995,Raffa:2022}. For instance, displacement and squeezing operators admit factorizations involving separate creation, annihilation, and number-operator terms. We refrain from this approach here, because it shifts the classification problem away from finite-dimensional real Lie subalgebras of the skew-hermitian Weyl algebra towards a more representation-dependent problem: in such cases, it would be necessary to understand which non-skew-hermitian factorizations are admissible, which coefficient functions occur, and under what analytic conditions the resulting product still represents the desired unitary dynamics.
Nonetheless, it might be interesting to study the corresponding complex problem. Moving from the real skew-hermitian Weyl algebra $\hat{A}_n$ to the complex Weyl algebra $A_n$ may alleviate some of the technical difficulties that arise from working with real structures, since one can then exploit algebraic closedness and the full machinery of complex Lie theory~\cite{Humphreys:1972,Serre:1992,Knapp:1996,Hall:Lie:groups:16}. For example, Igusa-type criteria and weight-space arguments become more directly applicable, as illustrated in previous work~\cite{TST:2006,Heib:A1:2025,Igusa1981}. Such a complex classification would not by itself have the same immediate dynamical interpretation as the skew-hermitian setting considered here, but it could provide an important intermediate step towards understanding the structure of finite-dimensional bosonic dynamical Lie algebras.

\section{Conclusion}\label{sec:conclusion}
In this work, we considered the problem of deciding when a Hamiltonian of continuous-variable systems induces a finite-dimensional dynamical Lie algebra, which in turn implies that the corresponding dynamics admit, at the algebraic level, a finite Wei-Norman-type factorization. Our only constraints are that at least one free Hamiltonian is present and that the independent control terms that drive interactions are generators of the skew-hermitian Weyl algebra, while we allow for any number of oscillator frequencies to be controllable in time.  The latter property translates into the fact that the generating set of the dynamical Lie algebra might effectively contain more than one constant free Hamiltonian.

The main result of this work is twofold. On the one hand, it provides necessary-and-sufficient conditions for deciding whether any dynamical Lie algebra of interest is finite dimensional or infinite-dimensional. This generalizes the original result on generator-resolved multimode bosonic Hamiltonian induced dynamical Lie algebras~\cite{Bruschi:Xuereb:2024} by allowing arbitrary control of the oscillator frequencies, as well as including quadrature operators. Crucially, this result also reformulates the relevant conditions necessary to verify the dimensionality of the algebra in terms of conditions that apply to the defining parameters of the generators alone, thereby removing the requirement of computing explicit commutators of all elements in the generating set together with projections onto specific sub-vector spaces. On the other, our main result shows that, when any Hamiltonian dynamical Lie algebra is finite dimensional, it is contained within an encompassing algebra that decomposes into two mutually commuting components: the first is constructed from the Jacobi algebra $\mathfrak{sp}(2m_1,\R)\ltimes \mathfrak{h}_{m_1}$, which is extended by a two-step nilpotent Lie algebra $\ttn_{m_1}(\mathcal{M}^=)$, together with a compact special unitary Lie algebra $\mathfrak{su}(m_2)$ and an abelian algebra $\R^{m_3}$. The second consists of residual elements that commute with the free Hamiltonian at all times (or, equivalently, with all of the constant free Hamiltonians that appear in the generating set). The algebra of elements in the latter component is only partially understood, and its complete characterization remains a challenge.

We also translated the criteria found in the main theorem into a ready-to-use algorithm that can be applied either directly, for small generating sets, or computationally, for larger systems. Given the input set of generators according to the provisions of the main theorem, the algorithm has three possible outcomes: (i) It certifies that the induced dynamical Lie algebra is infinite-dimensional; (ii) It verifies that the induced algebra is finite dimensional in cases where the dimensionality of the component that commutes with the free Hamiltonian is known, for example when the corresponding Lie algebra is trivial or only contains a single generator; (iii) It guarantees that the algebra splits into a finite-dimensional component and a commuting residual component whose finite-dimensionality is not decided by the available criteria. A pseudocode implementation has been presented in Appendix~\ref{app:subsection:app:pseudocode}.

We finally discussed the implications of our result considering its application to systems of physical significance. These include: the fully frequency-resolved case studied in earlier work~\cite{Bruschi:Xuereb:2024}, where all oscillator frequencies are fully controllable; the maximal-support regime, in which finite-dimensionality forces the dynamical Lie algebra into the Jacobi sector; the standard case of constant oscillator frequencies, where the corresponding relevant criteria reveal explicit resonance and arithmetic relations between the vector that collects all frequencies and the multi-indices of the generators; the case of Hamiltonians with polynomial control terms.

Our work provides an extended algebraic decision framework for bosonic quantum dynamics driven by Hamiltonians that contain noninteracting free parts. It also opens several directions to future work: from the computation of exact Lie closures, and the characterization of the residual components generated by non-diagonal elements commuting with the free-Hamiltonian terms, to the investigation of approximate or near-resonant interaction terms that determine the transition between finite-dimensional and infinite-dimensional algebraic structures. Most importantly, the underlying framework developed here spearheads a new way to study the dynamics of interacting continuous-variable systems in full generality.

\subsection*{Methodology}

This work is a theoretical exploration of the mathematical structure of bosonic dynamical Lie algebras and neither presents experimental results nor proposes experiments. Our results are obtained using algebraic methods, with the primary tools originating in the theory of Lie algebras. The investigation of the problem, the development of the underlying mathematical concepts and ideas, the formulation of all initial results, and the derivation of all initial proofs were carried out by hand and without the assistance of artificial intelligence (AI).

During the subsequent preparation and review of this manuscript, we used the assistance of large language models. In particular, we used \textsc{OpenAI}'s \textsc{Codex} to identify potential errors and inconsistencies in the mathematical statements and their proofs, as well as to suggest possible corrections to the identified errors, simplifications, and additional proofs. Moreover, we used these AI tools to improve the presentation of the manuscript and to assist in the preparation of the figures. The authors critically assessed the suggestions made by these tools and verified the validity of the revised mathematical arguments affected by the proposed changes. DEB expressed reservations about the use of AI also in the preparation of the manuscript.
The authors take full responsibility for the content of this work.

\subsection*{Note}
Toward the completion of the project, the use of AI tools to proofread the manuscript was complemented by the use of the proof assistant Lean~4~\cite{deMoura:Ullrich:2021} and led to candidates for sharpened results and proofs, as well as a candidate proof of the Centralizer Conjecture (see Conjecture~\ref{conj:centralizer}). Given that these candidate results need to be understood, verified, and streamlined for human readability and use, we leave them to a future extension of the current work.

\subsection*{Acknowledgments}
The authors thank Lidia Westphal and Adelina Bärligea for helpful comments and discussions about this project.

\subsection*{Funding}
RZ acknowledges funding under Horizon Europe programme HORIZON-CL4-2022-QUANTUM-02-SGA via the project 101113690 (PASQuanS2.1). TH acknowledges support from the joint project No. 13N15685 ``German Quantum Computer based on Superconducting Qubits (GeQCoS)'' sponsored by the German Federal Ministry of Education and Research (BMBF) under the framework programme “Quantum technologies -- from basic research to the market”. DEB and TH gratefully acknowledge financial support from the ``Transformationsprogramm Forschung und Wissenstransfer Saar'' through the Center for Quantum Technologies (QuTe).

\subsection*{Data availability}
No data is associated with this manuscript.

\subsection*{Code availability}
A Python-based implementation of the visual mode-matching algorithm can be found in~\cite{Heib:2026:DFA:Alg}.

\section*{Declarations}

\subsection*{Conflict of interest}
The authors have no conflicts of interest.

\subsection*{Author contributions}
DEB conceived the idea. DEB provided the proofs to the results leading up to the core result. DEB also formulated the initial version of the core result and proved one direction of the equivalence. TH corrected the statement of the core result and proved the converse implication. TH verified and corrected all claims, and proved all additional results, in particular including those necessary for the main result. TH developed all of the algorithms, and produced the figures. RZ co-supervised the project and provided insight into the results. All authors contributed to writing the manuscript, verifying the results, and simplifying the statements and proofs.

\clearpage

\begin{appendices}

\section*{Appendices}

\startcontents[appendix]

\subsection*{Table of contents}
\printcontents[appendix]{}{1}{\setcounter{tocdepth}{2}}

\clearpage

\subsection*{Preface and roadmap}
We begin with a brief roadmap of the appendices. Its purpose is to help the reader navigate the lengthy technical material and identify the sections most relevant to any question raised. The appendices are, in general, organised in such a way that the foundational definitions are introduced first, followed by auxiliary algebraic tools, the structural finiteness results, their consequences, and finally the operational algorithm derived from the main theorem.
The concrete structure is given as follows.

\begin{argitems}
    \item In Appendix~\ref{app:bacground:formalism}, we recall the basic definitions needed to formulate bosonic dynamics in a Lie-algebraic framework. We begin with the foundational notions of a Lie algebra and the Lie closure generated by a set of elements. We then introduce the Weyl algebra and, in particular, its real skew-hermitian Lie subalgebra $\hat{A}_n$, which is the main algebraic object studied in this work. Appendix~\ref{app:bacground:formalism} also fixes the notation used throughout the manuscript, including multi-indices, multisets, the distinguished basis elements $g_\sigma^\gamma$, denoted as generators, and the decomposition $\hat{A}_n=\hat{A}_n^0\oplus\hat{A}_n^1\oplus\hat{A}_n^2\oplus\hat{A}_n^\mathrm{om}\oplus\hat{A}_n^=\oplus\hat{A}_n^\perp$ into physically and algebraically meaningful subspaces.
    \item Appendix~\ref{app:basic:defs:and:maps} introduces the auxiliary technical tools required to formulate the main theorem. A central role is played by the basic map $\chi_{\vec{X}}$, which translates commutation with a free Hamiltonian $X$ into a condition on the multi-degree of a generator. More explicitly, the condition $\x{\Vec{X}}{\gamma}=0$ characterizes precisely when a generator $g_\sigma^\gamma$ commutes with $X$. Appendix~\ref{app:basic:defs:and:maps} also introduces the index-support sets used to express the hypothesis of the main theorem in a compact and convenient form, together with several finiteness conditions derived throughout the later appendices. The remainder of Appendix~\ref{app:basic:defs:and:maps} studies the properties of these essential maps and introduces additional technical tools. These additional tools are, however, not all necessary for understanding the statement of the main theorem, Theorem~\ref{main:theorem}, or the main algorithm, Algorithm~\ref{alg:main:alg}, but they are used in the proofs.
    \item The subsequent Appendices~\ref{app:foundational:structural:tools} and~\ref{app:infinity:conditions} develop the structural analysis needed for the proof of the main theorem. They provide the core ingredients from which the final finiteness criterion is assembled. However, most of the material in these appendices is not required for understanding the statement of the main theorem or the operational algorithm. An exception is Appendix~\ref{app:sub:realizations:of:algebras}, which introduces the finite-dimensional Lie algebras that appear in the structural part of the main result, such as the Heisenberg algebra $\mathfrak{h}_m$, the symplectic Lie algebra $\mathfrak{sp}(2m,\R)$, the special unitary Lie algebra $\mathfrak{su}(m)$, and the two-step nilpotent Lie algebras $\tn_m(\mathcal{M}^=)$ and $\ttn_m(\mathcal{M}^=)$, together with their faithful realizations inside the skew-hermitian Weyl algebra $\hat{A}_n$.
    \item Appendix~\ref{app:foundational:structural:tools} focuses primarily on commutation relations. It analyzes commutators between generators, commutators of arbitrary elements with diagonal degree-two elements from $\hat{A}_n^0$, commutators involving complementary elements, and generic Commutator Chains. A key purpose of this appendix is to express these commutation properties in the index-set notation introduced in Appendix~\ref{app:basic:defs:and:maps}.
    \item Appendix~\ref{app:infinity:conditions}, on the other hand, provides the core finiteness criteria for several important classes of sets of generators. More precisely, it determines when these sets generate finite- or infinite-dimensional Lie algebras and reformulates these resulting criteria in terms of the index-support notation developed in Appendix~\ref{app:basic:defs:and:maps}.
    \item Appendix~\ref{app:main:finiteness:theorem} contains the main theorem and its proof. It starts with additional preliminary definitions required for the final formulation. It then proves the core result, Theorem~\ref{core:result:initial:version}, and translates this result into the index-set notation used throughout the manuscript. Two supplementary results subsequently extend the applicability of the core theorem. These results culminate in the main theorem, followed by a brief discussion of its structural consequences.
    \item Appendix~\ref{app:implications} discusses consequences and specializations of the main theorem. These include the setting considered in the preceding work~\cite{Bruschi:Xuereb:2024}, as well as other physically relevant cases in which the general finiteness criterion simplifies or admits a more explicit interpretation.
    \item Appendix~\ref{app:algorithm} translates the main theorem into the main operational algorithm and proves the validity of this algorithm. It also discusses several strategies for optimizing the algorithm and presents two instructive examples. A pseudocode implementation is provided in Appendix~\ref{app:subsection:app:pseudocode}.
    \item Finally, Appendix~\ref{app:commutation:table} collects explicit commutation tables and generator identifications for the symplectic example and the two nilpotent examples.
\end{argitems}

\clearpage

\section{Background formalism}\label{app:bacground:formalism}

This appendix collects the algebraic and notational tools used throughout the manuscript. The foundational framework for the present work has been developed in a recent seminal study~\cite{Bruschi:Xuereb:2024}, and it was further refined in a subsequent single-mode analysis~\cite{Heib:A1:2025}. For completeness, we recall here the notions required to make the present manuscript self-contained. We refer the reader to the literature for additional background, detailed motivation, and related results~\cite{Bruschi:Xuereb:2024,Heib:A1:2025}.

\subsection{Lie-algebraic foundations}
We begin by recalling the basic Lie-algebraic notions on which the subsequent constructions rely. Since the central objects of this work are Lie algebras that are generated by a family of bosonic Hamiltonian terms (i.e., Hamiltonians of Continuous Variables (CV) systems), it is useful to fix the relevant terminology before turning to the Weyl algebra and its skew-hermitian subalgebra.
\begin{definition}[Lie bracket and Lie algebra]
    Let $\g$ be a vector space. A bilinear map $[\,\cdot\,,\,\cdot\,]:\g\times\g\to\g$  is called a \emph{Lie bracket} if it is skew-symmetric and satisfies the \emph{Jacobi identity}
    \begin{align}
        [x,[y,z]] + [y,[z,x]] + [z,[x,y]] = 0,\qquad\text{for all }x,y,z\in \g.
    \end{align}
    The pair $(\g,[\,\cdot\,,\,\cdot\,])$ is then called a \emph{Lie algebra}~\cite{Knapp:1996}.
\end{definition}
In the present work, we mainly consider real Lie algebras whose bracket is realized as the commutator of bosonic operators. Thus, for operators $x$ and $y$, the Lie bracket is given by $[x,y]=xy-yx$, whenever the products are well-defined.
Since the Lie algebras studied in this manuscript arise from finite sets of Hamiltonian generators, we next recall the notion of the Lie closure. This construction assigns, to a given subset $\mathcal{G}$, the smallest Lie subalgebra containing all elements of $\mathcal{G}$ and therefore formalizes the algebra generated by repeated commutation.

\begin{definition}[Lie closure]\label{def:lie:closure}
    Let $\mathfrak{g}$ be a Lie algebra, and let $\mathcal{G}\subseteq\mathfrak{g}$ be an arbitrary subset. The \emph{Lie closure} of $\mathcal{G}$, denoted $\lie{\mathcal{G}}$, is the smallest Lie subalgebra of $\mathfrak{g}$ containing $\mathcal{G}$. Equivalently $\lie{\mathcal{G}}$ is the linear span of $\mathcal{G}$ together with all iterated commutators formed from elements of $\mathcal{G}$~\cite{Zelmanov:2017}. Concretely,
    \begin{align*}
        \lie{\mathcal{G}}:=\vspan*{\mathcal{G}\cup[\mathcal{G},\mathcal{G}]\cup[\mathcal{G},[\mathcal{G},\mathcal{G}]]\cup[\mathcal{G},[\mathcal{G},[\mathcal{G},\mathcal{G}]]]\cup[[\mathcal{G},\mathcal{G}],[\mathcal{G},\mathcal{G}]]\cup\ldots}.
    \end{align*}
\end{definition}
Here and throughout, if $\mathfrak{v}_1,\mathfrak{v}_2$ are vector subspaces of a Lie algebra $\mathfrak{g}$, we use the standard convention $[\mathfrak{v}_1,\mathfrak{v}_2]:=\vspan{[x,y]\,:\,x\in\mathfrak{v}_1,\,y\in \mathfrak{v}_2}$~\cite{Knapp:1996}. Moreover, we write $\operatorname{span}\{\ldots\}$ whenever the field over which the span is taken is clear and indicate the field explicitly otherwise, for example, by writing $\operatorname{span}_\mathbb{F}\{\ldots\}$; in most cases, the span is taken over $\R$. With this convention, for every subset $\mathcal{G}\subseteq\mathfrak{g}$, one has $\vspan{[\mathcal{G},\mathcal{G}]}=[\vspan{\mathcal{G}},\vspan{\mathcal{G}}]$. This identity follows immediately from the bilinearity of the Lie bracket.

The Lie closure of a set $\mathcal{G}$ is in some physical contexts also referred to as the \emph{dynamical Lie algebra}. Nonetheless, this usage occurs predominantly in the context of finite-dimensional quantum control~\cite{Allcock:2026,Wang:2016,Albertini:2020,DAlessandro:2020}. In the present work, we employ the same terminology for the Lie algebra induced by bosonic operators. In turn, this extends the terminology from finite-dimensional matrix Lie algebras to subalgebras of an infinite-dimensional one.

Throughout this work, we employ the graphical formalism recently developed in the literature~\cite{Heib:Graphs:2026}, which associates a labeled directed graph with a finite-dimensional Lie algebra. In the present manuscript, this formalism will be used to visualize key Lie algebras, selected commutation relations, and Commutator Chains arising from generators under consideration. The reason for employing this method is that the associated graph often reveals structural features of the Lie algebra, or specific Commutator Chain constructions in a transparent way.

\begin{definition}[Associated graph]\label{def:assocaited:graph}
    Let $\g$ be a finite-dimensional Lie algebra, and let $\mathcal{B}=\{e_j\}_{j\in\mathcal{J}}$ be a finite, possibly redundant, family of non-zero, pairwise non-proportional elements spanning $\g$ such that, for all $j,k\in\mathcal{J}$, every non-vanishing bracket of two elements $e_j,e_k\in \mathcal{B}$ is proportional to an element in $\mathcal{B}$, i.e., $[e_j,e_k]=\alpha_{jk} e_{\ell}$ for some $\ell$, where $\boldsymbol{\alpha}$ is a skew-symmetric matrix with $\alpha_{jk}\neq 0$. Moreover, let $G(V,E)$ be a labeled directed graph with vertex set $V$ and edge set $E$. We say $\g$ is \emph{associated with} $G(V,E)$, relative to $\mathcal{B}$, if $V=\mathcal{B}$, and $E=\{(v_\mathrm{S},v_\mathrm{L}, v_\mathrm{E})\in V\times V\times V\,:\,[v_\mathrm{S},v_\mathrm{L}]=\kappa v_{\mathrm{E}},\,\kappa\neq0\}$. For a full introduction see the defining work on this topic~\cite{Heib:Graphs:2026}.
\end{definition}

In practice, representing a Lie algebra by such a graph requires choosing a suitable basis $\mathcal{B}$. This choice is important: most bases of a Lie algebra do not satisfy the closure property required in Definition~\ref{def:assocaited:graph}. We therefore use this graphical representation only with respect to carefully chosen, admissible bases $\mathcal{B}$, for which every relevant non-vanishing bracket of two basis elements is proportional to another basis element.
Once such a basis has been fixed, its elements are drawn as vertices. A non-zero commutator relation $[x,y]=\kappa z$ with $\kappa\neq 0$, of basis elements, is represented by a directed edge starting at the vertex labeled by $x$ and targeting the vertex labeled by $z$; the edge itself is labeled by $y$. Since the only criterion for the coefficient $\kappa$ is that it is non-zero, an edge starting at $x$, targeting $z$, and labeled by $y$, can also be interpreted as meaning that the natural adjoint action of $y$ on $x$ yields $z$ up to a non-zero prefactor $\kappa'$. Indeed, by the antisymmetry of the Lie bracket, one has $\operatorname{ad}_y(x)=[y,x]=-[x,y]=-\kappa z$ with $-\kappa=\kappa'\neq 0$.
Thus, the graph records how commutation with a chosen element moves one generator to another, up to a non-zero scalar factor.

We will use this graphical language throughout this manuscript. In many figures, however, we do not intend to display the complete associated graph of the full Lie algebra, as they might be infinite-dimensional. Instead, we often draw only those vertices and edges relevant for the sequence of commutators or particular construction under consideration. Moreover, when an edge label is clear from the antisymmetry of the commutator bracket, we omit it to avoid visual clutter. However, when omitting edge labels by antisymmetry, we also always draw the antisymmetric counterparts of the corresponding edges. For instance, suppose that a vertex $z$ is targeted by exactly two edges, one starting at $x$ and the other at $y$, and that their labels are omitted. Then, since no other edge has $z$ as its endpoint, these edges must correspond to the brackets $[x,y]=\kappa z$ and $[y,x]=-\kappa z$, because of the skew-symmetry of the commutator bracket. Hence, the edge starting at $x$ is necessarily labeled by $y$, while the edge starting at $y$ is necessarily labeled by $x$. In such cases, the edge labels can be omitted without ambiguity.

The advantage of this approach is that the associated graph encodes the algebraic structure in a form that is easily visually accessible. It can make sequences of nested commutators (Commutator Chains) transparent, reveal how different generators propagate through the algebra under repeated commutation, and help identify structural features such as ideals, central elements, solvability, nilpotency. Moreover, it provides sufficient criteria related to simplicity, semisimplicity, and reductiveness. In this sense, the graphs used below should be understood not merely as illustrations, but as compact structural summaries of the relevant commutation relations~\cite{Heib:Graphs:2026}.

\subsection{The Weyl algebra\label{subsection:weyl}}
We now introduce the algebraic setting in which all bosonic Hamiltonian terms considered in this work are represented. Throughout the manuscript, we focus on quantum-mechanical bosonic systems consisting of $n$ distinct
orthogonal modes. These systems are described by creation operators $a_j^\dagger$ and annihilation operators $a_j$, for $j\in\{1,\ldots,n\}$, satisfying the \emph{canonical commutation relations}
\begin{align}\label{eq:canonical-commutator}
    [a_j,a_k^\dag]=\delta_{jk}1,
\end{align}
while $[a_j,a_k]=0=[a_j^\dag ,a_k^\dag]$.

Together with the associative identity element $1$, which we will, for convenience, omit to write explicitly in the following, these operators comprise a complex Lie algebra isomorphic to the complex Heisenberg algebra $\mathfrak{h}_n$. Namely, we have that $\vspan{a_j,a_j^\dag,1\,:\,j\in\{1,\ldots,n\}}\cong\mathfrak{h}_n$.
In the present work, we then have the following:
\begin{definition}[Weyl algebra] 
    The $n$-th Weyl algebra $A_n$ is the complex infinite-dimensional unital associative algebra generated by the bosonic creation and annihilation operators $a_j^\dag$ and $a_j$ that satisfy the canonical commutation relations
    \begin{align*}
        [a_j,a_k^\dag]&=\delta_{jk}\;&\;[a_j,a_k]&=[a_j^\dag,a_k^\dag]=0
    \end{align*}
    for all $j,k\in\{1,\ldots,n\}$, where $1$ denotes the identity element~\cite{Dixmier:1968,Dixmier:1977,Bjoerk:1979,Woit:2017,Coutinho:1995,Goodearl:Warfield:2004}.

    More explicitly, let $\mathfrak{h}_n:=\vspan{q_1,\ldots,q_n,p_1,\ldots,p_n,z}$ be the complex Heisenberg algebra defined by $[q_j,p_k]=\delta_{jk}z$, where $z$ is central and all other brackets between basis elements vanish. Then, the $n$-th Weyl algebra is the quotient $A_n:=U(\mathfrak{h}_n)/\langle z-1\rangle$, where $U(\mathfrak{h}_n)$ denotes the universal enveloping algebra of $\mathfrak{h}_n$ and $\langle z-1\rangle$ denotes the two-sided ideal generated by $z-1$~\cite{Gaddis:2025}. This quotient identifies the central Lie-algebra generator $z$ with the identity element $1$ of the associative algebra. Denoting the images of $q_j$ and $p_j$ in this quotient by $a_j$ and $a_j^\dag$, respectively, yields precisely the canonical commutation relations above.

\end{definition}

\begin{figure}[t]
    \centering
    \includegraphics{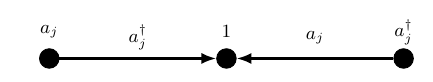}%
    \caption{Visualization of the canonical commutation relations of the bosonic creation and annihilation operators $a_j^\dag$ and $a_j$ using the method of associated graphs illustrated in Definition~\ref{def:assocaited:graph}.}
    \label{fig:ccr}
\end{figure}

Thus, polynomial bosonic Hamiltonian terms are naturally regarded as elements of $A_n$. The remainder of this subsection introduces core ingredients used to describe any operator of the Weyl algebra.
Figure~\ref{fig:ccr} depicts the canonical commutation relations in the associated-graph representation.

\subsubsection{Multi-indices}

Let $\Np{n}$ be the set of all non-negative integer vectors of length $n$. We write a \emph{multi-index} as $\gamma=(\alpha,\beta)\in\Np{2n}$, where $\alpha,\beta\in \Np{n}$. The components of $\alpha$ and $\beta$ are denoted by $\alpha_k$ and $\beta_k$, respectively. When $\gamma$ is viewed as a vector in $\Np{2n}$, its components are denoted by $\gamma_k$.

We equip $\Np{2n}$ with a lexicographic order~\cite{Rossi:2006}. Concretely, for $\gamma,\eta\in\Np{2n}$, we write $\gamma<\eta$ if there exists an index $p\in\{1,\ldots,2n\}$ such that $\gamma_p<\eta_p$ and $\gamma_q=\eta_q$ for all $q<p$. We write $\gamma\leq\eta$ if $\gamma<\eta$ or $\gamma=\eta$. The relations \enquote{$>$} and \enquote{$\geq$} are defined analogously. For multi-indices $\gamma=(\alpha,\beta)$ satisfying $\alpha=\beta$, we write $\tilde{\gamma}=(\tilde{\alpha},\tilde{\alpha})$, and denote the set of all such multi-indices by $\N_=^{2n}$. We also use the adjective \emph{diagonal} in reference to elements of $\N_=^{2n}$.

Finally, for each $k\in\{1,\ldots,n\}$, we denote by $\iota_k\in\Np{n}$ the standard basis vector whose only non-zero entry is a 1 in position $k$. Equivalently, these elements are defined by the coefficient condition $(\iota_k)_p=\delta_{kp}$. We also define the basis vector of the diagonal multi-indices $\tau_p:=(\iota_p,\iota_p)\in\N_=^{2n}$.

\subsubsection{Monomials and normal ordering}\label{app:monomials:normal-ordering}

Products of creation and annihilation operators form strings of arbitrary finite length. A typical string is a finite product of the form
\begin{align*}
    \prod_{\ell=1}^N\left(\prod_{j_{2\ell-1}\in\mathcal{J}_{2\ell-1}}a_{j_{2\ell-1}}\prod_{j_{2\ell}\in\mathcal{J}_{2\ell}}a_{j_{2\ell}}^\dag\right),\qquad\text{e.g.,}\qquad a_1^\dag a_3 a_4 a_3 a_3 a_2^\dag a_5^\dag a_3 a_6^\dag a_6^\dag a_2 a_1 a_1\ldots
\end{align*}
The Weyl algebra $A_n$ consists of finite complex linear combinations of such strings. By virtue of the Poincaré-Birkhoff-Witt theorem~\cite{Bourbaki:Lie:algebra:1971,Hall:Lie:groups:16}, the \emph{normal-ordered monomials}~\cite{Blasiak:2007}, also called canonically ordered monomials~\cite{Coutinho:1995}, form a vector-space basis of $A_n$. These monomials are strings in which all creation operators appear left of all annihilation operators, with both families ordered by their mode indices. We denote by $a^\gamma=a^{(\alpha,\beta)}$ a normal-ordered monomial, which explicitly reads
\begin{align*}
    a^\gamma\equiv(a_1^{\dagger})^{\alpha_1} \cdots (a_n^{\dagger})^{\alpha_n} (a_1)^{\beta_1} \cdots (a_n)^{\beta_n}.
\end{align*}
Since operators associated with distinct modes commute, this may equivalently be written as $a^\gamma=(a_1^\dag)^{\alpha_1}a_1^{\beta_1}\ldots(a_n^\dag)^{\alpha_n} a_n^{\beta_n}$. We use the convention $a^0\equiv 1$. For later convenience, we recall:

\begin{lemma}[Product rule for commutators]\label{lem:commutator-product-rule}
    Let $A,B,C,D\in A_n$. Then $[A,BC]=[A,B]C+B[A,C]$, $[AB,C]=A[B,C]+[A,C]B$, and
    $[AB,CD]=A[B,C]D+AC[B,D]+[A,C]DB+C[A,D]B$.
\end{lemma}

\begin{proof}
    The first equality follows directly from the definition of the commutator bracket. Indeed, one has
    \begin{align*}
        [A,BC]=ABC-BCA=ABC-BAC+BAC-BCA=(AB-BA)C+B(AC-CA)=[A,B]C+B[A,C],
    \end{align*}
    for arbitrary $A,B,C\in A_n$. The second identity follows from the antisymmetry of the commutator. Applying the first two identities successively yields the third identity.
\end{proof}

The \emph{multi-degree} of a normal-ordered monomial $a^\gamma$ is identified with its corresponding multi-index $\gamma$, that is, $\mdeg(a^\gamma):=\gamma=(\alpha,\beta)\in\Np{2n}$. Evidently, the components $\alpha_j$ and $\beta_j$ record the multiplicities with which the creation operator $a_j^\dag$ and annihilation operator $a_j$, respectively, occur in $a^\gamma$. The \emph{degree} of a normal-ordered monomial $a^\gamma$ is defined by the ``magnitude'' of its multi-degree, namely
\begin{align*}
    \deg(a^\gamma):=|\mdeg(a^\gamma)|=|\gamma|:=\sum_{j=1}^{2n}|\gamma_j|=\sum_{j=1}^n(|\alpha_j|+|\beta_j|).
\end{align*}
Since all components of $\gamma$ are non-negative integers,  we also can write $\deg(a^\gamma)=\sum_{j=1}^n(\alpha_j+\beta_j)$.

Every non-zero polynomial $p\in A_n$ has a unique expansion in normal-ordered form, $p=\sum_{\gamma\in \Gamma} c_\gamma a^\gamma$, where $\Gamma\subseteq\Np{2n}$ is a finite subset and  $c_\gamma\in \C^*$ for all $\gamma\in \Gamma$. We define the degree of $p$ by $\deg(p):=\max_{\gamma\in \Gamma}\{|\gamma|\}$. Equivalently, $\deg(p)$ is the largest degree among the normal-ordered monomials appearing in $p$ with non-zero coefficient~\cite{Coutinho:1995}. Finally, we set $\deg(0):=-\infty$ in agreement with the standard convention for polynomial degrees~\cite{Fischer:2005}. We emphasize that, unlike ordinary commutative polynomials, the elements of $A_n$ are generally non-commutative. In this context, it is also important to recall the following basic properties of the degree of elements of the Weyl algebra:

\begin{lemma}[Degree properties of the Weyl algebra {\cite[Proposition~13(a2)--(a4)]{Bruschi:Xuereb:2024}}]\label{lemma:weyl-degree}
    Let $x,y\in A_n$. Then
    \begin{argconditions}
        \item\label{cond:weyl-degree:sum} $\deg(x+y)\leq\max\{\deg(x),\deg(y)\}$,
        \item\label{cond:weyl-degree:product} $\deg(xy)=\deg(x)+\deg(y)$,
        \item\label{cond:weyl-degree:commutator} $\deg([x,y])\leq\deg(x)+\deg(y)-2$.
    \end{argconditions}
\end{lemma}

It is also helpful to recall the following commutation property of diagonal monomials in $A_n$:

\begin{lemma}[Commutation of diagonal monomials {\cite[Lemma~16(c)]{Bruschi:Xuereb:2024}}]\label{lemma:diagonal:monomials:commute}
    Let $\mathcal{D}_n:=\{a^{\tilde{\gamma}}\,:\,\tilde{\gamma}\in\N_=^{2n}\}\subseteq A_n$ denote the set of diagonal normal ordered monomials. Then the elements of $\mathcal{D}_n$ commute pairwise, i.e.,
    \begin{align*}
        [a^{(\alpha,\alpha)},a^{(\beta,\beta)}]=0 \qquad\text{for all }\alpha,\beta\in\Np{n}.
    \end{align*}
    In particular, $\operatorname{span}_{\C}\mathcal{D}_n$ is an abelian Lie subalgebra of $A_n$.
\end{lemma}

\subsubsection{Multisets}
We also use \emph{multisets} of mode indices, following the notation employed to great lengths in~\cite{Bruschi:Xuereb:2024}. A multiset $S$ over $\{1,\ldots,n\}$ is denoted by $S:=\langle 1^{\times S_1},\ldots,n^{\times S_n}\rangle$, where $S_k\in\Np{}$ is the multiplicity with which the mode index $k\in\{1,\ldots,n\}$ appears in $S$. In particular, $k^{\times S_k}$ indicates that $k$ occurs $S_k$ times, and $k^{\times 1}$ is identified with $k$. The empty multiset is denoted by $\langle\rangle\equiv\langle 1^{\times0},\ldots,n^{\times0}\rangle$. We use the convention $\langle k^{\times S_k},k^{\times V_k}\rangle=\langle k^{\times (S_k+V_k)}\rangle$. For two multisets $S=\langle 1^{\times S_1},\ldots,n^{\times S_n}\rangle$ and $V=\langle 1^{\times V_1},\ldots,n^{\times V_n}\rangle$, we define their multiset union by adding multiplicities: $(S\cup V):=\langle 1^{\times (S_1+V_1)},\ldots,n^{\times (S_n+V_n)}\rangle$. Finally, we associate to each multiset $S$ the diagonal multi-index $\tau_S\equiv\tau(S):=\sum_{k=1}^nS_k\tau_k\in\N_=^{2n}$~\cite{Bruschi:Xuereb:2024}.
\subsection{The skew-hermitian Weyl algebra\label{subsection:skew:weyl}}
In quantum mechanics, Hamiltonians $H(t)$ are represented, by the foundational axioms of the theory, by hermitian operators, so that their spectra, and hence the possible measurement outcomes of energy, are real~\cite{Das:2023}. Moreover, the time evolution of a closed system is governed, in units where $\hbar=1$, by the Schrödinger equation
\begin{align}\label{Schroedinger:equation:appendix}
    \frac{\mathrm{d}}{\mathrm{d}t}U(t)=-iH(t)U(t)
\end{align}
 for the time-evolution operator $U(t)$, with the boundary condition $U(0)=1$, see~\cite{Dyson:1949}.
As discussed above, the Wei-Norman approach can provide a local factorized solution of Equation~\ref{Schroedinger:equation:appendix} whenever the induced dynamical Lie algebra generated by the independent skew-hermitian Hamiltonian terms appearing in $-iH(t)$ is finite~\cite{Wei:Norman:1963,Wei:Norman:1964}. Thus, in a Lie-algebraic formulation of quantum dynamics, it is natural to work with skew-hermitian operators. We therefore focus throughout this manuscript solely on the real Lie subalgebra of skew-hermitian elements of the Weyl algebra, which we denote by $\hat{A}_n$ and characterize below~\cite{Bruschi:Xuereb:2024,Heib:A1:2025}.

Because $A_n$ is treated here as an abstract algebra, rather than as an algebra of operators in a fixed Hilbert space $\mathcal{H}$, we first define the relevant adjoint operation algebraically. Let $(\cdot)^\dag:A_n\to A_n$, $g\mapsto g^\dag$ be the conjugate-linear anti-automorphism determined by $(1)^\dag:= 1$, $(i)^\dag=-i$, $(a_j)^\dag:=a_j^\dag$, $(a_j^\dag)^\dag:=a_j$, extended to linear combinations by $(g_1+g_2)^\dag =g_1^\dag+g_2^\dag$, and to products by $(g_1 g_2)^\dag=g_2^\dag g_1^\dag$. This operation induces a corresponding involution on multi-indices: indeed, one has $(a^{(\alpha,\beta)})^\dag= a^{(\beta,\alpha)}$. Thus, we also define $(\cdot)^\dag:\Np{2n}\to\Np{2n}$, via $\gamma=(\alpha,\beta)\mapsto \gamma^\dag:=(\beta,\alpha)$, where $\alpha,\beta\in \Np{n}$. This convention allows us to formulate the skew-hermitian Weyl algebra intrinsically, without choosing a Hilbert-space representation. 
\begin{definition}[Skew-hermitian Weyl algebra]
    The \emph{skew-hermitian Weyl algebra} is the real Lie algebra $\hat{A}_n:=\{g\in A_n\,:\, g^\dag=-g\}$ equipped with the commutator bracket $[g_1,g_2]=g_1g_2-g_2g_1$ inherited from the associative product of the Weyl algebra $A_n$.\footnote{The skew-hermitian Weyl algebra itself is not equipped with an associative structure, since for $g\in \hat{A}_n\setminus\{0\}$ it holds that $(g^2)^\dag=g^2\neq -g^2$.}
\end{definition}
This definition indeed yields a real Lie algebra as we verify briefly here. First, if $g_1,g_2\in\hat{A}_n$ and $\mu,\nu\in\R$, then $(\mu g_1+\nu g_2)^\dagger=\mu g_1^\dag +\nu g_2^\dag=-(\mu g_1+\nu g_2)$, so $\hat{A}_n$ is a real vector space. Second, $\hat{A}_n$ is closed under commutators. Indeed, for $g_1,g_2\in \hat{A}_n$, $[g_1,g_2]^\dagger=(g_1g_2-g_2g_1)^\dag= [g_2^\dagger,g_1^\dagger]= -[g_1,g_2]$. Thus, $[g_1,g_2]\in \hat{A}_n$.

We next introduce a convenient family of skew-hermitian elements labeled by multi-indices. For each $\gamma\in \Np{2n}$, define
\begin{align}\label{eq:skew-generators}
    g_+^\gamma:= i\left((a^\gamma)^\dagger+a^\gamma\right),
    \qquad\text{and}\qquad
    g_-^\gamma := (a^\gamma)^\dagger-a^\gamma.
\end{align}
Both elements belong to $\hat{A}_n$. However, the family $\{g_+^\gamma,g_-^\gamma\,:\,\gamma\in \Np{2n}\}$ is linearly dependent. Indeed, for all $\gamma\in \Np{2n}$, one has $g_+^\gamma=g_+^{(\gamma^\dag)}$, and $g_-^{\gamma}=-g_-^{(\gamma^\dag)}$. Moreover, if $\tilde{\gamma}\in \N_=^{2n}$, then $g_-^{\tilde{\gamma}}=0$.
Thus, the above family is an overcomplete real spanning set of $\hat{A}_n$, from which a basis can be extracted by imposing an ordering convention on the multi-indices. Using the lexicographic ordering given in $\Np{2n}$ and introduced in the previous subsection, we choose the following real basis of $\hat{A}_n$:
\begin{align}\label{eqn:generator:basis:B}
    \mathcal{B}:=\left\{g_+^\gamma, g_-^{\hat{\gamma}}\,:\,\gamma,\hat{\gamma}\in\Np{2n}\text{ such that }\gamma\geq\gamma^\dag,\,\hat{\gamma}>\hat{\gamma}^\dag\right\}.
\end{align}
The interested reader may now confirm that, with respect to this basis, every element $p\in \hat{A}_n$ has a unique finite expansion $p=\sum_{q\in\mathcal{Q}} c_q g_{\sigma_q}^{\gamma_q}$, where $c_q\in \R^*$, $g_{\sigma_q}^{\gamma_q}\in\mathcal{B}$, and $\sigma_q\in\{\pm\}$. Whenever we write $g_\sigma^\gamma$ without further qualification, we assume that $g_\sigma^\gamma\in\mathcal{B}$. We refer to such basis elements as \emph{non-zero generators}, or simply \emph{generators}. A particularly important class of generators is obtained when $\gamma=\gamma^\dag\equiv\tilde{\gamma}$. In this case, $\tilde{\gamma}=(\tilde{\alpha},\tilde{\alpha})\in \N_=^{2n}$, and  $g_+^{(\tilde{\alpha},\tilde{\alpha})}=2ia^{(\tilde{\alpha},\tilde{\alpha})}$. Specifically, for $\tau_q=(\iota_q,\iota_q)$, we obtain $g_+^{\tau_q}=2ia^{\tau_q}=2ia_q^\dag a_q$.

For later reference, it is sometimes useful to equip $\hat{A}_n$ with an inner product $\langle\,\cdot\,,\,\cdot\,\rangle$ with respect to which the basis $\mathcal{B}$ is orthonormal. Explicitly, we set $\langle g_\sigma^\gamma,g_{\hat{\sigma}}^{\hat{\gamma}}\rangle:=\delta_{\sigma\hat{\sigma}}\delta_{\gamma\hat{\gamma}}$ for all $g_\sigma^\gamma,g_{\hat{\sigma}}^{\hat{\gamma}}\in \mathcal{B}$, and extend this definition bilinearly over $\R$. Unless explicitly stated otherwise, and due to the fact that we use this operation sparingly, we do not regard it as a part of the defining structure of $\hat{A}_n$. 

Throughout the manuscript we use the following convention: whenever we write $g_\sigma^\gamma$ with $\sigma\in\{\pm\}$ and $\gamma\in \Z^{2n}\setminus\Np{2n}$, the term $g_\sigma^\gamma$ is taken to be identically zero and omitted as a zero summand in any sum which it appears in.

When only a specified subset of modes is involved in a particular calculation, we use the following notation.
\begin{definition}\label{definition:subvector:spaces:Ap}
    Let $p\leq n$, and let $k_1,\ldots,k_p\in\{1,\ldots,n\}$ be distinct mode indices. We denote by $\hat{A}_p(k_1,...,k_p)\subset\hat{A}_n$ the skew-hermitian Weyl subalgebra of $\hat{A}_n$ given by
    \begin{align*}
        \hat{A}_p(k_1,...,k_p):=\vspan*{g_\sigma^{(\alpha,\beta)}\in\mathcal{B}\,:\,\alpha_\ell=\beta_\ell=0\text{ for all }\ell\notin\{k_1,\ldots,k_p\}}.
    \end{align*}
    Equivalently, $\hat{A}_p(k_1,...,k_p)$ consists of all skew-hermitian polynomials involving only modes $k_1,\ldots,k_p$. In particular, $\hat{A}_1(k)$ denotes the (unique) skew-hermitian Weyl algebra associated with the single mode $k$.
\end{definition}
\subsection{Decomposition of the skew-hermitian Weyl algebra\label{sec:decomp:weyl}}
We now decompose the skew-hermitian Weyl algebra $\hat{A}_n$ into several distinguished vector subspaces. This decomposition separates the algebra into sectors with different algebraic, as well as physically relevant, roles: scalar and free-Hamiltonian terms, displacement generators, quadratic generators, optomechanical-type nonlinearities, ``diagonal'' Kerr-like nonlinearities, and a remaining complement. The relevance of this decomposition will become apparent in the statement of the main finiteness theorem and proof thereof, where the possible commutation patterns between these sectors determine whether the induced dynamical Lie algebra is finite dimensional or infinite-dimensional.
\begin{definition}\label{definition:vector:spaces:A}
Let $K\in \{0,1,2,{=},\mathrm{om}\}$ be a space index. We define the following real vector subspaces $\hat{A}_n^K$ of $\hat{A}_n$:
\begin{align*}
    \hat{A}_n^{0}&:=\vspan*{2i,\, 2ia_{k}^{\dagger} a_k\,:\,k\in\{1,\ldots,n\}}= \vspan*{g_+^0,g_{+}^{\tau_k}\,:\,k\in\{1,\ldots,n\}},\\
    \hat{A}_n^{1} &:=\vspan*{g_{+}^{(\alpha,\beta)}, g_{-}^{(\alpha,\beta)}\,:\;\abs{\gamma}=|\alpha|+|\beta|=1},\\
    \hat{A}_n^{2} &:= \vspan*{g_{+}^{(\alpha,\beta)}, g_{-}^{(\alpha,\beta)}\,:\,\abs{\gamma}=|\alpha|+|\beta|=2 \text{ and } \alpha\neq\beta},\\
    \hat{A}_n^{\mathrm{om}} &:=\vspan*{g_{+}^{(\alpha,\beta)}, g_{-}^{(\alpha,\beta)}\,:\,\abs{\gamma}=|\alpha|+|\beta| \geq 3,\,\alpha_k + \beta_k = 1 \text{ for a unique index $k$}, \alpha_j = \beta_j \text{ for } j\neq k},\\
    \hat{A}_n^{=} &:=\vspan*{g_{+}^{(\alpha,\beta)}\,:\, \alpha = \beta\text{ and } \abs{\gamma}=\abs{\alpha}+\abs{\beta} \geq 4}.
\end{align*}
\end{definition}
This enables the decomposition $\hat{A}_n=\hat{A}_n^0\oplus\hat{A}_n^1\oplus\hat{A}_n^2\oplus\hat{A}_n^\mathrm{om}\oplus\hat{A}_n^=\oplus\hat{A}_n^\perp$ into a direct vector sum of the subspaces appearing in the definition above.
Here $\hat{A}_n^\perp$ denotes the vector-space complement of
$\hat{A}_n^{\mathrm{core}}:=\hat{A}_n^0\oplus\hat{A}_n^1\oplus\hat{A}_n^2\oplus\hat{A}_n^\mathrm{om}\oplus\hat{A}_n^=$ with respect to the auxiliary inner product $\langle\,\cdot\,,\,\cdot\,\rangle$ introduced earlier. Equivalently, $\hat{A}_n^\perp$ can alternatively be defined as the real span of all basis elements $g_\sigma^\gamma\in\mathcal{B}$ that do not belong to $\hat{A}_n^{\mathrm{core}}$.

Throughout this manuscript, the notation $\hat{B}_1\oplus \hat{B}_2$ denotes an algebraic direct sum of subspaces $\hat{B}_1,\hat{B}_2\subseteq \hat{A}_n$. Thus, we write $\hat{B}_1\oplus \hat{B}_2=\hat{B}_1+\hat{B}_2$, whenever $\hat{B}_1\cap \hat{B}_2=\{0\}$, where $\hat{B}_1+\hat{B}_2:=\vspan{b_1+b_2\,:\,b_1\in\hat{B}_1,\,b_2\in \hat{B}_2}$. The symbol \enquote{$\oplus$} therefore refers to uniqueness of the vector-space decomposition, not necessarily to orthogonality, unless orthogonality is explicitly stated. 

\begin{figure}[t]
    \centering
    \includegraphics[width=0.75\linewidth]{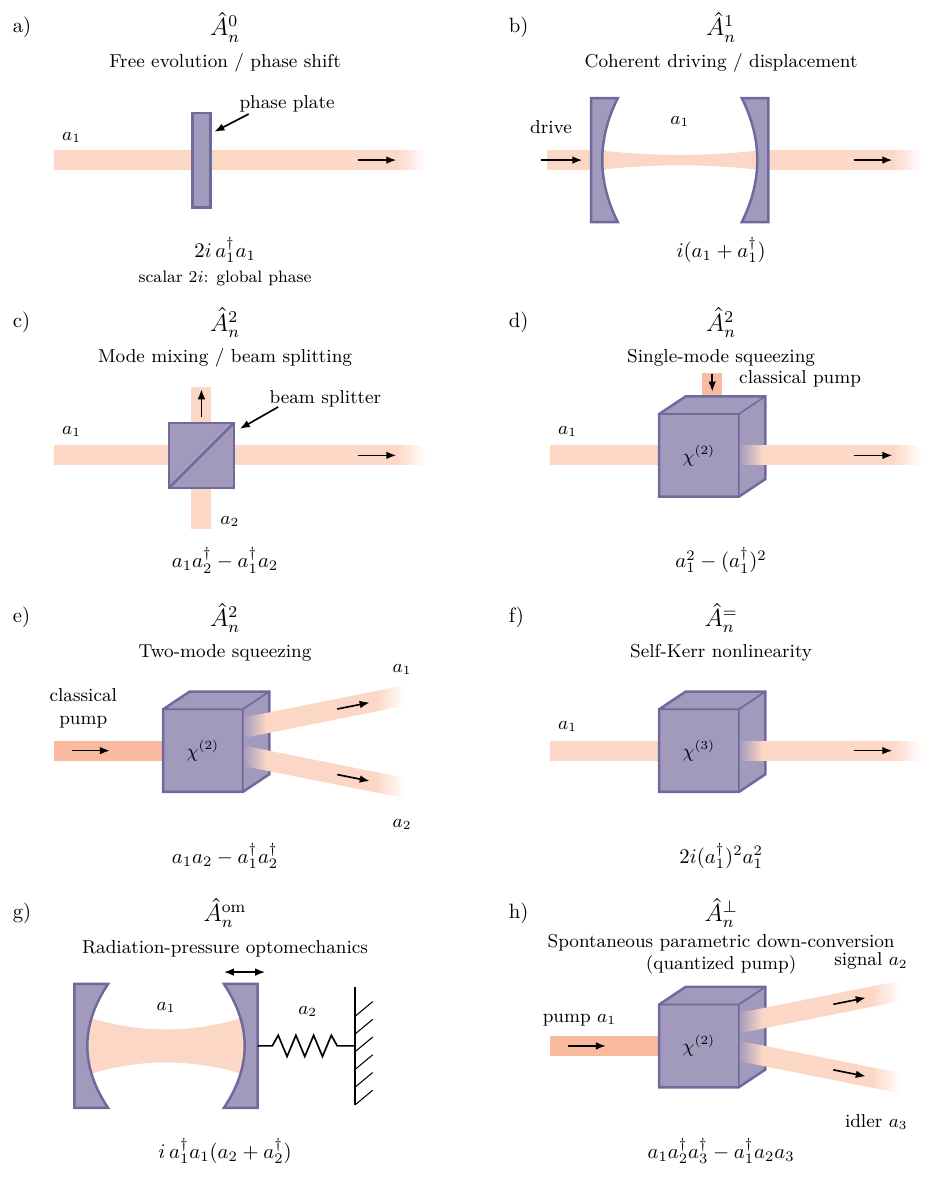}%
    \caption{Illustration of specific generators from the sectors $\hat{A}_n^K$ via optical elements. Panel (a) shows the free evolution of a mode via a phase plate and its corresponding generator $g_+^{\tau_1}=2ia_1^\dag a_1$. Panel (b) shows a coherent displacement of a cavity mode modeled by the generator $g_+^{(\iota_1,0)}=i(a_1 +a_1^\dag)$. Panels (c)-(e) show quadratic interaction terms, namely a beam-splitter mixing two modes, a single-mode squeezer and a two-mode squeezer, with generators $g_-^{(\iota_1,\iota_2)}=a_1a_2^\dag-a_1^\dag a_2$, $g_-^{(2\iota_1,0)}=a_1^2-(a_1^\dag)^2$, and $g_-^{(\iota_1+\iota_2,0)}=a_1a_2-a_1^\dag a_2^\dag$, respectively. Panel (f) shows a self-Kerr interaction via the generator $g_+^{2\tau_1}=2i(a_1^\dag)^2 a_1^2$ and panel (g) shows the optomechanical coupling between a cavity mode and the mechanical oscillation of a movable mirror described by the generator $g_+^{\tau_1+(\iota_2,0)}=ia_1^\dag a_1(a_2+a_2^\dag)$. Finally, panel (h) shows the nonlinear generator $g_-^{(\iota_1,\iota_2+\iota_3)}$ modeling spontaneous parametric-down-conversion.}
    \label{fig:bosonic:sectors}
\end{figure}

We recall the following characterization of the generators in $\hat{A}_n^\perp$:
\begin{lemma}[Characterization of the perpendicular sector {\cite[Lemma~7]{Bruschi:Xuereb:2024}}]\label{lem:perpendicular-sector}
    Let $g_\sigma^\gamma\in\mathcal{B}$, where $\gamma=(\alpha,\beta)\in\Np{2n}$. Then $g_\sigma^\gamma\in\hat{A}_n^\perp$ if and only if $|\gamma|\geq 3$ and at least one of the following conditions holds:
    \begin{argconditions}[label=(\arabic*),ref=\arabic*]
        \item\label{cond:perpendicular:unequal} There exists an index $k\in\{1,\ldots,n\}$ such that $\alpha_k+\beta_k\geq 2$ and $\alpha_k\neq\beta_k$.
        \item\label{cond:perpendicular:two} There exist two distinct indices $k,k'\in\{1,\ldots,n\}$ such that $\alpha_k+\beta_k=\alpha_{k'}+\beta_{k'}=1$.
    \end{argconditions}
\end{lemma}
We now briefly discuss the physical meaning of the subspaces introduced above.
\begin{argbranches}
    \item[Free evolution and scalar terms.] The space $\hat{A}_n^{0}$ contains the scalar generator $g_+^0=2i$, together with the skew-hermitian number-operator generators $g_+^{\tau_k}=2ia_k^\dag a_k$ for $k\in\{1,\ldots,n\}$. The scalar generator produces a global phase in the time-evolution operator and therefore has an unobservable effect on the dynamics~\cite{Nielsen:Chuang:2000}. The remaining quadratic generators in $\hat{A}_n^0$ correspond to the free evolution term of the individual bosonic modes. In particular, a standard free-Hamiltonian contribution $H_0$ gives rise, in the skew-hermitian language used here, to terms of the form $ iH_0=\sum_{k=1}^n\omega_k(i a_k^\dag a_k)$, where the $\omega_k>0$ are the mode frequencies~\cite{Walls:2025}.
    \item[Displacements.] The space $\hat{A}_n^1$ is spanned by the degree-one generators $g_+^{(\iota_k,0)}=i(a_k + a_k^\dag)$ and $g_-^{(\iota_k,0)}=a_k-a_k^\dag$. These are the skew-hermitian representatives of the canonical quadrature operators. Their exponentials generate displacement operators~\cite{Dodonov:2002}. Consequently, $\hat{A}_n^1$ is directly related to the construction of coherent states, which is a family of states that plays a central role in many areas of physics~\cite{Hollenhorst:1979,Glauber:1963}, such as quantum optics~\cite{Arecchi:1972} and continuous-variable quantum information~\cite{Adesso:Ragy:2014}.
    \item[Quadratic generators.] The space $\hat{A}_n^2$ is comprised of all non-diagonal degree-two generators of $\hat{A}_n$  (i.e., all quadratic operators that are not in $\hat{A}_n^0$). These fall into three distinct classes, that we list below:
    \begin{argbranches}
        \item[Single-mode-squeezing operators.] These elements have the form $g_+^{(2\iota_p,0)}=i(a_p^2+(a_p^\dag)^2)$ and $g_-^{(2\iota_p,0)}=a_p^2-(a_p^\dag)^2$.
        \item[Two-mode-squeezing operators.] These elements have the form $g_+^{(\iota_p+\iota_q,0)}=i(a_pa_q+a_p^\dag a_q^\dag)$ and $g_-^{(\iota_p+\iota_q,0)}=a_pa_q-a_p^\dag a_q^\dag$, with $p<q$.
        \item[Mode-mixing (beam-splitting) operators.] These elements have the form  $g_+^{(\iota_p,\iota_q)}=i(a_pa_q^\dag+a_p^\dag a_q)$ and $g_-^{(\iota_p,\iota_q)}=a_pa_q^\dag-a_p^\dag a_q$, with $p<q$
    \end{argbranches}
    This set of degree-two operators is central in Gaussian and linear-optical dynamics~\cite{Weedbrook:2012}: squeezing generators change excitation number, and are related to the generation of nonclassical features of light, whereas mode-mixing generators preserve the total excitation number while transferring excitations between orthogonal modes~\cite{Heib:2025:RWA}.
    \item[Optomechanical-type generators.] The space $\hat{A}_n^{\mathrm{om}}$ contains all optomechanical-type generators. The basic examples are $g_+^{(\iota_p+\iota_q,\iota_q)}=i(a_p+a_p^\dag)a_q^\dag a_q$ and $g_-^{(\iota_p+\iota_q,\iota_q)}=(a_p-a_p^\dag)a_q^\dag a_q$, with $p\neq q$. These have the characteristic form \enquote{linear quadrature of one mode times the number operator of another mode}, which is the algebraic structure underlying radiation-pressure-type optomechanical couplings~\cite{Aspelmeyer:Kippenberg:2014}. More generally, $\hat{A}_n^\mathrm{om}$ contains all optomechanical-like generators $g_\sigma^{\gamma}$, with $\gamma=(\alpha,\beta)$, for which exactly one mode appears with an imbalanced degree-one operator from $\hat{A}_1(k)$, $\alpha_k+\beta_k=1$ for a unique $k\in\{1,\ldots,n\}$, while all other modes are diagonal, $\alpha_j=\beta_j$ for all $j\in\{1,\ldots,n\}\setminus \{k\}$. The additional condition $|\gamma|\geq 3$ ensures that these terms are genuinely nonlinear. In the basic convention $g_\sigma^\gamma\in\mathcal{B}$, one may equivalently write the imbalanced mode as $\alpha_k=1$ and $\beta_k=0$. These terms include, as the lowest-degree examples, standard optomechanical radiation-pressure couplings within a cavity with movable mirrors~\cite{Bose:Jacobs:1997}.
    \item[Diagonal higher-order nonlinearities.] The space $\hat{A}_n^{=}$ is spanned by all diagonal generators
    $g_+^{(\tilde{\alpha},\tilde{\alpha})}$ of degree four or higher. These operators represent diagonal higher-order nonlinearities. A standard example is the Kerr-type generator $g_+^{2\tau_k}=2i(a_k^\dag)^2a_k^2$~\cite{Larson:2021}. Such Kerr nonlinearities occur in several physical platforms, including  superconducting circuits based on Josephson junctions~\cite{Weiss:2015} and nonlinear Fabry-Pérot-type cavities~\cite{Gong:2009}.
    \item[Remaining nonlinear generators.] The remaining space $\hat{A}_n^\perp$ collects all basis generators that do not fall into any of the preceding classes. It therefore contains nonlinearities whose multi-index structure is neither purely diagonal, nor quadratic, nor optomechanical type. These terms appear for example in Hamiltonians of optical systems experiencing spontaneous parametric-down-conversion and play an important role from the viewpoint of the present classification because their commutators with other sectors often generate increasingly higher degree elements and hence provide a common mechanism for infinite-dimensional Lie closure~\cite{Couteau:2018,Bruschi:Xuereb:2024}.
\end{argbranches}
An illustration of the corresponding interactions in an optical setting can be found in Figure~\ref{fig:bosonic:sectors}.
Finally, we introduce the projection of spaces constructed using the basis $\mathcal{B}$.

\begin{definition}
    Let $\hat{B}\subseteq\hat{A}_n$ be a vector space spanned by a subset of $\mathcal{B}$. We define $\mathcal{P}_{\hat{B}}:\hat{A}_n\to \hat{B}$ by
    \begin{align}
        \mathcal{P}_{\hat{B}}\left(\sum_{q\in \mathcal{Q}} c_q g_{\sigma_q}^{\gamma_q}\right):=\sum_{q\in \tilde{\mathcal{Q}}} c_q g_{\sigma_q}^{\gamma_q},\qquad\text{where}\qquad \tilde{\mathcal{Q}}:=\left\{q\in \mathcal{Q}\,:\, g_{\sigma_q}^{\gamma_q}\in \hat{B}\right\}.
    \end{align}
    In other words $\mathcal{P}_{\hat{B}}$ retains precisely those basic components that belong to $\hat{B}$ and discards all others.
\end{definition}
This projection will be of significance for formulating the core result, Theorem~\ref{core:result:initial:version} in Appendix~\ref{app:main:finiteness:theorem}.
\section{Auxiliary constructions and technical tools}\label{app:basic:defs:and:maps}
This appendix develops the combinatorial and algebraic notation used throughout the remainder of the present work. The central idea is to translate commutation relations in the skew-hermitian Weyl algebra $\hat{A}_n$ into simple conditions on the multi-indices involved. To this end, we introduce several auxiliary maps, including the map $\chi_{\vec{X}}$, the componentwise product $\Gamma$, and the ordering map $\Theta$. We also define support sets $S^0(\gamma)$, $S^=(\gamma)$, and $S^\neq(\gamma)$, which record, for each mode, whether creation and annihilation operators are both absent, occur with the same positive multiplicity, or occur with different multiplicities. These notions allow us to express commutation relations, and hence also centralizer conditions, degree relations, and other compatibility constraints, in a concise set-theoretic framework. Moreover, we introduce the projection map $\Pi$, which extracts the generator components appearing with non-trivial coefficients in a given subset of polynomials  from $\hat{A}_n$, as well as the degree-based equivalence relation $\upto{d}$ which identifies two polynomials that agree in all terms of degree $d$ and higher. Together, these tools provide the essential framework needed for the remaining appendices and, ultimately, for the statement and proof of the main theorem of this manuscript.

\subsection{Basic definitions}
In this section, we introduce several basic concepts that will be used extensively throughout the appendix. We begin by defining these objects and concepts in an abstract setting, independently of any reference or particular applications, and we study their structural properties. These notions will be subsequently connected to the core part of our work, namely, to properties of skew-hermitian Weyl algebra.

\begin{definition}[Basic maps]\label{definition:basic:maps}
Let $\gamma=(\alpha,\beta)\in\N_{\geq0}^{2n}$ be a row vector, where $\alpha,\beta\in\N_{\geq0}^{n}$ are row vectors, and note that we use the notation $\gamma^\dag:=(\beta,\alpha)$. Let $\vec{X}\equiv(x_1,\ldots,x_n)^\mathrm{Tp}\in\mathbb{R}^n$ denote a column vector of real coefficients $x_k$.
\begin{argconditions}
    \item\label{def:basic:gamma} We introduce the map $\Gamma:\N_{\geq0}^{m}\times\N_{\geq0}^{m}\to\N_{\geq0}^{m}$ and the operation $\circ:\N_{\geq0}^{m}\times\N_{\geq0}^{m}\to\N_{\geq0}^{m}$, with the latter defined as the element-wise vector multiplication. Explicitly, for $\eta,\eta'\in\Np{m}$, we set $\eta\circ\eta'=\eta''$ with elements of the product $\eta''_k:=(\eta\circ\eta')_k=\eta_k\eta'_k$. In the specific case of vectors $\gamma,\gamma'\in\N_{\geq0}^{2n}$ we define
	\begin{align*}
	   \y{\gamma}{\gamma'}:=\gamma\circ\gamma'=(\alpha\circ\alpha',\beta\circ\beta')
	\end{align*}
	and we retain the fact that $\y{\gamma}{\gamma'}$ is itself a row vector.
	
	It is clear that $\y{\gamma}{\gamma'}\in\N_{\geq0}^{2n}$ and its elements can be labeled $\yk{k}{\gamma}{\gamma'}$. We use the notation $\ydag{\gamma}{\gamma'}=(\y{\gamma}{\gamma'})^\dag$. Notice that $\ydag{\gamma}{\gamma'}=\y{\gamma^\dag}{\gamma'{}^\dag}$ as can be immediately seen by the very definition of $\Gamma$.
	\item\label{def:basic:diagonal-indices} We write a multi-index with a tilde, $\tilde{\gamma}=(\tilde{\alpha},\tilde{\alpha})$ to indicate multi-indices of elements from $\hat{A}^0_n$ or $\hat{A}^=_n$ following the same convention in the literature~\cite{Bruschi:Xuereb:2024,Heib:A1:2025}. Furthermore, we say that $\N^{2n}_=:=\{\tilde{\gamma}\equiv(\tilde{\alpha},\tilde{\alpha})\in\N_{\geq0}^{2n}\}$. 
	\item\label{def:basic:theta} We introduce the map $\Theta:\N_{\geq0}^{2n}\to\N_{\geq0}^{2n}$, defined by $\Theta(\gamma)=\gamma$ when $\gamma\geq\gamma^\dag$, and $\Theta(\gamma)=\gamma^\dag$ if $\gamma<\gamma^\dag$, as done in the literature~\cite{Bruschi:Xuereb:2024}. Following~\cite{Bruschi:Xuereb:2024}, we also set $E(\gamma):=+1$ if $\gamma\geq\gamma^\dag$ and $E(\gamma):=-1$ otherwise.
	\item\label{def:basic:chi} We introduce the map $\xmap{\vec{X}}:\Np{2n}\to\mathbb{R}$ defined via its concrete action on elements $\gamma\in\Np{2n}$ by: 
	\begin{align*}
	   \x{\vec{X}}{\gamma}:=\sum_{k=1}^n x_k(\alpha_k-\beta_k).
	\end{align*}
\end{argconditions}
\end{definition}

Note that the map $\chi_{\vec{X}}$ is a generalization of the map $\chi:\Np{2}\to\Z,\gamma\mapsto \chi(\gamma)=\chi((\alpha,\beta)):=\alpha-\beta$, first introduced in~\cite{Heib:A1:2025}, to the multimode case. This map is also directly related to the resonance conditions arising in the construction of Birkhoff normal forms; for further details we refer to the discussion following the Birkhoff normal-form theorem in~\cite[p.387]{Arnold:1989}. Moreover, when necessary, we may extend the domain of the map $\chi_{\vec{X}}$ from $\Np{2n}$ to $\R^{2n}$ by retaining its defining action.

\begin{definition}[Elements of $\hat{A}_n^0$ and the centralizer $C_{\hat{A}_n}(S)$]\label{definition:elements:a0}
Let $X:=\sum_{k=1}^n x_k(i a^\dag_k a_k)\in\hat{A}^0_n$ be a linear combination of elements $i a^\dag_k a_k$ for $k\in\{1,\ldots,n\}$ with fixed coefficients $x_k\in\mathbb{R}$, not all zero. From now on we use the nomenclature \textit{$X$ is a non-zero element of $\hat{A}_n^0$}, or equivalently \textit{$X\in\hat{A}_n^0$ is non-zero}. Then:
\begin{argconditions}
	\item\label{def:a0:free-hamiltonian} We say that $X$ is a \textit{free Hamiltonian} or, equivalently, that $\vec{X}:=(x_1,\ldots,x_n)^{\mathrm{Tp}}$ is a \textit{Hamiltonian vector} if $x_k>0$ for all $k\in\{1,\ldots,n\}$;
	\item\label{def:a0:maximal} We say that $X$ is \textit{maximal} if $x_k\neq0$ for all $k\in\{1,\ldots,n\}$, and call the associated $\vec{X}:=(x_1,\ldots,x_n)^{\mathrm{Tp}}$ a \textit{maximal vector}. Clearly, every free Hamiltonian is maximal, and every Hamiltonian vector is a maximal vector;
	\item\label{def:a0:centralizer} $C_{\hat{A}_n}(S)$ is the \textit{centralizer} of $S\subseteq\hat{A}_n$, that is, the set of all elements in $\hat{A}_n$ that commute with all elements of $S$. Concretely, $C_{\hat{A}_n}(S):=\{p\in \hat{A}_n\;:\;[p,s]=0\text{ for all }s\in S\}$. Note that $S$ can be composed of an arbitrary number of elements of $\hat{A}_n$, and in particular of only one generator $g_\sigma^\gamma$, in which case we simply write $C_{\hat{A}_n}(g_\sigma^\gamma)$.
\end{argconditions}
\end{definition}

\begin{figure}[t]
	\centering
	\includegraphics{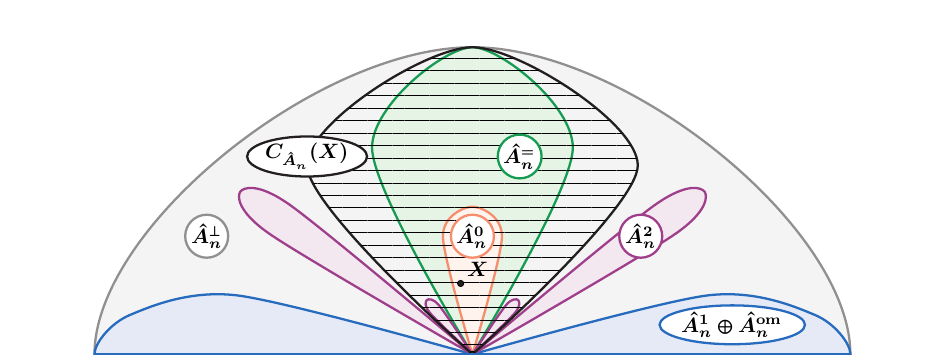}%
	\caption{Illustration of the vector space $\hat{A}_n$, decomposed into the subspaces introduced in Definition~\ref{definition:vector:spaces:A}, together with their relation to the centralizer $C_{\hat{A}_n}(X)$ of a free Hamiltonian $X\in\hat{A}_n^0$ whose Hamiltonian vector $\vec{X}$ satisfies $x_k=x_\ell$ for at least two distinct indices $k\neq\ell$. The subspace $\hat{A}_n^\perp$ does not contain any of the other vector components of the decomposition; it is merely the complement of the remaining subspaces. The figure is not meant to convey geometrical or topological information about the individual vector spaces $\hat{A}_n^K$, but rather to depict their structural relation to the centralizer. Here, note that $\hat{A}_n^=$ and $\hat{A}_n^0$ are always contained in $C_{\hat{A}_n}(X)$, whereas only a proper subset of $\hat{A}_n^\perp$ lies in the centralizer. Moreover, the sole common element between $C_{\hat{A}_n}(X)$ and $\hat{A}_n^1\oplus\hat{A}_n^\mathrm{om}$ is the origin. Some elements from $\hat{A}_n^2$ can belong to $C_{\hat{A}_n}(X)$ while others cannot. Generators $g_\sigma^\gamma\in\hat{A}_n^2$ that can lie in $C_{\hat{A}_n}(X)$ for a free Hamiltonian $X\in\hat{A}_n^0$ satisfying $x_j=x_k$ for at least one pair of distinct indices $j,k$, are called \emph{mode-mixing operators}, while generators that can never be in the centralizer of such a free Hamiltonian are referred to as \emph{squeezing operators}. The symmetry displayed in the figure (a reflection along the vertical line through the origin) reflects the fact that for every generator $g_{\sigma}^{\gamma}$ in one of the spaces $ \hat{A}_n^1,\hat{A}_n^2,\hat{A}_n^\mathrm{om},\hat{A}_n^\perp$, there exists a corresponding generator $g_{-\sigma}^{\gamma}$ in the same space, whereas for generators from $\hat{A}_n^0$ or $\hat{A}_n^=$ this is not correct.}
	\label{Fig:Realtion:Centralizer:An}
\end{figure}

Figure~\ref{Fig:Realtion:Centralizer:An} illustrates the decomposition of $\hat{A}_n$ into the subspaces introduced in Definition~\ref{definition:vector:spaces:A} and their relation to the centralizer.

\noindent

\begin{definition}\label{definition:index:sets:1}
   Let $\gamma\in\N_{\geq0}^{2n}$. Then, we define the three sets
    \begin{align*}
	    S^0(\gamma):=\{k\in\{1,...,n\}:\alpha_k=\beta_k=0\},\quad S^=(\gamma):=\{k\in\{1,...,n\}:\alpha_k=\beta_k\neq0\},\quad S^\neq(\gamma):=\{k\in\{1,...,n\}:\alpha_k\neq\beta_k\},
    \end{align*} 
    that are used to collect and characterize the indices of each multi-index $\gamma$.
    It is immediate to see that these three sets are pairwise disjoint and satisfy $S^0(\gamma)\cup S^=(\gamma)\cup S^\neq(\gamma)=\{1,...,n\}$ for all $\gamma\in\Np{2n}$.
\end{definition}    

\begin{definition}\label{definition:index:sets:2}
    Let $\mathcal{G}\subseteq\hat{A}_n$ be an arbitrary set of generators $g_\sigma^\gamma\in\mathcal{G}$ with multi-indices $\gamma\in\Np{2n}$. For $K,K'\in\{0,=,\neq\}$ with $K\neq K'$, we introduce  the sets
    \begin{align*}
        \Smax{K}{\mathcal{G}}:=\bigcup_{g_\sigma^\gamma\in\mathcal{G}}S^K(\gamma),\quad\Smin{K}{\mathcal{G}}:=\bigcap_{g_\sigma^\gamma\in\mathcal{G}}S^K(\gamma),\quad\Smin{K, K'}{\mathcal{G}}:=\bigcap_{g_\sigma^\gamma\in\mathcal{G}}\bigl(S^K(\gamma)\cup S^{K'}(\gamma)\bigr).
    \end{align*}
\end{definition}

All unions and intersections of mode-index sets are taken relative to $\{1,\ldots,n\}$. Thus ${\Smax{K}{\emptyset}=\emptyset}$ and $\Smin{K}{\emptyset}=\Smin{K,K'}{\emptyset}=\{1,\ldots,n\}$. The same convention applies to the extension through $\Pi$ in Definition~\ref{definition:index:sets:extended:2}.

\begin{figure}[t]
    \centering
    \includegraphics[width=0.85\linewidth]{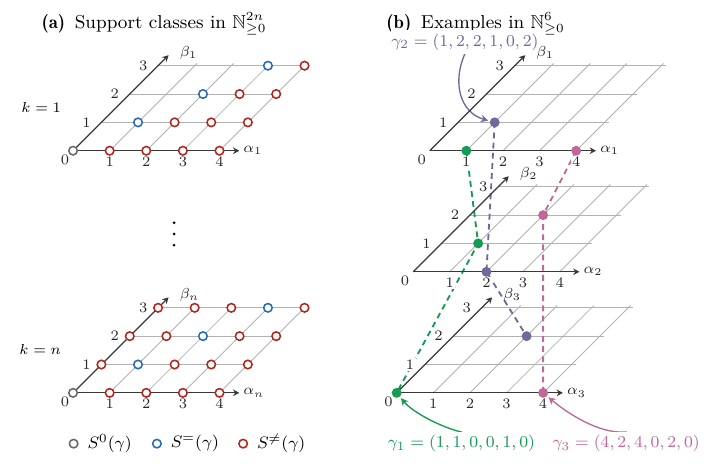}%
    \caption{Illustration of exemplary multi-indices $\gamma_1,\gamma_2,\gamma_3\in \Np{2\cdot 3}$, together with the index sets $S^0(\gamma)$, $S^=(\gamma)$, and $S^\neq(\gamma)$ for all admissible multi-indices $\gamma\in\Np{2n}$ satisfying $\gamma\geq \gamma^\dag$. Panel (a): Illustration of the sets $S^0(\gamma)$ in gray, $S^=(\gamma)$ in blue, and $S^\neq(\gamma)$ in red. On the first grid, and only on the first grid, points with $\alpha_1<\beta_1$ are not colored, since for any generator $g_\sigma^\gamma\in\mathcal{B}$ this case is excluded by the requirement $\gamma\geq \gamma^\dag$. Panel (b): Visualization of the space of multi-indices $\Np{2n}$ via $n$ layered grids $\Np{}\times\Np{}$, shown here for the case $n=3$. A multi-index $\gamma=(\alpha_1,\alpha_2,\alpha_3,\beta_1,\beta_2,\beta_3)$ is represented by one point on each grid, corresponding to the pair $(\alpha_k,\beta_k)$, with the points connected by dashed lines.}
    \label{fig:multi:indices}
\end{figure}

Figure~\ref{fig:multi:indices} illustrates examples of multi-indices and their associated index sets.
Since our later analysis will involve not only individual generators $g_\sigma^\gamma\in \hat{A}_n$ but also polynomials $p\in \hat{A}_n$, it is useful to extend the applicability of Definition~\ref{definition:index:sets:2} from sets of generators to arbitrary subsets $A\subseteq\hat{A}_n$. We achieve this by employing a suitable projection map $\Pi$, which extracts from any such subset precisely the generators that appear with non-vanishing coefficients.

\begin{definition}\label{definition:index:sets:extended:1}
    Let $A\subseteq\hat{A}_n$ be an arbitrary subset of $\hat{A}_n$ and $\mathcal{P}(\hat{A}_n)$, $\mathcal{P}(\mathcal{B})$ are the power sets of its arguments. We define
    the map $\Pi:\mathcal{P}(\hat{A}_n)\to\mathcal{P}(\mathcal{B})\subseteq\mathcal{P}(\hat{A}_n)$ with action $$\Pi(A):=\{g_\sigma^\gamma\in\hat{A}_n:\,\exists\,m\in A\text{ such that }\langle g_\sigma^\gamma|m\rangle\neq0\},$$ where we write $\Pi(p):=\Pi(\{p\})$ for singleton arguments. In other words, $\Pi(A)$ contains exactly those generators $g_\sigma^\gamma\in\hat{A}_n$ that occur with a non-zero coefficient in at least one element of $A$. Equivalently, these are the generators $g_\sigma^\gamma\in\hat{A}_n$ that satisfy $\PP{A}{\vspan{g_\sigma^\gamma}}\not\subseteq\{0\}$.
\end{definition}

\begin{definition}\label{definition:index:sets:extended:2}
Let $A\subseteq\hat{A}_n$ be an arbitrary subset of $\hat{A}_n$. We define the sets
        \begin{align*}
            \Smax{K}{A}:=\bigcup_{g_\sigma^\gamma\in\Pi(A)}S^K(\gamma),\qquad\Smin{K}{A}:=\bigcap_{g_\sigma^\gamma\in\Pi(A)}S^K(\gamma),\qquad\Smin{K, K'}{A}:=\bigcap_{g_\sigma^\gamma\in\Pi(A)}\bigl(S^K(\gamma)\cup S^{K'}(\gamma)\bigr),
        \end{align*}
        for all $K,K'\in\{0,=,\neq\}$ with $K\neq K'$.
\end{definition}

\begin{tcolorbox}[breakable, colback=orange!3!white,colframe=ForestGreen!85!black,title=Example: Projection of the Heisenberg algebra]
    \begin{example}
        Consider the Lie algebra generated by the degree-one elements in $\hat{A}_1$. It is isomorphic to the real Heisenberg algebra $\mathfrak{h}_1$ and is spanned by the generators $g_+^{(\iota_1,0)}=i(a_1+a_1^\dag)$, $g_-^{(\iota_1,0)}=a_1-a_1^\dag$ and $g_+^{(0,0)}=2i$, see~\cite{Heib:A1:2025}. Thus $\Pi(\lie{\hat{A}_1^1})=\{i(a_1+a_1^\dag),a_1-a_1^\dag,2i\}$. It is also clear that $\Pi$ is a projection operator in the sense that $\Pi^2=\Pi$ (see Lemma~\ref{lem:first:properties:of:Pi:projector}). Therefore $\Pi(\Pi(\lie{\hat{A}_1^1}))=\{i(a_1+a_1^\dag),a_1-a_1^\dag,2i\}$.
    \end{example}
\end{tcolorbox}

\begin{figure}[t]
    \centering
    \subfloat{\label{fig:map:M.property:general}\begin{minipage}{\textwidth}
        \begin{minipage}[c]{0.04\textwidth}
            \centering
            (\subref*{fig:map:M.property:general})
        \end{minipage}
        \hspace{0.05\textwidth}
        \begin{minipage}[c]{0.82\textwidth}
            \centering
            \includegraphics{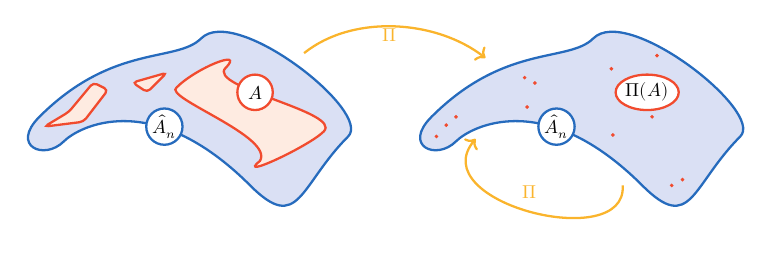}%
        \end{minipage}
    \end{minipage}}

    \vspace{-1.2cm}

    \subfloat{\label{fig:map:M.property:example}\begin{minipage}{\textwidth}
        \begin{minipage}[c]{0.04\textwidth}
            \centering
            (\subref*{fig:map:M.property:example})
        \end{minipage}
        \hspace{0.15\textwidth}
        \begin{minipage}[c]{0.72\textwidth}
            \centering
            \includegraphics{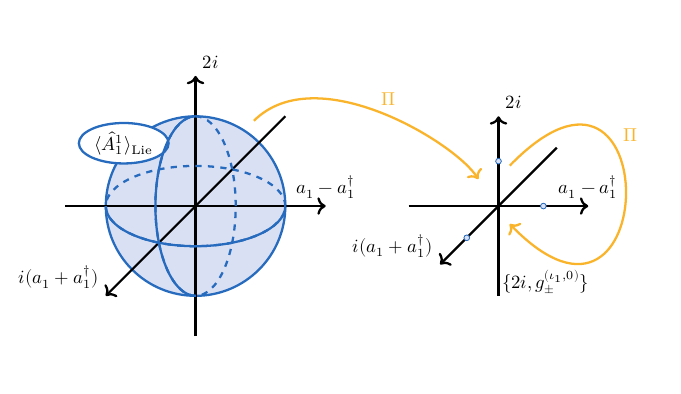}%
        \end{minipage}
    \end{minipage}}

    \caption{In (\subref*{fig:map:M.property:general}): depiction of the map $\Pi$ acting on a subset $A$ of the vector space $\hat{A}_n$. The map $\Pi$ sends $A$ to a discrete set of generators, which need not themselves be elements from the original set $A$. Iterative application of $\Pi$ always yields the same set $\Pi(A)$. In (\subref*{fig:map:M.property:example}): depiction of the map $\Pi$ acting on the Lie algebra $\langle\hat{A}_1^1\rangle_\mathrm{Lie}$. It maps this Lie algebra and respective vector space to the discrete set of basis elements $\{2i,i(a_1+a_1^\dag),a_1-a_1^\dag\}$. Iterative application of $\Pi$ always returns this same set.}
    \label{fig:example}
\end{figure}

\begin{figure}[htpb]
    \centering
    \includegraphics[width=0.95\linewidth]{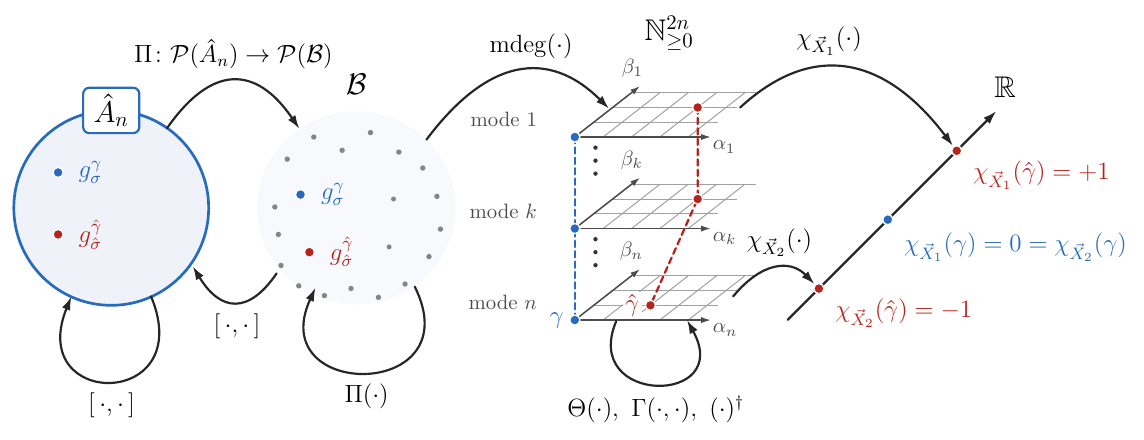}%
    \caption{Illustration of key maps used in the analysis performed in this work. The projection map $\Pi$ extracts from an element, or more generally from a subset, of the skew-hermitian Weyl algebra $\hat{A}_n$ the generators from the distinguished basis $\mathcal{B}$ that occur with non-vanishing coefficient. Thus $\Pi$ maps into the power set $\mathcal{P}(\mathcal{B})$. Since $\mathcal{B}\subseteq \hat{A}_n$, the map $\Pi$ also acts on basis elements, where it reduces to the identity in the sense that $\Pi(g_\sigma^\gamma)=\{g_\sigma^\gamma\}$.
    The commutator $[\,\cdot\,,\,\cdot\,]$ acts on both $\hat{A}_n\times\hat{A}_n$ and $\mathcal{B}\times\mathcal{B}$, and generally produces elements of $\hat{A}_n$ that need not themselves belong to $\mathcal{B}$. The map $\operatorname{mdeg}$ assigns to each generator in $\mathcal{B}$ its multi-index in $\Np{2n}$. On this multi-index space, $\Theta$ and $\dagger$ act as self-maps, while $\Gamma$, equivalently $\circ$, defines an internal binary operation. Finally, for a given vector $\vec{X}\in \R^n$, the map $\chi_{\vec{X}}$ sends multi-indices to real numbers.  As $\vec{X}$ varies, the maps $\chi_{\vec{X}}$ also vary, albeit with the common kernel subset $\bigcap_{\vec{X}\in\R^n}\ker(\chi_{\vec{X}})=\N_=^{2n}$.}
    \label{fig:key:maps}
\end{figure}

A depiction of the map $\Pi$ acting on a general subset $A\subseteq\hat{A}_n$ is provided in Figure~\ref{fig:map:M.property:general}, while Figure~\ref{fig:map:M.property:example} illustrates its action on the whole Lie algebra $\langle\hat{A}_1^1\rangle_\mathrm{Lie}$. Figure~\ref{fig:key:maps} provides an overview of the projection map $\Pi$ from Definition~\ref{definition:index:sets:extended:1} and the basic maps from Definition~\ref{definition:basic:maps}, together with the multi-degree map, the adjoint involution, and the commutator.

We next introduce the families of generators used throughout the manuscript and, in particular, in the main finiteness proof. These families originate from sets of generators $\mathcal{G}$ and are differentiated by two key properties: (a) To which sector $\hat{A}_n^K$ does a generator belong; (b) Does the generator commute with every free Hamiltonian in the supplied set $\mathcal{F}$ except when stated otherwise.

However, first we want to establish key conventions of this work. The symbol $\mathcal{F}$ is used only for a set of free Hamiltonians, i.e., $\mathcal{F}:=\{X^{(\ell)}\;:\;\ell\in \mathcal{L}\}\subseteq\hat{A}_n^0$ and is usually supplied in the hypothesis of a claim. Similarly, the symbol $\mathcal{G}$ is exclusively used to denote a finite set of generators, i.e., $\mathcal{G}=\{g_{\sigma_p}^{\gamma_p}\;:\; p\in \mathcal{P}\}\subseteq\mathcal{B}$. The generators comprising such a set $\mathcal{G}$ can be further constrained. For example, we might consider a set of generators $\mathcal{G}=\{g_\sigma^\gamma\in \hat{A}_n\;:\;g_\sigma^\gamma\notin \hat{A}_n^0\oplus\hat{A}_n^1,\,\text{and }|\gamma|\leq 7\}$. These sets are usually also supplied in the hypothesis of a claim. Finally, and crucially, we use $\mathcal{G}'$ for the union of  $\mathcal{F}$ and  $\mathcal{G}$: both sets are uniquely defined within each theorem, however, their explicit definition might vary from theorem to theorem. Note that $\mathcal{G}$ and $\mathcal{F}$ can be empty.

\begin{definition}\label{def:sector:families}
    Let $\mathcal{F}:=\{X^{(\ell)}\}_{\ell\in\mathcal{L}}\subseteq\hat{A}_n^0$ be a set of free Hamiltonians, and let $\mathcal{G}:=\{g_{\sigma_q}^{\gamma_q}\}_{q\in\mathcal{Q}}\subseteq\hat{A}_n$ be a subset of generators, where $\mathcal{Q}$ is a finite index set. Furthermore, set $\mathcal{G}':=\mathcal{F}\cup\mathcal{G}$. For $K\in\{0,1,2,\mathrm{om},=,\perp\}$, we define the sets
    \begin{align*}
        \mathcal{G}^K&:=\mathcal{G}\cap\hat{A}_n^K,\;\qquad\mathcal{G}'{}^K:=\mathcal{G}'\cap\hat{A}_n^K.
    \end{align*}
\end{definition}

The set $\mathcal{G}^K$ (resp. $\mathcal{G}'{}^K$) therefore contains the supplied elements from $\mathcal{G}$ (resp. $\mathcal{G}'$) corresponding to the appropriate subset of $\hat{A}_n$ introduced in Definition~\ref{definition:vector:spaces:A}. Since $\mathcal{F}\subseteq\hat{A}_n^0$, it holds that $\mathcal{G}'{}^0=\mathcal{G}^0\cup \mathcal{F}$, whereas $\mathcal{G}'{}^K=\mathcal{G}^K$ for all $K\in\{1,2,\mathrm{om},=,\perp\}$. These new sets will prove useful in the proofs below as well as the preprocessing step of the visual algorithm~\ref{alg:main:alg}.

{\begin{definition}\label{def:centralizing:and:co:centralizing:families}
    Let $\mathcal{F}:=\{X^{(\ell)}\}_{\ell\in\mathcal{L}}\subseteq\hat{A}_n^0$ be a non-empty set of free Hamiltonians, and let $\mathcal{G}:=\{g_{\sigma_q}^{\gamma_q}\}_{q\in\mathcal{Q}}\subseteq\hat{A}_n$ be a subset of generators, where $\mathcal{Q}$ is a finite index set. Then, we define the sets
    \begin{align*}
        \mathcal{G}_\mathcal{F}&:=\mathcal{G}\cap C_{\hat{A}_n}(\mathcal{F}),\;&\;\mathcal{G}_\mathcal{F}'&:=\mathcal{G}'\cap C_{\hat{A}_n}(\mathcal{F}),\;&\; \mathcal{G}_\mathrm{co}&:=\mathcal{G}\setminus\mathcal{G}_\mathcal{F},\;&\;\mathcal{G}_\mathrm{co}'&:=\mathcal{G}'\setminus\mathcal{G}_\mathcal{F}'.
    \end{align*}
    For every $K\in\{0,1,2,\mathrm{om},=,\perp\}$, we also define the sectors
    \begin{align*}
        \mathcal{G}_\mathcal{F}^K&:=\mathcal{G}^K\cap C_{\hat{A}_n}(\mathcal{F}),\;&\;\mathcal{G}_\mathcal{F}'{}^K&:=\mathcal{G}'{}^K\cap C_{\hat{A}_n}(\mathcal{F}),\;&\; \mathcal{G}_\mathrm{co}^K&:=\mathcal{G}^K\setminus\mathcal{G}_\mathcal{F},\;&\;\mathcal{G}_\mathrm{co}'{}^K&:=\mathcal{G}'{}^K\setminus\mathcal{G}_\mathcal{F}'.
    \end{align*}
    For subsets $A,B\subseteq\hat{A}_n$, the \emph{restricted centralizer} notation $C_A(B)$ refers to the set $A\cap C_{\hat{A}_n}(B)$. Moreover, we substitute a single free Hamiltonian $X$ for the set of free Hamiltonians $\mathcal{F}$ if $\mathcal{F}=\{X\}$ without writing the additional set brackets, thus writing $C_{\hat{A}_n}(X)$ instead of $C_{\hat{A}_n}(\{X\})$.
\end{definition}

Consequently, a generator $g_\sigma^\gamma\in \mathcal{G}$ belongs to $\mathcal{G}_\mathrm{co}$ precisely when it fails to commute with at least one free Hamiltonian in $\mathcal{F}$. Otherwise it belongs to $\mathcal{G}_\mathcal{F}$. Therefore, one concludes that the two sets $\mathcal{G}_\mathcal{F}$ and $\mathcal{G}_\mathrm{co}$ are disjoint. Membership of a generator $g_\sigma^\gamma$ in $\mathcal{G}_\mathcal{F}$, however, does not imply that this generator commutes with all elements in $\mathcal{G}$ or with every possible free Hamiltonian in $\hat{A}_n^0$.

Note that, in the definition above, it holds that {$\mathcal{G}'_\mathcal{F}=\mathcal{G}_\mathcal{F}\cup\mathcal{F}$}, {$\mathcal{G}_\mathcal{F}^K={\mathcal{G}'}_\mathcal{F}^K$ for all $K\in\{1,2,\mathrm{om},=,\perp\}$}, {${\mathcal{G}'_\mathcal{F}}^0=\mathcal{G}_\mathcal{F}^0\cup\mathcal{F}$}, while $\mathcal{G}_\mathrm{co}^K={\mathcal{G}'_\mathrm{co}}^K$ for all $K\in\{0,1,2,\mathrm{om},=,\perp\}$ because $\mathcal{G}_\mathrm{co}^0={\mathcal{G}'_\mathrm{co}}^0=\emptyset$.}

We must further define different sector families relevant for the constructions given in the sections below.

\begin{definition}\label{def:more:sectors}
    Let $\mathcal{F}:=\{X^{(\ell)}\}_{\ell\in\mathcal{L}}\subseteq\hat{A}_n^0$ be a non-empty set of free Hamiltonians, and let $\mathcal{G}:=\{g_{\sigma_q}^{\gamma_q}\}_{q\in\mathcal{Q}}\subseteq\hat{A}_n$ be a subset of generators, where $\mathcal{Q}$ is a finite index set. Then, we define the sets
    \begin{align*}
        C^{d>2}(\mathcal{F})&:=\{p\in C_{\hat{A}_n}(\mathcal{F})\;:\;\deg(p)>2\},\;&\; C^\perp(\mathcal{F})&:=C_{\hat{A}_n^\perp}(\mathcal{F}):=\hat{A}_n^\perp\cap C_{\hat{A}_n}(\mathcal{F}),\\
        \mathcal{G}_\mathcal{F}^{d>2}&:=\mathcal{G}\cap C^{d>2}(\mathcal{F}),\;&\; \mathcal{G}_\mathcal{F}^{\prime d>2}&:=\mathcal{G}'\cap C^{d>2}(\mathcal{F}).
    \end{align*}
\end{definition}

The set $C^{d>2}(\mathcal{F})$ is not a vector space. Indeed, two distinct polynomials $p,p'\in C^{d>2}(\mathcal{F})$ can agree in all terms with degree greater than two. However, $p-p'$ is non-trivial and has degree two or smaller, showing that $p-p'\notin C^{d>2}(\mathcal{F})$. Moreover, it holds that $\mathcal{G}_\mathcal{F}^\perp=\mathcal{G}\cap C^\perp(\mathcal{F})$ and $\mathcal{G}_\mathcal{F}^{\prime d>2}=\mathcal{G}_\mathcal{F}^{d>2}$, where the second identity holds because every element in $\mathcal{F}$ has degree at most two.

{We also define the space $\hat{A}_{n,\mathrm{co}}^K$, which will allow us to relate the main result of this work to the previous main result in~\cite{Bruschi:Xuereb:2024}.
\begin{definition}\label{def:hat:A:n:co}
    Let $\mathcal{F}:=\{X^{(\ell)}\}_{\ell\in\mathcal{L}}\subseteq\hat{A}_n^0$ be a non-empty set of free Hamiltonians. Then, for $K\in\{0,1,2,\mathrm{om},=,\perp\}$, we define the real subspace
    \begin{align*}
        \hat{A}_{n,\mathrm{co}}^K&:=\vspan*{g_\sigma^\gamma\in \mathcal{B}\cap \hat{A}_n^K\;:\; g_\sigma^\gamma\notin C_{\hat{A}_n}(\mathcal{F})}.
    \end{align*}
\end{definition}

It is easy to show that $\hat{A}_n^K=(\hat{A}_n^K\cap C_{\hat{A}_n}(\mathcal{F}))\oplus\hat{A}_{n,\mathrm{co}}^K$, which is left to the interested reader.}

\begin{definition}\label{def:G:extened}
    Let $\mathcal{F}:=\{X^{(\ell)}\}_{\ell\in\mathcal{L}}\subseteq\hat{A}_n^0$ be a non-empty set of free Hamiltonians, and let $\mathcal{G}:=\{g_{\sigma_q}^{\gamma_q}\}_{q\in\mathcal{Q}}\subseteq\hat{A}_n$ be a subset of generators, where $\mathcal{Q}$ is a finite index set. Then, we define the sets
    \begin{align*}
        \mathcal{G}_\mathrm{e}&:=\{g_+^\gamma,g_-^\gamma\;:\;g_\sigma^\gamma\in \mathcal{G}\}\setminus\{0\},\;\qquad\mathcal{G}_\mathrm{e}^K:=\mathcal{G}_\mathrm{e}\cap \hat{A}_n^K,
    \end{align*}
    for $K\in\{0,1,2,\mathrm{om},=,\perp\}$.
\end{definition}

This definition is motivated by the observation that for every $g_\sigma^\gamma\in \mathcal{G}_\mathrm{co}$, there exists a free Hamiltonian in the supplied set $\mathcal{F}$ such that $[X,g_\sigma^\gamma]=\kappa g_{-\sigma}^\gamma$ with $\kappa\in \R^*$. Thus, if such a generator $g_\sigma^\gamma$ and a free Hamiltonian $X$ belong to a Lie algebra $\g$, then $g_{-\sigma}^\gamma$ does also belong to $\g$.

\subsection{Preliminary analysis of special functions and multi-indices}
In this subsection, we introduce and study properties of the tools introduced above, such as the basic maps introduced in Definition~\ref{definition:basic:maps}, since they play a central role in the subsequent analysis.

\begin{proposition}\label{important:chi:map:proposition}
Let $X\in\hat{A}_n^0$ be non-zero and $\vec{X}\in\mathbb{R}^n$ the associated vector. Then: \setcounter{theoremcondition}{0}\conditionmark\label{cond:chi-properties:1} $\xmap{\vec{X}}:\R^{2n}\to\mathbb{R}$ is a \textit{linear} function, i.e., $\x{\vec{X}}{\mu\gamma+\mu'\gamma'}=\mu\x{\vec{X}}{\gamma}+\mu'\x{\vec{X}}{\gamma'}$ for all $\mu,\mu'\in\mathbb{R}$ and $\gamma,\gamma'\in\R^{2n}$; \conditionmark\label{cond:chi-properties:2}~$\x{\vec{X}}{\gamma^\dag}=-\x{\vec{X}}{\gamma}$, and therefore $\x{\vec{X}}{\gamma+\gamma^\dag}=0$ for all $\gamma\in\Np{2n}$; \conditionmark\label{cond:chi-properties:3} $\x{\vec{X}}{\tilde{\gamma}}=0$ for all $\tilde{\gamma}\in\N^{2n}_=$; \conditionmark\label{cond:chi-properties:4} $\x{\vec{X}}{\gamma+\tilde{\gamma}}=\x{\vec{X}}{\gamma}$ for all $\tilde{\gamma}\in\N^{2n}_=$ and $\gamma\in \Np{2n}$; \conditionmark\label{cond:chi-properties:5} Given the definition of $\iota_k,\tau_{k'}$, one has $\x{\iota_k}{\gamma}=\alpha_k-\beta_k$, and therefore $\x{\iota_k}{\tau_{k'}}=0$ for all $k,k'\in\{1,\ldots,n\}$; \conditionmark\label{cond:chi-properties:6} if $\x{\iota_k}{\gamma}=0$ for all $k\in\{1,\ldots,n\}$ it follows that $\gamma\in\N_=^{2n}$ and hence $\N_=^{2n}=\bigcap_k \operatorname{ker}(\xmap{\iota_k})$; \conditionmark\label{cond:chi-properties:7} the map $\chi_{(\cdot)}:\R^n\to(\Z^{2n})^*$ is a linear function, i.e., $\x{\mu\vec{X}+\mu'\Vec{X}'}{\cdot}=\mu\x{\vec{X}}{\cdot}+\mu'\x{\vec{X}'}{\cdot}$ for all $\mu,\mu'\in\R$ and $\vec{X},\vec{X}'\in\R^n$.
\end{proposition}

Here, the set $(\Z^{2n})^*$ denotes the space of all linear maps $f:\Z^{2n}\to \R$. This should not be confused with the sets $\R^*$ and $\C^*$ used earlier, which refer to the sets $\R\setminus\{0\}$ and $\C\setminus\{0\}$, respectively. Moreover, in~\conditionref{cond:chi-properties:1}, we consider the extension of $\xmap{\vec{X}}$ to $\R^{2n}$ mentioned after Definition~\ref{definition:basic:maps}, and in~\conditionref{cond:chi-properties:7}, the restriction of this extension to $\Z^{2n}$. In all remaining statements, we retain its original domain.

\begin{proof}
The proof of~\conditionref{cond:chi-properties:1} is straightforward, since $\x{\vec{X}}{\mu\gamma+\mu'\gamma'}=\sum_{k=1}^{n} x_k(\mu\alpha_k+\mu' \alpha_k'-\mu\beta_k-\mu'\beta_k')=\sum_{k=1}^{n} x_k(\mu\alpha_k-\mu\beta_k)+\sum_{k=1}^{n} x_k(\mu' \alpha_k'-\mu'\beta_k')=\mu\x{\vec{X}}{\gamma}+\mu'\x{\vec{X}}{\gamma'}$. This is clearly correct, even if $\mu,\mu'\in \R$ and $\gamma,\gamma'\in\R^{2n}$. The proof of~\conditionref{cond:chi-properties:2} is also immediate, since $\x{\vec{X}}{\gamma^\dag}=\sum_{k=1}^{n} x_k(\beta_k-\alpha_k)=-\sum_{k=1}^{n}x_k(\alpha_k-\beta_k)=-\x{\vec{X}}{\gamma}$. Together with the linearity shown in~\conditionref{cond:chi-properties:1}, this implies $0=\x{\vec{X}}{\gamma}-\x{\vec{X}}{\gamma}=\x{\vec{X}}{\gamma}+\x{\vec{X}}{\gamma^\dag}=\x{\vec{X}}{\gamma+\gamma^\dag}$. The proof of~\conditionref{cond:chi-properties:3} follows from the observation that$\x{\vec{X}}{\tilde{\gamma}}=\sum_{k=1}^{n} x_k(\tilde{\alpha}_k-\tilde{\alpha}_k)=0$ for all $\tilde{\gamma}\in\N_=^{2n}$. Furthermore, using~\conditionref{cond:chi-properties:1} and~\conditionref{cond:chi-properties:3}, we immediately obtain $\x{\vec{X}}{\gamma+\tilde{\gamma}}=\x{\vec{X}}{\gamma}+\x{\vec{X}}{\tilde{\gamma}}=\x{\vec{X}}{\gamma}$ which proves~\conditionref{cond:chi-properties:4}.  The proof of~\conditionref{cond:chi-properties:5} is an immediate consequence of the definitions of the quantities involved. To prove~\conditionref{cond:chi-properties:6}, we impose $\x{\iota_k}{\gamma}=0$ for all $k\in\{1,\ldots,n\}$. By virtue of~\conditionref{cond:chi-properties:5}, this implies $\alpha_k=\beta_k$ for all $k\in\{1,\ldots,n\}$, hence $\alpha=\beta$, and therefore, by definition, $\gamma\in\N_=^{2n}$. This also means that if $\gamma\in\operatorname{ker}(\xmap{\iota_k})$ for all $k\in\{1,\ldots,n\}$ then $\gamma$ is also an element of $\N_=^{2n}$, i.e., $\bigcap_k \operatorname{ker}(\xmap{\iota_k})\subseteq\N_=^{2n}$. However, point~\conditionref{cond:chi-properties:3} also shows the converse inclusion, namely $\N_=^{2n}\subseteq\bigcap_k \operatorname{ker}(\xmap{\iota_k})$. We conclude that $\N_=^{2n}=\cap_k \operatorname{ker}(\xmap{\iota_k})$ as claimed.
Finally, to verify the validity of claim~\conditionref{cond:chi-properties:7}, note that the proof of statement~\conditionref{cond:chi-properties:1} guarantees that $\chi$ maps real $n$-dimensional vectors to the space of linear maps from $\Z^{2n}$ to the real numbers. By the definition of $\chi$, one has $\x{\mu\vec{X}+\mu'\vec{X}'}{\gamma}=\sum_{k=1}^{n}(\mu x_k+\mu' x_k')(\alpha_k-\beta_k)=\mu\sum_{k=1}^{n} x_k(\alpha_k-\beta_k)+\mu'\sum_{k=1}^{n}x_k'(\alpha_k-\beta_k)=\mu\x{\Vec{X}}{\gamma}+\mu'\x{\vec{X}'}{\gamma}$ for any $\gamma\in\Z^{2n}$, which concludes the proof of claim~\conditionref{cond:chi-properties:7}.
\end{proof}

\begin{proposition}\label{important:gamma:h:map:proposition}
Let $\gamma,\gamma'\in\Np{2n}$. Then: \setcounter{theoremcondition}{0}\conditionmark\label{cond:gamma-properties:1} $\Gamma$ is symmetric, i.e., $\y{\gamma}{\gamma'}=\y{\gamma'}{\gamma}$; \conditionmark\label{cond:gamma-properties:2} $\Gamma$ is bilinear, i.e., $\y{\mu_1\gamma_1+\mu_2\gamma_2}{\mu_1'\gamma_1'+\mu_2'\gamma_2'}=\mu_1\mu_1'\y{\gamma_1}{\gamma_1'}+\mu_1\mu_2'\y{\gamma_1}{\gamma_2'}+\mu_2\mu_1'\y{\gamma_2}{\gamma_1'}+\mu_2\mu_2'\y{\gamma_2}{\gamma_2'}$ for all $\mu_1,\mu_2,\mu_1',\mu_2'\in\Np{}$; \conditionmark\label{cond:gamma-properties:3} $\y{\gamma}{\gamma}=0$ implies that $\gamma=0$ (in the vectorial sense); \conditionmark\label{cond:gamma-properties:4} $\y{\gamma}{\gamma^\dag}\in\N^{2n}_=$; \conditionmark\label{cond:gamma-properties:5} $\ydag{\gamma}{\gamma'}=\y{\gamma^\dag}{\gamma'{}^\dag}$.
\end{proposition}
\begin{proof}
Statements~\conditionref{cond:gamma-properties:1},~\conditionref{cond:gamma-properties:2}, and~\conditionref{cond:gamma-properties:5} follow directly from the definition of $\Gamma$. For~\conditionref{cond:gamma-properties:3}, assume that $\y{\gamma}{\gamma}=0$. By definition, this implies $\alpha_k^2=\beta_k^2=0$ for all $k\in\{1,\ldots,n\}$ and thus $\gamma=0$ as a vector. To prove~\conditionref{cond:gamma-properties:4}, we compute $\y{\gamma}{\gamma^\dag}=\gamma\circ\gamma^\dag=(\alpha\circ\beta,\beta\circ\alpha)=(\alpha\circ\beta,\alpha\circ\beta)\equiv(\tilde{\alpha},\tilde{\alpha})=\tilde{\gamma}\in\N^{2n}_=$, which establishes the claim.
\end{proof}

\begin{lemma}\label{obvious:lemma:first}
Consider a non-zero $X\in\hat{A}^0_n$. Let $g_\sigma^\gamma\in\hat{A}_n$ with $\gamma=(\alpha,\beta)\in\Np{2n}$. Then, \setcounter{theoremcondition}{0}\conditionmark\label{cond:free-commutators:1} $[i a^\dag_k a_k,g_{\sigma}^\gamma]=\sigma(\alpha_k-\beta_k)g_{-\sigma}^\gamma=\sigma\x{\iota_k}{\gamma}g_{-\sigma}^\gamma$, and $[i a^\dag_k a_k,g_{\sigma}^\gamma]=0$ if and only if $\alpha_k=\beta_k$; \conditionmark\label{cond:free-commutators:2}  $[X,g_\sigma^\gamma]=\sigma \x{\vec{X}}{\gamma}g_{-\sigma}^\gamma$; \conditionmark\label{cond:free-commutators:3} $[X,g_\sigma^\gamma]=0$ if and only if $\gamma\in\ker(\chi_{\vec{X}})$, and \conditionmark\label{cond:free-commutators:4} if $X,g_\sigma^\gamma\in\mathfrak{g}$, where $\mathfrak{g}$ is a Lie algebra, and $[X,g_\sigma^\gamma]\neq0$, then $g_{-\sigma}^\gamma\in\mathfrak{g}$.
\end{lemma}
\begin{proof}
To prove~\conditionref{cond:free-commutators:1}, we recall the argument underlying Theorem~25 of~\cite{Bruschi:Xuereb:2024}. The canonical commutation relations and the product rule in Lemma~\ref{lem:commutator-product-rule} imply that
\begin{align*}
    [a_k^\dag a_k,a^\gamma]=(\alpha_k-\beta_k)a^\gamma,\qquad [a_k^\dag a_k,(a^\gamma)^\dag]=-(\alpha_k-\beta_k)(a^\gamma)^\dag.
\end{align*}
The asserted commutator identity now follows from Equation~\eqref{eq:skew-generators} and the definition of $\xmap{\iota_k}$. The equivalence follows since $\alpha_k\neq\beta_k$ implies $g_{-\sigma}^\gamma\neq0$. The proof of~\conditionref{cond:free-commutators:2} is obtained from~\conditionref{cond:free-commutators:1} by employing the linearity of the map $\chi$ (see Proposition~\ref{important:chi:map:proposition}) and the bilinearity of the commutator. Now, let $g_\sigma^\gamma\in\hat{A}_n$ be such that $[X,g_\sigma^\gamma]=0$. For $\gamma>\gamma^\dag$, claim~\conditionref{cond:free-commutators:2} shows that $[X,g_\sigma^\gamma]=0$ if and only if $\x{\vec{X}}{\gamma}=0$, since in this case $g_{-\sigma}^\gamma\neq 0$. For $\gamma=\gamma^\dag\equiv\tilde{\gamma}$, one sees immediately that $\chi_{\vec{X}}(\tilde{\gamma})=0$ and hence $[X,g_\sigma^{\tilde{\gamma}}]=0$ holds for any $X$. This establishes claim~\conditionref{cond:free-commutators:3}; the detailed steps of this proof are straightforward and therefore omitted. Finally, claim~\conditionref{cond:free-commutators:4} is a direct consequence of~\conditionref{cond:free-commutators:2} and of the definition of Lie algebra: since $[X,g_\sigma^\gamma]=\sigma\x{\vec{X}}{\gamma}g_{-\sigma}^\gamma\neq 0$ and $\g$ is closed under commutators, it follows that $g_{-\sigma}^\gamma\in\g$.
\end{proof}

We note in passing that Lemma~\ref{obvious:lemma:first} provides slight extensions of similar results established in the literature~\cite{Bruschi:Xuereb:2024}. These statements are now adapted and refined to serve the purposes of the present work.

\begin{lemma}\label{gamma:decomposition:eq:neq}
    Let $\gamma\in\N_{\geq0}^{2n}$. Then there exists a unique decomposition $\gamma=\gamma^=+\gamma^\neq$, where $\gamma^=,\gamma^\neq\in\Np{2n}$ are defined by $S^\neq(\gamma^\neq)=S^\neq(\gamma)$, $S^=(\gamma^\neq)=\emptyset$, $S^\neq(\gamma^=)=\emptyset$, and $S^=(\gamma^=)=S^=(\gamma)$. Moreover, $S^0(\gamma^=)=S^0(\gamma)\cup S^\neq(\gamma)$, $S^0(\gamma^\neq)=S^0(\gamma)\cup S^=(\gamma)$, and $\gamma^=\circ\gamma^\neq=0$ (as a vector).
\end{lemma}
\begin{proof}
    Let $\gamma=\gamma^=+\gamma^\neq$ be as defined above. We know that $\alpha_k^==\beta_k^=$ for all $k\in\{1,\ldots,n\}$, since $S^\neq(\gamma^=)=\emptyset$. Furthermore, the sets $S^0(\gamma^=)$, $S^=(\gamma^=)$, and $S^\neq(\gamma^=)$ are pairwise disjoint and satisfy $S^0(\gamma^=)\cup S^=(\gamma^=)\cup S^\neq(\gamma^=)=\{1,\ldots,n\}$. Consequently, $S^0(\gamma^=)=\{1,\ldots,n\}\setminus(S^=(\gamma^=)\cup S^\neq(\gamma^=))=\{1,\ldots,n\}\setminus S^=(\gamma)=S^0(\gamma)\cup S^\neq(\gamma)$, where we used $S^=(\gamma^=)=S^=(\gamma)$ and $S^\neq(\gamma^=)=\emptyset$. Analogously, one finds $S^0(\gamma^\neq)=S^0(\gamma)\cup S^=(\gamma)$. 
    
    Let now $k\in S^=(\gamma)$. Then $k\in S^=(\gamma^=)$, since $S^=(\gamma)=S^=(\gamma^=)$, and $k\in S^0(\gamma^\neq)$, because the sets $S^0(\gamma^\neq)$, $S^=(\gamma^\neq)$, $S^\neq(\gamma^\neq)$ are pairwise disjoint, satisfy $S^0(\gamma^\neq)\cup S^=(\gamma^\neq)\cup S^\neq(\gamma^\neq) =\{1,\ldots,n\}$, and $S^=(\gamma^\neq)=\emptyset$. Therefore, $\alpha_k^=$, $\alpha_k^\neq$, and $\beta_k^\neq$ are uniquely determined by $\alpha_k^==\alpha_k$ and $\alpha_k^\neq=\beta_k^\neq=0$. Next, let $k\in S^\neq(\gamma)$. Analogously to the previous case, one has $k\in S^\neq(\gamma^\neq)$ and $k\in S^0(\gamma^=)$. Thus $\alpha_k^=$, $\alpha_k^\neq$, and $\beta_k^\neq$ are uniquely defined by $\alpha_k^==0$ and $\alpha_k^\neq=\alpha_k$, $\beta_k^\neq=\beta_k$. At last, let $k\in S^0(\gamma)$. Then, one must have $k\in S^0(\gamma^=)$ and $k\in S^0(\gamma^\neq)$. Consequently, $\alpha_k^=$, $\alpha_k^\neq$, and $\beta_k^\neq$ are uniquely defined by $\alpha_k^==0$ and $\alpha_k^\neq=\beta_k^\neq=0$. The observation $\gamma^=\circ\gamma^\neq=0$ follows directly from the observation $(S^=(\gamma^=)\cup S^\neq(\gamma^=))\cap(S^=(\gamma^\neq)\cup S^\neq(\gamma^\neq))=S^=(\gamma)\cap S^\neq(\gamma)=\emptyset$.
\end{proof}

The decomposition lemma above motivates the following definition.

\begin{definition}\label{def:gamma:gamma:eq:gamma:neq}
    Let $\gamma\in\N_{\geq0}^{2n}$. Then, we write $\gamma=\gamma^=+\gamma^\neq$, where the components $\gamma^=,\gamma^\neq\in\Np{2n}$ are defined by $S^\neq(\gamma^\neq)=S^\neq(\gamma)$, $S^=(\gamma^\neq)=\emptyset$, $S^\neq(\gamma^=)=\emptyset$, and $S^=(\gamma^=)=S^=(\gamma)$.
\end{definition}

\begin{lemma}\label{lemma:decomposition:generator:equal:unequal}
    Any generator $g_\sigma^\gamma\in\hat{A}_n$ can be written as $g_\sigma^\gamma=g_\sigma^{\gamma^\neq}a^{\gamma^=}=a^{\gamma^=}g_\sigma^{\gamma^\neq}$, where $\gamma=\gamma^=+\gamma^\neq$ is the unique decomposition introduced in Definition~\ref{def:gamma:gamma:eq:gamma:neq}.
\end{lemma}

\begin{proof}
    First, we notice that for any $g_\sigma^\gamma\in\hat{A}_n$, there exists a unique decomposition $\gamma=\gamma^=+\gamma^\neq$ defined by the requirements $S^\neq(\gamma^\neq)=S^\neq(\gamma)$, $S^=(\gamma^\neq)=\emptyset$, $S^\neq(\gamma^=)=\emptyset$, and $S^=(\gamma^=)=S^=(\gamma)$, due to Lemma~\ref{gamma:decomposition:eq:neq}. We can now compute
    \begin{align*}
        g_\sigma^{\gamma^\neq}a^{\gamma^=}&=\lambda_\sigma\left(\prod_{k=1}^n\left(a_k^\dag\right)^{\beta_k^\neq}a_k^{\alpha_k^\neq}+\sigma\prod_{k=1}^n\left(a_k^\dag\right)^{\alpha_k^\neq}a_k^{\beta_k^\neq}\right)\prod_{k=1}^n\left(a_k^\dag\right)^{\alpha_k^=}a_k^{\beta_k^=}\\
        &=\lambda_\sigma\left(\prod_{k\in S^\neq(\gamma)}\left(a_k^\dag\right)^{\beta_k}a_k^{\alpha_k}+\sigma\prod_{k\in S^\neq(\gamma)}\left(a_k^\dag\right)^{\alpha_k}a_k^{\beta_k}\right)\prod_{k\in S^=(\gamma)}\left(a_k^\dag\right)^{\alpha_k}a_k^{\alpha_k},
    \end{align*}
    where $\lambda_+:=i$ and $\lambda_-:=1$. Here, we used the fact that $S^=(\gamma^\neq)=\emptyset=S^\neq(\gamma^=)$ which implies $\alpha_k^\neq=\alpha_k$ and $\beta_k^\neq=\beta_k$ for all $k\in S^\neq(\gamma^\neq)=S^\neq(\gamma)$, as well as $\alpha_q^==\alpha_q=\beta_q=\beta_q^=$ for all $q\in S^=(\gamma^=)=S^=(\gamma)$. For all other indices $p\in S^0(\gamma^\neq)\cup S^=(\gamma^\neq)$ and $p'\in S^0(\gamma^=)\cup S^\neq(\gamma^=)$, one has $\alpha_p^\neq=\beta_p^\neq=0$ and $\alpha_{p'}^==\beta_{p'}^==0$. Since $(a_l^\dag)^0=a_l^0=1$ and $S^=(\gamma)\cap S^\neq(\gamma)=\emptyset$, it follows from the usual canonical commutation relation of the creation and annihilation operators that
    \begin{align*}
        g_\sigma^{\gamma^\neq}a^{\gamma^=}&=\lambda_\sigma\left(\prod_{k=1}^n\left(a_k^\dag\right)^{\beta_k}a_k^{\alpha_k}+\sigma\prod_{k=1}^n\left(a_k^\dag\right)^{\alpha_k}a_k^{\beta_k}\right)=g_\sigma^\gamma.
    \end{align*}
    Furthermore, $g_\sigma^{\gamma^\neq}a^{\gamma^=}=a^{\gamma^=}g_\sigma^{\gamma^\neq}$, since $g_\sigma^{\gamma^\neq}$ and $a^{\gamma^=}$ have no modes in common and therefore commute.
\end{proof}

In the following, we will always implicitly assume that any such factorization of a generator $g_\sigma^{\gamma^\neq+\gamma^=}=g_\sigma^{\gamma^\neq}a^{\gamma^=}$ is taken to be the unique decomposition given in Lemma~\ref{lemma:decomposition:generator:equal:unequal}. Whenever such an identity does not hold, we will explicitly comment on this to avoid confusion.

This lemma motivates the following definition of abelian Lie algebras for a given set of generators.
\begin{definition}\label{def:abelian:lie:algebras}
    Let $\mathcal{G}=\{g_{\sigma_p}^{\gamma_p}\},p\in\mathcal{P}\subseteq\hat{A}_n$ be a set of generators, let $K\in\{0,1,2,\mathrm{om},=,\perp\}$, and $k\in\N_{\geq0}$. Then we define the following abelian Lie algebras
    \begin{align*}
        \mathfrak{a}_{\mathcal{G}}:=\langle\{2ia^{\gamma^=_p}a^{\gamma^=_{p'}}\;:\;g_{\sigma_p}^{\gamma^\neq_p}a^{\gamma^=_p}\in\mathcal{G}\;\forall p,p'\in\mathcal{P}\}\rangle_\mathrm{Lie},\qquad\text{and}\qquad\mathfrak{a}^K_{k}:=\langle\{2i(a^{\gamma^=})^k\;:\;g_\sigma^{\gamma^\neq}a^{\gamma^=}\in\mathcal{G}^K\}\rangle_\mathrm{Lie},
    \end{align*}
    where $g_\sigma^\gamma=g_\sigma^{\gamma^\neq}a^{\gamma^=}\in\mathcal{G}$ is the unique decomposition provided by virtue of Lemma~\ref{lemma:decomposition:generator:equal:unequal}.
\end{definition}

The spanning elements $2ia^{\gamma^=_p}a^{\gamma^=_{p'}}$ (resp. $2i(a^{\gamma^=})^k$) of $\mathfrak{a}_{\mathcal{G}}$ (resp. $\mathfrak{a}^K_{k}$) in Definition~\ref{def:abelian:lie:algebras} commute pairwise by Lemma~\ref{lemma:diagonal:monomials:commute} and the product rule in Lemma~\ref{lem:commutator-product-rule}, since each is a scalar multiple of a product of diagonal normal-ordered monomials, making these spaces commutative Lie algebras under the commutator bracket. These abelian Lie algebras will be important for the exact Lie algebras generated by elements from the sets $\mathcal{G}^1$ and $\mathcal{G}^\mathrm{om}$ (see for example Proposition~\ref{consideration:03} or~\ref{consideration:05}). Before proceeding, it is therefore useful to isolate the $a^{\gamma^=}$  and $g_\sigma^{\gamma^\neq}$ components systematically. The next definition formalizes this separation by assigning to each generator in $\mathcal{G}$ the associated multi-indices $\gamma^=$ and $\gamma^\neq$ arising from the unique decomposition given in Lemma~\ref{lemma:decomposition:generator:equal:unequal}.
\begin{definition}\label{def:M:equal}
    Let $\mathcal{G}\subseteq\hat{A}_n$ be a set of generators. We define the sets
    \begin{align*}
        \mathcal{M}^=(\mathcal{G}):=\{\tilde{\gamma}\;:\;g_\sigma^\gamma=g_\sigma^{\gamma^\neq}a^{\tilde{\gamma}}\in\mathcal{G}\}\qquad\text{and}\qquad\mathcal{M}^\neq(\mathcal{G}):=\{{\gamma}^\neq\;:\;g_\sigma^\gamma=g_\sigma^{\gamma^\neq}a^{\tilde{\gamma}}\in\mathcal{G}\},
    \end{align*}
    where $g_\sigma^\gamma=g_\sigma^{\gamma^\neq}a^{\tilde{\gamma}}\in\mathcal{G}$ is the unique decomposition from Lemma~\ref{lemma:decomposition:generator:equal:unequal}.

    Moreover, we define the set
    \begin{align*}
        \mathcal{M}_2^=(\mathcal{G}):=\left\{\tilde{\gamma}+\tilde{\gamma}'-\tau(S)\;:\;\tilde{\gamma},\tilde{\gamma}'\in\mathcal{M}^=(\mathcal{G}),\;S\in\mathcal{I}(\tilde{\gamma}+\tilde{\gamma}')\right\},
    \end{align*}
    where $\mathcal{I}(\tilde{\gamma}+\tilde{\gamma}')$ is the set of all multisets $S$ such that $\tilde{\gamma}+\tilde{\gamma}'-\tau(S)\in\N_=^{2n}$.
\end{definition}

\subsection{\texorpdfstring{The degree-based equivalence relation $\upto{d}$}{The degree-based equivalence relation at degree d}}
In this subsection, we review the degree-based equivalence relation $\upto{d}$, introduced in~\cite{Bruschi:Xuereb:2024}, and collect several auxiliary results that will be used in the following sections. The relation $\upto{d}$ allows us to compare elements from $\hat{A}_n$ up to terms of degree strictly smaller than a prescribed threshold $d$, which is useful when working with nested commutators and degree estimates. To be precise, let $x,y\in\hat{A}_n$. Then,
\begin{align*}
   x\upto{d}y \quad \textrm{if} \quad \deg(x-y)<d.
\end{align*} 
This relation is defined analogously for elements from the complex Weyl algebra $A_n$, or, in fact, any polynomial ring.

\begin{proposition}\label{prop:xyuptod:dleqgdegx:degx:degy}
    Let $x,y\in \hat{A}_n$ with $x\upto{d}y$ for some $d\in\N_{\geq0}$. If $\deg(x)\geq d$, then $\deg(x)=\deg(y)$. Moreover, if $d=0$, one has $x=y$.
\end{proposition}

\begin{proof}
    Suppose that $x\upto{d} y$ and $\deg(x)\geq d$.  We can now write $x=y+r$, for a suitable $r\in \hat{A}_n$. By definition of the equivalence relation $\upto{d}$, one has $\deg(x-y)=\deg(r)<d$ and hence $\deg(r)< d\leq \deg(x)$. It follows that $\deg(y)=\deg(x-r)=\deg(x)$, since $\deg(p_1+p_2)=\max\{\deg(p_1),\deg(p_2)\}$ if $\deg(p_1)\neq\deg(p_2)$~\cite{Einsiedler:2026}. 

    For the second claim, assume in addition that $x\upto{0}y$. Then, by definition, $\deg(x-y)<0$. The only polynomial whose degree is strictly smaller than zero is, by definition, the zero polynomial. Hence $x-y=0$, and therefore $x=y$.
\end{proof}

\begin{lemma}\label{Lemma:Commutator:Equivalence:Help:1}
	Let $x_\pm,y_\pm\in\hat{A}_n$ with $\deg(x_\pm)=d$, and assume $x_\pm\simeq_f y_\pm$ with $f\leq d$. Then, for all $\sigma,\sigma'\in\{\pm\}$, one has
	\begin{align*}
		[x_\sigma,x_{\sigma'}]\simeq_{f_1} [y_\sigma,y_{\sigma'}],\quad\text{and}\quad [x_\sigma,[x_+,x_-]]\simeq_{f_2} [y_\sigma,[y_+,y_-]],
	\end{align*}
	where $f_1=d+f-2$ and $f_2=2d+f-4$.
\end{lemma}
	
\begin{proof}
	The assumption $x_\sigma\simeq_fy_\sigma$ implies $\deg(x_\sigma-y_\sigma)<f\leq d$, by the definition of the equivalence relation $\upto{d}$. It follows that one can write $x_\sigma=y_\sigma+r_\sigma$, where $\deg(r_\sigma)<f\leq d$. This allows us to conclude that 
    \begin{align*}
        \deg(y_\sigma)&=\deg(x_\sigma-r_\sigma)\leq \max\{\deg(x_\sigma),\deg(r_\sigma)\}\leq \max\{d,f-1\}\leq\max\{d,d-1\}=d.
    \end{align*}
    Similarly, one has
    \begin{align*}
        \deg(x_\sigma)&=d=\deg(y_\sigma+r_\sigma)\leq \max\{\deg(y_\sigma),\deg(r_\sigma)\}\leq \max\{\deg(y_\sigma),f-1\}\leq \max\{\deg(y_\sigma),d-1\}.
    \end{align*}
    Therefore, $\deg(y_\sigma)\geq d$. Combining these two estimates ($d\leq \deg(y_\sigma)\leq d$), we obtain $\deg(x_\sigma)=\deg(y_\sigma)=d\geq f$. We can now estimate the degree of the difference of the commutators:
	\begin{align*}
		&\deg\left(\left[x_\sigma,x_{\sigma'}\right]-\left[y_\sigma,y_{\sigma'}\right]\right)=\deg\left([y_\sigma,r_{\sigma'}]+[r_\sigma,y_{\sigma'}]+[r_\sigma,r_{\sigma'}]\right)\\
		&\quad\quad\quad\leq\max\left\{\deg(y_\sigma)+\deg(r_{\sigma'})-2,\deg(r_\sigma)+\deg(y_{\sigma'})-2,\deg(r_\sigma)+\deg(r_{\sigma'})-2\right\}\\
		&\quad\quad\quad<d+f-2=: f_1,
	\end{align*}
    where we used Lemma~\ref{lemma:weyl-degree}. Thus, $[x_\sigma,x_{\sigma'}]\upto{f_1}[y_\sigma,y_{\sigma'}]$.
    Similarly, one has $[x_+,x_-]=[y_+,y_-]+r$, for some $r\in\hat{A}_n$ with $\deg(r)<f_1$. We then compute analogously:
	\begin{align*}
		&\deg\left([x_\sigma,[x_+,x_-]]-[y_\sigma,[y_+,y_-]]\right)=\deg\left([y_\sigma,r]+[r_\sigma,[y_+,y_-]]+[r_\sigma,r]\right)\\
		&\quad\quad\quad\leq \max\left\{\deg(y_\sigma)+\deg(r)-2,\deg(r_\sigma)+\deg([y_+,y_-])-2,\deg(r_\sigma)+\deg(r)-2\right\}\\
		&\quad\quad\quad<2d+f-4=: f_2,
	\end{align*}
    and consequently $[x_\sigma,[x_+,x_-]]\simeq_{f_2} [y_\sigma,[y_+,y_-]]$. 
\end{proof}

\begin{lemma}\label{Lemma:Commutator:Equivalence:Help:2}
	Let $x_1,x_2,y_1,y_2\in \hat{A}_n$ with $x_1\upto{d}x_2$, $y_1\upto{f}y_2$, such that  $\deg(x_2)\leq d$ and $\deg(y_2)\leq f$. Then, one has $[x_1,y_1]\upto{g}[x_2,y_2]$ with $g:=d+f-2$.
\end{lemma}

\begin{proof}
    The proof is similar to that of Lemma~\ref{Lemma:Commutator:Equivalence:Help:1}. The assumptions $x_1\upto{d}x_2$ and $y_1\upto{f}y_2$ allow us to write $x_1=x_2+r$ and $y_1=y_2+s$, where $r,s\in\hat{A}_n$ satisfy $\deg(r)<d$ and $\deg(s)<f$. Using the bounds $\deg(x_2)\leq d$ and $\deg(y_2)\leq f$ allows us to compute:
    \begin{align*}
        \deg([x_1,y_1]-[x_2,y_2])&=\deg([x_2,s]+[r,y_2]+[r,s])\\
        &\leq\max\{\deg(x_2)+\deg(s)-2,\deg(r)+\deg(y_2)-2,\deg(r)+\deg(s)-2\}
        < d+f-2,
    \end{align*}
    which concludes this proof once we set $g:=d+f-2$.
\end{proof}

\begin{lemma}\label{Lemma:Commutator:Equivalence:Help:3}
	Let $x,y,z\in \hat{A}_n$ with $x\upto{d}z$ and $y\neq 0$. Then, one has $[x,y]\upto{f}[z,y]$ with $f:=d+\deg(y)-2$.
\end{lemma}

\begin{proof}
    Suppose $x\upto{d}z$, i.e., $\deg(x-z)<d$. Then there exists some $r\in\hat{A}_n$ such that $x=z+r$ and $\deg(r)<d$. Consequently, by Lemma~\ref{lemma:weyl-degree}~\conditionref{cond:weyl-degree:commutator}, one has
    \begin{align*}
        \deg([z,y]-[x,y])=\deg([r,y])\leq\deg(r)+\deg(y)-2<d+\deg(y)-2
    \end{align*}
    and therefore $[x,y]\upto{f}[z,y]$ with $f=d+\deg(y)-2$.
\end{proof}

\subsection{Properties of the projection map \texorpdfstring{$\Pi$}{Pi}}

In this subsection we investigate structural properties of the projection map $\Pi$, introduced in Definition~\ref{definition:index:sets:extended:1}. The map $\Pi$ plays a key role in organising subsets of $\hat{A}_n$ into canonical representatives of their generator components. In particular, $\Pi$ extracts from an arbitrary subset those basis elements $g_\sigma^\gamma$ that appear with non-zero overlap to a particular given element (or set of elements), allowing us to identify the relevant generators for computing commutators.

\begin{lemma}\label{lem:first:properties:of:Pi:projector}
    Let $A\subseteq\hat{A}_n$. Then $\Pi(A)=A$ if and only if $A$ is a set of generators. Moreover, for any subset $B\subseteq\hat{A}_n$, one has  $\Pi(\Pi(B))=\Pi(B)$.
\end{lemma}

This lemma confirms that Definition~\ref{definition:index:sets:extended:2} is indeed a natural extension of Definition~\ref{definition:index:sets:2}, since any set of generators $\mathcal{G}$ satisfies $\Pi(\mathcal{G})=\mathcal{G}$. Together with Lemma~\ref{obvious:lemma:first}, Definition~\ref{definition:index:sets:extended:2} allows us to interpret, for a given set of generators $\mathcal{G}$, the extended set $\mathcal{G}_\mathrm{e}$ as $\mathcal{G}_\mathrm{e}=\mathcal{G}\cup\Pi([\hat{A}_n^0,\mathcal{G}])$, i.e., the set of all generators appearing either in $\mathcal{G}$ itself or in its first commutators with $\hat{A}_n^0$.

\begin{proof}
    Let $A=\{g_{\sigma_p}^{\gamma_p}\}_{p\in\mathcal{P}}\subseteq\hat{A}_n$ be a set of generators for some index-set $\mathcal{P}$. For any pair of elements $g_{\sigma'}^{\gamma'}\in A$ and $g_\sigma^\gamma\in\hat{A}_n$ that satisfy $\langle g_\sigma^\gamma|g_{\sigma'}^{\gamma'}\rangle\neq 0$ it follows that they also must, by definition, satisfy $\sigma=\sigma'$ and $\gamma=\gamma'$, i.e., $g_\sigma^\gamma=g_{\sigma'}^{\gamma'}$. Thus $\Pi(A)=A$ whenever $A$ is a set of generators.

    Conversely, suppose $\Pi(A)=A$. This implies that for any $m\in A$ there exists a generator $g_{\sigma'}^{\gamma'}\in\Pi(A)$ such that $m=g_{\sigma'}^{\gamma'}$. Thus $A$ consists entirely of individual generators and is therefore a set of generators. The idempotence $\Pi(\Pi(B))=\Pi(B)$ immediately follows from the observation that $\Pi(B)$ is itself a set of generators. 
\end{proof}

\begin{lemma}\label{lemma:Smax:Smin:properties}
    Let $\mathcal{G}=\{g_{\sigma_p}^{\gamma_p}\}_{p\in\mathcal{P}}\subseteq\hat{A}_n$ be a set of generators such that $\Pi(\mathcal{G})$ is finite, and recall $\mathcal{G}_\text{e}:=\{g_\sigma^\gamma,g_{-\sigma}^\gamma:g_\sigma^\gamma\in\mathcal{G}\}\setminus\{0\}$. Then the following statements hold: \setcounter{theoremcondition}{0}\conditionmark\label{cond:index-properties:1} $\Smax{K}{\mathcal{G}}\cap\Smin{K'}{\mathcal{G}}=\emptyset$ for all $K,K'\in\{0,=,\neq\}$ with $K\neq K'$; \conditionmark\label{cond:index-properties:2}~$\Smax{\neq}{\mathcal{G}}\cup\Smin{0,=}{\mathcal{G}}=\{1,\ldots,n\}$; \conditionmark\label{cond:index-properties:3} One has $\Smax{K}{\mathcal{G}}=\Smax{K}{\mathcal{G}_\text{e}}$ and $\Smin{K}{\mathcal{G}}=\Smin{K}{\mathcal{G}_\text{e}}$ for each $K\in\{0,=,\neq\}$.
\end{lemma}

\begin{proof}
    The proof of~\conditionref{cond:index-properties:1} can be obtained via contraposition. Hence, assume that $\Smax{K}{\mathcal{G}}\cap\Smin{K'}{\mathcal{G}}\neq \emptyset$. Then, there exists some $k\in\{1,\ldots,n\}$ such that $k\in S^{K'}(\gamma)$ for all $g_\sigma^\gamma\in \mathcal{G}$ and moreover  $k\in S^K(\gamma')$ for at least one generator $g_{\sigma'}^{\gamma'}\in\mathcal{G}$. In particular, $k\in S^{K'}(\gamma')\cap S^K(\gamma')$. For $K\neq K'$, the sets $S^K(\gamma')$ and $S^{K'}(\gamma')$ are disjoint by definition,  which yields a contradiction. Therefore, $\Smax{K}{\mathcal{G}}\cap\Smin{K'}{\mathcal{G}}=\emptyset$.

    To prove claim~\conditionref{cond:index-properties:2}, we start by observing that $\Smax{\neq}{\mathcal{G}}\cup\Smin{0,=}{\mathcal{G}}\subseteq\{1,\ldots,n\}$ is trivially true. Let therefore now $k\in\{1,\ldots,n\}$. Then, either there exists a generator $g_\sigma^\gamma\in\mathcal{G}$ such that $\alpha_k\neq \beta_k$, i.e., $k\in S^\neq(\gamma)$ for some $g_\sigma^\gamma\in\mathcal{G}$, or for every generator $g_\sigma^\gamma\in\mathcal{G}$, one has $\alpha_k=\beta_k$, i.e., $k\in S^0(\gamma)\cup S^=(\gamma)$ for all $g_\sigma^\gamma\in\mathcal{G}$. In the first case, one has $k\in \Smax{\neq}{\mathcal{G}}$, while in the second case, $k\in \bigcap_{g_\sigma^\gamma\in\mathcal{G}}(S^0(\gamma)\cup S^=(\gamma))=\Smin{0,=}{\mathcal{G}}$. Consequently $k\in \Smax{\neq}{\mathcal{G}}\cup\Smin{0,=}{\mathcal{G}}$ for every $k\in\{1,\ldots,n\}$. Therefore,  $\Smax{\neq}{\mathcal{G}}\cup\Smin{0,=}{\mathcal{G}}=\{1,\ldots,n\}$.

    The assertion in~\conditionref{cond:index-properties:3} follows immediately from the fact that the sets $S^K(\gamma)$ depend only on the multi-index $\gamma$, and not on the sign label $\sigma$.
\end{proof}

\begin{proposition}\label{prop:projection:of:sum:vectorspaces:projection:of:individual:sets}
    The projection map $\Pi$ is compatible with the set-theoretic union. That is, for any two subsets $A,B\subseteq\hat{A}_n$, one has $\Pi(A\cup B)=\Pi(A)\cup \Pi(B)$. Moreover, if $A,B\subseteq\hat{A}_n$ are two subspaces, then $\Pi$ is also compatible with the algebraic sum of those two spaces,\footnote{Recall that the sum of two vector subspaces $V,W$ of a vector space $X$ is defined by $V+W:=\{v+w\;:\;v\in V,w\in W\}$~\cite{Fischer:2005}. We call this sum a direct sum if $V\cap W=\{0\}$ and write $V\oplus W$ instead~\cite{Fischer:2005}.} i.e., $\Pi(A+B)=\Pi(A)\cup \Pi(B)$.
\end{proposition}

It is important to remark that the projection map $\Pi$ is not compatible with intersections. Indeed, for two sets $A,B\subseteq \hat{A}_n$, the set $\Pi(A\cap B)$ may be empty even when $\Pi(A)\cap\Pi(B)\neq\emptyset$. For instance, for $A=\{g_+^{(0,0)}+g_+^{(\iota_1,0)}\}$ and $B=\{g_+^{(0,0)}\}$, one has $A\cap B=\emptyset$, while both sets have non-trivial projections $\Pi(A)$ and $\Pi(B)$. In general, only the inclusion $\Pi(A\cap B)\subseteq \Pi(A)\cap\Pi(B)$ holds.

\begin{proof}
    Let $g_\sigma^\gamma \in \Pi(A)\cup \Pi(B)$. Then $g_\sigma^\gamma$ must at least be an element of $\Pi(A)$ or $\Pi(B)$. In principle it can also be an element of both. In the first case, there exists a polynomial $p\in A$ such that $\langle p|g_\sigma^\gamma\rangle\neq 0$, and in the second case there exists a polynomial $p'\in B$ such that $\langle p'|g_\sigma^\gamma\rangle\neq 0$. Let now $p'':= p$ in the former case and $p'':= p'$ in the latter case. Since $p''\in A\cup B$, one has that $\langle p''|g_\sigma^\gamma\rangle\neq 0$ , which shows that $g_\sigma^\gamma\in \Pi(A\cup B)$. Therefore, $\Pi(A)\cup \Pi(B)\subseteq \Pi(A\cup B)$.

    To show that $\Pi(A)\cup \Pi(B)\supseteq \Pi(A\cup B)$ holds, assume that $g_\sigma^\gamma\in \Pi(A\cup B)$. Then, there exists a $p''\in A\cup B$ such that $\langle p''|g_\sigma^\gamma\rangle\neq 0$. Since $p''\in A$ or $p''\in B$ it follows that $g_\sigma^\gamma\in \Pi(A)$ or $g_\sigma^\gamma\in \Pi(B)$. Thus, $g_\sigma^\gamma\in \Pi(A)\cup \Pi(B)$, and hence, $\Pi(A\cup B)=\Pi(A)\cup\Pi( B)$.

    Let us move on to the second claim and suppose $A,B\subseteq \hat{A}_n$ are two vector subspaces. We begin by assuming that $g_\sigma^\gamma\in \Pi(A+B)$. This implies that there exists a polynomial $p''\in A+B$, or equivalently a $p\in A$ and $p'\in B$ such that $p''=p+p'$ with $\langle p''|g_\sigma^\gamma\rangle=\langle p|g_\sigma^\gamma\rangle+\langle p'|g_\sigma^\gamma\rangle\neq 0$. Thus at least one of the two summands $\langle p|g_\sigma^\gamma\rangle$ and $\langle p'|g_\sigma^\gamma\rangle$ is non-zero, implying that either $g_\sigma^\gamma\in \Pi(A)$ or $g_\sigma^\gamma\in \Pi(B)$. Hence $\Pi(A+B)\subseteq \Pi(A)\cup \Pi(B)$.
    
    On the other hand, let $g_\sigma^\gamma\in \Pi(A)\cup \Pi(B)$. Then there exist either a $p\in A$ with $\langle p|g_\sigma^\gamma\rangle\neq 0$ or a $p'\in B$ with $\langle p'|g_\sigma^\gamma\rangle\neq 0$. In the former case, one has $p=p+0\in A+B$, and in the latter case, one has $p'=0+p'\in A+B$.
    Thus, in either case, $g_\sigma^\gamma\in \Pi(A+B)$. Consequently, $\Pi(A+B)=\Pi(A)\cup\Pi(B)$.
\end{proof}

\begin{lemma}\label{lem:single:to:multiple:set:condition}
    Let $\mathcal{G}_1,\mathcal{G}_2\subseteq\hat{A}_n$ be two arbitrary sets such that $S^K(\gamma)\subseteq S^{K'}(\gamma')$ for all $g_\sigma^\gamma\in\Pi(\mathcal{G}_1)$ and $g_{\sigma'}^{\gamma'}\in\Pi(\mathcal{G}_2)$, for some fixed $K,K'\in\{0,\neq,=\}$. Then, one has $\Smax{K}{\mathcal{G}_1}\subseteq \Smin{K'}{\mathcal{G}_2}$.
\end{lemma}

\begin{proof}
    Let $g_\sigma^\gamma\in\Pi(\mathcal{G}_1)$ and $g_{\sigma'}^{\gamma'}\in\Pi(\mathcal{G}_2)$ be arbitrary. By assumption, $S^K(\gamma)\subseteq S^{K'}(\gamma')$ for every such pair and a fixed $K,K'\in\{0,\neq,=\}$. This implies that
    \begin{align*}
        \bigcup_{g_\sigma^\gamma\in\Pi(\mathcal{G}_1)}S^K(\gamma)\subseteq S^{K'}(\gamma')\quad\text{for all }g_{\sigma'}^{\gamma'}\in\Pi(\mathcal{G}_2).
    \end{align*}
    Using Definition~\ref{definition:index:sets:extended:2} of the sets $\Smax{K}{\cdot}$ and $\Smin{K'}{\cdot}$, one concludes that
    \begin{align*}
        \bigcup_{g_\sigma^\gamma\in\Pi(\mathcal{G}_1)}S^K(\gamma)=\Smax{K}{\mathcal{G}_1}\subseteq\bigcap_{g_{\sigma'}^{\gamma'}\in\Pi(\mathcal{G}_2)}S^{K'}(\gamma')=\Smin{K'}{\mathcal{G}_2}.
    \end{align*}
    This completes the proof.
\end{proof}

\begin{lemma}\label{lem:single:to:multiple:set:condition:second}
    Let $\mathcal{G}_1,\mathcal{G}_2\subseteq\hat{A}_n$ be two arbitrary sets such that $S^K(\gamma)\cap S^{K'}(\hat{\gamma})=\emptyset$ for all $g_\sigma^\gamma\in \Pi(\mathcal{G}_1)$ and $g_{\hat{\sigma}}^{\hat{\gamma}}\in \Pi(\mathcal{G}_2)$, for a particular pair $K,K'\in\{0,=,\neq\}$. Then, one has $\Smax{K}{\Pi(\mathcal{G}_1)}\cap\Smax{K'}{\Pi(\mathcal{G}_2)}=\emptyset$.
\end{lemma}

\begin{proof}
    We argue by contraposition. Suppose $\Smax{K}{\Pi(\mathcal{G}_1)}\cap\Smax{K'}{\Pi(\mathcal{G}_2)}\neq\emptyset$. Then there exists an index $k\in \Smax{K}{\Pi(\mathcal{G}_1)}\cap\Smax{K'}{\Pi(\mathcal{G}_2)}$. Consequently, there exist two generators $g_\sigma^\gamma\in \Pi(\mathcal{G}_1)$ and $g_{\hat{\sigma}}^{\hat{\gamma}}\in \Pi(\mathcal{G}_2)$ such that $k\in S^K(\gamma)$ and $k\in S^{K'}(\hat{\gamma})$. Therefore, $k\in S^K(\gamma)\cap S^{K'}(\hat{\gamma})$ for at least one pair of generators $g_\sigma^\gamma\in \Pi(\mathcal{G}_1)$ and $g_{\hat{\sigma}}^{\hat{\gamma}}\in \Pi(\mathcal{G}_2)$, contradicting the assumption that $S^K(\gamma)\cap S^{K'}(\hat{\gamma})=\emptyset$ for all $g_\sigma^\gamma\in \Pi(\mathcal{G}_1)$ and $g_{\hat{\sigma}}^{\hat{\gamma}}\in \Pi(\mathcal{G}_2)$.
\end{proof}

\begin{corollary}\label{cor:single:to:multiple:set:condition:third}
    Let $\mathcal{G}_1,\mathcal{G}_2\subseteq\hat{A}_n$ be two sets such that $S^\neq(\gamma)\cap (S^=(\hat{\gamma})\cup S^\neq(\hat{\gamma}))=\emptyset$ and $S^\neq(\hat{\gamma})\cap (S^=(\gamma)\cup S^\neq(\gamma))=\emptyset$ for all $g_\sigma^\gamma\in \Pi(\mathcal{G}_1)$ and $g_{\hat{\sigma}}^{\hat{\gamma}}\in \Pi(\mathcal{G}_2)$. Then, $\Smax{\neq}{\Pi(\mathcal{G}_1)}\subseteq\Smin{0}{\Pi(\mathcal{G}_2)}$ and $\Smax{\neq}{\Pi(\mathcal{G}_2)}\subseteq\Smin{0}{\Pi(\mathcal{G}_1)}$.   
\end{corollary}

\begin{proof}
    Assume $\mathcal{G}_1,\mathcal{G}_2\subseteq\hat{A}_n$ satisfy the two disjointness conditions $S^\neq(\gamma)\cap (S^=(\hat{\gamma})\cup S^\neq(\hat{\gamma}))=\emptyset$ and $S^\neq(\hat{\gamma})\cap (S^=(\gamma)\cup S^\neq(\gamma))=\emptyset$ for all $g_\sigma^\gamma\in \Pi(\mathcal{G}_1)$ and $g_{\hat{\sigma}}^{\hat{\gamma}}\in \Pi(\mathcal{G}_2)$. We then recall that, by definition, given any multi-index $\gamma'\in \Np{2n}$, the set $\{1,\ldots,n\}$ is the disjoint union of the three sets $S^0(\gamma')$, $S^=(\gamma')$, and $S^\neq (\gamma')$. Hence, the disjointness conditions imply  $S^\neq(\gamma)\subseteq S^0(\hat{\gamma})$ and $S^\neq(\hat{\gamma})\subseteq S^0(\gamma)$. Applying Lemma~\ref{lem:single:to:multiple:set:condition} yields $\Smax{\neq}{\Pi(\mathcal{G}_1)}\subseteq\Smin{0}{\Pi(\mathcal{G}_2)}$ and $\Smax{\neq}{\Pi(\mathcal{G}_2)}\subseteq\Smin{0}{\Pi(\mathcal{G}_1)}$, respectively, as claimed.
\end{proof}

\section{Foundational structural tools}\label{app:foundational:structural:tools}
This appendix develops the essential structural machinery underpinning the algebraic analysis carried out later. We investigate the multi-index framework used to parameterize elements from $\hat{A}_n$, examine structural properties of operators in $\hat{A}_n^0$, and generalize the notion of \emph{complementarity} between generators, first introduced in~\cite{Bruschi:Xuereb:2024}. Building on these concepts, we construct and analyze \emph{generic Commutator Chains}, which are specific sequences of nested commutators that serve as a key tool for understanding degree growth and conditions for finite-dimensionality of the generated Lie algebras. Finally, we establish the role of mode-relabeling symmetries and show how permutations of mode indices act consistently on multi-indices and generators without altering their commutation structure. Together, these components form the core toolkit required for the structural results presented later in the current work.

\subsection{Commutators of generators: explicit formulas and commutation criteria}
We now continue by applying the tools introduced above to improve the results obtained in the literature~\cite{Bruschi:Xuereb:2024}. Our main objective in this subsection is to establish necessary and sufficient conditions for two generators to commute (cf. Theorem~\ref{important:theorem:commutators}). To this end, we begin by examining products of normal-ordered operators $a^\gamma$ and $a^{\gamma'}$.

\begin{lemma}\label{lemma:decomposition:normal:ordered:product}
Let $a^\gamma,a^{\gamma'}\in{A}_n$ and define $d:=|\gamma|+|\gamma'|-2$. Then
\begin{align}
    a^\gamma a^{\gamma'}\upto{d}&\,a^{\gamma+\gamma'}-\sum_{k=1}^n \x{\iota_k}{\gamma\circ(0,\alpha')}\,a^{\gamma+\gamma'-\tau_k},\;&\;
    a^{\gamma'} a^\gamma\upto{d}&\,a^{\gamma+\gamma'}+\sum_{k=1}^n \x{\iota_k}{\gamma\circ(\beta',0)}\,a^{\gamma+\gamma'-\tau_k}.
\end{align} 
In particular, if $\beta_k \alpha_k'=-\x{\iota_k}{\gamma\circ(0,\alpha')}=0$ for all $k\in\{1,\ldots,n\}$, then $a^\gamma a^{\gamma'}$ is already in normal order, i.e., $a^\gamma a^{\gamma'}=\mathcal{N}(a^\gamma a^{\gamma'})$. Similarly, if $\alpha_k \beta_k'=\x{\iota_k}{\gamma\circ(\beta',0)}=0$ for all $k\in\{1,\ldots,n\}$, then $a^{\gamma'} a^\gamma=\mathcal{N}(a^{\gamma'} a^\gamma)$.
\end{lemma}
\begin{proof}
    The proof follows by a direct application of the techniques developed in the literature~\cite[see equation (6.11)]{Mansour:2016}. For the single-mode case, one has the identity
\begin{align}
        (a^\dag)^{r_2}a^{s_2}(a^\dag)^{r_1}a^{s_1}&=\sum_{k=\max\{s_1,s_1+s_2-r_1\}}^{s_1+s_2}S_{(r_1,r_2),(s_1,s_2)}(k)(a^\dag)^{r_1+r_2-s_1-s_2+k}a^k\nonumber\\
        &\upto{d'}(a^\dag)^{r_1+r_2}a^{s_1+s_2}S_{(r_1,r_2),(s_1,s_2)}(s_1+s_2)+(a^\dag)^{r_1+r_2-1}a^{s_1+s_2-1}S_{(r_1,r_2),(s_1,s_2)}(s_1+s_2-1),\label{eqn:implicit:definition:of:strirling:numbers}
    \end{align}
where $S_{(r_1,r_2),(s_1,s_2)}(k)$ denote the generalized Stirling numbers~\cite{Mansour:2016,Mendez:2005} and $d'=r_1+r_2+s_1+s_2-2$. Here the coefficients $S_{(r_1,r_2),(s_1,s_2)}(k)$ are indexed by the power of the annihilation operator $a$ in the sum above. We take these coefficients to be zero outside of the range of summation and omit summands with zero coefficients.
    Using equation (6.2) from~\cite{Mansour:2016}, it is easy to verify that
    \begin{align*}
        S_{(r_1,r_2),(s_1,s_2)}(s_1+s_2)&=1,\;&\;S_{(r_1,r_2),(s_1,s_2)}(s_1+s_2-1)=s_2r_1.
    \end{align*}
    Using the fact that creation and annihilation operators belonging to different modes commute, one obtains 
    \begin{align*}
        a^\gamma a^{\gamma'}\upto{d}a^{\gamma+\gamma'}+\sum_{k=1}^n \beta_k \alpha_k' a^{\gamma+\gamma'-\tau_k}.
    \end{align*}
    Notice a caveat in this expression: if $\beta_k \alpha_k'=0$, then there is no contribution from the corresponding $k$-th element $a^{\gamma+\gamma'-\tau_k}$. It is straightforward to verify that $ \beta_k \alpha_k'=-\x{\iota_k}{\gamma\circ(0,\alpha')}$, which establishes the first expression. The second expression follows by an analogous argument, completing the first part of the proof.
    
    To see that $a^\gamma a^{\gamma'}$ is already normal ordered whenever $\beta_k \alpha_k'=0$ for all $k\in\{1,\ldots,n\}$, it suffices to verify the claim in the single-mode case and then extend it componentwise to the $n$-mode setting. In the single-mode, one can write $a^\gamma=(a^\dag)^\alpha a^\beta$ and $a^{\gamma'}=(a^\dag)^{\alpha'} a^{\beta'}$. Let now $\beta\alpha'=0$. Then one of the following holds: (i) $\beta=0$ and $\alpha'\neq0$, yielding $a^\gamma a^{\gamma'}=(a^\dag)^\alpha (a^\dag)^{\alpha'} a^{\beta'}=(a^\dag)^{\alpha+\alpha'} a^{\beta'}$; (ii) $\beta\neq0$ and $\alpha'=0$, yielding $a^\gamma a^{\gamma'}=(a^\dag)^\alpha a^\beta a^{\beta'}=(a^\dag)^{\alpha} a^{\beta+\beta'}$; (iii) $\beta=\alpha'=0$, yielding $a^\gamma a^{\gamma'}=(a^\dag)^\alpha a^{\beta'}$. The extension to the $n$-mode case and the corresponding verification of the second expression follow immediately and are left to the interested reader.
\end{proof}

\begin{lemma}\label{lem:normal:ordering}
    Let $a^\gamma,a^{\hat{\gamma}}\in A_n$ be two normal-ordered monomials. Then, one has
    \begin{align}\label{eqn:a:gamma:gamma:prime}
        a^\gamma a^{\hat{\gamma}}=a^{\gamma+\hat{\gamma}}+\sum_{S\in\mathcal{I}}c_S a^{\gamma+\hat{\gamma}-\tau(S)},
    \end{align}
    where $c_S$ are appropriate real coefficients and $\mathcal{I}$ a suitable set of multisets such that every $S\in\mathcal{I}$ satisfies $|S|\geq 1$.
\end{lemma}

\begin{proof}
    This results immediately from the canonical commutation relations. For the basic building block one has $a^{(0,\iota_j)}a^{(\iota_j,0)}=a_ja_j^\dag=[a_j,a_j^\dag]+a_j^\dag a_j=a_j^\dag a_j+1=a^{(0,\iota_j)+(\iota_j,0)}+a^{(0,\iota_j)+(\iota_j,0)-\tau_j}$. Iterating this identity across all modes and using the fact that the operators $a^\gamma$ are in normal order yields the stated decomposition.
\end{proof}

We can now prove the following important lemma.

\begin{lemma}\label{lemma:commutator:agamma:agammaprime}
Let $a^\gamma,a^{\gamma'}\in{A}_n$, with $\gamma,\gamma'\in\Np{2n}$, and define $d:=|\gamma|+|\gamma'|-2$. Then
\begin{align}
    [a^\gamma,a^{\gamma'}]\upto{d}-\sum_{k=1}^n \x{\iota_k}{\gamma\circ \gamma'{}^\dag}\,a^{\gamma+\gamma'-\tau_k}.
\end{align}
In particular, assuming that $[a^\gamma,a^{\gamma'}]\neq0$, one has $[a^\gamma,a^{\gamma'}]\upto{d}0$ if and only if $\gamma\circ \gamma'{}^\dag\in\mathbb{N}_=^{2n}$.
\end{lemma}

\begin{proof}
The proof is straightforward. We use the result of Lemma~\ref{lemma:decomposition:normal:ordered:product} and compute the commutator. We have 
\begin{align*}
    [a^\gamma,a^{\gamma'}]\upto{d}-\sum_{k=1}^{n} \x{\iota_k}{\gamma\circ((0,\alpha')+(\beta',0))}\,a^{\gamma+\gamma'-\tau_k}\upto{d}-\sum_{k=1}^{n} \x{\iota_k}{\gamma\circ \gamma'{}^\dag}\,a^{\gamma+\gamma'-\tau_k},
\end{align*}
where, to obtain the second expression, we used the linearity of the maps $\chi_{\iota_k}$ and $\Gamma$ (see Proposition~\ref{important:chi:map:proposition} and Proposition~\ref{important:gamma:h:map:proposition}). After omitting terms with multi-indices from $\Z^{2n}\setminus\Np{2n}$, the remaining terms $a^{\gamma+\gamma'-\tau_k}$ are all linearly independent in $A_n$. The omitted coefficients are zero because at such a mode the total creation or total annihilation exponent vanishes. Thus, the condition $[a^\gamma,a^{\gamma'}]\upto{d}0$ is equivalent to the statement $\x{\iota_k}{\gamma\circ \gamma'{}^\dag}=0$ for all $k\in\{1,\ldots,n\}$. In turn, this is equivalent to $\gamma\circ \gamma'{}^\dag\in \bigcap_{k}\operatorname{ker}(\chi_{\iota_k})$, and thus $\gamma\circ \gamma'{}^\dag\in\mathbb{N}_=^{2n}$ due to Proposition~\ref{important:chi:map:proposition}.
\end{proof}

The lemma above provides a cleaner proof for such a basic condition for the commutation of normal-ordered monomials as compared to the one obtained in the literature~\cite{Bruschi:Xuereb:2024}. In this sense, it yields a compact expression for a previously derived condition (cf. Corollary~17 from~\cite{Bruschi:Xuereb:2024}).

We can now move on to the more interesting case of computing the commutator of two generators $g_\sigma^\gamma,g_{\sigma'}^{\gamma'}\in\hat{A}_n$. Such commutator has been already computed in the literature for all possible combinations of $\sigma,\sigma'$(cf. Lemma~35 in~\cite{Bruschi:Xuereb:2024}). However, our ambition here is to use the notation introduced in Appendix~\ref{app:basic:defs:and:maps} to simplify the resulting expressions. The question is therefore how to obtain $[g_\sigma^\gamma,g_{\sigma'}^{\gamma'}]$ using the formalism introduced before.

\begin{theorem}\label{important:two:generator:general:commutator}
Let $g_\sigma^\gamma,g_{\sigma'}^{\gamma'}\in\hat{A}_n$, with $\gamma\geq\gamma^\dag$ and $\gamma'\geq\gamma'{}^\dag$. Moreover, set $d:=|\gamma|+|\gamma'|-2$. Then
\begin{align}\label{generator:commutator:expression}
    [g_\sigma^\gamma,g_{\sigma'}^{\gamma'}]\upto{d}\hat{\epsilon}\sum_{k=1}^n \x{\iota_k}{\gamma\circ \gamma'{}^\dag}\,g_{-\sigma\sigma'}^{\gamma+\gamma'-\tau_k}+\hat{\epsilon}'\sum_{k=1}^n \x{\iota_k}{\gamma\circ \gamma'}\,g_{-\sigma\sigma'}^{\Theta(\gamma+\gamma^{\prime\dag})-\tau_k},
\end{align}
where the signs $\hat{\epsilon},\hat{\epsilon}'\in\{\pm1\}$ are given in Table~\ref{tab:commutator-signs}.
Furthermore, either \setcounter{theoremcondition}{0}\conditionmark\label{cond:commutator-degree:1} $g_\sigma^\gamma$ and $g_{\sigma'}^{\gamma'}$ commute, or \conditionmark\label{cond:commutator-degree:2} $\deg([g_\sigma^\gamma,g_{\sigma'}^{\gamma'}])=|\gamma|+|\gamma'|-2$, but not both.
\end{theorem}
\begin{table}[t]
    \centering
    \caption[Signs in the commutator formula]{Signs in Equation~\eqref{generator:commutator:expression} of Theorem~\ref{important:two:generator:general:commutator} for the four cases of~\cite[Lemma~35~(a)--(d)]{Bruschi:Xuereb:2024}. Here $E$ is as in Definition~\ref{definition:basic:maps}~\conditionref{def:basic:theta}.}
    \label{tab:commutator-signs}
    \begin{tabular*}{.63\linewidth}{@{\extracolsep{\fill}\hspace{2em}}cccc@{\hspace{2em}}}
        \toprule
        $\sigma$ & $\sigma'$ & $\hat{\epsilon}$ & $\hat{\epsilon}'$ \\
        \midrule
        $+$ & $+$ & $-1$ & $-E(\gamma+\gamma'{}^\dag)$ \\
        $+$ & $-$ & $+1$ & $-1$       \\
        $-$ & $+$ & $+1$ & $+1$       \\
        $-$ & $-$ & $+1$ & $-E(\gamma+\gamma'{}^\dag)$ \\
        \bottomrule
    \end{tabular*}
\end{table}
It is immediate to obtain a few specialized expressions of the main one~\eqref{generator:commutator:expression}. First, in the case $\sigma'=-\sigma$, one has  
\begin{align}\label{generator:commutator:expression:sigma:minus:sigma}
    [g_\sigma^\gamma,g_{-\sigma}^{\gamma'}]\upto{d}\sum_{k=1}^n\x{\iota_k}{\gamma\circ\gamma'{}^\dag}g_+^{\gamma+\gamma'-\tau_k}-\sigma\sum_{k=1}^n\x{\iota_k}{\gamma\circ\gamma'}g_+^{\Theta(\gamma+\gamma'{}^\dag)-\tau_k}.
\end{align}
For $\gamma'=\gamma'{}^\dag\equiv\tilde{\gamma}'$, the two sums in equation~\eqref{generator:commutator:expression} coincide and their coefficients add to $-\sigma(1+\sigma')$, so the general expression~\eqref{generator:commutator:expression} reduces to
\begin{align}\label{generator:commutator:expression:A0:A=:elements}
    [g_\sigma^\gamma,g_{\sigma'}^{\tilde{\gamma}'}]\upto{d}-\sigma(1+\sigma')\sum_{k=1}^n \x{\iota_k}{\gamma\circ \tilde{\gamma}'}\,g_{-\sigma}^{\gamma+\tilde{\gamma}'-\tau_k}.
\end{align}
Note that a similar expression to~\eqref{generator:commutator:expression:A0:A=:elements} can be obtained for $\gamma=\gamma^\dag$ instead of $\gamma'=\gamma'{}^\dag$ by an appropriate relabeling. Notably, for $\gamma'=\gamma'{}^\dag\equiv\tilde{\gamma}'$, one finds
\begin{align}\label{eqn:help:important:two:generator:general:commutator:V2}
    [g_\sigma^\gamma,g_{\sigma'}^{\tilde{\gamma}'}]\upto{d}-\sigma(1+\sigma')\sum_{k=1}^n \x{\iota_k}{\gamma\circ \tilde{\gamma}'}\,g_{-\sigma}^{\gamma+\tilde{\gamma}'-\tau_k}.
\end{align}
This can be shown by a direct computation, where one needs to observe that $g_-^{\tilde{\gamma}'}=0$ and $g_+^{\tilde{\gamma}'}=2ia^{\tilde{\gamma}'}$. The result then follows from an application of Lemma~\ref{lemma:commutator:agamma:agammaprime}.

In this work, we give any specialized expression of~\eqref{generator:commutator:expression} for granted as a direct consequence of Theorem~\ref{important:two:generator:general:commutator}.
\begin{remark}
    In the proof below, we first express the commutator $[g_\sigma^\gamma,g_{\sigma'}^{\gamma'}]$ as a linear combination of the terms $[a^\gamma, a^{\gamma'}]$, $[a^\gamma,(a^{\gamma'})^\dag]$, and their hermitian conjugates. We then apply Lemma~\ref{lemma:commutator:agamma:agammaprime} to obtain the two sums in equation~\eqref{generator:commutator:expression} for the terms of degree $d=|\gamma|+|\gamma'|-2$. This result can be seen as a reformulation of parts (a)-(d) of Lemma~35 from~\cite{Bruschi:Xuereb:2024}, which considers the four choices of signs $\sigma,\sigma'\in\{\pm\}$ separately.

    In the second part of the proof we want to show that if $g_\sigma^\gamma$ and $g_{\sigma'}^{\gamma'}$ do not commute, their commutator must contain non-trivial components of the highest possible degree $d$. Here, we distinguish four cases in which the relevant generators $g_{-\sigma\sigma'}^{\gamma+\gamma'-\tau_k}$ and $g_{-\sigma\sigma'}^{\Theta(\gamma+\gamma'{}^\dag)-\tau_k}$ from expression~\eqref{generator:commutator:expression} either both vanish, only the first vanishes, only the second vanishes, or neither vanishes. The non-zero generators within each sum are linearly independent, so we check when their coefficients vanish and when terms from the different sums cancel. In these calculations, we repeatedly use Lemma~\ref{lemma:diagonal:monomials:commute}, which states that diagonal terms commute. In all four cases, we find that if the full degree-$d$ contribution of the commutator $[g_\sigma^\gamma,g_{\sigma'}^{\gamma'}]$ vanishes, then the commutator itself vanishes.

    For generators in $\hat{A}_n^1$, the commutator formula in Equation~\eqref{generator:commutator:expression} is exact. In this case,
    \begin{align}\label{eq:single-mode-commutator}
        [g_\sigma^{(\iota_k,0)},g_{\sigma'}^{(\iota_{k'},0)}]=i(\sigma'-\sigma)\delta_{kk'},\qquad k,k'\in\{1,\ldots,n\},\quad \sigma,\sigma'\in\{\pm\}.
    \end{align}
    This follows immediately from skew-symmetry and the identity $[i(a_k+a_k^\dag),a_{k'}-a_{k'}^\dag]=-2i\delta_{kk'}$ (cf.~\cite[Table~I]{Heib:A1:2025}).
\end{remark}

\begin{proof}
The proof is a straightforward extension of that of Lemma~\ref{lemma:commutator:agamma:agammaprime}. We first recall that $g_+^\gamma:=i(a^{\gamma^\dag}+a^\gamma)$ and $g_-^\gamma:=a^{\gamma^\dag}-a^\gamma$. It is then clear that the commutator of $g_\sigma^\gamma$ and $ g_{\sigma'}^{\gamma'}$ is obtained by an appropriate linear combination of the two commutators $[a^\gamma,a^{\gamma'}]$ and $[a^\gamma,a^{\gamma'{}^\dag}]$, as well as their hermitian conjugates. Lemma~\ref{lemma:commutator:agamma:agammaprime} provides us with an explicit expression for commutators of the form $[a^\gamma,a^{\gamma'}]$ and thus, recalling also useful properties of the map $\xmap{\vec{X}}$ proven in Proposition~\ref{important:chi:map:proposition}, a simple algebraic manipulation allows us to write, in general,
\begin{align}\label{eqn:help:important:two:generator:general:commutator}
    [g_\sigma^\gamma,g_{\sigma'}^{\gamma'}]\upto{d}\hat{\epsilon}\sum_{k=1}^n \x{\iota_k}{\gamma\circ \gamma'{}^\dag}\,g_{-\sigma\sigma'}^{\gamma+\gamma'-\tau_k}+\hat{\epsilon}'\sum_{k=1}^n \x{\iota_k}{\gamma\circ \gamma'}\,g_{-\sigma\sigma'}^{\Theta(\gamma+\gamma^{\prime\dag})-\tau_k},
\end{align}
where the signs are as in Theorem~\ref{important:two:generator:general:commutator}. Indeed, we have $g_+^{\gamma+\gamma'{}^\dag}=g_+^{\Theta(\gamma+\gamma'{}^\dag)}$ and $g_-^{\gamma+\gamma'{}^\dag}=E(\gamma+\gamma'{}^\dag)g_-^{\Theta(\gamma+\gamma'{}^\dag)}$. Subtracting $\tau_k$ from $\gamma+\gamma'{}^\dag$ preserves its ordering relative to its adjoint, so the factor $E(\gamma+\gamma'{}^\dag)$ enters the second sum precisely when $\sigma=\sigma'$ (see also~\cite{Heib:A1:2025}).

Let us now assume that $g_\sigma^\gamma,g_{\sigma'}^{\gamma'}$ do not commute. In the cancellation analysis below, we omit terms with zero coefficients or negative multi-indices. All statements that a generator vanishes by its sign and diagonal form
refer to retained multi-indices $\eta\notin \Z^{2n}\setminus\Np{2n}$. We first note that all operators of the form $g_{\hat{\sigma}}^{\gamma+\gamma'-\tau_k}$ that appear in the expansion~\eqref{eqn:help:important:two:generator:general:commutator} and are non-zero are linearly independent. The operators $g_{\hat{\sigma}'}^{\Theta(\gamma+\gamma^{\prime\dag})-\tau_k}$ are similarly linearly independent, provided they do not vanish identically. Recall that a generator $g_\sigma^\gamma$ vanishes identically if $\sigma=-$ and $\gamma\in\N_=^{2n}$. Thus, a generator $g_{\hat{\sigma}}^{\gamma+\gamma'-\tau_k}$ can only vanish if $\gamma+\gamma'\in\N_=^{2n}$, since $\tau_k\in \N_=^{2n}$. This condition would imply $\alpha_k+\alpha_k'=\beta_k+\beta_k'$ for all $k\in\{1,\ldots,n\}$. If either one of the conditions $\gamma=\gamma^\dag$ or $\gamma'=\gamma'{}^\dag$ holds, it follows immediately that both $\gamma=\gamma^\dag$ and $\gamma'=\gamma'{}^\dag$ must hold simultaneously. On the other hand, if $\gamma>\gamma^\dag$, there exists a $k\in\{1,\ldots,n\}$ such that $\alpha_k>\beta_k$ and $\alpha_{k'}=\beta_{k'}$ for all $k'<k$ and $k'\in\{1,\ldots,n\}$. The condition $\gamma+\gamma'\in\N_=^{2n}$ then implies $\beta_k'>\alpha_k'$ and $\beta_{k'}'=\alpha_{k'}'$ for all $k'<k$, but since $\gamma'\geq\gamma'{}^\dag$, there must exist some $q\in\{1,\ldots,n\}$ with $q<k$ such that $\alpha_q'>\beta_q'$. This is impossible. The case $\gamma'>\gamma'{}^\dag$ can be treated in a completely analogous fashion. Thus, generators of the form $g_{\hat{\sigma}}^{\gamma+\gamma'-\tau_k}$ can only vanish if $\gamma,\gamma'\in\N_=^{2n}$. The generators $g_{\hat{\sigma}}^{\Theta(\gamma+\gamma^{\prime\dag})-\tau_k}$ do not admit this condition and vanish if $\hat{\sigma}=-$ and $\gamma+\gamma'{}^\dag\in\N_=^{2n}$. This naturally includes the case $\gamma=\gamma^\dag$ and $\gamma'=\gamma'{}^\dag$. 

In order for the condition $\deg([g_\sigma^\gamma,g_{\sigma'}^{\gamma'}])<|\gamma|+|\gamma'|-2$ to hold, the right-hand side of the expansion~\eqref{eqn:help:important:two:generator:general:commutator} must vanish. Note that $g_\sigma^{\gamma-\tau_k}=0$ for some $k\in\{1,\ldots,n\}$ implies already $g_{\sigma}^{\gamma-\tau_{k'}}=0$ for all $k'\in\{1,\ldots,n\}$, since $g_{\sigma}^{\gamma-\tau_k}=0$ requires, by definition,  $\gamma-\tau_k\in\N_=^{2n}$ and $\sigma=-$. This trivially implies $\gamma\in \N_=^{2n}$ and consequently $\gamma-\tau_{k'}\in\N_=^{2n}$ for every $k'\in\{1,\ldots,n\}$, and therefore $g_{\sigma}^{\gamma-\tau_{k'}}=0$. Thus, provided that neither family of generators vanishes identically, generators in the expansion of the commutator must cancel at least pairwise, which means that they have to be linearly dependent. Indeed, suppose that all scalar coefficients in both sums vanish. Then $\alpha_k\beta'_k-\beta_k\alpha'_k=\alpha_k\alpha'_k-\beta_k\beta'_k=0$ for every $k$. Adding and subtracting these expressions yields
\begin{align*}
    (\alpha_k-\beta_k)(\alpha'_k+\beta'_k)
    =(\alpha_k+\beta_k)(\alpha'_k-\beta'_k)=0.
\end{align*}
On every mode $k\in\{1,\ldots,n\}\setminus(S^0(\gamma)\cup S^0(\gamma'))$ present in both generators, the two sums $\alpha_k'+\beta_k'$ and $\alpha_k+\beta_k$ are positive. Thus, it must hold that $\alpha_k=\beta_k$ and $\alpha'_k=\beta'_k$. Hence, in the factorizations of Lemma~\ref{lemma:decomposition:generator:equal:unequal} only the diagonal factors can share a mode. These commute by Lemma~\ref{lemma:diagonal:monomials:commute}, while factors on disjoint modes commute by the canonical commutation relations. This contradicts the initial assumption that $[g_\sigma^\gamma,g_{\sigma'}^{\gamma'}]\neq0$. Consequently, at least one coefficient in Equation~\eqref{eqn:help:important:two:generator:general:commutator} is non-zero. For such a coefficient one of the two products above is positive, so subtracting $\tau_k$ leaves both multi-index components at mode $k$ nonnegative. In Case~\ref{case:commutator-degree:4} the corresponding generator is also non-zero. Since no basis element occurs twice within either sum, the degree-$d$ contribution can then vanish only if a term in the other sum cancels this term.

Let us now consider some $k\in\{1,\ldots,n\}$, then at least one of the following cases must hold:
\begin{argcases}
\item\label{case:commutator-degree:1} $g_{-\sigma\sigma'}^{\gamma+\gamma'-\tau_k}=0=g_{-\sigma\sigma'}^{\Theta(\gamma+\gamma'{}^\dag)-\tau_k}$.
\item\label{case:commutator-degree:2} $g_{-\sigma\sigma'}^{\gamma+\gamma'-\tau_k}=0\neq g_{-\sigma\sigma'}^{\Theta(\gamma+\gamma'{}^\dag)-\tau_k}$.
\item\label{case:commutator-degree:3} $g_{-\sigma\sigma'}^{\gamma+\gamma'-\tau_k}\neq0=g_{-\sigma\sigma'}^{\Theta(\gamma+\gamma'{}^\dag)-\tau_k}$.
\item\label{case:commutator-degree:4} $g_{-\sigma\sigma'}^{\gamma+\gamma'-\tau_k}\neq0\neq g_{-\sigma\sigma'}^{\Theta(\gamma+\gamma'{}^\dag)-\tau_k}$.
\end{argcases}
We analyze each of these cases separately below:
\argpart{\proofcasefont Cases~\ref{case:commutator-degree:1} and~\ref{case:commutator-degree:2}} This requires $\gamma+\gamma'\in \N_=^{2n}$. The condition $\gamma\geq \gamma^\dag$ and $\gamma'\geq \gamma'{}^\dag$ implies then $\gamma,\gamma'\in \N_=^{2n}$, analogous to the discussion above. However, by virtue of Lemma~\ref{lemma:diagonal:monomials:commute}, it follows that $[g_\sigma^\gamma,g_{\sigma'}^{\gamma'}]=0$. To be precise, for $\gamma\equiv\tilde{\gamma}\in\N_=^{2n}$, one has $g_+^{\gamma}=2ia^{\gamma}=2i\prod_k (a_k^\dag)^{\alpha_k}a_k^{\alpha_k}$, while $g_-^{\gamma}=0$. Hence, if $\sigma=+=\sigma'$, repeated applications of Lemma~\ref{lem:commutator-product-rule} allow us to decompose the commutator $[g_\sigma^\gamma,g_{\sigma'}^{\gamma'}]$ only into commutators of the same mode. These commutators will be of the form $[(a_k^\dag)^{\alpha_k}a_k^{\alpha_k},(a_k^\dag)^{\alpha_k'}a_k^{\alpha_k'}]$ or $[(a_k^\dag)^{\alpha_k}a_k^{\beta_k},(a_k^\dag)^{\alpha_k}a_k^{\beta_k}]$ which trivially vanish. Thus, one has $[g_\sigma^\gamma,g_{\sigma'}^{\gamma'}]=0$, as the other cases $\sigma\neq+$ or $\sigma'\neq +$ yield trivially the same result. Case~\ref{case:commutator-degree:2} follows analogously.

\argpart{\proofcasefont Case~\ref{case:commutator-degree:3}} Here, one has $\gamma+\gamma'\notin \N_=^{2n}$ and $\Theta(\gamma+\gamma'{}^\dag)\in\N_=^{2n}$. Let us explain this in more detail: the requirement that $0= g_{-\sigma\sigma'}^{\Theta(\gamma+\gamma'{}^\dag)-\tau_k}$ for at least one $k\in\{1,\ldots,n\}$ implies, by the discussion before, that $-\sigma\sigma'=-$ and $\Theta(\gamma+\gamma'{}^\dag)\in\N_=^{2n}$. Hence, to have $g_{-\sigma\sigma'}^{\gamma+\gamma'-\tau_k}\neq0$ for at least one $k\in\{1,\ldots,n\}$, one needs to have $\gamma+\gamma'\notin \N_=^{2n}$, since $-\sigma\sigma'=-$.

Now, the first condition ($\gamma+\gamma'\notin \N_=^{2n}$) requires that at least one of the two multi-indices $\gamma,\gamma'$ does not belong to $\N_=^{2n}$, while the latter condition ($\Theta(\gamma+\gamma'{}^\dag)\in\N_=^{2n}$) implies $\alpha_k+\beta_k'=\beta_k+\alpha_k'$ for all $k\in\{1,\ldots,n\}$. For the right-hand side of the expansion~\eqref{eqn:help:important:two:generator:general:commutator} to vanish, one must have $\x{\iota_k}{\gamma\circ\gamma'{}^\dag}=0$ for all $k\in\{1,\ldots,n\}$, or equivalently $\alpha_k\beta_{k}'=\beta_k\alpha_k'$ for all $k\in\{1,\ldots,n\}$. We now aim to show that this already implies that, for each $k\in\{1,\ldots,n\}$, either: \proofbranchanchor{a}\label{alternative:degree-factorization:a}(a) $\alpha_k=\beta_k$ and $\alpha_k'=\beta_k'$, or \proofbranchanchor{b}\label{alternative:degree-factorization:b}(b) $\alpha_k=\alpha_k'$ and $\beta_k=\beta_k'$ hold.

To prove that (\ref{alternative:degree-factorization:a}) and (\ref{alternative:degree-factorization:b}) are the only two possibilities  for each $k\in\{1,\ldots,n\}$, we consider the following two possibilities: \proofbranchanchor{a}\label{alternative:degree-mode:a}(a) $\alpha_k=\beta_k$, and \proofbranchanchor{b}\label{alternative:degree-mode:b}(b) $\alpha_k\neq \beta_k$.  Alternative (\ref{alternative:degree-mode:a}): Here, one has $\alpha_k=\beta_k$. Then, the equation $\alpha_k+\beta_k'=\beta_k+\alpha_k'$, immediately implies $\alpha_k=\beta_k$ and $\alpha_k'=\beta_k'$. Alternative (\ref{alternative:degree-mode:b}): We now proceed with the case $\alpha_k\neq \beta_k$, and first consider the preliminary case $\alpha_k=0$. Here, the requirement $\alpha_k\beta_k'=\beta_k\alpha_k'$ implies that either $\beta_k=0$ or $\alpha_k'=0$. The former directly implies $\alpha_k=\beta_k=0$ and $\alpha_k'=\beta_k'$, analogous to the previous argument, while the latter implies $\alpha_k=\alpha_k'=0$ and $\beta_k=\beta_k'$, again due to the condition $\alpha_k+\beta_k'=\beta_k+\alpha_k'$. This leaves us with the case $0\neq \alpha_k$. In this situation, we may write $\beta_k'=\beta_k\alpha_k'/\alpha_k$ and $\alpha_k'=r\alpha_k$, where $r\in \mathbb{Q}$. This allows us to express the condition $\alpha_k+\beta_k'=\beta_k+\alpha_k'$ as $0=\beta_k(\alpha_k'/\alpha_k-1)+(\alpha_k-\alpha_k')=(r-1)(\beta_k-\alpha_k)$. Thus, one has either $r=1$, and consequently $\alpha_k=\alpha_k'$ and $\beta_k=\beta_k'$, or $\alpha_k=\beta_k$ and therefore also $\alpha_k=\beta_k$ and $\alpha_k'=\beta_k'$.

This shows that the two generators possess the form $g_\sigma^\gamma=g_\sigma^{\gamma^\neq}a^{\gamma^=}$ and $g_{\sigma'}^{\gamma'}=g_{\sigma'}^{\gamma^\neq}a^{\gamma'{}^=}$ (observe here the identical multi-degree $\gamma^\neq$). By construction, $[g_\sigma^{\gamma^\neq},a^{\gamma'{}^=}]=0=[g_{\sigma'}^{\gamma^\neq},a^{\gamma^=}]$, as these generators have no creation or annihilation operators of the same mode in common and, by Lemma~\ref{lemma:diagonal:monomials:commute}, $[a^{\gamma^=},a^{\gamma'{}^=}]=-\frac{1}{4}[g_+^{\gamma^=},g_+^{\gamma'{}^=}]=0$. Hence
\begin{align*}
    [g_\sigma^\gamma,g_{\sigma'}^{\gamma'}]=[g_\sigma^{\gamma^\neq},g_{\sigma'}^{\gamma^\neq}]a^{\gamma^=}a^{\gamma'{}^=}=i\hat{\epsilon}(\sigma-\sigma')[a^{\gamma^\neq},(a^{\gamma^\neq})^\dag]a^{\gamma^=}a^{\gamma'{}^=},
\end{align*}
which vanishes if $\sigma=\sigma'$. Moreover, if $\sigma=-\sigma'$, this vanishes, according to Lemma~\ref{lemma:commutator:agamma:agammaprime}, if and only if $\gamma^\neq\circ\gamma^\neq \in\N_=^{2n}$. This is only possible if $\gamma^\neq=0$. In that case $\gamma,\gamma'\in \N_=^{2n}$, and the two generators $g_\sigma^\gamma$ and $g_{\sigma'}^{\gamma'}$ commute by Lemma~\ref{lemma:diagonal:monomials:commute}, since both are scalar multiples of diagonal normal-ordered monomials. To summarize: if the right-hand side of the expansion~\eqref{eqn:help:important:two:generator:general:commutator} vanishes and Case~\ref{case:commutator-degree:3} applies, then the two generators $g_\sigma^\gamma$ and $g_{\sigma'}^{\gamma'}$ commute.

\argpart{\proofcasefont Case~\ref{case:commutator-degree:4}} Here, we start by observing that two generators $g_{-\sigma\sigma'}^{\gamma+\gamma'-\tau_k}$ and $g_{-\sigma\sigma'}^{\Theta(\gamma+\gamma'{}^\dag)-\tau_{k'}}$ can only be linearly dependent if $\gamma+\gamma'-\tau_k=\Theta(\gamma+\gamma'{}^\dag)-\tau_{k'}$ holds. We may assume, without loss of generality, that $\Theta(\gamma+\gamma'{}^\dag)=\gamma+\gamma'{}^\dag$; otherwise, we can simply relabel $\gamma\leftrightarrow\gamma'$. This then implies $\gamma'-\tau_k=\gamma'{}^\dag-\tau_{k'}$, and consequently $\gamma'-\gamma'{}^\dag=\tau_k-\tau_{k'}\in\Z_=^{2n}$. Hence, $\alpha_p'-\beta_p'=\beta_p'-\alpha_p'$ for each $p\in\{1,\ldots,n\}$. It follows that $\alpha_p'=\beta_p'$ for every $p\in\{1,\ldots,n\}$ and therefore $\gamma'\in \N_=^{2n}$ and, furthermore, $\sigma'=+$, since $g_{\sigma'}^{\gamma'}\neq 0$. This, in turn, implies $k=k'$. In such case, the two generators $g_{-\sigma\sigma'}^{\gamma+\gamma'-\tau_k}$ and $g_{-\sigma\sigma'}^{\Theta(\gamma+\gamma'{}^\dag)-\tau_{k'}}$ coincide, and it is immediate to check that in such case the following holds
\begin{align*}
    [g_\sigma^\gamma,g_{\sigma'}^{\gamma'}]\upto{d}-2\sigma\sum_{k=1}^n \x{\iota_k}{\gamma\circ \gamma'}\,g_{-\sigma}^{\gamma+\gamma'-\tau_k}.
\end{align*}
Here, the generators $g_{-\sigma}^{\gamma+\gamma'-\tau_k}$ are clearly linearly independent for all $k\in\{1,\ldots,n\}$ if they do not vanish. Supposing $g_{-\sigma}^{\gamma+\gamma'-\tau_k}=0$ for at least one $k\in \{1,\ldots,n\}$ would imply that $\sigma=+$ and $\gamma\in \N_=^{2n}$. In this case, the generators $g_\sigma^\gamma$ and $g_{\sigma'}^{\gamma'}$ commute by Lemma~\ref{lemma:diagonal:monomials:commute}, since both multi-indices are diagonal. Thus, assume without loss of generality that $g_{-\sigma}^{\gamma+\gamma'-\tau_k}\neq0$ for all $k\in \{1,\ldots,n\}$. In that case, for the right-hand side of the expansion~\eqref{eqn:help:important:two:generator:general:commutator} to vanish, it must hold that $0=\x{\iota_k}{\gamma\circ\gamma'}=\alpha_k'\x{\iota_k}{\gamma}$ for all $k
$. This is only possible if, for each $k\in\{1,\ldots,n\}$ either $\alpha_k'=0$ or $\alpha_k=\beta_k$ holds. In such case, the two generators $g_\sigma^\gamma$ and $g_{\sigma'}^{\gamma'}$ commute. Indeed, a decomposition of the commutator into commutators of the same mode, using the linearity of the commutator and repeated application of Lemma~\ref{lem:commutator-product-rule}, yields only commutators of the form $[(a_q^\dag)^{\alpha_q}a_q^{\alpha_q},(a_q^\dag)^{\alpha_q'}a_q^{\alpha_q'}]$, $[1,(a_q^\dag)^{\alpha_q'}a_q^{\beta_q'}]$, or $[(a_q^\dag)^{\alpha_q}a_q^{\beta_q},1]$, all of which vanish. The first commutator vanishes by Lemma~\ref{lemma:diagonal:monomials:commute}, while the remaining two vanish because the identity commutes with every element of $A_n$.

Combining these cases shows that $\deg([g_\sigma^\gamma,g_{\sigma'}^{\gamma'}])<|\gamma|+|\gamma'|-2$ implies $[g_\sigma^\gamma,g_{\sigma'}^{\gamma'}]=0$. The converse implication is trivial, since $\deg(0):=-\infty<-2\leq |\gamma|+|\gamma'|-2$ for all $\gamma,\gamma'\in\Np{2n}$.
\end{proof}

\begin{theorem}\label{important:theorem:commutators}
Two generators $g_\sigma^\gamma,g_{\sigma'}^{\gamma'}\in\hat{A}_n$ commute if and only if \setcounter{theoremcondition}{0}\conditionmark\label{cond:commuting:1} $S^\neq(\gamma)\subseteq S^0(\gamma')$ and $S^\neq(\gamma')\subseteq S^0(\gamma)$, or \conditionmark\label{cond:commuting:2} $S^0(\gamma)\cup S^=(\gamma)=S^0(\gamma')\cup S^=(\gamma')$, $\sigma=\sigma'$, and $\alpha_k=\alpha_k'$ and $\beta_k=\beta_k'$ for all $k\in S^\neq(\gamma)=S^{\neq}(\gamma')$, namely, $g_\sigma^\gamma$ and $g_{\sigma'}^{\gamma'}$ are of the form $g_\sigma^\gamma=g_{\sigma}^{\gamma^\neq}a^{\gamma^=}$ and $g_{\sigma'}^{\gamma'}=g_{\sigma}^{\gamma^\neq}a^{\gamma^={}'}$.
\end{theorem}

We recall here that $S^0(\gamma)$, $S^=(\gamma)$, and $S^\neq(\gamma)$ are the index sets of the modes that collect indices as explained above (cf. Definition~\ref{definition:index:sets:1}).

\begin{proof}
The proof is straightforward. Let us start by assuming that $S^\neq(\gamma)\subseteq S^0(\gamma')$ and $S^\neq(\gamma')\subseteq S^0(\gamma)$. We then see that,  $g_\sigma^\gamma$ contains creation or annihilation operators of modes $k\in S^\neq(\gamma)$, while $g_{\sigma'}^{\gamma'}$ does not contain creation and annihilation operators from these modes. Similarly, $g_{\sigma'}^{\gamma'}$ contains creation or annihilation operators of modes $k\in S^\neq(\gamma')$, while operators from these modes do not appear in $g_{\sigma}^{\gamma}$. Thus, the only modes whose operators can appear in both $g_\sigma^\gamma$ and $g_{\sigma'}^{\gamma'}$ are those with indices $j\in S^=(\gamma)\cup (S^0(\gamma)\setminus S^\neq(\gamma'))$ and $j\in S^=(\gamma')\cup (S^0(\gamma')\setminus S^\neq(\gamma))$, for which we have that $\alpha_j=\beta_j$ and $\alpha_j'=\beta_j'$. 
Lemma~\ref{lemma:decomposition:generator:equal:unequal} allows us to write $g_\sigma^\gamma=g_\sigma^{\gamma^\neq}a^{\gamma^=}$ and $g_{\sigma'}^{\gamma'}=g_{\sigma'}^{\gamma^\neq{}'}a^{\gamma^={}' }$. We then have:  $$[g_\sigma^\gamma,g_{\sigma'}^{\gamma'}]=g_\sigma^{\gamma^\neq}[a^{\gamma^=},g_{\sigma'}^{\gamma^\neq{}'}]a^{\gamma^={}'}+g_{\sigma}^{\gamma^\neq}g_{\sigma'}^{\gamma^{\neq}{}'}[a^{\gamma^=},a^{\gamma^={}'}]+[g_\sigma^{\gamma^\neq},g_{\sigma'}^{\gamma^\neq{}'}]a^{\gamma^={}'}a^{\gamma^=}+g_{\sigma'}^{\gamma^\neq{}'}[g_\sigma^{\gamma^\neq},a^{\gamma^={}'}]a^{\gamma^=}=0,$$ which occurs because: (a1) $[a^{\gamma^=},a^{\gamma^={}'}]=0$ due to Lemma~\ref{lemma:diagonal:monomials:commute} since $\gamma^=,\gamma^={}'\in\N_=^{2n}$; and (a2) the remaining commutators $[a^{\gamma^=},g_{\sigma'}^{\gamma^\neq{}'}]$, $[g_\sigma^{\gamma^\neq},g_{\sigma'}^{\gamma^\neq{}'}]$, and $[g_\sigma^{\gamma^\neq},a^{\gamma^={}'}]$ vanish, since there are no common modes in the respective operators.

Next, we assume that $S^0(\gamma)\cup S^=(\gamma)=S^0(\gamma')\cup S^=(\gamma')$, $\sigma=\sigma'$ and $\alpha_k=\alpha_k'$ and $\beta_k=\beta_k'$ for all $k\in S^\neq(\gamma)=S^{\neq}(\gamma')$.  Lemma~\ref{lemma:decomposition:generator:equal:unequal} enables us to write $g_\sigma^\gamma=g_\sigma^{\gamma^\neq}a^{\gamma^=}$ and $g_{\sigma'}^{\gamma'}=g_\sigma^{\gamma^\neq}a^{\gamma^={}'}$. We can then compute
$$[g_\sigma^\gamma,g_{\sigma'}^{\gamma'}]=g_\sigma^{\gamma^\neq}[a^{\gamma^=},g_{\sigma}^{\gamma^\neq{}}]a^{\gamma^={}'}+g_{\sigma}^{\gamma^\neq}g_{\sigma}^{\gamma^{\neq}{}}[a^{\gamma^=},a^{\gamma^={}'}]+[g_\sigma^{\gamma^\neq},g_{\sigma}^{\gamma^\neq{}}]a^{\gamma^={}'}a^{\gamma^=}+g_{\sigma}^{\gamma^\neq{}}[g_\sigma^{\gamma^\neq},a^{\gamma^={}'}]a^{\gamma^=}=0,$$ which occurs because: (b1) $[a^{\gamma^=},a^{\gamma^={}'}]=0$ due to Lemma~\ref{lemma:diagonal:monomials:commute} since $\gamma^=,\gamma^={}'\in\N_=^{2n}$; (b2) $[g_\sigma^{\gamma^\neq},g_{\sigma}^{\gamma^\neq{}}]$ vanishes trivially; and (b3) $[a^{\gamma^=},g_{\sigma}^{\gamma^\neq{}}]$ and $[g_\sigma^{\gamma^\neq},a^{\gamma^={}'}]$ vanish because there are no common modes present in the respective operators.

\argpart{Converse direction} We argue by contradiction. Assume that $[g_\sigma^\gamma,g_{\sigma'}^{\gamma'}]=0$, and that neither~\conditionref{cond:commuting:1} nor~\conditionref{cond:commuting:2} holds. Then at least either $S^\neq(\gamma)\subseteq S^0(\gamma')$ or $S^\neq(\gamma')\subseteq S^0(\gamma)$ must fail to apply. Thus, there exists an index $k\in\{1,\ldots,n\}$ such that either \proofbranchanchor{a}\label{alternative:commuting-support:a}(a) $\alpha_k\neq\beta_k$ and $\alpha_k'+\beta_k'\geq 1$, or \proofbranchanchor{b}\label{alternative:commuting-support:b}(b) $\alpha_k'\neq\beta_k'$ and $\alpha_k+\beta_k\geq 1$. Treatment of the latter case is analogous to that of the former case; it is sufficient to rename $\gamma\to\gamma'$ and $\gamma'\to\gamma$. Therefore, without loss of generality, we only consider the case $\alpha_k\neq\beta_k$ and $\alpha_k'+\beta_k'\geq 1$. We can now compute
\begin{align*}
    \chi_{\iota_k}(\gamma\circ\gamma')&=\alpha_k\alpha_{k}'-\beta_k\beta_{k}',\;&\;
    \chi_{\iota_k}(\gamma\circ\gamma'{}^\dag)&=\alpha_k\beta_{k}'-\beta_k\alpha_{k}'.
\end{align*}
Let us first assume $\alpha_k'=\beta_k'\geq 1$. One has therefore $0\neq \x{\iota_k}{\gamma\circ\gamma'{}^\dag}=\x{\iota_k}{\gamma\circ\gamma'}$. In order for the highest-degree terms of the commutator $[g_\sigma^\gamma,g_{\sigma'}^{\gamma'}]$ to vanish, one has to find at least one generator in the expansion~\eqref{generator:commutator:expression} that cancels out with the generator $g_{-\sigma\sigma'}^{\gamma+\gamma'-\tau_k}$. 
This generator appears in the expansion and does not vanish itself, since $\gamma+\gamma'\notin\N_=^{2n}$, and its prefactor $\x{\iota_k}{\gamma\circ\gamma'{}^\dag}$ does also not vanish. One must therefore find a generator with multi-index $\Theta(\gamma+\gamma'{}^\dag)-\tau_{k'}$ satisfying $\gamma+\gamma'-\tau_k=\Theta(\gamma+\gamma'{}^\dag)-\tau_{k'}$. We can show in the usual fashion that one must have $k=k'$: the equality $\gamma+\gamma'-\tau_k=\Theta(\gamma+\gamma'{}^\dag)-\tau_{k'}$ implies $\gamma+\gamma^\dag+\gamma'+\gamma'{}^\dag-2\tau_k=\gamma+\gamma^\dag+\gamma'+\gamma'{}^\dag-2\tau_{k'}$, since $\tau_j^\dag=\tau_j$. Hence, $\tau_{k}=\tau_{k'}$, and consequently $k=k'$. One is now left with the equation $\gamma+\gamma'=\Theta(\gamma+\gamma'{}^\dag)$. This is satisfied only if either $\gamma'=\gamma'{}^\dag$ or $\gamma=\gamma^\dag$. The latter option is not allowed by the assumption $\alpha_k\neq\beta_k$; the former implies that the expansion of the commutator $[g_\sigma^\gamma,g_{\sigma'}^{\gamma'}]$ in the highest degree reduces to the expression~\eqref{generator:commutator:expression:A0:A=:elements}. Since $\x{\iota_k}{\gamma\circ\gamma'{}^\dag}\neq 0$, $g_{\hat{\sigma}}^{\gamma+\gamma'-\tau_k}\neq 0$, and $g_{\hat{\sigma}}^{\gamma+\gamma'-\tau_k}$ is linearly independent from $g_{\hat{\sigma}}^{\gamma+\gamma'-\tau_{k'}}$ for all $k',k\in\{1,\ldots,n\}$ with $k'\neq k$, we can conclude that $g_\sigma^\gamma$ and $g_{\sigma'}^{\gamma'}$ do not commute. 

Thus, we are left with considering the case $\alpha_k'\neq\beta_k'$. We aim to show that $g_\sigma^\gamma$ and $g_{\sigma'}^{\gamma'}$ do not commute. Here, we can focus on the terms proportional to $g_{\hat{\sigma}}^{\gamma+\gamma'-\tau_k}$ and $g_{\hat{\sigma}}^{\Theta(\gamma+\gamma'{}^\dag)-\tau_k}$ in the general expression~\eqref{generator:commutator:expression}. The corresponding contributions only vanish if \proofbranchanchor{a}\label{alternative:commutator-cancellation:a}(a) $\x{\iota_k}{\gamma\circ\gamma'}=\x{\iota_k}{\gamma\circ\gamma'{}^\dag}=0$, or \proofbranchanchor{b}\label{alternative:commutator-cancellation:b}(b) there exists some term proportional to $g_{\hat{\sigma}}^{\Theta(\gamma+\gamma'{}^\dag)-\tau_{k'}}$ in the expansion~\eqref{generator:commutator:expression} that cancels out the term proportional to $g_{\hat{\sigma}}^{\gamma+\gamma'-\tau_k}$, or \proofbranchanchor{c}\label{alternative:commutator-cancellation:c}(c) $\x{\iota_k}{\gamma\circ\gamma'{}^\dag}=0$, $\sigma=\sigma'$, and $\gamma+\gamma'{}^\dag\in\N_=^{2n}$. Here, we used the fact that the term $g_{\hat{\sigma}}^{\gamma+\gamma'-\tau_k}$ cannot vanish, since this is only possible if $\gamma+\gamma'\in\N_=^{2n}$. This is equivalent to the statement $\gamma=\gamma^\dag$ and $\gamma'=\gamma'{}^\dag$, which is prohibited by the initial assumption $\alpha_k\neq\beta_k$.

We can start by discussing alternative (\ref{alternative:commutator-cancellation:a}). It is easy to verify that assuming $\alpha_k'\neq 0$ and the condition $\x{\iota_k}{\gamma\circ\gamma'}=\x{\iota_k}{\gamma\circ\gamma'{}^\dag}=0$ implies $\alpha_k=(\beta_k'/\alpha_k')^2\alpha_k$. This is only possible if $\alpha_k=0$, since $\alpha_k'\neq\beta_k'$. The condition $\x{\iota_k}{\gamma\circ\gamma'{}^\dag}=0$ then further implies $\beta_k=0$, which is prohibited by the condition $\alpha_k\neq\beta_k$. Thus, one must have had $\alpha_k'=0$. The condition $\x{\iota_k}{\gamma\circ\gamma'}=\x{\iota_k}{\gamma\circ\gamma'{}^\dag}=0$ then implies $\beta_k=0$ or $\beta_k'=0$ and $\alpha_k=0$ or $\beta_k'=0$. This is also not allowed by the initial assumption $\alpha_k\neq\beta_k$ and $\alpha_k'\neq\beta_k'$, since $\alpha_k'=0=\beta_k$ implies immediately $\alpha_k=0$. Alternative (\ref{alternative:commutator-cancellation:a}) is therefore never possible.

Next, we tackle alternative (\ref{alternative:commutator-cancellation:b}). In this situation, we have to examine the equation $\gamma+\gamma'-\tau_k=\Theta(\gamma+\gamma'{}^\dag)-\tau_{k'}$. We can show, in the usual fashion, that this is only possible if $k=k'$. Thus, one is left considering the equation $\gamma+\gamma'=\Theta(\gamma+\gamma'{}^\dag)$, which is only possible if either $\gamma=\gamma^\dag$ or $\gamma'=\gamma'{}^\dag$. Both of these options are prohibited by the initial assumptions $\alpha_k\neq\beta_k$ and $\alpha_k'\neq\beta_k'$.

We are therefore left with alternative (\ref{alternative:commutator-cancellation:c}). Here we have $\alpha_k\beta_k'=\beta_k\alpha_k'$ and $\alpha_k+\beta_k'=\beta_k+\alpha_k'$. This is only possible if either $\alpha_k=\beta_k$ and $\alpha_k'=\beta_k'$, or $\alpha_k=\alpha_k'$ and $\beta_k=\beta_k'$ (cf. discussion of Case~\ref{case:commutator-degree:3} in the proof of Theorem~\ref{important:two:generator:general:commutator}). The former is again prohibited by the initial assumption $\alpha_k\neq\beta_k$. The latter  must therefore hold for all $k\in\{1,\ldots,n\}$ such that $\alpha_k\neq \beta_k$. Hence, this would be equivalent to statement~\conditionref{cond:commuting:2}, which is also not allowed by the initial assumption, proving the theorem.
\end{proof}

For later convenience, it is helpful to reformulate the condition above for the case where the two generators $g_\sigma^\gamma,g_{\sigma'}^{\gamma'}\in\hat{A}_n$ do not commute.

\begin{corollary}\label{cor:important:theorem:commutators}
    Let $g_\sigma^\gamma=g_\sigma^{\gamma^\neq} a^{\gamma^=},g_{\sigma'}^{\gamma'}=g_{\sigma'}^{\gamma^\neq{}'}a^{\gamma^={}'}\in\hat{A}_n$ be two non-vanishing generators. Then $[g_\sigma^\gamma,g_{\sigma'}^{\gamma'}]\neq 0$ if and only if \setcounter{theoremcondition}{0}\conditionmark\label{cond:noncommuting:1} either $S^\neq (\gamma)\cap (S^=(\gamma')\cup S^\neq (\gamma'))\neq\emptyset$ or $S^\neq (\gamma')\cap (S^=(\gamma)\cup S^\neq (\gamma))\neq\emptyset$; and \conditionmark\label{cond:noncommuting:2} $g_\sigma^{\gamma^\neq}\neq g_{\sigma'}^{\gamma^\neq{}'}$. Moreover, if $g_{\sigma'}^{\gamma'}\in \hat{A}_n^0\cup \hat{A}_n^=$, then $[g_\sigma^\gamma,g_{\sigma'}^{\gamma'}]\neq 0$ if and only if $S^\neq(\gamma)\cap S^=(\gamma')\neq \emptyset$.
\end{corollary}

This corollary gives a practical commutation criterion in terms of the sets $S^0(\gamma)$, $S^=(\gamma)$, and $S^\neq(\gamma)$: non-commutation is only possible if the generators share at least one mode where at least one of them has a different number of creation and annihilation operators, and the parts containing all modes with such property differ.

\begin{proof}
    The first claim is an immediate consequence of Theorem~\ref{important:theorem:commutators}, obtained by considering the contraposition of the respective implications. For the second part, let $g_{\sigma'}^{\gamma'}\in \hat{A}_n^0\oplus\hat{A}_n^=$. Thus $\gamma'\equiv\tilde{\gamma}\in \N_=^{2n}$ and $S^\neq(\tilde{\gamma})=\emptyset$. Moreover, since we assume $g_{\sigma'}^{\tilde{\gamma}}\neq 0$, one necessarily has $\sigma'=+$ and $g_{\sigma'}^{\tilde{\gamma}}=g_+^{\gamma^\neq{}'}a^{\tilde{\gamma}}$, where $g_+^{\gamma^\neq{}'}=g_+^{0}=2i$. Thus, condition~\conditionref{cond:noncommuting:2}, implies either $\gamma^\neq\neq 0$, where $g_\sigma^\gamma=g_\sigma^{\gamma^\neq}a^{\gamma^=}$, or $\gamma^\neq=0$ and $\sigma=-$. However, the latter would imply that $g_\sigma^\gamma=0$ and therefore violate the initial assumption that $g_\sigma^\gamma$ is a non-vanishing generator. It follows that $S^\neq(\gamma)\neq \emptyset$. Condition~\conditionref{cond:noncommuting:1} must be simultaneously satisfied. However, since $S^\neq(\gamma')=S^\neq(\tilde{\gamma})=\emptyset$, one is left with $S^\neq(\gamma)\cap S^=(\tilde{\gamma})\neq\emptyset$. Note that $S^\neq(\gamma)\neq \emptyset$ is a prerequisite for $S^\neq(\gamma)\cap S^=(\tilde{\gamma})\neq\emptyset$ to hold. Thus, we can conclude that $[g_\sigma^\gamma,g_+^{\tilde{\gamma}}]\neq 0$ if and only if $S^\neq(\gamma)\cap S^=(\tilde{\gamma})\neq \emptyset$.
\end{proof}

\begin{corollary}\label{cor:cor:important:theorem:commutators}
    Let $g_\sigma^\gamma,g_{\sigma'}^{\gamma'}\in\hat{A}_n$ be two distinct non-vanishing generators. Furthermore, let these generators be such that one of the following conditions hold: 
    \setcounter{theoremcondition}{0}
    \begin{itemize}
        \item[] \conditionmark\label{cond:noncommuting-special:1} $\{g_{\sigma}^{\gamma},g_{\sigma'}^{\gamma'}\}\not\subseteq\hat{A}_n^{0}\oplus\hat{A}_n^=$, while either $g_\sigma^\gamma\in \hat{A}_n^0\oplus\hat{A}_n^=$ or $g_{\sigma'}^{\gamma'}\in \hat{A}_n^0\oplus\hat{A}_n^=$,
        \item[] \conditionmark\label{cond:noncommuting-special:2} $\{g_{\sigma}^{\gamma},g_{\sigma'}^{\gamma'}\}\not\subseteq\hat{A}_n^{1}\oplus\hat{A}_n^\mathrm{om}$, while either $g_\sigma^\gamma\in \hat{A}_n^1\oplus\hat{A}_n^\mathrm{om}$ or $g_{\sigma'}^{\gamma'}\in \hat{A}_n^1\oplus\hat{A}_n^\mathrm{om}$,
        \item[] \conditionmark\label{cond:noncommuting-special:3} $\{g_{\sigma}^{\gamma},g_{\sigma'}^{\gamma'}\}\not\subseteq\hat{A}_n^{2}\oplus\hat{A}_n^\perp$, while either $g_\sigma^\gamma\in \hat{A}_n^2\oplus\hat{A}_n^\perp$ or $g_{\sigma'}^{\gamma'}\in \hat{A}_n^2\oplus\hat{A}_n^\perp$,
    \end{itemize}
    Then $[g_\sigma^\gamma,g_{\sigma'}^{\gamma'}]\neq 0$ if and only if $S^\neq (\gamma)\cap (S^=(\gamma')\cup S^\neq (\gamma'))\neq\emptyset$ or $S^\neq (\gamma')\cap (S^=(\gamma)\cup S^\neq (\gamma))\neq\emptyset$.
\end{corollary}

This corollary shows that, for generators not simultaneously confined to any of the special subspaces $\hat{A}_n^0\oplus\hat{A}_n^=$, $\hat{A}_n^1\oplus\hat{A}_n^\mathrm{om}$, or $\hat{A}_n^2\oplus\hat{A}_n^\perp$, the commutation behaviour is governed solely by the overlap of the sets $S^\neq(\gamma)$ and $S^=(\gamma)$.

\begin{proof}
    This is an immediate consequence of Corollary~\ref{cor:important:theorem:commutators} and Definition~\ref{definition:vector:spaces:A}. Consider, for instance, a generator $g_{\sigma}^{\gamma}\in\hat{A}_n^1$. By virtue of Definition~\ref{definition:vector:spaces:A}, a second generator $g_{\sigma''}^{\gamma''}$ of the form $g_{\sigma''}^{\gamma'}=g_\sigma^\gamma a^{\tilde{\gamma}}$ with $\tilde{\gamma}\in\N_=^{2n}$ must belong to either $\hat{A}_n^1$ or $\hat{A}_n^\mathrm{om}$. Thus, the condition $g_{\sigma'}^{\gamma'}\notin\hat{A}_n^1\oplus\hat{A}_n^\mathrm{om}$ (and hence $\{g_{\sigma}^{\gamma},g_{\sigma'}^{\gamma'}\}\not\subseteq\hat{A}_n^{1}\oplus\hat{A}_n^\mathrm{om}$, i.e., condition~\conditionref{cond:noncommuting-special:2} of the statement) implies $g_{\sigma'}^{\gamma'}$ is never of the form $g_{\sigma'}^{\gamma'}=g_\sigma^\gamma a^{\tilde{\gamma}}$.

    Then, by virtue of Corollary~\ref{cor:important:theorem:commutators}, condition~\conditionref{cond:noncommuting:2} there (i.e., $g_\sigma^{\gamma^\neq}\neq g_{\sigma'}^{\gamma'{}^\neq}$) is always fulfilled, and it follows that $[g_\sigma^\gamma,g_{\sigma'}^{\gamma'}]\neq 0$ if and only if $S^\neq (\gamma)\cap (S^=(\gamma')\cup S^\neq (\gamma'))\neq\emptyset$ or $S^\neq (\gamma')\cap (S^=(\gamma)\cup S^\neq (\gamma))\neq\emptyset$. The remaining cases can be verified analogously and are left to the interested reader.
\end{proof}

\begin{corollary}\label{cor:centralizer:cond:important:theorem:commutators}
    Let $g_\sigma^\gamma,g_{\sigma'}^{\gamma'}\in\hat{A}_n$, and let $X\in\hat{A}_n^0$ be a free Hamiltonian. Assume that $g_\sigma^\gamma\notin C_{\hat{A}_n}(X)$ and $g_{\sigma'}^{\gamma'}\in C_{\hat{A}_n}(X)$. Then $[g_\sigma^\gamma,g_{\sigma'}^{\gamma'}]=0$ if and only if $S^\neq(\gamma)\subseteq S^0(\gamma')$ and $S^\neq(\gamma')\subseteq S^0(\gamma)$.
\end{corollary}

This corollary shows that, for a fixed free Hamiltonian $X\in\hat{A}_n^0$, the commutation relation between two generators, one in its centralizer and one not in its centralizer, reduces to the structural condition of Theorem~\ref{important:theorem:commutators}~\conditionref{cond:commuting:1}.

\begin{proof}
    Let $g_\sigma^\gamma,g_{\sigma'}^{\gamma'}$ be as stated in the claim above. Theorem~\ref{important:theorem:commutators} guarantees that $[g_\sigma^\gamma,g_{\sigma'}^{\gamma'}]=0$ if and only if either \proofbranchanchor{a}\label{alternative:centralizing:a}(a) $g_\sigma^\gamma=g_\sigma^{\gamma^\neq}a^{\tilde{\gamma}}$ and $g_{\sigma'}^{\gamma'}=g_\sigma^{\gamma^\neq}a^{\tilde{\gamma}'}$ for appropriate $\tilde{\gamma},\tilde{\gamma}'\in\N_=^{2n}$, or \proofbranchanchor{b}\label{alternative:centralizing:b}(b) $S^\neq(\gamma)\subseteq S^0(\gamma')$ and $S^\neq(\gamma')\subseteq S^0(\gamma)$. Suppose that condition (\ref{alternative:centralizing:a}) holds. Then, by virtue of Lemma~\ref{obvious:lemma:first} and Proposition~\ref{important:chi:map:proposition} one has
    \begin{align*}
        0\neq\x{\vec{X}}{\gamma}=\x{\vec{X}}{\gamma^\neq+\tilde{\gamma}}=\x{\vec{X}}{\gamma^\neq}=\x{\vec{X}}{\gamma^\neq+\tilde{\gamma}'}=\x{\vec{X}}{\gamma'}=0,
    \end{align*}
    which is impossible. Hence, condition (\ref{alternative:centralizing:a}) cannot hold, and condition (\ref{alternative:centralizing:b}) must hold instead. This completes this proof.
\end{proof}

\begin{lemma}\label{cor:a:sigma:gamma:a:gamma:tilde:important:theorem:commutators}
     Let $g_\sigma^\gamma,g_{\sigma'}^{\gamma'}\in\hat{A}_n$ be such that $[g_\sigma^\gamma,g_{\sigma'}^{\gamma'}]\neq 0$. Then $[g_{\sigma'}^{\gamma'},g_{\sigma''}^{\gamma''}]\neq 0$ for all $g_{\sigma''}^{\gamma''}\in\hat{A}_n$ such that $g_{\sigma''}^{\gamma''}=g_{\sigma}^\gamma a^{\tilde{\gamma}}$.
\end{lemma}

\begin{proof}
    Let $g_\sigma^\gamma,g_{\sigma'}^{\gamma'}\in\hat{A}_n$ as stated above. By Equations~\eqref{eq:skew-generators} and~\eqref{eqn:a:gamma:gamma:prime}, the highest-degree part of $g_\sigma^\gamma a^{\tilde\gamma}$ is $g_\sigma^{\gamma+\tilde\gamma}$. Since the product $g_\sigma^\gamma a^{\tilde\gamma}$ is a single generator $g_{\sigma''}^{\gamma''}$, we have $\sigma''=\sigma$ and $\gamma''=\gamma+\tilde\gamma$. Both $g_\sigma^\gamma$ and $g_{\sigma''}^{\gamma''}$ are skew-hermitian and $a^{\tilde\gamma}$ is hermitian. Taking adjoints yields $a^{\tilde\gamma}g_\sigma^\gamma=-(g_\sigma^\gamma a^{\tilde\gamma})^\dag=g_\sigma^\gamma a^{\tilde\gamma}$. Thus $g_\sigma^\gamma$ commutes with $g_+^{\tilde\gamma}=2ia^{\tilde\gamma}$, so Corollary~\ref{cor:important:theorem:commutators} implies that $S^\neq(\gamma)\cap S^=(\tilde\gamma)=\emptyset$. Adding $\tilde\gamma\in\N_0^{2n}$ therefore leaves both exponents unchanged on every unequal mode of $\gamma$, giving $(\gamma'')^\neq=\gamma^\neq$. Now suppose, for the sake of contradiction, that $[g_{\sigma'}^{\gamma'},g_{\sigma''}^{\gamma''}]=0$ with $g_{\sigma''}^{\gamma''}=g_\sigma^\gamma a^{\tilde{\gamma}}$. Since $(\gamma'')^\neq=\gamma^\neq$ and $\sigma''=\sigma$, Theorem~\ref{important:theorem:commutators} leaves two alternatives. Either \proofbranchanchor{a}\label{alternative:commutator-transfer:a}(a) $g_{\sigma'}^{\gamma'}=g_\sigma^{\gamma^\neq} a^{\tilde{\gamma}'}$ for some diagonal multi-index $\tilde{\gamma}'\in\N_=^{2n}$, or \proofbranchanchor{b}\label{alternative:commutator-transfer:b}(b) $S^\neq(\gamma'')\subseteq S^0(\gamma')$ and $S^\neq(\gamma')\subseteq S^0(\gamma'')$. If (\ref{alternative:commutator-transfer:a}) holds, then it follows from Theorem~\ref{important:theorem:commutators} that $[g_\sigma^\gamma,g_{\sigma'}^{\gamma'}]=0$, which contradicts the initial assumption. By construction, one furthermore has that $S^\neq(\gamma)=S^\neq (\gamma'')$ and $S^0(\gamma'')\subseteq S^0(\gamma)$. Thus, if (\ref{alternative:commutator-transfer:b}) holds, it follows that $S^\neq(\gamma)=S^\neq(\gamma'')\subseteq S^0(\gamma')$ and $S^\neq(\gamma')\subseteq S^0(\gamma'')\subseteq S^0(\gamma)$. According to Theorem~\ref{important:theorem:commutators}, this implies $[g_\sigma^\gamma,g_{\sigma'}^{\gamma'}]=0$, again contradicting the initial assumption. Thus, neither (\ref{alternative:commutator-transfer:a}) nor (\ref{alternative:commutator-transfer:b}) can hold, and one must have $[g_{\sigma'}^{\gamma'},g_{\sigma''}^{\gamma''}]\neq 0$, which completes this proof.
\end{proof}
\subsection{Preliminary multi-index vector-space analysis}
We now turn to the study of the space of multi-indices $\gamma$. We have assumed that, in some instances, $\gamma\in\Z^{2n}$, while in problems at hand we are restricted to operators $g^\gamma_\sigma\in\hat{A}_n$ with $\gamma\in\Np{2n}$. 
In this subsection we establish several basic properties of the objects introduced in Definition~\ref{definition:index:sets:1}, in particular the sets $S^0(\gamma)$, $S^=(\gamma)$, and $S^\neq(\gamma)$.

\begin{proposition}\label{proposition:properties:sets:first}
Let  $\gamma\in\N_{\geq0}^{2n}$. Then the following properties apply:
\begin{align*}
\left\{
\begin{array}{ll}
S^0(\gamma+\gamma^\dag)&=S^0(\gamma)\\
S^=(\gamma+\gamma^\dag)&=S^=(\gamma)\cup S^\neq(\gamma)\\
S^\neq(\gamma+\gamma^\dag)&=\emptyset
\end{array}
\right.,
\quad\quad
\left\{
\begin{array}{ll}
S^0(\gamma-\gamma^\dag)&=S^0(\gamma)\cup S^=(\gamma)\\
S^=(\gamma-\gamma^\dag)&=\emptyset\\
S^\neq(\gamma-\gamma^\dag)&=S^\neq(\gamma)
\end{array}
\right..
\end{align*}
\end{proposition}
\begin{proof}
The proof is straightforward: each statement follows directly from the definitions of $S^0(\gamma)$, $S^=(\gamma)$, and $S^\neq(\gamma)$ in terms of the entries $\alpha_k$ and $\beta_k$, applied to $\gamma\pm\gamma^\dag$.
\end{proof}

\begin{proposition}\label{proposition:properties:sets:second}
Let  $\gamma,\gamma'\in\N_{\geq0}^{2n}$ and $\tilde{\gamma}\in\N_=^{2n}$. Then: \setcounter{theoremcondition}{0}\conditionmark\label{cond:diagonal-index-properties:1} $S^0(\gamma+\tilde{\gamma})=S^0(\gamma)\cap S^0(\tilde{\gamma})$; \conditionmark\label{cond:diagonal-index-properties:2} $S^=(\gamma+\tilde{\gamma})=S^=(\gamma)\cup (S^0(\gamma)\cap S^=(\tilde{\gamma}))$; \conditionmark\label{cond:diagonal-index-properties:3} $S^\neq(\gamma+\tilde{\gamma})=S^\neq(\gamma)$; \conditionmark\label{cond:diagonal-index-properties:4} $S^\neq(\gamma+\gamma')\subseteq S^\neq (\gamma)\cup S^\neq(\gamma')$.
\end{proposition}
\begin{proof}
The proof is straightforward: each identity follows from verifying, for each mode index $k$, how the conditions $\alpha_k=\beta_k=0$, $\alpha_k=\beta_k\neq 0$, and $\alpha_k\neq\beta_k$ transform under the addition of $\tilde{\gamma}\in\N_=^{2n}$ and $\gamma'\in\Np{2n}$ respectively. The direct verification is left to the interested reader.
\end{proof}

\begin{lemma}\label{lemma:chi:gamma:plus:tilde:gamma}
Let $\gamma,\gamma'\in\N_{\geq0}^{2n}$. Suppose there exists non-zero $X\in\hat{A}_n^0$ such that $\x{\vec{X}}{\gamma}=\kappa\neq0$ and $\x{\vec{X}}{\gamma'}=0$. Then $\gamma+\gamma'\notin\N_=^{2n}$.
\end{lemma}
\begin{proof}
The proof is straightforward. In fact, by virtue of Proposition~\ref{important:chi:map:proposition}, we know that $\x{\vec{X}}{\tilde{\gamma}}=0$ for all non-zero $X\in\hat{A}_n^0$ and $\tilde{\gamma}\in\N_=^{2n}$. Now assume, for sake of contradiction, that $\gamma+\gamma'=\tilde{\gamma}\in\N_=^{2n}$. We would, according to Proposition~\ref{important:chi:map:proposition}, obtain $0=\x{\vec{X}}{\tilde{\gamma}}=\x{\vec{X}}{\gamma+\gamma'}=\x{\vec{X}}{\gamma}+\x{\vec{X}}{\gamma'}=\x{\vec{X}}{\gamma}=\kappa\neq0$, which is impossible. Thus $\gamma+\gamma'\notin\N_=^{2n}$.
\end{proof}

One might conjecture that, for any free Hamiltonian $X\in\hat{A}_n$, the only $\gamma'\in\N_{\geq0}^{2n}$ that satisfies $\x{\vec{X}}{\gamma+\gamma'}=0$ for a given $\gamma\in\Np{2n}$ must be of the form $\gamma'=\gamma^\dag+\tilde{\gamma}'$, where $\tilde{\gamma}'\in\N_=^{2n}$. This is in general not correct. While $\gamma'=\gamma^\dag+\tilde{\gamma}'$ does satisfy this property, it must not be unique.

Next, we show that the set $S^\neq_\text{max}(\mathcal{G}):=\cup_{g_\sigma^\gamma\in\mathcal{G}}S^\neq(\gamma)$ is preserved under the operation $\mathcal{G}\mapsto\langle\mathcal{G}\rangle_\mathrm{Lie}$ for any subset $\mathcal{G}\subseteq\hat{A}_n$. In other words, starting from a generating set $\mathcal{G}$, the Lie algebra $\lie{\mathcal{G}}$ does not enlarge the maximal set of indices on which the corresponding multi-indices are unequal.

\begin{proposition}\label{prop:conseravtion:S:neq:max}
    Let $\mathcal{G}\subseteq\hat{A}_n$ be a set of generators.
    Then:
\begin{align*}
    \Smax{\neq}{\mathcal{G}}=\bigcup_{g_\sigma^\gamma\in \Pi(\lie{\mathcal{G}})}S^\neq(\gamma)=\Smax{\neq}{\lie{\mathcal{G}}}.
\end{align*}
\end{proposition}

\begin{proof}

The claim can be shown by a direct computation. Indeed
\begin{align*}
    [g_\sigma^\gamma,g_{\sigma'}^{\gamma'}]&=\lambda_\sigma\lambda_{\sigma'}[a^{\gamma^\dag}{+}\sigma a^\gamma, a^{\gamma'{}^\dag}{+}\sigma'a^{\gamma'}]=\lambda_\sigma\lambda_{\sigma'}\left(\sigma\sigma'([a^\gamma,a^{\gamma'}]-\sigma\sigma'[a^\gamma,a^{\gamma'}]^\dag)+\sigma'([a^{\gamma^\dag},a^{\gamma'}]-\sigma\sigma'[a^{\gamma^\dag},a^{\gamma'}]^\dag)\right),
\end{align*}
where we defined $\lambda_+=i$ and $\lambda_-=1$. Thus, it suffices to consider the commutators:
\begin{align*}
    [a^\gamma,a^{\gamma'}]=[(a_1^\dag)^{\alpha_1}a_1^{\beta_1},&(a_1^\dag)^{\alpha_1'}a_1^{\beta_1'}](a_2^\dag)^{\alpha_2'}a_2^{\beta_2'}\ldots(a_n^\dag)^{\alpha_n}a_n^{\beta_n}+\ldots\\
    &+(a_1^\dag)^{\alpha_1}a_1^{\beta_1}\ldots(a_{n-1}^\dag)^{\alpha_{n-1}'}a_{n-1}^{\beta_{n-1}'}[(a_n^\dag)^{\alpha_n}a_n^{\beta_n},(a_n^\dag)^{\alpha_n'}a_n^{\beta_n'}].
\end{align*}
This reduces the computation to the single-mode case (cf. equation (6.2) from~\cite{Mansour:2016}). For each mode $k$, one has
\begin{align*}
    &[(a_k^\dag)^{\alpha_k}a_k^{\beta_k},(a_k^\dag)^{\alpha_k'}a_k^{\beta_k'}]=(a_k^\dag)^{\alpha_k}[a_k^{\beta_k},(a_k^\dag)^{\alpha_k'}]a_k^{\beta_k'}-(a_k^\dag)^{\alpha_k'}[a_k^{\beta_k'},(a_k^\dag)^{\alpha_k}]a_k^{\beta_k}\\
    &=\sum_{j=1}^{\min(\alpha_k',\beta_k)}j!\binom{\beta_k}{j}\binom{\alpha_k'}{j}(a_k^\dag)^{\alpha_k'+\alpha_k-j}a_k^{\beta_k+\beta_k'-j}-\sum_{j=1}^{\min(\alpha_k,\beta_k')}j!\binom{\beta_k'}{j}\binom{\alpha_k}{j}(a_k^\dag)^{\alpha_k+\alpha_k'-j}a_k^{\beta_k+\beta_k'-j},
\end{align*}
as well as
\begin{align*}
    (a_k^\dag)^{\alpha_k}a_k^{\beta_k}(a_k^\dag)^{\alpha_k'}a_k^{\beta_k'}&=(a_k^\dag)^{\alpha_k+\alpha_k'}a_k^{\beta_k+\beta_k'}+(a_k^\dag)^{\alpha_k}[a_k^{\beta_k},(a_k^\dag)^{\alpha_k'}]a_k^{\beta_k'}\\
    &=\sum_{j=0}^{\min(\alpha_k',\beta_k)}j!\binom{\beta_k}{j}\binom{\alpha_k'}{j}(a_k^\dag)^{\alpha_k+\alpha_k'-j}a_k^{\beta_k+\beta_k'-j}.
\end{align*}
This shows that $[g_\sigma^\gamma,g_{\sigma'}^{\gamma'}]=\sum_{p\in\mathcal{P}}C_p g_{-\sigma\sigma'}^{\gamma_p}$, where, for each $p\in\mathcal{P}$, either $\gamma_p=\gamma+\gamma'-\tau(R)$ or $\gamma_p=\Theta(\gamma+\gamma'{}^\dag)-\tau(S)$ for appropriate multisets $R,S$. Hence, for every such $\gamma_p$, one has, by virtue of Proposition~\ref{proposition:properties:sets:second}, $S^\neq (\gamma_p)\subseteq S^\neq(\gamma+\gamma')\cup S^\neq (\gamma+\gamma'{}^\dag)\subseteq(S^\neq (\gamma)\cup S^\neq (\gamma'))\cup (S^\neq(\gamma)\cup S^\neq(\gamma'{}^\dag))\subseteq S^\neq (\gamma)\cup S^\neq(\gamma')$. In particular $S^\neq(\gamma_p)\subseteq \Smax{\neq}{\{g_\sigma^\gamma,g_{\sigma'}^{\gamma'}\}}$, and consequently $\Smax{\neq}{\Pi(\{[g_\sigma^\gamma,g_{\sigma'}^{\gamma'}]\})}\subseteq \Smax{\neq}{\{g_\sigma^\gamma,g_{\sigma'}^{\gamma'}\}}$. Combining this with the observation (from Proposition~\ref{prop:projection:of:sum:vectorspaces:projection:of:individual:sets}) that, for two vector spaces $A,B\subseteq\hat{A}_n$, one has $\Pi(A+B)=\Pi(A)\cup \Pi(B)$, one concludes that $\Smax{\neq}{\mathcal{G}}=\Smax{\neq}{\lie{\mathcal{G}}}$, since obtaining $\lie{\mathcal{G}}$ is achieved by iterative commutators and linear combinations.
\end{proof}

\subsection{Properties of elements from \texorpdfstring{$\hat{A}_n^0$}{A-hat\_n\textasciicircum{}0}}
We now introduce further notation. Throughout the remainder of this manuscript, we work in the skew-hermitian Weyl algebra $\hat{A}_n$. We denote by $X:=\sum_{k=1}^{n} x_k(i a^\dag_k a_k)\in\hat{A}^0_n$ a particular linear combination of the elements $i a^\dag_k a_k$, where $x_k\in\R$ are real coefficients. We denote $\vec{X}\in\R^n$ the vector defined as $\vec{X}:=(x_1,\ldots,x_n)^\mathrm{Tp}$, in accordance with the notation introduced before.

Below, we establish several properties of the linear combinations introduced above in Definition~\ref{definition:elements:a0} and prove some basic structural results of this work. In particular, among other results, we characterize the cases where a given linear combination of generators commutes with a fixed element $X\in\hat{A}_n^0$, with focus on the properties of the generators' multi-indices as well as the functional $\xmap{\vec{X}}$.

\begin{lemma}\label{important:combination:diagonal:elements:implies:other:two:mode}
Let $g=\sum_{p\in\mathcal{P}} C_p g_{\sigma_p}^{\gamma_p}\in\hat{A}_n$ with $\gamma_p=(\alpha^{(p)},\beta^{(p)})$ be an arbitrary linear combination of non-zero, linearly independent generators $g_{\sigma_p}^{\gamma_p}$ with non-zero coefficients $C_p\in\R^*$ and indices $p\in\mathcal{P}\subseteq\N_{\geq0}$. Let $X\in\hat{A}_n^0$ be non-zero.
Then $g\in C_{\hat{A}_n}(X)$ if and only if $\x{\vec{X}}{\gamma_p}=0$ for all $p\in\mathcal{P}$.
\end{lemma}

\begin{proof}
Recall that $C_{\hat{A}_n}(X)$ is defined as the set of all elements in $\hat{A}_n$ that commute with $X$. Assume now that $g\in C_{\hat{A}_n}(X)$, i.e., $0=[X,g]=\sum_{p\in\mathcal{P}}C_p \sigma_p\x{\vec{X}}{\gamma_p}g_{-\sigma_p}^{\gamma_p}$, where we have used the linearity of the commutator and Lemma~\ref{obvious:lemma:first} to obtain the last equality. If $\gamma_p\in\N_=^{2n}$, one has simultaneously $g_-^{\gamma_p}=0$ and $\x{\vec{X}}{\gamma_p}=0$. Thus, for every generator in the expansion of $[X,g]$ for which $g_{-\sigma_p}^{\gamma_p}$ itself vanishes, one already has $\x{\vec{X}}{\gamma_p}=0$. The remaining generators $g_{-\sigma_p}^{\gamma_p}$ are linearly independent and non-vanishing. Therefore, one must have that $\x{\vec{X}}{\gamma_p}=0$ for all $p\in\mathcal{P}$. The converse direction is an immediate consequence of the computation $[X,g]=\sum_{p\in\mathcal{P}}C_p \sigma_p\x{\vec{X}}{\gamma_p}g_{-\sigma_p}^{\gamma_p}$, which vanishes identically if $\x{\vec{X}}{\gamma_p}=0$ for all $p\in\mathcal{P}$.
\end{proof}

Note that Lemma~\ref{important:combination:diagonal:elements:implies:other:two:mode} also applies in the special case, where the element $g\in\hat{A}_n$ coincides with a single generator, i.e., $g\equiv g_\sigma^\gamma$.

\begin{theorem}\label{important:combination:diagonal:elements:implies:amny:basis:elements:commuting}
    Let $X\in\hat{A}^0_n$ be non-zero, and let $\mathcal{G}\subseteq\hat{A}_n$ be a set of elements such that $\mathcal{G}_X\equiv\mathcal{G}_{\{X\}}\subseteq C_{\hat{A}_n}(X)$ is non-empty. Define $\mathfrak{g}_{\mathcal{G}_X}:=\langle \mathcal{G}_X\rangle_{\mathrm{Lie}}$, which is a subalgebra of $\hat{A}_n$. Then $\mathfrak{g}_{\mathcal{G}_X}\subseteq C_{\hat{A}_n}(X)$, and $\mathfrak{g}_{\mathcal{G}_X}$ is closed with respect to $\xmap{\vec{X}}$, i.e., $\mdeg(\Pi(\g_{\mathcal{G}_X}))\subseteq \operatorname{ker}(\xmap{\vec{X}})$.
\end{theorem}

Note that, similar for the convention of writing $C_{\hat{A}_n}(X)$ instead of $C_{\hat{A}_n}(\{X\})$ whenever we consider the centralizer with respect to a singleton set, we also adopt the convention of writing $\mathcal{G}_X$ when we consider a set of free Hamiltonians that contains only the single element $X$.

\begin{proof}
   We now show inductively that $\g_{\mathcal{G}_X}\subseteq C_{\hat{A}_n}(X)$. Recall that $\lie{\mathcal{G}_X}$ is constructed by a recursive process, where in each step every possible commutator and linear combination of elements in the previous step is computed and added, starting from the initial set $\mathcal{G}_X$. Thus, let $g,g'\in\mathcal{G}_X$. By definition, $[X,g]=0=[X,g']$. Jacobi's identity now yields
   \begin{align}\label{eq:jacobi-centralizer}
       [X,[g,g']]=[g,[X,g']]-[g',[X,g]]=[g,0]-[g',0]=0.
   \end{align}
   Hence $[g,g']\in C_{\hat{A}_n}(X)$. Moreover, any linear combination of such elements belongs to $C_{\hat{A}_n}(X)$ due to the bilinearity of the commutator. This concludes the base case of the induction. The induction step now follows analogously: at each stage, commutators and linear combinations of elements that already lie in $C_{\hat{A}_n}(X)$ remain within $C_{\hat{A}_n}(X)$. Therefore, $\g_{\mathcal{G}_X}\subseteq C_{\hat{A}_n}(X)$.
   Finally, by virtue of Lemma~\ref{important:combination:diagonal:elements:implies:other:two:mode}, any $\gamma\in\mdeg(\Pi(\g_{\mathcal{G}_X}))$ must satisfy $\x{\vec{X}}{\gamma}=0$, which verifies the second assertion of the claim above.
\end{proof}

\begin{corollary}[{cf.~\cite[proof of Lemma~32]{Bruschi:Xuereb:2024}}]\label{centralizer:algebra:proof}
Let $X\in\hat{A}^0_n$ be non-zero. Then its centralizer $C_{\hat{A}_n}(X)$ is a real Lie subalgebra of $\hat{A}_n$.
\end{corollary}

\begin{proposition}\label{complementary:elements:first}
Let $X\in\hat{A}^0_n$ be non-zero. Let $g_\sigma^\gamma\in C_{\hat{A}_n}(X)$ and let $g_{\hat{\sigma}}^{\hat{\gamma}}\in\hat{A}_n$. Then $\mathrm{com}:=[[g_\sigma^\gamma,g_{\hat{\sigma}}^{\hat{\gamma}}],[g_\sigma^\gamma,g_{-\hat{\sigma}}^{\hat{\gamma}}]]\in C_{\hat{A}_n}(X)$. 
\end{proposition} 
\begin{proof}
The proof is straightforward: we need to show that $[X,\mathrm{com}]=0$. We first use Jacobi's identity to compute $[X,[g_\sigma^\gamma,g_{\hat{\sigma}}^{\hat{\gamma}}]]=-[g_\sigma^\gamma,[g_{\hat{\sigma}}^{\hat{\gamma}},X]]-[g_{\hat{\sigma}}^{\hat{\gamma}},[X,g_\sigma^\gamma]]=-[g_\sigma^\gamma,[g_{\hat{\sigma}}^{\hat{\gamma}},X]]=\hat{\sigma}\x{\vec{X}}{\hat{\gamma}}[g_\sigma^\gamma,g_{-\hat{\sigma}}^{\hat{\gamma}}]$, where we have used Lemma~\ref{obvious:lemma:first} in the last equality. We then compute 
\begin{align*}
[X,\text{com}]=&[X,[[g_\sigma^\gamma,g_{\hat{\sigma}}^{\hat{\gamma}}],[g_\sigma^\gamma,g_{-\hat{\sigma}}^{\hat{\gamma}}]]]=-[[g_\sigma^\gamma,g_{\hat{\sigma}}^{\hat{\gamma}}],[[g_\sigma^\gamma,g_{-\hat{\sigma}}^{\hat{\gamma}}],X]]-[[g_\sigma^\gamma,g_{-\hat{\sigma}}^{\hat{\gamma}}],[X,[g_\sigma^\gamma,g_{\hat{\sigma}}^{\hat{\gamma}}]]]\nonumber\\
=&-\hat{\sigma}\x{\vec{X}}{\hat{\gamma}}[[g_\sigma^\gamma,g_{\hat{\sigma}}^{\hat{\gamma}}],[g_\sigma^\gamma,g_{\hat{\sigma}}^{\hat{\gamma}}]]-\hat{\sigma}\x{\vec{X}}{\hat{\gamma}}[[g_\sigma^\gamma,g_{-\hat{\sigma}}^{\hat{\gamma}}],[g_\sigma^\gamma,g_{-\hat{\sigma}}^{\hat{\gamma}}]]=0,
\end{align*}
since $[y,y]=0$ for all algebra elements $y$. This concludes the proof.
\end{proof}

We now continue with the characterization of elements that can belong to the centralizer of an element $X\in\hat{A}_n^0$.

\begin{lemma}\label{lemma:no:om:elements:centralizer:x}
Let $X=\sum_{k=1}^n x_k(i a^\dag_k a_k)\in\hat{A}^0_n$ be non-zero. Recall that $\x{\iota_k}{\gamma}=\alpha_k-\beta_k$ for $\gamma=(\alpha,\beta)\in\Np{2n}$. Then: \setcounter{theoremcondition}{0}\conditionmark\label{cond:centralizer-support:1} For all $\gamma\in\N_{\geq0}^{2n}$ such that there exists a unique $k\in\{1,\ldots,n\}$ with $\x{\iota_k}{\gamma}\neq0$ and $x_k\neq0$, it follows that $g_\sigma^\gamma\notin C_{\hat{A}_n}(X)$ for any choice of $\sigma$; \conditionmark\label{cond:centralizer-support:2} Assume that $X$ is maximal. If $g_\sigma^\gamma\in C_{\hat{A}_n}(X)$, then $|S^{\neq}(\gamma)|\neq 1$, which implies that either $g_\sigma^\gamma\in\hat{A}_n^0\oplus\hat{A}_n^=$ or $|S^{\neq}(\gamma)|\geq 2$; \conditionmark\label{cond:centralizer-support:3} If $X$ is maximal, then $C_{\hat{A}_n}(X)\cap(\hat{A}_n^1\oplus\hat{A}_n^{\mathrm{om}})=\{0\}$.
\end{lemma}

\begin{proof}
First, let $X\in\hat{A}^0_n$ be non-zero, and consider a multi-index $\gamma\in\Np{2n}$ such that there exists a unique $k\in\{1,\ldots,n\}$ for which $\x{\iota_k}{\gamma}\neq0\neq x_k$. That is, for all $k'\in\{1,\ldots,n\}$, one has $x_{k'}\x{\iota_{k'}}{\gamma}=\x{x_{k'}\iota_{k'}}{\gamma}=\delta_{kk'}\kappa$, where $\kappa\in\R^*:=\R\setminus\{0\}$. This already implies $\gamma\notin\N_=^{2n}$ (see Proposition~\ref{important:chi:map:proposition}) and therefore $g_\pm^{\gamma}\neq0$. Then, by virtue of Proposition~\ref{important:chi:map:proposition}, we have $[X,g_\sigma^\gamma]=\sigma\x{\vec{X}}{\gamma}g_{-\sigma}^\gamma=\sigma x_k \x{\iota_k}{\gamma} g_{-\sigma}^\gamma=\sigma\kappa g_{-\sigma}^\gamma\neq0$. Thus $g_\sigma^\gamma\notin C_{\hat{A}_n}(X)$. This is for any $\sigma\in\{\pm\}$ and for all $\gamma$ with the aforementioned property, which proves~\conditionref{cond:centralizer-support:1}.

Claim~\conditionref{cond:centralizer-support:2} is trivial: in fact, we compute $[X,g_\sigma^\gamma]=\sigma\x{\vec{X}}{\gamma}g_{-\sigma}^\gamma=\sigma \sum_{k=1}^{n} x_k \x{\iota_k}{\gamma}g_{-\sigma}^\gamma$. Recall that $X$ is maximal and thus $x_k\neq0$ for all $k\in\{1,\ldots,n\}$. Hence, if there is only one $k\in\{1,\ldots,n\}$ such that $\x{\iota_k}{\gamma}\neq0$, we have $g_\pm^{\gamma}\neq 0$ and $[X,g_\sigma^\gamma]=\sigma x_k \x{\iota_k}{\gamma}g_{-\sigma}^\gamma\neq0$, and it therefore occurs that $g_\sigma^\gamma \notin C_{\hat{A}_n}(X)$. Therefore, $|S^\neq(\gamma)|\neq1$ and it follows as a trivial consequence that either $g_\sigma^\gamma\in\hat{A}_n^0\oplus\hat{A}_n^=$ or $|S^\neq(\gamma)|\geq2$.

The contrapositive of claim~\conditionref{cond:centralizer-support:2} implies the following for a maximal $X$: if $|S^{\neq}(\gamma)|= 1$, then $g_\sigma^\gamma\notin C_{\hat{A}_n}(X)$. Since any generator $g_\sigma^\gamma\in\hat{A}_n^1\oplus\hat{A}_n^\mathrm{om}$ satisfies $|S^{\neq}(\gamma)|=1$ by virtue of Definition~\ref{definition:vector:spaces:A}, it follows that $g_\sigma^\gamma\notin C_{\hat{A}_n}(X)$. Therefore, by Lemma~\ref{important:combination:diagonal:elements:implies:other:two:mode}, $C_{\hat{A}_n}(X)\cap(\hat{A}_n^1\oplus\hat{A}_n^\mathrm{om})=\{0\}$. This proves~\conditionref{cond:centralizer-support:3}.
\end{proof}

The previous lemma naturally leads to the following corollary.

\begin{corollary}\label{corollary:no:one:mode:elements:centralizer:x}
Let $X\in\hat{A}^0_n$ be non-zero. Then: \setcounter{theoremcondition}{0}\conditionmark\label{cond:centralizer-single-mode:1} For each $k\in\{1,\ldots,n\}$ such that $x_k\neq0$, it follows that $\hat{A}_1(k)\cap C_{\hat{A}_n}(X)=\hat{A}^0_1(k)\oplus\hat{A}^=_1(k)$; \conditionmark\label{cond:centralizer-single-mode:2} If $X$ is maximal, then $\hat{A}_1(k)\cap C_{\hat{A}_n}(X)=\hat{A}^0_1(k)\oplus\hat{A}^=_1(k)$ for all $k\in\{1,\ldots,n\}$.
\end{corollary}
\begin{proof}
The proof of~\conditionref{cond:centralizer-single-mode:1} is a straightforward consequence of Lemma~\ref{lemma:no:om:elements:centralizer:x}. In fact, let $x_k\neq0$  and $g_\sigma^\gamma\in\hat{A}_1(k)$. Then, by virtue of Definition~\ref{definition:subvector:spaces:Ap}, one has $\alpha_p=\beta_p=0$ for all $p\in\{1,\ldots,n\}$ with $p\neq k$. Consider now the case $\alpha_k\neq\beta_k$. Using Proposition~\ref{important:chi:map:proposition} and Lemma~\ref{obvious:lemma:first}, we obtain $[X,g_\sigma^\gamma]=\sigma x_k\x{\iota_k}{\gamma}g_{-\sigma}^\gamma$. Note that $g_{-\sigma}^\gamma\neq0$, since we assume $\alpha_k\neq\beta_k$. Thus, the commutator vanishes if and only if $\x{\iota_k}{\gamma}=\alpha_k-\beta_k=0$ which is excluded by the initial assumption $\alpha_k\neq\beta_k$.

Consider, on the other hand, the case $\alpha_k=\beta_k$, i.e., $g_\sigma^\gamma\in\hat{A}_1^0(k)\oplus\hat{A}_1^=(k)$. In this situation, the same computation yields $[X,g_\sigma^\gamma]=0$. According to Lemma~\ref{important:combination:diagonal:elements:implies:other:two:mode}, an element of $\hat{A}_1(k)$ commutes with $X$ if and only if every generator occurring with non-zero coefficient in its basis expansion does. Hence precisely the diagonal generators can occur. By Definition~\ref{definition:vector:spaces:A}, those of degree zero or two and those of degree at least four form disjoint subsets of the basis $\mathcal{B}$, whose spans give the asserted direct sum. This proves~\conditionref{cond:centralizer-single-mode:1}.

The proof of~\conditionref{cond:centralizer-single-mode:2} is an immediate consequence of~\conditionref{cond:centralizer-single-mode:1}. Indeed, if $X$ is maximal we have that $x_k\neq0$ for all $k\in\{1,\ldots,n\}$, and therefore it follows that $\hat{A}_1(k)\cap C_{\hat{A}_n}(X)=\hat{A}^0_1(k)\oplus\hat{A}^=_1(k)$ for all $k\in\{1,\ldots,n\}$.
\end{proof}

We now proceed by proving an important lemma that sheds light on commutativity properties of elements of the algebra.

\begin{lemma}\label{lemma:commutator:two:elements:one:commutant}
Let $X\in\hat{A}^0_n$ be non-zero, and let $g_{\hat{\sigma}}^{\hat{\gamma}}\in C_{\hat{A}_n}(X)$ while $g_\sigma^\gamma\notin C_{\hat{A}_n}(X)$. Then: \setcounter{theoremcondition}{0}\conditionmark\label{cond:commutator-centralizer:1} $[g_{\hat{\sigma}}^{\hat{\gamma}},g_{\pm\sigma}^\gamma]=0$ if and only if $[g_{\hat{\sigma}}^{\hat{\gamma}},g_{\mp\sigma}^\gamma]\in C_{\hat{A}_n}(X)$; and \conditionmark\label{cond:commutator-centralizer:2} $[g_{\hat{\sigma}}^{\hat{\gamma}},g_{\pm\sigma}^\gamma]=0$ if and only if $[g_{\hat{\sigma}}^{\hat{\gamma}},g_{\mp\sigma}^\gamma]=0$.
\end{lemma}
\begin{proof}
We use Jacobi's identity to compute $[X,[g_{\hat{\sigma}}^{\hat{\gamma}},g_\sigma^\gamma]]=-[g_{\hat{\sigma}}^{\hat{\gamma}},[g_\sigma^\gamma,X]]-[g_\sigma^\gamma,[X,g_{\hat{\sigma}}^{\hat{\gamma}}]]=\sigma\x{\vec{X}}{\gamma}[g_{\hat{\sigma}}^{\hat{\gamma}},g_{-\sigma}^\gamma]$. Thus we have $[X,[g_{\hat{\sigma}}^{\hat{\gamma}},g_\sigma^\gamma]]=\sigma\x{\vec{X}}{\gamma}[g_{\hat{\sigma}}^{\hat{\gamma}},g_{-\sigma}^\gamma]$ and the same logic yields $[X,[g_{\hat{\sigma}}^{\hat{\gamma}},g_{-\sigma}^\gamma]]=-\sigma\x{\vec{X}}{\gamma}[g_{\hat{\sigma}}^{\hat{\gamma}},g_\sigma^\gamma]$. The \enquote{if and only if} implications of claim~\conditionref{cond:commutator-centralizer:1} can be read off directly from these two expressions, since $\x{\vec{X}}{\gamma}\neq0$ due to Lemma~\ref{important:combination:diagonal:elements:implies:other:two:mode} (because $g_\sigma^\gamma\notin C_{\hat{A}_n}(X)$).

We now prove~\conditionref{cond:commutator-centralizer:2}. Suppose first that $[g_{\hat{\sigma}}^{\hat{\gamma}},g_{-\sigma}^\gamma]=0$. Then, in particular $[g_{\hat{\sigma}}^{\hat{\gamma}},g_{-\sigma}^\gamma]\in C_{\hat{A}_n}(X)$. Thus, by~\conditionref{cond:commutator-centralizer:1}, we also have that $[g_{\hat{\sigma}}^{\hat{\gamma}},g_{\sigma}^\gamma]=0$. It is immediate to use the same logic to show that $[g_{\hat{\sigma}}^{\hat{\gamma}},g_{\sigma}^\gamma]=0$ implies that $[g_{\hat{\sigma}}^{\hat{\gamma}},g_{-\sigma}^\gamma]=0$. Together, this proves~\conditionref{cond:commutator-centralizer:2}.
\end{proof}

\subsection{Complementarity}
The concept of complementary elements was first introduced in the literature~\cite{Bruschi:Xuereb:2024}. We extend and refine this concept here, as it aids in describing how certain elements transform into each other under commutation with a fixed element $X\in \hat{A}_n$.

\begin{definition}\label{complementarity}
Consider two elements $g_+,g_-\in\hat{A}_n$, not necessarily single generators. We say that $g_+$ and $g_-$ are \emph{complementary} if there exists a real number $\kappa\neq0$ and a non-zero $X\in\hat{A}^0_n$ such that $[X,g_\sigma]=\sigma \kappa g_{-\sigma}$, which is called the \emph{complementarity relation}. Notice that $0$ is complementary to itself.
\end{definition}

\begin{figure}[t]
    \centering
    \includegraphics[width=0.95\linewidth]{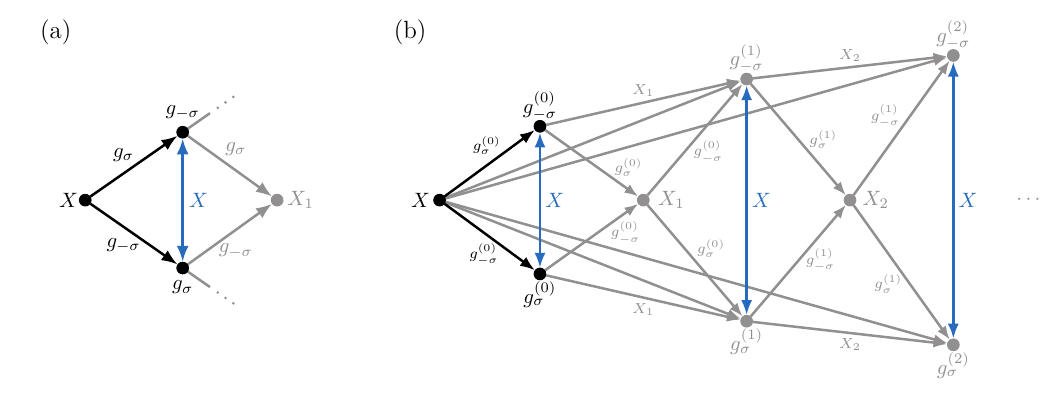}%
    \caption{Illustration of the notion of complementarity. Panel (a): visualization of a non-trivial complementary pair $g_+,g_-\in \hat{A}_n$ and the corresponding element $X\in \hat{A}_n$, satisfying $[X,g_\sigma]=\sigma\kappa g_{-\sigma}$ for some $\kappa\in \R^*$. The graph is drawn using the associated-graph formalism developed in~\cite{Heib:Graphs:2026} and recalled in Definition~\ref{def:assocaited:graph}. Panel (b): visualization of an emerging structure generated from the triple $X,g_+,g_-$ shown in panel (a). The elements $g_{\pm}^{(k)}$ are recursively defined by $g_\pm^{(k)}:=[X_k,g_\pm^{(k-1)}]$, with $g_\pm^{(0)}:=g_\pm$, while the elements are generated recursively by $X_{k+1}:=[g_-^{(k)},g_+^{(k)}]$. Each pair $g_+^{(k)},g_-^{(k)}$ satisfies an analogous complementarity relation as the initial pair $g_+^{(0)},g_-^{(0)}$  with the same $X$ and $\kappa$, i.e., $[X,g_\sigma^{(k)}]=\sigma\kappa g_{-\sigma}^{(k)}$, whereas $[X,X_k]=0$ for all $k\geq 1$.}
    \label{fig:complementarity}
\end{figure}

Figure~\ref{fig:complementarity} illustrates the complementarity relation and a construction based on complementary elements (see Definition~\ref{complementarity}). We now characterize complementary elements in terms of their decomposition into generators:

\begin{theorem}\label{general:expression:complementary:elements}
Two non-zero elements $g_+,g_-\in\hat{A}_n$ are complementary if and only if they have the form
\begin{align}\label{decomposition:complementary:elements}
g_+=&\sum_{p\in\mathcal{P}_+} C_p g_{\sigma_p}^{\gamma_p}+\sum_{r\in\mathcal{P}_-} \hat{C}_r g_{\hat{\sigma}_r}^{\hat{\gamma}_r}, & g_-=&\sum_{p\in\mathcal{P}_+} \sigma_p C_p g_{-\sigma_p}^{\gamma_p}-\sum_{r\in\mathcal{P}_-} \hat{\sigma}_r \hat{C}_r g_{-\hat{\sigma}_r}^{\hat{\gamma}_r},
\end{align}
where $\mathcal{P}_+$ and $\mathcal{P}_-$ are appropriate, potentially empty index sets, all coefficients $C_p$ and $\hat{C}_r$ are non-zero real numbers, and the generators $g_{\sigma_p}^{\gamma_p}$ and $g_{\hat{\sigma}_r}^{\hat{\gamma}_r}$ are jointly linearly independent. The multi-indices satisfy $\gamma_p>\gamma_p^\dag$ and $\hat{\gamma}_r>\hat{\gamma}_r^\dag$ for all $p\in \mathcal{P}_+$ and $r\in \mathcal{P}_-$, respectively. Write $\gamma_p=\gamma_p^\neq+\gamma_p^=$ and $\hat{\gamma}_r=\hat{\gamma}_r^\neq+\hat{\gamma}_r^=$ for the unique decompositions of these multi-indices.
There exist a non-zero $X\in\hat{A}_n^0$ and a constant $\kappa\in\R\setminus\{0\}$ such that \begin{align*}
    \x{\vec{X}}{\gamma_p}=\x{\vec{X}}{\gamma_p^\neq}&=\kappa &&\text{for all }p\in\mathcal{P}_+,\\
    \x{\vec{X}}{\hat{\gamma}_r}=\x{\vec{X}}{\hat{\gamma}_r^\neq}&=-\kappa &&\text{for all }r\in\mathcal{P}_-.
\end{align*}
\end{theorem}
\begin{proof}
Let $g_+,g_-\in\hat{A}_n$ be complementary. Thus, there exists a non-zero $X\in\hat{A}_n^0$ and a constant $\kappa\neq 0$, such that $[X,g_\sigma]=\sigma\kappa g_{-\sigma}$. We now expand the elements $g_\pm$ in terms of linearly independent generators and write 
\begin{align*}
    g_+&=\sum_{q\in\mathcal{Q}^{(+)}}C_q^{(+)}g_{\sigma_q^{(+)}}^{\gamma_q^{(+)}}, & g_-&=\sum_{q\in\mathcal{Q}^{(-)}}C_q^{(-)}g_{\sigma_q^{(-)}}^{\gamma_q^{(-)}}
\end{align*}
for appropriate index sets $\mathcal{Q}^{(\pm)}$, non-vanishing scalar coefficients $C_q^{(\pm)}\neq0$, signs $\sigma_q^{(\pm)}$, and generators $g_{\sigma}^\gamma$ with $\sigma=\sigma_q^{(\pm)}$ and $\gamma=\gamma_q^{(\pm)}$. First, we note that $\gamma_q^{(\pm)}\notin\N_=^{2n}$, since any generator with a multi-index of the form $\gamma_q^{(\pm)}\in\N_=^{2n}$  would commute trivially (and hence vanish in the commutator) with any $X\in\hat{A}_n^0$. More generally, $\gamma_q^{(\pm)}\notin \operatorname{ker}(\chi_{\vec{X}})$, since any generator with a multi-index in this kernel, independent of the form of $\sigma_q^{(\pm)}$, would commute with $X$. As commutation with $X$ preserves the multi-index (cf. Lemma~\ref{obvious:lemma:first}), no term with an index in this kernel can occur in $[X,g_\mp]=\mp\kappa g_\pm$. Since $\kappa\neq 0$, this excludes such indices from the expansion of $g_\pm$ . One can now compute:
\begin{align*}
    [X,g_\pm]=\sum_{q\in\mathcal{Q}^{(\pm)}}C_q^{(\pm)}[X,g_{\sigma_q^{(\pm)}}^{\gamma_q^{(\pm)}}]=\sum_{q\in\mathcal{Q}^{(\pm)}}\sigma_q^{(\pm)}C_q^{(\pm)}\x{\vec{X}}{\gamma_q^{(\pm)}}g_{-\sigma_q^{(\pm)}}^{\gamma_q^{(\pm)}}=\pm\kappa\sum_{q\in\mathcal{Q}^{(\mp)}}C_q^{(\mp)}g_{\sigma_q^{(\mp)}}^{\gamma_q^{(\mp)}},
\end{align*}
where the first equality stems from the bilinearity of the commutator, the second from Lemma~\ref{obvious:lemma:first}, and the last equality from the condition that $g_+$ and $g_-$ are complementary. We can now use the fact that the generators appearing in the expansion of $g_\pm$ are linearly independent, and since $\gamma_q^{(\pm)}\notin\N_=^{2n}$ and $\gamma_q^{(\pm)}\notin \operatorname{ker}(\chi_{\vec{X}})$, the same is true for the generators appearing in the expansion of $[X,g_\pm]$. Therefore, one must have $|\mathcal{Q}^{(+)}|=|\mathcal{Q}^{(-)}|$. Furthermore, for every $\gamma_q^{(\pm)}$ there must exist a $\gamma_{q'}^{(\mp)}$ such that $\gamma_q^{(\pm)}=\gamma_{q'}^{(\mp)}$ and, in addition, also $\sigma_q^{(\pm)}=-\sigma_{q'}^{(\mp)}$. Without loss of generality, we can relabel the indices so that $\mathcal{Q}^{(+)}=\mathcal{Q}^{(-)}\equiv\mathcal{Q}$. Then, in the previous condition, $q'$ can be replaced by $q$. Consequently, for all $q\in\mathcal{Q}$ one must have that $C_q^{(\pm)}\sigma_q^{(\pm)}\x{\vec{X}}{\gamma_q^{(\pm)}}=\pm\kappa C_q^{(\mp)}$. Simple algebra now yields $(C_q^{(+)})^2=(C_q^{(-)})^2$ for all $q\in\mathcal{Q}$, since
\begin{align*}
    \left(C_q^{(+)}\right)^2=-\frac{1}{\kappa}C_q^{(-)}\sigma_q^{(-)}\x{\vec{X}}{\gamma_q^{(-)}}C_q^{(+)}=\frac{1}{\kappa}C_q^{(+)}\sigma_q^{(+)}\x{\vec{X}}{\gamma_q^{(+)}}C_q^{(-)}=\left(C_q^{(-)}\right)^2.
\end{align*}
Similarly, one can show that $C_q^{(+)}(\x{\vec{X}}{\gamma_q^{(+)}})^2=\kappa^2 C_q^{(+)}$, since
\begin{align*}
    C_q^{(+)}\left(\x{\vec{X}}{\gamma_q^{(+)}}\right)^2=C_q^{(+)}\left(\x{\vec{X}}{\gamma_q^{(+)}}\sigma_q^{(+)}\right)^2=\kappa C_q^{(-)}\x{\vec{X}}{\gamma_q^{(+)}}\sigma_q^{(+)}=-\kappa C_q^{(-)}\sigma_q^{(-)}\x{\vec{X}}{\gamma_q^{(-)}}=\kappa^2 C_q^{(+)}.
\end{align*}
Consequently, $(\x{\vec{X}}{\gamma_q^{(+)}})^2=\kappa^2$, or equivalently $\x{\vec{X}}{\gamma_q^{(+)}}\in\{\pm\kappa\}$, since $C_q^{(+)}\neq0$. This also implies $C_q^{(+)}\in\{\pm C_q^{(-)}\}$. 
There are therefore two types of generators $g_{\sigma_p}^{\gamma_p}$ and $g_{\hat{\sigma}_r}^{\hat{\gamma}_r}$ in the expansions of $g_\pm$. They satisfy $\x{\vec{X}}{\gamma_p}=-\x{\vec{X}}{\hat{\gamma}_r}=\kappa$ for all $p\in\mathcal{P}_+$ and all $r\in\mathcal{P}_-$. Here we decomposed the index set $\mathcal{Q}$ into the disjoint sets $\mathcal{P}_+$ and $\mathcal{P}_-$, i.e., $\mathcal{P}_+\cap\mathcal{P}_-=\emptyset$ and $\mathcal{P}_+\cup\mathcal{P}_-=\mathcal{Q}$. Then, one has furthermore $C_p^{(+)}=\sigma_p^{(+)}C_p^{(-)}$ for all $p\in\mathcal{P}_+$, and $C_r^{(+)}=-\sigma_r^{(+)}C_r^{(-)}$ for all $r\in\mathcal{P}_-$. Appropriate renaming then yields the desired expression~\eqref{decomposition:complementary:elements}. Note that Lemma~\ref{gamma:decomposition:eq:neq} guarantees the unique decompositions $\gamma_p=\gamma_p^\neq+\gamma_p^=$ for all $p\in\mathcal{P}_+$ and $\hat{\gamma}_r=\hat{\gamma}_r^\neq+\hat{\gamma}_r^=$ for all $r\in\mathcal{P}_-$. Furthermore, Proposition~\ref{important:chi:map:proposition} yields  $\x{\vec{X}}{\gamma_p}=\x{\vec{X}}{\gamma^\neq_p}$ and $\x{\vec{X}}{\hat{\gamma}_r}=\x{\vec{X}}{\hat{\gamma}^\neq_r}$.

Proving the converse direction, namely that if $g_+$ and $g_-$ have the desired form~\eqref{decomposition:complementary:elements} then they are complementary, is straightforward and left to the interested reader.
\end{proof}
This theorem is complemented by the following corollary.

\begin{corollary}\label{general:expression:complementary:elements:corollary}
Let $X\in\hat{A}^0_n$ be non-zero and let $g_+\in\hat{A}_n$ with $g_+\notin C_{\hat{A}_n}(X)$. Then $[X,[X,g_+]]=-\kappa^2 g_+$ for a real constant $\kappa\neq0$ if and only if there exists a $g_-\in\hat{A}_n$ such that  $g_+$ and $g_-$ are complementary with complementarity relation $[X,g_\sigma]=\sigma\kappa g_{-\sigma}$. In this case, it also occurs that $[X,[X,g_\sigma]]=-\kappa^2 g_\sigma$.
\end{corollary}

\begin{proof}
The proof is straightforward. First, assume that $g_+$ and $g_-$ are complementary operators with complementary relation $[X,g_\sigma]=\sigma\kappa g_{-\sigma}$ for $\kappa\neq0$. This implies $[X,[X,g_+]]=\kappa[X,g_-]=-\kappa^2g_+$. Conversely, assume that $[X,[X,g_+]]=-\kappa^2g_+$ holds for some $\kappa\neq 0$. We now define the operator $g_-:=\kappa^{-1}[X,g_+]\in\hat{A}_n$. Then $[X,g_+]=\kappa g_-$, and $[X,g_-]=\kappa^{-1}[X,[X,g_+]]=-\kappa g_+$. Thus there exists a $g_-\in\hat{A}_n$ such that $g_+$ and $g_-$ are complementary with complementary relation $[X,g_\sigma]=\sigma\kappa g_{-\sigma}$. Moreover, one has $[X,[X,g_\sigma]]=\sigma\kappa[X,g_{-\sigma}]=-\kappa^2g_\sigma$. This completes the proof.
\end{proof}

Complementarity relations of the form considered here also arise in the root-space decomposition of $\su(N)$, see Equation~(9) of~\cite{Altafini:2002}. The spectral properties of the squared adjoint action appearing in Corollary~\ref{general:expression:complementary:elements:corollary} have recently also been exploited in the study of dynamical Lie algebras associated with variational quantum algorithms, see~\cite{Mao:2025}.

\begin{lemma}\label{lemma:complenetary:centralizer}
Let $g_+,g_-\in\hat{A}_n$ be complementary elements with complementarity relation $[X,g_\sigma]=\sigma \kappa g_{-\sigma}$ for some $X\in\hat{A}_n^0$ and $\kappa\neq0$. Then, $$[g_+,g_-]\equiv\sum_{\ell\in\mathcal{L}} C'_\ell g_{\sigma_\ell}^{\gamma_\ell}\in C_{\hat{A}_n}(X)$$ with $\x{\vec{X}}{\gamma_\ell}=0$ for all $\ell\in\mathcal{L}$, where $\mathcal{L}$ is an index set, $C'_\ell$ are real coefficients and $g_{\sigma_\ell}^{\gamma_\ell}$ are linearly independent generators.
\end{lemma}
\begin{proof}
Using Jacobi's identity, one obtains $[X,[g_+,g_-]]=-[g_+,[g_-,X]]-[g_-,[X,g_+]]=-\kappa[g_+,g_+]-\kappa[g_-,g_-]=0$, which implies that $[X,[g_+,g_-]]=0$ and thus $[g_+,g_-]\in C_{\hat{A}_n}(X)$.
Furthermore, write generically $[g_+,g_-]=\sum_{\ell\in\mathcal{L}} C'_\ell g_{\sigma_\ell}^{\gamma_\ell}$ for appropriate index set $\mathcal{L}$, real coefficients $C'_\ell$, and linearly independent generators $g_{\sigma_\ell}^{\gamma_\ell}$. We have just shown that $[g_+,g_-]\in C_{\hat{A}_n}(X)$, and thus $[X,[g_+,g_-]]=0$. This means that $0=[X,[g_+,g_-]]=\sum_{\ell\in\mathcal{L}} C'_\ell[X,g_{\sigma_\ell}^{\gamma_\ell}]=\sum_{\ell\in\mathcal{L}} \sigma_\ell \x{\vec{X}}{\gamma_\ell}C'_\ell g_{-\sigma_\ell}^{\gamma_\ell}$. Since the non-vanishing $g_{-\sigma_\ell}^{\gamma_\ell}$ are all linearly independent, it follows that $\x{\vec{X}}{\gamma_\ell}=0$ for any generator that appears in the expansion of $[g_+,g_-]$. (If $g_{-\sigma_\ell}^{\gamma_\ell}=0$, the corresponding term in the sum vanishes trivially and the condition $\x{\vec{X}}{\gamma_\ell}=0$ is automatically satisfied). This proves the claim.
\end{proof}

\subsection{Commutator Chains}
We here generalize the concept of \emph{Commutator Chains}, which was already introduced in the literature~\cite{Bruschi:Xuereb:2024} and expanded upon in~\cite{Heib:A1:2025}. Our aim is to formalize and extend these constructions in the framework of the skew-hermitian Weyl algebra $\hat{A}_n$, where they provide a systematic way to generate nested commutators of specific and useful types.

\begin{definition}\label{Commutator:Chain:General}
Given a \emph{seed element} $u^{(0)}$ and a sequence of elements $s^{(\ell)}\in\hat{A}_n$ for integers $\ell\geq0$, which we call \emph{auxiliary sequence}, we name \textit{generic Commutator Chain} any set $C^{\mathrm{gen}}\subseteq\hat{A}_n$ defined as follows:
$$C^{\mathrm{gen}}(u^{(0)},(s^{(\ell)})_{\ell\geq0}):=C^{\mathrm{gen}}:=\{u^{(\ell)}\in\hat{A}_n\;:\;u^{(\ell+1)}:=[u^{(\ell)},s^{(\ell)}]\,\,\text{for all integers}\,\,\ell\geq0,\,\,\text{with}\,\,s^{(\ell)}\in\hat{A}_n\}.$$
A Commutator Chain is understood to include its seed element, its auxiliary sequence, and the indexing of its elements $u^{(\ell)}$.
Throughout this work we set $d^{(\ell)}:=\deg(u^{(\ell)})$ unless stated otherwise. 

\end{definition}
We also introduce the following specialized Commutator Chains, which are central to our analysis and will play a key role in later arguments

\begin{definition}\label{Commutator:Chain:X:Complementary}
Let $C^{\mathrm{gen}}\subseteq\hat{A}_n$ be a generic Commutator Chain with seed element $u^{(0)}$ and auxiliary sequence $s^{(\ell)}\in\hat{A}_n$ for integers $\ell\geq0$. We say that $C(X)\equiv C^{\text{gen}}$ is an \emph{$X$-complementary Commutator Chain} if $0\neq s^{(\ell)}\in C_{\hat{A}_n}(X)$ for all $\ell\geq0$.
\end{definition}

\begin{definition}\label{Commutator:Chain:Complementary}
Consider two generic Commutator Chains $C_+^{\text{gen}}$ and $C_-^{\text{gen}}$, with seed elements $u^{(0)}_+,u^{(0)}_-$ and auxiliary sequences $s_+^{(\ell)},s_-^{(\ell)}$ for all integers $\ell\geq0$, respectively. We say that $C_+^{\text{gen}}$ and $C_-^{\text{gen}}$ are \emph{complementary Commutator Chains} if there exist an $X\in\hat{A}_n^0$ and a complementarity relation $[X,u^{(\ell)}_{\hat{\sigma}}]=\hat{\sigma}\kappa u^{(\ell)}_{-\hat{\sigma}}$ for all $\ell\geq0$, where $\hat{\sigma}\in\{\pm\}$ and $\kappa\neq0$.
\end{definition}

\begin{definition}\label{def:equivalnce:generic:comm:chains}
    Consider the two generic Commutator Chains $C^{\mathrm{gen}}_1$ and $C^{\mathrm{gen}}_2$ with seed elements $u_1^{(0)}$, $u^{(0)}_2$ and auxiliary sequences $s^{(\ell)}_1$, $s^{(\ell)}_2$ for all $\ell\in\N_{\geq0}$, respectively. For a sequence $(d^{(\ell)})_{\ell \in\N_{\geq0}}\in\Z^{\N_{\geq0}}$, we say that $C^{\mathrm{gen}}_1\upto{d^{(\ell)}}C^{\mathrm{gen}}_2$ if and only if $u_1^{(\ell)}\upto{d^{(\ell)}}u^{(\ell)}_2$ for all $\ell\in\N_{\geq0}$.
\end{definition}
\noindent It is immediate to verify that the relation $C^{\mathrm{gen}}_1\upto{d^{(\ell)}}C^{\mathrm{gen}}_2$ is an equivalence relation.

The definitions given above provide a powerful tool for structuring and analyzing nested commutators, as already observed in the literature~\cite{Bruschi:Xuereb:2024,Heib:A1:2025}. For completeness, in the box below we present as examples the original specialized Commutator Chains introduced in the foundational work on this topic~\cite{Bruschi:Xuereb:2024}.

\begin{tcolorbox}[breakable, colback=orange!3!white,colframe=ForestGreen!85!black,title=Example: Commutator Chains of Type I and Type II]
\label{example:commutator:cains:I:II}
The following two Commutator Chains are particular examples, already introduced in the literature~\cite{Bruschi:Xuereb:2024}, of the generic Commutator Chains $C^{\text{gen}}$ defined above.

\begin{example}[Commutator Chain of Type I]\label{ex:w:drift}
Consider non-zero elements $g_{\hat{\sigma}}^{\hat{\gamma}} \in \hat{A}_n$ and $g_+^{\tilde{\gamma}} \in \hat{A}_n^=$. Define the seed element $u^{(0)}_{\hat{\sigma}}:=g_{\hat{\sigma}}^{\hat{\gamma}}$, as well as the auxiliary sequence  $s^{(\ell)}:=-g_+^{\tilde{\gamma}}$ for all $\ell\in\N_{\geq0}$.
Then, we construct a Commutator Chain 
$$C_{\hat{\sigma}}^I(\hat{\gamma},\tilde{\gamma}):=\bigl\{z^{(\ell)}_{\hat{\sigma}}\in\hat{A}_n:\,\,z^{(\ell+1)}_{\hat{\sigma}}
:=[g_+^{\tilde{\gamma}},z^{(\ell)}_{\hat{\sigma}}]\,\,\text{for all integers}\,\,\ell\geq0,\,\,\text{with}\,\,z^{(0)}_{\hat{\sigma}}\equiv u^{(0)}_{\hat{\sigma}}\bigr\},$$
which we call a \emph{Commutator Chain of Type I}.
\end{example}

\begin{example}[Commutator Chain of Type II]\label{ex:w:drift:II}
Consider non-zero elements $g_{\hat{\sigma}}^{\hat{\gamma}}\in\hat{A}_n$. Define the seed element $u^{(0)}_{\hat{\sigma}}:=g_{\hat{\sigma}}^{\hat{\gamma}}$, as well as the auxiliary sequence $s^{(\ell)}:=[u^{(\ell)}_+,u^{(\ell)}_-]$ for all $\ell\in\N_{\geq0}$.
Then we construct a Commutator Chain 
$$C_{\hat{\sigma}}^{II}(\hat{\gamma}):=\{y^{(\ell)}_{\hat{\sigma}}\in\hat{A}_n:\,\,y^{(\ell+1)}_{\hat{\sigma}}
:=[y^{(\ell)}_{\hat{\sigma}},[y^{(\ell)}_+,y^{(\ell)}_-]]\,\,\text{for all integers}\,\,\ell\geq0,\,\,\text{with}\,\,y^{(0)}_{\hat{\sigma}}\equiv u^{(0)}_{\hat{\sigma}}\},$$
which we call a \emph{Commutator Chain of Type II}.
\end{example}

\end{tcolorbox}

\begin{figure}[t]
    \centering
    \includegraphics[width=0.85\linewidth]{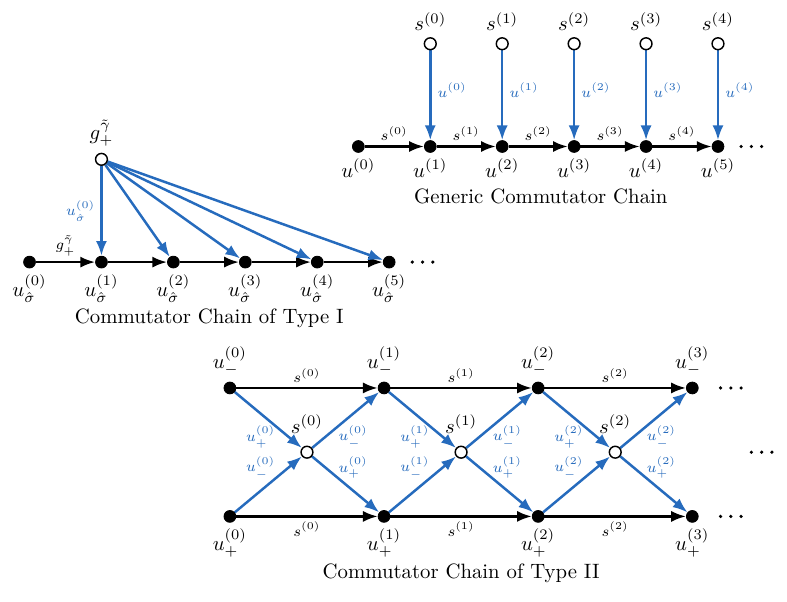}%
    \caption{Illustration of three commutator-chain constructions using the graph formalism from~\cite{Heib:Graphs:2026} and revisited in Definition~\ref{def:assocaited:graph}. Shown are from top to bottom: a generic Commutator Chain, in which the auxiliary elements $s^{(\ell)}$ vary at each step; a Commutator Chain of Type I, where the auxiliary sequence consists of a fixed element from $\hat{A}_n^0\oplus\hat{A}_n^=$; and a Commutator Chain of Type II, obtained by coupling two complementary chains, where the auxiliary element at each step is generated from the chain elements $u_+^{(\ell)}$ and $u_-^{(\ell)}$ of the previous step.}
    \label{fig:some:commutator:chains}
\end{figure}

We recall the corresponding degree formulas:

\begin{lemma}[Degrees of Commutator Chains {\cite[Theorem~46(b) and Proposition~52(2)]{Bruschi:Xuereb:2024}}]\label{lem:chain-degrees}
    Let $\gamma=(\alpha,\beta)\in\Np{2n}$ with $g_\pm^\gamma\in\mathcal{B}$. For $\sigma\in\{\pm\}$ and $\ell\in\Np{}$, the following statements hold:
    \begin{argconditions}
        \item\label{cond:chain-degree:I} \emph{Type I.} Let $\tilde\gamma=(\tilde\alpha,\tilde\alpha)$ with $\tilde\alpha\in\Np{n}$. If $\alpha_k\neq\beta_k$ and $\tilde\alpha_k\neq0$ for some $k\in\{1,\ldots,n\}$, then the chain defined by $z_\sigma^{(0)}=g_\sigma^\gamma$ and $z_\sigma^{(\ell+1)}=[g_+^{\tilde\gamma},z_\sigma^{(\ell)}]$ satisfies $\deg(z_\sigma^{(\ell)})=|\gamma|+2\ell(|\tilde\alpha|-1)$.
        \item\label{cond:chain-degree:II} \emph{Type II.} Suppose that at least one of the following conditions from Lemma~\ref{lem:perpendicular-sector} holds:
        \begin{argitems}
            \item \conditionref{cond:perpendicular:unequal}\enspace There exists an index $k\in\{1,\ldots,n\}$ such that $\alpha_k+\beta_k\geq 2$ and $\alpha_k\neq\beta_k$.
            \item \conditionref{cond:perpendicular:two}\enspace There exist two distinct indices $k,k'\in\{1,\ldots,n\}$ such that $\alpha_k+\beta_k=\alpha_{k'}+\beta_{k'}=1$.
        \end{argitems}
        Then the chains defined by $y_\pm^{(0)}=g_\pm^\gamma$ and $y_\sigma^{(\ell+1)}=[y_\sigma^{(\ell)},[y_+^{(\ell)},y_-^{(\ell)}]]$ satisfy $\deg(y_\sigma^{(\ell)})=3^\ell(|\gamma|-2)+2$.
    \end{argconditions}
\end{lemma}

Figure~\ref{fig:some:commutator:chains} illustrates the three commutator-chain constructions introduced in Definition~\ref{Commutator:Chain:General} and Examples~\ref{ex:w:drift} and~\ref{ex:w:drift:II}.
We are now in the position to prove an important structural result about the evolution of degrees along generic Commutator Chains.

\begin{proposition}\label{prop:equivalnce:generic:com:chains}
        Consider the two generic Commutator Chains $C^{\mathrm{gen}}_1$ and $C^{\mathrm{gen}}_2$  with seed elements $u_1^{(0)}$, $u^{(0)}_2$ and auxiliary sequences $s^{(\ell)}_1$, $s^{(\ell)}_2$, respectively, satisfying $u_1^{(0)}\upto{d}u^{(0)}_2$ and $s_1^{(\ell)}\upto{f^{(\ell)}}s_2^{(\ell)}$ for $d\in\N_{\geq0}$ and $f^{(\ell)}\in\N_{\geq0}$ for all $\ell\in\N_{\geq0}$, such that $\deg(u_2^{(0)})\leq d$ and $\deg(s_2^{(\ell)})\leq f^{(\ell)}$ for all $\ell\in\N_{\geq0}$. Then $C^{\mathrm{gen}}_1\upto{d^{(\ell)}}C^{\mathrm{gen}}_2$ for $d^{(\ell)}=d^{(\ell-1)}+f^{(\ell-1)}-2$ for all $\ell\in\N_{\geq1}$, with $d^{(0)}=d$. In particular, $d^{(\ell)}=d-2\ell+\sum_{j=0}^{\ell-1}f^{(j)}$ for all $\ell\in\Np{}$.
    \end{proposition}

    \begin{proof}
        This can be shown by induction. In the base case $\ell=0$, we have $u_1^{(0)}\upto{d^{(0)}}u_2^{(0)}$ by the initial conditions and $d^{(0)}=d$. Thus, we may assume that $u_1^{(\ell)}\upto{d^{(\ell)}}u_2^{(\ell)}$ with $d^{(\ell)}=d^{(\ell-1)}+f^{(\ell-1)}-2\geq \deg(u_2^{(\ell)})$. Lemma~\ref{Lemma:Commutator:Equivalence:Help:2} then yields:
        \begin{align*}
            u_1^{(\ell+1)}=[u_1^{(\ell)},s_1^{(\ell)}]\upto{g}[u_2^{(\ell)},s_2^{(\ell)}]=u_2^{(\ell+1)},
        \end{align*}
        with $g=d^{(\ell)}+f^{(\ell)}-2$. Moreover, by Lemma~\ref{lemma:weyl-degree}~\conditionref{cond:weyl-degree:commutator}, one has $\deg(u_2^{(\ell+1)})\leq \deg(u_2^{(\ell)})+\deg(s_2^{(\ell)})-2\leq d^{(\ell)}+f^{(\ell)}-2=d^{(\ell+1)}$, which completes the induction step and thereby concludes this proof.
    \end{proof}

\begin{theorem}\label{complementary:chain:property}
Let $X\in\hat{A}^0_n$ be non-zero. Consider two generic Commutator Chains $C_+^{\text{gen}},C_-^{\text{gen}}$ with seed elements $u^{(0)}_+,u^{(0)}_-$ and auxiliary sequences $(s_+^{(\ell)})_{\ell\in\Np{}},(s_-^{(\ell)})_{\ell\in\Np{}}\in(\hat{A}_n)^{\Np{}}$, respectively. Then $C_+^{\text{gen}},C_-^{\text{gen}}$ are Complementary Commutator Chains with complementarity relation $[X,u^{(\ell)}_{\hat{\sigma}}]=\hat{\sigma}\kappa u^{(\ell)}_{-\hat{\sigma}}$ for some non-zero $\kappa$, if both chains are $X$-complementary Commutator Chains with $s_+^{(\ell)}=s_-^{(\ell)}=s^{(\ell)}\in C_{\hat{A}_n}(X)$ for all $\ell\in\Np{}$, and the seed elements $u^{(0)}_+,u^{(0)}_-$ are complementary with complementarity relation $[X,u^{(0)}_{\hat{\sigma}}]=\hat{\sigma}\kappa u^{(0)}_{-\hat{\sigma}}$. In this case, one also has that $[u^{(\ell)}_{\hat{\sigma}},u^{(\ell)}_{-\hat{\sigma}}]\in C_{\hat{A}_n}(X)$ for all $\ell\in\Np{}$.
\end{theorem}

\begin{proof}
We start by assuming that both chains are $X$-complementary Commutator Chains with $s_+^{(\ell)}=s_-^{(\ell)}=s^{(\ell)}\in C_{\hat{A}_n}(X)$ for all $\ell\in\Np{}$, and $u^{(0)}_+,u^{(0)}_-$ are complementary elements with complementarity relation $[X,u^{(0)}_{\hat{\sigma}}]=\hat{\sigma}\kappa u^{(0)}_{-\hat{\sigma}}$. We then use induction to prove the claim. We already know that the claim holds for the seed elements (by assumption). Now assume that $[X,u^{(\ell)}_{\hat{\sigma}}]=\hat{\sigma}\kappa u^{(\ell)}_{-\hat{\sigma}}$ for some non-zero $\kappa$ for a given $\ell\in\Np{}$. Employing Jacobi's identity, one computes
\begin{align*}
[X,u^{(\ell+1)}_{\hat{\sigma}}]=[X,[u^{(\ell)}_{\hat{\sigma}},s^{(\ell)}]]=-[u^{(\ell)}_{\hat{\sigma}},[s^{(\ell)},X]]-[s^{(\ell)},[X,u^{(\ell)}_{\hat{\sigma}}]]=[[X,u^{(\ell)}_{\hat{\sigma}}],s^{(\ell)}]=\hat{\sigma}\kappa[u^{(\ell)}_{-\hat{\sigma}},s^{(\ell)}]=\hat{\sigma}\kappa u^{(\ell+1)}_{-\hat{\sigma}}.
\end{align*}
Here, we used the fact that $s^{(\ell)}\in C_{\hat{A}_n}(X)$ and thus $[s^{(\ell)},X]=0$, as well as the induction hypothesis that $[X,u^{(\ell)}_{\hat{\sigma}}]=\hat{\sigma}\kappa u^{(\ell)}_{-\hat{\sigma}}$. This completes the inductive step and proves the first assertion.

The claim that $[u^{(\ell)}_{\hat{\sigma}},u^{(\ell)}_{-\hat{\sigma}}]\in C_{\hat{A}_n}(X)$ for all $\ell\in\Np{}$ follows immediately from Lemma~\ref{lemma:complenetary:centralizer}.
\end{proof}

It is tempting to conjecture that the statement of Theorem~\ref{complementary:chain:property} could in fact be cast as an \enquote{if and only if} statement. However, this is generally false, as the auxiliary elements  need not coincide at every step. In the box below, we provide an example disproving this conjecture.

\begin{tcolorbox}[breakable, colback=orange!3!white,colframe=ForestGreen!85!black,title=Example: Counterexample to the \enquote{if and only if} conjecture]
\label{example:no:if:and:only:if:thm:comp:chain:prop}
\begin{example}
    Let us consider the two generic Commutator Chains $C_+^{\text{gen}},C_-^{\text{gen}}$ with seed elements $u_+^{(0)}:=i(a_1+a_1^\dag)$, $u_-^{(0)}:=a_1-a_1^\dag$ and auxiliary sequences $(s_+^{(\ell)})_{\ell\in\Np{}},(s_-^{(\ell)})_{\ell\in\Np{}}\in(\hat{A}_n)^{\Np{}}$, defined by $s_+^{(\ell)}:=ia_1^\dag a_1$, $s_-^{(\ell)}:=ia_1^\dag a_1+2ia_2^\dag a_2$ for all $\ell\in\Np{}$. One sees immediately that $[X,u_{\hat{\sigma}}^{(0)}]=\hat{\sigma}u_{-\hat{\sigma}}^{(0)}$ holds for any $X=\sum_{k=1}^nx_k(ia_k^\dag a_k)\in\hat{A}_n$ with $x_1=1$. It follows now inductively that $[X,u_{\hat{\sigma}}^{(\ell)}]=\hat{\sigma} u_{-\hat{\sigma}}^{(\ell)}$ for all $\ell\in\Np{}$, since clearly $u_{\hat{\sigma}}^{(\ell)}\in \hat{A}_1^1(1)$ and
    \begin{align*}
        &[X,u_{\hat{\sigma}}^{(\ell+1)}]=[X,[u_{\hat{\sigma}}^{(\ell)},s_{\hat{\sigma}}^{(\ell)}]]=[X,[u_{\hat{\sigma}}^{(\ell)},ia_1^\dag a_1+(1-\hat{\sigma})ia_2^\dag a_2]]=[X,[u_{\hat{\sigma}}^{(\ell)},ia_1^\dag a_1]]\\
        &=-[u_{\hat{\sigma}}^{(\ell)},[ia_1^\dag a_1,X]]-[ia_1^\dag a_1,[X,u_{\hat{\sigma}}^{(\ell)}]]=-[ia_1^\dag a_1,\hat{\sigma}u_{-\hat{\sigma}}^{(\ell)}]=\hat{\sigma}[u_{-\hat{\sigma}}^{(\ell)},ia_1^\dag a_1+(1-\hat{\sigma})ia_2^\dag a_2]=\hat{\sigma}u_{-\hat{\sigma}}^{(\ell+1)}.
    \end{align*}
    This allows the observation that Theorem~\ref{complementary:chain:property} remains valid even, in cases where one does not require $s_+^{(\ell)}=s_-^{(\ell)}$ for all $\ell\in\Np{}$, but instead imposes the weaker condition $s_+^{(\ell)}-s_-^{(\ell)}\in  C_{\hat{A}_n}(\{u_+^{(\ell)},u_-^{(\ell)}\})$ for all $\ell\in\Np{}$.
\end{example}
\end{tcolorbox}

We now prove the following theorem that describes how degrees of elements evolve along a Commutator Chain depending on the number of auxiliary elements which are of degree larger than two.

\begin{theorem}\label{complementary:chain:general:degree}
    Consider the generic Commutator Chain $C^{\mathrm{gen}}$ with seed element $u^{(0)}\neq 0$ and auxiliary sequence $(s^{(\ell)})_{\ell\in\Np{}}$. Moreover, define the sets
    \begin{align}\label{eq:chain:degree:index-sets}
        \mathcal{I}_{>2}&:=\left\{\ell\in\Np{}\;:\;\deg(s^{(\ell)})>2\right\},\;&\;\mathcal{I}_{\geq2}&:=\left\{\ell\in\Np{}\;:\;\deg(s^{(\ell)})\geq2\right\}.
    \end{align}
    Then: \setcounter{theoremcondition}{0}\conditionmark\label{cond:chain-divergence:1} The divergence $d^{(\ell)}\to\infty$ for $\ell\to\infty$ is possible only if the set $\mathcal{I}_{>2}$ contains infinitely many elements; \conditionmark\label{cond:chain-divergence:2} if $\mathcal{I}_{\geq2}$ contains only finitely many elements, then there exists an index $\hat{\ell}_*\in\Np{}$ such that $u^{(\hat{\ell}_*)}\neq 0$ and $[u^{(\hat{\ell}_*)},s^{(\hat{\ell}_*)}]=0$, and thus $u^{(\ell)}=0$ for all $\ell>\hat{\ell}_*$.
\end{theorem}

\begin{proof}
    We recall that $d^{(\ell)}:=\deg(u^{(\ell)})$ and $\deg(0):=-\infty$. We now show by induction that
    \begin{align*}
        d^{(\ell)}\leq d^{(0)}+\sum_{j=0}^{\ell-1}\deg(s^{(j)})-2\ell
    \end{align*}
    holds for all $\ell\in\Np{}$. The base case $\ell=0$ is trivially true. Thus, we consider the case $\ell+1$. Here, we find, by the induction hypothesis and Lemma~\ref{lemma:weyl-degree}~\conditionref{cond:weyl-degree:commutator}, that
    \begin{align*}
        d^{(\ell+1)}=\deg([u^{(\ell)},s^{(\ell)}])&\leq d^{(\ell)}+\deg(s^{(\ell)})-2\leq d^{(0)}+\sum_{j=0}^{\ell}\deg(s^{(j)})-2(\ell+1),
    \end{align*}
    which completes the induction step. Assume now that $\mathcal{I}_{>2}$ contains only finitely many elements. Since the terms $\deg(s^{(j)})-2$ are non-positive for all $j\notin \mathcal{I}_{>2}$, one obtains then
    \begin{align*}
        \sum_{j\in \mathcal{I}_{>2}}(\deg(s^{(j)})-2)<L_1
    \end{align*}
    for some $L_1\in\Np{}$. Hence,
    \begin{align*}
        d^{(\ell)}\leq d^{(0)}+\sum_{j=0}^{\ell-1}\left(\deg(s^{(j)})-2\right)\leq d^{(0)}+\sum_{j\in \mathcal{I}_{>2}}\left(\deg(s^{(j)})-2\right)<d^{(0)}+L_1
    \end{align*}
    for all $\ell\in\Np{}$. It follows that $d^{(\ell)}\to\infty$ for $\ell\to\infty$ is possible only if $\mathcal{I}_{>2}$ contains infinitely many elements. This completes the proof of claim~\conditionref{cond:chain-divergence:1}.
    
    Let us proceed with claim~\conditionref{cond:chain-divergence:2} and assume that $\mathcal{I}_{\geq2}$ contains only finitely many elements. This implies that there exists an index $\hat{\ell}$ such that $\hat{\ell}>\ell$ for all $\ell\in \mathcal{I}_{\geq2}$. Moreover, we may assume that $\deg(s^{(\ell)})\geq 1$ for all $\ell\in\Np{}$. Indeed, if $s^{(\ell)}=0$ or $\deg(s^{(\ell)})=0$ for some $\ell\in \Np{}$, then $s^{(\ell)}$ commutes with $u^{(\ell)}$, implying that $u^{(\ell+1)}=[u^{(\ell)},s^{(\ell)}]=0$. The claim follows then trivially. Consequently, $\deg(s^{(j)})=1$ for all $j\notin \mathcal{I}_{\geq2}$. Combining these observations yields, for all $\ell\geq\hat{\ell}$
    \begin{align*}
        d^{({\ell})}&\leq d^{(0)}+\sum_{j=0}^{\ell-1}\left(\deg(s^{(j)})-2\right)=d^{(0)}+\sum_{j\in \mathcal{I}_{\geq2}}\left(\deg(s^{(j)})-2\right)-\left({\ell}-|\mathcal{I}_{\geq2}|\right)=d^{(0)}+\sum_{j\in \mathcal{I}_{\geq2}}\left(\deg(s^{(j)})-1\right)-{\ell}.
    \end{align*}
    Since $\mathcal{I}_{\geq2}$ contains only finitely many elements, there exists an $L_2\in\Np{}$ such that
    \begin{align*}
        d^{(0)}+\sum_{j\in \mathcal{I}_{\geq2}}\left(\deg(s^{(j)})-1\right)<L_2.
    \end{align*}
    This implies that there exists an index $\ell_*>\hat{\ell}$ such that $\ell_*>L_2$ and therefore $d^{(\ell_*)}<0$. This is only possible if $u^{(\ell_*)}=0$. Let $\hat{\ell}_*+1$ be the smallest index such that $u^{(\hat{\ell}_*+1)}=0$. That is, let $\hat{\ell}_*$ be the smallest index such that $u^{(\hat{\ell}_*)}\neq 0$, while $u^{(\hat{\ell}_*+1)}=0$. The existence of this index is guaranteed by the discussion above. Moreover, the initial assumption $u^{(0)}\neq 0$ implies that $\hat{\ell}_*\in\Np{}$. Finally, the construction rule of a generic Commutator Chain implies that $u^{(\ell)}=0$ for all $\ell>\hat{\ell}_*$. This completes the proof of claim~\conditionref{cond:chain-divergence:2}.
\end{proof}

\begin{tcolorbox}[breakable, colback=orange!3!white,colframe=ForestGreen!85!black,title=Example: Diverging Commutator Chain with non-monotonically increasing degrees]
\label{example:non:momotonic:divergence}
\begin{example}
    We do now want to show that $|\mathcal{I}_{>2}|=\infty$ (see Equation~\eqref{eq:chain:degree:index-sets}) and $u^{(\ell)}\neq 0$ for all $\ell\in\Np{}$ does not imply $d^{(\ell+1)}=d^{(\ell)}+\deg(s^{(\ell)})-2$ for all $\ell\in\Np{}$. Consider, for instance, the seed element $u^{(0)}:=i(a_1+a_1^\dag)a_2^\dag a_2+i(a_3+a_3^\dag)a_4^\dag a_4$ and the auxiliary sequence $(s^{(\ell)})_{\ell\in\Np{}}\in(\hat{A}_n)^{\Np{}}$, defined by $s^{(\ell)}:=ia_1^\dag a_1 a_2^\dag a_2+i(1-\delta_{\ell N})a_3^\dag a_3 (a_4^\dag a_4)^2$ for all $\ell\in\Np{}$, and some $N\in\N_{> 2}$. Simple algebra allows us to write $$u^{(\ell)}=\epsilon^{(\ell)}g_{(-1)^{\ell}}^{(\iota_1,0)}(a_2^\dag a_2)^{\ell+1}+\epsilon^{(\ell)}g_{(-1)^\ell}^{(\iota_3,0)}(a_4^\dag a_4)^{2\ell+1}$$ for all $\ell\leq N$, where $\epsilon^{(\ell)}\in\{\pm1\}$. We consequently find $d^{(\ell)}=3+4\ell=d^{(\ell-1)}+\deg(s^{(\ell-1)})-2$ for all $0<\ell\leq N$. For $\ell=N+1$, in contrast, we obtain $u^{(N+1)}=\epsilon^{(N+1)}g_{(-1)^{N+1}}^{(\iota_1,0)}(a_2^\dag a_2)^{N+2}$, which implies $d^{(N+1)}=5+2N$. Because $N>2$, one clearly sees that $d^{(N+1)}=5+2N<3+4N=d^{(N)}<d^{(N)}+\deg(s^{(N)})-2$.
\end{example}
\end{tcolorbox}

\begin{proposition}\label{prop:commutator:cain:A1:declining}
    Let $X\in\hat{A}^0_n$ be non-zero. Consider two $X$-complementary Commutator Chains $C_+^{\text{gen}},C_-^{\text{gen}}$ with seed elements $u^{(0)}_{\hat{\sigma}}=g_{\hat{\sigma}}^{\hat{\gamma}}$, auxiliary sequences $s_{+}^{\ell}=s_-^{(\ell)}=g_{\sigma}^{\gamma}$ for $\ell\in\Np{}$, and complementarity relation $[X,u^{(\ell)}_{\hat{\sigma}}]=\hat{\sigma}\kappa u^{(\ell)}_{-\hat{\sigma}}$ for some non-zero $\kappa$. Then, if $|\gamma|<2$, there exists some $\ell_*\in\Np{}$ such that $u_{\hat{\sigma}}^{(\ell)}=0$ for all $\ell\geq\ell_*$
\end{proposition}

\begin{proof}
    The condition $|\gamma|<2$ leaves two options: \proofbranchanchor{a}\label{alternative:linear-seed:a}(a) $\gamma=0$ in the vectorial sense, or \proofbranchanchor{b}\label{alternative:linear-seed:b}(b) $\gamma=(\iota_k,0)$ for some $k$. Alternative (\ref{alternative:linear-seed:a}) is trivial, since $g_+^0=2i$ and $g_-^0=0$ both commute trivially with all elements from $\hat{A}_n$. We therefore consider alternative (\ref{alternative:linear-seed:b}). Here we have $g_\sigma^\gamma\in\hat{A}_n^1$. One can now recognize that any generator $g_{\hat{\sigma}}^{\hat{\gamma}}$ can be written as $g_{\hat{\sigma}}^{\hat{\gamma}}=\lambda_{\hat{\sigma}}((a_k^\dag)^{\hat{\beta}_k}a_k^{\hat{\alpha}_k}r^{(0)}{}^\dag+\hat{\sigma}(a_k^\dag)^{\hat{\alpha}_k}a_k^{\hat{\beta}_k}r^{(0)})$ where $r^{(0)}$ is solely composed of operators from modes $j$ different from $k$. Similarly $g_\sigma^\gamma=\lambda_\sigma(a_k+\sigma a_k^\dag)$, where we defined $\lambda_+:=i$, while $\lambda_-:=1$. Simple algebra allows us now to compute:
    \begin{align*}
        [g_{\hat{\sigma}}^{\hat{\gamma}},g_\sigma^\gamma]&=\lambda_{\hat{\sigma}}\lambda_\sigma\left(\left(-\hat{\beta}_k(a_k^\dag)^{\hat{\beta}_k-1}a_k^{\hat{\alpha}_k}+\sigma\hat{\alpha}_k(a_k^\dag)^{\hat{\beta}_k}a_k^{\hat{\alpha}_k-1}\right)r^{(0)}{}^\dag+\hat{\sigma}\left(-\hat{\alpha}_k(a_k^\dag)^{\hat{\alpha}_k-1}a_k^{\hat{\beta}_k}+\sigma \hat{\beta}_k (a_k^\dag)^{\hat{\alpha}_k}a_k^{\hat{\beta}_k-1}\right)r^{(0)}\right).
    \end{align*}
    Here we used the usual commutation relations and $[(a_k^\dag)^\alpha,a_k]=-\alpha (a_k^\dag)^{\alpha-1}$ and $[a_k^\alpha,a_k^\dag]=\alpha a_k^{\alpha-1}$. We need to consider now the two cases: \proofbranchanchor{a}\label{alternative:linear-degree:a}(a) $\hat{\alpha}_k=\hat{\beta}_k$, or \proofbranchanchor{b}\label{alternative:linear-degree:b}(b) $\hat{\alpha}_k\neq\hat{\beta}_k$. In alternative (\ref{alternative:linear-degree:a}), we find, by regrouping:
    \begin{align*}
        [g_{\hat{\sigma}}^{\hat{\gamma}},g_\sigma^\gamma]&=\lambda_\sigma\left((a_k^\dag)^{\hat{\alpha}_k-1}a_k^{\hat{\alpha}_k}\left(-\lambda_{\hat{\sigma}}\hat{\alpha}_k\left(r^{(0)}{}^\dag+\hat{\sigma}r^{(0)}\right)\right)+\sigma(a_k^\dag)^{\hat{\alpha}_k}a_k^{\hat{\alpha}_k-1}\left(\lambda_{\hat{\sigma}}\hat{\alpha}_k\left(r^{(0)}{}^\dag+\hat{\sigma}r^{(0)}\right)\right)\right).
    \end{align*}
    Here, it is easy to verify that $(\lambda_{\hat{\sigma}}\hat{\alpha}_k(r^{(0)}{}^\dag+\hat{\sigma}r^{(0)}))^\dag=-\lambda_{\hat{\sigma}}\hat{\alpha}_k(r^{(0)}{}^\dag+\hat{\sigma}r^{(0)})$. One finds similarly in alternative (\ref{alternative:linear-degree:b}):
    \begin{align*}
        [g_{\hat{\sigma}}^{\hat{\gamma}},g_\sigma^\gamma]&=\lambda_{\hat{\sigma}}\left((a_k^\dag)^{\hat{\beta}_k-1}a_k^{\hat{\alpha}_k}\left(-\lambda_\sigma\hat{\beta}_kr^{(0)}{}^\dag\right)+\hat{\sigma}(a_k^\dag)^{\hat{\alpha}_k}a_k^{\hat{\beta}_k-1}\left(\sigma\lambda_\sigma\hat{\beta}_kr^{(0)}\right)\right)\nonumber\\
        &\qquad+\lambda_{\hat{\sigma}}\left((a_k^\dag)^{\hat{\beta}_k}a_k^{\hat{\alpha}_k-1}\left(\sigma\lambda_\sigma\hat{\alpha}_kr^{(0)}{}^\dag\right)+\hat{\sigma}(a_k^\dag)^{\hat{\alpha}_k-1}a_k^{\hat{\beta}_k}\left(-\lambda_\sigma\hat{\alpha}_kr^{(0)}\right)\right).
    \end{align*}
    Note that one has here also $(\sigma\lambda_\sigma\hat{\beta}_kr^{(0)})^\dag=-\lambda_\sigma\hat{\beta}_kr^{(0)}{}^\dag$ and $(-\lambda_\sigma\hat{\alpha}_kr^{(0)})^\dag=\sigma\lambda_\sigma\hat{\alpha}_kr^{(0)}{}^\dag$. This shows that $u_{\hat{\sigma}}^{(\ell)}$ must be of the form
    \begin{align*}
        u_{\hat{\sigma}}^{(\ell)}=\sum_{p\in\mathcal{P}^{(\ell)}}\lambda_{\sigma_{p,\hat{\sigma}}^{(\ell)}}\left((a_k^\dag)^{\hat{\beta}_k^{(p,\ell)}}a_k^{\hat{\alpha}_k^{(p,\ell)}}r_{p,\hat{\sigma}}^{(\ell)}{}^\dag+\sigma_{p,\hat{\sigma}}^{(\ell)}(a_k^\dag)^{\hat{\alpha}_k^{(p,\ell)}}a_k^{\hat{\beta}_k^{(p,\ell)}}r_{p,\hat{\sigma}}^{(\ell)}\right)
    \end{align*}
    for appropriate index sets $\mathcal{P}^{(\ell)}$, operators $r_{p,\hat{\sigma}}^{(\ell)}$ and coefficients $\hat{\alpha}_k^{(p,\ell)},\hat{\beta}_k^{(p,\ell)}\in\N_{\geq0}$. This further implies $\hat{\alpha}_k^{(p,\ell)}+\hat{\beta}_k^{(p,\ell)}=\hat{\alpha}_k^{(p',\ell-1)}+\hat{\beta}_k^{(p',\ell-1)}-1$ for all $\ell\geq 1$, $p\in\mathcal{P}^{(\ell)}$ and $p'\in\mathcal{P}^{(\ell-1)}$. Since $\hat{\alpha}_k$ and $\hat{\beta}_k$ are finite non-negative integers, there will be an index $\hat{\ell}_*\in\Np{}$, such that $\hat{\alpha}_k^{(p,\hat{\ell}_*)}=\hat{\beta}_k^{(p,\hat{\ell}_*)}=0$ for all $p\in\mathcal{P}^{(\hat{\ell}_*)}$. Thus, one has $u_{\hat{\sigma}}^{(\hat{\ell}_*+1)}=[u_{\hat{\sigma}}^{(\hat{\ell}_*)},g_\sigma^\gamma]=0$, since $g_\sigma^\gamma$ and the terms in the expansion of $u_{\hat{\sigma}}^{(\hat{\ell}_*)}$ have no modes in common and therefore commute trivially (see Theorem~\ref{important:theorem:commutators}). Consequently, we have $u_{\hat{\sigma}}^{(\ell)}=0$ for all $\ell\geq \hat{\ell}_*+1\equiv\ell_*$.
\end{proof}

\subsection{Operational tools: identification of generators and mode relabeling}
In this final subsection of Appendix~\ref{app:foundational:structural:tools}, we collect two operational tools that will be used repeatedly in the upcoming structural analysis of Lie algebras generated by free Hamiltonians and sets of generators. First, we provide a systematic procedure to identify when different commutator paths yield the same generator, formulated at the level of the multi-indices involved. This allows us to control the number of distinct generators produced by generic Commutator Chains and is crucial for proving finiteness or lack thereof for the corresponding Lie algebras. Second, we formalize the action of mode permutations on multi-indices and generators. This mode relabeling will be helpful, as it allows us to bring generators into convenient forms without changing the underlying algebraic structure, since relabeling of modes induces Lie-algebra isomorphisms.

\subsubsection{Procedural identification of unique generators}

\begin{procedure}\label{algo:check:uniqueness}
    Let $\mathcal{\ell}\in\Np{}$ be fixed and consider a set of multi-indices of the form $M^{(\ell)}:=\{\gamma_p^{(\ell)}(S^{(\ell)}),\hat{\gamma}_q^{(\ell)}(T^{(\ell)})\;:\;p\in\mathcal{P}^{(\ell)},\;q\in\mathcal{Q}^{(\ell)}\}$,
    where $\mathcal{P}^{(\ell)}$, $\mathcal{Q}^{(\ell)}\subseteq\{0,\ldots,\ell\}$ are index sets and $S^{(\ell)}$, $T^{(\ell)}$ denote multisets. The multi-indices are defined as $\gamma_p^{(\ell)}(S^{(\ell)}):=\hat{\gamma}+p\gamma+(\ell-p)\gamma^\dag-\tau(S^{(\ell)})$, $\hat{\gamma}_q^{(\ell)}(T^{(\ell)}):=\hat{\gamma}^\dag+q\gamma+(\ell-q)\gamma^\dag-\tau(T^{(\ell)})$ and are required to satisfy $\gamma_p^{(\ell)}(S^{(\ell)})\geq(\gamma_p^{(\ell)}(S^{(\ell)}))^\dag\in\Np{2n}$, $\hat{\gamma}_q^{(\ell)}(T^{(\ell)})\geq(\hat{\gamma}_q^{(\ell)}(T^{(\ell)}))^\dag\in\Np{2n}$. The index sets are allowed to be empty. Every multiset $S^{(\ell)}$ or $T^{(\ell)}$ used in these families has cardinality $\ell$; the index range is already bounded by $\{0,\ldots,\ell\}$. The initial multi-index $\hat{\gamma}$ and the auxiliary multi-index $\gamma$ are assumed to satisfy $\gamma>\gamma^\dag$, $\hat{\gamma}>\hat{\gamma}^\dag$, $\x{\vec{X}}{\gamma}=0$, and $\x{\vec{X}}{\hat{\gamma}}\neq0$ for a given free Hamiltonian $X\in\hat{A}_n^0$. The following procedure allows to identify all multi-indices in $M^{(\ell)}$ that, under the action of the multi-valued function $\Lambda_\gamma:M^{(\ell)}\to\Np{2n}$, defined by
    \begin{align*}
        \gamma'\mapsto\Lambda_\gamma(\gamma'):=\left\{\begin{matrix}
            \gamma'+\gamma-\tau_j,&\text{if } \gamma'+\gamma-\tau_j\in\Np{2n}\\
            \Theta(\gamma'+\gamma^\dag)-\tau_j,&\text{or if }\Theta(\gamma'+\gamma^\dag)-\tau_j\in\Np{2n}
        \end{matrix}\right.,
    \end{align*}
   are mapped to the same resulting multi-index for a given initial multi-index of interest.

   \argpart{Illustrative example} Consider the auxiliary multi-index $\gamma:=(2\iota_1+\iota_2,\iota_1+2\iota_2)$ and initial multi-index $\hat{\gamma}:=(2\iota_1+2\iota_2,\iota_1+\iota_2)$, which constitutes the initial set $M^{(0)}=\{\hat{\gamma}\}$. The multi-valued function $\Lambda_\gamma$ now maps $\hat{\gamma}$ to the four elements $\gamma_1^{(1)}(\langle 1\rangle):=\hat{\gamma}+\gamma-\tau_1$, $\gamma_1^{(1)}(\langle 2\rangle):=\hat{\gamma}+\gamma-\tau_2$, $\gamma_0^{(1)}(\langle 1\rangle)=\hat{\gamma}+\gamma^\dag-\tau_1$, and $\gamma_0^{(1)}(\langle 2\rangle):=\hat{\gamma}+\gamma^\dag-\tau_2$. It is straightforward to verify that all these elements are distinct. The next set $M^{(1)}$ is therefore comprised of these four elements. We can now pick one of these elements, for instance $\gamma_1^{(1)}(\langle 1\rangle)$, and compute $\Lambda_\gamma(\gamma_1^{(1)}(\langle 1\rangle))$. This again yields four distinct multi-indices. Among these is the multi-index $\gamma_1^{(2)}(\langle 1^{\times2}\rangle)=\hat{\gamma}+\gamma+\gamma^\dag-2\tau_1$. The objective of this procedure is now to identify every element in $M^{(1)}$ that can produce the same multi-index under the map $\Lambda_\gamma$. In this example, one can see that $\gamma_1^{(2)}(\langle 1^{\times2}\rangle)\in\Lambda(\gamma_0^{(1)}(\langle 1\rangle))$.

   For the general discussion, we assume for simplicity that the initial element of interest is $\gamma_{p_*}^{(\ell)}(S^{(\ell)}_*)\in M^{(\ell)}$ and  that it is mapped to the element $\gamma_{p_*}^{(\ell)}(S^{(\ell)}_*)+\gamma-\tau_k$. All other cases can be treated analogously. We therefore start by considering the following six equations:
    \begin{subequations}
    \begin{align}
        \hat{\gamma}+(p_*+1)\gamma+(\ell-p_*)\gamma^\dag-\tau(S^{(\ell)}_*\cup\langle k\rangle)&=\hat{\gamma}+(p+1)\gamma+(\ell-p)\gamma^\dag-\tau(S^{(\ell)}\cup\langle j\rangle),\label{eqn:alg:unique:mindex:a}\\
        \hat{\gamma}+(p_*+1)\gamma+(\ell-p_*)\gamma^\dag-\tau(S^{(\ell)}_*\cup\langle k\rangle)&=\hat{\gamma}+p\gamma+(\ell+1-p)\gamma^\dag-\tau(S^{(\ell)}\cup\langle j\rangle),\label{eqn:alg:unique:mindex:b}\\
        \hat{\gamma}+(p_*+1)\gamma+(\ell-p_*)\gamma^\dag-\tau(S^{(\ell)}_*\cup\langle k\rangle)&=\hat{\gamma}^\dag+(\ell+1-p)\gamma+p\gamma^\dag-\tau(S^{(\ell)}\cup\langle j\rangle),\label{eqn:alg:unique:mindex:c}\\
        \hat{\gamma}+(p_*+1)\gamma+(\ell-p_*)\gamma^\dag-\tau(S^{(\ell)}_*\cup\langle k\rangle)&=\hat{\gamma}^\dag+(q+1)\gamma+(\ell-q)\gamma^\dag-\tau(T^{(\ell)}\cup\langle j\rangle),\label{eqn:alg:unique:mindex:d}\\
        \hat{\gamma}+(p_*+1)\gamma+(\ell-p_*)\gamma^\dag-\tau(S^{(\ell)}_*\cup\langle k\rangle)&=\hat{\gamma}^\dag+q\gamma+(\ell+1-q)\gamma^\dag-\tau(T^{(\ell)}\cup\langle j\rangle),\label{eqn:alg:unique:mindex:e}\\
        \hat{\gamma}+(p_*+1)\gamma+(\ell-p_*)\gamma^\dag-\tau(S^{(\ell)}_*\cup\langle k\rangle)&=\hat{\gamma}+(\ell+1-q)\gamma+q\gamma^\dag-\tau(T^{(\ell)}\cup\langle j\rangle),\label{eqn:alg:unique:mindex:f}
    \end{align}
    \end{subequations}
    which together cover all possibilities for $\gamma_{p_*}^{(\ell)}(S^{(\ell)}_*)+\gamma-\tau_k$ to coincide with any other multi-index produced by acting with $\Lambda$ on an element in $M^{(\ell)}$. For instance, the multi-index on the right-hand side of equation~\eqref{eqn:alg:unique:mindex:a} arises as an element of $\Lambda(\gamma_p^{(\ell)}(S^{(\ell)}))$ whenever $\gamma_p^{(\ell)}(S^{(\ell)})+\gamma-\tau_j\in\Np{2n}$. Thus, equations~\eqref{eqn:alg:unique:mindex:a}-\eqref{eqn:alg:unique:mindex:f} represent some of the cases in which 
    $\Lambda(\gamma_{p_*}^{(\ell)}(S^{(\ell)}_*))\cap\Lambda(\gamma_p^{(\ell)}(S^{(\ell)}))\neq\emptyset$ or $\Lambda(\gamma_{p_*}^{(\ell)}(S^{(\ell)}_*))\cap \Lambda(\hat{\gamma}_q^{(\ell)}(T^{(\ell)}))\neq\emptyset$ hold.

    These six equations can be summarized into the single relation
    \begin{align}\label{eqn:alg:summarized:equation}
        z(\hat{\gamma}-\hat{\gamma}^\dag)+(p_*+1-y)(\gamma-\gamma^\dag)=\tau(S_*^{(\ell)}\cup\langle k\rangle)-\tau(U\cup\langle j\rangle),
    \end{align}
    where $(z,y,U)\in\{(0,p+1,S^{(\ell)}),(0,p,S^{(\ell)}),(1,\ell+1-p,S^{(\ell)}),(1,q+1,T^{(\ell)}),(1,q,T^{(\ell)}),(0,\ell+1-q,T^{(\ell)})\}$. For instance, choosing $z=0$, $y=p+1$, and $U=S^{(\ell)}$, and inserting them into equation~\eqref{eqn:alg:summarized:equation} yields $(p_*-p)(\gamma-\gamma^\dag)=\tau(S_*^{(\ell)}\cup\langle k\rangle)-\tau(S^{(\ell)}\cup\langle j\rangle)$, which is clearly equivalent to equation~\eqref{eqn:alg:unique:mindex:a}. Taking the dagger of both sides of equation~\eqref{eqn:alg:summarized:equation} yields $-z(\hat{\gamma}-\hat{\gamma}^\dag)-(p_*+1-y)(\gamma-\gamma^\dag)=\tau(S_*^{(\ell)}\cup\langle k\rangle)-\tau(U\cup\langle j\rangle)$. Adding this to equation~\eqref{eqn:alg:summarized:equation} yields $\tau(S_*^{(\ell)}\cup\langle k\rangle)=\tau(U\cup\langle j\rangle)$ and hence needs to have $S_*^{(\ell)}\cup\langle k\rangle= U\cup\langle j\rangle$, since $\tau(\cdot)$ is injective on multisets. 
    
    In the next step, one considers the case $z\neq0$. Applying $\xmap{\vec{X}}$ to both sides of~\eqref{eqn:alg:summarized:equation} and using Proposition~\ref{important:chi:map:proposition} yields $0=\x{\vec{X}}{0}=\x{\vec{X}}{z(\hat{\gamma}-\hat{\gamma}^\dag)+(p_*+1-y)(\gamma-\gamma^\dag)}=2z\x{\vec{X}}{\hat{\gamma}}\neq0$, since $\x{\vec{X}}{\hat{\gamma}}\neq 0$ by assumption. This contradiction shows that the case $z\neq 0$ is impossible, and therefore equations~\eqref{eqn:alg:unique:mindex:c},~\eqref{eqn:alg:unique:mindex:d}, and~\eqref{eqn:alg:unique:mindex:e} can be discarded.

    In the final step, one considers separately each of the remaining equations for which $z=0$ holds. Equation~\eqref{eqn:alg:unique:mindex:a} reduces to $(p_*-p)(\gamma-\gamma^\dag)=0$. One has $\gamma-\gamma^\dag\neq0$, since $\gamma>\gamma^\dag$ and therefore obtains $p=p_*$. This fixes $p$, but does not by itself identify the parent multi-index: every decomposition $S^{(\ell)}\cup\langle j\rangle=S_*^{(\ell)}\cup\langle k\rangle$ must be retained. Different choices of the deleted occurrence $j$ can give different admissible parent multisets. Equation~\eqref{eqn:alg:unique:mindex:b} reduces to $(p_*+1-p)(\gamma-\gamma^\dag)=0$ and consequently implies $p=p_*+1$. Here, one must additionally check whether $p_*+1\in\mathcal{P}^{(\ell)}$ does hold. If this holds, it guarantees that $\Theta(\gamma_{p_*+1}^{(\ell)}(S^{(\ell)})+\gamma^\dag)=\gamma_{p_*+1}^{(\ell)}(S^{(\ell)})+\gamma^\dag$, since  $\gamma_{p_*}^{(\ell)}(S_*^{(\ell)})$ is already known to belong to $M^{(\ell)}$, i.e., $\gamma_{p_*}^{(\ell)}(S_*^{(\ell)})\geq (\gamma_{p_*}^{(\ell)}(S_*^{(\ell)}))^\dag$. Consequently $\gamma_{p_*+1}^{(\ell)}(S^{(\ell)})+\gamma^\dag=\gamma_{p_*}^{(\ell)}(S^{(\ell)})+\gamma>(\gamma_{p_*}^{(\ell)}(S^{(\ell)}))^\dag+\gamma^\dag$. It is important to note that this discussion relies on the fact that the previous inequalities are independent of the specific multi-index $S^{(\ell)}$, since $\tau_j\in\N_=^{2n}$. Equation~\eqref{eqn:alg:unique:mindex:f} reduces to $(p_*+q-\ell)(\gamma-\gamma^\dag)=0$, and hence implies $q=\ell-p_*$. This implies $\gamma_{p_*}^{(\ell)}(S^{(\ell)}_*),\hat{\gamma}_{\ell-p_*}^{(\ell)}(T^{(\ell)})\in M^{(\ell)}$, and consequently $\hat{\gamma}+p_*\gamma+(\ell-p_*)\gamma^\dag\geq \hat{\gamma}^\dag+(\ell-p_*)\gamma+p_*\gamma^\dag$ and $\hat{\gamma}^\dag+(\ell-p_*)\gamma+p_*\gamma^\dag\geq \hat{\gamma}+p_*\gamma+(\ell-p_*)\gamma^\dag$. These inequalities can hold simultaneously only if $\hat{\gamma}+p_*\gamma+(\ell-p_*)\gamma^\dag= \hat{\gamma}^\dag+(\ell-p_*)\gamma+p_*\gamma^\dag$. This, in turn implies that $\hat{\gamma}-\hat{\gamma}^\dag=(\ell-2p_*)(\gamma-\gamma^\dag)$. Applying $\xmap{\vec{X}}$ to both sides gives $0\neq 2\x{\vec{X}}{\hat{\gamma}}=\x{\vec{X}}{\hat{\gamma}-\hat{\gamma}^\dag}=\x{\vec{X}}{(\ell-2p_*)(\gamma-\gamma^\dag)}=2(\ell-2p_*)\x{\vec{X}}{\gamma}=0$, which is impossible. Hence equation~\eqref{eqn:alg:unique:mindex:f} cannot hold in this case.

    To enumerate all parents of the specified target, put $V:=S_*^{(\ell)}\cup\langle k\rangle$ and delete one occurrence of each mode $j$ occurring in $V$. Equations~\eqref{eqn:alg:unique:mindex:a} and~\eqref{eqn:alg:unique:mindex:b}, together with the exclusions above, yield exactly the parent set
    \begin{align*}
        \left\{\gamma_p^{(\ell)}(V\setminus\langle j\rangle)\in M^{(\ell)}\,:\;
        p\in\{p_*,p_*+1\}\cap\mathcal{P}^{(\ell)},\quad j\text{ occurs in }V\right\}.
    \end{align*}
    Here the multiset difference removes exactly one occurrence. Test membership in $M^{(\ell)}$, including its nonnegativity and canonical-order restrictions, for every candidate. If $V=\langle k^{\times(\ell+1)}\rangle$ and $p_*=\max\mathcal{P}^{(\ell)}$, only the original parent remains. For an actual commutator application, also compute and combine the contraction coefficients; enumerating parents alone does not exclude cancellation.
\end{procedure}

\begin{tcolorbox}[breakable, colback=orange!3!white,colframe=ForestGreen!85!black,title=Example: Application of Procedure~\ref{algo:check:uniqueness}]
\label{example:algo:check:uniqueness:extension}
We now demonstrate Procedure~\ref{algo:check:uniqueness} in a more complex situation, illustrating how it can be extended when the need arises.
\begin{example}\label{exa:demonstrating:algo:check:uniqueness}
    Suppose we are given a set of multi-indices of the form $M^{(\ell)}=\{\gamma_{p,s}^{(\ell)}(S^{(\ell)}),\hat{\gamma}_{q,t}^{(\ell)}(T^{(\ell)})\}$, with multi-indices $\gamma_{p,s}^{(\ell)}(S^{(\ell)})=(r-s)\hat{\gamma}+s\hat{\gamma}^\dag+p\gamma+(\ell+1-r-p)\gamma^\dag-\tau(S^{(\ell)})$, and $\hat{\gamma}_{q,t}^{(\ell)}(T^{(\ell)})=t\hat{\gamma}+(r-t)\hat{\gamma}^\dag+q\gamma+(\ell+1-r-q)\gamma^\dag-\tau(T^{(\ell)})$, where  $S^{(\ell)}$, $T^{(\ell)}$ are appropriate multisets, and $\mathcal{P}^{(\ell)}\ni p$, $\mathcal{Q}^{(\ell)}\ni q$ are index sets such that $\gamma_{p,s}^{(\ell)}(S^{(\ell)})\geq(\gamma_{p,s}^{(\ell)}(S^{(\ell)}))^\dag$, $\hat{\gamma}_{q,t}^{(\ell)}(T^{(\ell)})\geq (\hat{\gamma}_{q,t}^{(\ell)}(T^{(\ell)}))^\dag$, and $\max(\mathcal{P}^{(\ell)}\cup\mathcal{Q}^{(\ell)})=\ell+1-r$, where $r\in\N_{\geq1}$. We further impose the conditions $(r-s)\geq s\geq 0$ and $(r-t)\geq t\geq 0$, as well as the usual conditions $\gamma>\gamma^\dag$, $\hat{\gamma}>\hat{\gamma}^\dag$, $\x{\vec{X}}{\gamma}=0$, $\x{\vec{X}}{\hat{\gamma}}\neq0$ for a given free Hamiltonian $X\in\hat{A}_n^0$. Note that the situation described in Procedure~\ref{algo:check:uniqueness} reemerges in the special case $r=1$ and $s=0=t$.
    
    We are now interested in the particular multi-index $\gamma_{p_*,0}^{(\ell)}(\langle k{}^{\times\ell}\rangle)=r\hat{\gamma}+p_*\gamma-\ell\tau_{k}\in M^{(\ell)}$ which satisfies $r\hat{\gamma}+(p_*+1)\gamma-(\ell+1)\tau_k\in \Lambda_\gamma(\gamma_{p_*,0}^{(\ell)}(\langle k{}^{\times\ell}\rangle))$. We wish to determine whether any other multi-index in $M^{(\ell)}$ also maps to the same multi-index $r\hat{\gamma}+(p_*+1)\gamma-(\ell+1)\tau_{k}\in \Lambda_\gamma(M^{(\ell)})$. To this end, we employ a modified version of Procedure~\ref{algo:check:uniqueness}. This modification is necessary due to the enlarged parameter space of the problem. The generalization is simple: one allows different $\hat{\gamma}$-terms in the original Procedure~\ref{algo:check:uniqueness} (i.e. replacing $\hat{\gamma}$ or $\hat{\gamma}^\dag$ with suitable combinations $(r-s)\hat{\gamma}+s\hat{\gamma}^\dag$ and $t\hat{\gamma}+(r-t)\hat{\gamma}^\dag$, respectively), as long as, for the multi-index of interest, the ordering $\hat{\gamma}>\hat{\gamma}^\dag$ is still satisfied. For instance, one cannot have $r-s=s$ for the multi-index of interest, as this would imply $(r-s)\hat{\gamma}+s\hat{\gamma}^\dag=s(\hat{\gamma}+\hat{\gamma}^\dag)=(s(\hat{\gamma}+\hat{\gamma}^\dag))^\dag$. However, as long as the multi-index of interest corresponds to a different $s$, the procedure still works.

    Before proceeding, it is important to note that $\gamma_{p_*,0}^{(\ell)}(\langle k{}^{\times\ell}\rangle)=r\hat{\gamma}+p_*\gamma-\tau(\langle k^{\times\ell}\rangle)\in M^{(\ell)}$ along with the general form $\gamma_{p,s}^{(\ell)}=(r-s)\hat{\gamma}+s\hat{\gamma}^\dag+p\gamma+(\ell+1-r-p)\gamma^\dag-\tau(S^{(\ell)})$ of such a multi-index implies $p_*=\ell+1-r$, and hence $\max\{\mathcal{P}^{(\ell)}\}=p_*$. 

    \begin{argsteps}
    \item\label{step:uniqueness:1} We start by writing out all possibilities for $r\hat{\gamma}+(p_*+1)\gamma-(\ell+1)\tau_k\in \Lambda_\gamma(\gamma_{p,s}^{(\ell)}(S^{(\ell)}))\cup \Lambda_\gamma(\hat{\gamma}_{q,t}^{(\ell)}(T^{(\ell)}))$ to hold, with $\gamma_{p,s}^{(\ell)}(S^{(\ell)}),\hat{\gamma}_{q,t}^{(\ell)}(T^{(\ell)})\in M^{(\ell)}$. Hence, one must consider the six equations
    \begin{subequations}
    \begin{align}
        r\hat{\gamma}+(p_*+1)\gamma-(\ell+1)\tau_k&=(r-s)\hat{\gamma}+s\hat{\gamma}^\dag+(p+1)\gamma+(\ell+2-r-(p+1))\gamma^\dag-\tau(S^{(\ell)}\cup\langle j\rangle),\label{eqn:exa:alg:unique:mindex:a}\\
        r\hat{\gamma}+(p_*+1)\gamma-(\ell+1)\tau_k&=(r-s)\hat{\gamma}+s\hat{\gamma}^\dag+p\gamma+(\ell+2-r-p)\gamma^\dag-\tau(S^{(\ell)}\cup\langle j\rangle),\label{eqn:exa:alg:unique:mindex:b}\\
        r\hat{\gamma}+(p_*+1)\gamma-(\ell+1)\tau_k&=s\hat{\gamma}+(r-s)\hat{\gamma}^\dag+(\ell+2-r-p)\gamma+p\gamma^\dag-\tau(S^{(\ell)}\cup\langle j\rangle),\label{eqn:exa:alg:unique:mindex:c}\\
        r\hat{\gamma}+(p_*+1)\gamma-(\ell+1)\tau_k&=t\hat{\gamma}+(r-t)\hat{\gamma}^\dag+(q+1)\gamma+(\ell+2-r-(q+1))\gamma^\dag-\tau(T^{(\ell)}\cup\langle j\rangle),\label{eqn:exa:alg:unique:mindex:d}\\
        r\hat{\gamma}+(p_*+1)\gamma-(\ell+1)\tau_k&=t\hat{\gamma}+(r-t)\hat{\gamma}^\dag+q\gamma+(\ell+2-r-q)\gamma^\dag-\tau(T^{(\ell)}\cup\langle j\rangle),\label{eqn:exa:alg:unique:mindex:e}\\
        r\hat{\gamma}+(p_*+1)\gamma-(\ell+1)\tau_k&=(r-t)\hat{\gamma}+t\hat{\gamma}^\dag+(\ell+2-r-q)\gamma+q\gamma^\dag-\tau(T^{(\ell)}\cup\langle j\rangle).\label{eqn:exa:alg:unique:mindex:f}
    \end{align}
    \end{subequations}
    
    \item\label{step:uniqueness:2} We now combine these equations into the single relation $$z(\hat{\gamma}-\hat{\gamma}^\dag)+(p_*+1-y)(\gamma-\gamma^\dag)=(\ell+1)\tau_k-\tau(U\cup\langle j\rangle),$$ with $(z,y,U)\in\{(s,p+1,S^{(\ell)}),(s,p,S^{(\ell)}),(r-s,\ell+2-r-p,S^{(\ell)}),(r-t,q+1,T^{(\ell)}),(r-t,q,T^{(\ell)}),(t,\ell+2-r-q,T^{(\ell)})\}$. For the following analysis, it is important to recall that $p_*=\ell+1-r$. Moreover, in contrast to the original  Procedure~\ref{algo:check:uniqueness}, where $\max\{z\}=1$, we now have $\max\{z\}\leq\max\{r-s,s,r-t,t\}\leq r$, since $r-s\geq s\geq 0$ and $r-t\geq t\geq 0$. Next, we take the dagger of the equation $z(\hat{\gamma}-\hat{\gamma}^\dag)+(p_*+1-y)(\gamma-\gamma^\dag)=(\ell+1)\tau_k-\tau(U\cup\langle j\rangle)$ and add the resulting one to the original equation. This implies $\tau(U\cup\langle j\rangle)=\tau(\langle k^{\times(\ell+1)}\rangle)$, i.e., $U\cup\langle j\rangle=\langle k^{\times(\ell+1)}\rangle$, which is only possible if $j=k$ and $U=\langle k^{\times \ell}\rangle$. Therefore, any multi-index in $M^{(\ell)}$ that mapped under $\Lambda_\gamma$ to $r\hat{\gamma}+(p_*+1)\gamma-(\ell+1)\tau_k$ must be determined by the multiset $\langle k^{\times\ell}\rangle$.

    \item\label{step:uniqueness:3} We are here concerned with all cases where $z\neq0$ holds. Applying $\xmap{\vec{X}}$ to the combined equation yields $0=\x{\vec{X}}{z(\hat{\gamma}-\hat{\gamma}^\dag)+(p_*+1-y)(\gamma-\gamma^\dag)}=2z\x{\vec{X}}{\hat{\gamma}}\neq0$, which leads to a contradiction. Thus, all cases with $z\neq 0$ are ruled out.

    \item\label{step:uniqueness:4} Finally, we focus on the cases where $z=0$, which are the only viable ones as a result of Step~\ref{step:uniqueness:3}, and henceforth consider the six equations~\eqref{eqn:exa:alg:unique:mindex:a}-\eqref{eqn:exa:alg:unique:mindex:f} separately under the given constraints:
    \begin{argitems}
        \item Equation~\eqref{eqn:exa:alg:unique:mindex:a} with $s=0$ and $S^{(\ell)}\cup\langle j\rangle=\langle k^{\times(\ell+1)}\rangle$: In this situation, one is left with $(p_*-p)(\gamma-\gamma^\dag)=0$. Since $\gamma>\gamma^\dag$, one has $\gamma-\gamma^\dag\neq 0$, which implies $p=p_*$. Consequently, we are considering the same initial multi-index of interest, namely $\gamma_{p_*,0}^{(\ell)}(\langle k^{\times\ell}\rangle)$.
        \item Equation~\eqref{eqn:exa:alg:unique:mindex:b} with $s=0$ and $S^{(\ell)}\cup\langle j\rangle=\langle k^{\times(\ell+1)}\rangle$: Here, the combined equation yields $(p_*+1-p)(\gamma-\gamma^\dag)=0$. Again, since  $\gamma>\gamma^\dag$, we obtain $p=p_*+1$ which is not possible by construction because $p\leq p_*$ for all $p\in\mathcal{P}^{(\ell)}$. Thus, this case cannot occur.
        \item Equation~\eqref{eqn:exa:alg:unique:mindex:c} with $s=r$ and $S^{(\ell)}\cup\langle j\rangle=\langle k^{\times(\ell+1)}\rangle$: This choice is excluded by the conditions $r-s\geq s$ and $r\geq 1$. Setting $s=r$ would violate $0=r-s\geq s=r\geq 1$ and hence this case is not allowed.
        \item Equation~\eqref{eqn:exa:alg:unique:mindex:d} with $t=r$ and $T^{(\ell)}\cup\langle j\rangle=\langle k^{\times(\ell+1)}\rangle$: This is prohibited by the conditions $r-t\geq t$ and $r\geq 1$, similar to the previous case.
        \item Equation~\eqref{eqn:exa:alg:unique:mindex:e} with $t=r$ and $T^{(\ell)}\cup\langle j\rangle=\langle k^{\times(\ell+1)}\rangle$: Similarly, this case is also ruled out by the requirements $r-t\geq t$ and $r\geq 1$, which fail for $t=r$.
        \item Equation~\eqref{eqn:exa:alg:unique:mindex:f} with $t=0$ and $T^{(\ell)}\cup\langle j\rangle=\langle k^{\times(\ell+1)}\rangle$: In this case, the combined equation reduces to $q(\gamma-\gamma^\dag)=0$. Since $\gamma>\gamma^\dag$, we must have $q=0$. Consequently, $\hat{\gamma}_{0,0}^{(\ell)}(\langle k^{\times\ell}\rangle)=r\hat{\gamma}^\dag+(\ell+1-r)\gamma^\dag-\ell\tau_k\in M^{(\ell)}$. However, this contradicts the requirement $\hat{\gamma}_{0,0}^{(\ell)}(\langle k^{\times\ell}\rangle)\geq(\hat{\gamma}_{0,0}^{(\ell)}(\langle k^{\times\ell}\rangle))^\dag$, which is clearly violated in this case. Therefore, this option is also excluded.
    \end{argitems}
    Thus, $\gamma_{p_*,0}^{(\ell)}(\langle k^{\times\ell}\rangle)$ is the only multi-index in $M^{(\ell)}$ that is mapped to $r\hat{\gamma}+(\ell+2-r)\gamma-(\ell+1)\tau_k$ under $\Lambda_\gamma$.
\end{argsteps}
\end{example}

\end{tcolorbox}

\subsubsection{Mode relabeling}\label{mode:relabeling}

A particularly powerful observation emerges from the fact that, for any two generators $g_{\sigma}^{\gamma},g_{\hat{\sigma}}^{\hat{\gamma}}\in\hat{A}_n$, the ordering of the mode indices is essentially superficial and does not alter their commutation structure up to isomorphism, provided that the same permutation is applied simultaneously to all generators under consideration. In other words, permuting the mode labels yields generators that are algebraically equivalent, in the sense that they generate an isomorphic Lie algebra. This symmetry can be exploited to bring generators into convenient forms without changing the underlying Lie-algebraic structure. Let us give some intuition about this property with the following example:

\begin{tcolorbox}[breakable, colback=orange!3!white,colframe=ForestGreen!85!black,title=Example: Relabeling mode numbers]
    \begin{example}\label{exa:mode:relabeling}
        Let $a,b$ and $a^\dag,b^\dag$ be the bosonic annihilation and creation operators of two orthogonal modes, with canonical commutation relations $-[a^\dag,a]=[a,a^\dag]=1=[b,b^\dag]=-[b^\dag,b]$, while all other commutators vanish. Consider the two elements
        \begin{align*}
        x_+:=i\left(ab^\dag+a^\dag b\right),\qquad\text{and}\qquad x_-:=ab^\dag-a^\dag b.
        \end{align*}
        If we designate $a,a^\dag$ and $b,b^\dag$ as the operators  associated with the \enquote{first} and \enquote{second} mode, respectively, i.e., $a_1:=a$, $a_1^\dag:=a^\dag$, $a_2:=b$, and $a_2^\dag:=b^\dag$, then we can express the two elements $x_\pm$ as $x_+=g_+^{(\iota_1,\iota_2)}$ and $x_-=g_-^{(\iota_1,\iota_2)}$. However, if we instead define $a_1:=b$, $a_1^\dag:=b^\dag$, $a_2:=a$, and $a_2^\dag:=a^\dag$, we obtain: $x_+=g_+^{(\iota_1,\iota_2)}$ and $x_-:=-g_-^{(\iota_1,\iota_2)}$. Thus, the choice of the mode-number labeling affects at most an overall sign of specific generators. Accordingly, the commutator may also acquire an overall sign, but the commutation structure and the Lie algebra generated by $x_+$ and $x_-$ remain unchanged (up to isomorphism).
    \end{example}
\end{tcolorbox}

It is often convenient to relabel the mode indices in such a way that convenient structural or combinatorial constraints are satisfied.
To formalize this idea, we start by considering the symmetric group $S_n:=\{\varpi:\{1,\ldots,n\}\to\{1,\ldots,n\}\,:\,\varpi\text{ is bijective}\}$ consisting of all possible permutations of the mode-number labels~\cite{Sagan:2001}. Thus, given a concrete permutation $\varpi\in S_n$, we desire to find a corresponding mapping $\mathcal{R}_\varpi:\Pi(\hat{A}_n)\to\hat{A}_n$ that transforms generators $g_\sigma^\gamma$ into the appropriate elements obtained after permuting the mode numbers according to $\varpi$. An intermediate step is to understand how a multi-index $\gamma=(\alpha_1,\ldots,\alpha_n,\beta_1,\ldots,\beta_n)$ is mapped to a new multi-index $\gamma_\varpi$, where the mode numbers have been relabeled. We observe that
$$\gamma_\varpi=\left(\sum_{k=1}^n\alpha_k\iota_{\varpi(k)},\sum_{k=1}^n\beta_k\iota_{\varpi(k)}\right)=\left(\sum_{k=1}^n\alpha_{\varpi^{-1}(k)}\iota_k,\sum_{k=1}^n\beta_{\varpi^{-1}(k)}\iota_k\right),$$
which applies since $\varpi$ is invertible.

Recalling that we regard $\gamma=(\alpha,\beta)$ as a row vector, we can therefore rewrite this as
\begin{align*}
    \gamma_\varpi=(\alpha R_{\varpi}^{\mathrm{Tp}},\beta R_{\varpi}^{\mathrm{Tp}})=(\alpha R_{\varpi^{-1}},\beta R_{\varpi^{-1}})=(\alpha R^{-1}_{\varpi},\beta R_{\varpi}^{-1})=(\alpha,\beta) (R_\varpi^{-1}\oplus R_{\varpi}^{-1})=\gamma (R_\varpi^{-1}\oplus R_{\varpi}^{-1}),
\end{align*}
where $R_{\varpi}\in\N_{\geq0}^{n\times n}$ is the matrix representation of $\varpi\in S_n$~\cite{Sagan:2001}. The entries of $R_{\varpi}$ are defined by
\begin{align*}
    (R_{\varpi})_{jk}:=\left\{\begin{matrix}
        1&\text{, if }j=\varpi(k)\\
        0&\text{, otherwise}
    \end{matrix}\right.,
\end{align*}
which allows for an immediate verification of the following properties: \setcounter{theoremcondition}{0}\conditionmark\label{cond:permutation-properties:1} $R_{\varpi}^{\mathrm{Tp}}=R_{\varpi}^{-1}$, \conditionmark\label{cond:permutation-properties:2} $R_{\varpi\circ \varpi'}=R_\varpi R_{\varpi'}$, and \conditionmark\label{cond:permutation-properties:3} $R_\varpi^{-1}=R_{\varpi^{-1}}$ for all $\varpi,\varpi'\in S_n$.

For $\varpi\in S_n$, consider the map $\mathcal{R}_\varpi:A_n\to A_n$, determined by the assignments $\mathcal{R}_\varpi(a_j):=a_{\varpi(j)}$, $\mathcal{R}_\varpi(a_j^\dag):=a_{\varpi(j)}^\dag$, $\mathcal{R}_\varpi(1)=1$ and extended linearly and multiplicatively on all of $A_n$. The transformed operators clearly satisfy
\begin{align*}
    [\mathcal{R}_\varpi(a_j),\mathcal{R}_\varpi(a_k)^\dag]=[a_{\varpi(j)},a_{\varpi(k)}^\dag]=\delta_{\varpi(j),\varpi(k)}=\delta_{jk}=\mathcal{R}_\varpi(\delta_{jk})=\mathcal{R}_\varpi([a_j,a_k^\dag]),
\end{align*}
while all other defining commutators vanish. Hence, for every $\varpi\in S_n$, the map $\mathcal{R}_\mathcal{\varpi}$ is a well-defined Lie-algebra homomorphism~\cite{Knapp:1996}. Moreover, since $\varpi$ is a bijection, one has $\mathcal{R}_{\varpi^{-1}}\circ \mathcal{R}_\varpi=\operatorname{id}_{A_n}=\mathcal{R}_\varpi\circ\mathcal{R}_{\varpi^{-1}}$, making $\mathcal{R}_{\varpi}$ an associative Lie-algebra automorphism~\cite{Knapp:1996}. By definition, one has $\mathcal{R}_\varpi(p^\dag)=\mathcal{R}_\varpi(p)^\dag$ for all $p\in A_n$. Thus, $\mathcal{R}_\varpi$ restricts to a real-linear Lie-algebra automorphism $\mathcal{R}_\varpi:\hat{A}_n\to\hat{A}_n$. For a monomial
\begin{align*}
    a^\gamma=\prod_{\ell=1}^n (a_\ell^\dag)^{\alpha_\ell}a_\ell^{\beta_\ell},
\end{align*}
one obtains by application of the canonical commutation relations 
\begin{align*}
    \mathcal{R}_\varpi(a^\gamma)=\prod_{\ell=1}^n(a_{\varpi(\ell)}^\dag)^{\alpha_\ell}a_{\varpi(\ell)}^{\beta_\ell}=\prod_{k=1}^n(a_k^\dag)^{\alpha_{\varpi^{-1}(k)}}a_k^{\beta_{\varpi^{-1}(k)}}=a^{\gamma_\varpi}=a^{\gamma (R_\varpi^{-1}\oplus R_\varpi^{-1})}.
\end{align*}
However, the multi-index $\gamma_\varpi$ is not necessarily correctly ordered as it might happen that $\gamma_\varpi<\gamma_\varpi^\dag$. Thus, to obtain the correct action of the $\mathcal{R}_\varpi$ on a generator, we recognize that
\begin{align*}
    \mathcal{R}_\varpi(g_\sigma^\gamma)&=\mathcal{R}_\varpi\left(\lambda_\sigma\left((a^\gamma)^\dag+\sigma a^\gamma\right)\right)=\lambda_\sigma\left(\mathcal{R}_\varpi(a^\gamma)^\dag+\sigma \mathcal{R}_\varpi(a^\gamma)\right)=\lambda_\sigma\left((a^{\gamma_\varpi})^\dag+\sigma a^{\gamma_\varpi}\right)\\
    &=\left\{\begin{matrix}
        \lambda_\sigma\left((a^{\gamma_\varpi})^\dag+\sigma a^{\gamma_\varpi}\right)&,\text{ if }\gamma_\varpi\geq\gamma_\varpi^\dag\\
        \sigma\lambda_\sigma\left((a^{\gamma_\varpi^\dag})^\dag+\sigma a^{\gamma_\varpi^\dag}\right)&,\text{ if }\gamma_\varpi<\gamma_\varpi^\dag
    \end{matrix}\right.=\left\{\begin{matrix}
        g_\sigma^{\gamma_\varpi}&,\text{ if }\gamma_\varpi\geq\gamma_\varpi^\dag\\
        \sigma g_\sigma^{\gamma_\varpi^\dag}&,\text{ if }\gamma_\varpi<\gamma_\varpi^\dag\\
    \end{matrix}\right.\\
    &=\left\{\begin{matrix}
        g_\sigma^{\Theta(\gamma_\varpi)}&,\text{ if }\Theta(\gamma_\varpi)=\gamma_\varpi\\
        \sigma g_\sigma^{\Theta(\gamma_\varpi)}&,\text{ otherwise}\\
    \end{matrix}\right.,
\end{align*}
where the map $\Theta$ was earlier defined (see Definition~\ref{definition:basic:maps}) and enforces the ordering $\gamma\geq\gamma^\dag$ necessary for well-defined multi-indices. The additional sign-factor $\sigma$ for the latter case in the formula above precisely compensates the sign change observed in Example~\ref{exa:mode:relabeling}.

To formalize the initial assertion that this mode relabeling does not alter the commutation structure of the initial generators, we state the following claim.

\begin{lemma}
    Let $g_\sigma^\gamma,g_{\hat{\sigma}}^{\hat{\gamma}}\in\hat{A}_n$ and $\varpi\in S_n$. Then, one has $\lie{\{g_\sigma^\gamma,g_{\hat{\sigma}}^{\hat{\gamma}}\}}\cong \lie{\{\mathcal{R}_\varpi(g_\sigma^\gamma),\mathcal{R}_\varpi(g_{\hat{\sigma}}^{\hat{\gamma}})\}}$.
\end{lemma}

\begin{proof}
    Recall that $\mathcal{R}_\varpi$ was defined on the creation and annihilation operators and extended linearly and multiplicatively to all of $A_n$. Thus, for any $p,p'\in \hat{A}_n$, one has $\mathcal{R}_\varpi(pp')=\mathcal{R}_\varpi(p)\mathcal{R}_\varpi(p')$. Consequently, for the commutator of any such two polynomials, one has
    \begin{align*}
        \mathcal{R}_\varpi([p,p'])=\mathcal{R}_\varpi(pp'-p'p)=\mathcal{R}_\varpi(p)\mathcal{R}_\varpi(p')-\mathcal{R}_\varpi(p')\mathcal{R}_\varpi(p)=[\mathcal{R}_\varpi(p),\mathcal{R}_\varpi(p')].
    \end{align*}
    Thus, $\mathcal{R}_\varpi$ maps every Lie subalgebra $\g\subseteq\hat{A}_n$ homomorphically into $\mathcal{R}_\varpi(\g)$. Moreover, since $\mathcal{R}_{\varpi^{-1}}$ is the inverse of $\mathcal{R}_\varpi$, the restriction $\mathcal{R}_\varpi|_\g:\g\to \mathcal{R}_\varpi(\g)$ constitutes a Lie-algebra isomorphism~\cite{Knapp:1996}. Because $\mathcal{R}_\varpi$ preserves linear combinations and commutators, it follows that $\mathcal{R}_\varpi(\lie{\{g_\sigma^\gamma,g_{\hat{\sigma}}^{\hat{\gamma}}\}})\subseteq\lie{\{\mathcal{R}_\varpi(g_\sigma^\gamma),\mathcal{R}_\varpi(g_{\hat{\sigma}}^{\hat{\gamma}})\}}$. Applying the same argument to $\mathcal{R}_{\varpi^{-1}}$ yields the converse inclusion and therefore $\mathcal{R}_\varpi(\lie{\{g_\sigma^\gamma,g_{\hat{\sigma}}^{\hat{\gamma}}\}})=\lie{\{\mathcal{R}_\varpi(g_\sigma^\gamma),\mathcal{R}_\varpi(g_{\hat{\sigma}}^{\hat{\gamma}})\}}$, which completes the proof, as it now follows that $\lie{\{g_\sigma^\gamma,g_{\hat{\sigma}}^{\hat{\gamma}}\}}\cong \lie{\{\mathcal{R}_\varpi(g_\sigma^\gamma),\mathcal{R}_\varpi(g_{\hat{\sigma}}^{\hat{\gamma}})\}}$.
\end{proof}

This relabeling tool is a powerful instrument to be used in the next section, as it often allows us to discard cases where $\Theta(\gamma+\hat{\gamma}^\dag)\neq \gamma+\hat{\gamma}^\dag$ holds from detailed consideration. However, it is important to keep in mind that, if one relabels a given generator, one must perform the same permutation operation on all other generators under consideration. This is still useful, as we will concentrate on situations in which the initial generator set consists of a free Hamiltonian and two distinct generators. The mode relabeling then allows us to find a convenient form for two generators such that computing their commutator is less cumbersome, while the free Hamiltonian clearly remains a free Hamiltonian under permutation of the mode indices.

\begin{corollary}
    Let $g_\sigma^\gamma,g_{\hat{\sigma}}^{\hat{\gamma}}\in \hat{A}_n$ be two generators, let $X\in \hat{A}_n^0$ be a free Hamiltonian, and let $\varpi\in S_n$. Then one has $\lie{\{g_\sigma^\gamma,g_{\hat{\sigma}}^{\hat{\gamma}},X\}}\cong \lie{\{\mathcal{R}_\varpi(g_\sigma^\gamma), \mathcal{R}_\varpi(g_{\hat{\sigma}}^{\hat{\gamma}}),\mathcal{R}_\varpi(X)\}}$, where $\mathcal{R}_\varpi(X)$ remains a free Hamiltonian.
\end{corollary}

\begin{proof}
    Indeed, if $X=\sum_{j=1}^nx_j(ia_j^\dag a_j)\in \hat{A}_n^0$ is a free Hamiltonian, it holds that $x_j>0$ for all $j\in \{1,\ldots,n\}$. The definition of $\mathcal{R}_\varpi$ yields then
    \begin{align*}
        \mathcal{R}_\varpi(X)=\sum_{j=1}^n x_j(ia_{\varpi(j)}^\dag a_{\varpi(j)})=\sum_{k=1}^n x_{\varpi^{-1}(k)} (ia_k^\dag a_k)\in \hat{A}_n^0,
    \end{align*}
    where $x_{\varpi^{-1}(k)}>0$ for all $k\in\{1,\ldots,n\}$.
    The remainder of the proof of this corollary is straightforward and left to the interested reader.
\end{proof}

\section{Conditions for infinite-dimensional Lie closures}\label{app:infinity:conditions}

In this section, we consider an arbitrary free Hamiltonian $X\in\hat{A}_n^0$, a generator $g_{\sigma}^{\gamma}\in (\hat{A}_n^1\oplus\hat{A}_n^2\oplus\hat{A}_n^\mathrm{om})\setminus C_{\hat{A}_n}(X)$ (except when stated otherwise), a generator $g_{\hat{\sigma}}^{\hat{\gamma}}\in \hat{A}_n^=\oplus C^\perp(X)$, and the Lie algebra $\g:=\langle \{X,g_{\hat{\sigma}}^{\hat{\gamma}},g_\sigma^\gamma\}\rangle_\mathrm{Lie}$. Here, recall from Definition~\ref{def:more:sectors} that $C^\perp(X)=\hat{A}_n^\perp\cap C_{\hat{A}_n}(X)$ is the subspace of $\hat{A}_n^\perp$ whose elements commute with $X$. Since $\hat{A}_n^=\subseteq C_{\hat{A}_n}(X)$, intersecting $\hat{A}_n^=\oplus\hat{A}_n^\perp$ with the centralizer yields $(\hat{A}_n^=\oplus\hat{A}_n^\perp)\cap C_{\hat{A}_n}(X)=\hat{A}_n^=\oplus C^\perp(X)$. Our aim is to show that whenever $[g_{\hat{\sigma}}^{\hat{\gamma}},g_\sigma^\gamma]\neq0$, the Lie algebra $\g$ is infinite-dimensional.

We begin by studying a key generic Commutator Chain similar to a Commutator Chain of Type I used in~\cite{Bruschi:Xuereb:2024}. In several of the cases considered below, constructing this chain and studying its individual elements allow us to conclude that the Lie algebra generated by the two generators $g_\sigma^\gamma$ and $g_{\hat{\sigma}}^{\hat{\gamma}}$ is infinite-dimensional. The reason for this is simple: this chain is contained in the corresponding Lie algebra, since its elements are obtained by nested commutators of the two generators $g_\sigma^\gamma$ and $g_{\hat{\sigma}}^{\hat{\gamma}}$. Furthermore, if the chain elements have strictly increasing degree, the Lie algebra contains infinitely many linearly independent elements, making it infinite-dimensional. For example, Lemma~\ref{lem:non:com:A:equal:and:1:2:om} shows that if $g_{\hat{\sigma}}^{\hat{\gamma}}\in \hat{A}_n^=$, then any generator $g_\sigma^\gamma$ that does not commute with it generates together with $g_{\hat{\sigma}}^{\hat{\gamma}}$ an infinite-dimensional Lie algebra. The cases of optomechanical-like generators $g_\sigma^\gamma\in\hat{A}_n^\mathrm{om}$, non-diagonal quadratic generators $g_\sigma^\gamma\in\hat{A}_n^2$, and linear generators $g_\sigma^\gamma\in\hat{A}_n^1$ are treated in Lemmata~\ref{lemma:infinite:algbera:Aom:A:perp}, \ref{lemma:infinite:algbera:A2:A:perp}, and~\ref{lemma:infinite:algbera:A1:A:perp}, respectively. These cases culminate in Theorem~\ref{thm:infinite:dimensional:G:F:d:greater:2:G:co}, which shows that, under the assumptions above, $\g$ is infinite-dimensional if and only if $g_\sigma^\gamma$ and $g_{\hat{\sigma}}^{\hat{\gamma}}$ do not commute. The subsequent subsections investigate the relation between specific commutation relations and conditions on the mode indices of the relevant generators, study chain criteria for infinite-dimensionality in the presence of mode-mixing generators, and discuss faithful realizations of several standard Lie algebras within $\hat{A}_n$.

\begin{figure}[t]
    \centering
    \includegraphics[width=0.75\linewidth]{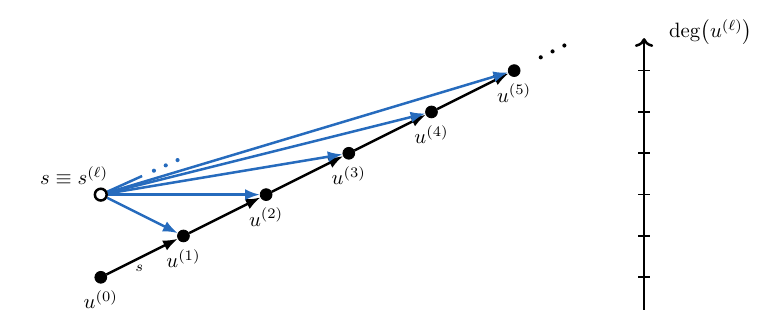}%
    \caption{Visualization of the generic Commutator Chain considered in Lemma~\ref{lem:gen:commutator:chain:help} in the associated-graph representation (cf. Definition~\ref{def:assocaited:graph}). This construction is similar to a Commutator Chain of Type I, the difference being that the auxiliary element is not required to lie in $\hat{A}_n^0\oplus\hat{A}_n^=$. This chain plays a central role in proving several divergence criteria developed throughout this manuscript. The figure shows a diverging instance, that is, one satisfying the final assumptions of Lemma~\ref{lem:gen:commutator:chain:help}, so that the degrees of the chain elements $u^{(\ell)}$ increase linearly, as indicated by the axis on the right. Note this axis records only the degrees of the chain elements $u^{(\ell)}$, not the degree of the auxiliary element.}
    \label{fig:key:chain}
\end{figure}

We start with Lemma~\ref{lem:gen:commutator:chain:help} and the corresponding generic Commutator Chain is illustrated in
Figure~\ref{fig:key:chain}.

For the following claim it is important to recall that here and throughout the manuscript we use the following convention: whenever we write $g_\sigma^\gamma$ with $\sigma\in\{\pm\}$ and $\gamma\in \Z^{2n}\setminus\Np{2n}$, the term $g_\sigma^\gamma$ is taken to be identically zero and omitted from any sum in which it appears.

\begin{lemma}\label{lem:gen:commutator:chain:help}
    Consider a generic Commutator Chain with seed element $g_{\sigma}^{\gamma}$ and auxiliary sequence $s^{(\ell)}\equiv g_{\hat{\sigma}}^{\hat{\gamma}}$ for $\ell\in\Np{}$. The chain elements $u^{(\ell)}$ will enjoy the following expansions
    \begin{align}\label{eqn:lem:gen:commutator:chain:help}
        u^{(\ell)}\upto{d^{(\ell)}}\sum_{S^{(\ell)}}\sum_{p\in\mathcal{P}^{(\ell)}}C_p^{(\ell)}(S^{(\ell)})g_{(-\hat{\sigma})^{\ell}\sigma}^{\gamma_p^{(\ell)}(S^{(\ell)})}+\sum_{T^{(\ell)}}\sum_{q\in\mathcal{Q}^{(\ell)}}\hat{C}_q^{(\ell)}(T^{(\ell)})g_{(-\hat{\sigma})^\ell\sigma}^{\hat{\gamma}_q^{(\ell)}(T^{(\ell)})},
    \end{align}
    where $\gamma_p^{(\ell)}(S^{(\ell)})=\gamma+p\hat{\gamma}+(\ell-p)\hat{\gamma}^\dag-\tau(S^{(\ell)})$ and $\hat{\gamma}_q^{(\ell)}(T^{(\ell)})=\gamma^\dag+q\hat{\gamma}+(\ell-q)\hat{\gamma}^\dag-\tau(T^{(\ell)})$ are defined such that $\gamma_p^{(\ell)}(S^{(\ell)})\geq (\gamma_p^{(\ell)}(S^{(\ell)}))^\dag$ and $\hat{\gamma}_q^{(\ell)}(T^{(\ell)})\geq (\hat{\gamma}_q^{(\ell)}(T^{(\ell)}))^\dag$. The index sets $\mathcal{P}^{(\ell)}$ and $\mathcal{Q}^{(\ell)}$, as well as the sets containing the multisets $S^{(\ell)}$ and $T^{(\ell)}$ are chosen appropriately so that  the conditions above  are satisfied. Every multiset $S^{(\ell)}$ or $T^{(\ell)}$ in these sums has cardinality $\ell$, counting repetitions. Furthermore, the sequence $d^{(\ell)}$ is given by $d^{(\ell)}=|\gamma|+\ell(|\hat{\gamma}|-2)$.
    
    If $\hat{\gamma}\neq \hat{\gamma}^\dag$ and $\gamma\neq\gamma^\dag$, then, in the expansion of $u^{(\ell)}$, there exists, for every index $k\in S^\neq(\gamma)$ with $C_\ell^{(\ell)}(\langle k^{\times\ell}\rangle)\neq 0$, exactly one generator with the multi-index $\gamma_\ell^{(\ell)}(\langle k^{\times\ell}\rangle)$ and a prefactor of the form
    \begin{align*}
        C_\ell^{(\ell)}(\langle k^{\times\ell}\rangle)=\hat{\epsilon}\prod_{j=0}^{\ell-1}\x{\iota_k}{\gamma_j^{(j)}(\langle k^{\times j}\rangle)\circ\hat{\gamma}^\dag},
    \end{align*}
    provided that $g_{\sigma}^{\gamma}\notin C_{\hat{A}_n}(X)$ and $g_{\hat{\sigma}}^{\hat{\gamma}}\in C_{\hat{A}_n}(X)\setminus(\hat{A}_n^0\oplus\hat{A}_n^=)$. If, in addition, $\x{\iota_k}{\gamma_j^{(j)}(\langle k^{\times j}\rangle)\circ\hat{\gamma}^\dag}\neq0$ for all $j\in\N_{\geq0}$, then $\deg(u^{(\ell)})=d^{(\ell)}$.
\end{lemma}

\begin{proof}
The claim can be shown by induction. The base case $\ell=0$ is clearly given by the requirement $S^{(0)}\in\mathcal{I}^{(0)}=\{\langle\rangle\}$, $\mathcal{P}^{(0)}=\{0\}$, $\mathcal{Q}^{(0)}=\emptyset$,  $\gamma_0^{(0)}=\gamma$, and $d^{(0)}=|\gamma|$.

Assume now that $u^{(1)}=[g_{\sigma}^{\gamma},g_{\hat{\sigma}}^{\hat{\gamma}}]\neq0$: In this situation, Theorem~\ref{important:two:generator:general:commutator} guarantees that $u^{(1)}=[g_{\sigma}^{\gamma},g_{\hat{\sigma}}^{\hat{\gamma}}]$ has the desired form
\begin{align*}
    u^{(1)}&\upto{d^{(1)}}\hat{\epsilon}\sum_{k=1}^n \x{\iota_k}{\gamma\circ\hat{\gamma}^\dag}\,g_{-\sigma\hat{\sigma}}^{\gamma+\hat{\gamma}-\tau_k}+\hat{\epsilon}'\sum_{k=1}^n \x{\iota_k}{\gamma\circ\hat{\gamma}}\,g_{-\sigma\hat{\sigma}}^{\Theta(\gamma+\hat{\gamma}^\dag)-\tau_k}\\
    &\upto{d^{(1)}}\sum_{S^{(1)}\in\mathcal{I}^{(1)}}\sum_{p\in\mathcal{P}^{(1)}}C_p^{(1)}(S^{(1)})g_{(-\hat{\sigma})^{1}\sigma}^{\gamma_p^{(1)}(S^{(1)})}+\sum_{T^{(1)}\in\mathcal{I}^{(1)}}\sum_{q\in\mathcal{Q}^{(1)}}\hat{C}_q^{(1)}(T^{(1)})g_{(-\hat{\sigma})^1\sigma}^{\hat{\gamma}_q^{(1)}(T^{(1)})}.
\end{align*}
Here, we choose $\mathcal{P}^{(1)}=\{0,1\}$ and $\mathcal{Q}^{(1)}=\emptyset$ if $\Theta(\gamma+\hat{\gamma}^\dag)=\gamma+\hat{\gamma}^\dag$; otherwise we choose $\mathcal{P}^{(1)}=\{1\}=\mathcal{Q}^{(1)}$ if $\Theta(\gamma+\hat{\gamma}^\dag)=\gamma^\dag+\hat{\gamma}$. Moreover, we define $\mathcal{I}^{(1)}=\{\langle k\rangle:k\in\{1,\ldots,n\}\}$, which yields the possible multi-indices $\gamma_1^{(1)}(\langle k\rangle)=\gamma+\hat{\gamma}-\tau_k$ and either $\gamma_{0}^{(1)}(\langle k \rangle)=\gamma+\hat{\gamma}^\dag-\tau_k$ when $\Theta(\gamma+\hat{\gamma}^\dag)=\gamma+\hat{\gamma}^\dag$, or $\hat{\gamma}_1^{(1)}(\langle k\rangle)=\gamma^\dag+\hat{\gamma}-\tau_k$ when $\Theta(\gamma+\hat{\gamma}^\dag)=\gamma^\dag+\hat{\gamma}$. The corresponding prefactors are given by $C_1^{(1)}(\langle k\rangle)=\hat{\epsilon}\x{\iota_k}{\gamma\circ\hat{\gamma}^\dag}$, and $C_0^{(1)}=\hat{\epsilon}'\x{\iota_k}{\hat{\gamma}\circ\gamma}$ or $\hat{C}_1^{(1)}=\hat{\epsilon}'\x{\iota_k}{\hat{\gamma}\circ\gamma}$, depending on the result of $\Theta(\gamma+\hat{\gamma}^\dag)$.  Furthermore, also by virtue of  Theorem~\ref{important:two:generator:general:commutator}, one has $\deg(u^{(1)})\equiv\deg([g_{\sigma}^{\gamma},g_{\hat{\sigma}}^{\hat{\gamma}}])=\deg(g_{\sigma}^{\gamma})+\deg(g_{\hat{\sigma}}^{\hat{\gamma}})-2$.

If, on the other hand, $[g_{\sigma}^{\gamma},g_{\hat{\sigma}}^{\hat{\gamma}}]=0$, then we may simply take $\mathcal{P}^{(\ell)}=\mathcal{Q}^{(\ell)}=\emptyset$ for all $\ell\geq1$, so that both sums in Equation~\eqref{eqn:lem:gen:commutator:chain:help} are empty.

Suppose now that $\hat{\gamma}\neq\hat{\gamma}^\dag$ and $\gamma\neq\gamma^\dag$, and let $k\in S^\neq(\gamma)\neq\emptyset$ be a particular index. Recalling the convention that terms $g_{\sigma''}^{\gamma''}$ with $\gamma''\in\Z^{2n}\setminus \Np{2n}$ are taken to be identically zero and omitted in any sum as zero summands, the expansion of $u^{(1)}$ contains the contribution $C_1^{(1)}(k) g_{-\sigma\hat{\sigma}}^{\gamma_1^{(1)}(\langle k\rangle)}$ with multi-index $\gamma_1^{(1)}(\langle k\rangle)=\gamma+\hat{\gamma}-\tau_k$ and prefactor $C_1^{(1)}(k)=\hat{\epsilon}\x{\iota_k}{\gamma\circ\hat{\gamma}^\dag}$, whenever $\gamma_1^{(1)}(\langle k\rangle)\in\Np{2n}$. If $C_1^{(1)}(k)\neq 0$, application of Procedure~\ref{algo:check:uniqueness}, with $\gamma$ as its initial index and $\hat{\gamma}$ as its auxiliary index, allows us to conclude that this generator is unique. The cardinality claim holds for $\ell=0,1$ since $\mathcal{I}^{(0)}$ contains only the empty multiset and $\mathcal{I}^{(1)}$ only singletons.

Assume the claim at step $\ell$. That is, we may now assume that $u^{(\ell)}$ is of the form described in the statement of the lemma. After omitting zero summands, we can use Lemma~\ref{Lemma:Commutator:Equivalence:Help:3} to compute
\begin{align*}
    u^{(\ell+1)}=[u^{(\ell)},g_{\hat{\sigma}}^{\hat{\gamma}}]\upto{d}\sum_{S^{(\ell)}}\sum_{p\in\mathcal{P}^{(\ell)}}C_p^{(\ell)}(S^{(\ell)})[g_{(-\hat{\sigma})^{\ell}\sigma}^{\gamma_p^{(\ell)}(S^{(\ell)})},g_{\hat{\sigma}}^{\hat{\gamma}}]+\sum_{T^{(\ell)}}\sum_{q\in\mathcal{Q}^{(\ell)}}\hat{C}_q^{(\ell)}(T^{(\ell)})[g_{(-\hat{\sigma})^\ell\sigma}^{\hat{\gamma}_q^{(\ell)}(T^{(\ell)})},g_{\hat{\sigma}}^{\hat{\gamma}}],
\end{align*}
where $d=d^{(\ell)}+\deg(g_{\hat{\sigma}}^{\hat{\gamma}})-2=d^{(\ell)}+|\hat{\gamma}|-2=d^{(\ell+1)}$.
Moreover, Theorem~\ref{important:two:generator:general:commutator} allows us to obtain
\begin{align*}
    [g_{(-\hat{\sigma})^{\ell}\sigma}^{\gamma_p^{(\ell)}(S^{(\ell)})},g_{\hat{\sigma}}^{\hat{\gamma}}]&\upto{d^{(\ell+1)}}\hat{\epsilon}\sum_{j=1}^{n}\x{\iota_j}{\gamma_p^{(\ell)}(S^{(\ell)})\circ\hat{\gamma}^\dag}g_{(-\hat{\sigma})^{\ell+1}\sigma}^{\gamma_p^{(\ell)}(S^{(\ell)})+\hat{\gamma}-\tau_j}+\hat{\epsilon}'\sum_{j=1}^{n}\x{\iota_j}{\gamma_p^{(\ell)}(S^{(\ell)})\circ\hat{\gamma}}g_{(-\hat{\sigma})^{\ell+1}\sigma}^{\Theta(\gamma_p^{(\ell)}(S^{(\ell)})+\hat{\gamma}^\dag)-\tau_j},\\
    [g_{(-\hat{\sigma})^\ell\sigma}^{\hat{\gamma}_q^{(\ell)}(T^{(\ell)})},g_{\hat{\sigma}}^{\hat{\gamma}}]&\upto{d^{(\ell+1)}}\hat{\epsilon}\sum_{j=1}^{n}\x{\iota_j}{\hat{\gamma}_q^{(\ell)}(T^{(\ell)})\circ\hat{\gamma}^\dag}g_{(-\hat{\sigma})^{\ell+1}\sigma}^{\hat{\gamma}_q^{(\ell)}(T^{(\ell)})+\hat{\gamma}-\tau_j}+\hat{\epsilon}'\sum_{j=1}^{n}\x{\iota_j}{\hat{\gamma}_q^{(\ell)}(T^{(\ell)})\circ\hat{\gamma}}g_{(-\hat{\sigma})^{\ell+1}\sigma}^{\Theta(\hat{\gamma}_q^{(\ell)}(T^{(\ell)})+\hat{\gamma}^\dag)-\tau_j}.
\end{align*}
Evaluation of the multi-indices $\gamma_p^{(\ell)}(S^{(\ell)})+{{\hat{\gamma}}}-\tau_j$, $\Theta(\gamma_p^{(\ell)}(S^{(\ell)})+{{\hat{\gamma}}}^\dag)-\tau_j$, $\hat{\gamma}_q^{(\ell)}(T^{(\ell)})+{{\hat{\gamma}}}-\tau_j$, and $\Theta(\hat{\gamma}_q^{(\ell)}(T^{(\ell)})+{{\hat{\gamma}}}^\dag)-\tau_j$ shows that they can all be written in the general form $\gamma_p^{(\ell+1)}(S^{(\ell+1)})$ or $\hat{\gamma}_p^{(\ell+1)}(T^{(\ell+1)})$ at step $\ell+1$ as required. Furthermore, in each case we add one occurrence of $j$ to $S^{(\ell)}$ or $T^{(\ell)}$, so the new multisets have cardinality $\ell+1$ by induction.

Next, we suppose again that $\hat{\gamma}\neq\hat{\gamma}^\dag$ and $\gamma\neq\gamma^\dag$. In this case, in the expansion of $u^{(\ell+1)}$, whenever $C_{\ell+1}^{(\ell+1)}(\langle k^{\times(\ell+1)}\rangle)\neq 0$, there exists, by the induction hypothesis, a unique generator with the multi-index $$\gamma_{\ell+1}^{(\ell+1)}(\langle k^{\times (\ell+1)}\rangle)=\gamma+(\ell+1)\hat{\gamma}-(\ell+1)\tau_k=\gamma_{\ell}^{(\ell)}(\langle k^{\times (\ell)}\rangle)+\hat{\gamma}-\tau_k$$ which possesses the possibly vanishing prefactor
\begin{align*}
    C_{\ell+1}^{(\ell+1)}(\langle k^{\times(\ell+1)}\rangle)=\hat{\epsilon}\x{\iota_k}{\gamma_\ell^{(\ell)}(\langle k^{\times\ell}\rangle)\circ\hat{\gamma}^\dag}C_\ell^{(\ell)}(\langle k^{\times\ell}\rangle)=\epsilon\prod_{j=0}^{\ell}\x{\iota_k}{\gamma_j^{(j)}(\langle k^{\times j}\rangle)\circ\hat{\gamma}^\dag}
\end{align*}
for every $k\in S^\neq(\gamma)$, where $\epsilon\in\{\pm\}$. Application of Procedure~\ref{algo:check:uniqueness} yields the essential observation that every such generator is unique in the expansion of $u^{(\ell+1)}$. Writing $\gamma=(\alpha,\beta)$ and $\hat{\gamma}=(\hat{\alpha},\hat{\beta})$, the $k$-th and $(n+k)$-th entries of $\gamma_j^{(j)}(\langle k^{\times j}\rangle)$ are $\alpha_k+j(\hat{\alpha}_k-1)$ and $\beta_k+j(\hat{\beta}_k-1)$, respectively. If either entry first becomes negative, then it must hold that either $\hat{\alpha}_k=0$ or $\hat{\beta}_k=0$, respectively. However, in this case (i.e., at $\ell=\alpha_k+1$ if $\hat{\alpha}_k=0$, or $\ell=\beta_k+1$ if $\hat{\beta}_k=0$), one has $C_\ell^{(\ell)}(\langle k^{\times\ell}\rangle)=0$. Thus, one has $C_\ell^{(\ell)}(\langle k^{\times\ell}\rangle)=0$ whenever $\gamma_\ell^{(\ell)} (\langle k^{\times\ell}\rangle)\in\Z^{2n}\setminus\Np{2n}$, in agreement with the convention of identifying $g_{\sigma''}^{\gamma''}$ with $\gamma''\in\Z^{2n}\setminus\Np{2n}$ with the zero element.
This concludes this proof by induction.

It is furthermore clear that $\x{\iota_k}{\gamma_j^{(j)}(\langle k^{\times j}\rangle)\circ\hat{\gamma}^\dag}\neq0$ for all $j\in\N_{\geq0}$ implies $C_\ell^{(\ell)}(\langle k^{\times\ell}\rangle)\neq0$ for all $\ell\in\N_{\geq0}$. Therefore, in the expansion~\eqref{eqn:lem:gen:commutator:chain:help}, there always exists at least one unique generator with multi-index $\gamma_\ell^{(\ell)}(\langle k^{\times\ell}\rangle)$ and a non-vanishing prefactor. This implies $\deg(u^{(\ell)})=d^{(\ell)}$.
\end{proof}

\begin{lemma}\label{lem:non:com:A:equal:and:1:2:om}
    If $[g_{\hat{\sigma}}^{\hat{\gamma}},g_\sigma^\gamma]\neq0$ and $g_{\hat{\sigma}}^{\hat{\gamma}}\in \hat{A}_n^=$ while $g_\sigma^\gamma\in \hat{A}_n$, then $\lie{\{g_\sigma^\gamma,g_{\hat{\sigma}}^{\hat{\gamma}}\}}$ is infinite-dimensional.
\end{lemma}

\begin{proof}
Since $g_{\hat{\sigma}}^{\hat{\gamma}}\in \hat{A}_n^=$, one has consequently ${\hat{\gamma}}={\hat{\gamma}}^\dag\equiv\tilde{\gamma}=(\tilde\alpha,\tilde\alpha)$, and moreover ${\hat{\sigma}}=+$, because $g_-^{\tilde{\gamma}}=0$ commutes with any element from $\hat{A}_n$ and is not considered to be a generator. We now consider the same generic Commutator Chain as in Lemma~\ref{lem:gen:commutator:chain:help}, with seed element $g_{\sigma}^{\gamma}$ and auxiliary chain $s^{(\ell)}\equiv g_+^{\tilde{\gamma}}$ for all $\ell\in\N_{\geq0}$. In this special case, however, the chain elements $u^{(\ell)}$ will enjoy the form
\begin{align*}
    u^{(\ell)}\upto{d^{(\ell)}}\sum_{S^{(\ell)}}C^{(\ell)}(S^{(\ell)})g_{(-1)^\ell{\sigma}}^{\gamma^{(\ell)}(S^{(\ell)})},
\end{align*}
with $d^{(\ell)}=|{\gamma}|+\ell(|\tilde{\gamma}|-2)$, and $\gamma^{(\ell)}(S^{(\ell)})={\gamma}+\ell\tilde{\gamma}-\tau(S^{(\ell)})$, where $S^{(\ell)}$ ranges over multisets of cardinality $\ell$, counting repetitions. We collect equal terms and omit zero contributions throughout. Furthermore, for $\ell\geq1$ one has $\deg(u^{(\ell)})=d^{(\ell)}$, $[u^{(\ell-1)},g_+^{\tilde{\gamma}}]\neq0$, and there exists some $k\in\{1,\ldots,n\}$ such that, in the expansion of $u^{(\ell)}$, there exists exactly one generator with the multi-index $\gamma^{(\ell)}(\langle k^{\times\ell}\rangle)$ and non-vanishing prefactor.
This can be shown by a simple induction.

Let us begin with the base case $\ell=1$. One has
\begin{align*}
    u^{(1)}=[g_{\sigma}^{\gamma},g_+^{\tilde{\gamma}}]\upto{d^{(1)}}2\hat{\epsilon}\sum_{j=1}^{n}\x{\iota_j}{{\gamma}\circ\tilde{\gamma}}g_{-{\sigma}}^{{\gamma}+\tilde{\gamma}-\tau_j}=\sum_{\substack{S^{(1)}=\langle k\rangle\\1\le k\le n}}C^{(1)}(S^{(1)})g_{(-1)^1 {\sigma}}^{\gamma^{(1)}(S^{(1)})},
\end{align*}
by virtue of Theorem~\ref{important:two:generator:general:commutator}. In this order of the commutator, Equation~\eqref{generator:commutator:expression:A0:A=:elements} yields $\hat{\epsilon}=-\sigma$. Here, one has $S^{(1)}\in\{\langle k\rangle:\,k\in\{1,\ldots,n\}\}$, $C^{(1)}(\langle k\rangle)=2\hat{\epsilon}\x{\iota_k}{{\gamma}\circ\tilde{\gamma}}$, and $\gamma^{(1)}(\langle k\rangle)={\gamma}+\tilde{\gamma}-\tau_k$. Note that the condition $[g_{\sigma}^{\gamma},g_{\hat{\sigma}}^{\hat{\gamma}}]\neq0$ guarantees, by virtue of Corollary~\ref{cor:important:theorem:commutators}, the existence of an index $k\in S^\neq({\gamma})\cap S^=(\tilde{\gamma})$, since $g_+^{\tilde{\gamma}}\in\hat{A}_n^=$. Thus, one has $\x{\iota_k}{{\gamma}\circ\tilde{\gamma}}=\tilde{\alpha}_k\x{\iota_k}{\gamma}\neq0$, and in the expansion of $u^{(1)}$ there exists at least one generator with multi-index $\gamma^{(1)}(\langle k\rangle)$ and a non-vanishing prefactor. To show that this generator is unique, we need to compare the possible multi-indices and therefore simply consider the equation ${\gamma}+\tilde{\gamma}-\tau_k={\gamma}+\tilde{\gamma}-\tau_j$, which can only be satisfied for $j=k$; this corresponds to the situation where one considers the multi-index of the same generator on both sides of the equation. We can furthermore conclude $\deg(u^{(1)})=d^{(1)}$ and $[u^{(0)},g_+^{\tilde{\gamma}}]\neq0$.

Next, we assume that $u^{(\ell)}$ satisfies all necessary conditions and compute
\begin{align*}
    u^{(\ell+1)}&=[u^{(\ell)},g_+^{\tilde{\gamma}}]\upto{d^{(\ell+1)}}\sum_{S^{(\ell)}}C^{(\ell)}(S^{(\ell)})[g_{(-1)^\ell{\sigma}}^{\gamma^{(\ell)}(S^{(\ell)})},g_+^{\tilde{\gamma}}]\\
    &\upto{d^{(\ell+1)}}2\sum_{S^{(\ell)}}C^{(\ell)}(S^{(\ell)})\hat{\epsilon}_{\ell}\sum_{j=1}^{n}\x{\iota_j}{\gamma^{(\ell)}(S^{(\ell)})\circ\tilde{\gamma}}g_{(-1)^{\ell+1}{\sigma}}^{\gamma^{(\ell)}(S^{(\ell)})+\tilde{\gamma}-\tau_j},
\end{align*}
where $\hat{\epsilon}_\ell=-(-1)^\ell\sigma$. Terms of degree less than $d^{(\ell)}$ can only give rise to terms of degree less than $d^{(\ell+1)}$ by virtue of Lemma~\ref{lemma:weyl-degree}~\conditionref{cond:weyl-degree:commutator}. Here, we have used Lemma~\ref{lem:gen:commutator:chain:help} and Theorem~\ref{important:two:generator:general:commutator} and noticed that $d^{(\ell+1)}=d^{(\ell)}+|\tilde{\gamma}|-2>d^{(\ell)}$, since $|\tilde{\gamma}|>2$. It is straightforward to confirm that $u^{(\ell+1)}$ is of the desired form.

We know, by the induction hypothesis, that $C^{(\ell)}(\langle k^{\times\ell}\rangle)\neq0$. Computing $\x{\iota_k}{\gamma^{(\ell)}(\langle k^{\times\ell}\rangle)\circ\tilde{\gamma}}=\tilde{\alpha}_k\x{\iota_k}{\gamma}\neq0$ implies that, in the expansion of $u^{(\ell+1)}$, there exists at least one generator with multi-index $\gamma^{(\ell+1)}(\langle k^{\times(\ell+1)}\rangle)$ and non-vanishing prefactor. The uniqueness of this generator can be shown analogously to the argument used in the proof of the base case. Indeed, $\tau(S^{(\ell)})+\tau_j=(\ell+1)\tau_k$ forces $j=k$ and $S^{(\ell)}=\langle k^{\times\ell}\rangle$. Hence no other term can cancel this contribution. One can conclude that $\deg(u^{(\ell+1)})=d^{(\ell+1)}$ and $[u^{(\ell)},g_+^{\tilde{\gamma}}]\neq0$.

Thus, there exists a generic Commutator Chain in $\g=\lie{\{g_\sigma^\gamma,g_{\hat{\sigma}}^{\hat{\gamma}}\}}$ that contains elements of strictly increasing degree each of which is in the algebra $\g$, which implies that $\g$ is infinite-dimensional.
\end{proof}

\begin{lemma}\label{lem:non:com:A:perp:equal:part:and:1:2:om}
    If $[g_{\sigma}^{\gamma},g_{\hat{\sigma}}^{\hat{\gamma}}]\neq 0$, $g_{\sigma}^{\gamma}\in \hat{A}_n$, $g_{\hat{\sigma}}^{\hat{\gamma}}\in\hat{A}_n^\perp$, and $\{k\}\subseteq S^\neq(\gamma)\cap S^=(\hat{\gamma})$, then the Lie algebra $\lie{\{g_{\hat{\sigma}}^{\hat{\gamma}},g_{\sigma}^{\gamma}\}}$ is infinite-dimensional.
\end{lemma}

\begin{proof} 
    We consider the generic Commutator Chain with seed element $u^{(0)}=g_{\sigma}^{\gamma}$ and auxiliary sequence $s^{(\ell)}\equiv g_{\hat{\sigma}}^{\hat{\gamma}}$ for all $\ell\in\Np{}$, as described in Lemma~\ref{lem:gen:commutator:chain:help}. Our goal is to show that $\deg(u^{(\ell)})=d^{(\ell)}=|\gamma|+\ell(|\hat{\gamma}|-2)$.

    Thus, we need to consider the expansion~\eqref{eqn:lem:gen:commutator:chain:help} and compute $\x{\iota_k}{\gamma_j^{(j)}(\langle k^{\times j}\rangle)\circ\hat{\gamma}^\dag}=\x{\iota_k}{(\gamma+j\hat{\gamma}-j\tau_k)\circ\hat{\gamma}^\dag}=\x{\iota_k}{\gamma\circ\hat{\gamma}^\dag}+j\x{\iota_k}{\hat{\gamma}}=\hat{\alpha}_k\x{\iota_k}{\gamma}\neq0$, where we have used Proposition~\ref{important:chi:map:proposition}, the identity $\hat{\alpha}_k=\hat{\beta}_k\geq 1$, and the assumption $k\in S^\neq(\gamma)$. The uniqueness argument in the proof of Lemma~\ref{lem:gen:commutator:chain:help} applies with $\chi_{\iota_k}$ in place of $\chi_{\vec{X}}$, since $\x{\iota_k}{\hat{\gamma}}=0$ and $\x{\iota_k}{\gamma}\neq0$, and therefore guarantees that $\deg(u^{(\ell)})=d^{(\ell)}=|\gamma|+\ell(|\hat{\gamma}|-2)$. Hence, there exists a generic Commutator Chain in $\g=\lie{\{g_{\hat{\sigma}}^{\hat{\gamma}},g_{\sigma}^{\gamma}\}}$ whose elements all belong to $\g$ and have strictly increasing degree, which implies that the Lie algebra $\g$ is infinite-dimensional.
\end{proof}

In the following, we require the next simple lemma:

\begin{lemma}\label{lemma:miao}
    Let $g_{\sigma}^{(\iota_k,0)}\in\hat{A}_n^1$ and $g_{\hat{\sigma}}^{\hat{\gamma}}=a^{\hat{\gamma}^=}g_{\hat{\sigma}}^{\hat{\gamma}^\neq}\in\hat{A}_n$ be two generators. Then
    \begin{align*}
        [g_{\sigma}^{(\iota_k,0)},g_{\hat{\sigma}}^{\hat{\gamma}}]=\left\{\begin{matrix}
            \epsilon'\hat{\alpha}_k g_{-\sigma\hat{\sigma}}^{\Theta(\hat{\gamma}-(\iota_k,0))}+\epsilon''\hat{\beta}_k g_{-\sigma\hat{\sigma}}^{\hat{\gamma}-(0,\iota_k)}&\text{, if }\hat{\gamma}>\hat{\gamma}^\dag\\
            -2\hat{\alpha}_k\sigma g_{-\sigma}^{\hat{\gamma}-(0,\iota_k)}&\text{, if }\hat{\gamma}=\hat{\gamma}^\dag
        \end{matrix}\right..
    \end{align*}
    Moreover, if $\hat{\gamma}>\hat{\gamma}^\dag$, there exists a relabeling $\mathcal{R}_\varpi$ such that $[g_{\sigma}^{(\iota_{k'},0)},g_{\hat{\sigma}}^{\hat{\gamma}'}]=\epsilon'\hat{\alpha}_{k'} g_{-\sigma\hat{\sigma}}^{\hat{\gamma}'-(\iota_{k'},0)}+\epsilon''\hat{\beta}_{k'} g_{-\sigma\hat{\sigma}}^{\hat{\gamma}'-(0,\iota_{k'})}$ for $\hat{\gamma}'>\hat{\gamma}'{}^\dag$, where $g_{\sigma}^{(\iota_{k'},0)}=\mathcal{R}_\varpi(g_{\sigma}^{(\iota_k,0)})$ and $g_{\hat{\sigma}}^{\hat{\gamma}'}=\epsilon \mathcal{R}_\varpi(g_{\hat{\sigma}}^{\hat{\gamma}})$ with $\epsilon\in\{\pm\}$, depending on the prefactor of $\mathcal{R}_\varpi(g_{\hat{\sigma}}^{\hat{\gamma}})$. Here $k'=\varpi(k)$ and $\hat\gamma'=(\hat\alpha',\hat\beta')=\Theta(\hat\gamma_\varpi)$.
\end{lemma}

\begin{proof}
    We write $g_{\sigma}^{\gamma}\in \hat{A}_n^1$ as $g_{\sigma}^{(\iota_k,0)}=\lambda_{\sigma}(a_k+\sigma a_k^\dag)$ and $g_{\hat{\sigma}}^{\hat{\gamma}}\in\hat{A}_n$ as $g_{\hat{\sigma}}^{\hat{\gamma}}=\lambda_{\hat{\sigma}}((a_k^\dag)^{\hat{\beta}_k}a_k^{\hat{\alpha}_k}r^\dag+\hat{\sigma}(a_k^\dag)^{\hat{\alpha}_k}a_k^{\hat{\beta}_k}r)$, where $\lambda_{+}:=i$, $\lambda_{-}:=1$, and $r=a^{\hat{\gamma}-(\hat{\alpha}_k\iota_k,\hat{\beta}_k\iota_k)}$. We now compute
    \begin{align*}
        [g_{\sigma}^{(\iota_k,0)},g_{\hat{\sigma}}^{\hat{\gamma}}]&=[\lambda_{\sigma}(a_k+\sigma a_k^\dag),\lambda_{\hat{\sigma}}((a_k^\dag)^{\hat{\beta}_k}a_k^{\hat{\alpha}_k}r^\dag+\hat{\sigma}(a_k^\dag)^{\hat{\alpha}_k}a_k^{\hat{\beta}_k}r)]\\
        &=\lambda_{\hat{\sigma}}\lambda_{\sigma}\left([a_k,(a_k^\dag)^{\hat{\beta}_k}]a_k^{\hat{\alpha}_k}r^\dag+\hat{\sigma}[a_k,(a_k^\dag)^{\hat{\alpha}_k}]a_k^{\hat{\beta}_k}r+\sigma(a_k^\dag)^{\hat{\beta}_k}[a_k^\dag,a_k^{\hat{\alpha}_k}]r^\dag+\sigma\hat{\sigma}(a_k^\dag)^{\hat{\alpha}_k}[a_k^\dag,a_k^{\hat{\beta}_k}]r\right)\\
        &=\lambda_{\hat{\sigma}}\lambda_{\sigma}\left(\hat{\beta}_k\left((a_k^\dag)^{\hat{\beta}_k-1}a_k^{\hat{\alpha}_k}r^\dag-\sigma\hat{\sigma}(a_k^\dag)^{\hat{\alpha}_k}a_k^{\hat{\beta}_k-1}r\right)-\sigma\hat{\alpha}_k\left((a_k^\dag)^{\hat{\beta}_k}a_k^{\hat{\alpha}_k-1}r^\dag-\sigma\hat{\sigma}(a_k^\dag)^{\hat{\alpha}_k-1}a_k^{\hat{\beta}_k}r\right)\right)\\
        &=\epsilon'\hat{\alpha}_kg_{-\sigma\hat{\sigma}}^{\Theta(\hat{\gamma}-(\iota_k,0))}+\epsilon''\hat{\beta}_kg_{-\sigma\hat{\sigma}}^{\hat{\gamma}-(0,\iota_k)},
    \end{align*}
    where the prefactors $\epsilon',\epsilon''\in\{\pm\}$ depend on $\hat{\sigma},\sigma$ and $\Theta(\hat{\gamma}-(\iota_k,0))$. They can be computed explicitly whenever necessary.
    Let now $\hat{\gamma}>\hat{\gamma}^\dag$. We must consider two distinct cases: \proofbranchanchor{a}\label{alternative:lowering:a}(a) $\hat{\alpha}_k=\hat{\beta}_k$ and \proofbranchanchor{b}\label{alternative:lowering:b}(b) $\hat{\alpha}_k\neq \hat{\beta}_k$. In alternative (\ref{alternative:lowering:a}), there must exist an index $p\neq k$ such that $\hat{\alpha}_{p}>\hat{\beta}_{p}$. Thus, we can choose an ordering of the modes where, without loss of generality, $p<k$. In this case, one has trivially $\Theta(\hat{\gamma}-(\iota_k,0))=\hat{\gamma}-(\iota_k,0)$. Alternative (\ref{alternative:lowering:b}) can be divided into two subcases: \proofbranchanchor{b.1}\label{alternative:lowering:b.1}(b.1) $S^\neq(\hat{\gamma})=\{k\}$ and \proofbranchanchor{b.2}\label{alternative:lowering:b.2}(b.2) $\hat{\alpha}_k\neq \hat{\beta}_k$ and $|S^\neq(\hat{\gamma})|\geq 2$. In subcase (\ref{alternative:lowering:b.1}), one must have $\hat{\alpha}_k>\hat{\beta}_k$ to satisfy $\hat{\gamma}>\hat{\gamma}^\dag$. Thus, one has $\hat{\alpha}_k-1\geq\hat{\beta}_k$, and consequently $\Theta(\hat{\gamma}-(\iota_k,0))=\hat{\gamma}-(\iota_k,0)$. In subcase (\ref{alternative:lowering:b.2}), there must exist an index $p\neq k$ such that $\hat{\alpha}_p\neq \hat{\beta}_p$. Choose $\varpi(p)=1$, taking the adjoint if needed so that $\hat\alpha'_1>\hat\beta'_1$. Since $k'\neq1$, lowering either positive exponent at $k'$ preserves this order. Absorb the possible sign into $\epsilon$. Hence, in any case, if $\hat{\gamma}>\hat{\gamma}^\dag$, one can find a relabeling map $\mathcal{R}_\varpi$ such that $[g_{\sigma}^{(\iota_{k'},0)},g_{\hat{\sigma}}^{\hat{\gamma}'}]=\epsilon'\hat{\alpha}_{k'}' g_{-\sigma\hat{\sigma}}^{\hat{\gamma}'-(\iota_{k'},0)}+\epsilon''\hat{\beta}_{k'}' g_{-\sigma\hat{\sigma}}^{\hat{\gamma}'-(0,\iota_{k'})}$ holds, with $g_{\sigma}^{(\iota_{k'},0)}=\mathcal{R}_\varpi(g_{\sigma}^{(\iota_k,0)})$ and $g_{\hat{\sigma}}^{\hat{\gamma}'}=\epsilon \mathcal{R}_\varpi(g_{\hat{\sigma}}^{\hat{\gamma}})$ for some $\epsilon\in\{\pm\}$, depending on the prefactor of $\mathcal{R}_\varpi(g_{\hat{\sigma}}^{\hat{\gamma}})$.
    
    Consider now the case $\hat{\gamma}=\hat{\gamma}^\dag\equiv\tilde{\gamma}$. Here we must have $\hat{\sigma}=+$ since $g_-^{\tilde{\gamma}}=0$ is not considered a valid generator. Thus, one is concerned with $g_+^{\hat{\gamma}}=2ia^{\hat{\gamma}}$, and one finds, by virtue of the same means used before,
    \begin{align*}
        [g_{\sigma}^{(\iota_k,0)},g_{+}^{\hat{\gamma}}]&=2i\lambda_{\sigma}\hat{\alpha}_k\left((a_k^\dag)^{\hat{\alpha}_k-1}a_k^{\hat{\alpha}_k}-\sigma(a_k^\dag)^{\hat{\alpha}_k}a_k^{\hat{\alpha}_k-1}\right)r=-2\hat{\alpha}_k\sigma g_{-\sigma}^{\hat{\gamma}-(0,\iota_k)},
    \end{align*}
    which concludes the proof.
\end{proof}

\begin{lemma}\label{lemma:aom:perp:commutator:infinite:algebra:perpartional:a2:statement}
    Let $X\in\hat{A}_n^0$ be a free Hamiltonian, $g_{\sigma}^{\gamma}=a^{\gamma^=}g_{\sigma}^{(\iota_k,0)}\in\hat{A}_n^\mathrm{om}$,  and $g_{\hat{\sigma}}^{\hat{\gamma}}=a^{\hat{\gamma}^=}g_{\hat{\sigma}}^{\hat{\gamma}^\neq}\in C^\perp(X)$ with $S^\neq(\gamma)\cap S^\neq(\hat{\gamma})=\{k\}$ and $S^=(\gamma)\cap S^\neq(\hat{\gamma})=\emptyset$. Then $\PP{[g_{\sigma}^{\gamma},g_{\hat{\sigma}}^{\hat{\gamma}}]}{\hat{A}_n^2}=\{0\}$ whenever $\PP{[g_{\sigma}^{\gamma},g_{\hat{\sigma}}^{\hat{\gamma}}]}{\hat{A}_n^\perp}=\{0\}$.
\end{lemma}

\begin{proof}
     Lemma~\ref{lemma:miao} yields
        \begin{align*}
            [g_{\sigma}^{\gamma},g_{\hat{\sigma}}^{\hat{\gamma}}]=[a^{\gamma^=}g_{\sigma}^{(\iota_k,0)},a^{\hat{\gamma}^=}g_{\hat{\sigma}}^{\hat{\gamma}^\neq}]=a^{\gamma^=}a^{\hat{\gamma}^=}[g_{\sigma}^{(\iota_k,0)},g_{\hat{\sigma}}^{\hat{\gamma}^\neq}]=a^{\gamma^=}a^{\hat{\gamma}^=}\left(\epsilon'\hat{\alpha}_k g_{-\sigma\hat{\sigma}}^{\Theta(\hat{\gamma}^\neq-(\iota_k,0))}+\epsilon''\hat{\beta}_k g_{-\sigma\hat{\sigma}}^{\hat{\gamma}^\neq-(0,\iota_k)}\right),
        \end{align*}
        since we assume that $S^=(\gamma)\cap S^\neq(\hat{\gamma})=\emptyset$ and therefore $[a^{\gamma^=},g_{\hat{\sigma}}^{\hat{\gamma}^\neq}]=0$. Utilizing Lemma~\ref{lem:normal:ordering}, we may expand the product $a^{\gamma^=}a^{\hat{\gamma}^=}$ as follows:
        \begin{align*}
            a^{\gamma^=}a^{\hat{\gamma}^=}=\sum_{S\in\mathcal{I}}c_S a^{\gamma^=+\hat{\gamma}^=-\tau(S)}=a^{\gamma^=+\hat{\gamma}^=}+\sum_{S\in\mathcal{I}\setminus\{\langle\rangle\}}c_S a^{\gamma^=+\hat{\gamma}^=-\tau(S)},
        \end{align*}
        where $\mathcal{I}$ consists of all multisets $S$ of indices in $S^=(\gamma)\cap S^=(\hat{\gamma})$ such that each index $j$ appears at most $\min\{\alpha_j,\hat{\alpha}_j\}$ times. For a generator $g_{\sigma'}^{\gamma'}\in\hat{A}_n$ to lie in $\hat{A}_n^2$, it must satisfy $S^=(\gamma')=\emptyset$ by virtue of Definition~\ref{definition:vector:spaces:A}. Thus, $\PP{[g_{\sigma}^{\gamma},g_{\hat{\sigma}}^{\hat{\gamma}}]}{\hat{A}_n^2}\neq\{0\}$ can only occur if either $g_{-\sigma\hat{\sigma}}^{\Theta(\hat{\gamma}^\neq-(\iota_k,0))}\in\hat{A}_n^2$ or $g_{-\sigma\hat{\sigma}}^{\hat{\gamma}^\neq-(0,\iota_k)}\in\hat{A}_n^2$ holds. However, this would immediately imply that $a^{\gamma^=+\hat{\gamma}^=}g_{-\sigma\hat{\sigma}}^{\hat{\gamma}^\neq-(\iota_k,0)}\in\hat{A}_n^\perp$ or $a^{\gamma^=+\hat{\gamma}^=}g_{-\sigma\hat{\sigma}}^{\hat{\gamma}^\neq-(0,\iota_k)}\in\hat{A}_n^\perp$, and therefore $\PP{[g_{\sigma}^{\gamma},g_{\hat{\sigma}}^{\hat{\gamma}}]}{\hat{A}_n^\perp}\neq\{0\}$, since $|\gamma^=|\geq2$ for all $g_{\sigma}^{\gamma}\in \hat{A}_n^\mathrm{om}$ by virtue of Definition~\ref{definition:vector:spaces:A}. Conversely, if $\PP{[g_{\sigma}^{\gamma},g_{\hat{\sigma}}^{\hat{\gamma}}]}{\hat{A}_n^\perp}=\{0\}$, then it follows by virtue of the same reasoning that $\PP{[g_{\sigma}^{\gamma},g_{\hat{\sigma}}^{\hat{\gamma}}]}{\hat{A}_n^2}=\{0\}$.
\end{proof}

\begin{lemma}\label{lem:g:pm:perp:infinite:dimensional}
    Let $g_+^{\gamma},g_-^{\gamma}\in \hat{A}_n^\perp$. Then $\lie{\{g_+^{\gamma},g_-^{\gamma}\}}$ is infinite-dimensional.
\end{lemma}

\begin{proof}
    This is an immediate consequence of Lemma~\ref{lem:perpendicular-sector} and Lemma~\ref{lem:chain-degrees}~\conditionref{cond:chain-degree:II}.
    Using the two generators $g_+^{\gamma},g_-^{\gamma}\in\hat{A}_n^\perp$, one constructs the Type~II Commutator Chains $C_\pm^{\mathrm{II}}(\gamma)$. Lemma~\ref{lem:perpendicular-sector} ensures that at least one of the conditions~\conditionref{cond:perpendicular:unequal} or~\conditionref{cond:perpendicular:two} in Lemma~\ref{lem:chain-degrees}~\conditionref{cond:chain-degree:II} is always satisfied. This, in turn, implies that the Commutator Chains $C_\pm^{\mathrm{II}}(\gamma)$ contain elements of degree $d^{(\ell)}=3^\ell(|\gamma|-2)+2$, which is a strictly monotonically increasing sequence of non-negative integers, as Lemma~\ref{lem:perpendicular-sector} guarantees that $|\gamma|\geq3$. Hence, the Lie algebra $\g:=\lie{\{g_+^{\gamma},g_-^{\gamma}\}}$ contains infinitely many linearly independent elements and is thus infinite-dimensional.
\end{proof}

The following argument generalizes the proof of necessity of condition~(iv) in Theorem~54 of~\cite{Bruschi:Xuereb:2024} to an optomechanical generator paired with an arbitrary basis element:

\begin{lemma}\label{lem:om-overlap-infinite}
    Let $X\in\hat{A}_n^0$ be a free Hamiltonian, $g_\sigma^\gamma\in\hat{A}_n^\mathrm{om}$ and $g_{\hat{\sigma}}^{\hat{\gamma}}\in\mathcal{B}$ (see Equation~\eqref{eqn:generator:basis:B}). If $S^=(\gamma)\cap S^\neq(\hat{\gamma})\neq\emptyset$, then the Lie algebra $\g:=\lie{\{X,g_\sigma^\gamma,g_{\hat{\sigma}}^{\hat{\gamma}}\}}$ is infinite-dimensional.
\end{lemma}

\begin{proof}
    Since all frequencies $x_k$ of the free Hamiltonian $X=\sum_{k=1}^n x_k(ia_k^\dag a_k)$ are positive, Lemmata~\ref{obvious:lemma:first}~\conditionref{cond:free-commutators:2} and~\ref{lemma:no:om:elements:centralizer:x}~\conditionref{cond:centralizer-support:3} imply that $[X,g_\sigma^\gamma]=\sigma\x{\vec{X}}{\gamma}g_{-\sigma}^\gamma\neq0$. Thus $\g$ contains a non-zero real multiple of $g_{-\sigma}^\gamma$ and hence $g_{-\sigma}^\gamma$ itself (see Lemma~\ref{obvious:lemma:first}~\conditionref{cond:free-commutators:4}). We can now write $g_\pm^\gamma=g_\pm^{(\iota_k,0)}a^{\gamma^=}$, where the factors $g_\pm^{(\iota_k,0)}$ and $a^{\gamma^=}$ commute since they act on disjoint modes. Thus Equation~\eqref{eq:single-mode-commutator} and normal ordering by virtue of Lemma~\ref{lem:normal:ordering} yields $[g_-^\gamma,g_+^\gamma]=2i(a^{\gamma^=})^2\upto{d}g_+^{2\gamma^=}$, where $d:=2|\gamma^=|\geq4$. Now, we consider the two generic Commutator Chains with common seed element $u^{(0)}=z^{(0)}=g_{\hat{\sigma}}^{\hat{\gamma}}$ and, for $\ell\in\Np{}$, the recursively defined chain elements
    \begin{align*}
        u^{(\ell+1)}=[[g_-^\gamma,g_+^\gamma],u^{(\ell)}],\qquad z^{(\ell+1)}=[g_+^{2\gamma^=},z^{(\ell)}].
    \end{align*}
    The overlap $S^=(\gamma)\cap S^\neq(\hat{\gamma})\neq\emptyset$ ensures that Lemma~\ref{lem:chain-degrees}~\conditionref{cond:chain-degree:I} applies to the second chain. Thus, it holds that $\deg(z^{(\ell)})=|\hat{\gamma}|+2\ell(|\gamma^=|-1)=:d^{(\ell)}$. By antisymmetry of the commutator, the auxiliary sequences in the sense of Definition~\ref{Commutator:Chain:General} are the constant sequences $-[g_-^\gamma,g_+^\gamma]=[g_+^\gamma,g_-^\gamma]$ and $-g_+^{2\gamma^=}$, respectively. Since the two chains have the same seed and $[g_+^\gamma,g_-^\gamma]\upto{d}-g_+^{2\gamma^=}$, Proposition~\ref{prop:equivalnce:generic:com:chains} implies that $u^{(\ell)}\upto{d^{(\ell)}}z^{(\ell)}$, for all $\ell\geq0$. Note that, since $d=2|\gamma^=|$, one has furthermore $d^{(\ell)}=|\hat{\gamma}|+\ell(d-2)$. As $\deg(z^{(\ell)})=d^{(\ell)}$, Proposition~\ref{prop:xyuptod:dleqgdegx:degx:degy} yields $\deg(u^{(\ell)})=\deg(z^{(\ell)})=d^{(\ell)}$. Because $[g_-^\gamma,g_+^\gamma]\in\g$, every $u^{(\ell)}$, with $\ell\in\Np{}$, belong to $\g$. Their degrees increase strictly because $|\gamma^=|\geq2$, so they are linearly independent and $\g$ is infinite-dimensional.
\end{proof}

\begin{lemma}\label{lemma:infinite:algbera:Aom:A:perp}
Let $[g_{\sigma}^{\gamma},g_{\hat{\sigma}}^{\hat{\gamma}}]\neq 0$ and assume that $g_{\sigma}^{\gamma}=g_{\sigma}^{(\iota_k,0)}a^{\gamma^=}\in\hat{A}_n^\mathrm{om}$, while $g_{\hat{\sigma}}^{\hat{\gamma}}\in \hat{A}_n^=\oplus C^\perp(X)$ for some free Hamiltonian $X\in\hat{A}_n$. Then the Lie algebra $\g:=\lie{\{X,g_{\sigma}^{\gamma}, g_{\hat{\sigma}}^{\hat{\gamma}}\}}$ is infinite-dimensional.
\end{lemma}

\begin{proof}
    If $g_{\hat{\sigma}}^{\hat{\gamma}}\in\hat{A}_n^=$, then Lemma~\ref{lem:non:com:A:equal:and:1:2:om} already implies that $\g$ is infinite-dimensional. If, moreover, $\{k\}=S^\neq(\gamma)\subseteq S^\neq(\gamma)\cap S^=(\hat{\gamma})$ for $g_{\hat{\sigma}}^{\hat{\gamma}}\in\hat{A}_n^\perp$, then Lemma~\ref{lem:non:com:A:perp:equal:part:and:1:2:om} also implies that $\g$ is infinite-dimensional. Hence, we exclude these situations from the following discussion and only need to consider the following two cases:
    \begin{argcases}
        \item\label{case:om-overlap:1} $\boldsymbol{S^=(\gamma)\cap S^{\neq}(\hat{\gamma})\neq\emptyset}$\textbf{.} Here, the assertion follows immediately from Lemma~\ref{lem:om-overlap-infinite}.
        \item\label{case:om-overlap:2} $\boldsymbol{S^\neq(\gamma)=\{k\}=S^\neq(\gamma)\cap S^{\neq}(\hat{\gamma})}$\textbf{, and} $\boldsymbol{S^=(\gamma)\cap S^\neq(\hat{\gamma})=\emptyset}$\textbf{.} In this case, we may choose an ordering of the modes such that, without loss of generality, $\hat{\alpha}_k>\hat{\beta}_k$. We now consider the generic Commutator Chain from Lemma~\ref{lem:gen:commutator:chain:help}, with seed element $g_{\sigma}^{\gamma}$ and auxiliary chain $s^{(\ell)}\equiv g_{\hat{\sigma}}^{\hat{\gamma}}$ for all $\ell\in\N_{\geq0}$, and aim to show that $\deg(u^{(\ell)})=d^{(\ell)}=|\gamma|+\ell(|\hat{\gamma}|-2)$. We invoke Lemma~\ref{lem:gen:commutator:chain:help}, and note that it suffices to verify that $\x{\iota_k}{\gamma_j^{(j)}(\langle k^{\times j}\rangle)\circ\hat{\gamma}^\dag}$ does not vanish for all $j\in\N_{\geq0}$. We then employ Proposition~\ref{important:chi:map:proposition} and recall that $\gamma_j^{(j)}(\langle k^{\times j}\rangle)=\gamma+j\hat{\gamma}-j\tau_k$, and compute $\x{\iota_k}{\gamma_j^{(j)}(\langle k^{\times j}\rangle)\circ\hat{\gamma}^\dag}=\x{\iota_k}{(\gamma+j\hat{\gamma}-j\tau_k)\circ\hat{\gamma}^\dag}=\x{\iota_k}{\gamma\circ\hat{\gamma}^\dag}+j\x{\iota_k}{\hat{\gamma}}=\hat{\beta}_k+j(\hat{\alpha}_k-\hat{\beta}_k)$. This quantity is non-zero for all $j\in\Np{}$ as long as $\hat{\beta}_k\neq 0$, and in that case it is strictly monotonically increasing in $j$, since $\hat{\alpha}_k>\hat{\beta}_k>0$. Hence $d^{(\ell)}=\deg(u^{(\ell)})$ is strictly monotonically increasing in $\ell$, and therefore $\g$ contains all elements in the sequence, which are of strictly increasing degree. This shows that $\g$ is infinite-dimensional whenever $\hat{\beta}_k\neq 0$. Thus, it remains to consider the special case $\hat{\beta}_k=0$ separately.
        
        We now consider the case $\hat{\beta}_k=0$. In this situation, one must have $\hat{\alpha}_k\geq 1$ in order to satisfy $\{k\}=S^\neq(\gamma)\cap S^{\neq}(\hat{\gamma})$. Moreover, applying the first formula of Lemma~\ref{lemma:miao} without relabeling the modes and absorbing the possible sign arising from $\Theta$ into $\epsilon'$, we obtain
        \begin{align}
            [g_{\sigma}^{\gamma},g_{\hat{\sigma}}^{\hat{\gamma}}]&=[a^{\gamma^=}g_{\sigma}^{(\iota_k,0)},a^{\hat{\gamma}^=}g_{\hat{\sigma}}^{\hat{\gamma}^\neq}]=a^{\gamma^=}a^{\hat{\gamma}^=}[g_{\sigma}^{(\iota_k,0)},g_{\hat{\sigma}}^{\hat{\gamma}^\neq}]=a^{\gamma^=}a^{\hat{\gamma}^=}\left(\epsilon'\hat{\alpha}_k g_{-\sigma\hat{\sigma}}^{\hat{\gamma}^\neq-(\iota_k,0)}+\epsilon''\hat{\beta}_k g_{-\sigma\hat{\sigma}}^{\hat{\gamma}^\neq-(0,\iota_k)}\right)\nonumber\\
            &=\epsilon'\hat{\alpha}_k a^{\gamma^=}a^{\hat{\gamma}^=}g_{-\sigma\hat{\sigma}}^{\hat{\gamma}^\neq-(\iota_k,0)},\label{eqn:lem:om:centrailzer:d:greater:2:infinite:help}
        \end{align}
        where $\epsilon',\epsilon''\in\{\pm\}$. In the last equality we used $\hat{\beta}_k=0$, which eliminates the term proportional to $\hat{\beta}_k$.
        Equation~\eqref{eqn:lem:om:centrailzer:d:greater:2:infinite:help} shows that the element $a^{\gamma^=}a^{\hat{\gamma}^=}g_{-\sigma\hat{\sigma}}^{\hat{\gamma}^\neq-(\iota_k,0)}=\epsilon'[g_{\sigma}^{\gamma},g_{\hat{\sigma}}^{\hat{\gamma}}]/\hat{\alpha}_k$ belongs to the Lie algebra $\g:=\lie{\{X,g_{\sigma}^{\gamma},g_{\hat{\sigma}}^{\hat{\gamma}}\}}$.  As noted before, one has $g_{-\sigma}^{\gamma}\in\g$ whenever $g_{\sigma}^{\gamma},X\in \g$ and $g_{\sigma}^{\gamma}\notin C_{\hat{A}_n}(X)$, which is always the case for $g_{\sigma}^{\gamma}\in\hat{A}_n^{\mathrm{om}}$ (cf. Lemma~\ref{obvious:lemma:first} and Corollary~\ref{corollary:no:one:mode:elements:centralizer:x}). Consequently, $g_{\mp\hat{\sigma}}^{\gamma}\in \g$ and therefore also $a^{\gamma^=}a^{\hat{\gamma}^=}g_{\pm}^{\hat{\gamma}^\neq-(\iota_k,0)}=\epsilon'[g_{\mp \hat{\sigma}}^{\gamma},g_{\hat{\sigma}}^{\hat{\gamma}}]/\hat{\alpha}_k\in\g$.
        Furthermore, by virtue of Lemma~\ref{obvious:lemma:first}, Corollary~\ref{corollary:no:one:mode:elements:centralizer:x}, and Lemma~\ref{important:combination:diagonal:elements:implies:other:two:mode}, we obtain $$[X,a^{\gamma^=}a^{\hat{\gamma}^=}g_{\pm}^{\hat{\gamma}^\neq-(\iota_k,0)}]=a^{\gamma^=}a^{\hat{\gamma}^=}[X,g_{\pm}^{\hat{\gamma}^\neq-(\iota_k,0)}]=\pm\x{\vec{X}}{\hat{\gamma}^\neq-(\iota_k,0)}a^{\gamma^=}a^{\hat{\gamma}^=}g_{\mp}^{\hat{\gamma}^\neq-(\iota_k,0)}.$$ Next, we observe that $\x{\vec{X}}{\hat{\gamma}}=\x{\vec{X}}{\hat{\gamma}^=+\hat{\gamma}^\neq}=\x{\vec{X}}{\hat{\gamma}^\neq}$ by virtue of Proposition~\ref{important:chi:map:proposition}. The assumption $g_{\hat{\sigma}}^{\hat{\gamma}}\in C_{\hat{A}_n}(X)$ implies, by virtue of Lemma~\ref{important:combination:diagonal:elements:implies:other:two:mode}, that $\x{\vec{X}}{\hat{\gamma}}=0$. Hence, by the linearity of $\xmap{\vec{X}}$ and therefore $\x{\vec{X}}{\hat{\gamma}^\neq}=0$, and thus one obtains $$[X,a^{\gamma^=}a^{\hat{\gamma}^=}g_{\pm}^{\hat{\gamma}^\neq-(\iota_k,0)}]=\mp \x{\vec{X}}{(\iota_k,0)}a^{\gamma^=}a^{\hat{\gamma}^=}g_{\mp}^{\hat{\gamma}^\neq-(\iota_k,0)}=\mp x_ka^{\gamma^=}a^{\hat{\gamma}^=}g_{\mp}^{\hat{\gamma}^\neq-(\iota_k,0)},$$ where $x_k\neq 0$ because $X$ is a free Hamiltonian. Thus, $[X,a^{\gamma^=}a^{\hat{\gamma}^=}g_{\pm}^{\hat{\gamma}^\neq-(\iota_k,0)}]$ can only vanish if $g_{\mp}^{\hat{\gamma}^\neq-(\iota_k,0)}$ vanishes identically. This is only possible if $\hat{\alpha}_k=1$ and $\hat{\alpha}_{k'}=\hat{\beta}_{k'}$ for all $k'\neq k$, which is ruled out by virtue of Definition~\ref{definition:vector:spaces:A}, as it would imply $g_{\hat{\sigma}}^{\hat{\gamma}}\in \hat{A}_n^1\oplus\hat{A}_n^{\mathrm{om}}$, whereas we assumed $g_{\hat{\sigma}}^{\hat{\gamma}}\in \hat{A}_n^\perp$. Therefore, we can conclude that $a^{\gamma^=}a^{\hat{\gamma}^=}g_{\pm}^{\hat{\gamma}^\neq-(\iota_k,0)}\notin C_{\hat{A}_n}(X)$.

        The definitions of $\hat{A}_n^{\mathrm{om}}$ and $\hat{A}_n^\perp$ inform us that $\deg(a^{\gamma^=}a^{\hat{\gamma}^=}g_{\pm}^{\hat{\gamma}^\neq-(\iota_k,0)})=|\hat{\gamma}|+|\gamma|-2\geq  4$. Thus, one must have $\PP{a^{\gamma^=}a^{\hat{\gamma}^=}g_{\pm}^{\hat{\gamma}^\neq-(\iota_k,0)}}{\hat{A}_n^=\oplus\hat{A}_n^{\mathrm{om}}\oplus\hat{A}_n^\perp}\neq 0$. Using Lemma~\ref{lem:normal:ordering} to compute the normal-ordered form of $a^{\gamma^=}a^{\hat{\gamma}^=}g_{\pm}^{\hat{\gamma}^\neq-(\iota_k,0)}$, it is clear that $\PP{a^{\gamma^=}a^{\hat{\gamma}^=}g_{\pm}^{\hat{\gamma}^\neq-(\iota_k,0)}}{\hat{A}_n^0\oplus\hat{A}_n^=}=0$. Thus, one is presented with two options: either \proofbranchanchor{a}\label{alternative:om-overlap-reduction:a}(a) $\PP{a^{\gamma^=}a^{\hat{\gamma}^=}g_{\pm}^{\hat{\gamma}^\neq-(\iota_k,0)}}{\hat{A}_n^\perp}\neq0$, or \proofbranchanchor{b}\label{alternative:om-overlap-reduction:b}(b) $a^{\gamma^=}a^{\hat{\gamma}^=}g_{\pm}^{\hat{\gamma}^\neq-(\iota_k,0)}\in\hat{A}_n^1\oplus\hat{A}_n^\mathrm{om}$. Note that we do not have to consider the case $\PP{a^{\gamma^=}a^{\hat{\gamma}^=}g_{\pm}^{\hat{\gamma}^\neq-(\iota_k,0)}}{\hat{A}_n^2}\neq0$, due to Lemma~\ref{lemma:aom:perp:commutator:infinite:algebra:perpartional:a2:statement}: the negation of alternative (\ref{alternative:om-overlap-reduction:a}) already implies $\PP{a^{\gamma^=}a^{\hat{\gamma}^=}g_{\pm}^{\hat{\gamma}^\neq-(\iota_k,0)}}{\hat{A}_n^2}=0$, which only leaves alternative (\ref{alternative:om-overlap-reduction:b}). For alternative (\ref{alternative:om-overlap-reduction:a}), we again compare chains that agree to leading degree, as in the proof of Lemma~\ref{lem:om-overlap-infinite}. We now take into account the four generic Commutator Chains $C_{1,\hat{\sigma}}^{\mathrm{gen}}:=C_{1,\hat{\sigma}}^{\mathrm{gen}}(u_{1,\hat{\sigma}}^{(0)}:=a^{\gamma^=+\hat{\gamma}^=}g_{\hat{\sigma}}^{\hat{\gamma}^\neq-(\iota_k,0)}, ([u_{1,+}^{(\ell)},u_{1,-}^{(\ell)}])_{\ell\geq 0})$ and $C_{2,\hat{\sigma}}^{\mathrm{gen}}\equiv C_{2,\hat{\sigma}}^{\mathrm{gen}}(u_{2,\hat{\sigma}}^{(0)}:=a^{\gamma^=}a^{\hat{\gamma}^=}g_{\hat{\sigma}}^{\hat{\gamma}^\neq-(\iota_k,0)}, ([u_{2,+}^{(\ell)},u_{2,-}^{(\ell)}])_{\ell\geq 0})$ for $\hat{\sigma}\in\{\pm\}$. Then, Lemma~\ref{Lemma:Commutator:Equivalence:Help:1} and Proposition~\ref{prop:equivalnce:generic:com:chains}  imply that $C_{1,\hat{\sigma}}^{\mathrm{gen}}\upto{ d^{(\ell)}}C_{2,\hat{\sigma}}^{\mathrm{gen}}$ with $d^{(\ell)}\in \N_{\geq0}$ for all $\ell\in\Np{}$. Specifically, the sequence $d^{(\ell)}$ is determined by $d^{(\ell+1)}=d^{(\ell)}+\deg([u_{1,+}^{(\ell)},u_{1,-}^{(\ell)}])-2=3 d^{(\ell)}-4$, with the initial value $d^{(0)}=\deg(u_{1,\hat{\sigma}}^{(0)})=|\gamma|+|\hat{\gamma}|-2$. It is easy to show that $d^{(\ell)}=(|\hat{\gamma}|+|\gamma|-4) 3^\ell+2$, which is a strictly increasing function, since $g_{\sigma}^{\gamma}\in\hat{A}_n^{\mathrm{om}}$ and $g_{\hat{\sigma}}^{\hat{\gamma}}\in\hat{A}_n^\perp$ imply, by virtue of Definition~\ref{definition:vector:spaces:A}, that $|\hat{\gamma}|+|\gamma|\geq 6$. Applying Lemma~\ref{lem:chain-degrees}~\conditionref{cond:chain-degree:II} to the first pair of chains, as in the proof of Lemma~\ref{lem:g:pm:perp:infinite:dimensional}, yields $\deg(u_{1,\hat{\sigma}}^{(\ell)})=d^{(\ell)}$. Thus, by virtue of Proposition~\ref{prop:xyuptod:dleqgdegx:degx:degy}, we obtain $\deg(u_{1,\hat{\sigma}}^{(\ell)})=d^{(\ell)}=\deg(u_{2,\hat{\sigma}}^{(\ell)})$. This again implies that $\g$ is infinite-dimensional, since the set $\{u_{2,\hat{\sigma}}^{(\ell)}\}_{\ell\geq0}\subseteq \g$ is linearly independent.

        We now turn to alternative (\ref{alternative:om-overlap-reduction:b}). Due to the condition $g_{\hat{\sigma}}^{\hat{\gamma}}\in C^\perp(X)$ and Lemma~\ref{lemma:no:om:elements:centralizer:x}, there exists at least one other index $k'\neq k$ such that $\hat{\alpha}_{k'}\neq\hat{\beta}_{k'}$. The conditions $a^{\gamma^=}a^{\hat{\gamma}^=}g_{\pm}^{\hat{\gamma}^\neq-(\iota_k,0)}\in\hat{A}_n^1\oplus\hat{A}_n^\mathrm{om}$ and $\hat{\beta}_k=0$ then imply $|\hat{\gamma}^\neq-(\iota_k,0)|=1$. Since $X$ has positive frequencies and $\x{\vec X}{\hat{\gamma}^\neq}=0$, the two unit imbalances have opposite signs: $\hat{\gamma}^\neq=(\iota_k,\iota_{k'})$ and $x_k=x_{k'}$, with the chosen representative $\hat{\alpha}_k>\hat{\beta}_k=0$. Put $A:=a^{\gamma^=}$ and $B:=a^{\hat{\gamma}^=}$. The case assumptions imply that both are diagonal polynomials on modes outside $\{k,k'\}$, and $B$ is nonconstant because $g_{\hat{\sigma}}^{\hat{\gamma}}\in\hat A_n^\perp$. Thus $g_{\sigma}^{\gamma}=A g_{\sigma}^{(\iota_k,0)}$ and $g_{\hat{\sigma}}^{\hat{\gamma}}=B g_{\hat{\sigma}}^{(\iota_k,\iota_{k'})}$. The linear/mode-mixing commutator identities yield, for every integer $r\geq0$,
        \begin{align*}
            \operatorname{ad}_{g_{\hat{\sigma}}^{\hat{\gamma}}}^{\,r}(g_{\sigma}^{\gamma})
            =\epsilon_r A B^r g_{\rho_r}^{(\iota_{k_r},0)}\in\g,
        \end{align*}
        where $\epsilon_r\in\{\pm1\}$, $\rho_r\in\{\pm\}$, and $k_r=k$ for even $r$, while $k_r=k'$ for odd $r$. Every bracket is non-zero, and its degree is $|\gamma|+r(|\hat{\gamma}|-2)$. Since $|\hat{\gamma}|>2$, these degrees are unbounded and $\g$ is infinite-dimensional.
        This concludes Case~\ref{case:om-overlap:2}.
    \end{argcases}
    \argmarker{Completeness of the case analysis.} We now verify that the cases are exhaustive. Suppose, for the sake of contradiction, that there is a missing case. Then the following four conditions would have to hold simultaneously: \proofbranchanchor{a}\label{alternative:om-overlap-exhaustion:a}(a) $g_{\hat{\sigma}}^{\hat{\gamma}}\notin \hat{A}_n^=$; \proofbranchanchor{b}\label{alternative:om-overlap-exhaustion:b}(b) $\{k\}=S^\neq(\gamma)\not\subseteq S^\neq(\gamma)\cap S^=(\hat{\gamma})$; \proofbranchanchor{c}\label{alternative:om-overlap-exhaustion:c}(c) $S^=(\gamma)\cap S^\neq(\hat{\gamma})=\emptyset$; \proofbranchanchor{d}\label{alternative:om-overlap-exhaustion:d}(d) $S^\neq(\gamma)\cap S^\neq(\hat{\gamma})\neq\{k\}$ or $S^=(\gamma)\cap S^\neq(\hat{\gamma})\neq\emptyset$. Requirement (\ref{alternative:om-overlap-exhaustion:a}), combined with the initial assumption $g_{\hat{\sigma}}^{\hat{\gamma}}\in\hat{A}_n^=\oplus\hat{A}_n^\perp$, implies that $g_{\hat{\sigma}}^{\hat{\gamma}}\in\hat{A}_n^\perp$. Thus, the two generators $g_{\sigma}^{\gamma}$ and $g_{\hat{\sigma}}^{\hat{\gamma}}$ do not admit the factorization $g_{\sigma}^{\gamma}=a^{\gamma^=}g_{\sigma}^{\gamma^\neq}$ and $g_{\hat{\sigma}}^{\hat{\gamma}}=a^{\hat{\gamma}^=}g_{\sigma}^{\gamma^\neq}$, i.e., the unequal part is the same, otherwise $g_{\hat{\sigma}}^{\hat{\gamma}}\in \hat{A}_n^{\mathrm{om}}$, which is excluded by the assumption $g_{\hat{\sigma}}^{\hat{\gamma}}\in\hat{A}_n^\perp$. Since $S^\neq(\gamma)=\{k\}$, condition (\ref{alternative:om-overlap-exhaustion:b}) is equivalent to \proofbranchanchor{b'}\label{alternative:om-overlap-exhaustion:b'}(b') $S^\neq(\gamma)\cap S^=(\hat{\gamma})=\emptyset$. Moreover, conditions (\ref{alternative:om-overlap-exhaustion:c}) and (\ref{alternative:om-overlap-exhaustion:d}) can be combined and reformulated to read: \proofbranchanchor{c'}\label{alternative:om-overlap-exhaustion:c'}(c') $S^=(\gamma)\cap S^\neq(\hat{\gamma})=\emptyset$, and \proofbranchanchor{d'}\label{alternative:om-overlap-exhaustion:d'}(d') $S^\neq (\gamma)\cap S^\neq(\hat{\gamma})=\emptyset$. Combining (\ref{alternative:om-overlap-exhaustion:b'}), (\ref{alternative:om-overlap-exhaustion:c'}), and (\ref{alternative:om-overlap-exhaustion:d'}) yields $S^\neq(\gamma)\cap(S^=(\hat{\gamma})\cup S^\neq(\hat{\gamma}))=\emptyset= S^\neq(\hat{\gamma})\cap (S^=(\gamma)\cup S^\neq(\gamma))$. We can now invoke Theorem~\ref{important:theorem:commutators}, which implies that the two generators $g_{\sigma}^{\gamma}$ and $g_{\hat{\sigma}}^{\hat{\gamma}}$ commute, in contradiction to the initial assumption $[g_{\sigma}^{\gamma},g_{\hat{\sigma}}^{\hat{\gamma}}]\neq0$. This completes the proof of Lemma~\ref{lemma:infinite:algbera:Aom:A:perp}.
\end{proof}

\begin{lemma}\label{lemma:infinite:algbera:A2:A:perp}
  Let $[g_{\sigma}^{\gamma},g_{\hat{\sigma}}^{\hat{\gamma}}]\neq 0$, $g_{\hat{\sigma}}^{\hat{\gamma}}\in \hat{A}_n^=\oplus C^\perp(X)$, and $g_{\sigma}^{\gamma}\in\hat{A}_n^2\setminus C_{\hat{A}_n}(X)$ for some free Hamiltonian $X\in \hat{A}_n^0$. Then the Lie algebra $\g=\lie{\{X,g_{\sigma}^{\gamma},g_{\hat{\sigma}}^{\hat{\gamma}}\}}$ is infinite-dimensional.
\end{lemma}

\textbf{Remark.} The proof of Lemma~\ref{lemma:infinite:algbera:A2:A:perp} is rather long and technically involved. In essence, we exploit the classification of quadratic generators from $\hat{A}_n^2$ into single-mode squeezing, two-mode squeezing, and mode-mixing (beam-splitting) operators, and employ $X$ and the two generators $g_{\sigma}^{\gamma}$ and $g_{\hat{\sigma}}^{\hat{\gamma}}$ to construct for each case, often subdivided into several subcases, generic Commutator Chains within $\g$ that are made of elements with strictly increasing degree, such that the Lie algebra $\g$ must be infinite-dimensional. Readers primarily interested in the conceptual picture may therefore skip the technical details and only consult the high-level strategy.

The proof is organised as follows: First, we observe that the case $g_{\hat{\sigma}}^{\hat{\gamma}}\in \hat{A}_n^=$ is already treated by virtue of Lemma~\ref{lem:non:com:A:equal:and:1:2:om}. Thus, the proof concentrates on the case $g_{\hat{\sigma}}^{\hat{\gamma}}\in C^\perp(X)$. We begin by considering the case in which the intersection of the two index sets $S^\neq(\hat{\gamma})$ and $S^\neq(\gamma)$ contains exactly one index. We then employ the construction illustrated in Figure~\ref{fig:g2:g:perp:lemma:i} to obtain a chain containing elements of diverging degree. The second case we consider is the one in which the intersection of $S^=(\hat{\gamma})$ and $S^\neq(\gamma)$ is not empty. Lemma~\ref{lem:non:com:A:perp:equal:part:and:1:2:om} then implies that $\g$ is infinite-dimensional. The third case treats the possibility that $g_{\sigma}^{\gamma}$ is a two-mode-squeezing operator and that the two mode indices from $S^\neq(\gamma)=\{k,k'\}$ are both contained in $S^\neq(\hat{\gamma})$. Here, we use the fact that $g_{\sigma}^{\gamma}\notin C_{\hat{A}_n}(X)$ to create a free-Hamiltonian-type operator by computing $[g_{\sigma}^{\gamma},[X,g_{\sigma}^{\gamma}]]$. If $g_{\hat{\sigma}}^{\hat{\gamma}}$ does not commute with this element, the claim follows from Lemma~\ref{lem:g:pm:perp:infinite:dimensional}, because then $g_+^{\hat{\gamma}},g_-^{\hat{\gamma}}\in \g$. This leaves only the case in which $g_{\hat{\sigma}}^{\hat{\gamma}}$ does commute with the free-Hamiltonian-type operator, which is only possible if $\hat{\alpha}_k-\hat{\beta}_k=\hat{\beta}_{k'}-\hat{\alpha}_{k'}$. First, we treat the case $\hat{\alpha}_{k'}\neq 0$ by using the construction depicted in Figure~\ref{fig:Sketch:Commutator:Chain:With:Alternating:Aux:Sequence}. The case $\hat{\beta}_{k}\neq 0$ is then treated by a relabeling argument formalized in Section~\ref{mode:relabeling}. This leaves only the case in which $\hat{\alpha}_k=\hat{\beta}_{k'}\neq 0$ and $\hat{\beta}_k=\hat{\alpha}_{k'}=0$, which we divided into the subcases $\hat{\alpha}_k=1$, $\hat{\alpha}_k=2$, and $\hat{\alpha}_k\geq 3$. For these three subcases, we use three different constructions  (see e.g. Figures~\ref{fig:g2:g:perp:lemma:iii:iv:chain} and~\ref{fig:g2:gperp:lemma:iii:v:chain}) to conclude that $\g$ is infinite-dimensional. The fourth and final case mirrors the third case, with the two-mode-squeezing operator replaced by a mode-mixing operator and the conditions on $g_{\hat{\sigma}}^{\hat{\gamma}}$ modified accordingly.

\begin{proof}
    Recall that there are three distinct classes of generators $g_{\sigma}^{\gamma}\in\hat{A}_n^2$, namely single-mode-squeezing operators of the form $g_\sigma^{(2\iota_k,0)}$, two-mode-squeezing operators of the form $g_\sigma^{(\iota_k+\iota_{k'},0)}$ with $k<k'$, and mode-mixing (or beam-splitting) operators $g_\sigma^{(\iota_k,\iota_{k'})}$ with $k<k'$. Lemma~\ref{lem:non:com:A:equal:and:1:2:om} implies that, if $g_{\hat{\sigma}}^{\hat{\gamma}}\in\hat{A}_n^=$, then the Lie algebra $\g$ is infinite-dimensional. Thus, we may assume, without loss of generality, that $g_{\hat{\sigma}}^{\hat{\gamma}}\in\hat{A}_n^\perp$.
    We now have to consider multiple subcases.
    \begin{argcases}
        \item\label{case:quadratic-overlap:1} $\boldsymbol{S^\neq(\gamma)\cap  S^{\neq}(\hat{\gamma})=\{k\}}$\textbf{.} Since $g_{\sigma}^{\gamma}\notin C_{\hat{A}_n}(X)$, we know from Lemma~\ref{obvious:lemma:first} that $g_{\sigma}^{\gamma}\in\g$ implies $g_{-\sigma}^{\gamma}\in\g$, and we can therefore compute
        \begin{align}\label{eqn:commutator:A2:elements}
            [g_{\sigma}^{\gamma},g_{-\sigma}^{\gamma}]=2i\epsilon\left(\left(a^{\tau_k}+\frac{1}{2}\right)+\mu \left(a^{\tau_{k'}}+\frac{1}{2}\right)\right)=\epsilon\left(\left(g_+^{\tau_k}+\frac{1}{2}g_+^{0}\right)+\mu\left(g_+^{\tau_{k'}}+\frac{1}{2}g_+^{0}\right)\right).
        \end{align}
        where $\epsilon=-4\sigma$ and $\mu=0$ for single-mode-squeezing operators (i.e., $\gamma=(2\iota_k,0)$), $\epsilon=-\sigma$ and $\mu=+1$ for two-mode-squeezing operators (i.e., $\gamma=(\iota_k+\iota_{k'},0)$ with $k<k'$), and $\epsilon=\sigma$ and $\mu=-1$ for mode-mixing operators (i.e., $\gamma=(\iota_k,\iota_{k'})$ with $k<k'$).
        
        Regardless of the specific type, we then note that 
        \begin{align*}
             [[g_{\sigma}^{\gamma},g_{-\sigma}^{\gamma}],g_{\hat{\sigma}}^{\hat{\gamma}}]&=[\epsilon(g_+^{\tau_k}+i)+\epsilon\mu (g_+^{\tau_{k'}}+i),g_{\hat{\sigma}}^{\hat{\gamma}}]=\epsilon[ g_+^{\tau_k},g_{\hat{\sigma}}^{\hat{\gamma}}]+\epsilon\mu [g_+^{\tau_{k'}},g_{\hat{\sigma}}^{\hat{\gamma}}]=2\epsilon\hat{\sigma}\x{\iota_k}{\hat{\gamma}}g_{-\hat{\sigma}}^{\hat{\gamma}}+2\epsilon\mu\hat{\sigma} \x{\iota_{k'}}{\hat{\gamma}}g_{-\hat{\sigma}}^{\hat{\gamma}}\\
             &=2\hat{\sigma}(\epsilon\x{\iota_k}{\hat{\gamma}}+\epsilon\mu\x{\iota_{k'}}{\hat{\gamma}})g_{-\hat{\sigma}}^{\hat{\gamma}}=2\hat{\sigma}\x{\epsilon\iota_k+\epsilon\mu\iota_{k'}}{\hat{\gamma}}g_{-\hat{\sigma}}^{\hat{\gamma}}.
        \end{align*}

        The assumption $\{k\}=S^\neq(\gamma)\cap S^\neq(\hat{\gamma})$ and $k'\in S^\neq(\gamma)$ enforces that $k'\in S^0(\hat{\gamma})\cup S^=(\hat{\gamma})$, and therefore $\x{\iota_{k'}}{\hat{\gamma}}=0$. Thus, we are left with $[[g_{\sigma}^{\gamma},g_{-\sigma}^{\gamma}],g_{\hat{\sigma}}^{\hat{\gamma}}]=2\epsilon\hat{\sigma}\x{\iota_k}{\hat{\gamma}}g_{-\hat{\sigma}}^{\hat{\gamma}}$. Moreover, since $g_{\hat{\sigma}}^{\hat{\gamma}}\in \hat{A}_n^\perp$, one has $\hat{\gamma}\notin \N_=^{2n}$ and thus $g_{-\hat{\sigma}}^{\hat{\gamma}}\in \hat{A}_n^\perp\setminus\{0\}$. Since $k\in S^\neq(\hat{\gamma})$, one has $\x{\iota_k}{\hat{\gamma}}\neq 0$, and therefore $g_{-\hat{\sigma}}^{\hat{\gamma}}\in \g$. Lemma~\ref{lem:g:pm:perp:infinite:dimensional} now implies that $\g$ contains an infinite-dimensional subalgebra, namely $\lie{\{g_+^{\hat{\gamma}},g_-^{\hat{\gamma}}\}}$, and must therefore itself be infinite-dimensional.

        \begin{figure}[t]
            \centering
            \includegraphics[width=0.65\linewidth]{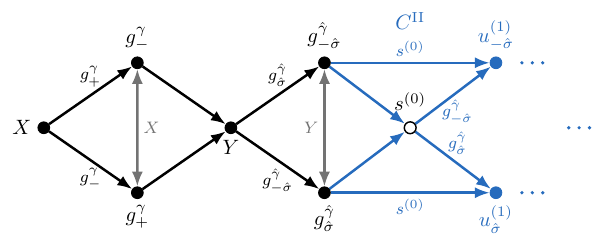}%
            \caption{Illustration of the relevant commutation relations and emerging generic Commutator Chain from Case~\ref{case:quadratic-overlap:1} of the proof of Lemma~\ref{lemma:infinite:algbera:A2:A:perp}, using the associated-graph formalism. The auxiliary construction is shown in black, while the Commutator Chain of Type II, which implies infinite-dimensionality of the induced dynamical Lie algebra under consideration, is shown in blue.}
            \label{fig:g2:g:perp:lemma:i}
        \end{figure}
        \item\label{case:quadratic-overlap:2} $\boldsymbol{\{k\}\subseteq S^\neq(\gamma)\cap  S^{=}(\hat{\gamma})}$\textbf{.} In this case, we can refer directly to Lemma~\ref{lem:non:com:A:perp:equal:part:and:1:2:om}, which implies that $\g$ is infinite-dimensional.
        
        \item\label{case:quadratic-overlap:3} $\boldsymbol{S^\neq(\gamma)\cap S^\neq(\hat{\gamma})=S^\neq(\gamma)=\{k,k'\}}$ \textbf{with} $\boldsymbol{k\neq k'}$ \textbf{and} $\boldsymbol{\gamma=(\iota_k+\iota_{k'},0)}$\textbf{.} We are now concerned with two-mode-squeezing operators and note, as usual, that by virtue of Lemma~\ref{obvious:lemma:first} one has $g_\pm^{\gamma}\in\g$, since $g_{\sigma}^{\gamma}\notin C_{\hat{A}_n}(X)$.  We start by defining $2X_\mathrm{tms}:=[g_-^{\gamma},g_+^{\gamma}]=g_+^{\tau_k}+g_+^{\tau_{k'}}+g_+^0\in\g$, where we used equation~\eqref{eqn:commutator:A2:elements} to evaluate the commutator $[g_-^{\gamma},g_+^{\gamma}]$. We proceed by computing $[X_\mathrm{tms},g_{\hat{\sigma}}^{\hat{\gamma}}]=\hat{\sigma}(\x{\iota_k}{\hat{\gamma}}+\x{\iota_{k'}}{\hat{\gamma}})g_{-\hat{\sigma}}^{\hat{\gamma}}$, again using Lemma~\ref{obvious:lemma:first}. This commutator can only vanish if $\x{\iota_k}{\hat{\gamma}}+\x{\iota_{k'}}{\hat{\gamma}}=0$, since $g_{-\hat{\sigma}}^{\hat{\gamma}}\neq0$ as $g_{\hat{\sigma}}^{\hat{\gamma}}\in\hat{A}_n^\perp$. If $g_{\hat{\sigma}}^{\hat{\gamma}}$ does not commute with $X_\mathrm{tms}$, i.e., if $g_{-\hat{\sigma}}^{\hat{\gamma}}\in \g$, then Lemma~\ref{lem:g:pm:perp:infinite:dimensional} guarantees that $\g$ contains an infinite-dimensional subalgebra, namely $\lie{\{g_+^{\hat{\gamma}},g_-^{\hat{\gamma}}\}}$, making it also infinite-dimensional. This leaves only the case that $\x{\iota_k}{\hat{\gamma}}+\x{\iota_{k'}}{\hat{\gamma}}=0$, i.e., $\hat{\alpha}_k-\hat{\beta}_k=\hat{\beta}_{k'}-\hat{\alpha}_{k'}$. We can choose, without loss of generality, $k<k'$ and $\hat{\alpha}_k>\hat{\beta}_k$. This implies $\hat{\alpha}_{k'}<\hat{\beta}_{k'}$. Next, using Theorem~\ref{important:two:generator:general:commutator}, one computes:
        \begin{align}\label{eqn:today:discussion:d3}
            [g_{\sigma}^{\gamma},g_{\hat{\sigma}}^{\hat{\gamma}}]\upto{d}\hat{\epsilon}'\hat{\beta}_k g_{-\hat{\sigma}\sigma}^{\gamma+\hat{\gamma}-\tau_k}+\hat{\epsilon}'\hat{\beta}_{k'}g_{-\hat{\sigma}\sigma}^{\gamma+\hat{\gamma}-\tau_{k'}}+\hat{\epsilon}''\hat{\alpha}_kg_{-\hat{\sigma}\sigma}^{\Theta(\gamma+\hat{\gamma}^\dag)-\tau_{k}}+\hat{\epsilon}''\hat{\alpha}_{k'}g_{-\hat{\sigma}\sigma}^{\Theta(\gamma+\hat{\gamma}^\dag)-\tau_{k'}},
        \end{align}
        where $d=|\hat{\gamma}|$. Note that one is guaranteed that $\hat{\alpha}_k\neq0\neq\hat{\beta}_{k'}$, since $\hat{\alpha}_k>\hat{\beta}_k\geq 0$ and $\hat{\beta}_{k'}>\hat{\alpha}_{k'}\geq 0$. We now distinguish further subcases and consider them separately:
        \begin{argcases}
            \item\label{case:quadratic-squeezing:1} Assume $\hat{\alpha}_{k'}\geq 1$. Here, we construct a generic Commutator Chain $C^{\mathrm{gen}}$ with seed element $u^{(0)}=g_{\sigma}^{\gamma}$ and auxiliary sequence
            \begin{align*}
                s^{(\ell)}:=\left\{\begin{matrix}
                    g_{\hat{\sigma}}^{\hat{\gamma}},&\text{ if }\ell\neq r_\ell \frac{\hat{\beta}_{k'}}{\hat{\beta}_{k'}-\hat{\alpha}_{k'}}\\
                    g_{\sigma}^{\gamma},&\text{ else}
                \end{matrix}\right.,\quad\text{ where }\quad r_{\ell+1}:=\left\{\begin{matrix}
                    r_{\ell},&\text{ if }\ell\neq r_\ell \frac{\hat{\beta}_{k'}}{\hat{\beta}_{k'}-\hat{\alpha}_{k'}}\\
                    r_{\ell}+1,&\text{ else}
                \end{matrix}\right.\quad\text{ with }\quad r_0=1.
            \end{align*}\noindent
            We will now prove that the elements $u^{(\ell)}\in C^{\mathrm{gen}}$ satisfy, for all $\ell\in\Np{}$,
            \begin{align*}
                u^{(\ell)}\upto{d^{(\ell)}}\sum_{S^{(\ell)}}\sum_{(p,s)\in\mathcal{P}^{(\ell)}}C_{p,s}^{(\ell)}(S^{(\ell)})g_{\sigma^{(\ell)}}^{\gamma_{p,s}^{(\ell)}(S^{(\ell)})}+\sum_{T^{(\ell)}}\sum_{(q,t)\in\mathcal{Q}^{(\ell)}}\hat{C}_{q,t}^{(\ell)}(T^{(\ell)})g_{\sigma^{(\ell)}}^{\hat{\gamma}_{q,t}^{(\ell)}{(T^{(\ell)})}},
            \end{align*}
            with $d^{(\ell)}=r_\ell|\gamma|+(\ell+1-r_\ell)|\hat{\gamma}|-2\ell$, $\sigma^{(\ell)}=(-1)^\ell \hat{\sigma}^{\ell+1-r_\ell}\sigma^{r_\ell}$, multi-indices $\gamma_{p,s}^{(\ell)}(S^{(\ell)})=(r_\ell-s)\gamma+s\gamma^\dag+p\hat{\gamma}+(\ell+1-r_\ell-p)\hat{\gamma}^\dag-\tau(S^{(\ell)})$, $\hat{\gamma}_{q,t}^{(\ell)}(T^{(\ell)})=t\gamma+(r_\ell-t)\gamma^\dag+q\hat{\gamma}+(\ell+1-r_\ell-q)\hat{\gamma}^\dag-\tau(T^{(\ell)})$, and appropriate families of multisets $S^{(\ell)}$, $T^{(\ell)}$ and index sets $\mathcal{P}^{(\ell)}$, $\mathcal{Q}^{(\ell)}$ such that $\gamma_{p,s}^{(\ell)}(S^{(\ell)})\geq(\gamma_{p,s}^{(\ell)}(S^{(\ell)}))^\dag$ and $\hat{\gamma}_{q,t}^{(\ell)}(T^{(\ell)})\geq (\hat{\gamma}_{q,t}^{(\ell)}(T^{(\ell)}))^\dag$. The multi-indices further obey the conditions $(r_\ell-s)\geq s$ and $(r_\ell-t)\geq t$. Moreover, each $u^{(\ell)}$ contains a unique generator with multi-index $\gamma_{p_*^{(\ell)},0}^{(\ell)}(\langle k'{}^{\times\ell}\rangle)=r_\ell\gamma+(\ell+1-r_\ell)\hat{\gamma}-\ell\tau_{k'}$ and a non-vanishing prefactor. This implies $[u^{(\ell-1)},g_{\hat{\sigma}}^{\hat{\gamma}}]\neq0$ for all $\ell\in\N_{\geq1}$. Note that $p_*^{(\ell)}=\ell+1-r_\ell$ by the definition of the multi-indices $\gamma_{p,s}^{(\ell)}(S^{(\ell)})$.

            Before proceeding with the proof, we collect some observations. If the condition $\ell= r_\ell \hat{\beta}_{k'}/(\hat{\beta}_{k'}-\hat{\alpha}_{k'})$, which we call the \emph{skipping-condition}, is never satisfied, then this chain reduces to the generic Commutator Chain from Lemma~\ref{lem:gen:commutator:chain:help}. It is furthermore clear that the skipping-condition is either never satisfied or it must be satisfied infinitely often. Indeed, for the skipping-condition to hold at least once, one needs $\hat{\beta}_{k'}/(\hat{\beta}_{k'}-\hat{\alpha}_{k'})$ to be a positive integer, since $\ell\in\N_{\geq0}$. Increasing $r_\ell$ merely shifts the required integer value of $\ell$ by a positive integer. Thus, if the skipping-condition is met once, it will be met for all $\ell\in\N_{\geq1}\times\hat{\beta}_{k'}/(\hat{\beta}_{k'}-\hat{\alpha}_{k'})$. A schematic illustration of the resulting generic Commutator Chain is given in Figure~\ref{fig:Sketch:Commutator:Chain:With:Alternating:Aux:Sequence}

            \begin{figure}[t]
                \centering
                \includegraphics[width=0.75\linewidth]{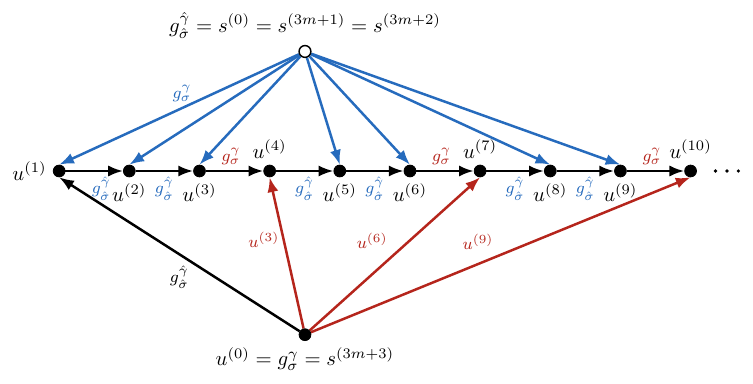}%
                \caption{Visualization of the generic Commutator Chain considered in Case~\ref{case:quadratic-squeezing:1} of the proof of Lemma~\ref{lemma:infinite:algbera:A2:A:perp} displayed in the graphical formalism, where the auxiliary elements alternate periodically.}
                \label{fig:Sketch:Commutator:Chain:With:Alternating:Aux:Sequence}
            \end{figure}
        
            The claim above regarding the form of the chain elements $u^{(\ell)}$ can be shown using a proof by induction. The base case $\ell=0$ is trivially satisfied. For $\ell=1$, the skipping-condition is clearly not met, as this would imply $\hat{\alpha}_{k'}=0$, which is excluded in this case. Thus, by virtue of equation~\eqref{eqn:today:discussion:d3}, one has
            \begin{align*}
                u^{(1)}&=[u^{(0)},s^{(0)}]=[g_{\sigma}^{\gamma},g_{\hat{\sigma}}^{\hat{\gamma}}]\upto{d^{(1)}}\hat{\epsilon}'\hat{\beta}_k g_{-\hat{\sigma}\sigma}^{\gamma+\hat{\gamma}-\tau_k}+\hat{\epsilon}'\hat{\beta}_{k'}g_{-\hat{\sigma}\sigma}^{\gamma+\hat{\gamma}-\tau_{k'}}+\hat{\epsilon}''\hat{\alpha}_kg_{-\hat{\sigma}\sigma}^{\Theta(\gamma+\hat{\gamma}^\dag)-\tau_{k}}+\hat{\epsilon}''\hat{\alpha}_{k'}g_{-\hat{\sigma}\sigma}^{\Theta(\gamma+\hat{\gamma}^\dag)-\tau_{k'}}\\
                &\upto{d^{(1)}}\sum_{\substack{S^{(1)}=\langle k\rangle\\1\le k\le n}}\sum_{(p,s)\in\mathcal{P}^{(1)}}C_{p,s}^{(1)}(S^{(1)})g_{\sigma^{(1)}}^{\gamma_{p,s}^{(1)}(S^{(1)})}+\sum_{T^{(1)}}\sum_{(q,t)\in\mathcal{Q}^{(1)}}\hat{C}_{q,t}^{(1)}(T^{(1)})g_{\sigma^{(1)}}^{\hat{\gamma}_{q,t}^{(1)}{(T^{(1)})}},
            \end{align*}
            for an appropriate identification of the index sets $\mathcal{P}^{(1)},\mathcal{Q}^{(1)}$ and the collections of multisets $S^{(1)},T^{(1)}$. To be precise, following the definition of the multi-indices $\gamma_{p,s}^{(\ell)}(S^{(\ell)})$ and $\hat{\gamma}_{q,t}^{(\ell)}(T^{(\ell)})$, we obtain the following cases. If $\Theta(\gamma+\hat{\gamma}^\dag)=\gamma+\hat{\gamma}^\dag$, then $\mathcal{P}^{(1)}=\{(0,0),(1,0)\}$, $\mathcal{Q}^{(1)}=\emptyset$, $S^{(1)}\in\{\langle p\rangle\,:\,p\in\{1,\ldots,n\}\}$, $T^{(1)}\in\emptyset$. If, on the other hand, $\Theta(\gamma+\hat{\gamma}^\dag)\neq\gamma+\hat{\gamma}^\dag$, then $\mathcal{P}^{(1)}=\{(1,0)\}$, $\mathcal{Q}^{(1)}=\{(1,0)\}$, and $S^{(1)},T^{(1)}\in \{\langle p\rangle\,:\,p\in\{1,\ldots,n\}\}$. In either case, the element $u^{(1)}$ contains a generator with multi-index $\gamma_{p_*^{(1)},0}^{(1)}(\langle k'\rangle)=\gamma_{1,0}^{(1)}(\langle k'\rangle)=\hat{\gamma}+\gamma-\tau_{k'}$. This generator is clearly unique in the expansion~\eqref{eqn:today:discussion:d3} and has the non-vanishing prefactor $\hat{\epsilon}'\hat{\beta}_{k'}\neq 0$. Moreover, the generator itself does not vanish identically, since $\gamma+\hat{\gamma}-\tau_{k'}$ can never be an element of $\N_=^{2n}$: indeed, $\hat{\gamma}>\hat{\gamma}^\dag$ and $\gamma>\gamma^\dag$ imply $\gamma+\hat{\gamma}-\tau_{k'}>\gamma^\dag+\hat{\gamma}^\dag-\tau_{k'}=(\gamma+\hat{\gamma}-\tau_{k'})^\dag$.

            Let us continue with the induction step and assume that all required properties hold for $u^{(\ell)}$. We start with considering the case in which the skipping-condition is not satisfied, i.e., $\ell\neq r_\ell \hat{\beta}_{k'}/(\hat{\beta}_{k'}-\hat{\alpha}_{k'})$ and hence $s^{(\ell)}=g_{\hat{\sigma}}^{\hat{\gamma}}$. Using the induction hypothesis and Lemma~\ref{Lemma:Commutator:Equivalence:Help:3}, we compute:
            \begin{align*}
                u^{(\ell+1)}=[u^{(\ell)},g_{\hat{\sigma}}^{\hat{\gamma}}] \upto{d^{(\ell+1)}} & \sum_{S^{(\ell)}}\sum_{(p,s)\in\mathcal{P}^{(\ell)}}C_{p,s}^{(\ell)}(S^{(\ell)})[g_{\sigma^{(\ell)}}^{\gamma_{p,s}^{(\ell)}(S^{(\ell)})},g_{\hat{\sigma}}^{\hat{\gamma}}]\\
                &+ \sum_{T^{(\ell)}}\sum_{(q,t)\in\mathcal{Q}^{(\ell)}}\hat{C}_{q,t}^{(\ell)}(T^{(\ell)})[g_{\sigma^{(\ell)}}^{\hat{\gamma}_{q,t}^{(\ell)}{(T^{(\ell)})}},g_{\hat{\sigma}}^{\hat{\gamma}}],
            \end{align*}
            where, by virtue of Theorem~\ref{important:two:generator:general:commutator}, one has
            \begin{align*}
                [g_{\sigma^{(\ell)}}^{\gamma_{p,s}^{(\ell)}(S^{(\ell)})},g_{\hat{\sigma}}^{\hat{\gamma}}]\upto{d^{(\ell+1)}}\hat{\epsilon'}
                \sum_{j=1}^n & \x{\iota_j}{\gamma_{p,s}^{(\ell)}(S^{(\ell)})\circ\hat{\gamma}^\dag}g_{\sigma^{(\ell+1)}}^{\gamma_{p,s}^{(\ell)}(S^{(\ell)})+\hat{\gamma}-\tau_j}\\
                &+\hat{\epsilon}''\sum_{j=1}^n\x{\iota_j}{\gamma_{p,s}^{(\ell)}(S^{(\ell)})\circ\hat{\gamma}}g_{\sigma^{(\ell+1)}}^{\Theta(\gamma_{p,s}^{(\ell)}(S^{(\ell)})+\hat{\gamma}^\dag)-\tau_j},\\
                [g_{\sigma^{(\ell)}}^{\hat{\gamma}_{q,t}^{(\ell)}(T^{(\ell)})},g_{\hat{\sigma}}^{\hat{\gamma}}]\upto{d^{(\ell+1)}}\hat{\epsilon'}\sum_{j=1}^n & \x{\iota_j}{\hat{\gamma}_{q,t}^{(\ell)}(T^{(\ell)})\circ\hat{\gamma}^\dag}g_{\sigma^{(\ell+1)}}^{\hat{\gamma}_{q,t}^{(\ell)}(T^{(\ell)})+\hat{\gamma}-\tau_j}\\
                &+\hat{\epsilon}''\sum_{j=1}^n\x{\iota_j}{\hat{\gamma}_{q,t}^{(\ell)}(T^{(\ell)})\circ\hat{\gamma}}g_{\sigma^{(\ell+1)}}^{\Theta(\hat{\gamma}_{q,t}^{(\ell)}(T^{(\ell)})+\hat{\gamma}^\dag)-\tau_j},
            \end{align*}
            for appropriate $\hat{\epsilon}',\hat{\epsilon}''\in\{\pm\}$.
            It is immediate to see from these expressions that the multi-indices appearing in the expansion of $u^{(\ell+1)}$ are of the desired form. It remains to check whether, in the expansion of $u^{(\ell+1)}$, there exists exactly one generator with the multi-index $\gamma_{p_*^{(\ell+1)},0}^{(\ell+1)}(\langle k'{}^{\times(\ell+1)}\rangle)$ and a non-vanishing prefactor. Here, notice that $p_*^{(\ell+1)}=p_*^{(\ell)}+1$, since for this $\ell$ the skipping-condition is not met and therefore $r_\ell=r_{\ell+1}$. By the induction hypothesis, we know that in the expansion of $u^{(\ell)}$ there exists exactly one generator with the multi-index $\gamma_{p_*^{(\ell)},0}^{(\ell)}(\langle k'{}^{\times \ell}\rangle)$ and a non-vanishing prefactor. We now observe that $\gamma_{p_*^{(\ell)}+1,0}^{(\ell+1)}(\langle k'{}^{\times(\ell+1)}\rangle)=\gamma_{p_*^{(\ell)},0}^{(\ell)}(\langle k'{}^{\times\ell}\rangle)+\hat{\gamma}-\tau_{k'}$ which is a multi-index of a generator in the expansion of $u^{(\ell+1)}$, specifically, a generator that appears in the expansion of the commutator $[g_{\sigma^{(\ell)}}^{\gamma_*},g_{\hat{\sigma}}^{\hat{\gamma}}]$ where $\gamma_*:=\gamma_{p_*^{(\ell)},0}^{(\ell)}(\langle k'{}^{\times\ell}\rangle)$, which itself is part of the expansion of $u^{(\ell+1)}$, as noted above. The corresponding generator has a prefactor of the form $\epsilon C_{p_*^{(\ell)},0}^{(\ell)}(\langle k'{}^{\times\ell}\rangle)\x{\iota_{k'}}{\gamma_{p_*^{(\ell)},0}^{(\ell)}(\langle k'{}^{\times\ell}\rangle)\circ\hat{\gamma}^\dag}$, where $\epsilon\in\{\pm\}$ and $C_{p_*^{(\ell)},0}^{(\ell)}(\langle k'{}^{\times\ell}\rangle)\neq 0$ by the induction hypothesis. Moreover, one can recognize that $$\x{\iota_{k'}}{\gamma_{p_*^{(\ell)},0}^{(\ell)}(\langle k'{}^{\times\ell}\rangle)\circ\hat{\gamma}^\dag}=\x{\iota_{k'}}{(r_\ell\gamma+(\ell+1-r_\ell)\hat{\gamma}-\ell\tau_{k'})\circ\hat{\gamma}^\dag}=r_\ell\x{\iota_{k'}}{\gamma\circ\hat{\gamma}^\dag}+\ell\x{\iota_{k'}}{\hat{\gamma}}\neq0.$$ The last inequality follows from the fact that the skipping-condition is not satisfied, i.e., $$\ell\neq\frac{r_\ell\hat{\beta}_{k'}}{\hat{\beta}_{k'}-\hat{\alpha}_{k'}}=-\frac{r_\ell\x{\iota_{k'}}{\gamma\circ\hat{\gamma}^\dag}}{\x{\iota_{k'}}{\hat{\gamma}}},$$ which implies $r_\ell\x{\iota_{k'}}{\gamma\circ\hat{\gamma}^\dag}+\ell\x{\iota_{k'}}{\hat{\gamma}}\neq0$. Hence, in the expansion of $u^{(\ell+1)}$ there exists at least one generator with the multi-index $\gamma_{p_*+1,0}^{(\ell+1)}(\langle k'{}^{\times(\ell+1)}\rangle)$ and a non-vanishing prefactor. The uniqueness of this generator in the expansion of $u^{(\ell+1)}$ is established in Example~\ref{exa:demonstrating:algo:check:uniqueness} using a suitable generalization of Procedure~\ref{algo:check:uniqueness}.
            Thus, the generator of interest is unique in the expansion of $u^{(\ell+1)}$ and has a non-vanishing prefactor.

            Now, let us assume the skipping-condition is met, i.e., $\ell=r_\ell\hat{\beta}_{k'}/(\hat{\beta}_{k'}-\hat{\alpha}_{k'})$. In this case, one has $s^{(\ell)}=g_{\sigma}^{\gamma}$, and we need to compute, similar to before,
            \begin{align*}
                u^{(\ell+1)}=[u^{(\ell)},g_{\sigma}^{\gamma}]\upto{d^{(\ell+1)}}\sum_{S^{(\ell)}}\sum_{(p,s)\in\mathcal{P}^{(\ell)}}C_{p,s}^{(\ell)}(S^{(\ell)})[g_{\sigma^{(\ell)}}^{\gamma_{p,s}^{(\ell)}(S^{(\ell)})},g_{\sigma}^{\gamma}]+\sum_{T^{(\ell)}}\sum_{(q,t)\in\mathcal{Q}^{(\ell)}}\hat{C}_{q,t}^{(\ell)}(T^{(\ell)})[g_{\sigma^{(\ell)}}^{\hat{\gamma}_{q,t}^{(\ell)}(T^{(\ell)})},g_{\sigma}^{\gamma}],
            \end{align*}
            where, by virtue of Theorem~\ref{important:two:generator:general:commutator},
            \begin{align*}
                [g_{\sigma^{(\ell)}}^{\gamma_{p,s}^{(\ell)}(S^{(\ell)})},g_{\sigma}^{\gamma}]\upto{d^{(\ell+1)}}\hat{\epsilon'}\sum_{j=1}^{n}&\x{\iota_j}{\gamma_{p,s}^{(\ell)}(S^{(\ell)})\circ\gamma^\dag}g_{\sigma^{(\ell+1)}}^{\gamma_{p,s}^{(\ell)}(S^{(\ell)})+\gamma-\tau_j}\\
                &+\hat{\epsilon}''\sum_{j=1}^{n}\x{\iota_j}{\gamma_{p,s}^{(\ell)}(S^{(\ell)})\circ\gamma}g_{\sigma^{(\ell+1)}}^{\Theta(\gamma_{p,s}^{(\ell)}(S^{(\ell)})+\gamma^\dag)-\tau_j},\\
                [g_{\sigma^{(\ell)}}^{\hat{\gamma}_{q,t}^{(\ell)}(T^{(\ell)})},g_{\sigma}^{\gamma}]\upto{d^{(\ell+1)}}\hat{\epsilon'}\sum_{j=1}^{n}&\x{\iota_j}{\hat{\gamma}_{q,t}^{(\ell)}(T^{(\ell)})\circ\gamma^\dag}g_{\sigma^{(\ell+1)}}^{\hat{\gamma}_{q,t}^{(\ell)}(T^{(\ell)})+\gamma-\tau_j}\\
                &+\hat{\epsilon}''\sum_{j=1}^{n}\x{\iota_j}{\hat{\gamma}_{q,t}^{(\ell)}(T^{(\ell)})\circ\gamma}g_{\sigma^{(\ell+1)}}^{\Theta(\hat{\gamma}_{q,t}^{(\ell)}(T^{(\ell)})+\gamma^\dag)-\tau_j}.
            \end{align*}
            As in the non-skipping case, it is easy to confirm that the multi-indices appearing in the expansions above, and therefore also the expansion of $u^{(\ell+1)}$, are of the desired form. We must therefore only show that, in the expansion of $u^{(\ell+1)}$, there exists a generator with multi-index $\gamma_{p_*^{(\ell+1)},0}^{(\ell+1)}(\langle k'{}^{\times(\ell+1)}\rangle)$ and a non-vanishing prefactor. Note, that in the present case, one has $p_*^{(\ell+1)}=p_*^{(\ell)}$, since $r_{\ell+1}=r_{\ell}+1$ whenever $\ell$ satisfies the skipping-condition.
            As usual, we start from the induction hypothesis, which states that in the expansion of $u^{(\ell)}$ there exists exactly one generator with multi-index $\gamma_{p_*^{(\ell)},0}^{(\ell)}(\langle k'{}^{\times\ell}\rangle)$ and a non-vanishing prefactor. Consequently, $\gamma_{p_*^{(\ell+1)},0}^{(\ell+1)}(\langle k'{}^{\times(\ell+1)}\rangle)=\gamma_{p_*^{(\ell)},0}^{(\ell)}(\langle k'{}^{\times\ell}\rangle)+\gamma-\tau_{k'}$. As before, we know that in the expansion of $u^{(\ell+1)}$ there exists at least one generator with this multi-index, namely a generator that appears in the expansion of the commutator $[g_{\sigma^{(\ell)}}^{\gamma_{p_*^{(\ell)},0}^{(\ell)}(\langle k'{}^{\times\ell}\rangle)},g_{\sigma}^{\gamma}]$, which is itself part of the expansion of $u^{(\ell+1)}$. This generator has a prefactor of the form $\epsilon C_{p_*^{(\ell)},0}^{(\ell)}(\langle k'{}^{\times\ell}\rangle)\x{\iota_{k'}}{\gamma_{p_*^{(\ell)},0}^{(\ell)}(\langle k'{}^{\times\ell}\rangle)\circ \gamma^\dag}$, where $\epsilon\in\{\pm\}$ and $C_{p_*^{(\ell)},0}^{(\ell)}(\langle k'{}^{\times\ell}\rangle)\neq0$ by the induction hypothesis. The calculation
            \begin{align*}
                &\x{\iota_{k'}}{\gamma_{p_*^{(\ell)},0}^{(\ell)}(\langle k'{}^{\times\ell}\rangle)\circ \gamma^\dag}=\x{\iota_{k'}}{(r_\ell\gamma+(\ell+1-r_\ell)\hat{\gamma}-\ell\tau_{k'})\circ\gamma^\dag}
                =-(\ell+1-r_\ell)\x{\iota_{k'}}{\gamma\circ\hat{\gamma}^\dag}+\ell\x{\iota_{k'}}{\gamma}\\
                &=-(\ell+1-r_\ell)\hat{\beta}_{k'}+\ell
                =\ell(1-\hat{\beta}_{k'})+r_\ell\hat{\beta}_{k'}-\hat{\beta}_{k'}=r_\ell\hat{\beta}_{k'}\left(\frac{1-\hat{\beta}_{k'}}{\hat{\beta}_{k'}-\hat{\alpha}_{k'}}+1\right)-\hat{\beta}_{k'}
                =r_\ell\hat{\beta}_{k'}\frac{1-\hat{\alpha}_{k'}}{\hat{\beta}_{k'}-\hat{\alpha}_{k'}}-\hat{\beta}_{k'}<0
            \end{align*}
            shows that this coefficient is strictly negative and, in particular, non-zero. Hence, the prefactor of the corresponding generator does not vanish.
            Thus, in the expansion of $u^{(\ell+1)}$ there exists a generator with multi-index
            \begin{equation*}
            \gamma_{p_*^{(\ell+1)},0}^{(\ell+1)}(\langle k'{}^{\times(\ell+1)}\rangle)=r_{\ell+1}\gamma+(\ell+2-r_{\ell+1})\hat{\gamma}-(\ell+1)\tau_{k'}=(r_\ell+1)\gamma+[\ell+2-(r_\ell+1)]\hat{\gamma}-(\ell+1)\tau_{k'}
            \end{equation*}
            and a non-vanishing prefactor. Once again, we must check that this generator is unique in the expansion of $u^{(\ell+1)}$. This can be done in the same manner as in Example~\ref{exa:demonstrating:algo:check:uniqueness}, by applying an appropriate generalization of Procedure~\ref{algo:check:uniqueness}, and we therefore omit the details, which are left to the interested reader.

            Next, we need to show that this generic Commutator Chain produces elements with degrees $d^{(\ell)}$ such that $d^{(\ell)}$ is non-decreasing and unbounded with infinitely many strict increases. To see that, observe that in every step where we commute $u^{(\ell)}$ with $s^{(\ell)}=g_{\hat{\sigma}}^{\hat{\gamma}}$, we have that the degree of $u^{(\ell+1)}$ is strictly greater than that of $u^{(\ell)}$; in the steps where we commute with $s^{(\ell)}=g_{\sigma}^{\gamma}$, the degree remains unchanged.
            
            Assume now, for the sake of contradiction, that the skipping-condition is satisfied for two consecutive values of $\ell$. 
            Then one would have simultaneously $\ell=r_\ell\hat{\beta}_{k'}/(\hat{\beta}_{k'}-\hat{\alpha}_{k'})$ and $\ell+1=(r_\ell+1)\hat{\beta}_{k'}/(\hat{\beta}_{k'}-\hat{\alpha}_{k'})=\ell+\hat{\beta}_{k'}/(\hat{\beta}_{k'}-\hat{\alpha}_{k'})$. This would force $\hat{\beta}_{k'}/(\hat{\beta}_{k'}-\hat{\alpha}_{k'})=1$, and hence $\hat{\alpha}_{k'}=0$, which is forbidden in this subcase (since we assumed $\hat{\alpha}_{k'}\geq 1$). Therefore, the skipping-condition cannot hold for two consecutive steps, and in particular the generic Commutator Chain produces infinitely many steps where the degree strictly increases, while it never occurs that in one step it decreases. It follows that the sequence $(d^{(\ell)})_{\ell\in\Np{}}$ is non-decreasing with infinitely many increases and unbounded, and hence $\g$ contains elements of arbitrarily large degree. Consequently, $\g$ is infinite-dimensional.
            
        This concludes Case~\ref{case:quadratic-squeezing:1}.
            \item\label{case:quadratic-squeezing:2} One has $\hat{\beta}_k\geq 1$. Relabeling transforms this into the Case~\ref{case:quadratic-squeezing:1}, since choosing an ordering with $\varpi(k')=1$ implies that the resulting element is $\mathcal{R}_{\varpi}(g_{\hat{\sigma}}^{\hat{\gamma}})=\epsilon g_{\hat{\sigma}}^{(\hat{\gamma} (R_\varpi^{-1}\oplus R_\varpi^{-1}))^\dag}$  with $\epsilon\in\{\pm\}$. Therefore, $\hat{\beta}_k\mapsto \hat{\alpha}_{\varpi(k)}'$ with $\hat{\gamma}':=(\hat{\gamma} (R_\varpi^{-1}\oplus R_\varpi^{-1}))^\dag$.
            
            \item\label{case:quadratic-squeezing:3} One has $\hat{\alpha}_k=\hat{\beta}_{k'}=2$ and $\hat{\beta}_k=\hat{\alpha}_{k'}=0$. Here, equation~\eqref{eqn:today:discussion:d3} takes the form
            \begin{align*}
                [g_{\sigma}^{\gamma},g_{\hat{\sigma}}^{\hat{\gamma}}]\upto{d}2\left(\hat{\epsilon}'g_{-\hat{\sigma}\sigma}^{\gamma+\hat{\gamma}-\tau_{k'}}+\hat{\epsilon}''g_{-\hat{\sigma}\sigma}^{\Theta(\gamma+\hat{\gamma}^\dag)-\tau_{k}}\right),
            \end{align*}
            where $\hat{\epsilon}',\hat{\epsilon}''\in\{\pm\}$.
            We do now construct the generic Commutator Chain with seed element $u^{(0)}=g_{\sigma}^{\gamma}$ and auxiliary sequence $s^{(\ell)}=g_{\hat{\sigma}}^{\hat{\gamma}}$ for all $\ell\in\Np{}$, as introduced in Lemma~\ref{lem:gen:commutator:chain:help}. We will now show that, in the expansion of $u^{(2\ell+1)}$, there always exists  exactly one generator with non-vanishing prefactor and multi-index $\hat{\gamma}_{\ell+1}^{(2\ell+1)}(\langle k^{\times(2\ell+1)}\rangle)=\gamma^\dag+\hat{\gamma}+\ell(\hat{\gamma}+\hat{\gamma}^\dag)-(2\ell+1)\tau_k$, and that the same holds in $u^{(2\ell)}$ for the multi-index $\gamma_\ell^{(2\ell)}(\langle k^{\times 2\ell}\rangle)=\gamma+\ell(\hat{\gamma}+\hat{\gamma}^\dag)-2\ell\tau_k$.
            
            The base cases for $u^{(0)}$ and $u^{(1)}$ are clear, and we can proceed with the induction step. First, we need to verify that, in the expansion of $u^{(2(\ell+1))}$, there exists a generator with the desired multi-index and non-vanishing prefactor. According to Lemma~\ref{lem:gen:commutator:chain:help} and the induction hypothesis, in the expansion of $u^{(2\ell+1)}$, there exists the unique generator $g_{(-\hat{\sigma})^{2\ell+1}\sigma}^{\hat{\gamma}_{\ell+1}^{(2\ell+1)}(\langle k^{\times (2\ell+1)}\rangle)}$ with the non-vanishing prefactor $\hat{C}_{\ell+1}^{(2\ell+1)}(\langle k^{\times (2\ell+1)}\rangle)$. Moreover, by virtue of Theorem~\ref{important:two:generator:general:commutator}, in the expansion of $u^{(2(\ell+1))}$, there exists the generator $g_{(-\hat{\sigma})^{2(\ell+1)}\sigma}^{\Theta(\hat{\gamma}_{\ell+1}^{(2\ell+1)}(\langle k^{\times(2\ell+1)}\rangle)+\hat{\gamma}^\dag)-\tau_k}$, since
            \begin{align*}
                [g_{-\hat{\sigma}\sigma}^{\hat{\gamma}_{\ell+1}^{(2\ell+1)}(\langle k^{\times(2\ell+1)}\rangle)},g_{\hat{\sigma}}^{\hat{\gamma}}]&\upto{d^{(2(\ell+1))}}\hat{\epsilon}\sum_{j=1}^{n}\x{\iota_j}{\hat{\gamma}_{\ell+1}^{(2\ell+1)}(\langle k^{\times(2\ell+1)}\rangle)\circ\hat{\gamma}^\dag}g_{\sigma}^{\hat{\gamma}_{\ell+1}^{(2\ell+1)}(\langle k^{\times(2\ell+1)}\rangle)+\hat{\gamma}-\tau_j}\\
                &\qquad+\hat{\epsilon}'\sum_{j=1}^{n}\x{\iota_j}{\hat{\gamma}_{\ell+1}^{(2\ell+1)}(\langle k^{\times(2\ell+1)}\rangle)\circ\hat{\gamma}}g_{\sigma}^{\Theta(\hat{\gamma}_{\ell+1}^{(2\ell+1)}(\langle k^{\times(2\ell+1)}\rangle)+\hat{\gamma}^\dag)-\tau_j}
            \end{align*}       
            is part of the expansion of $u^{(2(\ell+1))}$. Here, we need to compute $\Theta(\hat{\gamma}_{\ell+1}^{(2\ell+1)}(\langle k^{\times(2\ell+1)}\rangle)+\hat{\gamma}^\dag)-\tau_k=\Theta(\gamma^\dag+(\ell+1)(\hat{\gamma}+\hat{\gamma}^\dag)-(2\ell+1)\tau_k)-\tau_k=\gamma+(\ell+1)(\hat{\gamma}+\hat{\gamma}^\dag)-2(\ell+1)\tau_k=\gamma_{\ell+1}^{(2(\ell+1))}(\langle k^{\times2(\ell+1)}\rangle)$, which shows that $u^{(2(\ell+1))}$ contains at least one generator with the desired multi-index $\gamma_{\ell+1}^{(2(\ell+1))}(\langle k^{\times2(\ell+1)}\rangle)$. Furthermore, this generator has a prefactor of the form $\epsilon \hat{C}_{\ell+1}^{(2\ell+1)}(\langle k^{\times (2\ell+1)}\rangle) \x{\iota_k}{\hat{\gamma}_{\ell+1}^{(2\ell+1)}(\langle k^{\times(2\ell+1)}\rangle)\circ\hat{\gamma}} $ with $\epsilon\in\{\pm\}$. Thus, to show that this prefactor does not vanish, one computes $\x{\iota_k}{(\gamma^\dag+\hat{\gamma}+\ell(\hat{\gamma}+\hat{\gamma}^\dag)-(2\ell+1)\tau_k)\circ\hat{\gamma}}=\x{\iota_k}{\gamma^\dag\circ\hat{\gamma}}+(\ell+1)\x{\iota_k}{\hat{\gamma}\circ\hat{\gamma}}-(2\ell+1)\x{\iota_k}{\hat{\gamma}}=4(\ell+1)-2(2\ell+1)=2\neq 0$.
            This observation is consistent with the facts that $\x{\iota_k}{\gamma^\dag\circ\hat{\gamma}}=0$, $\x{\iota_k}{\hat{\gamma}}=\hat{\alpha}_k=2$, and $\x{\iota_k}{\hat{\gamma}\circ\hat{\gamma}}=\hat{\alpha}_k^2=4$. Thus, the expansion of $u^{(2(\ell+1))}$ contains at least one generator with the required multi-index $\gamma_{\ell+1}^{(2(\ell+1))}(\langle k^{\times2(\ell+1)}\rangle)$ and a non-vanishing prefactor. Applying Procedure~\ref{algo:check:uniqueness} furthermore shows that there exists no other generator in the expansion of $u^{(2(\ell+1))}$ with the same multi-index.
            
            Before proceeding, we briefly comment on the application of Procedure~\ref{algo:check:uniqueness}. In the last step, one considers, for example, equation,~\eqref{eqn:alg:unique:mindex:b} with $p_*=\ell$ and $S^{(2\ell+1)}\cup\langle j\rangle=\langle k^{\times2(\ell+1)}\rangle$ for arbitrary $j$ and $S^{(2\ell+1)}$ (later on we show that this is only possible if $j=k$ and  $S^{(2\ell+1)}=\langle k^{\times(2\ell+1)}\rangle$).  This yields $p=\ell+1$ and would imply the existence of a generator in the expansion of $u^{(2\ell+1)}$ with multi-index $\gamma_{\ell+1}^{(2\ell+1)}(\langle k^{\times(2\ell+1)}\rangle)=\gamma+(\ell+1)\hat{\gamma}+\ell\hat{\gamma}^\dag-(2\ell+1)\tau_k$ or, in terms of Procedure~\ref{algo:check:uniqueness}, the existence of such a multi-index in $M^{(2\ell+1)}$. This, however, can never occur, since it would imply $(\beta_{\ell+1}^{(2\ell+1)}(\langle k^{\times(2\ell+1)}\rangle))_k=\beta_k+(\ell+1)\hat{\beta}_k+\ell\hat{\alpha}_k-(2\ell+1)=-1$, which is impossible.

            Next, we apply Theorem~\ref{important:two:generator:general:commutator} once more and obtain
            \begin{align*}
                [g_{\sigma}^{\gamma_{\ell+1}^{2(\ell+1)}(\langle k^{\times2(\ell+1)}\rangle)},g_{\hat{\sigma}}^{\hat{\gamma}}]&\upto{d^{(2(\ell+1)+1)}}\hat{\epsilon}\sum_{j=1}^{n}\x{\iota_j}{\gamma_{\ell+1}^{2(\ell+1)}(\langle k^{\times2(\ell+1)}\rangle)\circ\hat{\gamma}^\dag}g_{-\hat{\sigma}\sigma}^{\gamma_{\ell+1}^{2(\ell+1)}(\langle k^{\times2(\ell+1)}\rangle)+\hat{\gamma}-\tau_j}\\
                &\qquad+\hat{\epsilon}'\sum_{j=1}^{n}\x{\iota_j}{\gamma_{\ell+1}^{2(\ell+1)}(\langle k^{\times2(\ell+1)}\rangle)\circ\hat{\gamma}}g_{-\hat{\sigma}\sigma}^{\Theta(\gamma_{\ell+1}^{2(\ell+1)}(\langle k^{\times2(\ell+1)}\rangle)+\hat{\gamma}^\dag)-\tau_j}.
            \end{align*}
            Here, one now needs to compute $\Theta(\gamma_{\ell+1}^{(2(\ell+1))}(\langle k^{\times2(\ell+1)}\rangle)+\hat{\gamma}^\dag)-\tau_k=\Theta(\gamma+(\ell+1)(\hat{\gamma}+\hat{\gamma}^\dag)-2(\ell+1)\tau_k+\hat{\gamma}^\dag)-\tau_k=\gamma^\dag+\hat{\gamma}+(\ell+1)(\hat{\gamma}+\hat{\gamma}^\dag)-(2(\ell+1)+1)\tau_k=\hat{\gamma}_{\ell+2}^{(2(\ell+1)+1)}(\langle k^{\times(2(\ell+1)+1)}\rangle)$, which shows that in the expansion of $u^{(2(\ell+1)+1)}$ there exists at least one generator with the desired multi-index $\hat{\gamma}_{\ell+2}^{(2(\ell+1)+1)}(\langle k^{\times(2(\ell+1)+1)}\rangle)$. To confirm that the corresponding prefactor does not vanish, one computes, as before, $\x{\iota_k}{(\gamma+(\ell+1)(\hat{\gamma}+\hat{\gamma}^\dag)-2(\ell+1)\tau_k)\circ\hat{\gamma}}=\x{\iota_k}{\gamma\circ\hat{\gamma}}+(\ell+1)\x{\iota_k}{\hat{\gamma}\circ\hat{\gamma}}-2(\ell+1)\x{\iota_k}{\hat{\gamma}}=2>0$. This is correct, since $\x{\iota_k}{\gamma\circ\hat{\gamma}}=\hat{\alpha}_k=2$, $\x{\iota_k}{\hat{\gamma}}=\hat{\alpha}_k=2$, and $\x{\iota_k}{\hat{\gamma}\circ\hat{\gamma}}=\hat{\alpha}_k^2=4$. Thus, the expansion of $u^{(2(\ell+1)+1)}$ contains at least one generator with the desired multi-index and a non-vanishing prefactor. To show that this generator is unique in the expansion of $u^{(2(\ell+1)+1)}$ one again employs Procedure~\ref{algo:check:uniqueness}, which concludes the proof by induction.

            This allows us to conclude that $\deg(u^{(\ell)})=d^{(\ell)}=|\gamma|+\ell(|\hat{\gamma}|-2)>d^{(\ell-1)}$ for all $\ell\in\N_{\geq1}$, which implies that the Lie algebra $\g$ is infinite-dimensional. This concludes Case~\ref{case:quadratic-squeezing:3}.

            \item\label{case:quadratic-squeezing:4} $\hat{\alpha}_k= \hat{\beta}_{k'}\geq 3$ and $\hat{\beta}_k=\hat{\alpha}_{k'}=0$:
            Here we aim to construct yet another generic Commutator Chain. Before doing so, we need to perform some preparatory computations. First, we note that, by virtue of Lemma~\ref{obvious:lemma:first}, for a free Hamiltonian $X\in\hat{A}_n^0$ one always has $g_{\pm}^{\gamma}\in\langle\{X,g_{\sigma}^{\gamma},g_{\hat{\sigma}}^{\hat{\gamma}}\}\rangle_\mathrm{Lie}$ if $g_{\sigma}^{\gamma}\notin C_{\hat{A}_n}(X)$. We start by computing the elements
            \begin{align*}
                h^{(1)}_{\sigma}=[g_{\sigma}^{\gamma},g_{\hat{\sigma}}^{\hat{\gamma}}]&\upto{f^{(0)}}\hat{\epsilon}_{\sigma}\sum_{j=1}^{n}\x{\iota_j}{\gamma\circ\hat{\gamma}^\dag}g_{-\hat{\sigma}\sigma}^{\gamma+\hat{\gamma}-\tau_j}+\hat{\epsilon}'_{\sigma}\sum_{j=1}^{n}\x{\iota_j}{\gamma\circ\hat{\gamma}}g_{-\hat{\sigma}\sigma}^{\Theta(\gamma+\hat{\gamma}^\dag)-\tau_j}\\
                &=\hat{\epsilon}_{\sigma}\hat{\alpha}_kg_{-\hat{\sigma}\sigma}^{\gamma+\hat{\gamma}-\tau_{k'}}+\hat{\epsilon}'_{\sigma}\hat{\alpha}_kg_{-\hat{\sigma}\sigma}^{\gamma^\dag+\hat{\gamma}-\tau_k},
            \end{align*}
            where we used Theorem~\ref{important:two:generator:general:commutator}  and defined $f^{(0)}:=|\hat{\gamma}|+|\gamma|-2$.

            One notices that the expansion of $h^{(1)}_{\sigma}$ contains only generators with multi-indices of the form $\gamma+0(\gamma+\gamma^\dag)+\hat{\gamma}+(1-1)\hat{\gamma}^\dag-\tau_{k'}$ and $\gamma^\dag+0(\gamma+\gamma^\dag)+\hat{\gamma}+(1-1)\hat{\gamma}^\dag-\tau_k$. These are clearly unique, i.e., pairwise distinct.
    
            Next, we compute
            \begin{align*}
                [h^{(1)}_+,h_-^{(1)}]&\upto{f^{(1)}}\hat{\epsilon}_+\hat{\epsilon}_-\hat{\alpha}_k^2[g_{-\hat{\sigma}}^{\gamma+\hat{\gamma}-\tau_{k'}},g_{\hat{\sigma}}^{\gamma+\hat{\gamma}-\tau_{k'}}]+\hat{\epsilon}_+\hat{\epsilon}_-'\hat{\alpha}_k^2[g_{-\hat{\sigma}}^{\gamma+\hat{\gamma}-\tau_{k'}},g_{\hat{\sigma}}^{\gamma^\dag+\hat{\gamma}-\tau_k}]\\
                &\qquad+\hat{\epsilon}_+'\hat{\epsilon}_-\hat{\alpha}_k^2[g_{-\hat{\sigma}}^{\gamma^\dag+\hat{\gamma}-\tau_k},g_{\hat{\sigma}}^{\gamma+\hat{\gamma}-\tau_{k'}}]+\hat{\epsilon}_+'\hat{\epsilon}_-'\hat{\alpha}_k^2[g_{-\hat{\sigma}}^{\gamma^\dag+\hat{\gamma}-\tau_k},g_{\hat{\sigma}}^{\gamma^\dag+\hat{\gamma}-\tau_k}],
            \end{align*}
            and therefore, for $\gamma',\gamma''\in\{\gamma+\hat{\gamma}-\tau_{k'},\gamma^\dag+\hat{\gamma}-\tau_{k}\}$,
            \begin{align*}
                [g_{-\hat{\sigma}}^{\gamma'},g_{\hat{\sigma}}^{\gamma''}]\upto{f^{(1)}}\hat{\epsilon}\sum_{j=1}^{n}\x{\iota_j}{\gamma'\circ\gamma''{}^\dag}g_+^{\gamma'+\gamma''-\tau_j}+\hat{\epsilon}'\sum_{j=1}^{n}\x{\iota_j}{\gamma'\circ\gamma''}g_+^{\Theta(\gamma'+\gamma''{}^\dag)-\tau_j},
            \end{align*}
            where we defined $f^{(1)}:=2|\hat{\gamma}|+2|\gamma|-6$. Here, we used again Theorem~\ref{important:two:generator:general:commutator} and Lemma~\ref{Lemma:Commutator:Equivalence:Help:2}. Proposition~\ref{complementary:elements:first} now demands that $\x{\vec{X}}{\gamma'''}=0$ holds for all $\gamma'''\in\{\gamma'+\gamma
            ''-\tau_j,\Theta(\gamma'+\gamma''{}^\dag)-\tau_j\,:\,j\in\{1,\ldots,n\},\,\gamma',\gamma''\in\{\gamma+\hat{\gamma}-\tau_{k'},\gamma^\dag+\hat{\gamma}-\tau_{k}\}\}$ except if the corresponding prefactor in the expansions above vanishes. One computes exhaustively:
            \begin{align*}
                \x{\vec{X}}{2\gamma+2\hat{\gamma}-\tau(S)}&=2\x{\vec{X}}{\gamma}\neq0,\;&\;\x{\vec{X}}{2\gamma+\hat{\gamma}+\hat{\gamma}^\dag-\tau(S)}&=2\x{\vec{X}}{\gamma}\neq0,\\
                \x{\vec{X}}{2\gamma+2\hat{\gamma}^\dag-\tau(S)}&=2\x{\vec{X}}{\gamma}\neq0,\;&\;\x{\vec{X}}{2\gamma^\dag+2\hat{\gamma}-\tau(S)}&=-2\x{\vec{X}}{\gamma}\neq0,\\
                \x{\vec{X}}{\gamma+\gamma^\dag+2\hat{\gamma}-\tau(S)}&=0,\;&\;\x{\vec{X}}{\gamma+\gamma^\dag+\hat{\gamma}+\hat{\gamma}^\dag-\tau(S)}&=0,
            \end{align*}
            where $S=\langle j_1,j_2,j_3\rangle$. Thus, one has
            \begin{align*}
                [h^{(1)}_+,h_-^{(1)}]&\upto{f^{(1)}}\hat{\epsilon}_+\hat{\epsilon}_-\tilde{\epsilon}_1\hat{\alpha}_k^2\sum_{j=1}^{n}\x{\iota_j}{(\gamma+\hat{\gamma}-\tau_{k'})\circ(\gamma+\hat{\gamma}-\tau_{k'})}g_+^{\gamma+\gamma^\dag+\hat{\gamma}+\hat{\gamma}^\dag-\tau(\langle k'{}^{\times2},j\rangle)}\\
                &\qquad+\hat{\epsilon}_+\hat{\epsilon}_-'\tilde{\epsilon}_2\hat{\alpha}_k^2\sum_{j=1}^{n}\x{\iota_j}{(\gamma+\hat{\gamma}-\tau_{k'})\circ(\gamma^\dag+\hat{\gamma}-\tau_k)^\dag}g_+^{\gamma+\gamma^\dag+2\hat{\gamma}-\tau(\langle k,k',j\rangle)}\\
                &\qquad+\hat{\epsilon}_+'\hat{\epsilon}_-\tilde{\epsilon}_3\hat{\alpha}_k^2\sum_{j=1}^{n}\x{\iota_j}{(\gamma^\dag+\hat{\gamma}-\tau_k)\circ(\gamma+\hat{\gamma}-\tau_{k'})^\dag}g_+^{\gamma+\gamma^\dag+2\hat{\gamma}-\tau(\langle k,k',j\rangle)}\\
                &\qquad+\hat{\epsilon}_+'\hat{\epsilon}_-'\tilde{\epsilon}_4\hat{\alpha}_k^2\sum_{j=1}^{n}\x{\iota_j}{(\gamma^\dag+\hat{\gamma}-\tau_k)\circ(\gamma^\dag+\hat{\gamma}-\tau_k)}g_+^{\gamma+\gamma^\dag+\hat{\gamma}+\hat{\gamma}^\dag-\tau(\langle k^{\times 2},j\rangle)}.
            \end{align*}
            Now observe that the only generators in the expansion of $[h^{(1)}_+,h_-^{(1)}]$ at its highest degree that can potentially have a non-vanishing prefactor have multi-indices of the form $\gamma+\gamma^\dag+2\hat{\gamma}+(2-2)\hat{\gamma}^\dag-\tau(U^{(1)})$ or $\gamma+\gamma^\dag+\hat{\gamma}+(2-1)\hat{\gamma}^\dag-\tau(U^{(1)})$.
            
            Here, we furthermore need to compute:
            \begin{align*}
                \x{\iota_j}{(\gamma+\hat{\gamma}-\tau_{k'})\circ(\gamma+\hat{\gamma}-\tau_{k'})}&=(\hat{\alpha}_k+1)^2\delta_{jk}-(\hat{\alpha}_k-1)^2\delta_{jk'}+\x{\iota_j}{\hat{\gamma}\circ\hat{\gamma}}(1-\delta_{jk}-\delta_{jk'}),\\
                \x{\iota_j}{(\gamma^\dag+\hat{\gamma}-\tau_k)\circ(\gamma^\dag+\hat{\gamma}-\tau_k)}&=(\hat{\alpha}_k-1)^2\delta_{jk}-(\hat{\alpha}_k+1)^2\delta_{jk'}+\x{\iota_j}{\hat{\gamma}\circ\hat{\gamma}}(1-\delta_{jk}-\delta_{jk'}),\\
                \x{\iota_j}{(\gamma+\hat{\gamma}-\tau_{k'})\circ(\gamma^\dag+\hat{\gamma}-\tau_k)^\dag}&=\x{\iota_j}{(\gamma^\dag+\hat{\gamma}-\tau_k)\circ(\gamma+\hat{\gamma}-\tau_{k'})^\dag}=0.
            \end{align*}
            This allows us to conclude that
            \begin{align*}
                [h_+^{(1)},h_-^{(1)}]&\upto{f^{(1)}}\hat{\epsilon}_+\hat{\epsilon}_-\tilde{\epsilon}_1\hat{\alpha}_k^2\sum_{j=1}^{n}\x{\iota_j}{(\gamma+\hat{\gamma}-\tau_{k'})\circ(\gamma+\hat{\gamma}-\tau_{k'})}g_+^{\gamma+\gamma^\dag+\hat{\gamma}+\hat{\gamma}^\dag-\tau(\langle k'{}^{\times2},j\rangle)}\\
                &\qquad+\hat{\epsilon}_+'\hat{\epsilon}_-'\tilde{\epsilon}_4\hat{\alpha}_k^2\sum_{j=1}^{n}\x{\iota_j}{(\gamma^\dag+\hat{\gamma}-\tau_k)\circ(\gamma^\dag+\hat{\gamma}-\tau_k)}g_+^{\gamma+\gamma^\dag+\hat{\gamma}+\hat{\gamma}^\dag-\tau(\langle k^{\times 2},j\rangle)}.
            \end{align*}
            The generators in the expansion above with multi-indices $\gamma+\gamma^\dag+\hat{\gamma}+\hat{\gamma}^\dag-3\tau_k$ and $\gamma+\gamma^\dag+\hat{\gamma}+\hat{\gamma}^\dag-3\tau_{k'}$, respectively, are clearly unique and have non-vanishing prefactors, since $\hat{\alpha}_k\geq 3$. For convenience, we define $\tilde{\gamma}:=\gamma+\gamma^\dag+\hat{\gamma}+\hat{\gamma}^\dag-2\tau_k$, $\tilde{\gamma}':=\gamma+\gamma^\dag+\hat{\gamma}+\hat{\gamma}^\dag-2\tau_{k'}$, and $s:=[h_+^{(1)},h_-^{(1)}]$.

            We now construct a generic Commutator Chain with seed element $g_{\hat{\sigma}}^{\hat{\gamma}}=u^{(0)}$ and auxiliary sequence $s^{(\ell)}\equiv s$ for all $\ell\in\Np{}$. We will show that the chain elements $u^{(\ell)}$ are of the form
            \begin{align}\label{eqn:chain:elements:missing:case:squeezeing}
                u^{(\ell)}\upto{d^{(\ell)}}\sum_{p\in \mathcal{P}^{(\ell)}}\sum_{S^{(\ell)}}C_{p}^{(\ell)}(S^{(\ell)})g_{(-1)^\ell\hat{\sigma}}^{\hat{\gamma}+p\tilde{\gamma}+(\ell-p)\tilde{\gamma}'-\tau(S^{(\ell)})},
            \end{align}
            where $d^{(\ell)}=|\hat{\gamma}|+2\ell(|\hat{\gamma}|-2)$, the $\mathcal{P}^{(\ell)}$ are appropriate index sets, and $S^{(\ell)}$ are appropriate multisets. Furthermore, one has  $C_\ell^{(\ell)}(\langle k^{\times{2\ell}}\rangle)\neq0$ for all $\ell\in\Np{}$. For convenience, we define the abbreviation $\gamma_p^{(\ell)}(S^{(\ell)}):=\hat{\gamma}+p\tilde{\gamma}+(\ell-p)\tilde{\gamma}'-\tau(S^{(\ell)})$.

            \begin{figure}[t]
                \centering
                \includegraphics[width=0.65\linewidth]{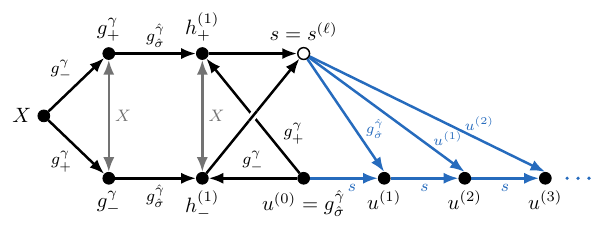}%
                \caption{Graphical summary of the commutator structure used in Case~\ref{case:quadratic-squeezing:4} of the proof of Lemma~\ref{lemma:infinite:algbera:A2:A:perp}. The auxiliary steps are indicated in black, while the resulting generic Commutator Chain relevant for the argument is highlighted in blue.}
                \label{fig:g2:g:perp:lemma:iii:iv:chain}
            \end{figure}

            We begin with the base case $\ell=1$ and compute
            \begin{align*}
                &u^{(1)}=[g_{\hat{\sigma}}^{\hat{\gamma}},s]\upto{d^{(1)}}\sum_{j=1}^{n}c_j'[g_{\hat{\sigma}}^{\hat{\gamma}},g_+^{\tilde{\gamma}'-\tau_j}]+\sum_{j=1}^{n}c_j[g_{\hat{\sigma}}^{\hat{\gamma}},g_+^{\tilde{\gamma}-\tau_j}]\\
                &\upto{d^{(1)}}2\sum_{j_1,j_2=1}^{n}c_{j_1}'\hat{\epsilon}_{j_2}'\x{\iota_{j_2}}{\hat{\gamma}\circ(\tilde{\gamma}'-\tau_{j_1})}g_{-\hat{\sigma}}^{\hat{\gamma}+\tilde{\gamma}'-\tau_{j_1}-\tau_{j_2}}+2\sum_{j_1,j_2=1}^{n}c_{j_1}\hat{\epsilon}_{j_2}\x{\iota_{j_2}}{\hat{\gamma}\circ(\tilde{\gamma}-\tau_{j_1})}g_{-\hat{\sigma}}^{\hat{\gamma}+\tilde{\gamma}-\tau_{j_1}-\tau_{j_2}},
            \end{align*}
            where we used Lemma~\ref{Lemma:Commutator:Equivalence:Help:3} and Theorem~\ref{important:two:generator:general:commutator}, and $d^{(1)}=|\hat{\gamma}|+2|\gamma|+2|\hat{\gamma}|-8=|\hat{\gamma}|+2(|\hat{\gamma}|-2)$, as desired. Next, we need to compute
            \begin{align*}
                \x{\iota_k}{\hat{\gamma}\circ(\tilde{\gamma}-\tau_k)}&=\x{\iota_k}{\hat{\gamma}\circ(\gamma+\gamma^\dag+\hat{\gamma}+\hat{\gamma}^\dag-3\tau_k)}=\hat{\alpha}_k(\hat{\alpha}_k-2)>0,
            \end{align*}
            since $\hat{\alpha}_k\geq 3$. Thus, in the expansion of $u^{(1)}$ there exists a generator with multi-index $\gamma_1^{(1)}(\langle k^{\times2}\rangle)=\hat{\gamma}+\tilde{\gamma}-2\tau_k$ and a non-vanishing prefactor $C_1^{(1)}(\langle k^{\times 2}\rangle)=2c_k\hat{\epsilon}_k\x{\iota_k}{\hat{\gamma}\circ(\tilde{\gamma}-\tau_k)}$. Notice that $\gamma^{(1)}_1(\langle k^{\times2}\rangle)\in\Np{2n}\setminus\N_{=}^{2n}$, since $\hat{\alpha}_k\geq 3$, and consequently $(\alpha_1^{(1)}(\langle k^{\times2}\rangle))_k=2\hat{\alpha}_k-3>\hat{\alpha}_k-3\geq 0$, and $(\beta_1^{(1)}(\langle k^{\times2}\rangle))_k=\hat{\alpha}_k-3\geq0$. This leaves checking whether this generator is unique. Following Procedure~\ref{algo:check:uniqueness}, we therefore need to consider the two equations:
            \begin{align*}
                \hat{\gamma}+\tilde{\gamma}-2\tau_k&=\gamma+\gamma^\dag+2\hat{\gamma}+\hat{\gamma}^\dag-4\tau_k=\hat{\gamma}+\tilde{\gamma}-\tau_{j_1}-\tau_{j_2}=\gamma+\gamma^\dag+2\hat{\gamma}+\hat{\gamma}^\dag-\tau(\langle k^{\times2},j_1,j_2\rangle),\\
                \hat{\gamma}+\tilde{\gamma}-2\tau_k&=\gamma+\gamma^\dag+2\hat{\gamma}+\hat{\gamma}^\dag-4\tau_k=\hat{\gamma}+\tilde{\gamma}'-\tau_{j_1}-\tau_{j_2}=\gamma+\gamma^\dag+2\hat{\gamma}+\hat{\gamma}^\dag-\tau(\langle k'{}^{\times2},j_1,j_2\rangle).
            \end{align*}
            The first equation reduces to $4\tau_k=\tau(\langle k^{\times2},j_1,j_2\rangle)$, and consequently $j_1=j_2=k$, which is only possible when considering the same initial generator. The second equation implies $4\tau_k=\tau(\langle k'{}^{\times2},j_1,j_2\rangle)$, which can never be satisfied, since $k\neq k'$. 
            This establishes the base case $\ell=1$ of the Commutator Chain construction, which will serve as the inductive seed in the subsequent argument.

            We can now move on to the induction step and assume that $u^{(\ell)}$ is of the form~\eqref{eqn:chain:elements:missing:case:squeezeing}. We start by calculating
            \begin{align*}
                u^{(\ell+1)}=[u^{(\ell)},s]&\upto{d^{(\ell+1)}}\sum_{\substack{1\le j\le n\\p\in\mathcal{P}^{(\ell)}}}\sum_{S^{(\ell)}}c_{j}'C_{p}^{(\ell)}(S^{(\ell)})[g_{(-1)^\ell\hat{\sigma}}^{\gamma_{p}^{(\ell)}(S^{(\ell)})},g_+^{\tilde{\gamma}'-\tau_{j}}]+\sum_{\substack{1\le j\le n\\p\in\mathcal{P}^{(\ell)}}}\sum_{S^{(\ell)}}c_{j}C_{p}^{(\ell)}(S^{(\ell)})[g_{(-1)^\ell\hat{\sigma}}^{\gamma_{p}^{(\ell)}(S^{(\ell)})},g_+^{\tilde{\gamma}-\tau_{j}}],
            \end{align*}
            where we used, as usual, Lemma~\ref{Lemma:Commutator:Equivalence:Help:3} and Theorem~\ref{important:two:generator:general:commutator}. Here, one furthermore has:
            \begin{align*}
                [g_{(-1)^\ell\hat{\sigma}}^{\gamma_{p}^{(\ell)}(S^{(\ell)})},g_+^{\tilde{\gamma}'-\tau_{j}}]&\upto{d^{(\ell+1)}}2\hat{\epsilon}_1\sum_{j_2=1}^{n}\x{\iota_{j_2}}{\gamma_{p}^{(\ell)}(S^{(\ell)})\circ(\tilde{\gamma}'-\tau_{j})}g_{(-1)^{\ell+1}\hat{\sigma}}^{\tilde{\gamma}'+\gamma_p^{(\ell)}(S^{(\ell)})-\tau(\langle j,j_2\rangle)},\\
                [g_{(-1)^\ell\hat{\sigma}}^{\gamma_{p}^{(\ell)}(S^{(\ell)})},g_+^{\tilde{\gamma}-\tau_{j}}]&\upto{d^{(\ell+1)}}2\hat{\epsilon}_2\sum_{j_2=1}^{n}\x{\iota_{j_2}}{\gamma_{p}^{(\ell)}(S^{(\ell)})\circ(\tilde{\gamma}-\tau_{j})}g_{(-1)^{\ell+1}\hat{\sigma}}^{\tilde{\gamma}+\gamma_p^{(\ell)}(S^{(\ell)})-\tau(\langle j,j_2\rangle)}.
            \end{align*}
            It is clear that the resulting multi-indices are of the desired form. By the induction hypothesis, the expansion of $u^{(\ell)}$ contains a generator with multi-index $\gamma_\ell^{(\ell)}(\langle k^{\times2\ell}\rangle)$ and a non-vanishing prefactor $C_\ell^{(\ell)}(\langle k^{\times 2\ell}\rangle)$. By the expansion of $u^{(\ell+1)}$ written above, this element clearly gives rise to a generator with multi-index $\gamma_{\ell+1}^{(\ell+1)}(\langle k^{\times2(\ell+1)}\rangle)=\gamma_\ell^{(\ell)}(\langle k^{\times2\ell}\rangle)+\tilde{\gamma}-2\tau_k$. To verify that this generator has no vanishing prefactor, we need to compute
            \begin{align*}
                \x{\iota_k}{\gamma_\ell^{(\ell)}(\langle k^{\times2\ell}\rangle)\circ(\tilde{\gamma}-\tau_k)}=(\hat{\alpha}_k-2)\x{\iota_k}{\gamma_\ell^{(\ell)}(\langle k^{\times2\ell}\rangle)}=(\hat{\alpha}_k-2)\x{\iota_k}{\hat{\gamma}}=\hat{\alpha}_k(\hat{\alpha}_k-2)>0.
            \end{align*}
            Thus, in the expansion of $u^{(\ell+1)}$ there exists at least one generator with the multi-index
            $$
                \gamma_{\ell+1}^{(\ell+1)}(\langle k^{\times2(\ell+1)}\rangle)=\hat{\gamma}+(\ell+1)\tilde{\gamma}-2(\ell+1)\tau_k,
            $$
            which, by virtue of the same argument as before, lies in $\Np{2n}\setminus\N_{=}^{2n}$. Now, we have to check whether this generator has a unique multi-index. According to Procedure~\ref{algo:check:uniqueness}, we therefore need to consider:
            \begin{align*}
                \tilde{\gamma}+\gamma_\ell^{(\ell)}(\langle k^{\times2\ell}\rangle)-2\tau_k&=\hat{\gamma}+(\ell+1)(\gamma+\gamma^\dag+\hat{\gamma}+\hat{\gamma}^\dag)-4(\ell+1)\tau_k=\tilde{\gamma}+\gamma_p^{(\ell)}(S^{(\ell)})-\tau(\langle j,j_2\rangle)\\
                &=\hat{\gamma}+(p+1)\tilde{\gamma}+(\ell-p)\tilde{\gamma}'-\tau(S^{(\ell)}\cup\langle j,j_2\rangle)\\
                &=\hat{\gamma}+(\ell+1)(\gamma+\gamma^\dag+\hat{\gamma}+\hat{\gamma}^\dag)-\tau(S^{(\ell)}\cup\langle k^{\times2(p+1)},k'{}^{\times2(\ell-p)},j,j_2\rangle),\\
                \tilde{\gamma}+\gamma_\ell^{(\ell)}(\langle k^{\times2\ell}\rangle)-2\tau_k&=\hat{\gamma}+(\ell+1)(\gamma+\gamma^\dag+\hat{\gamma}+\hat{\gamma}^\dag)-4(\ell+1)\tau_k=\tilde{\gamma}'+\gamma_p^{(\ell)}(S^{(\ell)})-\tau(\langle j,j_2\rangle)\\
                &=\hat{\gamma}+p\tilde{\gamma}+(\ell+1-p)\tilde{\gamma}'-\tau(S^{(\ell)}\cup\langle j,j_2\rangle)\\
                &=\hat{\gamma}+(\ell+1)(\gamma+\gamma^\dag+\hat{\gamma}+\hat{\gamma}^\dag)-\tau(S^{(\ell)}\cup\langle k^{\times2p},k'{}^{\times2(\ell+1-p)},j,j_2\rangle).
            \end{align*}
            In this situation, we can employ the same arguments as in the base case and conclude that the generator in the expansion of $u^{(\ell+1)}$ with multi-index $\gamma_{\ell+1}^{(\ell+1)}(\langle k^{\times2(\ell+1)}\rangle)$ is unique. We can furthermore conclude, by the induction hypothesis, that $C_{\ell+1}^{(\ell+1)}(\langle k^{\times2(\ell+1)}\rangle)=2\hat{\epsilon}_2c_k C_\ell^{(\ell)}(\langle k^{\times 2\ell}\rangle)\x{\iota_k}{\gamma_\ell^{(\ell)}(\langle k^{\times2\ell}\rangle)\circ(\tilde{\gamma}-\tau_k)}\neq0$.

            We have therefore shown that, in the Lie algebra $\g$, there exists a chain of elements with strictly increasing degree, since $\deg(u^{(\ell+1)})=d^{(\ell+1)}=|\hat{\gamma}|+2(\ell+1)(|\hat{\gamma}|-2)>d^{(\ell)}=\deg(u^{(\ell)})$ and $|\hat{\gamma}|\geq 3$, rendering $\g$ infinite-dimensional.
This concludes Case~\ref{case:quadratic-squeezing:4}.
    \item\label{case:quadratic-squeezing:5} One has $\hat{\alpha}_k=1=\hat{\beta}_{k'}$ and $\hat{\alpha}_{k'}=0=\hat{\beta}_k$. We can consequently choose, without loss of generality, $k=1$ and $k'=2$, and compute
    \begin{align*}
        [g_{\sigma}^{\gamma},g_{\hat{\sigma}}^{\hat{\gamma}}]&=[\lambda_{\sigma}(a_1a_2+\sigma a_1^\dag a_2^\dag),\lambda_{\hat{\sigma}}(a_1a_2^\dag r^\dag+\hat{\sigma} a_1^\dag a_2 r)]\\
        &=\lambda_{\sigma}\lambda_{\hat{\sigma}}(a_1^2r^\dag-\hat{\sigma}\sigma(a_1^\dag)^2r)+\lambda_{\sigma}\lambda_{\hat{\sigma}}\hat{\sigma}(a_2^2 r-\hat{\sigma}\sigma(a_2^\dag)^2r^\dag)
        \upto{d^{(1)}}\hat{\epsilon}g_{-\hat{\sigma}\sigma}^{\gamma+\hat{\gamma}-\tau_2}+\hat{\epsilon}\hat{\sigma} g_{-\hat{\sigma}\sigma}^{\gamma+\hat{\gamma}^\dag-\tau_1},
\end{align*}
where $d^{(1)}=|\hat{\gamma}|$, $\lambda_+:=i$, $\lambda_-:=1$, $r:=a^{\hat{\gamma}-(\iota_1,\iota_2)}$ and $\deg(r)\geq 1$. Note that the relation above is actually an equality, but we write it as an equivalence relation for later convenience. We focus on $\sigma=+$, since $g_{\sigma}^{\gamma}\notin C_{\hat{A}_n}(X)$ and consequently, by virtue of Lemma~\ref{obvious:lemma:first}, $g_\pm^{\gamma}\in\g$. Next, recall that Theorem~\ref{important:two:generator:general:commutator}, especially equation~\eqref{generator:commutator:expression:sigma:minus:sigma}, implies
\begin{align*}
    [g_{-\hat{\sigma}}^{\gamma'},g_{\hat{\sigma}}^{\gamma''}]\upto{d}\sum_{j=1}^{n}\x{\iota_j}{\gamma'\circ\gamma''{}^\dag}g_+^{\gamma'+\gamma''-\tau_j}+\hat{\sigma}\sum_{j=1}^{n}\x{\iota_j}{\gamma'\circ\gamma''}g_+^{\Theta(\gamma'+\gamma''{}^\dag)-\tau_j}
\end{align*}
for any two arbitrary multi-indices $\gamma',\gamma''\in\Np{2n}$. This allows us to compute
\begin{align*}
    [[g_+^{\gamma},g_{\hat{\sigma}}^{\hat{\gamma}}],g_{\hat{\sigma}}^{\hat{\gamma}}]&\upto{d^{(2)}}\hat{\epsilon}[g_{-\hat{\sigma}}^{\gamma+\hat{\gamma}-\tau_2},g_{\hat{\sigma}}^{\hat{\gamma}}]+\hat{\epsilon}\hat{\sigma}[g_{-\hat{\sigma}}^{\gamma+\hat{\gamma}^\dag-\tau_1},g_{\hat{\sigma}}^{\hat{\gamma}}]\\
    &\upto{d^{(2)}}\hat{\epsilon}\sum_{j=1}^{n}\x{\iota_j}{(\gamma+\hat{\gamma}-\tau_2)\circ\hat{\gamma}^\dag}g_+^{\gamma+2\hat{\gamma}-\tau_2-\tau_j}+\hat{\epsilon}\hat{\sigma}\sum_{j=1}^{n}\x{\iota_j}{(\gamma+\hat{\gamma}-\tau_2)\circ\hat{\gamma}}g_+^{\gamma+\hat{\gamma}+\hat{\gamma}^\dag-\tau_2-\tau_j}\\
    &\qquad+\hat{\epsilon}\hat{\sigma}\sum_{j=1}^{n}\x{\iota_j}{(\gamma+\hat{\gamma}^\dag-\tau_1)\circ\hat{\gamma}^\dag}g_+^{\gamma+\hat{\gamma}+\hat{\gamma}^\dag-\tau_1-\tau_j}+\hat{\epsilon}\sum_{j=1}^{n}\x{\iota_j}{(\gamma+\hat{\gamma}^\dag-\tau_1)\circ\hat{\gamma}}g_+^{\gamma^\dag+2\hat{\gamma}-\tau_1-\tau_j},
\end{align*}
where $d^{(2)}=|\gamma|+2(|\hat{\gamma}|-2)\geq d^{(1)}$.

We continue by observing that $\x{\iota_1}{(\gamma+\hat{\gamma}-\tau_2)\circ\hat{\gamma}^\dag}=0=\x{\iota_2}{(\gamma+\hat{\gamma}-\tau_2)\circ\hat{\gamma}^\dag}$, $\x{\iota_2}{(\gamma+\hat{\gamma}-\tau_2)\circ\hat{\gamma}}=0=\x{\iota_1}{(\gamma+\hat{\gamma}^\dag-\tau_1)\circ\hat{\gamma}^\dag}$, $\x{\iota_1}{(\gamma+\hat{\gamma}^\dag-\tau_1)\circ\hat{\gamma}}=0=\x{\iota_2}{(\gamma+\hat{\gamma}^\dag-\tau_1)\circ\hat{\gamma}}$, and $\x{\iota_1}{(\gamma+\hat{\gamma}-\tau_2)\circ\hat{\gamma}}=2=\x{\iota_2}{(\gamma+\hat{\gamma}^\dag-\tau_1)\circ\hat{\gamma}^\dag}$ holds, which can be verified by a straightforward calculation. Thus, the only generator in the expansion above with multi-indices determined by multisets of the form $\langle k^{\times x},k'{}^{\times(2-x)}\rangle$ with $x\in\{0,1,2\}$ (i.e., multi-indices that are of the form $p\gamma+(1-p)\gamma^\dag+q\hat{\gamma}+(2-q)\hat{\gamma}^\dag-\tau(\langle j,j'\rangle)$ with $p\in\{0,1\}$, $q\in\{1,2\}$ and $j,j'\in\{k,k'\}$) is the generator $g_+^{\gamma+\hat{\gamma}+\hat{\gamma}^\dag-\tau(\langle k,k'\rangle)}$, which appears at least twice in the expression above. Application of Procedure~\ref{algo:check:uniqueness} guarantees that there exists no other generator in the expansion above with the same multi-index. Note furthermore that the prefactor of this generator is each time $2\hat{\sigma}\hat{\epsilon}$. Moreover, $\x{\iota_j}{(\gamma+\hat{\gamma}-\tau_2)\circ\hat{\gamma}^\dag}=\x{\iota_j}{\hat{\gamma}\circ\hat{\gamma}^\dag}=\x{\iota_j}{(\gamma+\hat{\gamma}^\dag-\tau_1)\circ\hat{\gamma}}=0$ for all $j\notin\{k,k'\}$, since $\tau_1$, $\tau_2$, and $\gamma$ are identically zero for each index apart from the indices $k=1,k'=2,n+k=n+1,n+k'=n+2$.
One can consequently write, for later convenience and after combining all generators appearing multiple times, the expression
\begin{align*}
    [[g_+^{\gamma},g_{\hat{\sigma}}^{\hat{\gamma}}],g_{\hat{\sigma}}^{\hat{\gamma}}]&\upto{d^{(2)}}\sum_{\substack{S^{(2)}=\langle j_1,j_2\rangle\\1\le j_1\le j_2\le n}}\sum_{p\in\mathcal{P}^{(2)}}C_p^{(2)}(S^{(2)})g_+^{\gamma+p\hat{\gamma}+(2-p)\hat{\gamma}^\dag-\tau(S^{(2)})}\\
    &\qquad+\sum_{T^{(2)}\in\emptyset}\sum_{q\in\mathcal{Q}^{(2)}}\hat{C}_q^{(2)}(T^{(2)})g_+^{\gamma^\dag+q\hat{\gamma}+(2-q)\hat{\gamma}^\dag-\tau(T^{(2)})},
\end{align*}
where $S^{(2)}\in\{\langle j_1,j_2\rangle:j_1,j_2\in\{1,\ldots,n\}\}$, $T^{(2)}\in\emptyset$, $P^{(2)}=\{1\}$, $Q^{(2)}=\emptyset$, and the $C_p^{(2)}(S^{(2)})$ are appropriate prefactors. Note that $C_1^{(2)}(\langle k,k'\rangle)=4\hat{\sigma}\hat{\epsilon}\neq0$, and every other prefactor determined by the multiset $\langle k,k'\rangle$ vanishes, as does any generator with a multi-index determined by a multiset of the form $\langle k^{\times2}\rangle$ or $\langle k'{}^{\times2}\rangle$. However, generators with multi-indices determined by multisets $\langle j,j'\rangle$ with $j\notin\{k,k'\}$ or $j'\notin\{k,k'\}$ might not have a vanishing prefactor.

This allows us to formalize the following induction hypothesis. If one constructs the generic Commutator Chain with seed element $u^{(0)}=g_{+}^{\gamma}$ and auxiliary sequence $s^{(\ell)}\equiv g_{\hat{\sigma}}^{\hat{\gamma}}$ for all $\ell\in\Np{}$, then one has
\begin{align*}
    u^{(\ell)}\upto{d^{(\ell)}}\sum_{S^{(\ell)}}\sum_{p\in\mathcal{P}^{(\ell)}}C_p^{(\ell)}(S^{(\ell)})g_{(-\hat{\sigma})^\ell}^{\gamma_p^{(\ell)}(S^{(\ell)})}+\sum_{T^{(\ell)}}\sum_{q\in\mathcal{Q}^{(\ell)}}\hat{C}_q^{(\ell)}(T^{(\ell)})g_{(-\hat{\sigma})^\ell}^{\hat{\gamma}_q^{(\ell)}(T^{(\ell)})},
\end{align*}
where $d^{(\ell)}=2+\ell(|\hat{\gamma}|-2)$, $\gamma_p^{(\ell)}(S^{(\ell)})=\gamma+p\hat{\gamma}+(\ell-p)\hat{\gamma}^\dag-\tau(S^{(\ell)})$, $\hat{\gamma}_q^{(\ell)}(T^{(\ell)})=\gamma^\dag+q\hat{\gamma}+(\ell-q)\hat{\gamma}^\dag-\tau(T^{(\ell)})$, the $S^{(\ell)}$ and $T^{(\ell)}$ are appropriate multisets, and $\mathcal{P}^{(\ell)}$, $\mathcal{Q}^{(\ell)}$ are appropriate index sets such that $\gamma_p^{(\ell)}(S^{(\ell)})\geq(\gamma_p^{(\ell)}(S^{(\ell)}))^\dag$ and $\hat{\gamma}_q^{(\ell)}(T^{(\ell)})\geq (\hat{\gamma}_q^{(\ell)}(T^{(\ell)}))^\dag$.
Furthermore, for even steps there exists exactly one generator in the expansion of $u^{(2\ell)}$ that has a multi-index of the form $\gamma_\ell^{(2\ell)}(\langle k^{\times\ell},k'{}^{\times \ell}\rangle)$ and a non-vanishing prefactor. Every other generator in the expansion of $u^{(2\ell)}$ has a multi-index determined by a multiset that contains at least one index $j\notin\{k,k'\}$.

\begin{figure}[t]
    \centering
    \includegraphics[width=0.5\linewidth]{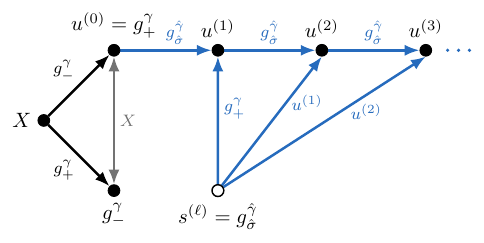}%
    \caption{Diagrammatic representation of the commutator structure appearing in Case~\ref{case:quadratic-squeezing:5} of the proof of Lemma~\ref{lemma:infinite:algbera:A2:A:perp}. The auxiliary steps are shown in black, while the generic Commutator Chain produced by the construction is highlighted in blue.}
    \label{fig:g2:gperp:lemma:iii:v:chain}
\end{figure}

The base case has already been established by the observations above, and we can move on to the induction step and assume all necessary conditions hold for the $2\ell$-th step with $\ell\in\Np{}$. Employing Lemma~\ref{Lemma:Commutator:Equivalence:Help:3} and Theorem~\ref{important:two:generator:general:commutator}, we consequently compute{
\begin{align*}
    u^{(2\ell+1)}&=[u^{(2\ell)},g_{\hat{\sigma}}^{\hat{\gamma}}]\\
    &\upto{d^{(2\ell+1)}}\sum_{S^{(2\ell)}}\sum_{p\in\mathcal{P}^{(2\ell)}}C_p^{(2\ell)}(S^{(2\ell)})[g_+^{\gamma_p^{(2\ell)}(S^{(2\ell)})},g_{\hat{\sigma}}^{\hat{\gamma}}]+\sum_{T^{(2\ell)}}\sum_{q\in\mathcal{Q}^{(2\ell)}}\hat{C}_q^{(2\ell)}(T^{(2\ell)})[g_+^{\hat{\gamma}_q^{(2\ell)}(T^{(2\ell)})},g_{\hat{\sigma}}^{\hat{\gamma}}],
\end{align*}}\noindent
with
\begin{align*}
    [g_+^{\gamma_p^{(2\ell)}(S^{(2\ell)})},g_{\hat{\sigma}}^{\hat{\gamma}}]&\upto{d^{(2\ell+1)}}\hat{\epsilon}\sum_{j=1}^{n}\x{\iota_j}{\gamma_p^{(2\ell)}(S^{(2\ell)})\circ\hat{\gamma}^\dag}g_{-\hat{\sigma}}^{\gamma_p^{(2\ell)}(S^{(2\ell)})+\hat{\gamma}-\tau_j}\\
    &\qquad+\hat{\epsilon}'\sum_{j=1}^{n}\x{\iota_j}{\gamma_p^{(2\ell)}(S^{(2\ell)})\circ\hat{\gamma}}g_{-\hat{\sigma}}^{\Theta(\gamma_p^{(2\ell)}(S^{(2\ell)})+\hat{\gamma}^\dag)-\tau_j},\\
    [g_+^{\hat{\gamma}_q^{(2\ell)}(T^{(2\ell)})},g_{\hat{\sigma}}^{\hat{\gamma}}]&\upto{d^{(2\ell+1)}}\hat{\epsilon}''\sum_{j=1}^{n}\x{\iota_j}{\hat{\gamma}_q^{(2\ell)}(T^{(2\ell)})\circ\hat{\gamma}^\dag}g_{-\hat{\sigma}}^{\hat{\gamma}_q^{(2\ell)}(T^{(2\ell)})+\hat{\gamma}-\tau_j}\\
    &\qquad+\hat{\epsilon}'''\sum_{j=1}^{n}\x{\iota_j}{\hat{\gamma}_q^{(2\ell)}(T^{(2\ell)})\circ\hat{\gamma}}g_{-\hat{\sigma}}^{\Theta(\hat{\gamma}_q^{(2\ell)}(T^{(2\ell)})+\hat{\gamma}^\dag)-\tau_j}.
\end{align*}
Note that, by virtue of the signs specified in Theorem~\ref{important:two:generator:general:commutator}, one has $\hat{\epsilon}=\hat{\epsilon}''=-\hat{\sigma}$.
It is clear that the resulting multi-indices are of the desired form.

The induction hypothesis states that, in the expansion of $u^{(2\ell)}$, there exists exactly one generator with the multi-index $\gamma_\ell^{(2\ell)}(\langle k^{\times\ell},k'{}^{\times\ell}\rangle)=\gamma+\ell(\hat{\gamma}+\hat{\gamma}^\dag)-\ell(\tau_1+\tau_2)$ and a non-vanishing prefactor $C_\ell^{(2\ell)}(\langle k^{\times \ell},k'{}^{\times \ell}\rangle)$, while all other generators appearing in the expansion of $u^{(2\ell)}$ and having non-vanishing prefactors are determined by multisets that contain at least one $j\notin\{k,k'\}$. Thus, we need to compute again:
\begin{align*}
    \x{\iota_1}{(\gamma+\ell\hat{\gamma}+\ell\hat{\gamma}^\dag-\ell(\tau_1+\tau_2))\circ\hat{\gamma}^\dag}&=\x{\iota_1}{\gamma\circ\hat{\gamma}^\dag}-\ell\x{\iota_1}{\hat{\gamma}\circ\hat{\gamma}}+\ell\x{\iota_1}{\hat{\gamma}}=0,\\
    \x{\iota_2}{(\gamma+\ell\hat{\gamma}+\ell\hat{\gamma}^\dag-\ell(\tau_1+\tau_2))\circ\hat{\gamma}^\dag}&=\x{\iota_2}{\gamma\circ\hat{\gamma}^\dag}-\ell\x{\iota_2}{\hat{\gamma}\circ\hat{\gamma}}+\ell\x{\iota_2}{\hat{\gamma}}=1,\\
    \x{\iota_1}{(\gamma+\ell\hat{\gamma}+\ell\hat{\gamma}^\dag-\ell(\tau_1+\tau_2))\circ\hat{\gamma}}&=\x{\iota_1}{\gamma\circ\hat{\gamma}}+\ell\x{\iota_1}{\hat{\gamma}\circ\hat{\gamma}}-\ell\x{\iota_1}{\hat{\gamma}}=1,\\
    \x{\iota_2}{(\gamma+\ell\hat{\gamma}+\ell\hat{\gamma}^\dag-\ell(\tau_1+\tau_2))\circ\hat{\gamma}}&=\x{\iota_2}{\gamma\circ\hat{\gamma}}+\ell\x{\iota_2}{\hat{\gamma}\circ\hat{\gamma}}-\ell\x{\iota_2}{\hat{\gamma}}=0.
\end{align*}
Hence, in the expansion of $u^{(2\ell+1)}$ there exists exactly one generator with a multi-index determined by a multiset of the form $\langle k^{\times\ell},k'^{\times(\ell+1)}\rangle$ and one with a multi-index determined by a multiset of the form $\langle k^{\times(\ell+1)},k'^{\times\ell}\rangle$. These are the generators $g_{-\hat{\sigma}}^{\gamma+(\ell+1)\hat{\gamma}+\ell\hat{\gamma}^\dag-\ell\tau_1-(\ell+1)\tau_2}$ and $g_{-\hat{\sigma}}^{\gamma+\ell\hat{\gamma}+(\ell+1)\hat{\gamma}^\dag-(\ell+1)\tau_1-\ell\tau_2}$. The former has a prefactor of the form $\hat{\epsilon}C_\ell^{(2\ell)}(\langle k^{\times\ell},k'{}^{\times\ell}\rangle)$, the latter of the form $\hat{\epsilon}'C^{(2\ell)}_\ell(\langle k^{\times\ell},k'{}^{\times\ell}\rangle)$. Every other generator in the expansion of $u^{(2\ell+1)}$ has a multi-index that is determined by a multiset that contains at least one index $j\notin\{k,k'\}$, if any such generators appear in the first place. Since $\gamma_\ell^{(2\ell)}(\langle k^{\times\ell},k'{}^{\times\ell}\rangle)+\hat{\gamma}^\dag\geq (\gamma_\ell^{(2\ell)}(\langle k^{\times\ell},k'{}^{\times\ell}\rangle)+\hat{\gamma}^\dag)^\dag$, one has, by virtue of the signs specified in Theorem~\ref{important:two:generator:general:commutator}, that $\hat{\epsilon}'=-1=\hat{\epsilon}\hat{\sigma}$.

Application of Procedure~\ref{algo:check:uniqueness} guarantees us that there exists no other generator in the expansion of $u^{(2\ell+1)}$ with multi-indices equal to $\gamma+(\ell+1)\hat{\gamma}+\ell\hat{\gamma}^\dag-\ell\tau_1-(\ell+1)\tau_2$ or $\gamma+\ell\hat{\gamma}+(\ell+1)\hat{\gamma}^\dag-(\ell+1)\tau_1-\ell\tau_2$ originating from a generator different from $g_+^{\gamma_\ell^{(2\ell)}(\langle k^{\times\ell},k'{}^{\times\ell}\rangle)}$ in the expansion of $u^{(2\ell)}$.

The next step is to compute the following chain element $u^{(2(\ell+1))}$, using Lemma~\ref{Lemma:Commutator:Equivalence:Help:3} and Theorem~\ref{important:two:generator:general:commutator}:
\begin{align*}
    u^{(2(\ell+1))}=[u^{(2\ell+1)},g_{\hat{\sigma}}^{\hat{\gamma}}]&\upto{d^{(2(\ell+1))}}\sum_{S^{(2\ell+1)}}\sum_{p\in\mathcal{P}^{(2\ell+1)}}C_p^{(2\ell+1)}(S^{(2\ell+1)})[g_{-\hat{\sigma}}^{\gamma_p^{(2\ell+1)}(S^{(2\ell+1)})},g_{\hat{\sigma}}^{\hat{\gamma}}]\\
    &\qquad+\sum_{T^{(2\ell+1)}}\sum_{q\in\mathcal{Q}^{(2\ell+1)}}\hat{C}_q^{(2\ell+1)}(T^{(2\ell+1)})[g_{-\hat{\sigma}}^{\hat{\gamma}_q^{(2\ell+1)}(T^{(2\ell+1)})},g_{\hat{\sigma}}^{\hat{\gamma}}],
\end{align*}
where
\begin{align*}
    [g_{-\hat{\sigma}}^{\gamma_p^{(2\ell+1)}(S^{(2\ell+1)})},g_{\hat{\sigma}}^{\hat{\gamma}}]&\upto{d^{(2(\ell+1))}}\sum_{j=1}^{n}\x{\iota_j}{\gamma_p^{(2\ell+1)}(S^{(2\ell+1)})\circ\hat{\gamma}^\dag}g_+^{\gamma_p^{(2\ell+1)}(S^{(2\ell+1)})+\hat{\gamma}-\tau_j}\\
    &\qquad+\hat{\sigma}\sum_{j=1}^{n}\x{\iota_j}{\gamma_p^{(2\ell+1)}(S^{(2\ell+1)})\circ\hat{\gamma}}g_+^{\Theta(\gamma_p^{(2\ell+1)}(S^{(2\ell+1)})+\hat{\gamma}^\dag)-\tau_j},\\
    [g_{-\hat{\sigma}}^{\hat{\gamma}_q^{(2\ell+1)}(T^{(2\ell+1)})},g_{\hat{\sigma}}^{\hat{\gamma}}]&\upto{d^{(2(\ell+1))}}\sum_{j=1}^{n}\x{\iota_j}{\hat{\gamma}_q^{(2\ell+1)}(T^{(2\ell+1)})\circ\hat{\gamma}^\dag}g_+^{\hat{\gamma}_q^{(2\ell+1)}(T^{(2\ell+1)})+\hat{\gamma}-\tau_j}\\
    &\qquad+\hat{\sigma}\sum_{j=1}^{n}\x{\iota_j}{\hat{\gamma}_q^{(2\ell+1)}(T^{(2\ell+1)})\circ\hat{\gamma}}g_+^{\Theta(\hat{\gamma}_q^{(2\ell+1)}(T^{(2\ell+1)})+\hat{\gamma}^\dag)-\tau_j}.
\end{align*}
In the expression above, the multi-indices are again of the desired form. Moreover, we know that, in the expansion of $u^{(2\ell+1)}$, one can find the two generators $g_{-\hat{\sigma}}^{\gamma_{\ell+1}^{(2\ell+1)}(\langle k^{\times\ell},k'{}^{\times(\ell+1)}\rangle)}$ and $g_{-\hat{\sigma}}^{\gamma_{\ell}^{(2\ell+1)}(\langle k^{\times(\ell+1)},k'{}^{\times\ell}\rangle)}$; both have non-vanishing prefactor, while every other generator with a non-vanishing prefactor is determined by a multi-index $\gamma_p^{(2\ell+1)}(S^{2\ell+1})$ with at least one $j\in S^{2\ell+1}$ and $j\notin \{k,k'\}$. We can now compute the following key terms explicitly:
\begin{align*}
    &[g_{-\hat{\sigma}}^{\gamma_{\ell+1}^{(2\ell+1)}(\langle k^{\times\ell},k'{}^{\times(\ell+1)}\rangle)},g_{\hat{\sigma}}^{\hat{\gamma}}]\\
    &\upto{d^{(2(\ell+1))}}\sum_{j=1}^{n}\x{\iota_j}{(\gamma+(\ell+1)\hat{\gamma}+\ell\hat{\gamma}^\dag-\ell\tau_1-(\ell+1)\tau_2)\circ\hat{\gamma}^\dag}g_+^{\gamma_{\ell+1}^{(2\ell+1)}(\langle k^{\times\ell},k'{}^{\times(\ell+1)}\rangle)+\hat{\gamma}-\tau_j}\\
    &\qquad+\hat{\sigma}\sum_{j=1}^{n}\x{\iota_j}{(\gamma+(\ell+1)\hat{\gamma}+\ell\hat{\gamma}^\dag-\ell\tau_1-(\ell+1)\tau_2)\circ\hat{\gamma}}g_+^{\Theta(\gamma_{\ell+1}^{(2\ell+1)}(\langle k^{\times\ell},k'{}^{\times(\ell+1)}\rangle)+\hat{\gamma}^\dag)-\tau_j},\\
    &[g_{-\hat{\sigma}}^{\gamma_{\ell}^{(2\ell+1)}(\langle k^{\times(\ell+1)},k'{}^{\times\ell}\rangle)},g_{\hat{\sigma}}^{\hat{\gamma}}]\\
    &\upto{d^{(2(\ell+1))}}\sum_{j=1}^{n}\x{\iota_j}{(\gamma+\ell\hat{\gamma}+(\ell+1)\hat{\gamma}^\dag-(\ell+1)\tau_1-\ell\tau_2)\circ\hat{\gamma}^\dag}g_+^{\gamma_{\ell}^{(2\ell+1)}(\langle k^{\times(\ell+1)},k'{}^{\times\ell}\rangle)+\hat{\gamma}-\tau_j}\\
    &\qquad+\hat{\sigma}\sum_{j=1}^{n}\x{\iota_j}{(\gamma+\ell\hat{\gamma}+(\ell+1)\hat{\gamma}^\dag-(\ell+1)\tau_1-\ell\tau_2)\circ\hat{\gamma}}g_+^{\Theta(\gamma_{\ell}^{(2\ell+1)}(\langle k^{\times(\ell+1)},k'{}^{\times \ell}\rangle)+\hat{\gamma}^\dag)-\tau_j}.
\end{align*}\noindent
Since, we are only interested in generators with multi-indices determined by multisets that contain only the indices $k=1$ and $k'=2$, we need to compute the respective prefactors for the terms above:
\begin{align*}
    \x{\iota_1}{(\gamma+(\ell+1)\hat{\gamma}+\ell\hat{\gamma}^\dag-\ell\tau_1-(\ell+1)\tau_2)\circ\hat{\gamma}^\dag}&=\x{\iota_1}{\gamma\circ\hat{\gamma}^\dag}-\ell\x{\iota_1}{\hat{\gamma}\circ\hat{\gamma}}+\ell\x{\iota_1}{\hat{\gamma}}=0,\\
    \x{\iota_2}{(\gamma+(\ell+1)\hat{\gamma}+\ell\hat{\gamma}^\dag-\ell\tau_1-(\ell+1)\tau_2)\circ\hat{\gamma}^\dag}&=\x{\iota_2}{\gamma\circ\hat{\gamma}^\dag}-\ell\x{\iota_2}{\hat{\gamma}\circ\hat{\gamma}}+(\ell+1)\x{\iota_2}{\hat{\gamma}}=0,\\
    \x{\iota_1}{(\gamma+(\ell+1)\hat{\gamma}+\ell\hat{\gamma}^\dag-\ell\tau_1-(\ell+1)\tau_2)\circ\hat{\gamma}}&=\x{\iota_1}{\gamma\circ\hat{\gamma}}+(\ell+1)\x{\iota_1}{\hat{\gamma}\circ\hat{\gamma}}-\ell\x{\iota_1}{\hat{\gamma}}=2,\\
    \x{\iota_2}{(\gamma+(\ell+1)\hat{\gamma}+\ell\hat{\gamma}^\dag-\ell\tau_1-(\ell+1)\tau_2)\circ\hat{\gamma}}&=\x{\iota_2}{\gamma\circ\hat{\gamma}}+(\ell+1)\x{\iota_2}{\hat{\gamma}\circ\hat{\gamma}}-(\ell+1)\x{\iota_2}{\hat{\gamma}}=0,\\
    \x{\iota_1}{(\gamma+\ell\hat{\gamma}+(\ell+1)\hat{\gamma}^\dag-(\ell+1)\tau_1-\ell\tau_2)\circ\hat{\gamma}^\dag}&=\x{\iota_1}{\gamma\circ\hat{\gamma}^\dag}-(\ell+1)\x{\iota_1}{\hat{\gamma}\circ\hat{\gamma}}+(\ell+1)\x{\iota_1}{\hat{\gamma}}=0,\\
    \x{\iota_2}{(\gamma+\ell\hat{\gamma}+(\ell+1)\hat{\gamma}^\dag-(\ell+1)\tau_1-\ell\tau_2)\circ\hat{\gamma}^\dag}&=\x{\iota_2}{\gamma\circ\hat{\gamma}^\dag}-(\ell+1)\x{\iota_2}{\hat{\gamma}\circ\hat{\gamma}}+\ell\x{\iota_2}{\hat{\gamma}}=2,\\
    \x{\iota_1}{(\gamma+\ell\hat{\gamma}+(\ell+1)\hat{\gamma}^\dag-(\ell+1)\tau_1-\ell\tau_2)\circ\hat{\gamma}}&=\x{\iota_1}{\gamma\circ\hat{\gamma}}+\ell\x{\iota_1}{\hat{\gamma}\circ\hat{\gamma}}-(\ell+1)\x{\iota_1}{\hat{\gamma}}=0,\\
    \x{\iota_2}{(\gamma+\ell\hat{\gamma}+(\ell+1)\hat{\gamma}^\dag-(\ell+1)\tau_1-\ell\tau_2)\circ\hat{\gamma}}&=\x{\iota_2}{\gamma\circ\hat{\gamma}}+\ell\x{\iota_2}{\hat{\gamma}\circ\hat{\gamma}}-\ell\x{\iota_2}{\hat{\gamma}}=0.
\end{align*}
To obtain these results, we employed Proposition~\ref{important:chi:map:proposition} and the observation that $\x{\iota_1}{\gamma\circ\hat{\gamma}^\dag}=\x{\iota_2}{\gamma\circ\hat{\gamma}}=0$, $\x{\iota_1}{\hat{\gamma}}=\x{\iota_1}{\hat{\gamma}\circ\hat{\gamma}}=\x{\iota_1}{\gamma\circ\hat{\gamma}}=\x{\iota_2}{\gamma\circ\hat{\gamma}^\dag}=1$, and $\x{\iota_2}{\hat{\gamma}}=\x{\iota_2}{\hat{\gamma}\circ\hat{\gamma}}=-1$.
Thus, in the expansion of $u^{(2(\ell+1))}$, as written in the form above, where proportional terms have not yet been combined, there exist two generators with the same multi-index $\gamma_{\ell+1}^{(2(\ell+1))}(\langle k^{\times(\ell+1)},k'{}^{\times(\ell+1)}\rangle)$ and both have the same prefactor $2\hat{\epsilon}\hat{\sigma} C_{\ell}^{(2\ell)}(\langle k^{\times \ell},k'{}^{\times\ell}\rangle)$. Note, furthermore, that every other generator in the expansion of $u^{(2(\ell+1))}$, as written above, has a multi-index that is determined by a multiset that contains at least one index $j\notin\{k,k'\}$. Application of Procedure~\ref{algo:check:uniqueness} guarantees that in $u^{(2(\ell+1))}$ there exists no other generator with the same multi-index $\gamma_{\ell+1}^{(2(\ell+1))}(\langle k^{\times(\ell+1)},k'{}^{\times(\ell+1)}\rangle)$ of interest.

Thus, when we combine every pair of linearly-dependent terms in the expansion of $u^{(2(\ell+1))}$, in such a way that only linearly independent generators appear in the resulting expansion
\begin{align*}
    u^{(2(\ell+1))}&\upto{d^{(2(\ell+1))}}\sum_{S^{(2(\ell+1))}}\sum_{p\in\mathcal{P}^{(2(\ell+1))}}C_p^{(2(\ell+1))}(S^{(2(\ell+1))})g_{+}^{\gamma_p^{(2(\ell+1))}(S^{(2(\ell+1))})}\\
    &\qquad+\sum_{T^{(2(\ell+1))}}\sum_{q\in\mathcal{Q}^{(2(\ell+1))}}\hat{C}_q^{(2(\ell+1))}(T^{(2(\ell+1))})g_{+}^{\hat{\gamma}_q^{(2(\ell+1))}(T^{(2(\ell+1))})},
\end{align*}
and crucially there exists now only one generator with multi-index $\gamma_{\ell+1}^{(2(\ell+1))}(\langle k^{\times(\ell+1)},k'{}^{\times(\ell+1)}\rangle)$ and a non-vanishing prefactor $C_{\ell+1}^{(2(\ell+1))}(\langle k^{\times(\ell+1)},k^{\prime \times (\ell+1)}\rangle)=4\hat{\epsilon}\hat{\sigma} C_\ell^{(2\ell)}(\langle k^{\times\ell},k'{}^{\times\ell}\rangle)$. This concludes the proof by induction, as it shows that the generic Commutator Chain contains elements $u^{(\ell)}$ of strictly monotonically increasing degree $\deg(u^{(\ell)})=|\gamma|+\ell(|\hat{\gamma}|-2)$, rendering the Lie algebra $\g$ infinite-dimensional.
        This concludes Case~\ref{case:quadratic-squeezing:5}.
    \end{argcases}
        This concludes Case~\ref{case:quadratic-overlap:3}.
    \item\label{case:quadratic-overlap:4} $\boldsymbol{S^\neq(\gamma)\cap S^\neq(\hat{\gamma})=S^\neq(\gamma)=\{k,k'\}}$ \textbf{with} $\boldsymbol{k\neq k'}$ \textbf{and} $\boldsymbol{\gamma=(\iota_k,\iota_{k'})}$\textbf{.} In this situation, we are dealing with mode-mixing operators $g_{\sigma}$. These can, in principle, be treated analogously to Case~\ref{case:quadratic-overlap:3}.
    Nevertheless, for completeness, we provide a detailed analysis.
    
    Since we assume that $g_{\sigma}^{\gamma}\notin C_{\hat{A}_n}(X)$, Lemma~\ref{obvious:lemma:first} implies that both $g_+^{\gamma}$ and $g_-^{\gamma}$ belong to $\g$. Similar to before, we start by defining $2X_\mathrm{bs}:=[g_-^{\gamma},g_+^{\gamma}]=-(g_+^{\tau_k}-g_+^{\tau_{k'}})\in\g$, where we have used equation~\eqref{eqn:commutator:A2:elements} to evaluate the commutator $[g_-^{\gamma},g_+^{\gamma}]$. We proceed by computing $[X_\mathrm{bs},g_{\hat{\sigma}}^{\hat{\gamma}}]=\hat{\sigma}(-\x{\iota_k}{\hat{\gamma}}+\x{\iota_{k'}}{\hat{\gamma}})g_{-\hat{\sigma}}^{\hat{\gamma}}$, again by applying Lemma~\ref{obvious:lemma:first}. This commutator can only vanish if $-\x{\iota_k}{\hat{\gamma}}+\x{\iota_{k'}}{\hat{\gamma}}=0$, since $g_{-\hat{\sigma}}^{\hat{\gamma}}\neq0$, as $g_{\hat{\sigma}}^{\hat{\gamma}}\in\hat{A}_n^\perp$. If $g_{\hat{\sigma}}^{\hat{\gamma}}$ does not commute with $X_\mathrm{bs}$, so that $g_{-\hat{\sigma}}^{\hat{\gamma}}\in \g$, then, by virtue of Lemma~\ref{lem:g:pm:perp:infinite:dimensional}, the Lie algebra $\g$ contains  an infinite-dimensional subalgebra and is therefore itself infinite-dimensional.
    
    Consequently, we are left with the case $-\x{\iota_k}{\hat{\gamma}}+\x{\iota_{k'}}{\hat{\gamma}}=0$, which is equivalent to $\hat{\alpha}_k-\hat{\beta}_k=\hat{\alpha}_{k'}-\hat{\beta}_{k'}$. Without loss of generality, we may assume that $k<k'$ and $\hat{\alpha}_k>\hat{\beta}_k$. The relation $\hat{\alpha}_k-\hat{\beta}_k=\hat{\alpha}_{k'}-\hat{\beta}_{k'}$ then immediately implies that $\hat{\alpha}_{k'}>\hat{\beta}_{k'}$ as well. Next, we recall that, by virtue of Theorem~\ref{important:two:generator:general:commutator}, one can compute the expansion of the leading degree terms of the commutator $[g_{\sigma}^{\gamma},g_{\hat{\sigma}}^{\hat{\gamma}}]$. The corresponding expression is given in equation~\eqref{eqn:today:discussion:d4} below:
    \begin{align}\label{eqn:today:discussion:d4}
        [g_{\sigma}^{\gamma},g_{\hat{\sigma}}^{\hat{\gamma}}]\upto{d}\hat{\epsilon}'\hat{\beta}_k g_{-\sigma\hat{\sigma}}^{\gamma+\hat{\gamma}-\tau_k}-\hat{\epsilon}'\hat{\alpha}_{k'}g_{-\sigma\hat{\sigma}}^{\gamma+\hat{\gamma}-\tau_{k'}}+\hat{\epsilon}''\hat{\alpha}_k g_{-\sigma\hat{\sigma}}^{\Theta(\gamma+\hat{\gamma}^\dag)-\tau_k}-\hat{\epsilon}'' \hat{\beta}_{k'}g_{-\sigma\hat{\sigma}}^{\Theta(\gamma+\hat{\gamma}^\dag)-\tau_{k'}},
    \end{align}
    where $d=|\hat{\gamma}|$. In particular, one is guaranteed that $\hat{\alpha}_k>0$ and $\hat{\alpha}_{k'}>0$, since $\hat{\alpha}_k>\hat{\beta}_k\geq 0$ and $\hat{\alpha}_{k'}>\hat{\beta}_{k'}\geq 0$. We can now split the analysis into several subcases:
    \begin{argcases}
        \item\label{case:quadratic-mixing:1} One has $\hat{\beta}_{k}\geq 1$. Here, we construct a generic Commutator Chain with seed element $u^{(0)}=g_{\sigma}^{\gamma}$ and auxiliary sequence $s^{(\ell)}\equiv g_{\hat{\sigma}}^{\hat{\gamma}}$ for all $\ell\in\Np{}$. This is the same generic Commutator Chain as considered in Lemma~\ref{lem:gen:commutator:chain:help}. Thus, in order to show that the chain elements $u^{(\ell)}$ are of degree $\deg(u^{(\ell)})=d^{(\ell)}=|\gamma|+\ell(|\hat{\gamma}|-2)$, it suffices to verify that $\x{\iota_k}{\gamma_j^{(j)}(\langle k^{\times j}\rangle)\circ\hat{\gamma}^\dag}\neq 0$ for all $j\in\N_{\geq0}$, where $\gamma_j^{(j)}(\langle k^{\times j}\rangle)=\gamma+j\hat{\gamma}-j\tau_k$. This can be done by an explicit calculation using Proposition~\ref{important:chi:map:proposition}:
        \begin{align*}
            \x{\iota_k}{(\gamma+j\hat{\gamma}-j\tau_k)\circ\hat{\gamma}^\dag}=\x{\iota_k}{\gamma\circ\hat{\gamma}^\dag}+j\x{\iota_k}{\hat{\gamma}}=\hat{\beta}_k+j(\hat{\alpha}_k-\hat{\beta}_k).
        \end{align*}
        To confirm that the term $\hat{\beta}_k+j(\hat{\alpha}_k-\hat{\beta}_k)$ does not vanish, recall that we assume $j\geq 0$, $\hat{\beta}_k\geq 1$, and $\hat{\alpha}_k>\hat{\beta}_k$. Under these assumptions, $\hat{\beta}_k+j(\hat{\alpha}_k-\hat{\beta}_k)$ is strictly positive and therefore non-zero for all $j\in\N_{\geq0}$. By virtue of the usual argument, it follows that $\g$ is infinite-dimensional.
        \item\label{case:quadratic-mixing:2} One has $\hat{\beta}_{k'}\geq 1$. Here, we may apply the mode-relabeling automorphism $\mathcal{R}_\varpi$ from Section~\ref{mode:relabeling} with $\varpi(k')=1$ and $\varpi(k)=2$ to $X$ and both generators. It sends the seed element $g_\sigma^{(\iota_k,\iota_{k'})}$ to $\sigma g_\sigma^{(\iota_1,\iota_2)}$. The permuted auxiliary element $\mathcal{R}_\varpi(g_{\hat{\sigma}}^{\hat{\gamma}})$ is already in canonical order since its first creation and annihilation exponents satisfy $\hat{\alpha}_{k'}>\hat{\beta}_{k'}\geq1$. Since $\sigma\neq 0$, we can drop the scalar $\sigma$ and apply Case~\ref{case:quadratic-mixing:1} with the contraction $\hat{\beta}_{k'}+j(\hat{\alpha}_{k'}-\hat{\beta}_{k'})>0$ for every $j\geq0$.
        \item\label{case:quadratic-mixing:3} One has $\hat{\alpha}_k=2=\hat{\alpha}_{k'}$ and $\hat{\beta}_k=0=\hat{\beta}_{k'}$. In this situation, explicit calculations show that equation~\eqref{eqn:today:discussion:d4} reads:
            \begin{align*}
                [g_{\sigma}^{\gamma},g_{\hat{\sigma}}^{\hat{\gamma}}]\upto{d}2\hat{\epsilon}''\left(g_{-\sigma\hat{\sigma}}^{\hat{\gamma}+\gamma-\tau_{k'}}+\sigma{}g_{-\sigma\hat{\sigma}}^{\hat{\gamma}+\gamma^\dag-\tau_{k}}\right).
            \end{align*}

            Here, $\hat{\epsilon}''\in\{\pm\}$, and we have used the fact that $\Theta(\gamma+\hat{\gamma}^\dag)=\hat{\gamma}+\gamma^\dag$.
            We now construct the generic Commutator Chain from Lemma~\ref{lem:gen:commutator:chain:help} with seed element $u^{(0)}=g_{\sigma}^{\gamma}$ and auxiliary sequence $s^{(\ell)}\equiv g_{\hat{\sigma}}^{\hat{\gamma}}$ for all $\ell\in\Np{}$. We will now show that, in the expansion of $u^{(2\ell+1)}$, there always exists exactly one generator with non-vanishing prefactor and multi-index $\hat{\gamma}_{\ell+1}^{(2\ell+1)}(\langle k^{\times(2\ell+1)}\rangle)=\gamma^\dag+\hat{\gamma}+\ell(\hat{\gamma}+\hat{\gamma}^\dag)-(2\ell+1)\tau_k$, and that the same holds in $u^{(2\ell)}$ for the multi-index $\gamma_\ell^{(2\ell)}(\langle k^{\times 2\ell}\rangle)=\gamma+\ell(\hat{\gamma}+\hat{\gamma}^\dag)-2\ell\tau_k$.
            
            The base cases $u^{(0)}$ and $u^{(1)}$ are immediate to demonstrate, and we therefore proceed with the induction step. First, we need to verify that, in the expansion of $u^{(2(\ell+1))}$, there exists a generator with the desired multi-index and non-vanishing prefactor. According to Lemma~\ref{lem:gen:commutator:chain:help} and the induction hypothesis, in the expansion of $u^{(2\ell+1)}$ there exists the unique generator $g_{(-\hat{\sigma})^{2\ell+1}\sigma}^{\hat{\gamma}_{\ell+1}^{(2\ell+1)}(\langle k^{\times (2\ell+1)}\rangle)}$ with the non-vanishing prefactor $\hat{C}_{\ell+1}^{(2\ell+1)}(\langle k^{\times (2\ell+1)}\rangle)$. Moreover, by virtue of Theorem~\ref{important:two:generator:general:commutator}, in the expansion of $u^{(2(\ell+1))}$ there exists the generator $g_{(-\hat{\sigma})^{2(\ell+1)}\sigma}^{\Theta(\hat{\gamma}_{\ell+1}^{(2\ell+1)}(\langle k^{\times(2\ell+1)}\rangle)+\hat{\gamma}^\dag)-\tau_k}$, since
            \begin{align*}
                [g_{-\sigma\hat{\sigma}}^{\hat{\gamma}_{\ell+1}^{(2\ell+1)}(\langle k^{\times(2\ell+1)}\rangle)},g_{\hat{\sigma}}^{\hat{\gamma}}]&\upto{d^{(2(\ell+1))}}\hat{\epsilon}\sum_{j=1}^{n}\x{\iota_j}{\hat{\gamma}_{\ell+1}^{(2\ell+1)}(\langle k^{\times(2\ell+1)}\rangle)\circ\hat{\gamma}^\dag}g_{\sigma}^{\hat{\gamma}_{\ell+1}^{(2\ell+1)}(\langle k^{\times(2\ell+1)}\rangle)+\hat{\gamma}-\tau_j}\\
                &\qquad+\hat{\epsilon}'\sum_{j=1}^{n}\x{\iota_j}{\hat{\gamma}_{\ell+1}^{(2\ell+1)}(\langle k^{\times(2\ell+1)}\rangle)\circ\hat{\gamma}}g_{\sigma}^{\Theta(\hat{\gamma}_{\ell+1}^{(2\ell+1)}(\langle k^{\times(2\ell+1)}\rangle)+\hat{\gamma}^\dag)-\tau_j},
            \end{align*}       
            and this commutator is part of the expansion of $u^{(2(\ell+1))}$. (Note that we used the fact that $\hat{\sigma}\in\{\pm\}$ and therefore $(-\hat{\sigma})^{2\ell+1}=-\hat{\sigma}$.) Here, we need to compute $\Theta(\hat{\gamma}_{\ell+1}^{(2\ell+1)}(\langle k^{\times(2\ell+1)}\rangle)+\hat{\gamma}^\dag)-\tau_k=\Theta(\gamma^\dag+(\ell+1)(\hat{\gamma}+\hat{\gamma}^\dag)-(2\ell+1)\tau_k)-\tau_k=\gamma+(\ell+1)(\hat{\gamma}+\hat{\gamma}^\dag)-2(\ell+1)\tau_k=\gamma_{\ell+1}^{(2(\ell+1))}(\langle k^{\times2(\ell+1)}\rangle)$, which shows that $u^{(2(\ell+1))}$ contains at least one generator with the desired multi-index $\gamma_{\ell+1}^{(2(\ell+1))}(\langle k^{\times2(\ell+1)}\rangle)$. Moreover, this generator has a prefactor of the form $\epsilon \hat{C}_{\ell+1}^{(2\ell+1)}(\langle k^{\times (2\ell+1)}\rangle) \x{\iota_k}{\hat{\gamma}_{\ell+1}^{(2\ell+1)}(\langle k^{\times(2\ell+1)}\rangle)\circ\hat{\gamma}} $ with $\epsilon\in\{\pm\}$. To show that this prefactor does not vanish, one computes $\x{\iota_k}{(\gamma^\dag+\hat{\gamma}+\ell(\hat{\gamma}+\hat{\gamma}^\dag)-(2\ell+1)\tau_k)\circ\hat{\gamma}}=\x{\iota_k}{\gamma^\dag\circ\hat{\gamma}}+(\ell+1)\x{\iota_k}{\hat{\gamma}\circ\hat{\gamma}}-(2\ell+1)\x{\iota_k}{\hat{\gamma}}=4(\ell+1)-2(2\ell+1)=2\neq 0$.
            The observation $\x{\iota_k}{(\gamma^\dag+\hat{\gamma}+\ell(\hat{\gamma}+\hat{\gamma}^\dag)-(2\ell+1)\tau_k)\circ\hat{\gamma}}\neq0$ is indeed correct, since $\x{\iota_k}{\gamma^\dag\circ\hat{\gamma}}=0$, $\x{\iota_k}{\hat{\gamma}}=\hat{\alpha}_k=2$, and $\x{\iota_k}{\hat{\gamma}\circ\hat{\gamma}}=\hat{\alpha}_k^2=4$. Thus, in the expansion of $u^{(2(\ell+1))}$ there exists at least one generator satisfying the necessary requirements, i.e., having the multi-index $\gamma_{\ell+1}^{(2(\ell+1))}(\langle k^{\times2(\ell+1)}\rangle)$ and a non-vanishing prefactor. An application of Procedure~\ref{algo:check:uniqueness} furthermore shows that there exists no other generator in the expansion of $u^{(2(\ell+1))}$ with the same multi-index.
            
            Before proceeding, we briefly comment on the application of Procedure~\ref{algo:check:uniqueness}. In the last step, one considers, for example, equation~\eqref{eqn:alg:unique:mindex:b} with $p_*=\ell$ and $S^{(2\ell+1)}\cup\langle j\rangle=\langle k^{\times2(\ell+1)}\rangle$. This yields $p=\ell+1$ and would imply the existence of a generator in the expansion of $u^{(2\ell+1)}$ with multi-index $\gamma_{\ell+1}^{(2\ell+1)}(\langle k^{\times(2\ell+1)}\rangle)=\gamma+(\ell+1)\hat{\gamma}+\ell\hat{\gamma}^\dag-(2\ell+1)\tau_k$ or, in terms of Procedure~\ref{algo:check:uniqueness}, the existence of such a multi-index in the set $M^{(2\ell+1)}$. This, however, can never occur since it would imply $(\beta_{\ell+1}^{(2\ell+1)}(\langle k^{\times(2\ell+1)}\rangle))_k=\beta_k+(\ell+1)\hat{\beta}_k+\ell\hat{\alpha}_k-(2\ell+1)=-1$, which is not possible since all $\alpha-$ or $\beta-$coefficients of any multi-index must be positive or zero.

            Next, we apply Theorem~\ref{important:two:generator:general:commutator}, which allows us to recognize that
            \begin{align*}
                [g_{\sigma}^{\gamma_{\ell+1}^{2(\ell+1)}(\langle k^{\times2(\ell+1)}\rangle)},g_{\hat{\sigma}}^{\hat{\gamma}}]&\upto{d^{(2(\ell+1)+1)}}\hat{\epsilon}\sum_{j=1}^{n}\x{\iota_j}{\gamma_{\ell+1}^{2(\ell+1)}(\langle k^{\times2(\ell+1)}\rangle)\circ\hat{\gamma}^\dag}g_{-\sigma\hat{\sigma}}^{\gamma_{\ell+1}^{2(\ell+1)}(\langle k^{\times2(\ell+1)}\rangle)+\hat{\gamma}-\tau_j}\\
                &\qquad+\hat{\epsilon}'\sum_{j=1}^{n}\x{\iota_j}{\gamma_{\ell+1}^{2(\ell+1)}(\langle k^{\times2(\ell+1)}\rangle)\circ\hat{\gamma}}g_{-\sigma\hat{\sigma}}^{\Theta(\gamma_{\ell+1}^{2(\ell+1)}(\langle k^{\times2(\ell+1)}\rangle)+\hat{\gamma}^\dag)-\tau_j}.
            \end{align*}
            One now needs to compute $\Theta(\gamma_{\ell+1}^{(2(\ell+1))}(\langle k^{\times2(\ell+1)}\rangle)+\hat{\gamma}^\dag)-\tau_k=\Theta(\gamma+(\ell+1)(\hat{\gamma}+\hat{\gamma}^\dag)-2(\ell+1)\tau_k+\hat{\gamma}^\dag)-\tau_k=\gamma^\dag+\hat{\gamma}+(\ell+1)(\hat{\gamma}+\hat{\gamma}^\dag)-(2(\ell+1)+1)\tau_k=\hat{\gamma}_{\ell+2}^{(2(\ell+1)+1)}(\langle k^{\times(2(\ell+1)+1)}\rangle)$, which confirms that in the expansion of $u^{(2(\ell+1)+1)}$, there exists at least one generator with the desired multi-index $\hat{\gamma}_{\ell+2}^{(2(\ell+1)+1)}(\langle k^{\times(2(\ell+1)+1)}\rangle)$. To establish that the corresponding prefactor does not vanish, one computes, as before, $\x{\iota_k}{(\gamma+(\ell+1)(\hat{\gamma}+\hat{\gamma}^\dag)-2(\ell+1)\tau_k)\circ\hat{\gamma}}=\x{\iota_k}{\gamma\circ\hat{\gamma}}+(\ell+1)\x{\iota_k}{\hat{\gamma}\circ\hat{\gamma}}-2(\ell+1)\x{\iota_k}{\hat{\gamma}}=2>0$. This is correct, since $\x{\iota_k}{\gamma\circ\hat{\gamma}}=\hat{\alpha}_k=2$, $\x{\iota_k}{\hat{\gamma}}=\hat{\alpha}_k=2$, and $\x{\iota_k}{\hat{\gamma}\circ\hat{\gamma}}=\hat{\alpha}_k^2=4$. Thus, the expansion of $u^{(2(\ell+1)+1)}$ contains at least one generator with the desired multi-index and a non-vanishing prefactor. To show that this generator is unique in the expansion of $u^{(2(\ell+1)+1)}$ one employs Procedure~\ref{algo:check:uniqueness}, which concludes the proof by induction.

            All together, this allows us to conclude that $\deg(u^{(\ell)})=d^{(\ell)}=|\gamma|+\ell(|\hat{\gamma}|-2)>d^{(\ell-1)}$ for all $\ell\in\N_{\geq1}$. Hence the degrees of the chain elements $u^{(\ell)}$ grow strictly monotonically, which implies that the Lie algebra $\g$ is infinite-dimensional.
        This concludes Case~\ref{case:quadratic-mixing:3}.
            \item\label{case:quadratic-mixing:4} One has $\hat{\alpha}_k= \hat{\alpha}_{k'}\geq 3$ and $\hat{\beta}_k=0=\hat{\beta}_{k'}$:
            Here, we construct a generic Commutator Chain, similar to the one constructed in Case~\ref{case:quadratic-squeezing:4}. We start again with some preliminary computations. First, we recall that both $g_+^{\gamma}\in\g$ and $g_-^{\gamma}\in\g$. Now, we calculate
            \begin{align*}
                h^{(1)}_{\sigma}=[g_{\sigma}^{\gamma},g_{\hat{\sigma}}^{\hat{\gamma}}]&\upto{f^{(0)}}\hat{\epsilon}_{\sigma}\sum_{j=1}^{n}\x{\iota_j}{\gamma\circ\hat{\gamma}^\dag}g_{-\sigma\hat{\sigma}}^{\gamma+\hat{\gamma}-\tau_j}+\hat{\epsilon}'_{\sigma}\sum_{j=1}^{n}\x{\iota_j}{\gamma\circ\hat{\gamma}}g_{-\sigma\hat{\sigma}}^{\Theta(\gamma+\hat{\gamma}^\dag)-\tau_j}\\
                &=-\hat{\alpha}_k\left(\hat{\epsilon}_{\sigma}g_{-\sigma\hat{\sigma}}^{\gamma+\hat{\gamma}-\tau_{k'}}-\hat{\epsilon}'_{\sigma}g_{-\sigma\hat{\sigma}}^{\gamma^\dag+\hat{\gamma}-\tau_k}\right),
            \end{align*}
            where we used Theorem~\ref{important:two:generator:general:commutator},
            together with  $\x{\iota_k}{\gamma\circ\hat{\gamma}^\dag}=0=\x{\iota_{k'}}{\gamma\circ\hat{\gamma}}$, $\x{\iota_k}{\gamma\circ\hat{\gamma}}=\hat{\alpha}_k=-\x{\iota_{k'}}{\gamma\circ\hat{\gamma}^\dag}$, and defined $f^{(0)}:=|\hat{\gamma}|+|\gamma|-2$. Note that, when comparing this result with the corresponding expression in Case~\ref{case:quadratic-squeezing:4}, one here finds a difference in the sign of the first term.
    
            We then notice that the expansion of $h^{(1)}_{\sigma}$ contains only generators with multi-indices of the form $\gamma+0(\gamma+\gamma^\dag)+\hat{\gamma}+(1-1)\hat{\gamma}^\dag-\tau_{k'}$ and $\gamma^\dag+0(\gamma+\gamma^\dag)+\hat{\gamma}+(1-1)\hat{\gamma}^\dag-\tau_k$. These are clearly unique, i.e., pairwise distinct.
    
            Next, we use Lemma~\ref{Lemma:Commutator:Equivalence:Help:2} to compute
            \begin{align*}
                [h^{(1)}_+,h_-^{(1)}]&\upto{f^{(1)}}\hat{\epsilon}_+\hat{\epsilon}_-\hat{\alpha}_k^2[g_{-\hat{\sigma}}^{\gamma+\hat{\gamma}-\tau_{k'}},g_{\hat{\sigma}}^{\gamma+\hat{\gamma}-\tau_{k'}}]-\hat{\epsilon}_+\hat{\epsilon}_-'\hat{\alpha}_k^2[g_{-\hat{\sigma}}^{\gamma+\hat{\gamma}-\tau_{k'}},g_{\hat{\sigma}}^{\gamma^\dag+\hat{\gamma}-\tau_k}]\\
                &\qquad-\hat{\epsilon}_+'\hat{\epsilon}_-\hat{\alpha}_k^2[g_{-\hat{\sigma}}^{\gamma^\dag+\hat{\gamma}-\tau_k},g_{\hat{\sigma}}^{\gamma+\hat{\gamma}-\tau_{k'}}]+\hat{\epsilon}_+'\hat{\epsilon}_-'\hat{\alpha}_k^2[g_{-\hat{\sigma}}^{\gamma^\dag+\hat{\gamma}-\tau_k},g_{\hat{\sigma}}^{\gamma^\dag+\hat{\gamma}-\tau_k}].
            \end{align*}
            In turn, this prompts us to compute
            \begin{align*}
                [g_{-\hat{\sigma}}^{\gamma'},g_{\hat{\sigma}}^{\gamma''}]\upto{f^{(1)}}\hat{\epsilon}\sum_{j=1}^{n}\x{\iota_j}{\gamma'\circ\gamma''{}^\dag}g_+^{\gamma'+\gamma''-\tau_j}+\hat{\epsilon}'\sum_{j=1}^{n}\x{\iota_j}{\gamma'\circ\gamma''}g_+^{\Theta(\gamma'+\gamma''{}^\dag)-\tau_j},
            \end{align*}
            for $\gamma',\gamma''\in\{\gamma+\hat{\gamma}-\tau_{k'},\gamma^\dag+\hat{\gamma}-\tau_{k}\}$, where we defined $f^{(1)}:=2|\hat{\gamma}|+2|\gamma|-6$. Here, Theorem~\ref{important:two:generator:general:commutator} is used again. Proposition~\ref{complementary:elements:first} now requires that $\x{\vec{X}}{\gamma'''}=0$ holds for all $\gamma'''\in\{\gamma'+\gamma
            ''-\tau_j,\Theta(\gamma'+\gamma''{}^\dag)-\tau_j\,:\,j\in\{1,\ldots,n\},\,\gamma',\gamma''\in\{\gamma+\hat{\gamma}-\tau_{k'},\gamma^\dag+\hat{\gamma}-\tau_{k}\}\}$ except in those cases where the corresponding prefactor in the expansions above vanishes. One computes exhaustively:
            \begin{align*}
                \x{\vec{X}}{2\gamma+2\hat{\gamma}-\tau(S)}&=2\x{\vec{X}}{\gamma}\neq0,\;&\;\x{\vec{X}}{2\gamma+\hat{\gamma}+\hat{\gamma}^\dag-\tau(S)}&=2\x{\vec{X}}{\gamma}\neq0,\\
                \x{\vec{X}}{2\gamma+2\hat{\gamma}^\dag-\tau(S)}&=2\x{\vec{X}}{\gamma}\neq0,\;&\;\x{\vec{X}}{2\gamma^\dag+2\hat{\gamma}-\tau(S)}&=-2\x{\vec{X}}{\gamma}\neq0,\\
                \x{\vec{X}}{\gamma+\gamma^\dag+2\hat{\gamma}-\tau(S)}&=0,\;&\;\x{\vec{X}}{\gamma+\gamma^\dag+\hat{\gamma}+\hat{\gamma}^\dag-\tau(S)}&=0,
            \end{align*}
            where $S=\langle j_1,j_2,j_3\rangle$. Thus, one obtains
            \begin{align*}
                [h^{(1)}_+,h_-^{(1)}]&\upto{f^{(1)}}\hat{\epsilon}_+\hat{\epsilon}_-\tilde{\epsilon}_1\hat{\alpha}_k^2\sum_{j=1}^{n}\x{\iota_j}{(\gamma+\hat{\gamma}-\tau_{k'})\circ(\gamma+\hat{\gamma}-\tau_{k'})}g_+^{\gamma+\gamma^\dag+\hat{\gamma}+\hat{\gamma}^\dag-\tau(\langle k'{}^{\times2},j\rangle)}\\
                &\qquad-\hat{\epsilon}_+\hat{\epsilon}_-'\tilde{\epsilon}_2\hat{\alpha}_k^2\sum_{j=1}^{n}\x{\iota_j}{(\gamma+\hat{\gamma}-\tau_{k'})\circ(\gamma^\dag+\hat{\gamma}-\tau_k)^\dag}g_+^{\gamma+\gamma^\dag+2\hat{\gamma}-\tau(\langle k,k',j\rangle)}\\
                &\qquad-\hat{\epsilon}_+'\hat{\epsilon}_-\tilde{\epsilon}_3\hat{\alpha}_k^2\sum_{j=1}^{n}\x{\iota_j}{(\gamma^\dag+\hat{\gamma}-\tau_k)\circ(\gamma+\hat{\gamma}-\tau_{k'})^\dag}g_+^{\gamma+\gamma^\dag+2\hat{\gamma}-\tau(\langle k,k',j\rangle)}\\
                &\qquad+\hat{\epsilon}_+'\hat{\epsilon}_-'\tilde{\epsilon}_4\hat{\alpha}_k^2\sum_{j=1}^{n}\x{\iota_j}{(\gamma^\dag+\hat{\gamma}-\tau_k)\circ(\gamma^\dag+\hat{\gamma}-\tau_k)}g_+^{\gamma+\gamma^\dag+\hat{\gamma}+\hat{\gamma}^\dag-\tau(\langle k^{\times 2},j\rangle)},
            \end{align*}
            where the only generators in the expansion of $[h^{(1)}_+,h_-^{(1)}]$ of highest degree that can potentially have a non-vanishing prefactor have multi-indices of the form $\gamma+\gamma^\dag+2\hat{\gamma}+(2-2)\hat{\gamma}^\dag-\tau(U^{(1)})$ or $\gamma+\gamma^\dag+\hat{\gamma}+(2-1)\hat{\gamma}^\dag-\tau(U^{(1)})$.
            We therefore need to compute
            \begin{align*}
                \x{\iota_j}{(\gamma+\hat{\gamma}-\tau_{k'})\circ(\gamma+\hat{\gamma}-\tau_{k'})}&=(\hat{\alpha}_k+1)^2\delta_{jk}+(\hat{\alpha}_k-1)^2\delta_{jk'}+\x{\iota_j}{\hat{\gamma}\circ\hat{\gamma}}(1-\delta_{jk}-\delta_{jk'}),\\
                \x{\iota_j}{(\gamma^\dag+\hat{\gamma}-\tau_k)\circ(\gamma^\dag+\hat{\gamma}-\tau_k)}&=(\hat{\alpha}_k-1)^2\delta_{jk}+(\hat{\alpha}_k+1)^2\delta_{jk'}+\x{\iota_j}{\hat{\gamma}\circ\hat{\gamma}}(1-\delta_{jk}-\delta_{jk'}),\\
                \x{\iota_j}{(\gamma+\hat{\gamma}-\tau_{k'})\circ(\gamma^\dag+\hat{\gamma}-\tau_k)^\dag}&=\x{\iota_j}{(\gamma^\dag+\hat{\gamma}-\tau_k)\circ(\gamma+\hat{\gamma}-\tau_{k'})^\dag}=0.
            \end{align*}
            This allows us to conclude that
            \begin{align*}
                [h_+^{(1)},h_-^{(1)}]&\upto{f^{(1)}}\hat{\epsilon}_+\hat{\epsilon}_-\tilde{\epsilon}_1\hat{\alpha}_k^2\sum_{j=1}^{n}\x{\iota_j}{(\gamma+\hat{\gamma}-\tau_{k'})\circ(\gamma+\hat{\gamma}-\tau_{k'})}g_+^{\gamma+\gamma^\dag+\hat{\gamma}+\hat{\gamma}^\dag-\tau(\langle k'{}^{\times2},j\rangle)}\\
                &\qquad+\hat{\epsilon}_+'\hat{\epsilon}_-'\tilde{\epsilon}_4\hat{\alpha}_k^2\sum_{j=1}^{n}\x{\iota_j}{(\gamma^\dag+\hat{\gamma}-\tau_k)\circ(\gamma^\dag+\hat{\gamma}-\tau_k)}g_+^{\gamma+\gamma^\dag+\hat{\gamma}+\hat{\gamma}^\dag-\tau(\langle k^{\times 2},j\rangle)},
            \end{align*}
            where the generators in the expansion above with multi-indices $\gamma+\gamma^\dag+\hat{\gamma}+\hat{\gamma}^\dag-3\tau_k$ and $\gamma+\gamma^\dag+\hat{\gamma}+\hat{\gamma}^\dag-3\tau_{k'}$, respectively, are clearly unique and have a non-vanishing prefactor, since $\hat{\alpha}_k\geq 3$ and therefore $(\hat{\alpha}_k-1)^2\neq 0$. For convenience, one defines again  $\tilde{\gamma}:=\gamma+\gamma^\dag+\hat{\gamma}+\hat{\gamma}^\dag-2\tau_k$, $\tilde{\gamma}':=\gamma+\gamma^\dag+\hat{\gamma}+\hat{\gamma}^\dag-2\tau_{k'}$, and $s:=[h_+^{(1)},h_-^{(1)}]$.

            We now create a generic Commutator Chain with seed element $u^{(0)}=g_{\hat{\sigma}}^{\hat{\gamma}}$ and auxiliary sequence $s^{(\ell)}\equiv s$ for all $\ell\in\Np{}$. We now show that the chain elements $u^{(\ell)}$ will be of the form
            \begin{align}\label{eqn:chain:elements:missing:case:modemixing}
                u^{(\ell)}\upto{d^{(\ell)}}\sum_{p\in \mathcal{P}^{(\ell)}}\sum_{S^{(\ell)}}C_{p}^{(\ell)}(S^{(\ell)})g_{(-1)^\ell\hat{\sigma}}^{\hat{\gamma}+p\tilde{\gamma}+(\ell-p)\tilde{\gamma}'-\tau(S^{(\ell)})},
            \end{align}
            where $d^{(\ell)}=|\hat{\gamma}|+2\ell(|\hat{\gamma}|-2)$, $\mathcal{P}^{(\ell)}$ are appropriate index sets, and $S^{(\ell)}$ are appropriate multisets. Furthermore, one has  $C_\ell^{(\ell)}(\langle k^{\times{2\ell}}\rangle)\neq0$ for all $\ell\in\Np{}$. For later convenience, we define $\gamma_p^{(\ell)}(S^{(\ell)}):=\hat{\gamma}+p\tilde{\gamma}+(\ell-p)\tilde{\gamma}'-\tau(S^{(\ell)})$.

            We begin with the base case $\ell=1$ and compute
            \begin{align*}
                u^{(1)}&=[g_{\hat{\sigma}}^{\hat{\gamma}},s]\upto{d^{(1)}}\sum_{j=1}^{n}c_j'[g_{\hat{\sigma}}^{\hat{\gamma}},g_+^{\tilde{\gamma}'-\tau_j}]+\sum_{j=1}^{n}c_j[g_{\hat{\sigma}}^{\hat{\gamma}},g_+^{\tilde{\gamma}-\tau_j}]\\
                &\upto{d^{(1)}}2\sum_{j_1,j_2=1}^{n}c_{j_1}'\hat{\epsilon}_{j_2}'\x{\iota_{j_2}}{\hat{\gamma}\circ(\tilde{\gamma}'-\tau_{j_1})}g_{-\hat{\sigma}}^{\hat{\gamma}+\tilde{\gamma}'-\tau_{j_1}-\tau_{j_2}}+2\sum_{j_1,j_2=1}^{n}c_{j_1}\hat{\epsilon}_{j_2}\x{\iota_{j_2}}{\hat{\gamma}\circ(\tilde{\gamma}-\tau_{j_1})}g_{-\hat{\sigma}}^{\hat{\gamma}+\tilde{\gamma}-\tau_{j_1}-\tau_{j_2}},
            \end{align*}
            where we used Lemma~\ref{Lemma:Commutator:Equivalence:Help:2} and Theorem~\ref{important:two:generator:general:commutator}, and where $d^{(1)}=|\hat{\gamma}|+2|\gamma|+2|\hat{\gamma}|-8=|\hat{\gamma}|+2(|\hat{\gamma}|-2)$, as desired. Next, we compute
            \begin{align*}
                \x{\iota_k}{\hat{\gamma}\circ(\tilde{\gamma}-\tau_k)}&=\x{\iota_k}{\hat{\gamma}\circ(\gamma+\gamma^\dag+\hat{\gamma}+\hat{\gamma}^\dag-3\tau_k)}=\hat{\alpha}_k(\hat{\alpha}_k-2)>0,
            \end{align*}
            since $\hat{\alpha}_k\geq 3$. Thus, in the expansion of $u^{(1)}$ there exists a generator with multi-index $\gamma_1^{(1)}(\langle k^{\times2}\rangle)=\hat{\gamma}+\tilde{\gamma}-2\tau_k$ and a non-vanishing prefactor $C_1^{(1)}(\langle k^{\times 2}\rangle)=2c_k\hat{\epsilon}_k\x{\iota_k}{\hat{\gamma}\circ(\tilde{\gamma}-\tau_k)}$. Notice that $\gamma^{(1)}_1(\langle k^{\times2}\rangle)\in\Np{2n}\setminus\N_{=}^{2n}$, since $\hat{\alpha}_k\geq 3$ and consequently $(\alpha_1^{(1)}(\langle k^{\times2}\rangle))_k=2\hat{\alpha}_k-3>\hat{\alpha}_k-3\geq 0$ and $(\beta_1^{(1)}(\langle k^{\times2}\rangle))_k=\hat{\alpha}_k-3\geq0$. It remains to check whether this generator is unique. Following Procedure~\ref{algo:check:uniqueness}, we must therefore consider the two equations
            \begin{align*}
                \hat{\gamma}+\tilde{\gamma}-2\tau_k&=\gamma+\gamma^\dag+2\hat{\gamma}+\hat{\gamma}^\dag-4\tau_k=\hat{\gamma}+\tilde{\gamma}-\tau_{j_1}-\tau_{j_2}=\gamma+\gamma^\dag+2\hat{\gamma}+\hat{\gamma}^\dag-\tau(\langle k^{\times2},j_1,j_2\rangle),\\
                \hat{\gamma}+\tilde{\gamma}-2\tau_k&=\gamma+\gamma^\dag+2\hat{\gamma}+\hat{\gamma}^\dag-4\tau_k=\hat{\gamma}+\tilde{\gamma}'-\tau_{j_1}-\tau_{j_2}=\gamma+\gamma^\dag+2\hat{\gamma}+\hat{\gamma}^\dag-\tau(\langle k'{}^{\times2},j_1,j_2\rangle).
            \end{align*}
            The first equation reduces to $4\tau_k=\tau(\langle k^{\times2},j_1,j_2\rangle)$ and consequently $j_1=j_2=k$, which is only possible when considering the same initial generator. The second equation implies $4\tau_k=\tau(\langle k'{}^{\times2},j_1,j_2\rangle)$, which can never be satisfied since $k\neq k'$. This completes the analysis of the base case.

            We can now move on to the induction step and assume that $u^{(\ell)}$ is of the form~\eqref{eqn:chain:elements:missing:case:modemixing}. We begin by calculating
            \begin{align*}
                u^{(\ell+1)}=[u^{(\ell)},s]&\upto{d^{(\ell+1)}}\sum_{\substack{1\le j\le n\\p\in\mathcal{P}^{(\ell)}}}\sum_{S^{(\ell)}}c_{j}'C_{p}^{(\ell)}(S^{(\ell)})[g_{(-1)^\ell\hat{\sigma}}^{\gamma_{p}^{(\ell)}(S^{(\ell)})},g_+^{\tilde{\gamma}'-\tau_{j}}]+\sum_{\substack{1\le j\le n\\p\in\mathcal{P}^{(\ell)}}}\sum_{S^{(\ell)}}c_{j}C_{p}^{(\ell)}(S^{(\ell)})[g_{(-1)^\ell\hat{\sigma}}^{\gamma_{p}^{(\ell)}(S^{(\ell)})},g_+^{\tilde{\gamma}-\tau_{j}}],
            \end{align*}
            where we used, as before, Lemma~\ref{Lemma:Commutator:Equivalence:Help:3} and Theorem~\ref{important:two:generator:general:commutator}. Furthermore, we have
            \begin{align*}
                [g_{(-1)^\ell\hat{\sigma}}^{\gamma_{p}^{(\ell)}(S^{(\ell)})},g_+^{\tilde{\gamma}'-\tau_{j}}]&\upto{d^{(\ell+1)}}2\hat{\epsilon}_1\sum_{j_2=1}^{n}\x{\iota_{j_2}}{\gamma_{p}^{(\ell)}(S^{(\ell)})\circ(\tilde{\gamma}'-\tau_{j})}g_{(-1)^{\ell+1}\hat{\sigma}}^{\tilde{\gamma}'+\gamma_p^{(\ell)}(S^{(\ell)})-\tau(\langle j,j_2\rangle)},\\
                [g_{(-1)^\ell\hat{\sigma}}^{\gamma_{p}^{(\ell)}(S^{(\ell)})},g_+^{\tilde{\gamma}-\tau_{j}}]&\upto{d^{(\ell+1)}}2\hat{\epsilon}_2\sum_{j_2=1}^{n}\x{\iota_{j_2}}{\gamma_{p}^{(\ell)}(S^{(\ell)})\circ(\tilde{\gamma}-\tau_{j})}g_{(-1)^{\ell+1}\hat{\sigma}}^{\tilde{\gamma}+\gamma_p^{(\ell)}(S^{(\ell)})-\tau(\langle j,j_2\rangle)}.
            \end{align*}
            It is clear that the multi-indices in these expressions are of the desired form. By the induction hypothesis, the expansion of $u^{(\ell)}$ contains a generator with multi-index $\gamma_\ell^{(\ell)}(\langle k^{\times2\ell}\rangle)$ and a non-vanishing prefactor $C_\ell^{(\ell)}(\langle k^{\times 2\ell}\rangle)$. From the expansion of $u^{(\ell+1)}$, written above, this element clearly contains a generator with multi-index $\gamma_{\ell+1}^{(\ell+1)}(\langle k^{\times2(\ell+1)}\rangle)=\gamma_\ell^{(\ell)}(\langle k^{\times2\ell}\rangle)+\tilde{\gamma}-2\tau_k$. To verify that this generator has no vanishing prefactor, we compute
            \begin{align*}
                \x{\iota_k}{\gamma_\ell^{(\ell)}(\langle k^{\times2\ell}\rangle)\circ(\tilde{\gamma}-\tau_k)}=(\hat{\alpha}_k-2)\x{\iota_k}{\gamma_\ell^{(\ell)}(\langle k^{\times2\ell}\rangle)}=(\hat{\alpha}_k-2)\x{\iota_k}{\hat{\gamma}}=\hat{\alpha}_k(\hat{\alpha}_k-2)>0.
            \end{align*}
            Thus, in the expansion of $u^{(\ell+1)}$ there exists at least one generator with the multi-index
            $$
                \gamma_{\ell+1}^{(\ell+1)}(\langle k^{\times2(\ell+1)}\rangle)=\hat{\gamma}+(\ell+1)\tilde{\gamma}-2(\ell+1)\tau_k,
            $$
            which, by virtue of the same argument as before, lies in $\Np{2n}\setminus\N_{=}^{2n}$. We must now check whether this generator has a unique multi-index. According to Procedure~\ref{algo:check:uniqueness}, we need to consider the following equalities
            \begin{align*}
                \tilde{\gamma}+\gamma_\ell^{(\ell)}(\langle k^{\times2\ell}\rangle)-2\tau_k&=\hat{\gamma}+(\ell+1)(\gamma+\gamma^\dag+\hat{\gamma}+\hat{\gamma}^\dag)-4(\ell+1)\tau_k=\tilde{\gamma}+\gamma_p^{(\ell)}(S^{(\ell)})-\tau(\langle j,j_2\rangle)\\
                &=\hat{\gamma}+(p+1)\tilde{\gamma}+(\ell-p)\tilde{\gamma}'-\tau(S^{(\ell)}\cup\langle j,j_2\rangle)\\
                &=\hat{\gamma}+(\ell+1)(\gamma+\gamma^\dag+\hat{\gamma}+\hat{\gamma}^\dag)-\tau(S^{(\ell)}\cup\langle k^{\times2(p+1)},k'{}^{\times2(\ell-p)},j,j_2\rangle),\\
                \tilde{\gamma}+\gamma_\ell^{(\ell)}(\langle k^{\times2\ell}\rangle)-2\tau_k&=\hat{\gamma}+(\ell+1)(\gamma+\gamma^\dag+\hat{\gamma}+\hat{\gamma}^\dag)-4(\ell+1)\tau_k=\tilde{\gamma}'+\gamma_p^{(\ell)}(S^{(\ell)})-\tau(\langle j,j_2\rangle)\\
                &=\hat{\gamma}+p\tilde{\gamma}+(\ell+1-p)\tilde{\gamma}'-\tau(S^{(\ell)}\cup\langle j,j_2\rangle)\\
                &=\hat{\gamma}+(\ell+1)(\gamma+\gamma^\dag+\hat{\gamma}+\hat{\gamma}^\dag)-\tau(S^{(\ell)}\cup\langle k^{\times2p},k'{}^{\times2(\ell+1-p)},j,j_2\rangle).
            \end{align*}
            Here, we can employ the same arguments as in the base case and are able to conclude that the generator in the expansion of $u^{(\ell+1)}$ with multi-index $\gamma_{\ell+1}^{(\ell+1)}(\langle k^{\times2(\ell+1)}\rangle)$ is unique. Furthermore, by the induction hypothesis we obtain that $C_{\ell+1}^{(\ell+1)}(\langle k^{\times2(\ell+1)}\rangle)=2\hat{\epsilon}_2c_k C_\ell^{(\ell)}(\langle k^{\times 2\ell}\rangle)\x{\iota_k}{\gamma_\ell^{(\ell)}(\langle k^{\times2\ell}\rangle)\circ(\tilde{\gamma}-\tau_k)}\neq0$.

            We have therefore shown that the Lie algebra $\g$ contains a chain of elements with strictly increasing degree, since $\deg(u^{(\ell+1)})=d^{(\ell+1)}=|\hat{\gamma}|+2(\ell+1)(|\hat{\gamma}|-2)>d^{(\ell)}=\deg(u^{(\ell)})$ and $|\hat{\gamma}|\geq 3$, rendering the  $\g$ infinite-dimensional.
        This concludes Case~\ref{case:quadratic-mixing:4}.
            \item\label{case:quadratic-mixing:5} One has $\hat{\alpha}_k=1=\hat{\alpha}_{k'}$ and $\hat{\beta}_{k'}=0=\hat{\beta}_k$. Analogously to Case~\ref{case:quadratic-squeezing:5}, we choose, without loss of generality, $k=1$ and $k'=2$ and compute
            \begin{align*}
                [g_{\sigma}^{\gamma},g_{\hat{\sigma}}^{\hat{\gamma}}]&=[\lambda_{\sigma}(a_1a_2^\dag+\sigma{}a_1^\dag a_2),\lambda_{\hat{\sigma}}(a_1a_2 r^\dag+\hat{\sigma} a_1^\dag a_2^\dag r)]\\
                &=-\lambda_{\sigma}\lambda_{\hat{\sigma}}(a_1^2r^\dag-\sigma\hat{\sigma}(a_1^\dag)^2r)-\lambda_\sigma\lambda_{\hat{\sigma}}\sigma(a_2^2 r^\dag-\sigma\hat{\sigma}(a_2^\dag)^2r)
                \upto{d^{(1)}}\hat{\epsilon}g_{-\sigma\hat{\sigma}}^{\hat{\gamma}+\gamma-\tau_2}+\hat{\epsilon}\sigma g_{-\sigma\hat{\sigma}}^{\hat{\gamma}+\gamma^\dag-\tau_1},
            \end{align*}
            where $d^{(1)}=|\hat{\gamma}|$, $\lambda_+:=i$, $\lambda_-:=1$, $r:=a^{\hat{\gamma}-(\iota_1+\iota_2,0)}$, and $\deg(r)\geq 1$. Note that the relation above is actually an equality but written as an equivalence relation for later convenience in the use of a proof by induction. We focus on the case $\sigma=+$, since $g_{\sigma}^{\gamma}\notin C_{\hat{A}_n}(X)$ and consequently, by virtue of Lemma~\ref{obvious:lemma:first}, $g_\pm^{\gamma}\in\g$. Next, recall that Theorem~\ref{important:two:generator:general:commutator}, especially equation~\eqref{generator:commutator:expression:sigma:minus:sigma}, implies
            \begin{align*}
                [g_{-\hat{\sigma}}^{\gamma'},g_{\hat{\sigma}}^{\gamma''}]\upto{d}\sum_{j=1}^{n}\x{\iota_j}{\gamma'\circ\gamma''{}^\dag}g_+^{\gamma'+\gamma''-\tau_j}+\hat{\sigma}\sum_{j=1}^{n}\x{\iota_j}{\gamma'\circ\gamma''}g_+^{\Theta(\gamma'+\gamma''{}^\dag)-\tau_j}
            \end{align*}
            for any two arbitrary multi-indices $\gamma',\gamma''\in\Np{2n}$. This allows us to compute
            \begin{align*}
                [[g_+^{\gamma},g_{\hat{\sigma}}^{\hat{\gamma}}],g_{\hat{\sigma}}^{\hat{\gamma}}]&\upto{d^{(2)}}\hat{\epsilon}[g_{-\hat{\sigma}}^{\hat{\gamma}+\gamma-\tau_2},g_{\hat{\sigma}}^{\hat{\gamma}}]+\hat{\epsilon}[g_{-\hat{\sigma}}^{\hat{\gamma}+\gamma^\dag-\tau_1},g_{\hat{\sigma}}^{\hat{\gamma}}]\\
                &\upto{d^{(2)}}\hat{\epsilon}\sum_{j=1}^{n}\x{\iota_j}{(\hat{\gamma}+\gamma-\tau_2)\circ\hat{\gamma}^\dag}g_+^{2\hat{\gamma}+\gamma-\tau_2-\tau_j}+\hat{\epsilon}\hat{\sigma}\sum_{j=1}^{n}\x{\iota_j}{(\hat{\gamma}+\gamma-\tau_2)\circ\hat{\gamma}}g_+^{\hat{\gamma}+\hat{\gamma}^\dag+\gamma-\tau_2-\tau_j}\\
                &\qquad+\hat{\epsilon}\sum_{j=1}^{n}\x{\iota_j}{(\hat{\gamma}+\gamma^\dag-\tau_1)\circ\hat{\gamma}^\dag}g_+^{2\hat{\gamma}+\gamma^\dag-\tau_1-\tau_j}+\hat{\epsilon}\hat{\sigma}\sum_{j=1}^{n}\x{\iota_j}{(\hat{\gamma}+\gamma^\dag-\tau_1)\circ\hat{\gamma}}g_+^{\hat{\gamma}+\hat{\gamma}^\dag+\gamma-\tau_1-\tau_j},
            \end{align*}
            where $d^{(2)}=|\gamma|+2(|\hat{\gamma}|-2)\geq d^{(1)}$.

            We continue by observing that $\x{\iota_1}{(\hat{\gamma}+\gamma-\tau_2)\circ\hat{\gamma}^\dag}=0=\x{\iota_2}{(\hat{\gamma}+\gamma-\tau_2)\circ\hat{\gamma}^\dag}$, $\x{\iota_1}{(\hat{\gamma}+\gamma^\dag-\tau_1)\circ\hat{\gamma}^\dag}=0=\x{\iota_2}{(\hat{\gamma}+\gamma^\dag-\tau_1)\circ\hat{\gamma}^\dag}$,  $\x{\iota_2}{(\hat{\gamma}+\gamma-\tau_2)\circ\hat{\gamma}}=0=\x{\iota_1}{(\hat{\gamma}+\gamma^\dag-\tau_1)\circ\hat{\gamma}}$,  and $\x{\iota_1}{(\hat{\gamma}+\gamma-\tau_2)\circ\hat{\gamma}}=2=\x{\iota_2}{(\hat{\gamma}+\gamma^\dag-\tau_1)\circ\hat{\gamma}}$. These relations can be verified by straightforward calculations. Thus, the only generators in the expansion above with multi-indices determined by multisets of the form $\langle k^{\times x},k'{}^{\times(2-x)}\rangle$ with $x\in\{0,1,2\}$ (i.e., multi-indices of the form $p\gamma+(1-p)\gamma^\dag+q\hat{\gamma}+(2-q)\hat{\gamma}^\dag-\tau(\langle j,j'\rangle)$ with $p\in\{0,1\}$, $q\in\{1,2\}$, and $j,j'\in\{k,k'\}$) is the generator $g_+^{\gamma+\hat{\gamma}+\hat{\gamma}^\dag-\tau(\langle k,k'\rangle)}$, which appears at least twice in the expression above. Application of Procedure~\ref{algo:check:uniqueness} guarantees that there exists no other generator in the expansion above with the same multi-index. Note furthermore that the prefactor of this generator is each time $2\hat{\sigma}\hat{\epsilon}$. Moreover, one has $\x{\iota_j}{(\gamma+\hat{\gamma}-\tau_2)\circ\hat{\gamma}^\dag}=\x{\iota_j}{\hat{\gamma}\circ\hat{\gamma}^\dag}=\x{\iota_j}{(\hat{\gamma}+\gamma^\dag-\tau_1)\circ\hat{\gamma}^\dag}=0$ for all $j\notin\{k,k'\}$, since $\tau_1$, $\tau_2$, and $\gamma$ are identically zero for each index other than $k=1,k'=2,n+k=n+1,n+k'=n+2$.
            Consequently, for later convenience, we can write the resulting expansion after combining all generators appearing multiple times as
\begin{align*}
    [[g_+^{\gamma},g_{\hat{\sigma}}^{\hat{\gamma}}],g_{\hat{\sigma}}^{\hat{\gamma}}]\upto{d^{(2)}} &\sum_{\substack{S^{(2)}=\langle j_1,j_2\rangle\\1\le j_1\le j_2\le n}}\sum_{p\in\mathcal{P}^{(2)}}C_p^{(2)}(S^{(2)})g_+^{\gamma+p\hat{\gamma}+(2-p)\hat{\gamma}^\dag-\tau(S^{(2)})}\\
    &+\sum_{T^{(2)}\in\emptyset}\sum_{q\in\mathcal{Q}^{(2)}}\hat{C}_q^{(2)}(T^{(2)})g_+^{\gamma^\dag+q\hat{\gamma}+(2-q)\hat{\gamma}^\dag-\tau(T^{(2)})},
\end{align*}
where $S^{(2)}\in\{\langle j_1,j_2\rangle:j_1,j_2\in\{1,\ldots,n\}\}$, $T^{(2)}\in\emptyset$, $P^{(2)}=\{1\}$, $Q^{(2)}=\emptyset$, and $C_p^{(2)}(S^{(2)})$ are appropriate prefactors. Note that $C_1^{(2)}(\langle k,k'\rangle)=4\hat{\sigma}\hat{\epsilon}\neq0$, and every other prefactor determined by the multiset $\langle k,k'\rangle$ vanishes, as does any generator with a multi-index determined by a multiset of the form $\langle k^{\times2}\rangle$ or $\langle k'{}^{\times2}\rangle$. However, generators with multi-indices determined by multisets $\langle j,j'\rangle$ with $j\notin\{k,k'\}$ or $j'\notin\{k,k'\}$ might not have a vanishing prefactor.

This allows us to formalize the following induction hypothesis. If one constructs the generic Commutator Chain with seed element $u^{(0)}=g_{+}^{\gamma}$ and auxiliary sequence $s^{(\ell)}\equiv g_{\hat{\sigma}}^{\hat{\gamma}}$ for all $\ell\in\Np{}$, then one has
\begin{align*}
    u^{(\ell)}\upto{d^{(\ell)}}\sum_{S^{(\ell)}}\sum_{p\in\mathcal{P}^{(\ell)}}C_p^{(\ell)}(S^{(\ell)})g_{(-\hat{\sigma})^\ell}^{\gamma_p^{(\ell)}(S^{(\ell)})}+\sum_{T^{(\ell)}}\sum_{q\in\mathcal{Q}^{(\ell)}}\hat{C}_q^{(\ell)}(T^{(\ell)})g_{(-\hat{\sigma})^\ell}^{\hat{\gamma}_q^{(\ell)}(T^{(\ell)})},
\end{align*}
where $d^{(\ell)}=2+\ell(|\hat{\gamma}|-2)$, $\gamma_p^{(\ell)}(S^{(\ell)})=\gamma+p\hat{\gamma}+(\ell-p)\hat{\gamma}^\dag-\tau(S^{(\ell)})$, $\hat{\gamma}_q^{(\ell)}(T^{(\ell)})=\gamma^\dag+q\hat{\gamma}+(\ell-q)\hat{\gamma}^\dag-\tau(T^{(\ell)})$, $S^{(\ell)}$, $T^{(\ell)}$ are appropriate multisets, and $\mathcal{P}^{(\ell)}$, $\mathcal{Q}^{(\ell)}$ are appropriate index sets such that $\gamma_p^{(\ell)}(S^{(\ell)})\geq(\gamma_p^{(\ell)}(S^{(\ell)}))^\dag$ and $\hat{\gamma}_q^{(\ell)}(T^{(\ell)})\geq (\hat{\gamma}_q^{(\ell)}(T^{(\ell)}))^\dag$.
Furthermore, for each even index $2\ell$, there exists exactly one generator in the expansion of $u^{(2\ell)}$ that has a multi-index of the form $\gamma_\ell^{(2\ell)}(\langle k^{\times\ell},k'{}^{\times \ell}\rangle)$ and a non-vanishing prefactor. Every other generator in the expansion of $u^{(2\ell)}$ has a multi-index determined by a multiset that contains at least one index $j\notin\{k,k'\}$.

The base case has already been shown by the considerations before, and we can now assume that all necessary conditions hold for even indices $2\ell$. Employing Lemma~\ref{Lemma:Commutator:Equivalence:Help:3} and Theorem~\ref{important:two:generator:general:commutator}, we compute {
\begin{align*}
    u^{(2\ell+1)}&=[u^{(2\ell)},g_{\hat{\sigma}}^{\hat{\gamma}}]\\
    &\upto{d^{(2\ell+1)}}\sum_{S^{(2\ell)}}\sum_{p\in\mathcal{P}^{(2\ell)}}C_p^{(2\ell)}(S^{(2\ell)})[g_+^{\gamma_p^{(2\ell)}(S^{(2\ell)})},g_{\hat{\sigma}}^{\hat{\gamma}}]+\sum_{T^{(2\ell)}}\sum_{q\in\mathcal{Q}^{(2\ell)}}\hat{C}_q^{(2\ell)}(T^{(2\ell)})[g_+^{\hat{\gamma}_q^{(2\ell)}(T^{(2\ell)})},g_{\hat{\sigma}}^{\hat{\gamma}}],
\end{align*}}\noindent
with{
\begin{align*}
    [g_+^{\gamma_p^{(2\ell)}(S^{(2\ell)})},g_{\hat{\sigma}}^{\hat{\gamma}}]&\upto{d^{(2\ell+1)}}\hat{\epsilon}\sum_{j=1}^{n}\x{\iota_j}{\gamma_p^{(2\ell)}(S^{(2\ell)})\circ\hat{\gamma}^\dag}g_{-\hat{\sigma}}^{\gamma_p^{(2\ell)}(S^{(2\ell)})+\hat{\gamma}-\tau_j}\\
    &\qquad+\hat{\epsilon}'\sum_{j=1}^{n}\x{\iota_j}{\gamma_p^{(2\ell)}(S^{(2\ell)})\circ\hat{\gamma}}g_{-\hat{\sigma}}^{\Theta(\gamma_p^{(2\ell)}(S^{(2\ell)})+\hat{\gamma}^\dag)-\tau_j},\\
    [g_+^{\hat{\gamma}_q^{(2\ell)}(T^{(2\ell)})},g_{\hat{\sigma}}^{\hat{\gamma}}]&\upto{d^{(2\ell+1)}}\hat{\epsilon}''\sum_{j=1}^{n}\x{\iota_j}{\hat{\gamma}_q^{(2\ell)}(T^{(2\ell)})\circ\hat{\gamma}^\dag}g_{-\hat{\sigma}}^{\hat{\gamma}_q^{(2\ell)}(T^{(2\ell)})+\hat{\gamma}-\tau_j}\\
    &\qquad+\hat{\epsilon}'''\sum_{j=1}^{n}\x{\iota_j}{\hat{\gamma}_q^{(2\ell)}(T^{(2\ell)})\circ\hat{\gamma}}g_{-\hat{\sigma}}^{\Theta(\hat{\gamma}_q^{(2\ell)}(T^{(2\ell)})+\hat{\gamma}^\dag)-\tau_j}.
\end{align*}}\noindent
Note that, by virtue of the signs specified in Theorem~\ref{important:two:generator:general:commutator}, one has $\hat{\epsilon}=\hat{\epsilon}''=-\hat{\sigma}$.
It is clear that the resulting multi-indices are of the desired form.

The induction hypothesis states that, in the expansion of $u^{(2\ell)}$, there exists exactly one generator with the multi-index $\gamma_\ell^{(2\ell)}(\langle k^{\times\ell},k'{}^{\times\ell}\rangle)=\gamma+\ell(\hat{\gamma}+\hat{\gamma}^\dag)-\ell(\tau_1+\tau_2)$ and a non-vanishing prefactor $C_\ell^{(2\ell)}(\langle k^{\times \ell},k'{}^{\times \ell}\rangle)$, while all other generators appearing in the expansion of $u^{(2\ell)}$ with non-vanishing prefactors are determined by multisets that contain at least one $j\notin\{k,k'\}$. Thus, we need to compute
\begin{align*}
    \x{\iota_1}{(\gamma+\ell\hat{\gamma}+\ell\hat{\gamma}^\dag-\ell(\tau_1+\tau_2))\circ\hat{\gamma}^\dag}&=\x{\iota_1}{\gamma\circ\hat{\gamma}^\dag}-\ell\x{\iota_1}{\hat{\gamma}\circ\hat{\gamma}}+\ell\x{\iota_1}{\hat{\gamma}}=0,\\
    \x{\iota_2}{(\gamma+\ell\hat{\gamma}+\ell\hat{\gamma}^\dag-\ell(\tau_1+\tau_2))\circ\hat{\gamma}^\dag}&=\x{\iota_2}{\gamma\circ\hat{\gamma}^\dag}-\ell\x{\iota_2}{\hat{\gamma}\circ\hat{\gamma}}+\ell\x{\iota_2}{\hat{\gamma}}=-1,\\
    \x{\iota_1}{(\gamma+\ell\hat{\gamma}+\ell\hat{\gamma}^\dag-\ell(\tau_1+\tau_2))\circ\hat{\gamma}}&=\x{\iota_1}{\gamma\circ\hat{\gamma}}+\ell\x{\iota_1}{\hat{\gamma}\circ\hat{\gamma}}-\ell\x{\iota_1}{\hat{\gamma}}=1,\\
    \x{\iota_2}{(\gamma+\ell\hat{\gamma}+\ell\hat{\gamma}^\dag-\ell(\tau_1+\tau_2))\circ\hat{\gamma}}&=\x{\iota_2}{\gamma\circ\hat{\gamma}}+\ell\x{\iota_2}{\hat{\gamma}\circ\hat{\gamma}}-\ell\x{\iota_2}{\hat{\gamma}}=0.
\end{align*}
Hence, in the expansion of $u^{(2\ell+1)}$ there exists exactly one generator with a multi-index determined by a multiset of the form $\langle k^{\times\ell},k'^{\times(\ell+1)}\rangle$, and one with a multi-index determined by a multiset of the form $\langle k^{\times(\ell+1)},k'^{\times\ell}\rangle$, respectively. These are the generators $g_{-\hat{\sigma}}^{\gamma+(\ell+1)\hat{\gamma}+\ell\hat{\gamma}^\dag-\ell\tau_1-(\ell+1)\tau_2}$ and $g_{-\hat{\sigma}}^{\gamma^\dag+(\ell+1)\hat{\gamma}+\ell\hat{\gamma}^\dag-(\ell+1)\tau_1-\ell\tau_2}$. The former has a prefactor of the form
$$
    -\hat{\epsilon}C_\ell^{(2\ell)}(\langle k^{\times\ell},k'{}^{\times\ell}\rangle)=\hat{\sigma} C_\ell^{(2\ell)}(\langle k^{\times\ell},k'{}^{\times\ell}\rangle),
$$
and the latter has a prefactor of the form $\hat{\epsilon}'C^{(2\ell)}_\ell(\langle k^{\times\ell},k'{}^{\times\ell}\rangle)$. Every other generator in the expansion of $u^{(2\ell+1)}$ has a multi-index that is determined by a multiset that contains at least one other index $j\notin\{k,k'\}$, if such a generator exists. Since $\gamma_\ell^{(2\ell)}(\langle k^{\times\ell},k'{}^{\times\ell}\rangle)+\hat{\gamma}^\dag< (\gamma_\ell^{(2\ell)}(\langle k^{\times\ell},k'{}^{\times\ell}\rangle)+\hat{\gamma}^\dag)^\dag$, one has, by virtue of the signs specified in Theorem~\ref{important:two:generator:general:commutator}, that $\hat{\epsilon}'=\hat{\sigma}=-\hat{\epsilon}$.
Application of Procedure~\ref{algo:check:uniqueness} guarantees that there exists no other generator in the expansion of $u^{(2\ell+1)}$ with multi-indices coinciding with $\gamma+(\ell+1)\hat{\gamma}+\ell\hat{\gamma}^\dag-\ell\tau_1-(\ell+1)\tau_2$ or $\gamma^\dag+(\ell+1)\hat{\gamma}+\ell\hat{\gamma}^\dag-(\ell+1)\tau_1-\ell\tau_2$ originating from a different generator than $g_+^{\gamma_\ell^{(2\ell)}(\langle k^{\times\ell},k'{}^{\times\ell}\rangle)}$ in the expansion of $u^{(2\ell)}$.

The next step is to compute the succeeding chain element $u^{(2(\ell+1))}$, using Lemma~\ref{Lemma:Commutator:Equivalence:Help:3} and Theorem~\ref{important:two:generator:general:commutator}:
\begin{align*}
    u^{(2(\ell+1))}=[u^{(2\ell+1)},g_{\hat{\sigma}}^{\hat{\gamma}}]&\upto{d^{(2(\ell+1))}}\sum_{S^{(2\ell+1)}}\sum_{p\in\mathcal{P}^{(2\ell+1)}}C_p^{(2\ell+1)}(S^{(2\ell+1)})[g_{-\hat{\sigma}}^{\gamma_p^{(2\ell+1)}(S^{(2\ell+1)})},g_{\hat{\sigma}}^{\hat{\gamma}}]\\
    &\qquad+\sum_{T^{(2\ell+1)}}\sum_{q\in\mathcal{Q}^{(2\ell+1)}}\hat{C}_q^{(2\ell+1)}(T^{(2\ell+1)})[g_{-\hat{\sigma}}^{\hat{\gamma}_q^{(2\ell+1)}(T^{(2\ell+1)})},g_{\hat{\sigma}}^{\hat{\gamma}}],
\end{align*}
where
\begin{align*}
    [g_{-\hat{\sigma}}^{\gamma_p^{(2\ell+1)}(S^{(2\ell+1)})},g_{\hat{\sigma}}^{\hat{\gamma}}]&\upto{d^{(2(\ell+1))}}\sum_{j=1}^{n}\x{\iota_j}{\gamma_p^{(2\ell+1)}(S^{(2\ell+1)})\circ\hat{\gamma}^\dag}g_+^{\gamma_p^{(2\ell+1)}(S^{(2\ell+1)})+\hat{\gamma}-\tau_j}\\
    &\qquad+\hat{\sigma}\sum_{j=1}^{n}\x{\iota_j}{\gamma_p^{(2\ell+1)}(S^{(2\ell+1)})\circ\hat{\gamma}}g_+^{\Theta(\gamma_p^{(2\ell+1)}(S^{(2\ell+1)})+\hat{\gamma}^\dag)-\tau_j},\\
    [g_{-\hat{\sigma}}^{\hat{\gamma}_q^{(2\ell+1)}(T^{(2\ell+1)})},g_{\hat{\sigma}}^{\hat{\gamma}}]&\upto{d^{(2(\ell+1))}}\sum_{j=1}^{n}\x{\iota_j}{\hat{\gamma}_q^{(2\ell+1)}(T^{(2\ell+1)})\circ\hat{\gamma}^\dag}g_+^{\hat{\gamma}_q^{(2\ell+1)}(T^{(2\ell+1)})+\hat{\gamma}-\tau_j}\\
    &\qquad+\hat{\sigma}\sum_{j=1}^{n}\x{\iota_j}{\hat{\gamma}_q^{(2\ell+1)}(T^{(2\ell+1)})\circ\hat{\gamma}}g_+^{\Theta(\hat{\gamma}_q^{(2\ell+1)}(T^{(2\ell+1)})+\hat{\gamma}^\dag)-\tau_j}.
\end{align*}
Here, the multi-indices are again of the desired form. Moreover, we know that, in the expansion of $u^{(2\ell+1)}$, there exist two distinct generators with non-vanishing prefactor that have multi-indices determined by multisets that solely contain the indices $k$ and $k'$. These are namely $g_{-\hat{\sigma}}^{\gamma_{\ell+1}^{(2\ell+1)}(\langle k^{\times\ell},k'{}^{\times(\ell+1)}\rangle)}$ and $g_{-\hat{\sigma}}^{\hat{\gamma}_{\ell+1}^{(2\ell+1)}(\langle k^{\times(\ell+1)},k'{}^{\times\ell}\rangle)}$. Every other generator with a non-vanishing prefactor is determined by a multi-index $\gamma_p^{(2\ell+1)}(S^{2\ell+1})$ with at least one index $j\in S^{2\ell+1}$, where $j\notin \{k,k'\}$. We can now compute the following terms explicitly:
\begin{align*}
    &[g_{-\hat{\sigma}}^{\gamma_{\ell+1}^{(2\ell+1)}(\langle k^{\times\ell},k'{}^{\times(\ell+1)}\rangle)},g_{\hat{\sigma}}^{\hat{\gamma}}]\\
    &\upto{d^{(2(\ell+1))}}\sum_{j=1}^{n}\x{\iota_j}{(\gamma+(\ell+1)\hat{\gamma}+\ell\hat{\gamma}^\dag-\ell\tau_1-(\ell+1)\tau_2)\circ\hat{\gamma}^\dag}g_+^{\gamma_{\ell+1}^{(2\ell+1)}(\langle k^{\times\ell},k'{}^{\times(\ell+1)}\rangle)+\hat{\gamma}-\tau_j}\\
    &\qquad+\hat{\sigma}\sum_{j=1}^{n}\x{\iota_j}{(\gamma+(\ell+1)\hat{\gamma}+\ell\hat{\gamma}^\dag-\ell\tau_1-(\ell+1)\tau_2)\circ\hat{\gamma}}g_+^{\Theta(\gamma_{\ell+1}^{(2\ell+1)}(\langle k^{\times\ell},k'{}^{\times(\ell+1)}\rangle)+\hat{\gamma}^\dag)-\tau_j},\\
    &[g_{-\hat{\sigma}}^{\hat{\gamma}_{\ell+1}^{(2\ell+1)}(\langle k^{\times(\ell+1)},k'{}^{\times\ell}\rangle)},g_{\hat{\sigma}}^{\hat{\gamma}}]\\
    &\upto{d^{(2(\ell+1))}}\sum_{j=1}^{n}\x{\iota_j}{(\gamma^\dag+(\ell+1)\hat{\gamma}+\ell\hat{\gamma}^\dag-(\ell+1)\tau_1-\ell\tau_2)\circ\hat{\gamma}^\dag}g_+^{\hat{\gamma}_{\ell+1}^{(2\ell+1)}(\langle k^{\times(\ell+1)},k'{}^{\times\ell}\rangle)+\hat{\gamma}-\tau_j}\\
    &\qquad+\hat{\sigma}\sum_{j=1}^{n}\x{\iota_j}{(\gamma^\dag+(\ell+1)\hat{\gamma}+\ell\hat{\gamma}^\dag-(\ell+1)\tau_1-\ell\tau_2)\circ\hat{\gamma}}g_+^{\Theta(\hat{\gamma}_{\ell+1}^{(2\ell+1)}(\langle k^{\times(\ell+1)},k'{}^{\times \ell}\rangle)+\hat{\gamma}^\dag)-\tau_j}.
\end{align*}\noindent
Since, we are only interested in generators with multi-indices determined by multisets that contain only the indices $k=1$ and $k'=2$, we need to compute the respective prefactors for the terms above. For this, we calculate
\begin{align*}
    \x{\iota_1}{(\gamma+(\ell+1)\hat{\gamma}+\ell\hat{\gamma}^\dag-\ell\tau_1-(\ell+1)\tau_2)\circ\hat{\gamma}^\dag}&=\x{\iota_1}{\gamma\circ\hat{\gamma}^\dag}-\ell\x{\iota_1}{\hat{\gamma}\circ\hat{\gamma}}+\ell\x{\iota_1}{\hat{\gamma}}=0,\\
    \x{\iota_2}{(\gamma+(\ell+1)\hat{\gamma}+\ell\hat{\gamma}^\dag-\ell\tau_1-(\ell+1)\tau_2)\circ\hat{\gamma}^\dag}&=\x{\iota_2}{\gamma\circ\hat{\gamma}^\dag}-\ell\x{\iota_2}{\hat{\gamma}\circ\hat{\gamma}}+(\ell+1)\x{\iota_2}{\hat{\gamma}}=0,\\
    \x{\iota_1}{(\gamma+(\ell+1)\hat{\gamma}+\ell\hat{\gamma}^\dag-\ell\tau_1-(\ell+1)\tau_2)\circ\hat{\gamma}}&=\x{\iota_1}{\gamma\circ\hat{\gamma}}+(\ell+1)\x{\iota_1}{\hat{\gamma}\circ\hat{\gamma}}-\ell\x{\iota_1}{\hat{\gamma}}=2,\\
    \x{\iota_2}{(\gamma+(\ell+1)\hat{\gamma}+\ell\hat{\gamma}^\dag-\ell\tau_1-(\ell+1)\tau_2)\circ\hat{\gamma}}&=\x{\iota_2}{\gamma\circ\hat{\gamma}}+(\ell+1)\x{\iota_2}{\hat{\gamma}\circ\hat{\gamma}}-(\ell+1)\x{\iota_2}{\hat{\gamma}}=0,\\
    \x{\iota_1}{(\gamma^\dag+(\ell+1)\hat{\gamma}+\ell\hat{\gamma}^\dag-(\ell+1)\tau_1-\ell\tau_2)\circ\hat{\gamma}^\dag}&=-\x{\iota_1}{\gamma\circ\hat{\gamma}}-\ell\x{\iota_1}{\hat{\gamma}\circ\hat{\gamma}}+(\ell+1)\x{\iota_1}{\hat{\gamma}}=0,\\
    \x{\iota_2}{(\gamma^\dag+(\ell+1)\hat{\gamma}+\ell\hat{\gamma}^\dag-(\ell+1)\tau_1-\ell\tau_2)\circ\hat{\gamma}^\dag}&=-\x{\iota_2}{\gamma\circ\hat{\gamma}}-\ell\x{\iota_2}{\hat{\gamma}\circ\hat{\gamma}}+\ell\x{\iota_2}{\hat{\gamma}}=0,\\
    \x{\iota_1}{(\gamma^\dag+(\ell+1)\hat{\gamma}+\ell\hat{\gamma}^\dag-(\ell+1)\tau_1-\ell\tau_2)\circ\hat{\gamma}}&=\x{\iota_1}{\gamma^\dag\circ\hat{\gamma}}+(\ell+1)\x{\iota_1}{\hat{\gamma}\circ\hat{\gamma}}-(\ell+1)\x{\iota_1}{\hat{\gamma}}=0,\\
    \x{\iota_2}{(\gamma^\dag+(\ell+1)\hat{\gamma}+\ell\hat{\gamma}^\dag-(\ell+1)\tau_1-\ell\tau_2)\circ\hat{\gamma}}&=\x{\iota_2}{\gamma^\dag\circ\hat{\gamma}}+(\ell+1)\x{\iota_2}{\hat{\gamma}\circ\hat{\gamma}}-\ell\x{\iota_2}{\hat{\gamma}}=2.
\end{align*}
Here, we used Proposition~\ref{important:chi:map:proposition} and the observation that $\x{\iota_1}{\hat{\gamma}}=\x{\iota_2}{\hat{\gamma}}=\x{\iota_1}{\hat{\gamma}\circ\hat{\gamma}}=\x{\iota_2}{\hat{\gamma}\circ\hat{\gamma}}=1$, $\x{\iota_1}{\gamma\circ\hat{\gamma}^\dag}=\x{\iota_2}{\gamma\circ\hat{\gamma}}=\x{\iota_1}{\gamma^\dag\circ\hat{\gamma}}=0$, and $\x{\iota_2}{\gamma^\dag\circ\hat{\gamma}}=\x{\iota_1}{\gamma\circ\hat{\gamma}}=-\x{\iota_2}{\gamma\circ\hat{\gamma}^\dag}=1$.
Thus, in the expansion of $u^{(2(\ell+1))}$, as written above (before combining proportional terms), there exist two generators with the same multi-index $\gamma_{\ell+1}^{(2(\ell+1))}(\langle k^{\times(\ell+1)},k'{}^{\times(\ell+1)}\rangle)$ both have the same prefactor $2\hat{\sigma}^2 C_{\ell}^{(2\ell)}(\langle k^{\times \ell},k'{}^{\times\ell}\rangle)$. Note, furthermore, that every other generator in the expansion of $u^{(2(\ell+1))}$, as written above, has a multi-index determined by a multiset that contains at least one index $j\notin\{k,k'\}$. Application of Procedure~\ref{algo:check:uniqueness} guarantees that in the chain element $u^{(2(\ell+1))}$ there exists no other generator with the same multi-index $\gamma_{\ell+1}^{(2(\ell+1))}(\langle k^{\times(\ell+1)},k'{}^{\times(\ell+1)}\rangle)$ of interest.

Thus, when we combine every pair of terms proportional to the same generator in the expansion of $u^{(2(\ell+1))}$, so that only linearly independent generators appear in the resulting expansion,
\begin{align*}
    u^{(2(\ell+1))}&\upto{d^{(2(\ell+1))}}\sum_{S^{(2(\ell+1))}}\sum_{p\in\mathcal{P}^{(2(\ell+1))}}C_p^{(2(\ell+1))}(S^{(2(\ell+1))})g_{+}^{\gamma_p^{(2(\ell+1))}(S^{(2(\ell+1))})}\\
    &\qquad+\sum_{T^{(2(\ell+1))}}\sum_{q\in\mathcal{Q}^{(2(\ell+1))}}\hat{C}_q^{(2(\ell+1))}(T^{(2(\ell+1))})g_{+}^{\hat{\gamma}_q^{(2(\ell+1))}(T^{(2(\ell+1))})},
\end{align*}
there exists exactly one generator with multi-index $\gamma_{\ell+1}^{(2(\ell+1))}(\langle k^{\times(\ell+1)},k'{}^{\times(\ell+1)}\rangle)$ and a non-vanishing prefactor $C_{\ell+1}^{(2(\ell+1))}(\langle k^{\times(\ell+1)},k'{}^{\times (\ell+1)}\rangle)=4 C_\ell^{(2\ell)}(\langle k^{\times\ell},k^{\prime \times\ell}\rangle)$. This concludes the proof by induction, as it shows that the generic Commutator Chain contains elements $u^{(\ell)}$ of strictly monotonically increasing degree $\deg(u^{(\ell)})=|\gamma|+\ell(|\hat{\gamma}|-2)$, rendering the Lie algebra $\g$ infinite-dimensional.

        This concludes Case~\ref{case:quadratic-mixing:5}.
    \end{argcases}
        This concludes Case~\ref{case:quadratic-overlap:4}.
    \end{argcases}
    \argmarker{Completeness of the case analysis.} Recall that $C^\perp(X):= \hat{A}_n^\perp \cap C_{\hat{A}_n}(X)$ consists of the elements of $\hat{A}_n^\perp$ commuting with $X$ (cf. Definition~\ref{def:more:sectors}). We now verify that the cases are exhaustive. At the beginning, we treated the immediate case $g_{\hat{\sigma}}^{\hat{\gamma}}\in\hat{A}_n^=$, which left us with the much more involved case $g_{\hat{\sigma}}^{\hat{\gamma}}\in\hat{A}_n^\perp$. Since, we assume that $[g_{\sigma}^{\gamma},g_{\hat{\sigma}}^{\hat{\gamma}}]\neq0$, Corollary~\ref{cor:important:theorem:commutators} implies that at least one of the following conditions must hold: \proofbranchanchor{c}\label{alternative:quadratic-support:c}(c) $S^\neq(\gamma)\cap (S^=(\hat{\gamma})\cup S^\neq(\hat{\gamma}))\neq\emptyset$, or \proofbranchanchor{d}\label{alternative:quadratic-support:d}(d) $S^\neq(\hat{\gamma})\cap (S^=(\gamma)\cup S^\neq(\gamma))\neq\emptyset$. Since $g_{\sigma}^{\gamma}\in\hat{A}_n^2$, one has $|S^\neq(\gamma)|\in\{1,2\}$ and $S^=(\gamma)=\emptyset$. Thus, one is left with the two possibilities \proofbranchanchor{a}\label{alternative:quadratic-exhaustion:a}(a) $S^\neq(\gamma)\cap S^\neq(\hat{\gamma})\neq \emptyset$, or \proofbranchanchor{b}\label{alternative:quadratic-exhaustion:b}(b) $S^\neq(\gamma)\cap S^=(\hat{\gamma})\neq\emptyset$. Case (\ref{alternative:quadratic-exhaustion:b}) has been covered in Case~\ref{case:quadratic-overlap:2}, while Case (\ref{alternative:quadratic-exhaustion:a}) can be subdivided in two subcases: \proofbranchanchor{a.1}\label{alternative:quadratic-exhaustion:a.1}(a.1) $|S^\neq(\gamma)\cap S^\neq(\hat{\gamma})|=1$, and \proofbranchanchor{a.2}\label{alternative:quadratic-exhaustion:a.2}(a.2) $|S^\neq(\gamma)\cap S^\neq(\hat{\gamma})|=2$. Case (\ref{alternative:quadratic-exhaustion:a.1}) has been covered in Case~\ref{case:quadratic-overlap:1}, while Case (\ref{alternative:quadratic-exhaustion:a.2}) is covered in Cases~\ref{case:quadratic-overlap:3} and~\ref{case:quadratic-overlap:4}. This classification arises because there are exactly two possibilities for $|S^\neq(\gamma)\cap S^\neq(\hat{\gamma})|=2$ to hold. One possibility is that $g_{\sigma}^{\gamma}$ is a two-mode-squeezing operator with $\gamma=(\iota_k+\iota_{k'},0)$, where $k<k'$. The other possibility is that $g_{\sigma}^{\gamma}$ is a mode-mixing operator with $\gamma=(\iota_k,\iota_{k'})$ and $k<k'$. Cases~\ref{case:quadratic-overlap:3} and~\ref{case:quadratic-overlap:4} are each further subdivided into five subcases. For simplicity, let us recall only Case~\ref{case:quadratic-overlap:3} in detail. Here, one has $\gamma=(\iota_k+\iota_{k'},0)$ with $k<k'$. Consequently, $\hat{\alpha}_k\neq\hat{\beta}_k$ and $\hat{\alpha}_{k'}\neq\hat{\beta}_{k'}$. In the discussion of this case, we first treat the situation in which $\hat{\alpha}_k-\hat{\beta}_k\neq \hat{\beta}_{k'}-\hat{\alpha}_{k'}$, which leaves us with the complementary situation $\hat{\alpha}_k-\hat{\beta}_k=\hat{\beta}_{k'}-\hat{\alpha}_{k'}$. In the latter case, we may assume, without loss of generality, that $\hat{\alpha}_k>\hat{\beta}_k$ and consequently $\hat{\alpha}_{k'}<\hat{\beta}_{k'}$. We then first consider the subcases in which either $\hat{\alpha}_{k'}\geq 1$ or $\hat{\beta}_k\geq 1$ (cf. subcases~\ref{case:quadratic-squeezing:1} and~\ref{case:quadratic-squeezing:2}). This allows us, for the remaining subcases, to assume $\hat{\alpha}_{k'}=0=\hat{\beta}_k$, which implies $\hat{\alpha}_{k}=\hat{\beta}_{k'}\geq 1$. This is then further split into the three subcases $\hat{\alpha}_k=\hat{\beta}_{k'}=1$ (cf. Case~\ref{case:quadratic-squeezing:5}), $\hat{\alpha}_k=\hat{\beta}_{k'}=2$ (cf. Case~\ref{case:quadratic-squeezing:3}), and $\hat{\alpha}_k=\hat{\beta}_{k'}\geq 3$ (cf. Case~\ref{case:quadratic-squeezing:4}). Case~\ref{case:quadratic-overlap:4} is treated in an analogous and equally exhaustive manner. Thus, we have covered all possibilities for $[g_{\sigma}^{\gamma},g_{\hat{\sigma}}^{\hat{\gamma}}]\neq0$ with $g_{\hat{\sigma}}^{\hat{\gamma}}\in \hat{A}_n^=\oplus C^\perp(X)$ and $g_{\sigma}^{\gamma}\in \hat{A}_n^2\setminus C_{\hat{A}_n}(X)$.
\end{proof}

\begin{corollary}\label{cor:lemma:infinite:algbera:A2:A:perp}
  Let $[g_{\sigma}^{\gamma},g_{\hat{\sigma}}^{\hat{\gamma}}]\neq 0$, $g_{\hat{\sigma}}^{\hat{\gamma}}\in C^\perp(X)$ for some free Hamiltonian $X\in \hat{A}_n^0$, and $g_{\sigma}^{\gamma}\in\hat{A}_n^2$. Then the Lie algebra $\lie{\{g_{\hat{\sigma}}^{\hat{\gamma}},g_{+}^{\gamma},g_-^{\gamma}\}}$ is infinite-dimensional.
\end{corollary}

\begin{proof}
    Suppose that the dynamical Lie algebra $\g:=\lie{\{g_{\hat{\sigma}}^{\hat{\gamma}},g_+^\gamma,g_-^\gamma\}}$ is finite dimensional. Since $[X,g_{\hat{\sigma}}^{\hat{\gamma}}]=0$ and $[X,g_\pm^\gamma]\in\g$ by virtue of Lemma~\ref{obvious:lemma:first}, the Jacobi identity implies that  $[\vspan{X},\mathfrak{g}]\subseteq\mathfrak{g}$. Hence $\mathfrak{h}:=\mathfrak{g}+\vspan{X}$ is a finite-dimensional Lie algebra with $\g$ as an ideal. Let $Y\in\mathfrak{h}$ be any free Hamiltonian. If $[Y,g_{\hat{\sigma}}^{\hat{\gamma}}]\neq0$, it  follows from Lemma~\ref{obvious:lemma:first} that both generators $g_{+}^{\hat{\gamma}}$ and $g_{-}^{\hat{\gamma}}$ belong to $\mathfrak{h}$, contradicting finite dimensionality of $\mathfrak{h}$ by virtue of Lemma~\ref{lem:g:pm:perp:infinite:dimensional}. Thus $g_{\hat{\sigma}}^{\hat{\gamma}}\in C^\perp(Y)$. Since $[g_\sigma^\gamma,g_{\hat{\sigma}}^{\hat{\gamma}}]\neq0$, Lemma~\ref{lemma:infinite:algbera:A2:A:perp} forces $[Y,g_\sigma^\gamma]=0$. Taking $Y=X$, positivity of the frequencies $x_k$ implies that $\gamma=(\iota_p,\iota_q)$ with $p<q$ and $x_p=x_q$. By Equation~\eqref{eqn:commutator:A2:elements}, it follows that
    \begin{align*}
        Y':=X+\frac{x_p}{4}[g_+^\gamma,g_-^\gamma]=X+\frac{x_p}{2}i(a_p^\dag a_p-a_q^\dag a_q)
    \end{align*}
    is a free Hamiltonian in $\mathfrak{h}$ with frequencies $3x_p/2$ and $x_p/2$ on modes $p$ and $q$. Hence $[Y',g_\sigma^\gamma]\neq0$, a contradiction.
\end{proof}

\begin{lemma}\label{lemma:infinite:algbera:A1:A:perp}
Let $[g_{\sigma}^{\gamma},g_{\hat{\sigma}}^{\hat{\gamma}}]\neq 0$, $g_{\hat{\sigma}}^{\hat{\gamma}}\in \hat{A}_n^=\oplus C^\perp(X)$ for some free Hamiltonian $X\in\hat{A}_n^0$,  and $g_{\sigma}^{\gamma}=g_{\sigma}^{(\iota_k,0)}\in\hat{A}_n^1$. Then the Lie algebra $\g=\lie{\{g_{\hat{\sigma}}^{\hat{\gamma}},g_{\sigma}^{\gamma},X\}}$ is infinite-dimensional.
\end{lemma}

\begin{proof}
    Assuming $[g_{\sigma}^{\gamma},g_{\hat{\sigma}}^{\hat{\gamma}}]\neq 0$ implies, according to Corollary~\ref{cor:important:theorem:commutators}, that either $S^\neq(\gamma)\cap (S^=(\hat{\gamma})\cup S^\neq(\hat{\gamma}))\neq\emptyset$ or $S^\neq(\hat{\gamma})\cap (S^=(\gamma)\cup S^\neq(\gamma))\neq\emptyset$. By the assumption $g_{\sigma}^{\gamma}=g_{\sigma}^{(\iota_k,0)}\in\hat{A}_n^1$, we have simultaneously $S^=(\gamma)=\emptyset$ and $S^\neq(\gamma)=\{k\}$. Therefore, the previous conditions reduce to the requirement that either $k\in S^=(\hat{\gamma})$ or $k\in S^\neq(\hat{\gamma})$. If $g_{\hat{\sigma}}^{\hat{\gamma}}\in\hat{A}_n^=$, then it is already known from Lemma~\ref{lem:non:com:A:equal:and:1:2:om} that $\g$ is infinite-dimensional. Moreover, if $k\in S^=(\hat{\gamma})$, i.e.,  $\{k\}=S^\neq(\gamma)\subseteq S^\neq(\gamma)\cap S^=(\hat{\gamma})$ for $g_{\hat{\sigma}}^{\hat{\gamma}}\in\hat{A}_n^\perp$, then Lemma~\ref{lem:non:com:A:perp:equal:part:and:1:2:om} likewise implies that $\g$ is infinite-dimensional. Hence, it remains to consider the case $k\in S^\neq(\hat{\gamma})$. In this situation, we can use Lemma~\ref{lemma:miao} and a suitable relabeling of the modes to obtain
    \begin{align*}
        [g_{\sigma}^{\gamma},g_{\hat{\sigma}}^{\hat{\gamma}}]=\epsilon'\hat{\alpha}_kg_{-\sigma\hat{\sigma}}^{\hat{\gamma}-(\iota_k,0)}-\epsilon''\hat{\beta}_kg_{-\sigma\hat{\sigma}}^{\hat{\gamma}-(0,\iota_k)},
    \end{align*}
    where ${\epsilon}',{\epsilon}''\in\{\pm\}$.
    We now distinguish three cases:
    \begin{argcases}
        \item\label{case:linear-overlap:1} $\boldsymbol{\hat{\alpha}_k=0}$\textbf{.} In this case, $\hat{\beta}_k\geq 1$, and consequently $-\epsilon''[g_{\sigma}^{\gamma},g_{\hat{\sigma}}^{\hat{\gamma}}]/\hat{\beta}_k=g_{-\sigma\hat{\sigma}}^{\hat{\gamma}-(0,\iota_k)}\in \g$. Moreover, since $g_{\hat{\sigma}}^{\hat{\gamma}}\in \hat{A}_n^\perp$ and therefore $\hat\gamma>\hat\gamma^\dag$, as well as $\hat\alpha_k=0<\hat\beta_k$, the first unequal position precedes $k$. Lowering $\hat\beta_k$ leaves that comparison unchanged. Thus $\hat\gamma-(0,\iota_k)>(\hat\gamma-(0,\iota_k))^\dag$. Therefore, $g_{-\sigma\hat{\sigma}}^{\hat{\gamma}-(0,\iota_k)}\neq0$ and $g_{-\sigma\hat{\sigma}}^{\hat{\gamma}-(0,\iota_k)}\notin\hat{A}_n^0\oplus\hat{A}_n^=$. It follows that $\deg(g_{-\sigma\hat{\sigma}}^{\hat{\gamma}-(0,\iota_k)})=|\hat{\gamma}|-1\geq 2$, and henceforth $g_{-\sigma\hat{\sigma}}^{\hat{\gamma}-(0,\iota_k)}\notin\hat{A}_n^1$, since Lemma~\ref{lem:perpendicular-sector} implies that $|\hat{\gamma}|\geq 3$. Thus, one of the following alternatives must hold: \proofbranchanchor{a}\label{alternative:linear-overlap:a}(a) $g_{-\sigma\hat{\sigma}}^{\hat{\gamma}-(0,\iota_k)}\in\hat{A}_n^2\setminus C_{\hat{A}_n}(X)$,  \proofbranchanchor{b}\label{alternative:linear-overlap:b}(b) $g_{-\sigma\hat{\sigma}}^{\hat{\gamma}-(0,\iota_k)}\in\hat{A}_n^{\mathrm{om}}\setminus C_{\hat{A}_n}(X)$,  or \proofbranchanchor{c}\label{alternative:linear-overlap:c}(c) $g_{-\sigma\hat{\sigma}}^{\hat{\gamma}-(0,\iota_k)}\in\hat{A}_n^\perp\setminus C_{\hat{A}_n}(X)$, since, by virtue of the assumption $g_{\hat{\sigma}}^{\hat{\gamma}}\in C_{\hat{A}_n}(X)$ and Proposition~\ref{important:chi:map:proposition}, $\x{\vec{X}}{\hat{\gamma}-(0,\iota_k)}=\x{\vec{X}}{(\iota_k,0)}=x_k\neq0$. The last inequality holds, by virtue of Definition~\ref{definition:elements:a0}, for every free Hamiltonian $X\in \hat{A}_n^0$. In alternative (\ref{alternative:linear-overlap:a}), one clearly has $S^\neq(\hat{\gamma}-(0,\iota_k))\cap S^\neq(\hat{\gamma})\neq\emptyset$. To see this, assume that $S^\neq(\hat{\gamma}-(0,\iota_k))\cap S^\neq(\hat{\gamma})=\emptyset$, which can only occur if $S^\neq(\hat{\gamma})=\{k\}$, since the multi-index $(0,\iota_k)$ vanishes in all components $j\neq k$. However, since $g_{\hat{\sigma}}^{\hat{\gamma}}\in C^\perp(X)$, Lemma~\ref{lemma:no:om:elements:centralizer:x} implies that $|S^\neq(\hat{\gamma})|\geq 2$, yielding a contradiction. Hence, $S^\neq(\hat{\gamma}-(0,\iota_k))\cap S^\neq(\hat{\gamma})\neq\emptyset$ as claimed.

        Consequently, $[g_{-\sigma\hat{\sigma}}^{\hat{\gamma}-(0,\iota_k)},g_{\hat{\sigma}}^{\hat{\gamma}}]\neq 0$ by virtue of Corollary~\ref{cor:centralizer:cond:important:theorem:commutators}. Then Lemma~\ref{lemma:infinite:algbera:A2:A:perp} implies that $\g$ is infinite-dimensional.
        Alternative (\ref{alternative:linear-overlap:b}) allows, by virtue of the same reasoning, the observation that $S^\neq(\hat{\gamma}-(0,\iota_k))\cap S^\neq(\hat{\gamma})\neq\emptyset$. Corollary~\ref{cor:cor:important:theorem:commutators} implies the same conclusion as before, namely that $[g_{-\sigma\hat{\sigma}}^{\hat{\gamma}-(0,\iota_k)},g_{\hat{\sigma}}^{\hat{\gamma}}]\neq0$. We can therefore refer to Lemma~\ref{lemma:infinite:algbera:Aom:A:perp}, which shows that $\g$ is infinite-dimensional. In alternative (\ref{alternative:linear-overlap:c}), one has, by virtue of Lemma~\ref{obvious:lemma:first}, that $g_{\pm}^{\hat{\gamma}-(0,\iota_k)}\in \g\cap \hat{A}_n^\perp$, which implies, according to Lemma~\ref{lem:g:pm:perp:infinite:dimensional}, that $\g$ is infinite-dimensional.
        
        This concludes Case~\ref{case:linear-overlap:1}.
        \item\label{case:linear-overlap:2} $\boldsymbol{\hat{\beta}_k=0}$\textbf{.} This case can be treated analogously to Case~\ref{case:linear-overlap:1}, i.e., the case $\hat{\alpha}_k=0$. However, one must first verify that the generator $g_{-\sigma\hat{\sigma}}^{\hat{\gamma}-(\iota_k,0)}$ does not vanish identically. Assume, for contradiction, that $g_{-\sigma\hat{\sigma}}^{\hat{\gamma}-(\iota_k,0)}=0$. This would require $\hat{\gamma}-(\iota_k,0)\in \N_=^{2n}$, and therefore $\hat{\alpha}_k=1$ and $\hat{\alpha}_{k'}=\hat{\beta}_{k'}$ for all $k'\neq k$. Consequently, one obtains $|S^\neq(\hat{\gamma})|=1$, which is prohibited by the assumption that $g_{\hat{\sigma}}^{\hat{\gamma}}\in C_{\hat{A}_n}(X)$ and by virtue of Lemma~\ref{lemma:no:om:elements:centralizer:x}. Hence, $g_{-\sigma\hat{\sigma}}^{\hat{\gamma}-(\iota_k,0)}\neq0$. The remaining steps proceed in the same way as in Case~\ref{case:linear-overlap:1} above where $\hat{\alpha}_k=0$: the generator $\epsilon'[g_{\sigma}^{\gamma},g_{\hat{\sigma}}^{\hat{\gamma}}]/\hat{\alpha}_k=g_{-\sigma\hat{\sigma}}^{\hat{\gamma}-(\iota_k,0)}\in \g$ does not commute with $X$ and must belong to the same three sets as before. The same reasoning then yields the conclusion that $\g$ is infinite-dimensional.
        \item\label{case:linear-overlap:3} $\boldsymbol{\hat{\alpha}_k\neq0\neq\hat{\beta}_k}$\textbf{.} In this case, we choose, without loss of generality, an ordering of the modes such that $\hat{\alpha}_k>\hat{\beta}_k$. This ordering may differ from the one used earlier when invoking Lemma~\ref{lemma:miao}, but the commutation structure is preserved. We again consider the generic Commutator Chain from Lemma~\ref{lem:gen:commutator:chain:help} with seed element $u^{(0)}=g_{\sigma}^{\gamma}$ and auxiliary chain $s^{(\ell)}\equiv g_{\hat{\sigma}}^{\hat{\gamma}}$ for all $\ell\in\N_{\geq0}$. Our objective is to show that $\deg(u^{(\ell)})=d^{(\ell)}=|\gamma|+\ell(|\hat{\gamma}|-2)$ for all $\ell\in\Np{}$.
        Using Lemma~\ref{lem:gen:commutator:chain:help}, we know that in the expansion~\eqref{eqn:lem:gen:commutator:chain:help} of the chain elements $u^{(\ell)}$ there is, for each $\ell\in\Np{}$, a unique generator whose multi-index is of the form $\gamma_\ell^{(\ell)}(\langle k^{\times\ell}\rangle)$, with prefactor $C_\ell^{(\ell)}(\langle k^{\times\ell}\rangle)$, which does not vanish if $\x{\iota_k}{\gamma_j^{(j)}(\langle k^{\times j}\rangle)\circ\hat{\gamma}^\dag}\neq 0$ for all $j\in\Np{}$. A direct computation yields
        $\x{\iota_k}{\gamma_j^{(j)}(\langle k^{\times j}\rangle)\circ\hat{\gamma}^\dag}=\x{\iota_k}{(\gamma+j\hat{\gamma}-j\tau_k)\circ\hat{\gamma}^\dag}=\x{\iota_k}{\gamma\circ\hat{\gamma}^\dag}+j\x{\iota_k}{\hat{\gamma}}=\hat{\beta}_k+j(\hat{\alpha}_k-\hat{\beta}_k)>0$ for all $j\in\Np{}$, since $\hat{\alpha}_k>\hat{\beta}_k$ and $\hat{\beta}_k\geq 1$. Lemma~\ref{lem:gen:commutator:chain:help}, now implies that $\deg(u^{(\ell)})=d^{(\ell)}$ for all $\ell\in\Np{}$, and $d^{(\ell)}$ is a strictly increasing function of $\ell$. This, in turn, implies that $\g$ contains elements of strictly increasing degree, rendering it infinite-dimensional. \qedhere
    \end{argcases}
\end{proof}

\begin{lemma}\label{lem:two:commuting:subsets:ideals:after:lieification}
    Let $\mathcal{G}_1,\mathcal{G}_2\subseteq\hat{A}_n$ be two sets of arbitrary elements such that $[\mathcal{G}_1,\mathcal{G}_2]\subseteq\{0\}$, or equivalently $C_{\mathcal{G}_1}(\mathcal{G}_2)=\mathcal{G}_1$. Then, $\lie{\mathcal{G}_1\cup\mathcal{G}_2}=\lie{\mathcal{G}_1}+\lie{\mathcal{G}_2}$, where $[\lie{\mathcal{G}_1},\lie{\mathcal{G}_2}]\subseteq\{0\}$.
\end{lemma}

\begin{proof}
    This is an immediate consequence of the construction of the Lie algebra $\lie{\mathcal{G}}$ from the initial set of elements $\mathcal{G}$, the bilinearity of the Lie bracket, as well as the Jacobi identity. Indeed, for $p_1,p_1'\in\mathcal{G}_1$ and $p_2\in\mathcal{G}_2$ one has, by the Jacobi identity, $[[p_1,p_1'],p_2]=-[[p_1',p_2],p_1]-[[p_2,p_1],p_1']=0$ whenever $[\mathcal{G}_1,\mathcal{G}_2]=\{0\}$.
\end{proof}

Intuitively, one might conjecture that, in the setting of Lemma~\ref{lem:two:commuting:subsets:ideals:after:lieification}, the decomposition $\lie{\mathcal{G}_1\cup\mathcal{G}_2}=\lie{\mathcal{G}_1}\oplus\lie{\mathcal{G}_2}$ holds whenever the two generating sets $\mathcal{G}_1$ and $\mathcal{G}_2$ commute. However, the following example demonstrates that the intersection $\lie{\mathcal{G}_1}\cap \lie{\mathcal{G}_2}$ need not be trivial, even if $[\mathcal{G}_1,\mathcal{G}_2]\subseteq\{0\}$ and $\mathcal{G}_1\cap \mathcal{G}_2=\emptyset$. Consequently Lemma~\ref{lem:two:commuting:subsets:ideals:after:lieification} only guarantees the vector-space sum $\lie{\mathcal{G}_1\cup\mathcal{G}_2}=\lie{\mathcal{G}_1}+\lie{\mathcal{G}_2}$, not necessarily the direct sum $\lie{\mathcal{G}_1\cup\mathcal{G}_2}=\lie{\mathcal{G}_1}\oplus\lie{\mathcal{G}_2}$.

\begin{tcolorbox}[breakable, colback=orange!3!white,colframe=ForestGreen!85!black,title=Example: Commuting generating sets with a shared central element]

\begin{example}
    Consider the two sets
    \begin{align*}
        \mathcal{G}_1=\left\{g_+^{(\iota_1,0)},g_-^{(\iota_1,0)}\right\}\subseteq\hat{A}_2,\qquad\text{and}\qquad\mathcal{G}_2=\left\{g_+^{(\iota_2,0)},g_-^{(\iota_2,0)}\right\}\subseteq\hat{A}_2.
    \end{align*}
    Then $[\mathcal{G}_1,\mathcal{G}_2]=\{0\}$ by virtue of Corollary~\ref{cor:important:theorem:commutators}, since $\Smax{\neq}{\mathcal{G}_1}=\{1\}$ and $\Smax{\neq}{\mathcal{G}_2}=\{2\}$. Nevertheless, within each individual Lie closure, one obtains the same central element: $[g_-^{(\iota_1,0)},g_+^{(\iota_1,0)}]=2i = [g_-^{(\iota_2,0)},g_+^{(\iota_2,0)}]$. Hence $i\in \lie{\mathcal{G}_1}\cap \lie{\mathcal{G}_2}$, so the intersection of the two Lie algebras is non-trivial. Consequently, $\lie{\mathcal{G}_1\cup\mathcal{G}_2}=\lie{\mathcal{G}_1}+\lie{\mathcal{G}_2}$ but this sum is not direct: $\lie{\mathcal{G}_1\cup\mathcal{G}_2}\neq\lie{\mathcal{G}_1}\oplus\lie{\mathcal{G}_2}$.
\end{example}

\end{tcolorbox}

These preceding lemmata allow for a concluding theorem:
\begin{theorem}\label{thm:infinite:dimensional:G:F:d:greater:2:G:co}
    Let $X\in\hat{A}_n^0$ be a free Hamiltonian,  $g_{\sigma}^{\gamma}\in (\hat{A}_n^1\oplus\hat{A}_n^2\oplus\hat{A}_n^\mathrm{om})\setminus C_{\hat{A}_n}(X)$, and $g_{\hat{\sigma}}^{\hat{\gamma}}\in \hat{A}_n^=\oplus C^\perp(X)$. Then the Lie algebra $\g:=\langle \{X,g_{\sigma}^{\gamma},g_{\hat{\sigma}}^{\hat{\gamma}}\}\rangle_\mathrm{Lie}$ is infinite-dimensional if and only if $[g_{\sigma}^{\gamma},g_{\hat{\sigma}}^{\hat{\gamma}}]\neq0$.
\end{theorem}

\begin{proof}
    Suppose  first that $[g_{\sigma}^{\gamma},g_{\hat{\sigma}}^{\hat{\gamma}}]\neq0$. The claim follows immediately from  Lemma~\ref{lemma:infinite:algbera:Aom:A:perp}, Lemma~\ref{lemma:infinite:algbera:A2:A:perp}, and Lemma~\ref{lemma:infinite:algbera:A1:A:perp}, which together cover all possibilities for the generator $g_{\sigma}^{\gamma}$ to lie within one of the spaces $\hat{A}_n^1$, $\hat{A}_n^2$, or $\hat{A}_n^\mathrm{om}$.
    
    Now assume, on the other hand, that $[g_{\sigma}^{\gamma},g_{\hat{\sigma}}^{\hat{\gamma}}]=0$. Then, by the initial assumptions and Lemma~\ref{lem:two:commuting:subsets:ideals:after:lieification} one has $\g:=\langle \{X,g_{\sigma}^{\gamma},g_{\hat{\sigma}}^{\hat{\gamma}}\}\rangle_\mathrm{Lie}=\lie{\{X,g_{\sigma}^{\gamma}\}}+\lie{\{g_{\hat{\sigma}}^{\hat{\gamma}}\}}$, where $\lie{\{g_{\hat{\sigma}}^{\hat{\gamma}}\}}$ is a one-dimensional abelian ideal of $\g$. If $g_{\sigma}^{\gamma}\in\hat{A}_n^1\oplus\hat{A}_n^2$, one has $\deg(p)\leq 2$ for all $p\in \lie{\{X,g_{\sigma}^{\gamma}\}}$. Indeed for two arbitrary polynomials $p_1,p_2\in\hat{A}_n$, one has $\deg([p_1,p_2])\leq \deg(p_1)+\deg(p_2)-2$ (see Lemma~\ref{lemma:weyl-degree}~\conditionref{cond:weyl-degree:commutator}), and $\max\{\deg(X),\deg(g_{\sigma}^{\gamma})\}=2$. Thus $\lie{\{X,g_{\sigma}^{\gamma}\}}$ is, in this case, finite dimensional, as $\hat{A}_n$ contains only a finite number of linearly independent elements of degree two or smaller. This leaves the possibility $g_{\sigma}^{\gamma}\in\hat{A}_n^{\mathrm{om}}$. By virtue of Lemma~\ref{lemma:no:om:elements:centralizer:x} and Lemma~\ref{obvious:lemma:first}, one has $g_+^{\gamma},g_-^{\gamma}\in \lie{\{X,g_{\sigma}^{\gamma}\}}$. A straightforward computation shows that $[g_+^{\gamma},g_-^{\gamma}]\in\hat{A}_n^0\oplus\hat{A}_n^=$ and $[g_+^{\gamma},g_-^{\gamma}]\in \mathcal{Z}(\lie{\{X,g_{\sigma}^{\gamma}\}})$, i.e., this commutator lies in the space $\hat{A}_n^0\oplus\hat{A}_n^=$ and in the center of $\lie{\{X,g_{\sigma}^{\gamma}\}}$. Thus, $\dim(\lie{\{X,g_{\sigma}^{\gamma}\}})=4<\infty$, making $\g$ finite dimensional. This concludes this proof.
\end{proof}

\subsection{Index-set characterization of commutation relations between generator subspaces}

In this section, we systematically characterize commutation relations between subsets of the vector spaces $\hat{A}_n^K$, each generated by distinct families of operators. Our main objective is to express these relations in the index-set formalism introduced earlier, thereby obtaining structural conditions on commutators and their projections onto certain subspaces like $\hat{A}_n^\perp$ and related components. These characterizations will allow us to express several of the commutation conditions in Appendix~\ref{app:main:finiteness:theorem} in terms of intersections of mode-index sets.

\begin{lemma}\label{lemma:om:projection}
    Let $\mathcal{G}^\mathrm{om}:=\{g_{\sigma_u}^{\gamma_u}\}_{u\in\mathcal{U}}\subseteq\hat{A}_n^\mathrm{om}$ be a finite non-empty set of generators from $\hat{A}_n^\mathrm{om}$. Furthermore, let $\mathcal{F}:=\{X^{(\ell)}\}_{\ell\in\mathcal{L}}$ be a finite, non-empty set of free Hamiltonians. Then, one has $\PP{[\mathcal{G}^\mathrm{om},\mathcal{G}^\mathrm{om}]}{\hat{A}_n^\perp}\subseteq\{0\}$ if and only if $\PP{[\mathcal{G}^\mathrm{om},\mathcal{G}^\mathrm{om}]}{\hat{A}_{n,\mathrm{co}}^\perp}\subseteq\{0\}$.
\end{lemma}

{Here it is important to recall that in Definition~\ref{def:hat:A:n:co}, we defined the space $\hat{A}_{n,\mathrm{co}}^K$ for every $K\in\{0,1,2,\mathrm{om},=,\perp\}$ and a supplied non-empty set of free Hamiltonians $\mathcal{F}=\{X^{(\ell)}\}_{\ell\in \mathcal{L}}$ via
\begin{align*}
    \hat{A}_{n,\mathrm{co}}^K:=\vspan*{g_\sigma^\gamma\in \mathcal{B}\cap \hat{A}_n^K\;:\;\exists\,X\in\mathcal{F}\text{ such that }[X,g_\sigma^\gamma]\neq 0},
\end{align*}
where $\mathcal{B}$ is the basis of $\hat{A}_n$ introduced in equation~\ref{eqn:generator:basis:B}.}

\begin{proof}
    Let $g_\sigma^\gamma,g_{\sigma'}^{\gamma'}\in\mathcal{G}^\mathrm{om}$. By virtue of Lemma~\ref{lemma:decomposition:generator:equal:unequal}, we may write $g_\sigma^\gamma=g_\sigma^{(\iota_p,0)}a^{\tilde{\gamma}}$ and $g_{\sigma'}^{\gamma'}=g_{\sigma'}^{(\iota_q,0)}a^{\tilde{\gamma}'}$, with $\tilde{\gamma},\tilde{\gamma}'\in\N_=^{2n}\setminus\{0\}$ such that $\gamma=(\iota_p,0)+\tilde{\gamma}$ and $\gamma'=(\iota_q,0)+\tilde{\gamma}'$, where $p\in S^0(\tilde{\gamma})$ and $q\in S^0(\tilde{\gamma}')$. The same logic allows us to write $g_\sigma^\gamma=g_\sigma^{\hat{\gamma}}a^{\tilde{\gamma}_\text{r}}$ and $g_{\sigma'}^{\gamma'}=g_{\sigma'}^{\hat{\gamma}'}a^{\tilde{\gamma}'_\text{r}}$, where we defined $\hat{\gamma}:=(\iota_p,0)+\tilde{\alpha}_q\tau_q$, $\hat{\gamma}':=(\iota_q,0)+\tilde{\alpha}_p'\tau_p$, $\tilde{\gamma}_\text{r}:=\gamma-\hat{\gamma}$, and $\tilde{\gamma}'_\text{r}:=\gamma'-\hat{\gamma}'$. It is now straightforward to compute $[g_\sigma^\gamma,g_{\sigma'}^{\gamma'}]=[g_\sigma^{\hat{\gamma}},g_{\sigma'}^{\hat{\gamma}'}]a^{\tilde{\gamma}_\text{r}'}a^{\tilde{\gamma}_\text{r}}$, where $2i a^{\tilde{\gamma}_\text{r}'}a^{\tilde{\gamma}_\text{r}}\in\hat{A}_n^0\oplus\hat{A}_n^=$, since $a^{\tilde{\gamma}_\mathrm{r}}a^{\tilde{\gamma}_\mathrm{r}'}$ consist only of creation and annihilation from modes different from $p,q$, while $g_\sigma^{\hat{\gamma}}$ and $g_{\sigma'}^{\hat{\gamma}'}$ consist only of creation and annihilation operators of modes $p,q$. Theorem~\ref{important:two:generator:general:commutator}, in particular equation~\eqref{generator:commutator:expression}, allows us to compute
    \begin{align*}
        [g_\sigma^{\hat{\gamma}},g_{\sigma'}^{\hat{\gamma}'}]\upto{d}\hat{\epsilon}\sum_{k=1}^{n}\x{\iota_k}{\hat{\gamma}\circ\hat{\gamma}'{}^\dag}g_{-\sigma\sigma'}^{\hat{\gamma}+\hat{\gamma}'-\tau_k}+\hat{\epsilon}'\sum_{k=1}^{n}\x{\iota_k}{\hat{\gamma}\circ\hat{\gamma}'}g_{-\sigma\sigma'}^{\Theta(\hat{\gamma}+\hat{\gamma}'{}^\dag)-\tau_k},
    \end{align*}
    where $d=|\hat{\gamma}|+|\hat{\gamma}'|-2=2(\tilde{\alpha}_q+\tilde{\alpha}_p')$. We now distinguish two cases:
    \begin{argcases}
        \item\label{case:om-pairs:1} $\boldsymbol{q=p}$\textbf{.} Here, we must have $\tilde{\alpha}_q=\tilde{\alpha}_p'=0$, since $g_\sigma^\gamma,g_{\sigma'}^{\gamma'}\in\hat{A}_n^\mathrm{om}$. Furthermore, one can compute $\x{\iota_k}{\hat{\gamma}\circ\hat{\gamma}'{}^\dag}=\x{\iota_k}{\hat{\gamma}\circ\hat{\gamma}^\dag}=\x{\iota_k}{0}=0$ and $\x{\iota_k}{\hat{\gamma}\circ\hat{\gamma}'{}}=\x{\iota_k}{(\iota_q,0)}=\delta_{qk}$, which implies $[g_\sigma^{\hat{\gamma}},g_{\sigma'}^{\hat{\gamma}'}]\in\{0,\pm2i\}$, since $x\upto{0}y$ for two polynomials $x,y$ implies, by virtue of Proposition~\ref{prop:xyuptod:dleqgdegx:degx:degy}, that $x=y$. Lemma~\ref{lem:normal:ordering} implies therefore $[g_\sigma^\gamma,g_{\sigma'}^{\gamma'}]\in\{0,\pm g_+^{\tilde{\gamma}_\mathrm{r}+\tilde{\gamma}_\mathrm{r}'}+\sum_{S\in\mathcal{I}}c_S g_+^{\tilde{\gamma}_\mathrm{r}+\tilde{\gamma}_\mathrm{r}'-\tau(S)}\}$ for appropriate multisets $S\in\mathcal{I}$ and coefficients $c_S\in\R$. Consequently, $[g_\sigma^\gamma,g_{\sigma'}^{\gamma'}]\in\hat{A}_n^0\oplus\hat{A}_n^=$.
        \item\label{case:om-pairs:2} $\boldsymbol{p\neq q}$\textbf{.} In this situation, we may, without loss of generality, assume that $p<q$. The case $p>q$ can be obtained by relabeling and using the antisymmetry of the commutator. Here, one computes $\x{\iota_k}{\hat{\gamma}\circ\hat{\gamma}'{}^\dag}=\x{\iota_k}{(\tilde{\alpha}_p'\iota_p,\tilde{\alpha}_q\iota_q)}=\tilde{\alpha}_p'\delta_{pk}-\tilde{\alpha}_q\delta_{qk}$ and $\x{\iota_k}{\hat{\gamma}\circ\hat{\gamma}'}=\x{\iota_k}{(\tilde{\alpha}_p'\iota_p+\tilde{\alpha}_q\iota_q,0)}=\tilde{\alpha}_p'\delta_{pk}+\tilde{\alpha}_q\delta_{qk}$. This implies
        \begin{align*}
            [g_\sigma^{\hat{\gamma}},g_{\sigma'}^{\hat{\gamma}'}]\upto{d}\hat{\epsilon}\left(\tilde{\alpha}_p'g_{-\sigma\sigma'}^{\gamma_1}-\tilde{\alpha}_qg_{-\sigma\sigma'}^{\gamma_2}\right)+\hat{\epsilon}'\left(\tilde{\alpha}_p'g_{-\sigma\sigma'}^{\gamma_3}+\tilde{\alpha}_qg_{-\sigma\sigma'}^{\gamma_4}\right)
        \end{align*}
        with $\gamma_1:=(\tilde{\alpha}_p'\iota_p+(\tilde{\alpha}_q+1)\iota_q,(\tilde{\alpha}_p'-1)\iota_p+\tilde{\alpha}_q\iota_q)$, $\gamma_2:=((\tilde{\alpha}_p'+1)\iota_p+\tilde{\alpha}_q\iota_q,\tilde{\alpha}_p'\iota_p+(\tilde{\alpha}_q-1)\iota_q)$, $\gamma_3:=(\tilde{\alpha}_p'\iota_p+\tilde{\alpha}_q\iota_q,(\tilde{\alpha}_p'-1)\iota_p+(\tilde{\alpha}_q+1)\iota_q)$, and $\gamma_4:=((\tilde{\alpha}_p'+1)\iota_p+(\tilde{\alpha}_q-1)\iota_q,\tilde{\alpha}_p'\iota_p+\tilde{\alpha}_q\iota_q)$. Here, we omit the cases for which such a $\gamma_j$ contains negative integers, as then the prefactor of the corresponding generator $g_{-\sigma\sigma'}^{\gamma_j}$ vanishes. This makes it clear that the generators appearing with non-zero prefactors in the expansion of $[g_\sigma^{\hat{\gamma}},g_{\sigma'}^{\hat{\gamma}'}]$ above are linearly independent, as they are pairwise distinct and do not vanish identically, since, for $j\in\{1,3\}$ when $\tilde{\alpha}_p'\neq0$ and for $j\in\{2,4\}$ when $\tilde{\alpha}_q\neq0$, we have $|S^\neq(\gamma_j)|=2$ and hence $\gamma_j\in\Np{2n}\setminus \N_=^{2n}$. Thus, the right-hand side in the expansion above can only vanish if $\tilde{\alpha}_p'=0=\tilde{\alpha}_q$. In this case, one has trivially $[g_\sigma^\gamma,g_{\sigma'}^{\gamma'}]=0$, by virtue of Theorem~\ref{important:theorem:commutators}.
        If $\tilde{\alpha}_p'=0$ and $\tilde{\alpha}_q\neq 0$, then the full term $a^{\tilde{\gamma}_\mathrm{r}}a^{\tilde{\gamma}_\mathrm{r}'}g_{-\sigma\sigma'}^{\gamma_2}\in \hat{A}_n^\perp$, which implies $\PP{[g_\sigma^\gamma,g_{\sigma'}^{\gamma'}]}{\hat{A}_n^\perp}\mathrel{\neq}0$, by virtue of Lemma~\ref{lem:perpendicular-sector} applied to the leading generator, since $|S^\neq(\gamma_2)|=2$ and $a^{\tilde{\gamma}_\mathrm{r}}a^{\tilde{\gamma}_\mathrm{r}'}g_{-\sigma\sigma'}^{\gamma_2}\upto{d}g_{-\sigma\sigma'}^{\gamma_2+\tilde{\gamma}_\mathrm{r}+\tilde{\gamma}_\mathrm{r}'}$ with $d=|\gamma_2+\tilde{\gamma}_\mathrm{r}+\tilde{\gamma}_\mathrm{r}'|\geq 4$. Furthermore, one has $\x{\vec{X}^{(\ell)}}{\gamma_2+\tilde{\gamma}_\mathrm{r}+\tilde{\gamma}_\mathrm{r}'}=\x{\vec{X}^{(\ell)}}{\gamma_2}=\x{\vec{X}^{(\ell)}}{(\iota_p+\tilde{\alpha}_q\iota_q,(\tilde{\alpha}_q-1)\iota_q)}=x_p^{(\ell)}+x_q^{(\ell)}$, which can never vanish for a free Hamiltonian $X^{(\ell)}\in\hat{A}_n^0$. Thus one also has $a^{\tilde{\gamma}_\mathrm{r}}a^{\tilde{\gamma}_\mathrm{r}'}g_{-\sigma\sigma'}^{\gamma_2}\in \hat{A}_{n,\mathrm{co}}^\perp$, and therefore $\PP{[g_\sigma^\gamma,g_{\sigma'}^{\gamma'}]}{\hat{A}_{n,\mathrm{co}}^\perp}\mathrel{\neq}0$. The case $\tilde{\alpha}_p'\neq0\neq\tilde{\alpha}_q$ can be treated analogously, while the case $\tilde{\alpha}_p'\neq 0$ and $\tilde{\alpha}_q=0$ requires computing $\x{\vec{X}^{(\ell)}}{\gamma_1}$ instead of $\x{\vec{X}^{(\ell)}}{\gamma_2}$, since then $\tilde{\alpha}_q g_{-\sigma\sigma'}^{\gamma_2}=0$.

    \end{argcases}
    The trivial observation $\PP{\hat{A}_n^0\oplus\hat{A}_n^=}{\hat{A}_n^\perp}=\PP{\hat{A}_n^0\oplus\hat{A}_n^=}{\hat{A}_{n,\mathrm{co}}^\perp}=\{0\}$  concludes the proof. Indeed, we have computed the commutator $[g_\sigma^\gamma,g_{\sigma'}^{\gamma'}]$ for two arbitrary generators $g_\sigma^\gamma,g_{\sigma'}^{\gamma'}\in\mathcal{G}^\mathrm{om}$ and found that it satisfies either (i) $\PP{[g_\sigma^\gamma,g_{\sigma'}^{\gamma'}]}{\hat{A}_n^\perp}\mathrel{\neq}0$ and $\PP{[g_\sigma^\gamma,g_{\sigma'}^{\gamma'}]}{\hat{A}_{n,\mathrm{co}}^\perp}\mathrel{\neq}0$, or (ii) $\PP{[g_\sigma^\gamma,g_{\sigma'}^{\gamma'}]}{\hat{A}_n^\perp}=\PP{[g_\sigma^\gamma,g_{\sigma'}^{\gamma'}]}{\hat{A}_{n,\mathrm{co}}^\perp}=0$. Thus one has either (i) $\PP{[\mathcal{G}^\mathrm{om},\mathcal{G}^\mathrm{om}]}{\hat{A}_n^\perp}\subseteq\{0\}$ and $\PP{[\mathcal{G}^\mathrm{om},\mathcal{G}^\mathrm{om}]}{\hat{A}_{n,\mathrm{co}}^\perp}\subseteq\{0\}$, or (ii) $\PP{[\mathcal{G}^\mathrm{om},\mathcal{G}^\mathrm{om}]}{\hat{A}_n^\perp}\not\subseteq\{0\}$ and $\PP{[\mathcal{G}^\mathrm{om},\mathcal{G}^\mathrm{om}]}{\hat{A}_{n,\mathrm{co}}^\perp}\not\subseteq\{0\}$. This completes the proof.
\end{proof}

\begin{proposition}\label{consideration:03}
    Let $\mathcal{G}^\mathrm{om}$ be a set of generators from $\hat{A}_n^\mathrm{om}$. The following three conditions are equivalent: \setcounter{theoremcondition}{0}\conditionmark\label{cond:om-commutators:1} $[\mathcal{G}^\mathrm{om},\mathcal{G}^\mathrm{om}]\subseteq\mathfrak{a}_{\mathcal{G}^\mathrm{om}}:=\vspan{2ia^{\tilde{\gamma}}a^{\tilde{\gamma}'}\;:\;g_\sigma^{(\iota_p,0)}a^{\tilde{\gamma}},g_{\sigma'}^{(\iota_p,0)}a^{\tilde{\gamma}'}\in\mathcal{G}^\mathrm{om}}\subseteq\hat{A}_n^=\oplus\hat{A}_n^0$, \conditionmark\label{cond:om-commutators:2} $\PP{[\mathcal{G}^\mathrm{om},\mathcal{G}^\mathrm{om}]}{\hat{A}_n^\perp}\subseteq\{0\}$, and \conditionmark\label{cond:om-commutators:3} $\Smax{\neq}{\mathcal{G}^\mathrm{om}}\cap \Smax{=}{\mathcal{G}^\mathrm{om}}=\emptyset$.
\end{proposition}

\begin{proof}
To prove the equivalence of these conditions, consider the two generic generators $g_\sigma^\gamma=g_\sigma^{(\iota_p,0)}a^{\tilde{\gamma}},g_{\sigma'}^{\gamma'}=g_{\sigma'}^{(\iota_q,0)}a^{\tilde{\gamma}'}\in\mathcal{G}^\mathrm{om}$. This factorization is justified by virtue of Lemma~\ref{lemma:decomposition:generator:equal:unequal}. Without loss of generality, we may assume an ordering of the modes such that $p\leq q$. We can now apply Theorem~\ref{important:two:generator:general:commutator} to compute the following commutator:
\begin{align*}
    [g_\sigma^\gamma,g_{\sigma'}^{\gamma'}]\upto{d}\hat{\epsilon}\sum_{k=1}^{n}\x{\iota_k}{\gamma\circ\gamma'{}^\dag}g_{-\sigma\sigma'}^{\gamma+\gamma'-\tau_k}+\hat{\epsilon}'\sum_{k=1}^{n}\x{\iota_k}{\gamma\circ\gamma'}g_{-\sigma\sigma'}^{\gamma+\gamma'{}^\dag-\tau_k},
\end{align*}
where $d:=|\gamma|+|\gamma'|-2\geq 4$. It is straightforward to verify that the generators appearing in the expansion above are linearly independent, provided they do not vanish. Moreover, it is easy to prove that $\gamma+\gamma'-\tau_k\in\N_=^{2n}$ if and only if $\gamma=\gamma^\dag$ and $\gamma'=\gamma'{}^\dag$, which is impossible, since $g_\sigma^\gamma,g_{\sigma'}^{\gamma'}\in\mathcal{G}^\mathrm{om}$. As already noted, one has $|\gamma|+|\gamma'|-2\geq 4$. Thus, for appropriate $k\in\{1,\ldots,n\}$, the generator $g_{-\sigma\sigma'}^{\gamma+\gamma'-\tau_k}$ always lies in the space $\hat{A}_n^\perp$. 

Suppose now $[\mathcal{G}^\mathrm{om},\mathcal{G}^\mathrm{om}]\subseteq\hat{A}_n^0\oplus\hat{A}_n^=$. Under this assumption, it is not allowed that any term proportional to $g_{-\sigma\sigma'}^{\gamma+\gamma'-\tau_k}\in\hat{A}_n^\perp$ appears, for any $k\in\{1,\ldots,n\}$, in the expansion of $[g_\sigma^\gamma,g_{\sigma'}^{\gamma'}]$ given above. Consequently, one must have $\x{\iota_k}{\gamma\circ\gamma'{}^\dag}=\x{\iota_k}{((\iota_p,0)+\tilde{\gamma})\circ((\iota_q,0)+\tilde{\gamma}')^\dag}=\x{\iota_k}{(\iota_p,0)\circ(0,\iota_q)}+\x{\iota_k}{(\iota_p,0)\circ\tilde{\gamma}'}+\x{\iota_k}{\tilde{\gamma}\circ(0,\iota_q)}+\x{\iota_k}{\tilde{\gamma}\circ\tilde{\gamma}'}=\delta_{kp}\tilde{\alpha}'_p-\delta_{kq}\tilde{\alpha}_q=0$ for all $k\in\{1,\ldots,n\}$. Indeed, to obtain this result, we used Proposition~\ref{important:chi:map:proposition} and the facts that $\alpha_p=1=\alpha_q'$ and $\beta_p=\beta_q'=0$. For $p\neq q$, this yields the requirement $\beta_p'=\tilde{\alpha}_p'=0$ and $\beta_q=\tilde{\alpha}_q=0$. For $p=q$, one has, by virtue of definition, $\beta_p'=\tilde{\alpha}_p'=0$ and $\beta_q=\tilde{\alpha}_q=0$. Moreover, by virtue of the same argument as before, for $[g_\sigma^\gamma,g_{\sigma'}^{\gamma'}]\in\hat{A}_n^0\oplus\hat{A}_n^=$ to be a valid assumption, one must have, for every $k\in\{1,\ldots,n\}$, that either $\gamma+\gamma'{}^\dag-\tau_k\in\N_=^{2n}$ or $\x{\iota_k}{\gamma\circ\gamma'}=0$. The condition $\gamma+\gamma'{}^\dag-\tau_k\in\N_=^{2n}$ implies $\alpha_k+\beta_k'=\beta_k+\alpha_k'$ for all $k\in\{1,\ldots,n\}$. Specifically $1=\alpha_p'-\beta_p'=\alpha_q-\beta_q$. Combined with the previously derived conditions $\beta_p'=0$ and $\beta_q=0$, we find $\alpha_p=\alpha_q=\alpha_p'=\alpha_q'=1$ and $\beta_p=\beta_q=\beta_p'=\beta_q'=0$. The assumption that $g_\sigma^\gamma,g_{\sigma'}^{\gamma'}\in\hat{A}_n^\mathrm{om}$ implies $|S^\neq(\gamma)|=|S^\neq(\gamma')|=1$. It therefore follows that we must have $p=q$ in order for $\gamma+\gamma'{}^\dag-\tau_k\in\N_=^{2n}$ to hold for any $k\in\{1,\ldots,n\}$. If this is not the case, i.e., if $p\neq q$, and consequently $\gamma+\gamma'{}^\dag-\tau_k\notin \N_=^{2n}$ for all $k\in\{1,\ldots,n\}$, then we require $\x{\iota_k}{\gamma\circ\gamma'}=0$ for all $k\in\{1,\ldots,n\}$. This decomposes as $\x{\iota_k}{\gamma\circ\gamma'}=\x{\iota_k}{((\iota_p,0)+\tilde{\gamma})\circ((\iota_q,0)+\tilde{\gamma}')}=\x{\iota_k}{(\iota_p,0)\circ(\iota_q,0)}+\x{\iota_k}{(\iota_p,0)\circ\tilde{\gamma}'}+\x{\iota_k}{\tilde{\gamma}\circ(\iota_q,0)}+\x{\iota_k}{\tilde{\gamma}\circ\tilde{\gamma}'}=\delta_{pq}\delta_{kp}+\delta_{kp}\tilde{\alpha}_p'+\delta_{kq}\tilde{\alpha}_q=0$ for all $k\in\{1,\ldots,n\}$. Since we are considering the case $p\neq q$, this condition implies $\alpha_p'=\tilde{\alpha}_p'=0=\alpha_q=\tilde{\alpha}_q$. The requirements $S^\neq(\gamma)=\{p\}$ and $S^\neq(\gamma')=\{q\}$ consequently imply $\beta_p'=0=\beta_q$ and therefore
$S^\neq(\gamma)\subseteq S^0(\gamma')$ and $S^\neq(\gamma')\subseteq S^0(\gamma)$. By virtue of Theorem~\ref{important:theorem:commutators}, we thus obtain $[g_\sigma^\gamma,g_{\sigma'}^{\gamma'}]=0$. This leaves us, in the case $p=q\equiv k$, with the task of computing
\begin{align}\label{eqn:commutator:two:om:elements:with:same:unequal}
    [g_\sigma^{(\iota_k,0)}a^{\tilde{\gamma}},g_{\sigma'}^{(\iota_k,0)}a^{\tilde{\gamma}'}]=[g_\sigma^{(\iota_k,0)},g_{\sigma'}^{(\iota_k,0)}]a^{\tilde{\gamma}'}a^{\tilde{\gamma}}=i(\sigma'-\sigma)a^{\tilde{\gamma}'}a^{\tilde{\gamma}},
\end{align}
where the last equality follows from Equation~\eqref{eq:single-mode-commutator}. Furthermore, by an application of Lemma~\ref{lem:normal:ordering}, one clearly has $i(\sigma'-\sigma)a^{\tilde{\gamma}'}a^{\tilde{\gamma}}\in\hat{A}_n^0\oplus\hat{A}_n^=$.

To summarize, we have shown that $[g_\sigma^\gamma,g_{\sigma'}^{\gamma'}]\in\hat{A}_n^0\oplus\hat{A}_n^=$ is possible only if $S^\neq(\gamma)=S^\neq(\gamma')$ (i.e., if $p=q$), or if $S^\neq(\gamma')\subseteq S^0(\gamma)$ and $S^\neq(\gamma)\subseteq S^0(\gamma')$ (i.e., if $[g_\sigma^\gamma,g_{\sigma'}^{\gamma'}]=0$). In both cases, one has $S^\neq(\gamma)\cap S^=(\gamma')=\emptyset=S^\neq(\gamma')\cap S^=(\gamma)$, since the sets $S^\neq(\hat{\gamma})$, $S^=(\hat{\gamma})$, and $S^0(\hat{\gamma})$ are pairwise disjoint for all multi-indices $\hat{\gamma}\in\Np{2n}$. This must be true for all pairs of elements $g_\sigma^\gamma,g_{\sigma'}^{\gamma'}\in\mathcal{G}^\mathrm{om}$, which implies
\begin{align*}
    \emptyset=\bigcup_{g_\sigma^\gamma\in\mathcal{G}^\mathrm{om}}S^\neq(\gamma)\cap\bigcup_{g_\sigma^\gamma\in\mathcal{G}^\mathrm{om}}S^=(\gamma)=\Smax{\neq}{\mathcal{G}^\mathrm{om}}\cap\Smax{=}{\mathcal{G}^\mathrm{om}},
\end{align*}
where the second equality follows from Lemma~\ref{lemma:Smax:Smin:properties}. This shows that condition~\conditionref{cond:om-commutators:1}, $[\mathcal{G}^\mathrm{om},\mathcal{G}^\mathrm{om}]\subseteq\mathfrak{a}_{\mathcal{G}^\mathrm{om}}\subseteq\hat{A}_n^0\oplus\hat{A}_n^=$, implies condition~\conditionref{cond:om-commutators:3}, $\Smax{\neq}{\mathcal{G}^\mathrm{om}}\cap\Smax{=}{\mathcal{G}^\mathrm{om}}=\emptyset$. Moreover, it is clear that condition~\conditionref{cond:om-commutators:1} also implies condition~\conditionref{cond:om-commutators:2}, $\PP{[\mathcal{G}^\mathrm{om},\mathcal{G}^\mathrm{om}]}{\hat{A}_n^\perp}\subseteq\{0\}$, since $\PP{\hat{A}_n^0\oplus\hat{A}_n^=}{\hat{A}_n^\perp}=\{0\}$.

Now suppose that condition~\conditionref{cond:om-commutators:3} holds, i.e., $\Smax{\neq}{\mathcal{G}^\mathrm{om}}\cap\Smax{=}{\mathcal{G}^\mathrm{om}}=\emptyset$. In this case, for any pair of elements $g_\sigma^\gamma,g_{\sigma'}^{\gamma'}\in\mathcal{G}^\mathrm{om}$, one must have either $S^\neq(\gamma)=S^\neq(\gamma')=\{p\}$ or $S^\neq(\gamma)\subseteq S^0(\gamma')$ and $S^\neq(\gamma')\subseteq S^0(\gamma)$. In the former case, by virtue of equation~\eqref{eqn:commutator:two:om:elements:with:same:unequal} and Lemma~\ref{lem:normal:ordering}, one has $[g_\sigma^\gamma,g_{\sigma'}^{\gamma'}]\in\mathfrak{a}_{\mathcal{G}^\mathrm{om}}\subseteq\hat{A}_n^0\oplus\hat{A}_n^=$. In the latter case, Theorem~\ref{important:theorem:commutators} implies$[g_\sigma^\gamma,g_{\sigma'}^{\gamma'}]=0$. Since $\PP{\hat{A}_n^0\oplus\hat{A}_n^=}{\hat{A}_n^\perp}=\{0\}$, we have shown that condition~\conditionref{cond:om-commutators:3} implies condition~\conditionref{cond:om-commutators:2}, and that condition~\conditionref{cond:om-commutators:3} also  implies condition~\conditionref{cond:om-commutators:1}. For the remaining implication, suppose that condition~\conditionref{cond:om-commutators:3} fails. Then there exist two generators $g_\sigma^\gamma,g_{\sigma'}^{\gamma'}\in\mathcal{G}^\mathrm{om}$ with $p\in S^\neq(\gamma)\cap S^=(\gamma')$ and $S^\neq(\gamma')=\{q\}$. Hence, it holds that $p\neq q$. The leading term of the commutator $[g_\sigma^\gamma, g_{\sigma'}^{\gamma'}]$ with multi-index $\gamma+\gamma'-\tau_p$ has according to Theorem~\ref{important:two:generator:general:commutator} a coefficient $\x{\iota_p}{\gamma\circ\gamma'{}^\dag}=\tilde{\alpha}'_p>0$, up to a sign factor. This corresponding non-vanishing generator has degree at least four and satisfies $p,q\in S^\neq(\gamma+\gamma'-\tau_p)$. Thus, this generator lies in $\hat{A}_n^\perp$. The other terms of the first sum in Equation~\eqref{generator:commutator:expression} subtract a different $\tau_k$ in their multi-indices, while the second sum has opposite imbalances at $p$ and $q$. Thus this term cannot cancel, contrary to condition~\conditionref{cond:om-commutators:2}. Thus, we have established that the three conditions~\conditionref{cond:om-commutators:1},~\conditionref{cond:om-commutators:2}, and~\conditionref{cond:om-commutators:3} are equivalent.
\end{proof}

\begin{proposition}\label{consideration:04}
    Let $\mathcal{G}^2\subseteq\hat{A}_n^2$ be a set of generators from $\hat{A}_n^2$ and $\mathcal{G}^\mathrm{om}\subseteq\hat{A}_n^\mathrm{om}$ a set of generators from $\hat{A}_n^\mathrm{om}$. Then, the following two conditions are equivalent:
    \setcounter{theoremcondition}{0}\conditionmark\label{cond:quadratic-om:1} $[\mathcal{G}^2,\mathcal{G}^\mathrm{om}]\subseteq\hat{A}_n^\mathrm{om}$, and \conditionmark\label{cond:quadratic-om:2} $\Smax{\neq}{\mathcal{G}^2}\cap\Smax{=}{\mathcal{G}^\mathrm{om}}=\emptyset$ .
\end{proposition}

\begin{proof}
One direction can be shown by straightforward algebra. Let $g_\sigma^\gamma\in\mathcal{G}^2$ and $g_{\sigma'}^{(\iota_p,0)}a^{\tilde{\gamma}}=g_{\sigma'}^{\gamma'}\in\mathcal{G}^\mathrm{om}$ with $S^\neq (\gamma)\cap S^=(\gamma')=\emptyset$. Then, one has three distinct cases for $g_\sigma^\gamma$: \proofbranchanchor{a}\label{alternative:quadratic-types:a}(a) this generator is a single-mode-squeezing operator, i.e., $\gamma=(2\iota_j,0)$; \proofbranchanchor{b}\label{alternative:quadratic-types:b}(b) the generator is a two-mode-squeezing operator, i.e., $\gamma=(\iota_j+\iota_q,0)$ with $j<q$; \proofbranchanchor{c}\label{alternative:quadratic-types:c}(c) the generator is a mode-mixing operator, i.e., $\gamma=(\iota_j,\iota_q)$ with $j<q$. A direct calculation yields, for each of these cases, respectively:
\begin{subequations}
    \begin{align*}
        [g_\sigma^{(2\iota_j,0)},g_{\sigma'}^{(\iota_p,0)}a^{\tilde{\gamma}}]&=[g_\sigma^{(2\iota_j,0)},g_{\sigma'}^{(\iota_p,0)}]a^{\tilde{\gamma}}=-(2\delta_{\sigma\sigma'}+(\sigma-\sigma'))\,\delta_{jp}\,g_{-\sigma\sigma'}^{(\iota_p,0)}a^{\tilde{\gamma}},
    \end{align*}
    \begin{align*}
        [g_\sigma^{(\iota_j+\iota_q,0)},g_{\sigma'}^{(\iota_p,0)}a^{\tilde{\gamma}}]&=[g_\sigma^{(\iota_j+\iota_q,0)},g_{\sigma'}^{(\iota_p,0)}]a^{\tilde{\gamma}}=-\frac{1}{2}(2\delta_{\sigma\sigma'}+(\sigma-\sigma'))\left(\delta_{jp}\,g_{-\sigma\sigma'}^{(\iota_q,0)}a^{\tilde{\gamma}}+\delta_{qp}\,g_{-\sigma\sigma'}^{(\iota_j,0)}a^{\tilde{\gamma}}\right),
    \end{align*}
    \begin{align*}
        [g_\sigma^{(\iota_j,\iota_q)},g_{\sigma'}^{(\iota_p,0)}a^{\tilde{\gamma}}]&=[g_\sigma^{(\iota_j,\iota_q)},g_{\sigma'}^{(\iota_p,0)}]a^{\tilde{\gamma}}=\frac{1}{2}\left((2\delta_{\sigma\sigma'}-(\sigma-\sigma'))\delta_{jp}g_{-\sigma\sigma'}^{(\iota_q,0)}a^{\tilde{\gamma}}+((\sigma+\sigma')+\sigma'(\sigma-\sigma'))\delta_{qp}g_{-\sigma\sigma'}^{(\iota_j,0)}a^{\tilde{\gamma}}\right).
    \end{align*}
\end{subequations}
From these expressions, it is clear that  $[g_\sigma^\gamma,g_{\sigma'}^{\gamma'}]\in \hat{A}_n^\mathrm{om}$ whenever $S^\neq(\gamma)\cap S^=(\gamma')=\emptyset$. If this condition holds for all pairs of generators $g_\sigma^\gamma\in\mathcal{G}^2$ and $g_{\sigma'}^{\gamma'}\in\mathcal{G}^\mathrm{om}$, i.e., if $\Smax{\neq}{\mathcal{G}^2}\cap \Smax{=}{\mathcal{G}^\mathrm{om}}=\emptyset$, then we obtain $[\mathcal{G}^2,\mathcal{G}^\mathrm{om}]\subseteq\hat{A}_n^\mathrm{om}$. This shows that condition~\conditionref{cond:quadratic-om:2} implies condition~\conditionref{cond:quadratic-om:1}.

Now assume that $\Smax{\neq}{\mathcal{G}^2}\cap \Smax{=}{\mathcal{G}^\mathrm{om}}\neq\emptyset$. Then there exists a generator $g_\sigma^\gamma\in\mathcal{G}^2$ and a second generator $g_{\sigma'}^{(\iota_p,0)}a^{\tilde{\gamma}'}=g_{\sigma'}^{\gamma'}\in\mathcal{G}^\mathrm{om}$ together with an index $q\in S^\neq(\gamma)\cap S^=(\gamma')$. Note that $p\neq q$, since $p\in S^\neq(\gamma')$, which is, by virtue of definition, disjoint from the set $S^=(\gamma')$, which contains the index $q$. We can now use Theorem~\ref{important:two:generator:general:commutator} to compute
\begin{align*}
    [g_\sigma^\gamma,g_{\sigma'}^{\gamma'}]\upto{|\gamma'|}\hat{\epsilon}\sum_{k=1}^{n}\x{\iota_k}{\gamma\circ\gamma'{}^\dag}g_{-\sigma\sigma'}^{\gamma+\gamma'-\tau_k}+\hat{\epsilon}'\sum_{k=1}^{n}\x{\iota_k}{\gamma\circ\gamma'}g_{-\sigma\sigma'}^{\Theta(\gamma+\gamma'{}^\dag)-\tau_k},
\end{align*}
It is clear that the generators appearing in the expansion above are linearly independent if they do not vanish; that is, multiple terms cannot cancel each other. Define now $\gamma{}'':=\gamma+\gamma'-\tau_q$, where we recognize that $|\gamma{}''|=|\gamma'|\geq 3$. As before, we have to consider multiple options:
\begin{argcases}
    \item\label{case:quadratic-om:1} $\gamma=(2\iota_q,0)$: Here, one has $\alpha_q{}''=1+\tilde{\alpha}_q'\neq\tilde{\alpha}_q'-1=\beta_q{}''$, $\alpha_p{}''=1\neq0=\beta_p{}''$, and $\x{\iota_q}{\gamma\circ\gamma'{}^\dag}=2\tilde{\alpha}_q'\neq 0$. This implies $g_{-\sigma\sigma'}^{\gamma{}''}\in\hat{A}_n^\perp$.
    \item\label{case:quadratic-om:2} $\gamma=(\iota_q,\iota_j)$ with $q<j$ and $j\neq p$ (the case $j=p$ will be covered later): Here, $\alpha_q{}''=\tilde{\alpha}_q'\neq\tilde{\alpha}_q'-1=\beta_q{}''$, $\alpha_p{}''=1\neq0=\beta_p{}''$, and $\x{\iota_q}{\gamma\circ\gamma'{}^\dag}=\tilde{\alpha}_q'\neq 0$. Hence, $g_{-\sigma\sigma'}^{\gamma{}''}\in\hat{A}_n^\perp$.
    \item\label{case:quadratic-om:3} $\gamma=(\iota_j,\iota_q)$ with $j<q$: In this situation, one has $\alpha_q{}''=\tilde{\alpha}_q'-1\neq\tilde{\alpha}_q'=\beta_q{}''$, $\alpha_p{}''=1+\delta_{jp}\neq0=\beta_p{}''$, and $\x{\iota_q}{\gamma\circ\gamma'{}^\dag}=-\tilde{\alpha}_q'\neq 0$. Consequently, $g_{-\sigma\sigma'}^{\gamma{}''}\in\hat{A}_n^\perp$.
    \item\label{case:quadratic-om:4} $\gamma=(\iota_q+\iota_j,0)$ with $j\neq q$: Here, $\alpha_q{}''=\tilde{\alpha}_q'\neq\tilde{\alpha}_q'-1=\beta_q{}''$, $\alpha_p{}''=1+\delta_{jp}\neq 0=\beta_p{}''$, and $\x{\iota_q}{\gamma\circ\gamma'{}^\dag}=\tilde{\alpha}_q'\neq 0$. This implies $g_{-\sigma\sigma'}^{\gamma{}''}\in\hat{A}_n^\perp$.
\end{argcases}
This leaves us with the case $\gamma=(\iota_{q'},\iota_{p'})$ with $p',q'\in\{p,q\}$ and $p'\neq q'$. For convenience, we define  $\gamma{}''{}':=\Theta(\gamma+\gamma'{}^\dag)-\tau_q$ and distinguish the following two cases:
\begin{argcases}
    \item\label{case:quadratic-om-order:1} $q<p$: Here, one has $\alpha_q{}''{}'=\tilde{\alpha}_q'\neq \tilde{\alpha}_q'-1=\beta_q'''$, $\alpha_p{}''{}'=0\neq 2=\beta_p{}''{}'$, and $\x{\iota_q}{\gamma\circ\gamma'}=\tilde{\alpha}_q'\neq 0$. Hence, $g_{-\sigma\sigma'}^{\gamma{}''{}'}\in\hat{A}_n^\perp$.
    \item\label{case:quadratic-om-order:2} $q>p$: In this situation, one must have $q'=p$ and $p'=q$ in order for $\gamma$ to satisfy $\gamma\geq \gamma^\dag$. This is covered by Case~\ref{case:quadratic-om:3} with $j=p$. Thus, we have already seen that $[g_\sigma^\gamma,g_{\sigma'}^{\gamma'}]$ has non-trivial support in $\hat{A}_n^\perp$.
\end{argcases}
In all of these cases, one has $\PP{\{[g_\sigma^\gamma,g_{\sigma'}^{\gamma'}]\}}{\hat{A}_n^\perp}\not\subseteq\{0\}$, i.e., $[\mathcal{G}^2,\mathcal{G}^\mathrm{om}]\not\subseteq\hat{A}_n^\mathrm{om}$. Thus, we have shown by contraposition that~\conditionref{cond:quadratic-om:1} implies~\conditionref{cond:quadratic-om:2}, which finally establishes that~\conditionref{cond:quadratic-om:1} and~\conditionref{cond:quadratic-om:2} are equivalent statements.
\end{proof}

We recall the following sufficient condition for finite-dimensionality from~\cite{Bruschi:Xuereb:2024}:

\begin{lemma}[Finiteness criterion for quadratic and optomechanical generators {\cite[Theorem~54]{Bruschi:Xuereb:2024}}]\label{lem:quadratic-om-finiteness}
    Let $\mathcal{G}^2\subseteq\hat{A}_n^2$ and $\mathcal{G}^\mathrm{om}\subseteq\hat{A}_n^\mathrm{om}$ be finite sets of generators. Assume that
    \begin{argconditions}
        \item\label{cond:quadratic-om-finite:1} $[\mathcal{G}^2,\mathcal{G}^\mathrm{om}]\subseteq\hat{A}_n^\mathrm{om}$ and
        \item\label{cond:quadratic-om-finite:2} $\PP{[\mathcal{G}^\mathrm{om},\mathcal{G}^\mathrm{om}]}{\hat{A}_n^\perp}\subseteq\{0\}$.
    \end{argconditions}
    Then the dynamical Lie algebra $\lie{\{ia_k^\dag a_k\;:\;k\in\{1,\ldots,n\}\}\cup\mathcal{G}^2\cup\mathcal{G}^\mathrm{om}}$ is finite dimensional.
\end{lemma}

Indeed, the generating family contains no perpendicular or higher-degree diagonal generators, so conditions~(i) and~(ii) of the cited theorem hold automatically. Its conditions~(iii) and~(iv) are precisely the two assumptions above.

We now apply Lemma~\ref{lem:om-overlap-infinite} to two optomechanical-like generators:
\begin{lemma}\label{lem:om-pair-infinite}
    Let $\mathcal{F}$ be a finite, non-empty set of free Hamiltonians and let $\mathcal{G}^\mathrm{om}$ be a set of generators from $\hat{A}_n^\mathrm{om}$. Then the Lie algebra $\g:=\lie{\mathcal{F}\cup\mathcal{G}^\mathrm{om}}$ is infinite-dimensional if
    \begin{align*}
        \Smax{\neq}{\mathcal{G}^\mathrm{om}}\cap\Smax{=}{\mathcal{G}^\mathrm{om}}\neq\emptyset.
    \end{align*}
\end{lemma}
\begin{proof}
    By assumption, there exist two distinct generators $g_\sigma^\gamma,g_{\hat{\sigma}}^{\hat{\gamma}}\in\mathcal{G}^\mathrm{om}$ such that $S^=(\gamma)\cap S^\neq(\hat{\gamma})\neq\emptyset$. Choosing any free Hamiltonian $X\in\mathcal{F}$, we conclude by virtue of Lemma~\ref{lem:om-overlap-infinite} that $\g$ contains the infinite-dimensional Lie subalgebra $\lie{\{X,g_\sigma^\gamma,g_{\hat{\sigma}}^{\hat{\gamma}}\}}$, making $\g$ also infinite-dimensional.
\end{proof}

\begin{lemma}\label{lem:g:infinite:dim:2:om:condition}
    Let $\mathcal{F}$ be a finite, non-empty set of free Hamiltonians $X^{(j)}\in\mathcal{F}$, let $\mathcal{G}^2$ be a set of generators contained in $\hat{A}_n^2$, and $\mathcal{G}^\mathrm{om}$ a set of generators from $\hat{A}_n^\mathrm{om}$. Then, the Lie algebra $\g:=\lie{\mathcal{F}\cup\mathcal{G}^2\cup\mathcal{G}^\mathrm{om}}$ is infinite-dimensional if $\Smax{\neq}{\mathcal{G}^2}\cap\Smax{=}{\mathcal{G}^\mathrm{om}}\neq\emptyset$.
\end{lemma}

\begin{proof}
    By assumption, there exist two distinct generators $g_\sigma^\gamma\in\mathcal{G}^\mathrm{om}$ and $g_{\hat{\sigma}}^{\hat{\gamma}}\in\mathcal{G}^2$ such that $S^=(\gamma)\cap S^\neq(\hat{\gamma})\neq\emptyset$. We may choose any free Hamiltonian $X\in\mathcal{F}$. By virtue of Lemma~\ref{lem:om-overlap-infinite}, the Lie subalgebra $\lie{\{X,g_\sigma^\gamma,g_{\hat{\sigma}}^{\hat{\gamma}}\}}$ of $\g$ is infinite-dimensional, making $\g$ itself infinite-dimensional.
\end{proof}

\begin{proposition}\label{consideration:05}
    Let $\mathcal{F}:=\{X^{(\ell)}\}_{\ell\in\mathcal{L}}$ be a finite, non-empty set of free Hamiltonians. Furthermore, let $\mathcal{G}^1\subseteq\hat{A}_n^1$ and $\mathcal{G}^\mathrm{om}\subseteq\hat{A}_n^\mathrm{om}$ be two finite sets of generators.
    Then the following three conditions are equivalent: \setcounter{theoremcondition}{0}\conditionmark\label{cond:linear-om:1} $[\mathcal{G}^1,\mathcal{G}^\mathrm{om}]\subseteq \hat{A}_n^0\oplus\hat{A}_n^=$, \conditionmark\label{cond:linear-om:2} $[\mathcal{G}^1,\mathcal{G}^\mathrm{om}]\subseteq\mathfrak{a}^\mathrm{om}_{1}=\vspan{g_+^{\tilde{\gamma}}=2ia^{\tilde{\gamma}}:g_\sigma^{(\iota_q,0)}a^{\tilde{\gamma}}\in\mathcal{G}^\mathrm{om}}$, and \conditionmark\label{cond:linear-om:3} $\Smax{\neq}{\mathcal{G}^1}\cap\Smax{=}{\mathcal{G}^\mathrm{om}}=\emptyset$.

    Moreover, whenever $\Smax{\neq}{\mathcal{G}^\mathrm{om}}\cap \Smax{=}{\mathcal{G}^\mathrm{om}}=\emptyset$, the following three conditions are also equivalent: \setcounter{theoremcondition}{3}\conditionmark\label{cond:linear-om:4}~$\mathcal{G}:=\mathcal{F}\cup\mathcal{G}^1\cup\mathcal{G}^\mathrm{om}$ generates an infinite-dimensional Lie algebra $\g:=\langle\mathcal{G}\rangle_\mathrm{Lie}$, \conditionmark\label{cond:linear-om:5} $[\mathcal{G}^1,\mathcal{G}^\mathrm{om}]\not\subseteq\hat{A}_n^0\oplus\hat{A}_n^=$, and \conditionmark\label{cond:linear-om:6}~$\Smax{\neq}{\mathcal{G}^1}\cap\Smax{=}{\mathcal{G}^\mathrm{om}}\neq\emptyset$.
\end{proposition}

\begin{proof}
    Let $g_\sigma^\gamma=g_\sigma^{(\iota_p,0)}\in\mathcal{G}^1$, and $g_{\sigma'}^{\gamma'}=g^{(\iota_q,0)}_{\sigma'}a^{\tilde{\gamma}}\in\mathcal{G}^\mathrm{om}$ with $\tilde{\gamma}\in\N_=^{2n}\setminus\{0\}$. We 
    consider the following two options: \proofbranchanchor{a}\label{alternative:linear-om-support:a}(a) $\tilde{\alpha}_p=0$, and \proofbranchanchor{b}\label{alternative:linear-om-support:b}(b) $\tilde{\alpha}_p\geq 1$. Let us start with alternative (\ref{alternative:linear-om-support:a}). In this situation, one has $S^\neq(\gamma)\cap S^=(\gamma')=\emptyset$. We can compute explicitly:
    \begin{align*}
        [g_\sigma^\gamma,g_{\sigma'}^{\gamma'}]=[g_\sigma^{(\iota_p,0)},g_{\sigma'}^{(\iota_q,0)}a^{\tilde{\gamma}}]=[g_\sigma^{(\iota_p,0)},g_{\sigma'}^{(\iota_q,0)}]a^{\tilde{\gamma}}=i(\sigma'-\sigma)a^{\tilde{\gamma}}\delta_{pq}\in\mathfrak{a}^\mathrm{om}_{1}\subseteq\hat{A}_n^0\oplus\hat{A}_n^=.
    \end{align*}
    Let us now move on to alternative (\ref{alternative:linear-om-support:b}), i.e., $\tilde{\alpha}_p\geq 1$, which immediately implies  $p\neq q$ and $S^\neq(\gamma)\cap S^=(\gamma')=\{p\}\neq\emptyset$. In this case, one computes:
    \begin{align*}
        [g_\sigma^\gamma,g_{\sigma'}^{\gamma'}]&=\frac{1}{2i}g_{\sigma'}^{(\iota_q,0)}a^{\tilde{\gamma}-\tilde{\alpha}_p\tau_p}[g_\sigma^{(\iota_p,0)},g_+^{\tilde{\alpha}_p\tau_p}]=i\tilde{\alpha}_p\sigma g_{\sigma'}^{(\iota_q,0)}a^{\tilde{\gamma}-\tilde{\alpha}_p\tau_p}g_{-\sigma}^{\tilde{\alpha}_p\tau_p-(0,\iota_p)}.
    \end{align*}
    Here we used the observation that $a^{\tilde{\alpha}_p\tau_p}=g_+^{\tilde{\alpha}_p\tau_p}/(2i)$, as well as the identity
    \begin{align*}
        [g_\sigma^{(\iota_p,0)},g_+^{\tilde{\alpha}_p\tau_p}]=-2\sigma\tilde{\alpha}_pg_{-\sigma}^{\tilde{\alpha}_p\tau_p-(0,\iota_p)}.
    \end{align*}
    We can now proceed by recombining the product of generators:
    \begin{align*}
        [g_\sigma^\gamma,g_{\sigma'}^{\gamma'}]&=\hat{\epsilon}\tilde{\alpha}_pg_{-\sigma\sigma'}^{\tilde{\alpha}_p\tau_p+(\iota_q,-\iota_p)}a^{\tilde{\gamma}-\tilde{\alpha}_p\tau_p}+\hat{\epsilon}'\tilde{\alpha}_pg_{-\sigma\sigma'}^{\Theta(\tilde{\alpha}_p\tau_p+(0,\iota_q-\iota_p))}a^{\tilde{\gamma}-\tilde{\alpha}_p\tau_p}\in\hat{A}_n^2\oplus\hat{A}_n^\perp,
    \end{align*}
    where $\hat{\epsilon},\hat{\epsilon}'\in\{\pm\}$ depend on $\sigma,\sigma'$ and on the sign of $p-q$. This can be verified by expanding the generators into terms of the form $a^{\hat{\gamma}}$ and recombining them in an appropriate fashion. This shows that for two generators $g_\sigma^\gamma\in\mathcal{G}^1$ and $g_{\sigma'}^{\gamma'}\in\mathcal{G}^{\mathrm{om}}$, one has $[g_\sigma^\gamma,g_{\sigma'}^{\gamma'}]\in\mathfrak{a}_1^\mathrm{om}\subseteq\hat{A}_n^0\oplus\hat{A}_n^=$ whenever $S^\neq(\gamma)\cap S^=(\gamma')=\emptyset$, while $[g_\sigma^\gamma,g_{\sigma'}^{\gamma'}]\notin\mathfrak{a}_1^\mathrm{om}$ and $[g_\sigma^\gamma,g_{\sigma'}^{\gamma'}]\notin\hat{A}_n^0\oplus\hat{A}_n^=$, whenever $S^\neq(\gamma)\cap S^=(\gamma')\neq\emptyset$. Thus, if for all $g_\sigma^\gamma\in\mathcal{G}^1$ and $g_{\sigma'}^{\gamma'}$ the condition $S^\neq(\gamma)\cap S^=(\gamma')=\emptyset$, i.e., $\Smax{\neq}{\mathcal{G}^1}\cap\Smax{=}{\mathcal{G}^\mathrm{om}}=\emptyset$, holds, then $[\mathcal{G}^1,\mathcal{G}^\mathrm{om}]\subseteq\mathfrak{a}_1^\mathrm{om}\subseteq\hat{A}_n^0\oplus\hat{A}_n^=$. However, if there exists a pair of generators $g_\sigma^\gamma\in\mathcal{G}^1$ and $g_{\sigma'}^{\gamma'}\in\mathcal{G}^\mathrm{om}$ such that $S^\neq(\gamma)\cap S^=(\gamma')\neq\emptyset$, and therefore also $\Smax{\neq}{\mathcal{G}^1}\cap\Smax{=}{\mathcal{G}^\mathrm{om}}\neq\emptyset$, then $[\mathcal{G}^1,\mathcal{G}^\mathrm{om}]\not\subseteq\hat{A}_n^0\oplus\hat{A}_n^=\supseteq \mathfrak{a}_1^\mathrm{om}$. Hence, condition~\conditionref{cond:linear-om:1} implies both~\conditionref{cond:linear-om:2} and~\conditionref{cond:linear-om:3}, and violating condition~\conditionref{cond:linear-om:1} implies a violation of conditions~\conditionref{cond:linear-om:2} and~\conditionref{cond:linear-om:3}. This proves that the three conditions~\conditionref{cond:linear-om:1},~\conditionref{cond:linear-om:2}, and~\conditionref{cond:linear-om:3} are equivalent.
    
    Let us proceed with the second part of the proof and assume that $\Smax{\neq}{\mathcal{G}^1}\cap\Smax{=}{\mathcal{G}^\mathrm{om}}\neq\emptyset$. Then there exist two generators $g_\sigma^\gamma=g_\sigma^{(\iota_p,0)}\in\mathcal{G}^1$ and $g_{\sigma'}^{\gamma'}=g_{\sigma'}^{(\iota_q,0)}a^{\tilde{\gamma}}\in\mathcal{G}^\mathrm{om}$, such that $p\neq q$ and $\tilde{\alpha}_p\geq 1$. Our goal is now to show that the Lie algebra $\g:=\lie{\mathcal{F}\cup\{g_\sigma^\gamma,g_{\sigma'}^{\gamma'}\}}$ is infinite-dimensional. By virtue of Lemmata~\ref{lemma:no:om:elements:centralizer:x} and~\ref{obvious:lemma:first}, one has $g_+^{\gamma},g_-^\gamma\in\g$ and $g_+^{\gamma'},g_-^{\gamma'}\in\g$. A straightforward calculation then yields:
    \begin{align*}
        [g_+^\gamma,g_{+}^{\gamma'}]&=-\tilde{\alpha}_p\left(g_{-}^{\tilde{\alpha}_p\tau_p+(\iota_q,-\iota_p)}a^{\tilde{\gamma}-\tilde{\alpha}_p\tau_p}+E(p,q)g_{-}^{\Theta(\tilde{\alpha}_p\tau_p+(0,\iota_q-\iota_p))}a^{\tilde{\gamma}-\tilde{\alpha}_p\tau_p}\right),\\
        [g_-^\gamma,g_{-}^{\gamma'}]&=\tilde{\alpha}_p\left(g_{-}^{\tilde{\alpha}_p\tau_p+(\iota_q,-\iota_p)}a^{\tilde{\gamma}-\tilde{\alpha}_p\tau_p}-E(p,q)g_{-}^{\Theta(\tilde{\alpha}_p\tau_p+(0,\iota_q-\iota_p))}a^{\tilde{\gamma}-\tilde{\alpha}_p\tau_p}\right),
    \end{align*}
    where, in accordance with Definition~\ref{definition:basic:maps}\conditionref{def:basic:theta}, we abbreviate $ E(p,q):=E\bigl(\tilde{\alpha}_p\tau_p+(0,\iota_q-\iota_p)\bigr)$, so that $E(p,q)=+1$ if $p<q$ and $E(p,q)=-1$ if $p>q$. We can conclude that $g_{-}^{\tilde{\alpha}_p\tau_p+(\iota_q,-\iota_p)}a^{\tilde{\gamma}-\tilde{\alpha}_p\tau_p}\in \g$, since
    \begin{align*}
        g_{-}^{\tilde{\alpha}_p\tau_p+(\iota_q,-\iota_p)}a^{\tilde{\gamma}-\tilde{\alpha}_p\tau_p}=\frac{1}{2\tilde{\alpha}_p}\left([g_-^{\gamma},g_-^{\gamma'}]-[g_+^{\gamma},g_+^{\gamma'}]\right).
    \end{align*}
    It is furthermore clear that $g_{-}^{\tilde{\alpha}_p\tau_p+(\iota_q,-\iota_p)}a^{\tilde{\gamma}-\tilde{\alpha}_p\tau_p}=g_-^{\tilde{\gamma}+(\iota_q,-\iota_p)}\in \hat{A}_{n,\mathrm{co}}^2\oplus\hat{A}_{n,\mathrm{co}}^\perp$. To see that $g_-^{\tilde{\gamma}+(\iota_q,-\iota_p)}\notin C_{\hat{A}_n}(\mathcal{F})$ note that this generator commutes with a free Hamiltonian $X\in\hat{A}_n^0$ if and only if $\x{\vec{X}}{\tilde{\gamma}+(\iota_q,-\iota_p)}=x_p+x_q=0$, which is prohibited by virtue of Definition~\ref{definition:elements:a0}, due to the requirement that $x_k>0$ for all $k\in\{1,\ldots,n\}$. Thus, if $g_{-}^{\tilde{\gamma}+(\iota_q,-\iota_p)}\in \hat{A}_{n,\mathrm{co}}^\perp$ it follows that the Lie algebra $\g=\lie{\mathcal{F}\cup\{g_\sigma^\gamma,g_{\sigma'}^{\gamma'}\}}$ is infinite-dimensional by virtue of Lemma~\ref{lem:g:pm:perp:infinite:dimensional}. Consequently, the Lie algebra $\g':=\lie{\mathcal{F}\cup\mathcal{G}^1\cup\mathcal{G}^\mathrm{om}}$ would also be infinite-dimensional as it contains $\g$.

    If, on the other hand, $g_{-}^{\tilde{\gamma}+(\iota_q,-\iota_p)}\in \hat{A}_{n,\mathrm{co}}^2$ one has $|\tilde{\gamma}+(\iota_q,-\iota_p)|=|\tilde{\gamma}|=2\tilde{\alpha}_p=2$, and consequently $g_{-}^{\tilde{\gamma}+(\iota_q,-\iota_p)}=g_-^{(\iota_p+\iota_q,0)}$. Moreover, $S^\neq((\iota_p+\iota_q,0))\cap S^=(\gamma')=\{p\}\neq\emptyset$. Thus, by virtue of Lemma~\ref{lem:g:infinite:dim:2:om:condition}, the Lie algebra $\g':=\lie{\mathcal{F}\cup\mathcal{G}^1\cup\mathcal{G}^\mathrm{om}}$ contains the infinite-dimensional Lie subalgebra $\lie{\mathcal{F}\cup \{g_-^{(\iota_p+\iota_q,0)},g_{\sigma'}^{\gamma'}\}}$, which makes the Lie algebra $\g'$ itself infinite-dimensional.

    However, if $\Smax{\neq}{\mathcal{G}^1}\cap \Smax{=}{\mathcal{G}^\mathrm{om}}=\emptyset$, we have already shown that $[\mathcal{G}^1,\mathcal{G}^\mathrm{om}]\subseteq\mathfrak{a}_1^\mathrm{om}$. By construction, for any generator $g_+^{\tilde{\gamma}}\in\mathfrak{a}_1^\mathrm{om}$, one has $S^=(\tilde{\gamma})\subseteq \Smax{=}{\mathcal{G}^\mathrm{om}}$ and $S^=(\tilde{\gamma})\cap S^\neq(\tilde{\gamma})=\emptyset$. Thus, by virtue of Theorem~\ref{important:theorem:commutators}, any such generator $g_+^{\tilde{\gamma}}$ commutes with any generator $g_\sigma^\gamma$ from $\mathcal{G}^1_\mathrm{e}\cup\mathcal{G}_\mathrm{e}^\mathrm{om}$, and therefore $[\vspan{\mathcal{G}^1_\mathrm{e}\cup\mathcal{G}_\mathrm{e}^\mathrm{om}},\mathfrak{a}_1^\mathrm{om}]\subseteq\{0\}$ (Recall that the sets $\mathcal{G}_\mathrm{e}$ have been introduced in Definition~\ref{def:G:extened} via $\mathcal{G}_\mathrm{e}=\{g_+^\gamma,g_-^\gamma\;:\;g_\sigma^\gamma\in \mathcal{G}\}\setminus\{0\}$). By virtue of Proposition~\ref{consideration:03}, one has $[\mathcal{G}^\mathrm{om}_\mathrm{e},\mathcal{G}^\mathrm{om}_\mathrm{e}]\subseteq\mathfrak{a}_{\mathcal{G}^\mathrm{om}_\mathrm{e}}:=\vspan{2ia^{\tilde{\gamma}}a^{\tilde{\gamma}'}\;:\:g_\sigma^{(\iota_p,0)}a^{\tilde{\gamma}},g_{\sigma'}^{(\iota_p,0)}a^{\tilde{\gamma}'}\in\mathcal{G}^\mathrm{om}_\mathrm{e}}$, where, by virtue of the same reasoning as before and Lemma~\ref{lem:normal:ordering}, one has $[\vspan{\mathcal{G}^1_\mathrm{e}\cup\mathcal{G}^\mathrm{om}_\mathrm{e}},\mathfrak{a}_{\mathcal{G}^\mathrm{om}_\mathrm{e}}]\subseteq\{0\}$. Furthermore, it holds that $[\vspan{\mathcal{G}_\mathrm{e}^1},\vspan{\mathcal{G}_\mathrm{e}^1}]\subseteq\vspan{i}$, since $[g_\sigma^{(\iota_k,0)},g_{\sigma'}^{(\iota_{k'},0)}]=i(\sigma'-\sigma)\delta_{kk'}$. It is important to note that $\vspan{i}$ is one-dimensional and belongs to the center of $\hat{A}_n$ as it commutes with every element within $\hat{A}_n$. Thus, it does not contribute to the results of the commutators below. Note further that we may write for later convenience $\vspan{\mathcal{F}}+\vspan{i}=\vspan{\mathcal{F}\cup\{i\}}$ as this combined space is a finite-dimensional subspace of $\hat{A}_n^0$.
    
    It follows from Lemma~\ref{obvious:lemma:first} that $[\vspan{\mathcal{F}},\vspan{\mathcal{G}^1_\mathrm{e}\cup\mathcal{G}_\mathrm{e}^\mathrm{om}}]\subseteq \vspan{\mathcal{G}^1_\mathrm{e}\cup\mathcal{G}_\mathrm{e}^\mathrm{om}}\supseteq \vspan{\mathcal{G}^1\cup\mathcal{G}^\mathrm{om}}$. Moreover, the spaces $\vspan{\mathcal{F}}$, $\mathfrak{a}_1^\mathrm{om}$, and $\mathfrak{a}_{\mathcal{G}^\mathrm{om}_\mathrm{e}}$ each form, according to Lemma~\ref{lemma:diagonal:monomials:commute}, abelian Lie algebras and commute pairwise. This yields:
    \begin{align*}
        [\lie{\mathcal{F}\cup\mathcal{G}^1\cup\mathcal{G}^\mathrm{om}},\lie{\mathcal{F}\cup\mathcal{G}^1\cup\mathcal{G}^\mathrm{om}}]\subseteq(\vspan*{\mathcal{F}}+\mathfrak{a}_1^\mathrm{om}+\mathfrak{a}_{\mathcal{G}^\mathrm{om}_\mathrm{e}}+\vspan{i})\oplus \vspan*{\mathcal{G}^1_\mathrm{e}\cup\mathcal{G}_\mathrm{e}^\mathrm{om}},
    \end{align*}
    and
    \begin{align*}
        &[(\vspan*{\mathcal{F}\cup\{i\}}+\mathfrak{a}_1^\mathrm{om}+\mathfrak{a}_{\mathcal{G}^\mathrm{om}_\mathrm{e}})\oplus \vspan*{\mathcal{G}^1_\mathrm{e}\cup\mathcal{G}_\mathrm{e}^\mathrm{om}},(\vspan*{\mathcal{F}\cup\{i\}}+\mathfrak{a}_1^\mathrm{om}+\mathfrak{a}_{\mathcal{G}^\mathrm{om}_\mathrm{e}})\oplus \vspan*{\mathcal{G}^1_\mathrm{e}\cup\mathcal{G}_\mathrm{e}^\mathrm{om}}]\\
        &\qquad\qquad\subseteq(\vspan*{\mathcal{F}\cup\{i\}}+\mathfrak{a}_1^\mathrm{om}+\mathfrak{a}_{\mathcal{G}^\mathrm{om}_\mathrm{e}})\oplus \vspan*{\mathcal{G}^1_\mathrm{e}\cup\mathcal{G}_\mathrm{e}^\mathrm{om}}.
    \end{align*}
    Thus, $\lie{\mathcal{F}\cup\mathcal{G}^1\cup\mathcal{G}^\mathrm{om}}$ is a subalgebra of the Lie algebra $(\vspan{\mathcal{F}\cup\{i\}}+\mathfrak{a}_1^\mathrm{om}+\mathfrak{a}_{\mathcal{G}^\mathrm{om}_\mathrm{e}})\oplus \vspan{\mathcal{G}^1_\mathrm{e}\cup\mathcal{G}_\mathrm{e}^\mathrm{om}}$, which is clearly finite dimensional, by the initial assumption that $\mathcal{G}^\mathrm{om}$ is finite. This completes the proof.

\end{proof}

\begin{lemma}\label{lemma:knil:2}
    Let $\mathcal{F}:=\{X^{(\ell)}\}_{\ell\in\mathcal{L}}$ be a finite, non-empty set of free Hamiltonians. Furthermore, let $\mathcal{G}^2$, $\mathcal{G}^=$, and $\mathcal{G}^\perp$ be three finite sets of generators from $\hat{A}_n^2$, $\hat{A}_n^=$, and $\hat{A}_n^\perp$, respectively, with $\mathcal{G}^2=\mathcal{G}^2_{\mathrm{co}}$ and $\mathcal{G}^\perp=\mathcal{G}^\perp_{\mathcal{F}}$. Let $\mathcal{G}=\mathcal{G}^2\cup\mathcal{G}^=\cup\mathcal{G}^\perp$ and $\mathcal{G}'=\mathcal{F}\cup\mathcal{G}$. Then $[\mathcal{G}^2_\mathrm{co},\mathcal{G}^{d>2}_{\mathcal{F}}]\subseteq\{0\}$ if and only if $\Smax{\neq}{\mathcal{G}_\mathrm{co}^2}\subseteq\Smin{0}{\mathcal{G}_\mathcal{F}^{d>2}}$ and $\Smax{\neq}{\mathcal{G}_\mathcal{F}^{d>2}}\subseteq\Smin{0}{\mathcal{G}_\mathrm{co}^2}$.
\end{lemma}

\begin{proof}
    Let $g_\sigma^\gamma\in\mathcal{G}^2=\mathcal{G}^2_\mathrm{co}$ and $g_{\hat{\sigma}}^{\hat{\gamma}}\in\mathcal{G}^=_{\mathcal{F}}\cup\mathcal{G}^\perp_{\mathcal{F}}$. Here, we used the observation that, by virtue of Proposition~\ref{important:chi:map:proposition}, $\mathcal{G}^==\mathcal{G}_\mathcal{F}^=$. Now assume that $[g_\sigma^\gamma,g_{\hat{\sigma}}^{\hat{\gamma}}]=0$. By virtue of Theorem~\ref{important:theorem:commutators}, this implies that either \proofbranchanchor{a}\label{alternative:quadratic-centralizer:a}(a) $S^\neq(\gamma)\subseteq S^0(\hat{\gamma})$ and $S^\neq(\hat{\gamma})\subseteq S^0(\gamma)$ holds, or \proofbranchanchor{b}\label{alternative:quadratic-centralizer:b}(b) $g_{\hat{\sigma}}^{\hat{\gamma}}=g_\sigma^\gamma a^{\tilde{\gamma}}$ with $\tilde{\gamma}\in\N_=^{2n}$. Option (\ref{alternative:quadratic-centralizer:b}) is impossible, if $g_{\hat{\sigma}}^{\hat{\gamma}}\in\mathcal{G}^=$, since then $|S^\neq(\hat{\gamma})|=|S^\neq(\gamma)|=0$ while $|S^\neq(\gamma)|\geq 1$. Option (\ref{alternative:quadratic-centralizer:b}) is also impossible for the case $g_{\hat{\sigma}}^{\hat{\gamma}}\in\mathcal{G}^\perp$, as this would imply $[X^{(\ell)},g_{\hat{\sigma}}^{\hat{\gamma}}]=\sigma\x{\vec{X}^{(\ell)}}{\gamma}g_{-\hat{\sigma}}^{\hat{\gamma}}\neq 0$ for some $\ell\in \mathcal{L}$, which is forbidden by the condition $g_{\hat{\sigma}}^{\hat{\gamma}}\in C_{\hat{A}_n}(\mathcal{F})$. We can therefore conclude that, for any $g_\sigma^\gamma\in\mathcal{G}^2_\mathrm{co}$ and $g_{\hat{\sigma}}^{\hat{\gamma}}\in\mathcal{G}^{d>2}_{\mathcal{F}}$, the relations $S^\neq(\gamma)\subseteq S^0(\hat{\gamma})$ and $S^\neq(\hat{\gamma})\subseteq S^0(\gamma)$ both hold. Thus, we obtain
    \begin{align*}
        \bigcup_{g_\sigma^\gamma\in\mathcal{G}^2_\mathrm{co}}S^\neq(\gamma)\subseteq S^0(\hat{\gamma})\text{ for all }g_{\hat{\sigma}}^{\hat{\gamma}}\in\mathcal{G}_\mathcal{F}^{d>2}\qquad\text{and}\qquad\bigcup_{g_{\hat{\sigma}}^{\hat{\gamma}}\in\mathcal{G}_\mathcal{F}^{d>2}}S^\neq(\hat{\gamma})\subseteq S^0(\gamma)\text{ for all }g_\sigma^\gamma\in\mathcal{G}_\mathrm{co}^2.
    \end{align*}
    This implies
    \begin{align}
        \bigcup_{g_\sigma^\gamma\in\mathcal{G}^2_\mathrm{co}}S^\neq(\gamma)\subseteq\bigcap_{g_{\hat{\sigma}}^{\hat{\gamma}}\in\mathcal{G}_\mathcal{F}^{d>2}}S^0(\hat{\gamma})\qquad\text{and}\qquad\bigcup_{g_{\hat{\sigma}}^{\hat{\gamma}}\in\mathcal{G}_\mathcal{F}^{d>2}}S^\neq(\hat{\gamma})\subseteq\bigcap_{g_\sigma^\gamma\in\mathcal{G}_\mathrm{co}^2}S^0(\gamma),
    \end{align}
    or, equivalently, $\Smax{\neq}{\mathcal{G}_\mathrm{co}^2}\subseteq\Smin{0}{\mathcal{G}_\mathcal{F}^{d>2}}$ and $\Smax{\neq}{\mathcal{G}_\mathcal{F}^{d>2}}\subseteq\Smin{0}{\mathcal{G}_\mathrm{co}^2}$.

    To prove the other direction, observe that $\Smax{\neq}{\mathcal{G}_\mathrm{co}^2}\subseteq\Smin{0}{\mathcal{G}_\mathcal{F}^{d>2}}$ and $\Smax{\neq}{\mathcal{G}_\mathcal{F}^{d>2}}\subseteq\Smin{0}{\mathcal{G}_\mathrm{co}^2}$ implies that, for all $g_\sigma^\gamma\in\mathcal{G}^2$ and $g_{\hat{\sigma}}^{\hat{\gamma}}\in\mathcal{G}^{d>2}_{\mathcal{F}}$, one has $S^\neq(\gamma)\subseteq S^0(\hat{\gamma})$ and $S^\neq(\hat{\gamma})\subseteq S^0(\gamma)$. Thus, by virtue of Theorem~\ref{important:theorem:commutators}, we obtain $[g_\sigma^\gamma,g_{\hat{\sigma}}^{\hat{\gamma}}]=0$, which completes the proof.
\end{proof}

\begin{lemma}\label{lemma:knil:1:om}
    Let $\mathcal{F}:=\{X^{(\ell)}\}_{\ell\in\mathcal{L}}$ be a finite, non-empty set of free Hamiltonians. Furthermore, let $\mathcal{G}^1$, $\mathcal{G}^\mathrm{om}$, $\mathcal{G}^=$, and $\mathcal{G}^\perp$ be four finite sets of generators from $\hat{A}_n^1$, $\hat{A}_n^\mathrm{om}$, $\hat{A}_n^=$, and $\hat{A}_n^\perp$, respectively, with $\mathcal{G}^\perp=\mathcal{G}^\perp_{\mathcal{F}}$. Let $\mathcal{G}=\mathcal{G}^1\cup\mathcal{G}^\mathrm{om}\cup\mathcal{G}^=\cup\mathcal{G}^\perp$, $\mathcal{G}'=\mathcal{F}\cup\mathcal{G}$ and let $\mathcal{G}^{d>2}_\mathcal{F}$ be as introduced in Definition~\ref{def:more:sectors}. Then, $[\mathcal{G}^1\cup\mathcal{G}^\mathrm{om},\mathcal{G}^{d>2}_{\mathcal{F}}]\subseteq\{0\}$ if and only if $\Smax{\neq}{\mathcal{G}^1\cup\mathcal{G}^\mathrm{om}}\subseteq\Smin{0}{\mathcal{G}^{d>2}_{\mathcal{F}}}$ and $\Smax{\neq}{\mathcal{G}_\mathcal{F}^{d>2}}\subseteq \Smin{0}{\mathcal{G}^1\cup\mathcal{G}^\mathrm{om}}$.
\end{lemma}

\begin{proof}
    Note that for all non-empty $\mathcal{F}$, one has $(\mathcal{G}^1\cup\mathcal{G}^\mathrm{om})\cap C_{\hat{A}_n}(\mathcal{F})=\emptyset$ by virtue of Lemma~\ref{lemma:no:om:elements:centralizer:x}. Moreover, since we assume that $\mathcal{G}^\perp=\mathcal{G}^\perp_{\mathcal{F}}$, it follows that $\mathcal{G}^{d>2}_{\mathcal{F}}=\mathcal{G}^=\cup\mathcal{G}^\perp$, because any free Hamiltonian is of degree two and $\mathcal{G}^=\subseteq C_{\hat{A}_n}(\mathcal{F})$ due to Lemma~\ref{lemma:diagonal:monomials:commute}. Lemma~\ref{lemma:no:om:elements:centralizer:x} furthermore implies that $|S^\neq(\gamma)|\geq 2$ holds for any $g_\sigma^\gamma\in\mathcal{G}^{\perp}_{\mathcal{F}}$. The condition $[\mathcal{G}^1\cup\mathcal{G}^\mathrm{om},\mathcal{G}^=_{\mathcal{F}}\cup\mathcal{G}^\perp_{\mathcal{F}}]\subseteq\{0\}$ is therefore, by virtue of Theorem~\ref{important:theorem:commutators}, equivalent to the statement that $S^\neq(\gamma)\subseteq S^0(\hat{\gamma})$ and $S^\neq(\hat{\gamma})\subseteq S^0(\gamma)$ for any two generators $g_\sigma^\gamma\in\mathcal{G}^1\cup\mathcal{G}^\mathrm{om}$ and $g_{\hat{\sigma}}^{\hat{\gamma}}\in\mathcal{G}^{d>2}_{\mathcal{F}}$, as condition~\conditionref{cond:commuting:2} of Theorem~\ref{important:theorem:commutators} can obviously never be satisfied for the generators of interest. Analogous to the proof of the previous Lemma~\ref{lemma:knil:2}, this is equivalent to the requirement that $\Smax{\neq}{\mathcal{G}^1\cup\mathcal{G}^\mathrm{om}}\subseteq\Smin{0}{\mathcal{G}^{d>2}_{\mathcal{F}}}$ and $\Smax{\neq}{\mathcal{G}_\mathcal{F}^{d>2}}\subseteq \Smin{0}{\mathcal{G}^1\cup\mathcal{G}^\mathrm{om}}$. This completes the proof.
\end{proof}

\subsection{Chain criteria for infinite-dimensionality with mode-mixing generators}

In this subsection, we derive sufficient conditions under which a Lie subalgebra $\g\subseteq\hat{A}_n$ is infinite-dimensional when it contains specific combinations of mode-mixing operators $g_\sigma^{(\iota_q,\iota_p)}\in\hat{A}_n^2$ together with a generator in $\hat{A}_n^\perp$. The key idea is that suitable overlaps between the sets $S^\neq(\gamma)$ for all $g_\sigma^\gamma$ of interest allow us to construct Commutator Chains which consist of an infinite family of linearly independent elements. Propositions~\ref{prop:yyyyy3},~\ref{prop:yyyyy5}, and~\ref{prop:yyyyy2} formalize these mechanisms and will later be used as building blocks in the proof of the main result.

\begin{proposition}\label{prop:yyyyy3}
    Let $\g\subseteq\hat{A}_n$ be a subalgebra such that $g_{\sigma_0}^{\gamma_0}=g_{\sigma_0}^{(\iota_{p_1},\iota_{q_1})}\in\g$ and $g_{\hat{\sigma}}^{\hat{\gamma}}=g_{\hat{\sigma}}^{(\iota_{p_2},\iota_{q_2})}a^{\tilde{\gamma}}\in \g$, where $\tilde{\gamma}\in\N_=^{2n}\setminus\{0\}$, $p_j<q_j$ for $j\in\{1,2\}$, and $|\{p_1,q_1\}\cap \{p_2,q_2\}|=1$. Then $\g$ is infinite-dimensional.
\end{proposition}

\begin{proof}
    Without loss of generality, let $p_1=1$, $q_1=2=p_2$, and $q_2=3$, i.e., $g_{\sigma_0}^{\gamma_0}=g_{\sigma_0}^{(\iota_1,\iota_2)}$ and $g_{\hat{\sigma}}^{\hat{\gamma}}=g_{\hat{\sigma}}^{(\iota_2,\iota_3)}a^{\tilde{\gamma}}$.

    First, suppose $\tilde{\alpha}_1=0$. Here, we construct a generic Commutator Chain with seed element $u^{(0)}=g_{\sigma_0}^{\gamma_0}$ and auxiliary sequence $s^{(\ell)}\equiv s=g_{\hat{\sigma}}^{\hat{\gamma}}$ for all $\ell\in\N_{\geq0}$, and show that the chain elements $u^{(\ell)}$ will be of the form $u^{(2\ell)}=\hat{\epsilon}^{(2\ell)}g_{\sigma_0}^{(\iota_1,\iota_2)}(a^{\tilde{\gamma}})^{2\ell}$ with $\hat{\epsilon}^{(2\ell)}\in\{\pm\}$ for all $\ell\in \N_{\geq0}$, using a proof by induction. The base case $\ell=0$ is trivially correct, so we can proceed with the induction step and have, by the induction hypothesis, that $u^{(2\ell)}=\hat{\epsilon}^{(2\ell)}g_{\sigma_0}^{(\iota_1,\iota_2)}(a^{\tilde{\gamma}})^{2\ell}$ with $\hat{\epsilon}^{(2\ell)}\in\{\pm\}$. One computes
    \begin{align*}
        u^{(2(\ell+1))}&=[[u^{(2\ell)},s],s]=\hat{\epsilon}^{(2\ell)}[[g_{\sigma_0}^{(\iota_1,\iota_2)}(a^{\tilde{\gamma}})^{2\ell},g_{\hat{\sigma}}^{(\iota_2,\iota_3)}a^{\tilde{\gamma}}],g_{\hat{\sigma}}^{(\iota_2,\iota_3)}a^{\tilde{\gamma}}]=\hat{\epsilon}^{(2\ell)}\hat{\epsilon}_1[g_{-\sigma_0\hat{\sigma}}^{(\iota_1,\iota_3)},g_{\hat{\sigma}}^{(\iota_2,\iota_3)}](a^{\tilde{\gamma}})^{2\ell+2}\\
        &=\hat{\epsilon}^{(2\ell)}\hat{\epsilon}_1\hat{\epsilon}_2g_{\sigma_0}^{(\iota_1,\iota_2)}(a^{\tilde{\gamma}})^{2(\ell+1)}=\hat{\epsilon}^{(2(\ell+1))}g_{\sigma_0}^{(\iota_1,\iota_2)}(a^{\tilde{\gamma}})^{2(\ell+1)},
    \end{align*}
    where $\hat{\epsilon}_1,\hat{\epsilon}_2\in\{\pm\}$ are sign factors. This can be confirmed by a direct computation. Since $\tilde{\gamma}\in\N_=^{2n}\setminus\{0\}$, one has $\deg(a^{\tilde{\gamma}})\geq 2$ and consequently $\deg(u^{(2\ell)})=2+2\ell\deg(a^{\tilde{\gamma}})\geq 4\ell+2$. Thus, $\g$ contains the infinite-dimensional Lie algebra $\lie{\{g_{\sigma_0}^{\gamma_0},g_{\hat{\sigma}}^{\hat{\gamma}}\}}$, since the elements $\{u^{(2\ell)}\}_{\ell\in\N_{\geq0}}$ have different degrees and therefore are linearly independent.

    Now, suppose $\tilde{\alpha}_1\geq 1$. In this case, we can invoke Lemma~\ref{lem:gen:commutator:chain:help} to conclude that $\g$ is infinite-dimensional. In the setting of that Lemma, we consider the same generic Commutator Chain with seed element $u^{(0)}=g_{\sigma_0}^{(\iota_1,\iota_2)}$ and auxiliary sequence $s^{(\ell)}\equiv g_{\hat{\sigma}}^{(\iota_2,\iota_3)}a^{\tilde{\gamma}}$ for $\ell\in\N_{\geq0}$, as before. In order to apply Lemma~\ref{lem:gen:commutator:chain:help}, we must also demonstrate that there exists a free Hamiltonian $X$ such that the seed element does not commute with $X$, while the elements of the auxiliary sequence do.  For this, we may choose the free Hamiltonian $X=2i a_1^\dagger a_1+\sum_{j=2}^{n}(i a_j^\dagger a_j)$. Since $\tilde{\gamma}$ is diagonal, $\x{\vec{X}}{\gamma_0}=x_1-x_2=1$ and $\x{\vec{X}}{\hat{\gamma}}=x_2-x_3=0$. Hence, by virtue of Lemma~\ref{obvious:lemma:first}, the seed generator does not commute with $X$ and the auxiliary generator does. Note that, in this situation,
    \begin{align*}
        \x{\iota_1}{\gamma_\ell^{(\ell)}(\langle 1^{\times\ell}\rangle)\circ ((\iota_2,\iota_3)+\tilde{\gamma})^\dag}=\x{\iota_1}{((\iota_1,\iota_2)+\ell((\iota_2,\iota_3)+\tilde{\gamma})-\ell\tau_1)\circ ((\iota_2,\iota_3)+\tilde{\gamma})^\dag}=\tilde{\alpha}_1\neq 0.
    \end{align*}
    Thus, by virtue of Lemma~\ref{lem:gen:commutator:chain:help}, the degrees $d^{(\ell)}$ of the chain elements $u^{(\ell)}$ are of strictly increasing degree, rendering the Lie algebra $\lie{\{g_{\sigma_0}^{\gamma_0},g_{\hat{\sigma}}^{\hat{\gamma}}\}}$ infinite-dimensional, and therefore also the Lie algebra $\g$.
\end{proof}

\begin{proposition}\label{prop:yyyyy5}
    Let $\g\subseteq\hat{A}_n$ be a subalgebra such that $g_{\pm\sigma_0}^{\gamma_0}=g_{\pm\sigma_0}^{(\iota_{p},\iota_{q})}\in\g$ and $g_{\hat{\sigma}}^{\hat{\gamma}}=g_{-\sigma_0}^{(\iota_{p},\iota_{q})}a^{\tilde{\gamma}}\in \g$, where $\tilde{\gamma}\in\N_=^{2n}\setminus\{0\}$ and $p<q$. Then $\g$ is infinite-dimensional.
\end{proposition}

\begin{proof}
    It is straightforward to verify that
    \begin{align*}
        [g_{\sigma_0}^{(\iota_{p},\iota_{q})},g_{-\sigma_0}^{(\iota_{p},\iota_{q})}]=\hat{\epsilon}\left(g_+^{\tau_p}-g_+^{\tau_q}\right),
    \end{align*}
    where $\hat{\epsilon}\in\{\pm\}$. Moreover, one has similarly
    \begin{align*}
        [[g_{\sigma_0}^{(\iota_{p},\iota_{q})},g_{-\sigma_0}^{(\iota_{p},\iota_{q})}],g_{\hat{\sigma}}^{\hat{\gamma}}]=[[g_{\sigma_0}^{(\iota_{p},\iota_{q})},g_{-\sigma_0}^{(\iota_{p},\iota_{q})}],g_{-\sigma_0}^{(\iota_p,\iota_q)}]a^{\tilde{\gamma}}=4\hat{\epsilon}'g_{\sigma_0}^{(\iota_p,\iota_q)}a^{\tilde{\gamma}}=4\hat{\epsilon}'g_{-\hat{\sigma}}^{\hat{\gamma}},
    \end{align*}
    with $\hat{\epsilon}'\in\{\pm\}$. By virtue of Definition~\ref{definition:vector:spaces:A}, one has $g_{\hat{\sigma}}^{\hat{\gamma}},g_{-\hat{\sigma}}^{\hat{\gamma}}\in\g\cap \hat{A}_n^\perp$. By virtue of Lemma~\ref{lem:g:pm:perp:infinite:dimensional}, one has that $\g$ contains an infinite-dimensional Lie algebra, and is therefore itself also infinite-dimensional. 
\end{proof}

\begin{proposition}\label{prop:yyyyy2}
    Let $\g\subseteq\hat{A}_n$ be a subalgebra such that $\{g_{\sigma_j}^{\gamma_j}\}_{j=0}^{k}\subseteq \hat{A}_n^2\cap C_{\g}(\mathcal{F})$ for some finite, non-empty set of free Hamiltonians $\mathcal{F}=\{X^{(\ell)}\}_{\ell\in\mathcal{L}}$ and an integer $k>0$. Moreover, let $g_{\hat{\sigma}}^{\hat{\gamma}}\in  C_{\g}(\mathcal{F})\cap \hat{A}_n^\perp$ such that $[g_{\sigma_j}^{\gamma_j},g_{\hat{\sigma}}^{\hat{\gamma}}]=0$ for all $j\in\{1,\ldots,k\}$, $[g_{\sigma_0}^{\gamma_0},g_{\hat{\sigma}}^{\hat{\gamma}}]\neq 0$, and $[g_{\sigma_j}^{\gamma_j},g_{\sigma_{j'}}^{\gamma_{j'}}]\neq 0$ if and only if $|j-j'|=1$. Then either \setcounter{theoremcondition}{0}\conditionmark\label{cond:transport-support:1} $\g$ is infinite-dimensional, or \conditionmark\label{cond:transport-support:2} $S^\neq(\gamma_j)\subseteq S^0(\hat{\gamma})$ for all $j\in\{1,\ldots,k\}$.
\end{proposition}

\begin{proof}
    First, note that any such $g_{\sigma_j}^{\gamma_j}$ must, by virtue of Definition~\ref{definition:vector:spaces:A} and Lemma~\ref{obvious:lemma:first}, be a mode-mixing operator of the form $g_{\sigma_j}^{\gamma_j}=g_{\sigma_j}^{(\iota_{p_j},\iota_{q_j})}$ with $p_j<q_j$. Now, for any $j\in\{1,\ldots,k\}$ one has $[g_{\sigma_j}^{\gamma_j},g_{\hat{\sigma}}^{\hat{\gamma}}]=0$. By virtue of Theorem~\ref{important:theorem:commutators} and Definition~\ref{definition:vector:spaces:A}, one must consequently be in one of the following two cases:
    \begin{argcases}
    \item\label{alternative:transport:a} $g_{\hat{\sigma}}^{\hat{\gamma}}=g_{\sigma_j}^{\gamma_j}a^{\tilde{\gamma}}$ for a suitable $\tilde{\gamma}\in \N_=^{2n}\setminus\{0\}$.  We observe that, by the initial assumptions, $[g_{\sigma_{j-1}}^{\gamma_{j-1}},g_{\sigma_j}^{\gamma_j}]\neq 0$. Corollary~\ref{cor:important:theorem:commutators} yields two subcases:

    \begin{argcases}
        \item\label{case:transport-adjacent:1} $g_{\sigma_{j-1}}^{\gamma_{j-1}}=g_{-\sigma_j}^{\gamma_j}$. In this situation, it follows from Proposition~\ref{prop:yyyyy5} that $\g$ is infinite-dimensional.
        \item\label{case:transport-adjacent:2} Without loss of generality, one has $g_{\sigma_j}^{\gamma_j}=g_{\sigma_j}^{(\iota_2,\iota_3)}$ and $g_{\sigma_{j-1}}^{\gamma_{j-1}}=g_{\sigma_{j-1}}^{(\iota_1,\iota_2)}$. Note that here we used the previously mentioned fact that the only generators from $\hat{A}_n^2$ that can commute with a free Hamiltonian are mode-mixing operators, i.e., operators of the form $g_{\sigma''}^{(\iota_p,\iota_q)}$ with $p<q$. It now follows from Proposition~\ref{prop:yyyyy3} that $\g$ is infinite-dimensional.
    \end{argcases}
    Thus, if for any $j\in\{1,\ldots,k\}$, one encounters Case~\ref{alternative:transport:a}, the Lie algebra $\g$ is infinite-dimensional.
    \item\label{alternative:transport:b} $S^\neq(\gamma_j)\subseteq S^0(\hat{\gamma})$.
    \end{argcases}
    Thus, if Case~\ref{alternative:transport:a} does not occur for any $j$, Case~\ref{alternative:transport:b} holds for every $j$, giving $S^\neq(\gamma_j)\subseteq S^0(\hat{\gamma})$ for all $j\in\{1,\ldots,k\}$, which completes the proof.
\end{proof}

\subsection{Faithful realizations of standard Lie algebras within the skew-hermitian Weyl algebra}\label{app:sub:realizations:of:algebras}

\begin{figure}[t]
    \centering
    \includegraphics[width=0.5\linewidth]{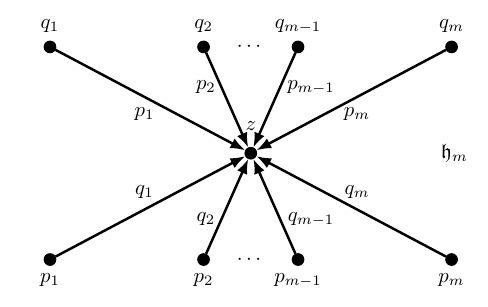}%
    \caption{Visualization of the real Heisenberg algebra $\mathfrak{h}_m$ through the graph-based commutator representation formalized in~\cite{Heib:Graphs:2026} and recalled in Definition~\ref{def:assocaited:graph}.}
    \label{fig:heisenberg:algebra}
\end{figure}

In this subsection we construct several faithful realizations of standard Lie algebras, such as the real Heisenberg algebra $\mathfrak{h}_m$ or the real symplectic Lie algebra $\mathfrak{sp}(2m,\R)$, inside the skew-hermitian Weyl algebra $\hat{A}_n$. More precisely, for specific sets of generators $\mathcal{G}\subseteq \hat{A}_n$, we show that the induced dynamical Lie algebra $\lie{\mathcal{G}}$ is isomorphic to a Lie subalgebra of certain well-known Lie algebras, or a natural generalization thereof. This allows us later to identify Lie algebras generated by physically relevant classes of generators with canonical algebraic structures such as symplectic, special unitary, or specific nilpotent Lie algebras.
We start with the Heisenberg algebra of Definition~\ref{def:heisenberg:algebra}.
The associated-graph representation of the real Heisenberg algebra $\mathfrak{h}_m$ is
shown in Figure~\ref{fig:heisenberg:algebra}.

\begin{definition}\label{def:heisenberg:algebra}[Heisenberg algebra]
    The real \emph{Heisenberg algebra} $\mathfrak{h}_m$ is the $(2m+1)$-dimensional Lie algebra with basis $\{q_j,p_j,z\}_{j=1}^m$, defined by the non-trivial commutation relations $[q_j,p_k]=\delta_{jk}z$ and $[z,\mathfrak{h}_m]=0$, see~\cite{Kac:1990}.
\end{definition}

\begin{proposition}\label{prop:G:1:iso:heisenberg}
    Let $\mathcal{G}$ be a non-empty set of generators with $\mathcal{G}=\mathcal{G}^1\subseteq\hat{A}_n^1$. Then the Lie algebra $\lie{\mathcal{G}}$ is isomorphic to a subalgebra of the real Heisenberg algebra $\mathfrak{h}_m$, where $m:=|\Smax{\neq}{\mathcal{G}^1}|$. More precisely, $$\lie{\mathcal{G}}\subseteq\vspan*{g_+^{0},g_+^{(\iota_p,0)},g_-^{(\iota_p,0)}\;:\;p\in \Smax{\neq}{\mathcal{G}^1}}\cong\mathfrak{h}_m.$$
\end{proposition}

Note that we require, in the proposition above as well as in all subsequent statements of this subsection, that the generating set $\mathcal{G}$ for the Lie algebras under consideration is non-empty, except when stated otherwise. Moreover, in such exceptional cases we use the conventions $\mathfrak{h}_0:=\R$ and $\mathfrak{sp}(0,\R):=\{0\}$.

\begin{proof}
    By virtue of Eq.~\eqref{eq:single-mode-commutator} and the commutativity of generators on distinct modes, we have $[g_{\sigma}^{(\iota_p,0)},g_{-\sigma'}^{(\iota_q,0)}]=-\sigma\delta_{\sigma\sigma'}\delta_{pq}g_+^0$, where $g_+^0=2i$. Enumerating the modes in $\Smax{\neq}{\mathcal{G}^1}$ as $k_1,\ldots,k_m$, we set
    $q_j:=g_-^{(\iota_{k_j},0)}$, $p_j:=g_+^{(\iota_{k_j},0)}$, and $z:=g_+^0$.
    These generators are linearly independent by virtue of Eq.~\eqref{eqn:generator:basis:B} and satisfy $[q_j,p_k]=\delta_{jk}z$ and $[q_j,q_k]=[p_j,p_k]=0$. Since $z$ is central in $\hat{A}_n$, their real span realizes the Heisenberg algebra of Definition~\ref{def:heisenberg:algebra}. As this span contains $\mathcal{G}$, the assertion follows.
\end{proof}

\begin{definition}[Symplectic Lie algebra]\label{def:symplectic}
    The \emph{symplectic Lie algebra} $\mathfrak{sp}(2m,\R)$ is isomorphic to the matrix Lie algebra $\{\boldsymbol{X}\in\R^{2m\times 2m}\;:\;\boldsymbol{X}^\mathrm{Tp}\boldsymbol{J}+\boldsymbol{J}\boldsymbol{X}=0\}$,  where $\boldsymbol{J}:=(i\boldsymbol{\sigma}_\mathrm{y})\otimes\mathds{1}_m$ and $\boldsymbol{\sigma}_\mathrm{y}$ denotes the Pauli-$y$-matrix,~\cite{Gosson:2006,Pauli:1927}. 
\end{definition}

\begin{figure}[t]
    \centering
    \includegraphics[width=0.75\linewidth]{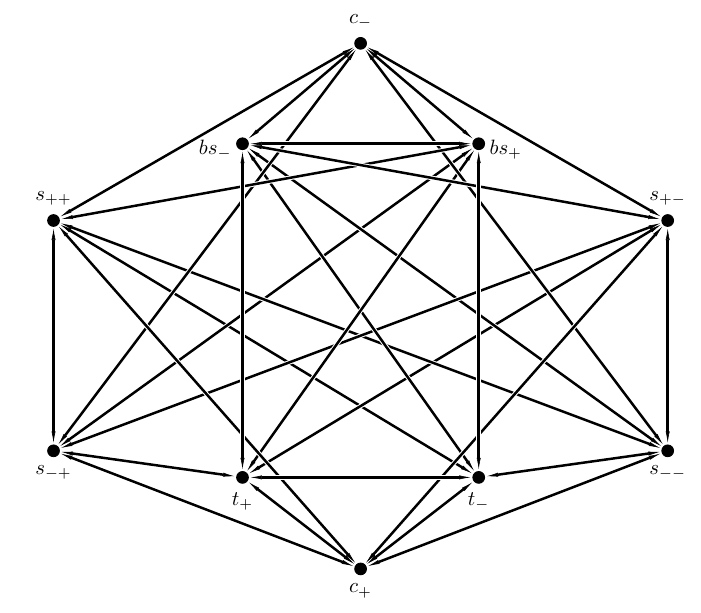}%
    \caption{Illustration of the real symplectic Lie algebra $\mathfrak{sp}(2\cdot2,\R)$ in the graph-based commutator representation. For the explicit commutation relations and the correspondence between the vertex elements and the generators $g_\sigma^\gamma\in\hat{A}_2^0\oplus\hat{A}_2^2$, see Appendix~\ref{app:commutation:table} and Table~\ref{tab:Full:Commutator:Two:mode:symplectic:algebra}.}
    \label{fig:sympletic:algebra}
\end{figure}

Figure~\ref{fig:sympletic:algebra} illustrates the symplectic Lie algebra from Definition~\ref{def:symplectic}
for the case $m=2$.

\begin{definition}[{Symplectic realization on a set of modes}]\label{def:symplectic:modes}
For a subset $S\subseteq\{1,\ldots,n\}$, we define the following real vector subspace of $\hat{A}_n$:
\begin{equation*}
    \mathfrak{sp}(S):=\vspan*{g_\sigma^{(\iota_p,\iota_q)},g_\sigma^{(\iota_p+\iota_q,0)},g_\sigma^{(2\iota_r,0)},g_+^{\tau_r}+i\,:\,p,q,r\in S,\ p<q,\ \sigma\in\{\pm\}}.
\end{equation*}
For a singleton $S$, the space above is spanned by the corresponding elements $g_\sigma^{(2\iota_r,0)}$ and $g_+^{\tau_r}+i$. Furthermore, for the empty subset $S=\emptyset$, we set $\mathfrak{sp}(\emptyset)=\{0\}$.
\end{definition}

We first show that the space introduced in Definition~\ref{def:symplectic:modes} above realizes the symplectic Lie algebra of Definition~\ref{def:symplectic}.

\begin{lemma}\label{lem:symplectic:modes}
    Let $S\subseteq\{1,\ldots,n\}$ be a subset, and set $m:=|S|$. The vector space $\mathfrak{sp}(S)$ of Definition~\ref{def:symplectic:modes} is closed under commutators and hence is a Lie subalgebra of $\hat{A}_n$. Moreover, it holds that $\mathfrak{sp}(S)\cong\mathfrak{sp}(2m,\R)$.
\end{lemma}
\begin{proof}
    For $S=\emptyset$ both algebras $\mathfrak{sp}(\emptyset)$ and $\mathfrak{sp}(0,\R)$ are identically the zero algebra $\{0\}$. Consider first the mode-mixing and squeezing operators of Definition~\ref{def:symplectic:modes}. Operators with disjoint mode supports commute by virtue of Theorem~\ref{important:theorem:commutators}. Up to relabeling modes and interchanging arguments, the following identities cover the remaining cases. Each index restriction applies only when the corresponding indices occur in the identity. For $p<q<r$ we obtain
    \begin{align*} [g_\sigma^{(\iota_p,\iota_q)},g_{-\sigma'}^{(\iota_p,\iota_q)}]&=\delta_{\sigma\sigma'}\hat{\epsilon}_0\left(\left(g_+^{\tau_p}+i\right)-\left(g_+^{\tau_q}+i\right)\right),\,&[g_\sigma^{(\iota_p,\iota_q)},g_{\sigma'}^{(\iota_q,\iota_r)}]&=\hat{\epsilon}_1 g_{-\sigma\sigma'}^{(\iota_p,\iota_r)},\,&[g_\sigma^{(\iota_p,\iota_q)},g_{\sigma'}^{(\iota_p,\iota_r)}]=\hat{\epsilon}_2 g_{-\sigma\sigma'}^{(\iota_q,\iota_r)},
    \end{align*}
    and
    \begin{align*} [g_\sigma^{(\iota_p,\iota_q)},g_{\sigma'}^{(2\iota_p,0)}]&=2\hat{\epsilon}_3g_{-\sigma\sigma'}^{(\iota_p+\iota_q,0)},\;&\;[g_\sigma^{(\iota_p,\iota_q)},g_{\sigma'}^{(2\iota_q,0)}]&=2\hat{\epsilon}_4g_{-\sigma\sigma'}^{(\iota_p+\iota_q,0)},
    \end{align*}
    where $\hat{\epsilon}_0,\hat{\epsilon}_1,\hat{\epsilon}_2,\hat{\epsilon}_3,\hat{\epsilon}_4\in\{\pm\}$. Moreover, for $p<q$ and $p\neq r\neq q$, one also has
    \begin{align*} [g_\sigma^{(\iota_p,\iota_q)},g_{\sigma'}^{(\iota_p+\iota_q,0)}]&=\hat{\epsilon}_5 g_{-\sigma\sigma'}^{(2\iota_p,0)}+\hat{\epsilon}_6 g_{-\sigma\sigma'}^{(2\iota_q,0)},\,&[g_\sigma^{(\iota_p,\iota_q)},g_{\sigma'}^{(\iota_p+\iota_r,0)}]&=\hat{\epsilon}_7g_{-\sigma\sigma'}^{(\iota_q+\iota_r,0)},\\
        [g_\sigma^{(\iota_p,\iota_q)},g_{\sigma'}^{(\iota_q+\iota_r,0)}]&=\hat{\epsilon}_8g_{-\sigma\sigma'}^{(\iota_p+\iota_r,0)},\,&\;&
    \end{align*}
    where $\hat{\epsilon}_5,\hat{\epsilon}_6,\hat{\epsilon}_7,\hat{\epsilon}_8\in\{\pm\}$. For $p<q$ and $p\neq r\neq q$, one has furthermore also
    \begin{align*} [g_\sigma^{(\iota_p+\iota_q,0)},g_{-\sigma'}^{(\iota_p+\iota_q,0)}]&=\hat{\epsilon}_9\delta_{\sigma\sigma'}\left(\left(g_+^{\tau_p}+i\right)+\left(g_+^{\tau_q}+i\right)\right),\;&\;[g_\sigma^{(\iota_p+\iota_q,0)},g_{\sigma'}^{(\iota_p+\iota_r,0)}]&=\hat{\epsilon}_{10}g_{-\sigma\sigma'}^{\Theta((\iota_q,\iota_r))},\\
        [g_\sigma^{(\iota_p+\iota_q,0)},g_{\sigma'}^{(2\iota_p,0)}]&=2\hat{\epsilon}_{11}g_{-\sigma\sigma'}^{\Theta((\iota_p,\iota_q))},\;&\;[g_\sigma^{(2\iota_p,0)},g_{-\sigma'}^{(2\iota_p,0)}]&=4\delta_{\sigma\sigma'}\hat{\epsilon}_{12}\left(g_+^{\tau_p}+i\right),
    \end{align*}
    where $\hat{\epsilon}_9,\hat{\epsilon}_{10},\hat{\epsilon}_{11},\hat{\epsilon}_{12}\in\{\pm\}$. The shifted number operators $g_+^{\tau_k}+i$ commute with one another. Since $i$ is central, Lemma~\ref{obvious:lemma:first} implies that $[g_\sigma^\gamma,g_+^{\tau_p}+i]=[g_\sigma^\gamma,g_+^{\tau_p}]=\kappa g_{-\sigma}^\gamma$ for each mode-mixing or squeezing operator above and each $p\in S$, with $\kappa\in\R$. Thus $\mathfrak{sp}(S)$ is closed under the commutator bracket. Relabeling the $m$ modes in $S$ as $1,\ldots,m$, we obtain the standard faithful realization of $\mathfrak{sp}(2m,\R)$ by quadratic combinations of creation and annihilation operators~\cite{Guillemin:1996,Adesso:Ragy:2014,Sattinger:1986,Havlicek:1976}.\footnote{We emphasize that the realization of the symplectic Lie algebra $\mathfrak{sp}(2m,\R)$ used here requires the shifted number operators $i(a_k^\dag a_k+1/2)$ rather than only homogeneous degree-two elements of $\hat{A}_n$, as is sometimes stated in oversimplified form.}
\end{proof}

We now adjoin the central generator $g_+^0$ to the Lie algebra of Lemma~\ref{lem:symplectic:modes} to obtain the following encompassing Lie algebra.

\begin{proposition}\label{prop:G:2:iso:sp}
    Let $\mathcal{G}$ be a non-empty set of generators with $\mathcal{G}=\mathcal{G}^0\cup\mathcal{G}^2\subseteq\hat{A}_n^0\oplus\hat{A}_n^2$. Then, with the notation of Definition~\ref{def:symplectic:modes},
    \begin{align*}
        \lie{\mathcal{G}}\subseteq\mathfrak{sp}\left(\Smax{\neq}{\mathcal{G}^2}\cup\Smax{=}{\mathcal{G}^0}\right)\oplus\vspan*{g_+^{0}}\cong\mathfrak{sp}(2m,\R)\oplus\R,
    \end{align*}
    where $m:=|\Smax{\neq}{\mathcal{G}^2}\cup\Smax{=}{\mathcal{G}^0}|$.
\end{proposition}
\begin{proof}
    For convenience, we set $S:=\Smax{\neq}{\mathcal{G}^2}\cup\Smax{=}{\mathcal{G}^0}$ and write $\mathfrak{v}:=\mathfrak{sp}(S)\oplus\vspan*{g_+^0}$. By virtue of Lemma~\ref{lem:symplectic:modes}, $\mathfrak{sp}(S)$ is a Lie subalgebra isomorphic to $\mathfrak{sp}(2m,\R)$. The degree-two parts of the spanning elements in Definition~\ref{def:symplectic:modes} are linearly independent. Hence $\mathfrak{sp}(S)$ contains no nonzero scalar. Since $g_+^0=2i$ is central, the sum defining $\mathfrak{v}$ is a direct sum of Lie algebras. In particular, $g_+^{\tau_p}=(g_+^{\tau_p}+i)-\tfrac12 g_+^0\in\mathfrak{v}$ for every $p\in S$. Thus $\mathcal{G}^0\cup\mathcal{G}^2\subseteq\mathfrak{v}$ and consequently $\lie{\mathcal{G}}\subseteq\mathfrak{v}$.
\end{proof}

\begin{definition}[Special unitary Lie algebra]\label{def:su}
    The \emph{special unitary Lie algebra} $\mathfrak{su}(m)$ is isomorphic to the real matrix Lie algebra of traceless complex skew-hermitian $m\times m$ matrices, i.e., to $\{\boldsymbol{X}\in\C^{m\times m}\;:\;\boldsymbol{X}^\dag=-\boldsymbol{X}\text{ and }\operatorname{Tr}(\boldsymbol{X})=0\}$, see~\cite{Pfeifer:2003}.
\end{definition}

\begin{figure}[t]
    \centering
    \includegraphics[width=0.35\linewidth]{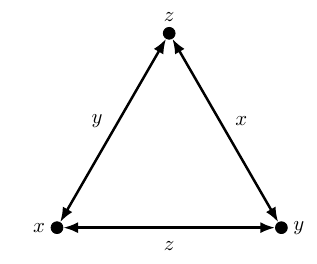}%
    \caption{Visualization of the special unitary Lie algebra $\mathfrak{su}(2)$ in the associated-graph notation. The vertex elements are expressed in terms of the Pauli matrices as $x=-i\sigma_\mathrm{x}/2$, $y=-i\sigma_\mathrm{y}/2$, and $z=-i\sigma_\mathrm{z}/2$~\cite{Pfeifer:2003}. }
    \label{fig:special:unitary:algebra}
\end{figure}

Figure~\ref{fig:special:unitary:algebra} shows the associated-graph representation of $\mathfrak{su}(2)$ following
Definition~\ref{def:su}.

\begin{proposition}\label{prop:G:F:2:iso:su}
    Let $\mathcal{F}$ be a non-empty set of free Hamiltonians, and let $\mathcal{G}$ be a non-empty set of generators with $\mathcal{G}=\mathcal{G}^2\subseteq\hat{A}_n^2$ such that $\mathcal{G}=\mathcal{G}_\mathcal{F}$. Then the induced dynamical Lie algebra $\lie{\mathcal{G}}$ is isomorphic to a subalgebra of $\mathfrak{su}(m)$, where $m:=|\Smax{\neq}{\mathcal{G}}|$. More precisely,
    \begin{align*}
        \lie{\mathcal{G}}&\subseteq\vspan*{g_\sigma^{(\iota_p,\iota_q)},g_+^{\tau_p}-g_+^{\tau_q}\;:\;p,q\in \Smax{\neq}{\mathcal{G}},\,p<q,\,\sigma\in\{\pm\}}\cong\mathfrak{su}(m).
    \end{align*}
\end{proposition}

\begin{proof}
    Let $\mathcal{G}^2\subseteq\hat{A}_n^2$ be a non-empty set of generators that commute with at least one free Hamiltonian $X\in \hat{A}_n^0$. We distinguish between three distinct classes of generators that populate the space $\hat{A}_n^2$: single-mode squeezing, two-mode-squeezing, and mode-mixing operators. Accordingly, let $g_\sigma^\gamma\in\hat{A}_n^2\cap C_{\hat{A}_n}(X)$ be a non-zero generator, and treat the three different possibilities separately.
    \begin{argbranches}
        \item[Single-mode squeezing.] In this situation $g_\sigma^\gamma=g_\sigma^{(2\iota_p,0)}$ for some $p\in\{1,\ldots,n\}$. We compute $\x{\vec{X}}{\gamma}=\x{\vec{X}}{(2\iota_p,0)}=2x_p$. This term is positive, and therefore non-zero, as required by virtue of Definition~\ref{definition:elements:a0} for any free Hamiltonian $X\in\hat{A}_n^0$. By virtue of Lemma~\ref{important:combination:diagonal:elements:implies:other:two:mode}, it follows that $g_\sigma^\gamma\notin C_{\hat{A}_n}(X)$, contradicting the assumption $g_\sigma^\gamma\in\hat{A}_n^2\cap C_{\hat{A}_n}(X)$. Therefore, this case cannot occur.
        \item[Two-mode squeezing.] Here $g_\sigma^\gamma=g_\sigma^{(\iota_p+\iota_q,0)}$ for some $p,q\in\{1,\ldots,n\}$ with $p<q$. Again, we compute $\x{\vec{X}}{\gamma}=\x{\vec{X}}{(\iota_p+\iota_q,0)}=x_p+x_q$. As before, for a free Hamiltonian, $x_p,x_q>0$, hence $\x{\vec{X}}{\gamma}\neq0$. By  Lemma~\ref{important:combination:diagonal:elements:implies:other:two:mode} this implies $g_\sigma^\gamma\notin C_{\hat{A}_n}(X)$, which is prohibited by the initial assumption that $g_\sigma^\gamma\in\hat{A}_n^2\cap C_{\hat{A}_n}(X)$ is a non-zero generator. Thus, this case is also excluded.
        \item[Mode-mixing.] In this case $g_\sigma^\gamma=g_\sigma^{(\iota_p,\iota_q)}$ for some $p,q\in\{1,\ldots,n\}$ with $p<q$. We then have $\x{\vec{X}}{\gamma}=\x{\vec{X}}{(\iota_p,\iota_q)}=x_p-x_q$, which reveals that, according to Lemma~\ref{important:combination:diagonal:elements:implies:other:two:mode}, $g_\sigma^\gamma$ belongs to $C_{\hat{A}_n}(X)$ whenever $x_p=x_q$. Hence, in the remainder of the proof we focus exclusively on mode-mixing operators.
    \end{argbranches}
    From the preceding case distinction, it follows that $\vspan{\mathcal{G}}\subseteq\vspan{g_\sigma^{(\iota_p,\iota_q)}\;:\;p,q\in \Smax{\neq}{\mathcal{G}^2},\,p<q,\,\sigma\in\{\pm\}}$. Consequently, also
    \begin{align*}
        \vspan*{\mathcal{G}}\subseteq\vspan*{g_\sigma^{(\iota_p,\iota_q)},g_+^{\tau_p}-g_+^{\tau_q}\;:\;p,q\in \Smax{\neq}{\mathcal{G}^2},\,p<q,\,\sigma\in\{\pm\}}=:\mathfrak{v}.
    \end{align*}
    It remains to show that the space $\mathfrak{v}$ is closed under the commutator bracket. Let $p<q<r$. Then the following commutators hold:
    \begin{align}\label{eqn:bs:commutator:01}
        [g_\sigma^{(\iota_p,\iota_q)},g_\sigma^{(\iota_q,\iota_r)}]&=\sigma g_-^{(\iota_p,\iota_r)},\;&\;[g_\sigma^{(\iota_p,\iota_r)},g_\sigma^{(\iota_q,\iota_r)}]&=g_-^{(\iota_p,\iota_q)},\;&\;[g_\sigma^{(\iota_p,\iota_q)},g_\sigma^{(\iota_p,\iota_r)}]&=g_-^{(\iota_q,\iota_r)}.
    \end{align}
    Moreover,
    \begin{align}\label{eqn:bs:commutator:02}
        [g_\sigma^{(\iota_p,\iota_q)},g_{-\sigma}^{(\iota_q,\iota_r)}]&=- g_+^{(\iota_p,\iota_r)},\;&\;[g_\sigma^{(\iota_p,\iota_r)},g_{-\sigma}^{(\iota_q,\iota_r)}]&=\sigma g_+^{(\iota_p,\iota_q)},\;&\;[g_\sigma^{(\iota_p,\iota_q)},g_{-\sigma}^{(\iota_p,\iota_r)}]&=-\sigma g_+^{(\iota_q,\iota_r)},
    \end{align}
    Finally, for $p<q$ and $p'<q'$,
    \begin{align}\label{eqn:bs:commutator:03}
        [g_\sigma^{(\iota_p,\iota_q)},g_{-\sigma}^{(\iota_p,\iota_q)}]&=\sigma\left(g_+^{\tau_p}-g_+^{\tau_q}\right),\;&\;[g_+^{\tau_p}-g_+^{\tau_q},g_\sigma^{(\iota_{p'},\iota_{q'})}]&=2\sigma\left(\delta_{pp'}-\delta_{pq'}-\delta_{qp'}+\delta_{qq'}\right)g_{-\sigma}^{(\iota_{p'},\iota_{q'})}.
    \end{align}
    All remaining commutators between pairs of spanning elements in $\mathfrak{v}$ either are obtained by the antisymmetry of the commutator bracket or vanish identically. In order to establish the Lie-algebra isomorphism $\mathfrak{v}\cong \mathfrak{su}(m)$,  recall that $\mathfrak{su}(m)$ is isomorphic to the real Lie algebra of all traceless, skew-hermitian $m\times m$ matrices. In particular, a standard choice of spanning set (see~\cite{Pfeifer:2003}) is\footnote{Note that we choose for convenience a spanning set that for $m\geq 3$ is an overcomplete basis, since for instance the set of diagonal matrices is already spanned by $i(\boldsymbol{E}_{pp}-\boldsymbol{E}_{qq})$ with $p\in\{1,\ldots,m-1\}$ and $q=p+1$. }
    \begin{align*}
        \mathfrak{su}(m)\cong\operatorname{span}_\R\left\{i\left(\boldsymbol{E}_{pq}+\boldsymbol{E}_{qp}\right),\boldsymbol{E}_{pq}-\boldsymbol{E}_{qp},i(\boldsymbol{E}_{pp}-\boldsymbol{E}_{qq})\,:\,p,q\in\{1,\ldots,m\},\,p<q\right\}=:\boldsymbol{m}_{\mathfrak{su}(m)},
    \end{align*}
    where $\boldsymbol{E}_{pq}\in\C^{m\times m}$ denotes the matrix unit with a single 1 in position $(p,q)$, while all other entries vanish. That is, $(\boldsymbol{E}_{pq})_{jk}=\delta_{pj}\delta_{qk}$.
    
    Without loss of generality, we relabel the modes in $\Smax{\neq}{\mathcal{G}}$ as $1,\ldots,m$. The normal-ordered monomials $a_q^\dag a_p$ with $1\leq p,q\leq m$ are linearly independent over $\C$ (see Appendix~\ref{app:monomials:normal-ordering}). Hence, there exists a unique complex-linear isomorphism from their complex span onto $\C^{m\times m}$ defined by $\widetilde{\Phi}(a_q^\dag a_p)=-\boldsymbol{E}_{pq}$. Its restriction $\Phi$ to the real subspace $\mathfrak{v}$ satisfies
    \begin{align*}
        \Phi(g_+^{(\iota_p,\iota_q)})&\mathrel{=}-i\left(\boldsymbol{E}_{pq}+\boldsymbol{E}_{qp}\right),\;&\;\Phi(g_-^{(\iota_p,\iota_q)})&\mathrel{=}-\left(\boldsymbol{E}_{pq}-\boldsymbol{E}_{qp}\right),\;&\;\Phi(g_+^{\tau_p}-g_+^{\tau_q})&\mathrel{=}-2i\left(\boldsymbol{E}_{pp}-\boldsymbol{E}_{qq}\right),
    \end{align*}
    for all $p,q\in \Smax{\neq}{\mathcal{G}}$ with $p<q$. The displayed images manifestly span the space $\boldsymbol{m}_{\mathfrak{su}(m)}$ over $\R$. Moreover, $\Phi$ is injective as a restriction of $\widetilde{\Phi}$. It remains to show that $\Phi$ preserves the Lie bracket. For the matrix units and the corresponding monomials, we have
    \begin{align*}
        [-\boldsymbol{E}_{pq},-\boldsymbol{E}_{p'q'}]=\delta_{qp'}\boldsymbol{E}_{pq'}-\delta_{pq'}\boldsymbol{E}_{p'q},\qquad\text{and}\qquad [a_q^\dag a_p,a_{q'}^\dag a_{p'}]=\delta_{pq'}a_q^\dag a_{p'}-\delta_{q p'}a_{q'}^\dag a_p,
    \end{align*}
    where we used the canonical commutation relations. These relations match under the correspondence above; by the bilinearity of the commutator, it follows that $\Phi([x,y])=[\Phi(x),\Phi(y)]$ for all $x,y\in \mathfrak{v}$. Hence, $\lie{\mathcal{G}}\subseteq\mathfrak{v}\cong \boldsymbol{m}_{\mathfrak{su}(m)}\cong\mathfrak{su}(m)$, as claimed.
\end{proof}

Here we briefly remark that the realization of a special unitary Lie algebra within $\hat{A}_n$, as in the claim above, is not unique. Moreover, such realizations need not contain elements from $\hat{A}_n^0$, as the following example illustrates.

\begin{tcolorbox}[breakable, colback=orange!3!white,colframe=ForestGreen!85!black,title=Example: Further realizations of a special unitary Lie algebra]
\begin{example}
    Consider the three elements $g_+^{(\iota_1,\iota_2)}$, $g_+^{(\iota_2,\iota_3)}$, $g_-^{(\iota_1,\iota_3)}$. A straightforward calculation yields
    \begin{align*}
        [g_+^{(\iota_1,\iota_2)},g_+^{(\iota_2,\iota_3)}]&=g_-^{(\iota_1,\iota_3)},\;&\;[g_+^{(\iota_2,\iota_3)},g_-^{(\iota_1,\iota_3)}]&=g_+^{(\iota_1,\iota_2)},\;&\;[g_-^{(\iota_1,\iota_3)},g_+^{(\iota_1,\iota_2)}]&=g_+^{(\iota_2,\iota_3)}.
    \end{align*}
    Thus, the Lie algebra $\g:=\lie{\{g_+^{(\iota_1,\iota_2)},g_+^{(\iota_2,\iota_3)},g_-^{(\iota_1,\iota_3)}\}}$ induced by these three elements can be identified with the Lie algebra $\mathfrak{su}(2)$ (see~\cite{Pfeifer:2003}). Moreover,  $\g\subseteq\hat{A}_n^2$.
\end{example}

\end{tcolorbox}

\begin{corollary}\label{cor:prop:G:F:0:2:iso:su:plus:R}
    Let $\mathcal{F}$ be a non-empty set of free Hamiltonians, and let $\mathcal{G}$ be a non-empty set of generators with $\mathcal{G}=\mathcal{G}^0\cup\mathcal{G}^2\subseteq\hat{A}_n^0\oplus\hat{A}_n^2$ such that $\mathcal{G}=\mathcal{G}_\mathcal{F}$, $\Smax{=}{\mathcal{G}^0}\subseteq \Smax{\neq}{\mathcal{G}^2}$, and $g_+^0\notin \mathcal{G}$. Then the induced dynamical Lie algebra $\lie{\mathcal{G}}$ is isomorphic to a subalgebra of $\mathfrak{su}(m)\oplus\R$, where $m:=|\Smax{\neq}{\mathcal{G}}|$. More precisely,
    \begin{align*}
        \lie{\mathcal{G}}&\subseteq\vspan*{g_\sigma^{(\iota_p,\iota_q)},g_+^{\tau_p}-g_+^{\tau_q}\;:\;p,q\in \Smax{\neq}{\mathcal{G}},\,p<q,\,\sigma\in\{\pm\}}\oplus\vspan*{X_\mathrm{a}}\cong\mathfrak{su}(m)\oplus\R,
    \end{align*}
    where $X_\mathrm{a}:=\sum_{k\in \Smax{\neq}{\mathcal{G}^2}}(ia_k^\dag a_k)$.
\end{corollary}

\begin{proof}
    Following the same reasoning as in the proof of Proposition~\ref{prop:G:F:2:iso:su}, and using the assumptions $\Smax{=}{\mathcal{G}^0}\subseteq \Smax{\neq}{\mathcal{G}^2}$ and $g_+^0\notin \mathcal{G}$, it is clear that
    \begin{align*}
        \vspan*{\mathcal{G}}\subseteq\vspan*{g_\sigma^{(\iota_p,\iota_q)},g_+^{\tau_k}\;:\;p,q,k\in \Smax{\neq}{\mathcal{G}^2},\,p<q,\,\sigma\in\{\pm\}}=:\mathfrak{v}.
    \end{align*}
    We may, however choose a more suitable basis, namely a basis such that
    \begin{align*}
        \mathfrak{v}\cap \hat{A}_n^0=\operatorname{span}\left\{g_+^{\tau_p}-g_+^{\tau_q},\sum_{k\in \Smax{\neq}{\mathcal{G}^2}}(ia_k^\dag a_k)\;:\;p,q\in \Smax{\neq}{\mathcal{G}^2},\,p<q\right\}.
    \end{align*}
    For convenience, denote $X_\mathrm{a}:=\sum_{k\in \Smax{\neq}{\mathcal{G}^2}}(ia_k^\dag a_k)$. By virtue of Lemma~\ref{important:combination:diagonal:elements:implies:other:two:mode}, every generator $g_\sigma^{(\iota_p,\iota_q)}$ with $p,q\in\Smax{\neq}{\mathcal{G}^2}$ and $p<q$ commutes with $X_\mathrm{a}$, since $\x{\vec{X}_\mathrm{a}}{(\iota_p,\iota_q)}=1-1=0$. The same lemma implies that all elements  $g_+^{\tau_p}-g_+^{\tau_q}$, with $p,q\in\Smax{\neq}{\mathcal{G}^2}$ and $p<q$, commute with $X_\mathrm{a}$. Therefore, employing Proposition~\ref{prop:G:F:2:iso:su}, the space $\mathfrak{v}$ is closed under the commutator bracket and admits the Lie-algebra decomposition $$\mathfrak{v}=\vspan*{g_\sigma^{(\iota_p,\iota_q)},g_+^{\tau_p}-g_+^{\tau_q}\;:\;p,q\in \Smax{\neq}{\mathcal{G}^2},\,p<q,\,\sigma\in\{\pm\}}\oplus\vspan*{X_\mathrm{a}}.$$ Moreover, Proposition~\ref{prop:G:F:2:iso:su} implies further that the first direct summand is isomorphic to $\mathfrak{su}(m)$. Since every real one-dimensional Lie algebra is (as an abelian Lie algebra) isomorphic to $\R$, it follows that $\lie{\mathcal{G}}\subseteq\mathfrak{v}\cong\mathfrak{su}(m)\oplus\R$, as claimed.
\end{proof}

A particular subalgebra of the Lie algebra generated by all mode-mixing operators, i.e., the generators $g_\sigma^{(\iota_p,\iota_q)}$ with $p<q$, is obtained when, for each pair of modes, only one of the two possible signs is retained; equivalently, one includes either $g_+^{(\iota_p,\iota_q)}$ or $g_-^{(\iota_p,\iota_q)}$, but not both. If these signs satisfy the compatibility condition in Proposition~\ref{prop:signed:mode:mixing:iso:so}, a common diagonal unitary conjugation gives a real skew-symmetric realization. The resulting Lie algebra is isomorphic to the special orthogonal Lie algebra $\mathfrak{so}(m)$.\footnote{Observe that $\mathfrak{so}(m)=\mathfrak{o}(m)$, since $\mathrm{SO}(m)=\{\boldsymbol{O}\in\mathrm{O}(m)\;:\;\det(\boldsymbol{O})=1\}$, where $\mathrm{O}(m)$ is the orthogonal group of all real $m\times m$ matrices satisfying $\boldsymbol{O}\boldsymbol{O}^{\mathrm{Tp}}=\mathds{1}$. The Lie algebra $\mathfrak{so}(m)$, as the tangent space at the identity of $\mathrm{SO}(m)$, is therefore given by all real $m\times m$ matrices that satisfy $\boldsymbol{X}^\mathrm{Tp}+\boldsymbol{X}=0$, which follows from $\exp(\boldsymbol{X})\exp(\boldsymbol{X})^\mathrm{Tp}=\mathds{1}$, together with $\operatorname{Tr}(\boldsymbol{X})=0$, which follows from $\det(\exp(\boldsymbol{X}))=1$. However, the trace condition is automatically satisfied for every skew-symmetric matrix. Thus, the tangent spaces of $\mathrm{O}(m)$ and $\mathrm{SO}(m)$ coincide, implying $\mathfrak{so}(m)\cong \mathfrak{o}(m)$~\cite{Kirillov:2008}.}

\begin{definition}[Special orthogonal Lie algebra]\label{def:so}
    The \emph{special orthogonal Lie algebra} $\mathfrak{so}(m)$ is isomorphic to the real matrix Lie algebra of skew-symmetric real $m\times m$ matrices, i.e., to $\{\boldsymbol{X}\in\R^{m\times m}\;:\;\boldsymbol{X}^{\mathrm{Tp}}=-\boldsymbol{X}\}$;
    see~\cite{Kirillov:2008}.
\end{definition}

\begin{proposition}\label{prop:signed:mode:mixing:iso:so}
    Let $\mathcal{G}$ be a set of generators with
    \begin{align*}
        \mathcal{G}=\mathcal{G}^2:=\left\{g_{\sigma_{\{p,q\}}}^{(\iota_p,\iota_q)}\;:\;p,q\in\mathcal{M},\;p<q\right\}\subseteq\hat{A}_n^2,
    \end{align*}
    where $\mathcal{M}\subseteq\{1,\ldots,n\}$ is a non-empty index set with $m:=|\mathcal{M}|$, and where the sign-indices $\sigma_{\{p,q\}}\in\{\pm\}$ satisfy $\sigma_{\{q,p\}}:=\sigma_{\{p,q\}}$, as well as the compatibility constraint
    \begin{align*}
        \sigma_{\{p,r\}}=-\sigma_{\{p,q\}}\sigma_{\{q,r\}},\qquad\text{for all pairwise distinct } p,q,r\in\mathcal{M}.
    \end{align*}
    Then, the induced dynamical Lie algebra $\lie{\mathcal{G}}$ is isomorphic to the special orthogonal Lie algebra $\mathfrak{so}(m)$. More precisely,
    \begin{align*}
        \lie{\mathcal{G}}=\vspan*{g_{\sigma_{\{p,q\}}}^{(\iota_p,\iota_q)}\;:\;p,q\in\mathcal{M},\;p<q}\cong\mathfrak{so}(m).
    \end{align*}
\end{proposition}

\begin{proof}
    The case $m=1$ is trivial, since $\mathfrak{so}(1)=\{0\}$, $\mathcal{G}^2=\emptyset$, and, by convention, $\lie{\emptyset}=\{0\}$. This proves the assertion in this case. Thus, in what follows, we assume without loss of generality that $m\geq 2$.
    
    By virtue of the commutation relations~\eqref{eqn:bs:commutator:01} and~\eqref{eqn:bs:commutator:02}, it is clear that $\lie{\mathcal{G}}=\vspan{\mathcal{G}}$. Indeed, for $p<q<r$, the only non-trivial commutators between generators sharing exactly one index are of the form
    \begin{align*}
        \left[g_{\sigma_{\{p,q\}}}^{(\iota_p,\iota_q)},g_{\sigma_{\{q,r\}}}^{(\iota_q,\iota_r)}\right]&=\epsilon_1g_{-\sigma_{\{p,q\}}\sigma_{\{q,r\}}}^{(\iota_p,\iota_r)}=\epsilon_1g_{\sigma_{\{p,r\}}}^{(\iota_p,\iota_r)},\\
        \left[g_{\sigma_{\{p,q\}}}^{(\iota_p,\iota_q)},g_{\sigma_{\{p,r\}}}^{(\iota_p,\iota_r)}\right]&=\epsilon_2g_{-\sigma_{\{p,q\}}\sigma_{\{p,r\}}}^{(\iota_q,\iota_r)}=\epsilon_2g_{\sigma_{\{q,r\}}}^{(\iota_q,\iota_r)},\\
        \left[g_{\sigma_{\{p,r\}}}^{(\iota_p,\iota_r)},g_{\sigma_{\{q,r\}}}^{(\iota_q,\iota_r)}\right]&=\epsilon_3g_{-\sigma_{\{p,r\}}\sigma_{\{q,r\}}}^{(\iota_p,\iota_q)}=\epsilon_3g_{\sigma_{\{p,q\}}}^{(\iota_p,\iota_q)},
    \end{align*}
    where $\epsilon_1,\epsilon_2,\epsilon_3\in\{\pm\}$. All remaining commutators either vanish identically or are obtained from these relations by antisymmetry of the commutator bracket.

    After relabeling, we may assume, for simplicity, that $\mathcal{M}=\{1,\ldots,m\}$. We observe that the set of signs $\{\sigma_{\{p,q\}}\;:\;p,q\in\mathcal{M},\;p<q\}$
    is uniquely determined by the $m-1$ nearest-neighbour signs $\sigma_{\{j,j+1\}}$ with $j\in\{1,\ldots,m-1\}$. Indeed, for any $k>1$, one has
    \begin{align*}
        \sigma_{\{p,p+k\}}=-\sigma_{\{p,p+1\}}\sigma_{\{p+1,p+k\}}=\cdots=(-1)^{k-1}\prod_{\ell=p}^{p+k-1}\sigma_{\{\ell,\ell+1\}},
    \end{align*}
    which also holds trivially for $k=1$. We therefore define the sign factors
    \begin{align*}
        s_1:= -1,\qquad s_p:=(-1)^p\prod_{\ell=1}^{p-1}\sigma_{\{\ell,\ell+1\}} \qquad\text{for all }p\in\{2,\ldots,m\}.
    \end{align*}
    Since $s_p\in\{\pm1\}$, we have $s_p=s_p^{-1}$. Moreover, for $p,p+k\in\mathcal{M}$ and $k\geq1$,
    \begin{align*}
        \sigma_{\{p,p+k\}}
        =(-1)^{k-1}\prod_{\ell=p}^{p+k-1}\sigma_{\{\ell,\ell+1\}}=-(-1)^p(-1)^{p+k}\left(\prod_{\ell=1}^{p-1}\sigma_{\{\ell,\ell+1\}}\right)^2\prod_{\ell=p}^{p+k-1}\sigma_{\{\ell,\ell+1\}}=-s_ps_{p+k}.
    \end{align*}
    Next, we recognize that the operators $a_p^\dag a_q$ may be identified with the matrix units $\boldsymbol{E}_{pq}$, defined earlier, since
    \begin{align*}
        [\boldsymbol{E}_{pq},\boldsymbol{E}_{p'q'}]
        &=\delta_{qp'}\boldsymbol{E}_{pq'}-\delta_{pq'}\boldsymbol{E}_{p'q},\qquad\text{and}\qquad
        [a_p^\dag a_q,a_{p'}^\dag a_{q'}]
        =\delta_{qp'}a_p^\dag a_{q'}-\delta_{pq'}a_{p'}^\dag a_q.
    \end{align*}
    Thus, the Lie algebra $\lie{\mathcal{G}}$ may be identified with a matrix Lie algebra as follows
    \begin{align*}
        \lie{\mathcal{G}}
        \cong\operatorname{span}_\R\left\{\lambda_{\sigma_{\{p,q\}}}\left(\boldsymbol{E}_{pq}+\sigma_{\{p,q\}}\boldsymbol{E}_{qp}\right)\;:\;p,q\in\mathcal{M},\;p<q\right\}=:\mathfrak{O}\subseteq\C^{m\times m},
    \end{align*}
    where $\lambda_+:=i$ and $\lambda_-:=1$, or equivalently $\lambda_\sigma=\sqrt{-\sigma}$ with the principal square root.

    For any invertible matrix $\boldsymbol{S}$, one has $\boldsymbol{S}[\boldsymbol{X}_1,\boldsymbol{X}_2]\boldsymbol{S}^{-1}=[\boldsymbol{S}\boldsymbol{X}_1\boldsymbol{S}^{-1},\boldsymbol{S}\boldsymbol{X}_2\boldsymbol{S}^{-1}]$. Thus, the adjoint map $\operatorname{Ad}_{\boldsymbol{S}}:\C^{m\times m}\to \C^{m\times m}, \; \boldsymbol{X}\mapsto \operatorname{Ad}_{\boldsymbol{S}}(\boldsymbol{X}):=\boldsymbol{S}\boldsymbol{X}\boldsymbol{S}^{-1}$ constitutes a Lie-algebra isomorphism between any matrix Lie algebra and its conjugate.
    It therefore remains only to construct a suitable matrix $\boldsymbol{S}$ that transforms the matrix space $\mathfrak{O}$ into the space of all real $m\times m$ skew-symmetric matrices.

    Choose, for each $p\in\{1,\ldots,m\}$, an arbitrary square root $u_p\in\C$ satisfying $u_p^2=s_p$. Since $s_p\in\{\pm\}$, each $u_p$ lies on the unit circle $S^1\subseteq\C$. Moreover, $|u_p|^2=|s_p|=1$, so $u_p^*=u_p^{-1}$. We can therefore introduce the unitary matrix $\boldsymbol{U}:=\operatorname{diag}(u_1,\ldots,u_m)$. It follows, for $p<q$, that
    \begin{align*}
        \boldsymbol{U}\lambda_{\sigma_{\{p,q\}}}\left(\boldsymbol{E}_{pq}+\sigma_{\{p,q\}}\boldsymbol{E}_{qp}\right)\boldsymbol{U}^\dag
        &=\lambda_{\sigma_{\{p,q\}}}\left(u_pu_q^*\boldsymbol{E}_{pq}+\sigma_{\{p,q\}}u_qu_p^*\boldsymbol{E}_{qp}\right)=\lambda_{\sigma_{\{p,q\}}}\frac{u_p}{u_q}\left(\boldsymbol{E}_{pq}+\frac{u_q^2}{u_p^2}\sigma_{\{p,q\}}\boldsymbol{E}_{qp}\right)\\
        &=\lambda_{\sigma_{\{p,q\}}}\frac{u_p}{u_q}\left(\boldsymbol{E}_{pq}+s_p s_q \sigma_{\{p,q\}}\boldsymbol{E}_{qp}\right)
        =\lambda_{\sigma_{\{p,q\}}}\frac{u_p}{u_q}\left(\boldsymbol{E}_{pq}-\boldsymbol{E}_{qp}\right),
    \end{align*}
    where the last step follows from the identity that $\sigma_{\{p,q\}}=-s_ps_q$. Let us now consider the prefactor $\lambda_{\sigma_{\{p,q\}}} u_p/u_q$. Its square satisfies
    \begin{align*}
        \left(\lambda_{\sigma_{\{p,q\}}}\frac{u_p}{u_q}\right)^2
        ={-\sigma_{\{p,q\}}\frac{s_p}{s_q}}={-\sigma_{\{p,q\}} s_p s_q}=s_p^2s_q^2
        =1.
    \end{align*}
    This shows that $\lambda_{\sigma_{\{p,q\}}} u_p/u_q\in\{\pm1\}$. Therefore, every conjugate matrix $\operatorname{Ad}_{\boldsymbol{U}}(\lambda_{\sigma_{\{p,q\}}}(\boldsymbol{E}_{pq}+\sigma_{\{p,q\}}\boldsymbol{E}_{qp}))$ is either $\boldsymbol{E}_{pq}-\boldsymbol{E}_{qp}$ or its negative. Since we take the real span, these signs do not change the resulting vector space. Consequently, $\boldsymbol{U}\mathfrak{O}\boldsymbol{U}^\dag\cong\vspan{\boldsymbol{E}_{pq}-\boldsymbol{E}_{qp}\,:\,1\leq p<q\leq m}$. The right-hand side is precisely the real Lie algebra of skew-symmetric  $m\times m$ matrices $\left\{\boldsymbol{X}\in\R^{m\times m}\;:\;\boldsymbol{X}^{\mathrm{Tp}}=-\boldsymbol{X}\right\}\cong\mathfrak{so}(m)$.
    Hence, $\lie{\mathcal{G}}\cong\mathfrak{O}\cong\mathfrak{so}(m)$, as claimed.
\end{proof}

\begin{figure}[t]
    \centering
    \includegraphics[width=0.95\linewidth]{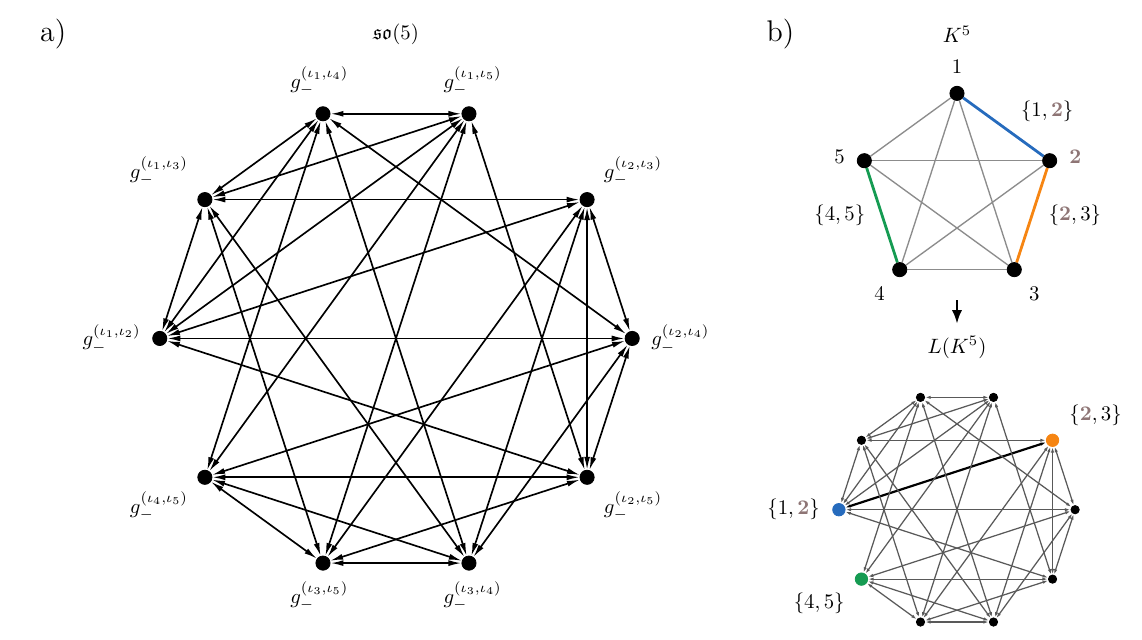}%
    \caption{Panel a) shows an illustration of the special orthogonal Lie algebra $\mathfrak{so}(5)$ employing the associated-graph formalism. Edge labels between vertices of the form $g_-^{\Theta((\iota_p,\iota_q))}$ and $g_-^{\Theta((\iota_q,\iota_r))}$ are omitted, as, by the commutator structure, they can be inferred to be $g_-^{\Theta((\iota_p,\iota_r))}$. More generally, with respect to the basis $\{ g_-^{(\iota_p,\iota_q)}\,:\,1\leq p<q\leq m\}$, the graph associated with the Lie algebra $\mathfrak{so}(m)$ is the bi-directed line graph of the complete graph $K^m$~\cite{Diestel:2024}. Its vertices correspond to the edges $\{p,q\}$ of $K^m$, equivalently to the generators $g_-^{\Theta((\iota_p,\iota_q))}$, and two such vertices are connected precisely when the corresponding edges of $K^m$ share one endpoint. Each undirected adjacency between $\{p,q\}$ and $\{q,r\}$ is replaced by the two labeled directed edges $(g_-^{\Theta((\iota_p,\iota_q))}, g_-^{\Theta((\iota_p,\iota_r))},g_-^{\Theta((\iota_q,\iota_r))})$ and $(g_-^{\Theta((\iota_q,\iota_r))}, g_-^{\Theta((\iota_p,\iota_r))},g_-^{\Theta((\iota_p,\iota_q))})$. Panel b) shows the construction of the line graph of the complete $K^5$. That is the upper graph is the complete graph $K^5$ with the five vertices $\{1,2,3,4,5\}$ and all possible edges between them, where the edges $\{1,2\}$, $\{2,3\}$, and $\{4,5\}$ are highlighted in blue, orange, and green respectively. The line graph $L(K^5)$ is then constructed by associating with every edge from $K^5$ one vertex and connecting two such vertices if the corresponding edges from $K^5$ have one vertex in $K^5$ in common. For example, the two vertices in $L(K^5)$ corresponding to the edges $\{1,2\}$ and $\{2,3\}$ are connected, since they have the vertex $2$ from $K^5$ in common. In contrast, these vertices are not connected to the vertex corresponding to the edge $\{4,5\}$ in $K^5$, since the corresponding edges have no vertex in $K^5$ in common. }
    \label{fig:special:orthogonal:algebra}
\end{figure}

Figure~\ref{fig:special:orthogonal:algebra} illustrates the associated-graph representation of $\mathfrak{so}(5)$
following Definition~\ref{def:so}.

\begin{definition}\label{def:tn:m:M}
    We now define a generalized version of the Heisenberg algebra and denote it by $\tn_m(\mathcal{M}^=)$. Let $m\in\N_{\geq1}$ and let $\mathcal{M}^=\subseteq\N_=^{2n}$ be a non-empty set of multi-indices. For $\tilde{\gamma}\in\N_=^{2n}$, let $\mathcal{I}(\tilde{\gamma})$ denote the set of all multisets $S$ such that $\tilde{\gamma}-\tau(S)\in \N_=^{2n}$, and define $\mathcal{M}_2^=:=\{\tilde\gamma_1+\tilde\gamma_2-\tau(S)\,:\,\tilde\gamma_1,\tilde\gamma_2\in\mathcal{M}^=,\, S\in\mathcal{I}(\tilde\gamma_1+\tilde\gamma_2)\}$. We define $\tn_m(\mathcal{M}^=)$ as the real Lie algebra with basis
    \begin{align*}
        \left\{p_{j\tilde\gamma},q_{j\tilde\gamma},z_{\tilde{\gamma}'}\,:\,j\in\{1,\ldots,m\},\, \tilde\gamma\in\mathcal{M}^=,\,\tilde{\gamma}'\in\mathcal{M}_2^=\right\}.
    \end{align*}
    The only non-trivial brackets are
    \begin{align}\label{eqn:Lie:bracket:tn:m:M:normal}
        [p_{j\tilde\gamma_1},q_{k\tilde\gamma_2}]=\delta_{jk}\sum_{S\in\mathcal{I}(\tilde\gamma_1+\tilde\gamma_2)}c_S(\tilde\gamma_1,\tilde\gamma_2)\, z_{\tilde\gamma_1+\tilde\gamma_2-\tau(S)} ,
    \end{align}
    where the coefficients $c_S(\tilde\gamma_1,\tilde\gamma_2)\in\mathbb R$ are the normal-ordering coefficients determined by the generalized Stirling numbers in equation~\eqref{eqn:a:gamma:gamma:prime} under the identification $a^{\gamma}\leftrightarrow z_\gamma$.
    All brackets involving any $z_{\tilde{\gamma}}$ vanish. Hence all $z_\eta$ are central.
    For completeness, we set $\tn_m(\emptyset):=\{0\}$ for all $m\in\N_{\geq0}$.
\end{definition}

\begin{figure}[t]
    \centering
    \includegraphics[width=0.85\linewidth]{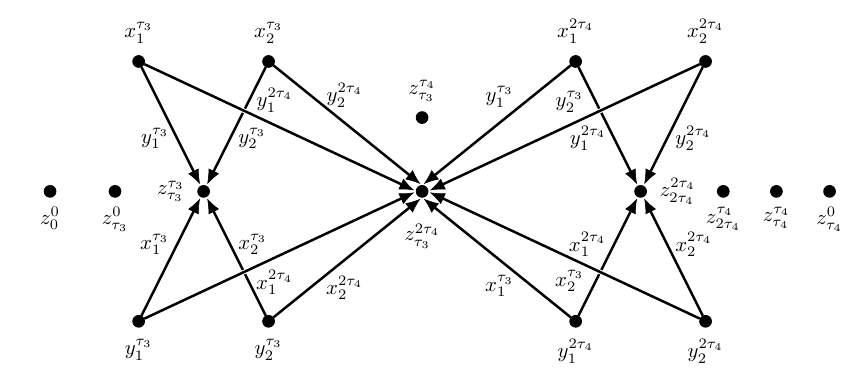}%
    \caption{Illustration of the Lie algebra $\tn_2(\{\tau_3,2\tau_4\})$ as a labeled directed graph encoding its commutator structure. The explicit commutation relations and the correspondence between the vertices and the generators are given in Appendix~\ref{app:commutation:table}.}
    \label{fig:tnmm:algebra}
\end{figure}

Figure~\ref{fig:tnmm:algebra} illustrates the commutator structure for the example case
$\tn_2(\{\tau_3,2\tau_4\})$ from Definition~\ref{def:tn:m:M}.

\textbf{Remark.} The Heisenberg algebra $\mathfrak{h}_m$ is a special case of the Lie algebra $\tn_m(\mathcal{M}^=)$ for the choice $\mathcal{M}^=:=\{0\}$, as then $[p_{j0},q_{k0}]=\delta_{jk}z_0$. However, it is worth mentioning that $\tn_m(\mathcal{M}^=)$ is, in general, not a \emph{Heisenberg-type} or \emph{type-H} Lie algebra in the sense of~\cite{Kaplan:1980}. This can be demonstrated by consideration of a simple counterexample---for more details see Example~\ref{exa:not:heisenberg:like}. Nevertheless, the Lie algebra $\tn_m(\mathcal{M}^=)$ is two-step nilpotent, as is the Heisenberg algebra $\mathfrak{h}_m$.

\begin{proposition}\label{prop:G:om:iso:tn:m:M:equal}
    Let $\mathcal{G}$ be a non-empty set of generators with $\mathcal{G}=\mathcal{G}^\mathrm{om}\subseteq\hat{A}_n^\mathrm{om}$ that satisfy $\Smax{\neq}{\mathcal{G}}\cap \Smax{=}{\mathcal{G}}=\emptyset$. Then the induced dynamical Lie algebra $\lie{\mathcal{G}}$ is isomorphic to a subalgebra of $\tn_m(\mathcal{M}^=(\mathcal{G}))$, where $m:=|\Smax{\neq}{\mathcal{G}}|$. More precisely, $$\lie{\mathcal{G}}\subseteq\vspan*{g_\sigma^{(\iota_p,0)}a^{\tilde{\gamma}},g_+^{\tilde{\gamma}'}\;:\;\sigma\in\{\pm\},p\in \Smax{\neq}{\mathcal{G}},\;\tilde{\gamma}\in\mathcal{M}^=(\mathcal{G}),\,\tilde{\gamma}'\in\mathcal{M}_2^=(\mathcal{G})}\cong\tn_m(\mathcal{M}^=(\mathcal{G})).$$
\end{proposition}

\begin{proof}
    It is clear that, by construction, 
    $$\vspan*{\mathcal{G}}\subseteq\vspan*{g_\sigma^{(\iota_p,0)}a^{\tilde{\gamma}},g_+^{\tilde{\gamma}'}\;:\;\sigma\in\{\pm\},p\in \Smax{\neq}{\mathcal{G}},\;\tilde{\gamma}\in\mathcal{M}^=(\mathcal{G}),\,\tilde{\gamma}'\in\mathcal{M}_2^=(\mathcal{G})}=:\mathfrak{v},$$ as a vector space. Thus, it remains to show that this space is closed under the commutator. Due to the condition $\Smax{\neq}{\mathcal{G}}\cap \Smax{=}{\mathcal{G}}=\emptyset$, one has, by virtue of Proposition~\ref{consideration:03}, that $[\mathcal{G}',\mathcal{G}']\subseteq\vspan{2i a^{\tilde{\gamma}}a^{\tilde{\gamma}'}\;:\;\tilde{\gamma},\tilde{\gamma}'\in\mathcal{M}^=(\mathcal{G}')}$, where we defined the extended set of generators $\mathcal{G}':=\{g_\sigma^{(\iota_p,0)}a^{\tilde{\gamma}}\;:\;\sigma\in\{\pm\},p\in \Smax{\neq}{\mathcal{G}},\;\tilde{\gamma}\in\mathcal{M}^=(\mathcal{G})\}$. Here, it is crucial to observe that, by construction $\Smax{\neq}{\mathcal{G}}=\Smax{\neq}{\mathcal{G}'}$, $\Smax{=}{\mathcal{G}}=\Smax{=}{\mathcal{G}'}$, and $\mathcal{M}^=(\mathcal{G})=\mathcal{M}^=(\mathcal{G}')$. 
    Moreover, one has $\vspan{2i a^{\tilde{\gamma}}a^{\tilde{\gamma}'}\;:\;\tilde{\gamma},\tilde{\gamma}'\in\mathcal{M}^=(\mathcal{G}')}=\vspan{2i a^{\tilde{\gamma}}a^{\tilde{\gamma}'}\;:\;\tilde{\gamma},\tilde{\gamma}'\in\mathcal{M}^=(\mathcal{G})}$ since, as mentioned before, $\mathcal{M}^=(\mathcal{G})=\mathcal{M}^=(\mathcal{G}')$. Now we can employ Lemma~\ref{lem:normal:ordering}, in particular equation~\ref{eqn:a:gamma:gamma:prime}, as well as Definition~\ref{def:M:equal}, to realize that $\vspan{2i a^{\tilde{\gamma}}a^{\tilde{\gamma}'}\;:\;\tilde{\gamma},\tilde{\gamma}'\in\mathcal{M}^=(\mathcal{G}')}\subseteq \vspan{g_+^{\tilde{\gamma}}\;:\;\tilde{\gamma}\in\mathcal{M}^=_2(\mathcal{G})}$. The condition $\Smax{\neq}{\mathcal{G}}\cap \Smax{=}{\mathcal{G}}=\emptyset$ further allows us to conclude that, by virtue of Theorem~\ref{important:theorem:commutators}, $[g_\sigma^{(\iota_p,0)}a^{\tilde{\gamma}},g_+^{\tilde{\gamma}}]=0=[g_\sigma^{(\iota_p,0)}a^{\tilde{\gamma}},g_+^{\tilde{\gamma}'}]$ for all $\sigma\in\{\pm\}$, $p\in\Smax{\neq}{\mathcal{G}}$, $\tilde{\gamma}\in\mathcal{M}^=(\mathcal{G})$, and $\tilde{\gamma}'\in\mathcal{M}_2^=(\mathcal{G})$, since, by construction, $\Smax{=}{\{g_+^{\tilde{\gamma}}\;,\;\tilde{\gamma}\in\mathcal{M}_2^=(\mathcal{G})\}}=\Smax{=}{\mathcal{G}}$ and $\Smax{\neq}{\{g_+^{\tilde{\gamma}}\;,\;\tilde{\gamma}\in\mathcal{M}_2^=(\mathcal{G})\}}=\emptyset$.

    We can now identify
    \begin{align*}
        g_-^{(\iota_s,0)}a^{\tilde{\gamma}}&\longleftrightarrow p_{s\tilde{\gamma}},\;&\;g_+^{(\iota_s,0)}a^{\tilde{\gamma}}&\longleftrightarrow q_{s\tilde{\gamma}},\;&\;g_+^{\tilde{\gamma}'}&\longleftrightarrow z_{\tilde{\gamma}'},
    \end{align*}
    for $s\in \Smax{\neq}{\mathcal{G}}$, $\tilde{\gamma}\in\mathcal{M}^=(\mathcal{G})$, $\tilde{\gamma}'\in\mathcal{M}_2^=(\mathcal{G})$, with $\tilde{\gamma}':=\tilde{\gamma}_1+\tilde{\gamma}_2-\tau(S)$ for an appropriate multiset $S$. Indeed, according to Lemma~\ref{lem:normal:ordering}, these satisfy
    \begin{align*}
        [g_-^{(\iota_t,0)}a^{\tilde{\gamma}_1},g_+^{(\iota_s,0)}a^{\tilde{\gamma}_2}]&=2i\delta_{st}a^{\tilde{\gamma}_1}a^{\tilde{\gamma}_2}=\delta_{st}\sum_{S\in \mathcal{I}({\tilde{\gamma}_1+\tilde{\gamma}_2})}c_S g_+^{\tilde{\gamma}_1+\tilde{\gamma}_2-\tau(S)},
    \end{align*}
    where $\mathcal{I}(\tilde{\gamma}'')$ consists of all multisets $S$, such that $\tilde{\gamma}''-\tau(S)\in \Np{2n}$ holds.
    Moreover, all $g_+^{\tilde{\gamma}'}$ for $\tilde{\gamma}'\in \mathcal{M}_2^=(\mathcal{G})$ lie in the center of $\mathfrak{v}$. This shows the claimed isomorphism $\lie{\mathcal{G}}\subseteq\mathfrak{v}\cong \tn_m(\mathcal{M}^=(\mathcal{G}))$, where $m:=|\Smax{\neq}{\mathcal{G}}|$.
\end{proof}

The previous proposition identifies a broad class of Lie algebras, generated by specific non-empty subsets of $\mathcal{G}^\mathrm{om}$, with subalgebras of Lie algebras of the type $\tn_n(\mathcal{M}^=)$. This allows us to construct a simple counterexample showing that these Lie algebras are, in general, not of H-type~\cite{Kaplan:1980}, as claimed in the previous remark, by realizing such algebras inside the skew-hermitian Weyl algebra $\hat{A}_n$ and investigating their structural properties.
\begin{tcolorbox}[breakable, colback=orange!3!white,colframe=ForestGreen!85!black,title=Example: Lie algebras $\tn_m(\mathcal{M}^{=})$ are generally not of H-type]
\begin{example}\label{exa:not:heisenberg:like}
    Consider the Lie algebra
    \begin{align*}
        \mathfrak{n}:=\vspan*{g_+^{(\iota_1,0)}a^{\tau_2},g_-^{(\iota_1,0)}a^{\tau_2},g_+^{(\iota_1,0)}a^{\tau_3},g_-^{(\iota_1,0)}a^{\tau_3},g_+^{2\tau_3},g_+^{\tau_3+\tau_2},g_+^{2\tau_2},g_+^{\tau_2},g_+^{\tau_3},g_+^0},
    \end{align*}
    which, by virtue of Proposition~\ref{prop:G:om:iso:tn:m:M:equal}, is isomorphic to the real Lie algebra $\tn_1(\{\tau_2,\tau_3\})$. This Lie algebra is clearly two-step nilpotent, since
    \begin{align*}
        [\mathfrak{n},\mathfrak{n}]=\vspan*{g_+^{2\tau_2}+g_+^{\tau_2},g_+^{\tau_2+\tau_3},g_+^{2\tau_3}+g_+^{\tau_3}}\subseteq\vspan*{g_+^{2\tau_3},g_+^{\tau_3+\tau_2},g_+^{2\tau_2},g_+^{\tau_2},g_+^{\tau_3},g_+^0}=\mathcal{Z}(\mathfrak{n}).
    \end{align*}
    Let us now equip this Lie algebra with the standard inner product $\langle\,\cdot\,,\,\cdot\,\rangle:\mathfrak{n}\times\mathfrak{n}\to \R$, defined on the basis elements by $\langle g_\sigma^\gamma,g_{\hat{\sigma}}^{\hat{\gamma}}\rangle:=\delta_{\sigma\hat{\sigma}}\delta_{\gamma\hat{\gamma}}$. The orthogonal complement of the center $\mathcal{Z}(\mathfrak{n})$ is then $\mathfrak{v}:=\vspan{g_+^{(\iota_1,0)}a^{\tau_2},g_-^{(\iota_1,0)}a^{\tau_2},g_+^{(\iota_1,0)}a^{\tau_3},g_-^{(\iota_1,0)}a^{\tau_3}}$. In order to check whether $\mathfrak{n}$ is an H-type Lie algebra, one must adopt the following procedure~\cite{Kaplan:1980}: for each $v\in\mathfrak{v}$, consider the orthogonal decomposition $\mathfrak{v}=\mathfrak{f}_v\oplus\mathfrak{v}_v$, where we introduced the two spaces $\mathfrak{f}_v:=C_{\mathfrak{v}}(v)$ and $\mathfrak{v}_v=\mathfrak{f}_v^\perp$. For $\mathfrak{n}$ to be an H-type Lie algebra, it must now hold that the adjoint map $\operatorname{ad}_v:\mathfrak{v}_v\to\mathcal{Z}(\mathfrak{n}),w\mapsto\operatorname{ad}_v(w):=[v,w]$ is a surjective isometry for every unit vector $v\in\mathfrak{v}$. However, one clearly has 
    \begin{align*}
        g_+^{\tau_2}\notin \operatorname{ad}_{g_+^{(\iota_1,0)}a^{\tau_2}}(\mathfrak{v}_{g_+^{(\iota_1,0)}a^{\tau_2}})=\vspan*{g_+^{2\tau_2}+g_+^{\tau_2},g_+^{\tau_2+\tau_3}},
    \end{align*}
    although $g_+^{\tau_2}\in \mathcal{Z}(\mathfrak{n})$. This shows that $\tn_1(\{\tau_2,\tau_3\})$ is not an H-type Lie algebra~\cite{Kaplan:1980}. Nevertheless, one might now conjecture that $\tn_1(\{\tau_2,\tau_3\})$ is the direct sum of an H-type Lie algebra $\mathfrak{n}'=\mathfrak{v}\oplus[\mathfrak{n},\mathfrak{n}]$ and an abelian ideal $\mathfrak{a}=\mathfrak{n}'{}^\perp$, since $g_+^{\tau_2}\notin \mathfrak{n}'$. However, even
    \begin{align*}
        g_+^{2\tau_3}+g_+^{\tau_3}\notin \operatorname{ad}_{g_+^{(\iota_1,0)}a^{\tau_2}}(\mathfrak{v}_{g_+^{(\iota_1,0)}a^{\tau_2}}),
    \end{align*}
    although $g_+^{2\tau_3}+g_+^{\tau_3}\in \mathcal{Z}(\mathfrak{n}')=[\mathfrak{n},\mathfrak{n}]$. Thus, a Lie algebra $\tn_m(\mathcal{M}^=)$ is, in general, not even a direct sum of an H-type Lie algebra and an abelian ideal.
\end{example}
\end{tcolorbox}

Recall that for two multi-indices $\tilde{\gamma}_1,\tilde{\gamma}_2\in\N_=^{2n}$, one has, by virtue of Lemma~\ref{lem:normal:ordering},
\begin{align*}
    a^{\tilde{\gamma}_1}a^{\tilde{\gamma}_2}=\sum_{S\in\mathcal{I}({\tilde{\gamma}_1+\tilde{\gamma}_2})}c_S a^{\tilde{\gamma}_1+\tilde{\gamma}_2-\tau(S)},
\end{align*}
where $\mathcal{I}(\tilde{\gamma}')$ denotes the set of all multisets $S$ such that $\tilde{\gamma}'-\tau(S)\in \N_=^{2n}$.
Now observe that whenever both multi-indices are non-zero, i.e., $\tilde{\gamma}_1\neq0\neq\tilde{\gamma}_2$, one has that $c_{S_*}=0$ for $S_*=\langle j^{\times(\tilde{\alpha}_j^{(1)}+\tilde{\alpha}_j^{(2)})}\;:\; j\in\{1,\ldots,n\}\rangle$. This can be seen from equations~\eqref{eqn:implicit:definition:of:strirling:numbers} and~\eqref{eqn:a:gamma:gamma:prime}, as the sum in~\eqref{eqn:implicit:definition:of:strirling:numbers} begins at $s_1$, which is, in the present case, non-zero for at least one mode. Thus, the corresponding coefficient $c_{S_*}$ must vanish in the sum appearing in equation~\eqref{eqn:a:gamma:gamma:prime}.
 
This shows that, in the case $0\notin\mathcal{M}^=$, the basis element $z_{0}$ corresponding to such a multiset $S_*$, actually never appears on the right-hand side of equation~\eqref{eqn:Lie:bracket:tn:m:M:normal}. Hence, the space spanned by this element $z_{0}$ is in fact an abelian ideal of the Lie algebra $\tn_m(\mathcal{M}^=)$. This motivates the following definition.

\begin{definition}\label{def:tn:m:M:reduced}
    We now define the reduced Lie algebra $\ttn_m(\mathcal{M}^=)$ based on the Lie algebra $\tn_m(\mathcal{M}^=)$ introduced in Definition~\ref{def:tn:m:M}.
    Let $m\in\N_{\geq1}$ and let $\mathcal{M}^=\subseteq\N_=^{2n}\setminus\{0\}$ be a non-empty set of non-zero multi-indices. For $\tilde{\gamma}\in\N_=^{2n}$, let $\mathcal{I}(\tilde{\gamma})$ denote the set of all multisets $S$ such that $\tilde{\gamma}-\tau(S)\in \N_=^{2n}$, and define $\mathcal{M}_2^=:=\{\tilde\gamma_1+\tilde\gamma_2-\tau(S)\,:\,\tilde\gamma_1,\tilde\gamma_2\in\mathcal{M}^=,\, S\in\mathcal{I}(\tilde\gamma_1+\tilde\gamma_2)\}$. We define $\ttn_m(\mathcal{M}^=)$ as the real Lie algebra with basis
    \begin{align*}
        \left\{p_{j\tilde\gamma},q_{j\tilde\gamma},z_{\tilde{\gamma}'}\,:\,j\in\{1,\ldots,m\},\, \tilde\gamma\in\mathcal{M}^=,\,\tilde{\gamma}'\in\mathcal{M}_2^=\setminus\{0\}\right\}.
    \end{align*}
    The only non-trivial brackets are
    \begin{align}\label{eqn:Lie:bracket:tn:m:M:reduced}
        [p_{j\tilde\gamma_1},q_{k\tilde\gamma_2}]=\delta_{jk}\sum_{S\in\mathcal{I}(\tilde\gamma_1+\tilde\gamma_2)}c_S(\tilde\gamma_1,\tilde\gamma_2)\, z_{\tilde\gamma_1+\tilde\gamma_2-\tau(S)} ,
    \end{align}
    where the coefficients $c_S(\tilde\gamma_1,\tilde\gamma_2)\in\mathbb R$ are the normal-ordering coefficients determined by the generalized Stirling numbers in equation~\eqref{eqn:a:gamma:gamma:prime} as defined in Definition~\ref{def:tn:m:M}, and $c_S(\tilde\gamma_1,\tilde\gamma_2)=0$ whenever $\tilde\gamma_1+\tilde\gamma_2-\tau(S)=0$.
    The remaining elements $z_{\tilde{\gamma}'}$ with $\tilde{\gamma}'\in\mathcal{M}_2^=\setminus\{0\}$ belong to the center of this Lie algebra. For completeness, we set $\ttn_m(\emptyset):=\{0\}$ for all $m\in\N_{\geq0}$.
\end{definition}

\begin{figure}[t]
    \centering
    \includegraphics[width=0.45\linewidth]{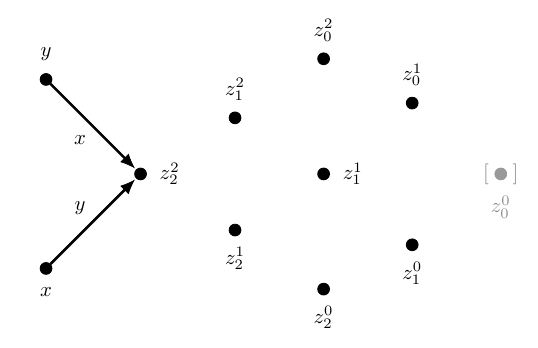}%
    \caption{Visualization of the reduced Lie algebra $\ttn_1(\{\tau_1+\tau_2\})$ via an associated graph. The element removed relative to the corresponding Lie algebra $\tn_1(\{\tau_1+\tau_2\})$ is indicated in gray and enclosed in brackets. For the explicit correspondence between the vertices and generators, see Appendix~\ref{app:commutation:table}.}
    \label{fig:tnmM:reduced:algebra}
\end{figure}

\begin{tcolorbox}[breakable, colback=orange!3!white,colframe=ForestGreen!85!black,title=Example: The Lie algebra $\tn_1(\{\tau_1+\tau_2\})$ ]
\begin{example}\label{exa:why:remove:tnmM:o:element}
    Consider the two generators $g_+^{(\iota_3,0)}a^{\tau_1+\tau_2}$ and $g_-^{(\iota_3,0)}a^{\tau_1+\tau_2}$ in $\hat{A}_3^\mathrm{om}$, which may be identified with the abstract elements $q_{1,\tau_1+\tau_2}$ and $p_{1,\tau_1+\tau_2}$, respectively. It is straightforward to verify that
    \begin{align*}
        [g_-^{(\iota_3,0)}a^{\tau_1+\tau_2},g_+^{(\iota_3,0)}a^{\tau_1+\tau_2}]&=2i\left(a^{\tau_1+\tau_2}\right)^2=g_+^{2\tau_1+2\tau_2}+g_+^{2\tau_1+\tau_2}+g_+^{\tau_1+2\tau_2}+g_+^{\tau_1+\tau_2}\\
        &=\sum_{S\in\mathcal{I}(2\tau_1+2\tau_2)}c_S(\tau_1+\tau_2,\tau_1+\tau_2)g_+^{2\tau_1+2\tau_2-\tau(S)},
    \end{align*}
    where, with the abbreviation $c_S\equiv c_S(\tau_1+\tau_2,\tau_1+\tau_2)$, one has
    \begin{align*}
        c_{\langle\rangle}=c_{\langle1\rangle}=c_{\langle2\rangle}=c_{\langle1,2\rangle}=1\qquad\text{and}\qquad c_{\langle1^{\times2}\rangle}=c_{\langle 2^{\times2}\rangle}=c_{\langle1^{\times2},2\rangle}=c_{\langle 1,2^{\times2}\rangle}=c_{\langle1^{\times2},2^{\times2}\rangle}=0.
    \end{align*}
    Consequently, the identification $g_+^{2\tau_1+2\tau_2-\tau(S)}\leftrightarrow z_{2\tau_1+2\tau_2-\tau(S)}$ yields
    \begin{align*}
        \g&:=\lie{\{g_+^{(\iota_3,0)}a^{\tau_1+\tau_2},g_-^{(\iota_3,0)}a^{\tau_1+\tau_2}\}}\\
        &\,\subseteq\vspan{g_+^{(\iota_3,0)}a^{\tau_1+\tau_2},g_-^{(\iota_3,0)}a^{\tau_1+\tau_2}, g_+^{2\tau_1+2\tau_2},g_+^{\tau_1+2\tau_2},g_+^{2\tau_1+\tau_2},g_+^{\tau_1+\tau_2},g_+^{2\tau_1},g_+^{2\tau_2},g_+^{\tau_1},g_+^{\tau_2},g_+^0}\\
        &\,\cong\tn_1(\{\tau_1+\tau_2\}),
    \end{align*}
    because all generators $g_+^{2\tau_1+2\tau_2-\tau(S)}$, for $S\in\mathcal{I}(2\tau_1+2\tau_2)$, commute with every generator spanning the vector space above. Note that the Lie algebra $\tn_1(\{\tau_1+\tau_2\})$ is illustrated in Figure~\ref{fig:tnmM:reduced:algebra} using exactly the generators spanning the vector space above.

    The idea behind the introduction of the Lie algebra $\tn_m(\mathcal{M}^=)$ in Definition~\ref{def:tn:m:M} is to find an encompassing Lie algebra for the Lie algebra generated by a finite set of generators $\mathcal{G}^\mathrm{om}\subseteq\hat{A}_n^\mathrm{om}$ that satisfies $\Smax{\neq}{\mathcal{G}^\mathrm{om}}\cap\Smax{=}{\mathcal{G}^\mathrm{om}}=\emptyset$ by identifying all possible generators $g_+^{\tilde{\gamma}}\in\hat{A}_n^0\oplus\hat{A}_n^=$ that may appear in a commutator of two generators from $\mathcal{G}^\mathrm{om}$. The corresponding subspace, spanned by $\mathcal{G}^\mathrm{om}$ and these generators $g_+^{\tilde{\gamma}}$, will then provide an encompassing Lie algebra for $\lie{\mathcal{G}^\mathrm{om}}$ for any admissible choice of $\mathcal{G}^\mathrm{om}$.
    This procedure may enlarge the original Lie algebra because it adds every generator in the expansion of $2ia^{\tilde{\gamma}_1}a^{\tilde{\gamma}_2}$, for $\tilde{\gamma}_1,\tilde{\gamma}_2\in\mathcal{M}^=(\mathcal{G}^\mathrm{om})$, to the space of interest even if the individual components may not be individually contained in $\lie{\mathcal{G}^\mathrm{om}}$. In this example, for instance,
    \begin{align*}
        \g=\vspan{g_+^{(\iota_3,0)}a^{\tau_1+\tau_2},g_-^{(\iota_3,0)}a^{\tau_1+\tau_2},g_+^{2\tau_1+2\tau_2}+g_+^{2\tau_1+\tau_2}+g_+^{\tau_1+2\tau_2}+g_+^{\tau_1+\tau_2}}.
    \end{align*}
    However, the individual generators $g_+^{2\tau_1+2\tau_2}$, $g_+^{2\tau_1+\tau_2}$, $g_+^{\tau_1+2\tau_2}$, and $g_+^{\tau_1+\tau_2}$ are contained in the encompassing vector space as independent directions. Moreover, the generators $g_+^{2\tau_1}$, $g_+^{2\tau_2}$, $g_+^{\tau_1}$, $g_+^{\tau_2}$, and $g_+^0$ are also included even though they do not even appear with non-zero coefficients in the expansion of $[g_-^{(\iota_3,0)}a^{\tau_1+\tau_2},g_+^{(\iota_3,0)}a^{\tau_1+\tau_2}]$. Whenever $0\notin\mathcal{M}^=$, and therefore for all $\mathcal{M}^=(\mathcal{G}^\mathrm{om})$, this is always true for the generator $g_+^{0}$ and motivates the definition of the reduced Lie algebra $\ttn_m(\mathcal{M}^=)$ introduced in Definition~\ref{def:tn:m:M:reduced}. Indeed,
    \begin{align*}
        \g&\subseteq\vspan{g_+^{(\iota_3,0)}a^{\tau_1+\tau_2},g_-^{(\iota_3,0)}a^{\tau_1+\tau_2}, g_+^{2\tau_1+2\tau_2},g_+^{\tau_1+2\tau_2},g_+^{2\tau_1+\tau_2},g_+^{\tau_1+\tau_2},g_+^{2\tau_1},g_+^{2\tau_2},g_+^{\tau_1},g_+^{\tau_2}}\\
        &\cong\ttn_1(\{\tau_1+\tau_2\}),
    \end{align*}
    which is depicted in Figure~\ref{fig:tnmM:reduced:algebra}.
\end{example}
\end{tcolorbox}

\begin{corollary}\label{cor:G:om:iso:tn:tilde:m:M:equal}
    Let $\mathcal{G}$ be a non-empty set of generators with $\mathcal{G}=\mathcal{G}^\mathrm{om}\subseteq\hat{A}_n^\mathrm{om}$ that satisfy $\Smax{\neq}{\mathcal{G}}\cap \Smax{=}{\mathcal{G}}=\emptyset$. Then the induced dynamical Lie algebra $\lie{\mathcal{G}}$ is isomorphic to a subalgebra of $\ttn_m(\mathcal{M}^=(\mathcal{G}))$, where $m:=|\Smax{\neq}{\mathcal{G}}|$. More precisely, $$\lie{\mathcal{G}}\subseteq\vspan*{g_\sigma^{(\iota_p,0)}a^{\tilde{\gamma}},g_+^{\tilde{\gamma}'}\;:\;\sigma\in\{\pm\},p\in \Smax{\neq}{\mathcal{G}},\;\tilde{\gamma}\in\mathcal{M}^=(\mathcal{G}),\,\tilde{\gamma}'\in\mathcal{M}_2^=(\mathcal{G})\setminus\{0\}}\cong\ttn_m(\mathcal{M}^=(\mathcal{G})).$$
\end{corollary}

\begin{proof}
    by virtue of Definition~\ref{definition:vector:spaces:A}, one has $0\notin\mathcal{M}^=(\mathcal{G}^\mathrm{om})$. Thus, by the preceding discussion, one has 
    $$\PP{[g_-^{(\iota_t,0)}a^{\tilde{\gamma}_1},g_+^{(\iota_s,0)}a^{\tilde{\gamma}_2}]}{\vspan*{g_+^0}}=0.$$ 
    It follows then that $\vspan{g_\sigma^{(\iota_p,0)}a^{\tilde{\gamma}},g_+^{\tilde{\gamma}'}\;:\;\sigma\in\{\pm\},p\in \Smax{\neq}{\mathcal{G}},\;\tilde{\gamma}\in\mathcal{M}^=(\mathcal{G}),\,\tilde{\gamma}'\in\mathcal{M}_2^=(\mathcal{G})}\cong \vspan{g_\sigma^{(\iota_p,0)}a^{\tilde{\gamma}},g_+^{\tilde{\gamma}'}\;:\;\sigma\in\{\pm\},p\in \Smax{\neq}{\mathcal{G}},\;\tilde{\gamma}\in\mathcal{M}^=(\mathcal{G}),\,\tilde{\gamma}'\in\mathcal{M}_2^=(\mathcal{G})\setminus\{0\}}\oplus\vspan{g_+^{0}}$. Next, one observes that $\mathcal{G}\subseteq \{g_\sigma^{(\iota_p,0)}a^{\tilde{\gamma}}\;:\;\sigma\in\{\pm\},p\in \Smax{\neq}{\mathcal{G}},\;\tilde{\gamma}\in\mathcal{M}^=(\mathcal{G})\}$ and, by the commutation relations established before, that $\lie{\{g_\sigma^{(\iota_p,0)}a^{\tilde{\gamma}}\;:\;\sigma\in\{\pm\},p\in \Smax{\neq}{\mathcal{G}},\;\tilde{\gamma}\in\mathcal{M}^=(\mathcal{G})\}}\subseteq \vspan{g_\sigma^{(\iota_p,0)}a^{\tilde{\gamma}},g_+^{\tilde{\gamma}'}\;:\;\sigma\in\{\pm\},p\in \Smax{\neq}{\mathcal{G}},\;\tilde{\gamma}\in\mathcal{M}^=(\mathcal{G}),\,\tilde{\gamma}'\in\mathcal{M}_2^=(\mathcal{G})\setminus\{0\}}\cong\ttn_m(\mathcal{M}^=(\mathcal{G}))$. This proves the claim
\end{proof}

\begin{remark}\label{rem:strict:rrn:inclusion}
    The inclusion of the dynamical Lie algebra $\lie{\mathcal{G}}=\lie{\mathcal{G}^\mathrm{om}}$ in the corresponding Lie algebra $\ttn_m(\mathcal{M}^=(\mathcal{G}^\mathrm{om}))$ in the corollary above is always strict. The simple reason is that commuting two optomechanical elements that do not commute will always produce, up to a sign-factor, an element of the form $2ia^{\tilde{\gamma}_1}a^{\tilde{\gamma}_2}$.
    By virtue of the canonical commutation relations, one has
    \begin{align*}
        a^{\tilde{\gamma}} &=\prod_{k=1}^n(a_k^\dagger)^{\alpha_k} a_k^{\alpha_k} =\prod_{k=1}^n\prod_{r=0}^{\alpha_k-1} (a_k^\dagger a_k-r)
    \end{align*}
    for any $\tilde{\gamma}=(\alpha,\alpha)\in\mathcal{M}^=(\mathcal{G}^\mathrm{om})$. Hence, since $0\notin\mathcal{M}^=(\mathcal{G}^\mathrm{om})$, each such element is a polynomial in the mutually commuting number operators $a_k^\dagger a_k$ with vanishing constant term. Consequently, any linear combination of the elements $2ia^{\tilde{\gamma}_1}a^{\tilde{\gamma}_2}$ generated by commuting two optomechanical-like elements is a polynomial in the operators $a_k^\dag a_k$ with vanishing constant and linear terms. To see that this polynomial representation is unique, observe that putting
    $\prod_{k=1}^n(a_k^\dagger a_k)^{\alpha_k}$ into its normal-ordered form yields
    \begin{align*}
        \prod_{k=1}^n(a_k^\dagger a_k)^{\alpha_k} &=a^{(\alpha,\alpha)} +\sum_{\substack{\beta\in\Np{n}\\|\beta|<|\alpha|}} c_{\alpha,\beta}a^{(\beta,\beta)}
    \end{align*}
    for some coefficients $c_{\alpha,\beta}\in\R$. In particular, the leading term occurs with coefficient one and is distinct for each choice of $\alpha\in\Np{n}$. Thus, in any non-trivial finite linear combination of such monomials, the terms of highest degree cannot cancel due to the linear independence of the normal-ordered monomials. Consequently, the monomials in the number operators are themselves linearly independent. However, for non-empty $\mathcal{G}^\mathrm{om}$, the set $\mathcal{M}_2^=(\mathcal{G}^\mathrm{om})$ always contains the multi-indices $\tau_j$ for every mode index $j$ occurring in $\Smax{=}{\mathcal{G}^\mathrm{om}}\neq \emptyset$. Indeed, for each such mode index, there exists a multi-index $\tilde{\gamma}=(\alpha,\alpha) \in\mathcal{M}^=(\mathcal{G}^\mathrm{om})$ with $\alpha_j\neq0$, such that $2\tilde{\gamma}-\tau(S)=\tau_j$ for an appropriate multiset $S\in\mathcal{I}(2\tilde{\gamma})$. Hence, the algebra $\ttn_m(\mathcal{M}^=(\mathcal{G}^\mathrm{om}))$ contains, in its realization within $\hat{A}_n$, the independent central directions $g_+^{\tau_j}$. By the above argument, no non-trivial linear combination of these elements can be obtained as a linear combination of commutators of two optomechanical-type generators. Since the generators themselves are non-diagonal and all their pairwise commutators are central, it follows that $\lie{\mathcal{G}^\mathrm{om}}\cap \vspan{ g_+^{\tau_j}\;:\; j\in\Smax{=}{\mathcal{G}^\mathrm{om}}}=\{0\}$. This implies furthermore that, for finite $\mathcal{G}^\mathrm{om}$,
    \begin{align*}
        \dim(\lie{\mathcal{G}^\mathrm{om}})\leq \dim \left(\ttn_m(\mathcal{M}^=(\mathcal{G}^\mathrm{om}))\right)-|\Smax{=}{\mathcal{G}^\mathrm{om}}|.
    \end{align*}
\end{remark}

In the following, we identify Lie algebras induced by sets of generators that are contained in unions of the previously considered sets. These Lie algebras are, in general, isomorphic to subalgebras of Lie algebras that can be realized as semidirect sums of the previously identified Lie algebras. For readers unfamiliar with the concept of semidirect sums, we refer to Section~V in~\cite{Heib:A1:2025}, which provides a concise review of this notion.

\begin{proposition}\label{prop:G:1:G:om:iso:hm:sd:tnm}
    Let $\mathcal{G}$ be a non-empty set of generators with $\mathcal{G}=\mathcal{G}^1\cup\mathcal{G}^\mathrm{om}\subseteq\hat{A}_n^1\oplus\hat{A}_n^\mathrm{om}$ that satisfy $\Smax{\neq}{\mathcal{G}}\cap \Smax{=}{\mathcal{G}}=\emptyset$ and $\mathcal{G}^1\neq\emptyset\neq\mathcal{G}^\mathrm{om}$. Then the induced dynamical Lie algebra $\lie{\mathcal{G}}$ is isomorphic to a subalgebra of $\mathfrak{h}_{m}\ltimes\ttn_m(\mathcal{M}^=(\mathcal{G}^\mathrm{om}))$, where $m:=|\Smax{\neq}{\mathcal{G}}|$. More precisely,
    \begin{align*}
        \lie{\mathcal{G}}&\subseteq\vspan*{g_\sigma^{(\iota_p,0)}a^{\tilde{\gamma}},g_+^{\tilde{\gamma}'}\;:\;\sigma\in\{\pm\},p\in \Smax{\neq}{\mathcal{G}},\;\tilde{\gamma}\in\mathcal{M}^=(\mathcal{G}),\,\tilde{\gamma}'\in\mathcal{M}_2^=(\mathcal{G})}\\
        &\cong\vspan*{g_\sigma^{(\iota_p,0)},g_+^0\,:\sigma\in\{\pm\},\,p\in\Smax{\neq}{\mathcal{G}}}\\
        &\qquad\qquad\ltimes \vspan*{g_\sigma^{(\iota_p,0)}a^{\tilde{\gamma}},g_+^{\tilde{\gamma}'}\,:\,\sigma\in\{\pm\},\,p\in \Smax{\neq}{\mathcal{G}},\,\tilde{\gamma}\in\mathcal{M}^=(\mathcal{G}^\mathrm{om}),\,\tilde{\gamma}'\in\mathcal{M}_2^=(\mathcal{G})\setminus\{0\}}\\
        &\cong \mathfrak{h}_m\ltimes\ttn_{m}(\mathcal{M}^=(\mathcal{G}^\mathrm{om})),
    \end{align*}
\end{proposition}

\begin{proof}
    By construction, it is clear that $$\lie{\mathcal{G}}\subseteq\vspan*{g_\sigma^{(\iota_p,0)}a^{\tilde{\gamma}},g_+^{\tilde{\gamma}'}\;:\;\sigma\in\{\pm\},p\in \Smax{\neq}{\mathcal{G}},\;\tilde{\gamma}\in\mathcal{M}^=(\mathcal{G}),\,\tilde{\gamma}'\in\mathcal{M}_2^=(\mathcal{G})}=:\mathfrak{v}.$$ 
    Moreover, the vector space $\mathfrak{v}$ is, as a vector space, clearly isomorphic to the outer direct sum $\mathfrak{v}^1\oplus\mathfrak{v}^\mathrm{om}$, where 
    \begin{align*}
        \mathfrak{v}^1&:=\vspan*{g_\sigma^{(\iota_p,0)},g_+^0\;:\,\sigma\in\{\pm\},\,p\in\Smax{\neq}{\mathcal{G}}},\\
        \mathfrak{v}^\mathrm{om}&:=\vspan*{g_\sigma^{(\iota_p,0)}a^{\tilde{\gamma}},g_+^{\tilde{\gamma}'}\;:\;\sigma\in\{\pm\},p\in \Smax{\neq}{\mathcal{G}},\;\tilde{\gamma}\in\mathcal{M}^=(\mathcal{G}^\mathrm{om}),\,\tilde{\gamma}'\in\mathcal{M}_2^=(\mathcal{G})\setminus\{0\}}.
    \end{align*}
    This is an immediate consequence of its
    construction and Definition~\ref{definition:vector:spaces:A}. We now equip this space with the Lie bracket $[\,\cdot\,,\,\cdot\,]$ defined by
    \begin{align*}
        [(x_1,y_1),(x_2,y_2)]_\pi:=([x_1,x_2],[y_1,y_2]+[x_1,y_2]-[x_2,y_1])
    \end{align*}
    for all $x_1,x_2\in\mathfrak{v}^1$ and $y_1,y_2\in \mathfrak{v}^\mathrm{om}$. Due to Propositions~\ref{prop:G:1:iso:heisenberg} and~\ref{prop:G:om:iso:tn:m:M:equal}, we know that each of these two spaces forms a Lie algebra under the commutator bracket. Hence, to obtain the desired semidirect structure, it suffices to verify that
    \begin{equation}\label{eqn:linear:optomechanical:brackets}
        [g_\sigma^{(\iota_p,0)},g_{-\sigma'}^{(\iota_q,0)}a^{\tilde{\gamma}}]=\hat{\epsilon}\delta_{\sigma\sigma'}\delta_{pq}g_+^{\tilde{\gamma}}\in \mathfrak{v}^\mathrm{om}\quad\text{and}\quad [g_\sigma^{(\iota_p,0)},g_+^{\tilde{\gamma}'}]=0
    \end{equation}
    for all $\sigma,\sigma'\in\{\pm\}$, $p,q\in\Smax{\neq}{\mathcal{G}}$, $\tilde{\gamma}\in\mathcal{M}^=(\mathcal{G}^\mathrm{om})$, and $\tilde{\gamma}'\in\mathcal{M}_2^=(\mathcal{G})\setminus\{0\}$. Consequently, $\lie{\mathcal{G}}\subseteq\mathfrak{v}\cong \mathfrak{v}^1\ltimes\mathfrak{v}^\mathrm{om}\cong \mathfrak{h}_m\ltimes\ttn_{m}(\mathcal{M}^=(\mathcal{G}^\mathrm{om}))$,
    where the last isomorphism follows directly from Proposition~\ref{prop:G:1:iso:heisenberg} and Corollary~\ref{cor:G:om:iso:tn:tilde:m:M:equal}.
\end{proof}

\begin{proposition}\label{prop:G:0:G:1G:2:iso:schroedinger}
    Let $\mathcal{G}$ be a non-empty set of generators with $\mathcal{G}=\mathcal{G}^0\cup\mathcal{G}^1\cup\mathcal{G}^2\subseteq\hat{A}_n^0\oplus\hat{A}_n^1\oplus\hat{A}_n^2$. Then the induced dynamical Lie algebra $\lie{\mathcal{G}}$ is isomorphic to a subalgebra of $\mathfrak{sp}(2m,\R)\ltimes\mathfrak{h}_m$, where $m:=|\Smax{\neq}{\mathcal{G}}\cup\Smax{=}{\mathcal{G}}|$. More precisely, with the notation of Definition~\ref{def:symplectic:modes},
    \begin{align*}
        \lie{\mathcal{G}}&\subseteq\mathfrak{sp}(\Smax{\neq}{\mathcal{G}}\cup\Smax{=}{\mathcal{G}})
        \ltimes\vspan*{g_+^{(\iota_p,0)},g_-^{(\iota_p,0)},g_+^{0}\,:\,p\in\Smax{\neq}{\mathcal{G}}\cup\Smax{=}{\mathcal{G}}}\\
        &\cong\mathfrak{sp}(2m,\R)\ltimes\mathfrak{h}_m,
    \end{align*}
\end{proposition}

\begin{proof}
    As in Proposition~\ref{prop:G:2:iso:sp}, we begin with the studying the relevant generators. The inclusion
    \begin{align*}
        \vspan*{\mathcal{G}}&\subseteq\mathfrak{sp}\left(\Smax{\neq}{\mathcal{G}}\cup\Smax{=}{\mathcal{G}}\right)\oplus\vspan*{g_+^{(\iota_p,0)},g_-^{(\iota_p,0)},g_+^{0}\,:\,\sigma\in\{\pm\},\,p\in\Smax{\neq}{\mathcal{G}}\cup\Smax{=}{\mathcal{G}}},
    \end{align*}
    follows directly from construction. By virtue of Lemma~\ref{lem:symplectic:modes}, the first summand is a realization of $\mathfrak{sp}(2m,\R)$. The subspace generated by the set $\mathcal{G}_\mathrm{h}:=\{g_+^{(\iota_p,0)},g_-^{(\iota_p,0)},g_+^{0}\,:\,\sigma\in\{\pm\},\,p\in\Smax{\neq}{\mathcal{G}}\cup\Smax{=}{\mathcal{G}}\}$ realizes the Heisenberg algebra $\mathfrak{h}_m$ (see Proposition~\ref{prop:G:1:iso:heisenberg}).
    The commutation relations between these two subspaces match those of the standard semidirect sum (similarly defined to the bracket in the previous proposition) $\mathfrak{sp}(2m,\R)\ltimes\mathfrak{h}_m$, and hence the claimed isomorphism to a subalgebra follows.
\end{proof}

\begin{proposition}\label{prop:G:1:G:2:G:Om:iso:schroedinger:sp:tnm}
    Let $\mathcal{G}$ be a non-empty set of generators with $\mathcal{G}=\mathcal{G}^1\cup\mathcal{G}^2\cup \mathcal{G}^\mathrm{om}\subseteq\hat{A}_n^1\oplus\hat{A}_n^2\oplus\hat{A}_n^\mathrm{om}$ that satisfies $\Smax{\neq}{\mathcal{G}}\cap \Smax{=}{\mathcal{G}}=\emptyset$. Then the induced dynamical Lie algebra $\lie{\mathcal{G}}$ is isomorphic to a subalgebra of $(\mathfrak{sp}(2m,\R)\ltimes\mathfrak{h}_m)\ltimes\ttn_m(\mathcal{M}^=(\mathcal{G}^\mathrm{om}))$, where $m:=|\Smax{\neq}{\mathcal{G}}|$. More precisely, with the notation of Definition~\ref{def:symplectic:modes},
    \begin{align*}
        \lie{\mathcal{G}}&\subseteq\biggl(\mathfrak{sp}(\Smax{\neq}{\mathcal{G}})
   \ltimes\vspan*{g_\sigma^{(\iota_p,0)},g_+^{0}\;:\;\sigma\in\{\pm\},\,p\in\Smax{\neq}{\mathcal{G}}}\biggr)\\
        &\qquad\qquad\qquad\ltimes\vspan*{g_\sigma^{(\iota_p,0)}a^{\tilde{\gamma}},g_+^{\tilde{\gamma}'}\,:\,\sigma\in\{\pm\},\,p\in \Smax{\neq}{\mathcal{G}},\,\tilde{\gamma}\in\mathcal{M}^=(\mathcal{G}^\mathrm{om}),\,\tilde{\gamma}'\in\mathcal{M}_2^=(\mathcal{G})\setminus\{0\}}\\
        &\cong(\mathfrak{sp}(2m,\R)\ltimes\mathfrak{h}_m)\ltimes\ttn_{m}(\mathcal{M}^=(\mathcal{G}^\mathrm{om})).
    \end{align*}
\end{proposition}

\begin{proof}
    It is clear that, as a vector space, $\vspan{\mathcal{G}}\subseteq\mathfrak{v}^2\oplus\mathfrak{v}^1\oplus\mathfrak{v}^\mathrm{om}$ where
    \begin{align*}
        \mathfrak{v}^2&:=\mathfrak{sp}(\Smax{\neq}{\mathcal{G}}),\\
        \mathfrak{v}^1&:=\vspan*{g_\sigma^{(\iota_p,0)},i\;:\;\sigma\in\{\pm\},\,p\in\Smax{\neq}{\mathcal{G}}},\\
        \mathfrak{v}^\mathrm{om}&:=\vspan*{g_\sigma^{(\iota_p,0)}a^{\tilde{\gamma}},g_+^{\tilde{\gamma}'}\;:\;\sigma\in\{\pm\},\,p\in\Smax{\neq}{\mathcal{G}},\,\tilde{\gamma}\in\mathcal{M}^=(\mathcal{G}^\mathrm{om}),\,\tilde{\gamma}'\in\mathcal{M}_2^=(\mathcal{G}^\mathrm{om})\setminus\{0\}}.
    \end{align*}
    This decomposition follows immediately from the definition of $\mathcal{G}$ and from Definition~\ref{definition:vector:spaces:A}. Consider now the subspace $\mathfrak{v}^2\oplus\mathfrak{v}^1$. It follows from Proposition~\ref{prop:G:0:G:1G:2:iso:schroedinger} that this space, equipped with the Lie bracket $[\,\cdot\,,\,\cdot
    \,]_\pi$ defined by 
    $$[(x_1,y_1),(x_2,y_2)]_\pi:=([x_1,x_2],[y_1,y_2]+[x_1,y_2]-[x_2,y_1]) \,\text{ for all }\, x_1,x_2\in\mathfrak{v}^2 \,\text{ and }\, y_1,y_2\in \mathfrak{v}^1,$$ forms a Lie algebra that can be identified with the semidirect sum $\mathfrak{v}^2\ltimes\mathfrak{v}^1$. In particular, by virtue of Proposition~\ref{prop:G:0:G:1G:2:iso:schroedinger} this Lie algebra realizes a copy of $\mathfrak{sp}(2m,\R)\ltimes\mathfrak{h}_m$, with $m=|\Smax{\neq}{\mathcal{G}}|$.
    
    Thus, consider now the space $(\mathfrak{v}^2\oplus\mathfrak{v}^1)\oplus\mathfrak{v}^\mathrm{om}$, equipped with Lie bracket $[\,\cdot\,,\,\cdot
    \,]_{\pi'}$ defined by
    $$
        [(x_1,y_1),(x_2,y_2)]_{\pi'}:=([x_1,x_2],[y_1,y_2]+[x_1,y_2]-[x_2,y_1])
    \,\text{ for all }\, x_1,x_2\in\mathfrak{v}^2\oplus\mathfrak{v}^1 \,\text{ and }\, y_1,y_2\in \mathfrak{v}^\mathrm{om}.$$
    We already know that $\mathfrak{v}^2\oplus\mathfrak{v}^1$ forms, under the commutator, the Lie algebra $\mathfrak{v}^2\ltimes\mathfrak{v}^1\cong\mathfrak{sp}(2m,\R)\ltimes\mathfrak{h}_m$. By virtue of Definition~\ref{definition:vector:spaces:A}, one has $\Smax{=}{\mathcal{G}}=\Smax{=}{\mathcal{G}^\mathrm{om}}$ because $\Smax{=}{\hat{A}_n^1\oplus\hat{A}_n^2}=\emptyset$. Thus, the required condition is precisely the assumption $\Smax{\neq}{\mathcal{G}}\cap\Smax{=}{\mathcal{G}}=\emptyset$ from the statement of the proposition.

    If $\mathcal{G}^\mathrm{om}=\emptyset$, then $\mathfrak{v}^\mathrm{om}=\{0\}$ by construction, in agreement with Definition~\ref{def:tn:m:M:reduced}. Otherwise, the diagonal factors commute with the linear generators on every mode in $\Smax{\neq}{\mathcal{G}}$. Hence the calculations in the proofs of Proposition~\ref{prop:G:om:iso:tn:m:M:equal} and Corollary~\ref{cor:G:om:iso:tn:tilde:m:M:equal} apply to this entire set of modes and yield $\mathfrak{v}^\mathrm{om}\cong\ttn_m(\mathcal{M}^=(\mathcal{G}^\mathrm{om}))$. The identities in Equation~\eqref{eqn:linear:optomechanical:brackets} in the proof of Proposition~\ref{prop:G:1:G:om:iso:hm:sd:tnm} likewise hold for all $p,q\in\Smax{\neq}{\mathcal{G}}$, even when $\mathcal{G}^1=\emptyset$. Indeed, each $\tilde{\gamma}\in\mathcal{M}^=(\mathcal{G}^\mathrm{om})$ belongs to $\mathcal{M}_2^=(\mathcal{G}^\mathrm{om})\setminus\{0\}$ by virtue of Definition~\ref{def:M:equal}, taking both indices equal to $\tilde{\gamma}$ and choosing $S$ with $\tau(S)=\tilde{\gamma}$. Thus $[\mathfrak{v}^1,\mathfrak{v}^\mathrm{om}]\subseteq\mathfrak{v}^\mathrm{om}$ in all cases.

    The condition $\Smax{\neq}{\mathcal{G}}\cap \Smax{=}{\mathcal{G}^\mathrm{om}}=\emptyset$ can now be used to verify that for all $\sigma,\sigma'\in\{\pm\}$, all $p,q,r\in \Smax{\neq}{\mathcal{G}}$ and all $\tilde{\gamma}\in\mathcal{M}^=(\mathcal{G}^\mathrm{om})$, one has
    \begin{align*}
        [g_{\sigma}^{(\iota_p+\iota_q,0)},g_{\sigma'}^{(\iota_r,0)}a^{\tilde{\gamma}}]&=\hat{\epsilon}_1\left(\delta_{pr}g_{-\sigma\sigma'}^{(\iota_q,0)}a^{\tilde{\gamma}}+\delta_{qr}g_{-\sigma\sigma'}^{(\iota_p,0)}a^{\tilde{\gamma}}\right),\;&\;[g_{\sigma}^{(2\iota_p,0)},g_{\sigma'}^{(\iota_r,0)}a^{\tilde{\gamma}}]&=2\hat{\epsilon}_2 \delta_{pr}g_{-\sigma\sigma'}^{(\iota_r,0)}a^{\tilde{\gamma}},\\
        [g_{\sigma}^{(\iota_p,\iota_q)},g_{\sigma'}^{(\iota_r,0)}a^{\tilde{\gamma}}]&=\hat{\epsilon}_3\left(\delta_{pr}g_{-\sigma\sigma'}^{(\iota_q,0)}a^{\tilde{\gamma}}+\sigma\delta_{qr}g_{-\sigma\sigma'}^{(\iota_p,0)}a^{\tilde{\gamma}}\right),\;&\;[g_+^{\tau_p}+i,g_{\sigma'}^{(\iota_r,0)}a^{\tilde{\gamma}}]&=2\hat{\epsilon}_4\delta_{pr} g_{-\sigma'}^{(\iota_r,0)}a^{\tilde{\gamma}},
    \end{align*}
    where $\hat{\epsilon}_1,\hat{\epsilon}_2,\hat{\epsilon}_3,\hat{\epsilon}_4$ are sign factors depending on $\sigma$ and $\sigma'$. By virtue of Corollary~\ref{cor:cor:important:theorem:commutators}, together with Definition~\ref{definition:vector:spaces:A} and the condition $\Smax{\neq}{\mathcal{G}}\cap \Smax{=}{\mathcal{G}^\mathrm{om}}=\emptyset$, it also follows that for all $\tilde{\gamma}'\in\mathcal{M}_2^=(\mathcal{G}^\mathrm{om})$, the generators $g_+^{\tilde{\gamma}'}$ commute with every element in $\mathfrak{v}^2$. Hence, $[\mathfrak{v}^2,\mathfrak{v}^\mathrm{om}]\subseteq \mathfrak{v}^\mathrm{om}$, and consequently $[\mathfrak{v}^2\oplus\mathfrak{v}^1,\mathfrak{v}^\mathrm{om}]\subseteq\mathfrak{v}^\mathrm{om}$. We may now recall that, by virtue of Corollary~\ref{cor:G:om:iso:tn:tilde:m:M:equal}, the subspace $\mathfrak{v}^\mathrm{om}$ is isomorphic to the Lie algebra $\ttn_m(\mathcal{M}^=(\mathcal{G}^\mathrm{om}))$. Combining this with the identification $\mathfrak{v}^2\ltimes\mathfrak{v}^1\cong \mathfrak{sp}(2m,\R)\ltimes\mathfrak{h}_m$, we conclude that
    \begin{align*}
        (\mathfrak{v}^2\ltimes \mathfrak{v}^1)\ltimes\mathfrak{v}^\mathrm{om}\cong (\mathfrak{sp}(2m,\R)\ltimes\mathfrak{h}_m)\ltimes\ttn_{m}(\mathcal{M}^=(\mathcal{G}^\mathrm{om})).
    \end{align*}
    Thus, the Lie algebra $\lie{\mathcal{G}}$ is isomorphic to a subalgebra of $(\mathfrak{sp}(2m,\R)\ltimes\mathfrak{h}_m)\ltimes\ttn_{m}(\mathcal{M}^=(\mathcal{G}^\mathrm{om}))$ as claimed.
\end{proof}

\begin{theorem}\label{thm:G:0:G:1:G:2:G:Om:iso:schroedinger:sp:tnm:ds:R}
    Let $\mathcal{G}$ be a non-empty set of generators with $\mathcal{G}=\mathcal{G}^0\cup\mathcal{G}^1\cup\mathcal{G}^2\cup \mathcal{G}^\mathrm{om}\subseteq\hat{A}_n^0\oplus\hat{A}_n^1\oplus\hat{A}_n^2\oplus\hat{A}_n^\mathrm{om}$ that satisfies $\Smax{\neq}{\mathcal{G}}\cap \Smax{=}{\mathcal{G}^\mathrm{om}}=\emptyset$ and $\Smax{\neq}{\mathcal{G}}\neq\emptyset$. Furthermore, let $\mathcal{F}=\{X^{(\ell)}\}_{\ell\in\mathcal{L}}\subseteq\hat{A}_n^0$ be a set of free Hamiltonians, indexed by some set $\mathcal{L}\subseteq\N_{\geq0}$. Then the induced dynamical Lie algebra $\lie{\mathcal{G}\cup\mathcal{F}}$ is isomorphic to a subalgebra of $[(\mathfrak{sp}(2m,\R)\ltimes\mathfrak{h}_{m})\ltimes\ttn_{m}(\mathcal{M}^=(\mathcal{G}^\mathrm{om}))]\oplus\R^{n-m}$, where $m:=|\Smax{\neq}{\mathcal{G}}|$. More precisely, with the notation of Definition~\ref{def:symplectic:modes},
    \begin{align*}
        \lie{\mathcal{G}\cup\mathcal{F}}&\subseteq\biggl[\biggl(\mathfrak{sp}(\Smax{\neq}{\mathcal{G}})
        \ltimes\vspan*{g_\sigma^{(\iota_p,0)},g_+^{0}\;:\;\sigma\in\{\pm\},\,p\in\Smax{\neq}{\mathcal{G}}}\biggr)\\
        &\qquad\qquad\qquad\ltimes\vspan*{g_\sigma^{(\iota_p,0)}a^{\tilde{\gamma}},g_+^{\tilde{\gamma}'}\,:\,\sigma\in\{\pm\},\,p\in \Smax{\neq}{\mathcal{G}},\,\tilde{\gamma}\in\mathcal{M}^=(\mathcal{G}^\mathrm{om}),\,\tilde{\gamma}'\in\mathcal{M}_2^=(\mathcal{G}^\mathrm{om})\setminus\{0\}}\biggr]\\
        &\qquad\qquad\qquad\qquad\oplus\vspan*{g_+^{\tau_p}\,:\;p\in \{1,\ldots,n\}\setminus\Smax{\neq}{\mathcal{G}},\, \tau_p\notin \mathcal{M}_2^=(\mathcal{G}^\mathrm{om})}\\
        &\cong[(\mathfrak{sp}(2m,\R)\ltimes\mathfrak{h}_m)\ltimes\ttn_{m}(\mathcal{M}^=(\mathcal{G}^\mathrm{om}))]\oplus\R^{m'}\\
        &\subseteq[(\mathfrak{sp}(2m,\R)\ltimes\mathfrak{h}_m)\ltimes\ttn_{m}(\mathcal{M}^=(\mathcal{G}^\mathrm{om}))]\oplus\R^{n-m},
    \end{align*}
    where $m'\leq n-m$.
    Note that the condition $\Smax{\neq}{\mathcal{G}}\neq \emptyset$ is not necessary for the bound $m'\leq n-m$ to hold.  Indeed, when $\Smax{\neq}{\mathcal{G}}= \emptyset$, equivalently $m=0$, and $\mathcal{G}^0=\{i,g_+^{\tau_p}\,:\,p\in\{1,\ldots,n\}\}$ it occurs that $\lie{\mathcal{G}^0}=\hat{A}_n^0\cong\mathfrak{h}_0\oplus\R^{n}$. Moreover, note that we adopt the convention $\mathfrak{g}\oplus \R^0\cong\mathfrak{g}$, as common in the literature~\cite{TST:2006}.
\end{theorem}

\begin{proof}
    Let $\mathcal{G}$ be a set of generators as defined above. It is clear that, as a vector space, $\vspan{\mathcal{G}\cup\mathcal{F}}\subseteq\mathfrak{v}^2\oplus\mathfrak{v}^1\oplus\mathfrak{v}^\mathrm{om}\oplus\mathfrak{v}^\mathrm{ai}$ where we have defined
    \begin{align*}
        \mathfrak{v}^2&:=\mathfrak{sp}(\Smax{\neq}{\mathcal{G}}),\\
        \mathfrak{v}^1&:=\vspan*{g_\sigma^{(\iota_p,0)},i\;:\;\sigma\in\{\pm\},\,p\in\Smax{\neq}{\mathcal{G}}},\\
        \mathfrak{v}^\mathrm{om}&:=\vspan*{g_\sigma^{(\iota_p,0)}a^{\tilde{\gamma}},g_+^{\tilde{\gamma}'}\;:\;\sigma\in\{\pm\},\,p\in\Smax{\neq}{\mathcal{G}},\,\tilde{\gamma}\in\mathcal{M}^=(\mathcal{G}^\mathrm{om}),\,\tilde{\gamma}'\in\mathcal{M}_2^=(\mathcal{G}^\mathrm{om})\setminus\{0\}},\\
        \mathfrak{v}^\mathrm{ai}&:=\vspan*{g_+^{\tau_p}\,:\,p\in \{1,\ldots,n\}\setminus\Smax{\neq}{\mathcal{G}},\,\tau_p\notin \mathcal{M}_2^=(\mathcal{G}^\mathrm{om})}.
    \end{align*}
    Indeed, as noted in the proof of Proposition~\ref{prop:G:1:G:2:G:Om:iso:schroedinger:sp:tnm}, the set $\mathcal{G}\setminus\mathcal{G}^0$ spans a subspace of the vector space $\mathfrak{v}^2\oplus\mathfrak{v}^1\oplus\mathfrak{v}^\mathrm{om}$. Furthermore, it is clear that $\vspan{\mathcal{G}^0\cup\mathcal{F}}\subseteq\vspan{i,g_+^{\tau_p}\,:\, p\in\{1,\ldots,n\}}$. Since $\Smax{\neq}{\mathcal{G}}\neq \emptyset$, one has $i\in \mathfrak{v}^1$ and $g_+^{\tau_p}\in \mathfrak{v}^2\oplus \mathfrak{v}^1$ for all $p\in \Smax{\neq}{\mathcal{G}}$, while $\PP{g_+^{\tau_q}}{\mathfrak{v}^2\oplus\mathfrak{v}^1}=0$ for all $q\in \{1,\ldots,n\}\setminus\Smax{\neq}{\mathcal{G}}$. Nevertheless, one has $g_+^{\tau_q}\in \mathfrak{v}^\mathrm{om}\oplus\mathfrak{v}^\mathrm{ai}$ for all $q\in \{1,\ldots,n\}\setminus\Smax{\neq}{\mathcal{G}}$. The vector space $\mathfrak{v}^\mathrm{om}\oplus\mathfrak{v}^\mathrm{ai}$ is indeed a direct vector-space sum, since $\mathfrak{v}^\mathfrak{ai}$ is spanned by all $g_+^{\tau_p}\notin \mathfrak{v}^\mathrm{om}\oplus\mathfrak{v}^1\oplus\mathfrak{v}^2$. This shows that $\vspan{\mathcal{G}\cup\mathcal{F}}\subseteq\mathfrak{v}^2\oplus\mathfrak{v}^1\oplus\mathfrak{v}^\mathrm{om}\oplus\mathfrak{v}^\mathrm{ai}$.

    Now recall that, according to Proposition~\ref{prop:G:1:G:2:G:Om:iso:schroedinger:sp:tnm}, the subspace $\mathfrak{v}^2\oplus\mathfrak{v}^1\oplus\mathfrak{v}^\mathrm{om}$, equipped with the commutator bracket, realizes a copy of the Lie algebra $(\mathfrak{sp}(2m,\R)\ltimes\mathfrak{h}_m)\ltimes\ttn_{m}(\mathcal{M}^=(\mathcal{G}^\mathrm{om}))$, with $m=|\Smax{\neq}{\mathcal{G}}|$. Next, we recall that $g_+^{\tau_q}=2ia_q^\dag a_q$ and that $\x{\iota_q}{(\alpha_p\iota_p,\beta_p\iota_p)}=\delta_{pq}(\alpha_p-\beta_q)$. Therefore, by virtue of Lemma~\ref{obvious:lemma:first}, Proposition~\ref{important:chi:map:proposition}, and the bilinearity of the commutator, one has $[\mathfrak{v}^2\oplus\mathfrak{v}^1\oplus\mathfrak{v}^\mathrm{om},\mathfrak{v}^\mathrm{ai}]\subseteq \{0\}$, as well as $[\mathfrak{v}^\mathrm{ai},\mathfrak{v}^\mathrm{ai}]\subseteq\{0\}$. This shows that $\mathfrak{v}^\mathrm{ai}$ is an abelian ideal, and is therefore isomorphic to $\R^{m'}$, where $m'\leq m'':=|\{1,\ldots,n\}\setminus \Smax{\neq}{\mathcal{G}}|=n-m$. Combining everything, we obtain
    \begin{align*}
        \vspan*{\mathcal{G}\cup\mathcal{F}}\subseteq [(\mathfrak{v}^2\ltimes\mathfrak{v}^1)\ltimes\mathfrak{v}^\mathrm{om}]\oplus \mathfrak{v}^\mathrm{ai}\cong [(\mathfrak{sp}(2m,\R)\ltimes\mathfrak{h}_m)\ltimes\ttn_{m}(\mathcal{M}^=(\mathcal{G}^\mathrm{om}))]\oplus\R^{m'},
    \end{align*}
    as claimed.
\end{proof}

\begin{corollary}\label{cor:thm:G:0:G:1:G:2:G:Om:iso:schroedinger:sp:tnm:ds:R:finite:dimensional}
    Let $\mathcal{G}$ be a finite non-empty set of generators with $\mathcal{G}=\mathcal{G}^0\cup\mathcal{G}^1\cup\mathcal{G}^2\cup \mathcal{G}^\mathrm{om}\subseteq\hat{A}_n^0\oplus\hat{A}_n^1\oplus\hat{A}_n^2\oplus\hat{A}_n^\mathrm{om}$ that satisfies $\Smax{\neq}{\mathcal{G}}\cap \Smax{=}{\mathcal{G}^\mathrm{om}}=\emptyset$ and $\Smax{\neq}{\mathcal{G}}\neq\emptyset$. Furthermore, let $\mathcal{F}=\{X^{(\ell)}\}_{\ell\in\mathcal{L}}\subseteq\hat{A}_n^0$ be a set of free Hamiltonians, indexed by some set $\mathcal{L}\subseteq\N_{\geq0}$. Then the induced dynamical Lie algebra $\g:=\lie{\mathcal{G}\cup\mathcal{F}}$ is finite dimensional, and $\dim(\g)\leq n+2m_1^2+(2m_1+1)(m_2+1)$, where $m_1:=|\Smax{\neq}{\mathcal{G}}|$ and $m_2:=|\mathcal{M}^=_2(\mathcal{G}^\mathrm{om})|$
\end{corollary}

\begin{proof}
    Let $\mathcal{G}$ and $\mathcal{F}$ be as in the statement of the corollary above. Then, by virtue of Theorem~\ref{thm:G:0:G:1:G:2:G:Om:iso:schroedinger:sp:tnm:ds:R}, the Lie algebra $\g:=\lie{\mathcal{G}\cup\mathcal{F}}$ is isomorphic to a subalgebra of the Lie algebra $[(\mathfrak{sp}(2m,\R)\ltimes\mathfrak{h}_{m})\ltimes\ttn_{m}(\mathcal{M}^=(\mathcal{G}^\mathrm{om}))]\oplus\R^{n-m}$, where $m:=|\Smax{\neq}{\mathcal{G}}|$. Hence, $\dim(\g)\leq \dim([(\mathfrak{sp}(2m,\R)\ltimes\mathfrak{h}_{m})\ltimes\ttn_{m}(\mathcal{M}^=(\mathcal{G}^\mathrm{om}))]\oplus\R^{n-m})$. By the definitions of the semidirect sum and the direct sum of Lie algebras, respectively, it follows that
    \begin{align*}
        \dim(\g)\leq\dim(\mathfrak{sp}(2m,\R))+\dim(\mathfrak{h}_m)+\dim(\ttn_{m}(\mathcal{M}^=(\mathcal{G}^\mathrm{om})))+\dim(\R^{n-m}).
    \end{align*}
    Then we have: (i) $\dim(\mathfrak{sp}(2m,\R))=2m^2+m$ by virtue of~\cite{Govindan:1992}; (ii) $\dim(\mathfrak{h}_m)=2m+1$ by virtue of Definition~\ref{def:heisenberg:algebra}; and (iii) $\dim(\R^{n-m})=n-m$ by virtue of definition. It therefore remains to determine the dimension of $\ttn_{m}(\mathcal{M}^=(\mathcal{G}^\mathrm{om}))$. Because this is a subalgebra of the larger Lie algebra ${\tn}_{m}(\mathcal{M}^=(\mathcal{G}^\mathrm{om}))$, and since our goal is only to bound the dimension of the Lie algebra $\g$ from above, it suffices to bound the dimension of ${\tn}_{m}(\mathcal{M}^=(\mathcal{G}^\mathrm{om}))$. According to Definition~\ref{def:tn:m:M}, a basis of this Lie algebra contains $2m|\mathcal{M}^=(\mathcal{G}^\mathrm{om})|+|\mathcal{M}^=_2(\mathcal{G}^\mathrm{om})|$ linearly independent elements. Since, by virtue of Definition~\ref{def:M:equal}, $\mathcal{M}^=(\mathcal{G}^\mathrm{om})\subseteq \mathcal{M}^=_2(\mathcal{G}^\mathrm{om})$, it follows that $\dim(\ttn_{m}(\mathcal{M}^=(\mathcal{G}^\mathrm{om})))\leq (2m+1)|\mathcal{M}^=_2(\mathcal{G}^\mathrm{om})|$, where $|\mathcal{M}^=_2(\mathcal{G}^\mathrm{om})|$ is finite by construction. Hence, $\g$ is finite dimensional, and $\dim(\g)\leq n+2m^2+(2m+1)(1+|\mathcal{M}^=_2(\mathcal{G}^\mathrm{om})|)$. This proves the claim.
\end{proof}

\section{Structural decomposition and main finiteness theorem}\label{app:main:finiteness:theorem}

In this section we combine all preceding results to rigorously establish the main results of this work, namely Theorem~\ref{theorem:main:result:final}, together with  Theorem~\ref{thm:mt:structural:encompassing:algebra}. Our goal for this section is to provide a complete and conceptually transparent proof of the necessary-and-sufficient conditions under which a dynamical Lie algebra induced by a given set of generators and free Hamiltonians is finite dimensional. Beyond proving the main theorem, this section also clarifies the interplay between meaningful subspaces of a finite-dimensional dynamical Lie algebra. In particular, we highlight how these subspaces correspond to well-known Lie-algebraic structures with clear physical significance.

\subsection{Preliminaries}
Before proceeding to state and prove the main result of this work, we need to introduce several auxiliary objects that allow us to formulate the necessary-and-sufficient conditions in a precise way.

\begin{definition}[Generator center]
    Let $\mathcal{G}\subseteq\hat{A}_n$ be a collection of generators in $\hat{A}_n$. We define the \emph{generators center} of $\mathcal{G}$ (see~\cite{Bruschi:Xuereb:2024}) as $$\gc_\mathcal{G}:=\left\{g_\sigma^\gamma\in\mathcal{G}:[g_\sigma^\gamma,g_{\sigma'}^{\gamma'}]=0\text{ for all }g_{\sigma'}^{\gamma'}\in\mathcal{G}\right\}.$$
\end{definition}

Following Lemma~\ref{lem:two:commuting:subsets:ideals:after:lieification}, it is clear that any set of generators $\mathcal{G}=\{g_{\sigma_p}^{\gamma_p}\,:\,p\in \mathcal{P}\}$ generates a Lie algebra isomorphic to $\lie{\mathcal{G}}=\lie{\mathcal{G}\setminus\mathfrak{c}_\mathcal{G}}+\lie{\mathfrak{c}_\mathcal{G}}$, seen as the sum of two vector spaces where $\lie{\mathfrak{c}_\mathcal{G}}$ is an abelian ideal of $\lie{\mathcal{G}}$.

\begin{definition}\label{definition:perhaps:useful}
    Let $\mathcal{G}\subseteq\hat{A}_n$ be a collection of generators in $\hat{A}_n$. We say that a subset $S\subseteq \mathcal{G}$ is \emph{self-centralizing under}  a subset $T\subseteq\mathcal{G}$ if and only if every element of $S$ commutes with every element of $T$. Equivalently, $C_S(T)=S$. In other words, $S$ coincides with the centralizer of $T$ inside $S$.
\end{definition}

It is interesting to note that for a subset $A\subseteq M$ of any magma $M$ (an algebraic structure with a single binary operation and no further axioms~\cite{Serre:1992}), one has $C_A(A^\mathrm{co})=A$  if and only if $C_{A^\mathrm{co}}(A)=A^\mathrm{co}$, where $A^\mathrm{co}\subseteq M$ denotes the complement of $A$ in $M$.

For the following discussion, it is important to recall that the sets $\mathcal{G}_\mathcal{F}^K$ and $\mathcal{G}_\mathrm{co}^K$, for $K\in\{0,1,2,\mathrm{om},=,\perp\}$, are defined with respect to the fixed supplied non-empty set of free Hamiltonians $\mathcal{F}$ and finite set of generators $\mathcal{G}$ via (cf. Definition~\ref{def:centralizing:and:co:centralizing:families}):
\begin{align*}
    \mathcal{G}_\mathcal{F}^K:=(\mathcal{G}\cap \hat{A}_n^K)\cap C_{\hat{A}_n}(\mathcal{F}),\qquad \mathcal{G}_\mathrm{co}^K:=(\mathcal{G}\cap\hat{A}_n^K)\setminus\mathcal{G}_\mathcal{F}.
\end{align*}

\begin{figure}[htpb]
    \centering
    \includegraphics[width=0.95\linewidth]{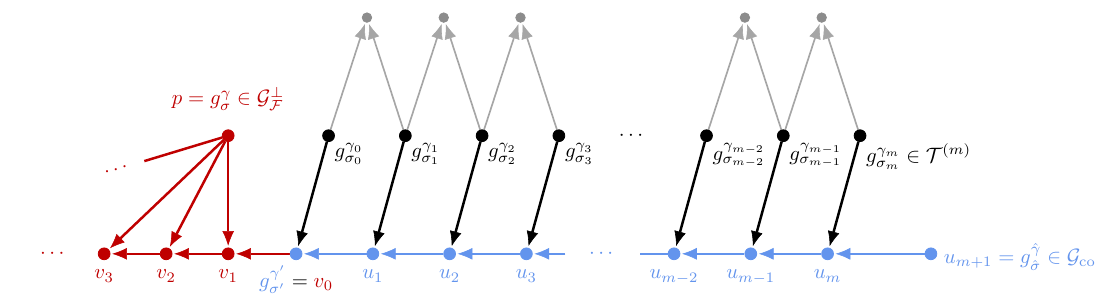}%
    \caption{%
    Illustration of the transport set for a representative example, using the associated-graph formalism developed in~\cite{Heib:Graphs:2026} and revisited in Definition~\ref{def:assocaited:graph}. This example highlights the relevance of the transport construction for the finiteness criteria of the main theorem of this work. The indicated elements $g_{\sigma_k}^{\gamma_k}$ of the layers $\mathcal{T}^{(k)}\subseteq\mathcal{T}(\mathcal{G}_\mathcal{F}^2)$ are drawn as black vertices. Their property that $[g_{\sigma_k}^{\gamma_k},g_{\sigma_\ell}^{\gamma_\ell}]\neq 0$ only if $|\ell-k|=1$ is represented by the gray edges and vertices. An initial element from the set $\mathcal{G}_\mathrm{co}$ is shown as a blue vertex on the far right. This element is assumed not to commute with $g_{\sigma_m}^{\gamma_m}$, so that $g_{\sigma_m}^{\gamma_m}$ also belongs to the base layer $\mathcal{T}_\mathrm{co}^{(0)}\subseteq \mathcal{T}_\mathrm{co}(\mathcal{G}_\mathcal{F}^2)$. Taking the commutator of these two elements yields an element that does not commute with $g_{\sigma_{m-1}}^{\gamma_{m-1}}$. Repeating this procedure along the indicated transport chain eventually produces an element that does not commute with some $g_\sigma^\gamma\in\mathcal{G}_\mathcal{F}^\perp$, which, by virtue of definition, does not commute with $g_{\sigma_0}^{\gamma_0}$. The resulting element and the generator $g_\sigma^\gamma\in\mathcal{G}_\mathcal{F}^\perp$ then allow for the construction of a generic Commutator Chain whose elements have strictly increasing degree, implying that the induced dynamical Lie algebra is infinite-dimensional.}
    \label{fig:transport:set}
\end{figure}

The following constructions identify non-diagonal quadratic generators in $\mathcal{G}_{\mathcal{F}}^2$ that are connected by a sequence of non-commuting pairs to a generator in $\mathcal{G}_{\mathcal{F}}^\perp$ or $\mathcal{G}_\mathrm{co}$. These two possibilities give rise to the transport and co-transport sets, respectively (see Figure~\ref{fig:transport:set}).
\begin{definition}[Transport sets]\label{def:transport:set}
    Let $\mathcal{G}$ be a fixed possibly empty set of generators from $\hat{A}_n$ and let $\mathcal{F}$ be a fixed non-empty set of free Hamiltonians. We define the \emph{transport set} $\mathcal{T}(\mathcal{G}_\mathcal{F}^2):=\bigcup_{k=0}^\infty\mathcal{T}^{(k)}$, where the individual sets $\mathcal{T}^{(k)}$ are defined by the following recursive formation rule:
    \begin{align}
        \mathcal{T}^{(k+1)}:=\left\{g_\sigma^\gamma\in\mathcal{G}_\mathcal{F}^2\setminus\bigcup_{\ell=0}^k\mathcal{T}^{(\ell)}\;:\;g_\sigma^\gamma\notin C_{\mathcal{G}^2_\mathcal{F}}(\mathcal{T}^{(k)})\right\},\quad\text{for all }k\in\N_{\geq0},
    \end{align}
    where the base set is given by:
    \begin{align}
        \mathcal{T}^{(0)}:=\left\{g_\sigma^\gamma\in\mathcal{G}_\mathcal{F}^2\;:\;g_\sigma^\gamma\notin C_{\mathcal{G}_\mathcal{F}^2}(\mathcal{G}_\mathcal{F}^\perp)\right\}.
    \end{align}
    Moreover, we define the \emph{co-transport set} $\mathcal{T}_\mathrm{co}(\mathcal{G}_\mathcal{F}^2):=\bigcup_{k=0}^\infty \mathcal{T}_\mathrm{co}^{(k)}$, where the individual sets $\mathcal{T}^{(k)}_\mathrm{co}$ are defined by the following recursive formation rule:
    \begin{align}
        \mathcal{T}_\mathrm{co}^{(k+1)}:=\left\{g_\sigma^\gamma\in\mathcal{G}_\mathcal{F}^2\setminus\bigcup_{\ell=0}^k\mathcal{T}_\mathrm{co}^{(\ell)}\;:\;g_\sigma^\gamma\notin C_{\mathcal{G}_\mathcal{F}^2}(\mathcal{T}_\mathrm{co}^{(k)})\right\},\quad\text{for all }k\in\N_{\geq0},
    \end{align}
    where the base set is given by:
    \begin{align}
        \mathcal{T}_\mathrm{co}^{(0)}:=\left\{g_\sigma^\gamma\in\mathcal{G}_\mathcal{F}^2\;:\; g_\sigma^\gamma\notin C_{\mathcal{G}_\mathcal{F}^2}(\mathcal{G}_\mathrm{co})\right\}.
    \end{align}
    Furthermore, we define the set
    \begin{align}
        \mathcal{R}(\mathcal{G}_\mathcal{F}^2):=\mathcal{G}_\mathcal{F}^2\setminus(\mathcal{T}(\mathcal{G}_\mathcal{F}^2)\cup \mathcal{T}_\mathrm{co}(\mathcal{G}_\mathcal{F}^2)),
    \end{align}
    containing all elements from $\mathcal{G}_\mathcal{F}^2$ that neither belong to the transport set $\mathcal{T}(\mathcal{G}_\mathcal{F}^2)$ nor to the co-transport set $\mathcal{T}_\mathrm{co}(\mathcal{G}_\mathcal{F}^2)$.
    For $\mathcal{G}=\emptyset$, these recursions yield $\mathcal{T}^{(k)}=\mathcal{T}_\mathrm{co}^{(k)}=\emptyset$ for every $k\geq0$, and hence $\mathcal{T}(\mathcal{G}_\mathcal{F}^2)=\mathcal{T}_\mathrm{co}(\mathcal{G}_\mathcal{F}^2)=\mathcal{R}(\mathcal{G}_\mathcal{F}^2)=\emptyset$.
\end{definition}

\begin{remark}
    {Thus, for a fixed pair of a possibly empty set of generators $\mathcal{G}\subseteq\hat{A}_n$ and a non-empty set of free Hamiltonians $\mathcal{F}$, the transport set $\mathcal{T}(\mathcal{G}_\mathcal{F}^2)$ consists only of non-diagonal quadratic generators that all commute with each free Hamiltonian in $\mathcal{F}$ and is recursively defined as follows. First identify all generators $g_\sigma^\gamma\in \mathcal{G}_\mathcal{F}^2$ that do not commute with at least one generator $g_{\hat{\sigma}}^{\hat{\gamma}}\in \mathcal{G}_\mathcal{F}^\perp$. These generators comprise the initial set $\mathcal{T}^{(0)}$. In the next step, one collects every generator from $\mathcal{G}_\mathcal{F}^2$ not already included in $\mathcal{T}^{(0)}$ that does not commute with at least one generator from $\mathcal{T}^{(0)}$ in the set $\mathcal{T}^{(1)}$. This procedure is now repeated for all $k\in \Np{}$, i.e., to compute the set $\mathcal{T}^{(k+1)}$, one checks whether a generator $g_\sigma^\gamma\in \mathcal{G}_\mathcal{F}^2$ that is not already included in any of the sets $\mathcal{T}^{(\ell)}$ with $\ell \in\{0,1,\ldots,k\}$ fails to commute with at least one generator from the previous set $\mathcal{T}^{(k)}$. If so, it is collected into the set $\mathcal{T}^{(k+1)}$. The transport set $\mathcal{T}(\mathcal{G}_\mathcal{F}^2)$ is defined as the union of all sets $\mathcal{T}^{(k)}$ with $k\in\Np{}$.

    The co-transport set $\mathcal{T}_\mathrm{co}(\mathcal{G}_\mathcal{F}^2)$ is defined by an analogous construction with the difference that the initial set $\mathcal{T}_\mathrm{co}^{(0)}$ consists of all generators $g_\sigma^\gamma\in \mathcal{G}_\mathcal{F}^2$ that do not commute with at least one generator $g_{\hat{\sigma}}^{\hat{\gamma}}$ from $\mathcal{G}_\mathrm{co}$ instead of a generator from $\mathcal{G}_\mathcal{F}^\perp$. The generators from $\mathcal{G}_\mathcal{F}^2$ that neither belong to the transport set $\mathcal{T}(\mathcal{G}_\mathcal{F}^2)$ nor to the co-transport set $\mathcal{T}_\mathrm{co}(\mathcal{G}_\mathcal{F}^2)$ are collected in the set $\mathcal{R}(\mathcal{G}_\mathcal{F}^2)$ of remaining elements.}
\end{remark}

Figure~\ref{fig:transport:set} illustrates the transport-set construction
(see Definition~\ref{def:transport:set})
and its role in the finiteness criteria of Theorem~\ref{main:theorem}.

Note that there exists some integer $k_*\in\N_{\geq0}$ such that $\mathcal{T}^{(k)}=\emptyset$ for all $k\geq k_*$. To see this, we start by noting that the space $\hat{A}_n^2$ contains only a finite number of linearly independent generators, and hence $\mathcal{G}_\mathcal{F}^2$ is also finite. Therefore, the recursive construction of the sets $\mathcal{T}^{(k)}$ must terminate after finitely many steps. That is, there exists at least one $k_*\in\N_{\geq0}$ with $\mathcal{T}^{(k_*)}=\emptyset$, and necessarily $\mathcal{T}^{(\ell)}=\emptyset$ for all $\ell\geq k_*$.

\begin{lemma}\label{lem:transport:set:inclusions:under:appending}
    Let $\mathcal{G}$ be a fixed possibly empty set of generators from $\hat{A}_n$ and let $\mathcal{F}$ be a fixed non-empty set of free Hamiltonians. Let $g_{\hat{\sigma}}^{\hat{\gamma}}\in\hat{A}_n$ be an arbitrary non-zero generator, and define $\hat{\mathcal{G}}:=\mathcal{G}\cup\{g_{\hat{\sigma}}^{\hat{\gamma}}\}$. Denote by $\mathcal{T}^{(k)}$ and $\mathcal{T}_\mathrm{co}^{(k)}$, and by $\hat{\mathcal{T}}^{(k)}$ and $\hat{\mathcal{T}}_\mathrm{co}^{(k)}$, the layers of the transport and co-transport sets $\mathcal{T}(\mathcal{G}_\mathcal{F}^2)$ and $\mathcal{T}_\mathrm{co}(\mathcal{G}_\mathcal{F}^2)$, and $\mathcal{T}(\hat{\mathcal{G}}_\mathcal{F}^2)$ and $\mathcal{T}_\mathrm{co}(\hat{\mathcal{G}}_\mathcal{F}^2)$, defined in Definition~\ref{def:transport:set} for the pairs $(\mathcal{G},\mathcal{F})$ and $(\hat{\mathcal{G}},\mathcal{F})$, respectively. Then, for every $k\in\Np{}$, one has
    \begin{align*}
        \mathcal{T}^{(k)}&\subseteq\bigcup_{\ell=0}^k\hat{\mathcal{T}}^{(\ell)},&
        \mathcal{T}_\mathrm{co}^{(k)}&\subseteq\bigcup_{\ell=0}^k\hat{\mathcal{T}}_\mathrm{co}^{(\ell)}.
    \end{align*}
\end{lemma}

Here, the set $\hat{\mathcal{G}}_\mathrm{co}:=\hat{\mathcal{G}}\setminus\hat{\mathcal{G}}_\mathcal{F}$ is defined analogously to the usual definition of $\mathcal{G}_\mathrm{co}:=\mathcal{G}\setminus\mathcal{G}_\mathcal{F}$, in accordance with Definition~\ref{def:centralizing:and:co:centralizing:families}.

\begin{proof}
    Since the pairs $(\mathcal{F},\mathcal{G})$ and $(\mathcal{F},\hat{\mathcal{G}})$ are fixed, and we defined $\hat{\mathcal{G}}:=\mathcal{G}\cup\{g_{\hat{\sigma}}^{\hat{\gamma}}\}$, one has $\mathcal{G}_\mathcal{F}^2\subseteq\hat{\mathcal{G}}_\mathcal{F}^2$, $\mathcal{G}_\mathcal{F}^\perp\subseteq\hat{\mathcal{G}}_\mathcal{F}^\perp$, and $\mathcal{G}_\mathrm{co}\subseteq\hat{\mathcal{G}}_\mathrm{co}$.

    We will now show the inclusion $\mathcal{T}^{(k)}_\mathrm{co}\subseteq\bigcup_{\ell=0}^k\hat{\mathcal{T}}_\mathrm{co}^{(\ell)}$ by induction on $k$. Let us begin with the base case $k=0$ and suppose $g_\sigma^\gamma\in\mathcal{T}_{\mathrm{co}}^{(0)}$. This implies that $g_\sigma^\gamma\in\mathcal{G}_\mathcal{F}^2$ and that there exists some $g_{\sigma'}^{\gamma'}\in\mathcal{G}_\mathrm{co}$ such that $[g_\sigma^\gamma,g_{\sigma'}^{\gamma'}]\neq0$. However, since $\mathcal{G}_\mathcal{F}^2\subseteq\hat{\mathcal{G}}_\mathcal{F}^2$ and $\mathcal{G}_\mathrm{co}\subseteq\hat{\mathcal{G}}_\mathrm{co}$, it holds that $g_\sigma^\gamma\in\hat{\mathcal{G}}_\mathcal{F}^2$ and $g_{\sigma'}^{\gamma'}\in\hat{\mathcal{G}}_\mathrm{co}$. Hence, one has $g_\sigma^\gamma\in\hat{\mathcal{T}}_\mathrm{co}^{(0)}$, and since $g_\sigma^\gamma$ was arbitrary, $\mathcal{T}_{\mathrm{co}}^{(0)}\subseteq\hat{\mathcal{T}}_\mathrm{co}^{(0)}=\bigcup_{\ell=0}^0\hat{\mathcal{T}}_\mathrm{co}^{(\ell)}$.
    This completes the base case, and we can proceed with the induction step. Thus, suppose the induction hypothesis holds for some $k\in\Np{}$ and consider the set $\mathcal{T}_{\mathrm{co}}^{(k+1)}$. Let $g_\sigma^\gamma\in\mathcal{T}_\mathrm{co}^{(k+1)}$. By construction, it holds that $g_\sigma^\gamma\in\mathcal{G}_\mathcal{F}^2\setminus\bigcup_{\ell=0}^k\mathcal{T}_\mathrm{co}^{(\ell)}$ and that there exists some $g_{\sigma'}^{\gamma'}\in\mathcal{T}_\mathrm{co}^{(k)}$ such that $[g_\sigma^\gamma,g_{\sigma'}^{\gamma'}]\neq0$. By the induction hypothesis, it holds that $g_{\sigma'}^{\gamma'}\in\bigcup_{\ell=0}^{k}\hat{\mathcal{T}}_\mathrm{co}^{(\ell)}$. Since, by construction, the sets $\hat{\mathcal{T}}_\mathrm{co}^{(\ell)}$ are pairwise disjoint, there exists exactly one index $\ell_*\in\{0,1,\ldots,k\}$ such that $g_{\sigma'}^{\gamma'}\in\hat{\mathcal{T}}_\mathrm{co}^{(\ell_*)}$. Moreover, by construction, a generator from $\hat{\mathcal{G}}_\mathcal{F}^2$ may fail to commute with a generator from $\hat{\mathcal{T}}_\mathrm{co}^{(\ell_*)}$ only if it belongs to $\hat{\mathcal{T}}_\mathrm{co}^{(\ell_*-1)}$ (if $\ell_*-1\geq0$), $\hat{\mathcal{T}}_\mathrm{co}^{(\ell_*)}$, or $\hat{\mathcal{T}}_\mathrm{co}^{(\ell_*+1)}$. Every generator from $\hat{\mathcal{G}}_\mathcal{F}^2$ outside these layers commutes with every generator in $\hat{\mathcal{T}}_\mathrm{co}^{(\ell_*)}$. This shows that $g_\sigma^\gamma$ belongs to some $\hat{\mathcal{T}}_\mathrm{co}^{(\ell')}$ with $\ell'\in\Np{}$ and $\ell'\leq\ell_*+1\leq k+1$. Consequently, it holds that $g_\sigma^\gamma\in\bigcup_{\ell=0}^{k+1}\hat{\mathcal{T}}_\mathrm{co}^{(\ell)}$. Since $g_\sigma^\gamma$ was arbitrary, it holds consequently that $\mathcal{T}_{\mathrm{co}}^{(k+1)}\subseteq\bigcup_{\ell=0}^{k+1}\hat{\mathcal{T}}_\mathrm{co}^{(\ell)}$, which completes this proof by induction.

    The inclusion $\mathcal{T}^{(k)}\subseteq\bigcup_{\ell=0}^k\hat{\mathcal{T}}^{(\ell)}$ can be shown analogously and is left to the interested reader. Note that in the base case, one must use $\mathcal{G}_\mathcal{F}^\perp\subseteq\hat{\mathcal{G}}_\mathcal{F}^\perp$ in place of $\mathcal{G}_\mathrm{co}\subseteq\hat{\mathcal{G}}_\mathrm{co}$.
\end{proof}

We now wish to provide some intuitive understanding of why elements in $\hat{A}_n^2$ exhibit a somewhat peculiar behaviour in the context of our finiteness conditions. To this end, we discuss a concrete example that illustrates the role of degree-two generators within the centralizer of free Hamiltonians.

\begin{tcolorbox}[breakable, colback=orange!3!white,colframe=ForestGreen!85!black,title=Example: Role of the elements in $\hat{A}_n^2$ within the centralizer of elements of $\hat{A}_n^0$]
\label{example:one}
    \looseness=-1 By virtue of Lemma~\ref{lem:non:com:A:equal:and:1:2:om}, finite-dimensionality of $\lie{\mathcal{G}'}$, where $\mathcal{G}'=\mathcal{F}\cup\mathcal{G}$, requires every generator in $\mathcal{G}^=$ to commute with every generator in $\mathcal{G}$, i.e., $\mathcal{G}^=\subseteq\mathfrak{c}_{\mathcal{G}}$. This recovers condition~(ii) of the finiteness criterion in~\cite[Theorem~54]{Bruschi:Xuereb:2024}. Moreover, Lemma~\ref{obvious:lemma:first}, Proposition~\ref{important:chi:map:proposition}, and Lemma~\ref{important:combination:diagonal:elements:implies:other:two:mode} together guarantee that the centralizer $C_{\hat{A}_n}(\{i a^\dag_k a_k\,:\;k\in\{1,\ldots,n\}\})$ can contain only elements of $\hat{A}_n^0\oplus\hat{A}_n^=$. It is therefore tempting to conjecture that, when we extend the setting from the set $\{i a^\dag_k a_k\,:\;k\in\{1,\ldots,n\}\}$ to a family $\mathcal{F}=\{X^{(\ell)}\,:\,\ell\in\mathcal{L}\}$ of linearly independent free Hamiltonians $X^{(\ell)}\in\hat{A}_n^0$ with $\abs{\mathcal{L}}<n$, one should replace the condition $\mathcal{G}^=\subseteq\mathfrak{c}_{\mathcal{G}}$ by the requirement $\mathcal{G}_\mathcal{F}\subseteq\mathfrak{c}_{\mathcal{G}}$, where $\mathcal{G}_{\mathcal{F}}$ denotes the subset of generators in $\mathcal{G}$ that commute with all $X^{(\ell)}$. However, this intuition is \textit{not} correct, as the following example shows.
    
\begin{example}
    Consider the skew-hermitian Weyl algebra $\hat{A}_3$ and the free Hamiltonian $X:=i a^\dag a+ i b^\dag b+ i c^\dag c\in\mathcal{F}$. It is straightforward to verify that the element $g_1=i(ab^\dag+a^\dag b)$ commutes with $X$, whereas the element $g_2=i(a b+ a^\dag b^\dag)$ does not. In addition, one has $[g_1,g_2]\neq0$.
    Therefore, if we define $\mathcal{F}=\{X\}$, $\mathcal{G}=\{g_1,g_2\}$ and $\mathcal{G}'=\mathcal{F}\cup\mathcal{G}$, then the algebra $\g:=\langle{\mathcal{G}'}\rangle_{\mathrm{Lie}}$ is finite dimensional (it is isomorphic to a subalgebra of $\mathfrak{sp}(6,\mathbb{R})\oplus\R$, cf. Proposition~\ref{prop:G:2:iso:sp} applied to $\Pi(\mathcal{G}')$), but the set $\mathcal{G}_{\mathcal{F}}=\{g_1\}$ of elements in $\mathcal{G}$ that commute with $X$ is \emph{not} a subset of $\mathfrak{c}_{\mathcal{G}}$ (since $[g_1,g_2]\neq0$).
\end{example}

We conclude that the naive intuition discussed above fails at least for elements of $\hat{A}_n^2$, which is why we treat generators from this space, especially the mode-mixing operators $g_\sigma^\gamma\in \mathcal{G}_\mathcal{F}^2$, explicitly in the Definition~\ref{def:transport:set} introduced above.
\end{tcolorbox}

\subsection{Core finiteness theorem}
In this subsection, we formulate and prove a key result of this work. Starting from a given set of free Hamiltonians and a finite family of additional generators, we provide necessary-and-sufficient conditions under which the associated dynamical Lie algebra is finite dimensional. These conditions are expressed entirely in terms of the centralizer structure, the decomposition of the skew-hermitian Weyl algebra $\hat{A}_n$, as given by virtue of Definition~\ref{definition:vector:spaces:A}, and the transport sets introduced in the previous subsection.

For the core theorem~\ref{core:result:initial:version} and its index-set corollary~\ref{cor:core:result}, when referring to $\mathcal{G}$, we consider the following set of generators:
\begin{align*}
    \mathcal{G}:=\left\{g_{\sigma_p}^{\gamma_p} \text{ for } p \in \mathcal{P} \text{ with } \abs{\mathcal{P}} < \infty,\;g_{\sigma_p}^{\gamma_p}\notin\hat{A}_n^0\oplus\hat{A}_n^1, \text{ and } \gamma_p=(\alpha^{(p)},\beta^{(p)})\in\Np{2n}\right\}.
\end{align*}
The symbol $\mathcal{G}$ is generally a container of generators; the restrictions on its constituent members are supplied anew in each statement and may differ between theorems. In particular, the main theorem~\ref{main:theorem} extends the set $\mathcal{G}$ to arbitrary finite sets of generators without excluding generators from specific sectors like $\hat{A}_n^0$ or $\hat{A}_n^1$.
\begin{samepage}
We can now state the core finiteness criterion of this work:
\begin{theorem}[Core Result]\label{core:result:initial:version}
    Let $\mathcal{F}:=\{X^{(\ell)}:=\sum_{k=1}^n x^{(\ell)}_k(i a^\dag_k a_k)\}_{\ell\in\mathcal{L}}\subseteq\hat{A}_n^0$ be a finite non-empty set of free Hamiltonians for some index set $\mathcal{L}\subseteq\Np{}$. Let $\mathcal{G}$ be a finite set of generators $g_\sigma^\gamma\notin\hat A_n^0\oplus\hat A_n^1$. Set $\mathcal{G}':=\mathcal{F}\cup\mathcal{G}$, $\mathfrak{g}:=\langle\mathcal{G}'\rangle_{\mathrm{Lie}}$ and $\mathfrak{g}_{\mathcal{G}_{\mathcal{F}}}:=\langle\mathcal{G}_{\mathcal{F}}\rangle_{\mathrm{Lie}}$.
    Then $\mathfrak{g}$ is finite-dimensional if and only if all six of the following conditions hold.
    \begin{argconditions}[start=0]
        \item\label{cond:core:centralizer-finite} $\mathfrak{g}_{\mathcal{G}_{\mathcal{F}}}$ is finite-dimensional.
        \item\label{cond:core:no-perpendicular} $\mathcal{G}_{\mathrm{co}}^\perp=\emptyset$.
        \item\label{cond:core:nonlinear-centralizing} $\mathcal{G}_{\mathcal{F}}^{d>2}$ is self-centralizing under $\mathcal{G}_\mathrm{co}$, i.e., $[\mathcal{G}_{\mathcal{F}}^{d>2},\mathcal{G}_{\mathrm{co}}]\subseteq\{0\}$.
        \item\label{cond:core:transport-centralizing} $\mathcal{T}(\mathcal{G}_\mathcal{F}^2)$ is self-centralizing under $\mathcal{G}_\mathrm{co}\cup \mathcal{T}_\mathrm{co}(\mathcal{G}_\mathcal{F}^2)$, i.e., $[\mathcal{T}(\mathcal{G}_{\mathcal{F}}^2),\mathcal{G}_{\mathrm{co}}\cup\mathcal{T}_{\mathrm{co}}(\mathcal{G}_{\mathcal{F}}^2)]\subseteq\{0\}$.
        \item\label{cond:core:quadratic-optomechanical} $[\mathcal{G}^2,\mathcal{G}^{\mathrm{om}}]\subseteq\hat{A}_n^{\mathrm{om}}$.
        \item\label{cond:core:optomechanical-bracket} $\PP{[\mathcal{G}^{\mathrm{om}},\mathcal{G}^{\mathrm{om}}]}{\hat{A}_{n}^\perp}\subseteq\{0\}$.
    \end{argconditions}
\end{theorem}\end{samepage}

Condition~\conditionref{cond:core:optomechanical-bracket} of Theorem~\ref{core:result:initial:version} can equivalently be expressed as $\PP{[\mathcal{G}^{\mathrm{om}},\mathcal{G}^{\mathrm{om}}]}{\hat{A}_{n,\mathrm{co}}^\perp}\subseteq\{0\}$. This follows from Lemma~\ref{lemma:om:projection} if $\mathcal{G}^{\mathrm{om}}\neq\emptyset$, and is trivial otherwise.

\begin{remark}
    In the proof below, we show the necessary and sufficient directions separately. We begin by proving the necessary direction via contraposition. That is, we negate the individual conditions~\conditionref{cond:core:centralizer-finite}-\conditionref{cond:core:optomechanical-bracket} one at a time and show that this always leads to an infinite-dimensional Lie algebra $\g$. The main difficulty arises when we assume that condition~\conditionref{cond:core:transport-centralizing} fails. In this case, a mode mixing generator in the transport layer $\mathcal{T}^{(k)}$ does not commute with a generator $g_{\sigma'}^{\gamma'}$ from $\mathcal{G}_\mathrm{co}$ or with a mode-mixer in a co-transport layer $\mathcal{T}_\mathrm{co}^{(\ell)}$. To show that $\g$ is infinite-dimensional in such cases, we use induction on $k$. At $k=0$, the transport mode-mixer $g_\sigma^\gamma$ from $\mathcal{T}^{(0)}$ fails to commute with a generator $g_{\hat{\sigma}}^{\hat{\gamma}}\in\mathcal{G}_\mathcal{F}^\perp$ and another generator $g_{\sigma'}^{\gamma'}$ from $\mathcal{G}_\mathrm{co}$ or from $\mathcal{T}_\mathrm{co}^{(\ell)}$, for some $\ell\geq 0$. In the latter case, we use a second induction on $\ell$. At $\ell=0$, this second generator $g_{\sigma'}^{\gamma'}$ is a mode-mixer that has a non-zero commutator with an element from $\mathcal{G}_\mathrm{co}$. Depending on this element, we either reduce to one of the preceding cases or, in the mode-mixing case, obtain both $g_+^\gamma$ and $g_-^\gamma$ in $\g$ and apply Corollary~\ref{cor:lemma:infinite:algbera:A2:A:perp}.

    For example, take two mode mixers $g_\sigma^{(\iota_p,\iota_q)}$ and $g_{\sigma'}^{(\iota_q,\iota_r)}$ in $\mathcal{G}_{\mathcal{F}}^2$ with $p<q<r$. In the induction over the co-transport layers, commuting a single-mode squeezing generator $g_{\sigma''}^{(2\iota_p,0)}$ with the first mode-mixer produces a non-zero multiple of a two-mode squeezing generator acting non-trivially on modes $p$ and $q$. The commutator of this generator with the second mode-mixer is non-zero, so adjoining this two-mode squeezer to $\mathcal{G}$ places the second mode-mixer in the zeroth co-transport layer of the enlarged set $\hat{\mathcal{G}}$. In the induction on the transport layers, when $k>0$, commuting the last two mode-mixers yields, up to a sign, a mode-mixer of the form $g_{-\sigma\sigma'}^{(\iota_p,\iota_r)}$ that takes their place. In both cases, we obtain a shorter sequence without changing $\g$, since the generator we adjoin already belongs to $\g$. Since the induction hypothesis holds at smaller layer indices for every admissible initial set, we can apply it to the shorter sequence for the enlarged set $\hat{\mathcal{G}}$ and conclude that $\g$ is infinite-dimensional.

    For the sufficient direction, we assume that all six conditions~\conditionref{cond:core:centralizer-finite}-\conditionref{cond:core:optomechanical-bracket} hold and split the set $\mathcal{F}\cup\mathcal{G}$ into multiple mutually commuting families. Lemma~\ref{lem:two:commuting:subsets:ideals:after:lieification} then implies that $\g$ is the vector sum of the commuting Lie algebras generated by these families. Thus, to show that $\g$ is finite dimensional, we only have to show that the individual families generate finite-dimensional Lie algebras. For each family we either use condition~\conditionref{cond:core:centralizer-finite} or replace $\mathcal{F}$ by the set of individual operators $\{ia_k^\dag a_k\;:\;k\in\{1,\ldots,n\}\}$ and apply Lemma~\ref{lem:quadratic-om-finiteness} to the enlarged Lie algebra.
\end{remark}

\begin{proof}[\proofname\ of Theorem~\ref{core:result:initial:version}.]
The proof is a generalization of that developed in the original work~\cite[Theorem~54]{Bruschi:Xuereb:2024}.

\argpart{Proof of necessary direction}
To prove the necessary condition, we proceed by contraposition. We assume in turn that one of the conditions~\conditionref{cond:core:centralizer-finite} to~\conditionref{cond:core:optomechanical-bracket} fails and show that the generated Lie algebra $\g$ must be infinite-dimensional.

\begin{argbranches}
    \conditionitem{cond:core:centralizer-finite}\label{case:core:negate-0} We start by assuming that condition~\conditionref{cond:core:centralizer-finite} does not hold. Since, by construction, $\mathcal{G}_\mathcal{F}\subseteq\mathcal{G}\subseteq\mathcal{G}'$, it immediately follows that $\g_{\mathcal{G}_\mathcal{F}}$ is a subalgebra of $\g$. Consequently, whenever $\g_{\mathcal{G}_\mathcal{F}}$ is infinite-dimensional, it follows that $\g$ is also infinite-dimensional.

    \conditionitem{cond:core:no-perpendicular}\label{case:core:negate-i} We now assume that condition~\conditionref{cond:core:no-perpendicular} does not hold. This means that there exists at least one $X^{(\ell_*)}\in\mathcal{F}$ for some fixed $\ell_*\in\mathcal{L}$ and one generator $g_\sigma^\gamma\in\mathcal{G}^\perp_{\mathrm{co}}$ such that, by virtue of Lemma~\ref{obvious:lemma:first}, $[X^{(\ell_*)},g_\sigma^\gamma]=\sigma\x{\vec{X}^{(\ell_*)}}{\gamma}g_{-\sigma}^\gamma\neq 0$. Recall that, by virtue of definition, $g_{-\sigma}^\gamma\in\hat{A}_n^\perp$. Crucially, $g_{-\sigma}^\gamma\in\g$, since it is obtained as a commutator of elements in $\g$. Therefore, by virtue of Lemma~\ref{lem:g:pm:perp:infinite:dimensional}, in this case $\g$ would contain an infinite-dimensional subalgebra, thus making $\g$ itself infinite-dimensional.

    \conditionitem{cond:core:nonlinear-centralizing}\label{case:core:negate-ii} Next, we assume that condition~\conditionref{cond:core:nonlinear-centralizing} does not hold. This means that there exists at least one generator $g_{{\sigma}}^{{\gamma}}\in\mathcal{G}_{\mathcal{F}}^{d>2}$ that does not commute with at least one other generator $g_{\hat{\sigma}}^{\hat{\gamma}}$ from $\mathcal{G}_\mathrm{co}$. The set $\mathcal{G}_{\mathcal{F}}^{d>2}$ can only contain elements of $\hat{A}_n^=$ and $\hat{A}_n^\perp$, since the only other subspace $\hat{A}_n^K$, with $K\in\{0,1,2,\mathrm{om},=,\perp\}$, that contains elements of degree strictly larger than two is $\hat{A}_n^\mathrm{om}$. By virtue of Lemma~\ref{lemma:no:om:elements:centralizer:x}, no non-zero generator from $\hat{A}_n^\mathrm{om}$ belongs to $C_{\hat{A}_n}(\mathcal{F})$.

    Similarly, by invoking Lemma~\ref{obvious:lemma:first} and Proposition~\ref{important:chi:map:proposition}, it follows that $g_{\hat{\sigma}}^{\hat{\gamma}}\notin\hat{A}_n^0\oplus\hat{A}_n^=$. Suppose now that $g_{\hat{\sigma}}^{\hat{\gamma}}\in \hat{A}_n^\perp$. Then $\mathcal{G}_\mathrm{co}^\perp\neq\emptyset$, and it follows from the previous case (failure of condition~\conditionref{cond:core:no-perpendicular}) that $\g$ is infinite-dimensional. This leaves the case in which $g_{\hat{\sigma}}^{\hat{\gamma}}\in \hat{A}_n^1\oplus\hat{A}_n^2\oplus\hat{A}_n^\mathrm{om}$. Choose $X\in\mathcal{F}$ with $[X,g_{\hat{\sigma}}^{\hat{\gamma}}]\neq0$. Then $g_\sigma^\gamma\in\hat A_n^=\oplus C^\perp(X)$. It follows from Theorem~\ref{thm:infinite:dimensional:G:F:d:greater:2:G:co} that $\g$ is infinite-dimensional.

    \conditionitem{cond:core:transport-centralizing}\label{case:core:negate-iii} We proceed by assuming that condition~\conditionref{cond:core:transport-centralizing} fails. Thus, the set $\mathcal{T}(\mathcal{G}_\mathcal{F}^2)$ is not empty, since for any set $B\subseteq \hat{A}_n$ one has $C_\emptyset(B)=\emptyset$. This implies furthermore that the set $\mathcal{T}^{(0)}$ is non-empty.

    Here it is paramount to recall the following: by virtue of Lemma~\ref{obvious:lemma:first}, a generator $g_\sigma^\gamma\in\mathcal{G}^2$ commutes with a free Hamiltonian $X\in\hat{A}_n^0$ if and only if $\x{{\vec{X}}}{\gamma}=0$.
    Moreover, by virtue of Definition~\ref{definition:vector:spaces:A}, there are three options for $\gamma$: either \proofbranchanchor{a}\label{case:core:quadratic-form-a}(a) $\gamma=(2\iota_p,0)$, or \proofbranchanchor{b}\label{case:core:quadratic-form-b}(b) $\gamma=(\iota_p+\iota_q,0)$ with $p<q$, or \proofbranchanchor{c}\label{case:core:quadratic-form-c}(c) $\gamma=(\iota_p,\iota_q)$ with $p<q$. In alternative~(\ref{case:core:quadratic-form-a}), one has $\x{\vec{X}}{\gamma}=2x_p$, which is non-zero for any free Hamiltonian. Similarly, in alternative~(\ref{case:core:quadratic-form-b}), one has $\x{\vec{X}}{\gamma}=x_p+x_q\neq 0$, as $x_p>0<x_q$. However, in alternative~(\ref{case:core:quadratic-form-c}), one has $\x{\vec{X}}{\gamma}=x_p-x_q$, which may vanish if $x_p=x_q$. Thus, any generator $g_\sigma^\gamma\in\mathcal{G}_\mathcal{F}^2$ must be of the form $g_\sigma^\gamma=g_\sigma^{(\iota_p,\iota_q)}$ with $p< q$, and $x_p^{(\ell)}=x_q^{(\ell)}$ for all $X^{(\ell)}\in\mathcal{F}$.

    By assumption, there now exists a generator $g_\sigma^\gamma\in\mathcal{T}(\mathcal{G}_\mathcal{F}^2)$ and a second generator $g_{\sigma'}^{\gamma'}\in\mathcal{G}_\mathrm{co}\cup\mathcal{T}_\mathrm{co}(\mathcal{G}_\mathcal{F}^2)$ that do not commute. By construction, one has $g_\sigma^\gamma\in\mathcal{T}^{(k)}$ for some $k\in\N_{\geq0}$. We will now show inductively that this implies that $\g$ is infinite-dimensional.

    Both inductions below are carried out for every fixed finite non-empty set of free Hamiltonians $\mathcal{F}$, and every finite set $\mathcal{G}$ of non-zero generators $g_{\sigma_p}^{\gamma_p}\notin \hat{A}_n^0\oplus\hat{A}_n^1$. For each such pair $(\mathcal{G},\mathcal{F})$, the sets $\mathcal{G}_\mathcal{F}^2$, $\mathcal{G}_\mathcal{F}^\perp$, and $\mathcal{G}_\mathrm{co}=\mathcal{G}\setminus\mathcal{G}_\mathcal{F}$ are defined as in Definition~\ref{def:centralizing:and:co:centralizing:families}, and the layers $\mathcal{T}^{(k)}$ and $\mathcal{T}_\mathrm{co}^{(k)}$ of the transport and co-transport sets $\mathcal{T}(\mathcal{G}_\mathcal{F}^2)$ and $\mathcal{T}_\mathrm{co}(\mathcal{G}_\mathcal{F}^2)$ are defined from these sets as in Definition~\ref{def:transport:set}. Thus, each induction hypothesis is asserted for every such finite set $\mathcal{G}$, with the sets and layers defined for the pair to which it is applied.

    Whenever a generator $g_{\hat{\sigma}}^{\hat{\gamma}}$ is appended to a set $\mathcal{G}$, we write $\hat{\mathcal{G}}:=\mathcal{G}\cup\{g_{\hat{\sigma}}^{\hat{\gamma}}\}$ and keep $\mathcal{F}$ fixed. The appended generators below belong to the space $\hat{A}_n^2\oplus\hat{A}_n^\mathrm{om}$, so $\hat{\mathcal{G}}$ is again a finite set of generators not belonging to the space $\hat{A}_n^0\oplus\hat{A}_n^1$. The hatted sets and layers are defined for the fixed pair $(\hat{\mathcal{G}},\mathcal{F})$. Since $g_{\hat{\sigma}}^{\hat{\gamma}}\in\g$, one has $\lie{\mathcal{F}\cup\mathcal{G}}=\lie{\mathcal{F}\cup\hat{\mathcal{G}}}=\g$.

    We begin with the base case $g_\sigma^\gamma\in\mathcal{T}^{(0)}$, denote by $g_{\hat{\sigma}}^{\hat{\gamma}}\in \mathcal{G}_\mathcal{F}^\perp$ an element that does not commute with $g_\sigma^\gamma$, and consider the following subcases:

    \begin{argcases}
        \item\label{case:core:base-perpendicular} $\boldsymbol{g_{\sigma'}^{\gamma'}\in\mathcal{G}_\mathrm{co}^\perp}$. This case follows from the analysis of the failure of condition~\conditionref{cond:core:no-perpendicular}, where we have already seen that there one has $\mathcal{G}_\mathrm{co}^\perp\neq\emptyset$, which implies that $\g$ is infinite-dimensional.

        \item\label{case:core:base-optomechanical} $\boldsymbol{g_{\sigma'}^{\gamma'}\in\mathcal{G}^\mathrm{om}=\mathcal{G}^\mathrm{om}_\mathrm{co}}$. By virtue of Definition~\ref{definition:vector:spaces:A} and Corollary~\ref{cor:important:theorem:commutators}, one has either \proofbranchanchor{a}\label{case:core:optomechanical-overlap-a}(a) $S^\neq(\gamma)\cap S^\neq(\gamma')\neq \emptyset$, or \proofbranchanchor{b}\label{case:core:optomechanical-overlap-b}(b) $S^\neq(\gamma)\cap S^=(\gamma')\neq \emptyset$, as we assume that $[g_\sigma^\gamma,g_{\sigma'}^{\gamma'}]\neq0$. In alternative~(\ref{case:core:optomechanical-overlap-b}), it follows directly from Proposition~\ref{consideration:04} and Lemma~\ref{lem:g:infinite:dim:2:om:condition} that $\g$ contains an infinite-dimensional subalgebra, making $\g$ itself infinite-dimensional.
        Therefore, we are left with considering alternative~(\ref{case:core:optomechanical-overlap-a}), and we may additionally assume $S^\neq(\gamma)\cap S^=(\gamma')=\emptyset$, since the converse ($S^\neq(\gamma)\cap S^=(\gamma')\neq\emptyset$) is already covered by alternative~(\ref{case:core:optomechanical-overlap-b}). Here, we may also assume without loss of generality that $S^\neq(\gamma')\subseteq S^0(\hat{\gamma})$ and $S^\neq(\hat{\gamma})\subseteq S^0(\gamma')$. Otherwise, by virtue of Corollary~\ref{cor:cor:important:theorem:commutators}, the two generators $g_{\sigma'}^{\gamma'}$ and $g_{\hat{\sigma}}^{\hat{\gamma}}$ would not commute, which would violate condition~\conditionref{cond:core:nonlinear-centralizing}. In such case this would imply, as shown before, that $\g$ is infinite-dimensional. We may further assume, without loss of generality, a mode labeling such that $g_\sigma^\gamma=g_\sigma^{(\iota_1,\iota_2)}$ and $g_{\sigma'}^{\gamma'}=g_{\sigma'}^{(\iota_1,0)}a^{\tilde{\gamma}'}$, with $\tilde{\alpha}_1'=0$. The assumption $S^\neq(\gamma)\cap S^=(\gamma')=\emptyset$ implies furthermore $\tilde{\alpha}_2'=0$. Moreover, by virtue of Corollary~\ref{cor:important:theorem:commutators} and the previous assumptions, one must have $\hat{\alpha}_1=0=\hat{\beta}_1$ and $\hat{\alpha}_2+\hat{\beta}_2\geq 1$. A direct calculation yields:
        \begin{align*}
            [g_{\sigma'}^{\gamma'},g_\sigma^\gamma]=[g_{\sigma'}^{(\iota_1,0)},g_\sigma^{(\iota_1,\iota_2)}]a^{\tilde{\gamma}'}=\hat{\epsilon}g_{-\sigma\sigma'}^{(\iota_2,0)}a^{\tilde{\gamma}'},
        \end{align*}
        where $\hat{\epsilon}\in\{\pm\}$.
        Thus, we obtain $g_{-\sigma\sigma'}^{(\iota_2,0)}a^{\tilde{\gamma}'}\in\g$. Moreover, since $\tilde{\alpha}_2'=0$, one has $g_{-\sigma\sigma'}^{(\iota_2,0)}a^{\tilde{\gamma}'}\in\hat{A}_n^\mathrm{om}$. Because $2\in S^\neq(\hat{\gamma})\cup S^=(\hat{\gamma})$, the elements $g_{-\sigma\sigma'}^{(\iota_2,0)}a^{\tilde{\gamma}'}$ and $g_{\hat{\sigma}}^{\hat{\gamma}}$ do not commute, by virtue of Corollary~\ref{cor:cor:important:theorem:commutators}.
        Recall that condition~\conditionref{cond:core:nonlinear-centralizing} requires every generator in $\mathcal{G}_\mathcal{F}^{d>2}$ to commute with every generator in $\mathcal{G}_\mathrm{co}$. In the proof above, for negating this condition, i.e. Case~\ref{case:core:negate-ii}, a non-zero bracket between such generators, i.e., a pair of non-commuting generators where one commutes with every free Hamiltonian in $\mathcal{F}$ and is of degree greater than two, and the other does not commute with at least one free Hamiltonian from $\mathcal{F}$, was used to invoke Theorem~\ref{thm:infinite:dimensional:G:F:d:greater:2:G:co}. The same argument applies here. Indeed, $g_{\hat{\sigma}}^{\hat{\gamma}}\in \mathcal{G}_\mathcal{F}^\perp$, and $g_{-\sigma\sigma'}^{(\iota_2,0)}a^{\tilde{\gamma}'}\in \hat{A}_n^\mathrm{om}$, where Lemma~\ref{lemma:no:om:elements:centralizer:x} implies that $g_{-\sigma\sigma'}^{(\iota_2,0)}a^{\tilde{\gamma}'}\notin C_{\hat{A}_n}(\mathcal{F})$. Thus, we can conclude analogously that $\lie{\mathcal{F}\cup\{g_{\hat{\sigma}}^{\hat{\gamma}},g_{-\sigma\sigma'}^{(\iota_2,0)}a^{\tilde{\gamma}'}\}}\subseteq\g$ is infinite-dimensional, making $\g$ infinite-dimensional.

        \item\label{case:core:base-quadratic} $\boldsymbol{ g_{\sigma'}^{\gamma'}\in\mathcal{G}^2_\mathrm{co}}$. In this case, we have three subcases: $g_{\sigma'}^{\gamma'}$ may be a single-mode-squeezing operator, two-mode-squeezing operator, or mode-mixing operator. We consider these possibilities separately.
        \begin{argcases}
            \item\label{case:core:base-single-mode} \textbf{Single-mode squeezing.} If $g_{\sigma'}^{\gamma'}$ is a single-mode-squeezing operator, we may assume without loss of generality that $g_{\sigma'}^{\gamma'}=g_{\sigma'}^{(2\iota_1,0)}$. Moreover, since $[g_\sigma^\gamma,g_{\sigma'}^{\gamma'}]\neq 0$, we can assume, due to Corollary~\ref{cor:important:theorem:commutators}, that, without loss of generality, $g_{\sigma}^\gamma=g_\sigma^{(\iota_1,\iota_2)}$. The same corollary implies that $S^\neq(\gamma)\cap(S^\neq(\hat{\gamma})\cup S^=(\hat{\gamma}))\neq\emptyset$. A straightforward calculation yields
        \begin{align}
            [g_{\sigma'}^{\gamma'},g_\sigma^\gamma]=[g_{\sigma'}^{(2\iota_1,0)},g_\sigma^{(\iota_1,\iota_2)}]=2\hat{\epsilon} g_{-\sigma\sigma'}^{(\iota_1+\iota_2,0)},
        \end{align}
        where $\hat{\epsilon}\in\{\pm\}$.
        Since $g_{\sigma'}^{\gamma'},g_\sigma^\gamma\in\g$, we have that $g_{-\sigma\sigma'}^{(\iota_1+\iota_2,0)}\in\g$. For any $X^{(\ell)}\in \mathcal{F}$, we have by virtue of Lemma~\ref{obvious:lemma:first} that
        \begin{align*}
            [X^{(\ell)},g_{\sigma'}^{\gamma'}]&=2\sigma' x_1^{(\ell)} g_{-\sigma'}^{\gamma'}\neq 0,\\
            [X^{(\ell)},g_{-\sigma\sigma'}^{(\iota_1+\iota_2,0)}]&=-\sigma\sigma'\left(x_1^{(\ell)}+x_2^{(\ell)}\right)g_{\sigma\sigma'}^{(\iota_1+\iota_2,0)} \neq 0,
        \end{align*}
        since for any free Hamiltonian $x_j^{(\ell)}>0$ for all $j\in\{1,2,\ldots,n\}$. Hence, one has $g_+^{\gamma'},g_-^{\gamma'}, g_+^{(\iota_1+\iota_2,0)},g_-^{(\iota_1+\iota_2,0)}\in \g$. Since $S^\neq(\gamma)=S^\neq((\iota_1+\iota_2,0))$, Corollary~\ref{cor:important:theorem:commutators} implies that at least one of the elements $g_{+}^{(\iota_1+\iota_2,0)}$ and $g_{-}^{(\iota_1+\iota_2,0)}$ does not commute with $g_{\hat{\sigma}}^{\hat{\gamma}}$, namely $g_{-\hat{\sigma}}^{(\iota_1+\iota_2,0)}$. However, as seen before, $g_{-\hat{\sigma}}^{(\iota_1+\iota_2,0)}$ does not commute with $X^{(\ell)}$, whereas $g_{\hat{\sigma}}^{\hat{\gamma}}$ does by assumption. Lemma~\ref{lemma:infinite:algbera:A2:A:perp} therefore implies that $\g$ contains an infinite-dimensional Lie subalgebra, so $\g$ is infinite-dimensional.

        \item\label{case:core:base-two-mode} \textbf{Two-mode squeezing.} If $g_{\sigma'}^{\gamma'}$ is a two-mode-squeezing operator, then, by virtue of Corollary~\ref{cor:important:theorem:commutators} and Definition~\ref{definition:vector:spaces:A}, one must have $S^\neq(\gamma')\cap S^\neq({\gamma})\neq \emptyset$, since $S^=(\gamma'')=\emptyset$ for all $g_{\sigma''}^{\gamma''}\in\hat{A}_n^2$. As before, by virtue of Lemma~\ref{obvious:lemma:first}, one has that $g_+^{\gamma'},g_{-}^{\gamma'}\in\g$, as $g_{\sigma'}^{\gamma'}$ does not commute with any $X^{(\ell)}\in \mathcal{F}$. If $S^\neq(\gamma')=S^\neq(\gamma)$, then it follows from Corollary~\ref{cor:important:theorem:commutators} that at least one of $g_{+}^{\gamma'}$ and $g_-^{\gamma'}$ does not commute with $g_{\hat{\sigma}}^{\hat{\gamma}}$. Since both $g_{+}^{\gamma'}$ and $g_-^{\gamma'}$ do not commute with any $X^{(\ell)}$, whereas $g_{\hat{\sigma}}^{\hat{\gamma}}\in \mathcal{G}_\mathcal{F}^\perp\subseteq C^\perp(X^{(\ell)})$ for any $X^{(\ell)}\in\mathcal{F}$, Theorem~\ref{thm:infinite:dimensional:G:F:d:greater:2:G:co}, similar to Case~\ref{case:core:negate-ii}, allows us to conclude that $\lie{\{X^{(\ell)}, g_+^{{\gamma}'},g_-^{{\gamma}'},g_{\hat{\sigma}}^{\hat{\gamma}}\}}\subseteq \g$ is infinite-dimensional, showing that $\g$ is in this case infinite-dimensional. Thus, without loss of generality, we may assume that $\{1\}=S^\neq(\gamma)\cap S^\neq(\gamma')$ and $g_{\sigma'}^{\gamma'}=g_{\sigma'}^{(\iota_1+\iota_2,0)}$, $g_\sigma^\gamma=g_\sigma^{(\iota_1,\iota_3)}$, while $1,2\in S^0(\hat{\gamma})$ and $3\in S^\neq(\hat{\gamma})\cup S^=(\hat{\gamma})$. A direct computation then yields
        \begin{align*}
            [g_{\sigma'}^{\gamma'},g_\sigma^\gamma]=[g_{\sigma'}^{(\iota_1+\iota_2,0)},g_\sigma^{(\iota_1,\iota_3)}]=\hat{\epsilon}g_{-\sigma\sigma'}^{(\iota_2+\iota_3,0)},
        \end{align*}
        where $\hat{\epsilon}\in\{\pm\}$. Thus, the two-mode squeezing generator $g_{-\sigma\sigma'}^{(\iota_2+\iota_3,0)}$ belongs to $\g$. Similar to Case~\ref{case:core:base-single-mode}, this generator does not commute with any $X^{(\ell)}\in\mathcal{F}$. Hence, by virtue of Lemma~\ref{obvious:lemma:first}, one has $g_+^{(\iota_2+\iota_3,0)},g_-^{(\iota_2+\iota_3,0)}\in \g$. Since $2\in S^0(\hat{\gamma})$ and $3\in S^\neq(\hat{\gamma})\cup S^=(\hat{\gamma})$, Corollary~\ref{cor:important:theorem:commutators} implies that $g_{-\hat{\sigma}}^{(\iota_2+\iota_3,0)}$ does not commute with $g_{\hat{\sigma}}^{\hat{\gamma}}$. Since $g_{\hat{\sigma}}^{\hat{\gamma}}\in C^\perp(X^{(\ell)})$ and $[g_{-\hat{\sigma}}^{(\iota_2+\iota_3,0)},X^{(\ell)}]\neq 0$ for every $X^{(\ell)}\in \mathcal{F}$, Lemma~\ref{lemma:infinite:algbera:A2:A:perp} implies that $\g$ contains the infinite-dimensional Lie algebras $\lie{\{X^{(\ell)}, g_{\hat{\sigma}}^{\hat{\gamma}}, g_{-\hat{\sigma}}^{(\iota_2+\iota_3,0)}\}}$ for every $X^{(\ell)}\in \mathcal{F}$, implying that $\g$ is infinite-dimensional.

        \item\label{case:core:base-mode-mixing} \textbf{Mode-mixing.} If $g_{\sigma'}^{\gamma'}$ is a mode-mixing operator, one cannot have $\gamma'=\gamma$, as this would lead to a contradiction with the assumption that $g_{\sigma'}^{\gamma'}\in\mathcal{G}_\mathrm{co}$ while $g_\sigma^\gamma\in\mathcal{G}_\mathcal{F}$: in fact, a generator's commutation relation with a free Hamiltonian $X\in\hat{A}_n^0$ depends only on the multi-index $\gamma$, not on $\sigma$ (see Lemma~\ref{obvious:lemma:first}). Thus, we can assume without loss of generality that $g_{\sigma'}^{\gamma'}=g_{\sigma'}^{(\iota_1,\iota_2)}$ and $g_\sigma^\gamma=g_\sigma^{(\iota_1,\iota_3)}$. A straightforward calculation reveals
        \begin{align*}
            [g_{\sigma'}^{\gamma'},g_\sigma^\gamma]=[g_{\sigma'}^{(\iota_1,\iota_2)},g_\sigma^{(\iota_1,\iota_3)}]=\hat{\epsilon}g_{-\sigma\sigma'}^{(\iota_2,\iota_3)},
        \end{align*}
        where $\hat{\epsilon}\in\{\pm\}$.
        Since $g_{\sigma'}^{\gamma'}\notin C_{\hat{A}_n}(\mathcal{F})$,  Lemma~\ref{obvious:lemma:first} implies that $g_+^{\gamma'},g_-^{\gamma'}\in \g$, and hence also $g_+^{(\iota_2,\iota_3)},g_-^{(\iota_2,\iota_3)}\in \g$. Repeating the argument, we compute
        \begin{align*}
            [g_{\sigma''}^{(\iota_2,\iota_3)},g_{\sigma'}^{(\iota_1,\iota_2)}]=\hat{\epsilon}'g_{-\sigma'\sigma''}^{(\iota_1,\iota_3)},
        \end{align*}
        where $\hat{\epsilon}'\in\{\pm\}$.
        Therefore, one has $g_+^{\gamma},g_-^{\gamma}\in \g$. By virtue of Corollary~\ref{cor:lemma:infinite:algbera:A2:A:perp}, it now follows immediately that $\g$ contains an infinite-dimensional Lie algebra, making it also infinite-dimensional.
        \end{argcases}

        This concludes Case~\ref{case:core:base-quadratic}.
        \item\label{case:core:base-cotransport} $\boldsymbol{g_{\sigma'}^{\gamma'}\in \mathcal{T}_\mathrm{co}(\mathcal{G}_\mathcal{F}^2)}$. Since $\mathcal{T}_\mathrm{co}(\mathcal{G}_\mathcal{F}^2)$ is the union of the disjoint sets $\mathcal{T}^{(\ell)}_\mathrm{co}$, we will use induction to cover this case. In the base case $\ell=0$, there exists an element $g_{\sigma'}^{\gamma'}=:g_{\sigma_0}^{\gamma_0}\in \mathcal{T}_\mathrm{co}^{(0)}$ that does not commute with some element $g_{\sigma''}^{\gamma''}\in\mathcal{G}_\mathrm{co}$. Note that, without loss of generality, we may assume that $g_{\sigma''}^{\gamma''}$ commutes with both $g_\sigma^\gamma$ and $g_{\hat{\sigma}}^{\hat{\gamma}}$. Otherwise, we would again be in a situation where we have already shown that $\g$ must be infinite-dimensional. We can now again consider the following possible cases:
        \begin{argcases}
            \item\label{case:core:cotransport-base-perpendicular} $\boldsymbol{g_{\sigma''}^{\gamma''}\in\mathcal{G}_\mathrm{co}^\perp}$\textbf{.} This case corresponds to a violation of condition~\conditionref{cond:core:no-perpendicular}, for which we have already shown that $\g$ is infinite-dimensional.

            \item\label{case:core:cotransport-base-optomechanical} $\boldsymbol{g_{\sigma''}^{\gamma''}\in\mathcal{G}^\mathrm{om}=\mathcal{G}_\mathrm{co}^{\mathrm{om}}}$\textbf{.} Similar to the previous case where $g_{\sigma'}^{\gamma'}\in\mathcal{G}^\mathrm{om}$, we may assume without loss of generality that $S^\neq(\gamma_0)\cap S^\neq(\gamma'')\neq\emptyset=S^\neq(\gamma_0)\cap S^=(\gamma'')$: otherwise $\g$ would be infinite-dimensional by virtue of Proposition~\ref{consideration:04} and Lemma~\ref{lem:g:infinite:dim:2:om:condition}. Thus, we may further assume that $g_{\sigma''}^{\gamma''}=g_{\sigma''}^{(\iota_1,0)}a^{\tilde{\gamma}''}$ and $g_{\sigma_0}^{\gamma_0}=g_{\sigma_0}^{(\iota_1,\iota_2)}$, where $\tilde{\alpha}_2''=0=\tilde{\alpha}_1''$. Moreover, using Corollary~\ref{cor:cor:important:theorem:commutators}, one must have $S^\neq(\gamma)\cup S^\neq(\hat{\gamma})\subseteq S^0(\gamma'')$, and $1\notin S^=(\hat{\gamma})$. Hence, we can assume without loss of generality that $g_\sigma^\gamma=g_\sigma^{(\iota_2,\iota_3)}$ in order to satisfy $[g_\sigma^\gamma,g_{\sigma_0}^{\gamma_0}]\neq 0$. We then obtain
            \begin{align*}
                [g_{\sigma''}^{\gamma''},g_{\sigma_0}^{\gamma_0}]=[g_{\sigma''}^{(\iota_1,0)},g_{\sigma_0}^{(\iota_1,\iota_2)}]a^{\tilde{\gamma}''}=\hat{\epsilon}g_{-\sigma''\sigma_0}^{(\iota_2,0)}a^{\tilde{\gamma}''},
            \end{align*}
            with $\hat{\epsilon}\in\{\pm\}$. Here, we append $g_{-\sigma''\sigma_0}^{(\iota_2,0)}a^{\tilde{\gamma}''}\in \g\cap\hat{A}_n^\mathrm{om}$ to $\mathcal{G}$ to obtain the set $\hat{\mathcal{G}}$. Lemma~\ref{lem:transport:set:inclusions:under:appending} for $k=0$ implies that $g_\sigma^\gamma\in \hat{\mathcal{T}}^{(0)}$. Moreover, it holds that $g_{-\sigma''\sigma_0}^{(\iota_2,0)}a^{\tilde{\gamma}''}\in\hat{\mathcal{G}}^\mathrm{om}$. However, by virtue of Corollary~\ref{cor:cor:important:theorem:commutators}, this element does not commute with $g_{\sigma}^{\gamma}$. Thus, Case~\ref{case:core:base-optomechanical} applies to the fixed pair $(\hat{\mathcal{G}},\mathcal{F})$, which shows that $\g$ is infinite-dimensional.

            \item\label{case:core:cotransport-base-quadratic} $\boldsymbol{g_{\sigma''}^{\gamma''}\in \mathcal{G}^2_\mathrm{co}}$. As before, we distinguish three subcases according to whether $g_{\sigma''}^{\gamma''}$ is a single-mode-squeezing operator, a two-mode-squeezing operator, or a mode-mixing operator.

            \begin{argcases}

            \item\label{case:core:cotransport-base-single-mode} \textbf{Single-mode squeezing.} If $g_{\sigma''}^{\gamma''}$ is a single-mode-squeezing operator, we may assume without loss of generality that $g_{\sigma''}^{\gamma''}=g_{\sigma''}^{(2\iota_1,0)}$ and $g_{\sigma_0}^{\gamma_0}=g_{\sigma_0}^{(\iota_1,\iota_2)}$ in order for these two elements not to commute. Because $g_{\sigma''}^{\gamma''}$ must commute with $g_\sigma^\gamma$, while $g_{\sigma}^\gamma$ and $g_{\sigma_0}^{\gamma_0}$ do not commute, we may further assume that $g_{\sigma}^{\gamma}=g_{\sigma}^{(\iota_2,\iota_3)}$.  A direct computation yields
            \begin{align*}
                [g_{\sigma''}^{\gamma''},g_{\sigma_0}^{\gamma_0}]=[g_{\sigma''}^{(2\iota_1,0)},g_{\sigma_0}^{(\iota_1,\iota_2)}]=2\hat{\epsilon}g_{-\sigma''\sigma_0}^{(\iota_1+\iota_2,0)},
            \end{align*}
            where $\hat{\epsilon}\in\{\pm\}$. Thus, we obtain $g_{-\sigma''\sigma_0}^{(\iota_1+\iota_2,0)}\in \g\cap\hat{A}_n^2$ and append this generator to $\mathcal{G}$, i.e., we consider the fixed set $\hat{\mathcal{G}}:=\mathcal{G}\cup \{g_{-\sigma''\sigma_0}^{(\iota_1+\iota_2,0)}\}$ . Since $g_{-\sigma''\sigma_0}^{(\iota_1+\iota_2,0)}\notin C_{\hat{A}_n}(\mathcal{F})$, it holds that $g_{-\sigma''\sigma_0}^{(\iota_1+\iota_2,0)}\in \hat{\mathcal{G}}_\mathrm{co}^2$. Moreover, Lemma~\ref{lem:transport:set:inclusions:under:appending} for $k=0$ implies that $g_\sigma^\gamma\in \hat{\mathcal{T}}^{(0)}$. It follows from Corollary~\ref{cor:important:theorem:commutators} that $g_{-\sigma''\sigma_0}^{(\iota_1+\iota_2,0)}$ and $g_\sigma^\gamma$ do  not commute. Hence, Case~\ref{case:core:base-two-mode} applies to the fixed pair $(\hat{\mathcal{G}},\mathcal{F})$ and we can conclude that $\g$ is infinite-dimensional.

            \item\label{case:core:cotransport-base-two-mode} \textbf{Two-mode squeezing.} If $g_{\sigma''}^{\gamma''}$ is a two-mode-squeezing operator, we may assume without loss of generality that $g_{\sigma''}^{\gamma''}=g_{\sigma''}^{(\iota_1+\iota_2,0)}$. Since $g_\sigma^\gamma$ and $g_{\sigma''}^{\gamma''}$ must commute, Corollary~\ref{cor:important:theorem:commutators} allows us to assume without loss of generality that $g_\sigma^\gamma=g_{\sigma}^{(\iota_3,\iota_4)}$, since $g_{\sigma''}^{\gamma''}$ is a two-mode-squeezing operator and $g_\sigma^\gamma$ is a mode-mixing operator, so condition~\conditionref{cond:noncommuting:2} of Corollary~\ref{cor:important:theorem:commutators} is automatically satisfied. Because $g_{\sigma_0}^{\gamma_0}$ does not commute with both $g_{\sigma}^\gamma$ and $g_{\sigma''}^{\gamma''}$, Corollary~\ref{cor:important:theorem:commutators} only leaves the possibility that $\emptyset\neq S^\neq(\gamma_0)\cap S^\neq(\gamma'')\neq  S^\neq(\gamma_0)\cap S^\neq(\gamma)\neq\emptyset$. Thus, without loss of generality, we may assume that $g_{\sigma_0}^{\gamma_0}=g_{\sigma_0}^{(\iota_1,\iota_3)}$. We then compute
            \begin{align*}
                [g_{\sigma''}^{\gamma''},g_{\sigma_0}^{\gamma_0}]=[g_{\sigma''}^{(\iota_1+\iota_2,0)},g_{\sigma_0}^{(\iota_1,\iota_3)}]=\hat{\epsilon}g_{-\sigma''\sigma_0}^{(\iota_2+\iota_3,0)},
            \end{align*}
            where $\hat{\epsilon}\in\{\pm\}$. Here, one has now $g_{-\sigma''\sigma_0}^{(\iota_2+\iota_3,0)}\in \g\cap \hat{A}_n^2$, and clearly also $g_{-\sigma''\sigma_0}^{(\iota_2+\iota_3,0)}\notin C_{\hat{A}_n}(\mathcal{F})$.
            Thus, we append $g_{-\sigma''\sigma_0}^{(\iota_2+\iota_3,0)}$ to $\mathcal{G}$ to obtain the fixed set $\hat{\mathcal{G}}:=\mathcal{G}\cup\{g_{-\sigma''\sigma_0}^{(\iota_2+\iota_3,0)}\}$, where $g_{-\sigma''\sigma_0}^{(\iota_2+\iota_3,0)}\in \hat{\mathcal{G}}_\mathrm{co}^2$. Similar to before, Lemma~\ref{lem:transport:set:inclusions:under:appending} for $k=0$ implies  that $g_\sigma^\gamma\in \hat{\mathcal{T}}^{(0)}$. Moreover, due to Corollary~\ref{cor:important:theorem:commutators}, $g_{-\sigma''\sigma_0}^{(\iota_2+\iota_3,0)}$ and $g_\sigma^\gamma$ do not commute. Hence, Case~\ref{case:core:base-two-mode} applies to the fixed pair $(\hat{\mathcal{G}},\mathcal{F})$, showing that $\g$ is infinite-dimensional.

            \item\label{case:core:cotransport-base-mode-mixing} \textbf{Mode-mixing.} If $g_{\sigma''}^{\gamma''}$ is a mode-mixing operator, then according to Lemma~\ref{obvious:lemma:first} we have $g_{+}^{\gamma''}\in \g$ and $g_-^{\gamma''}\in\g$.
            We may also assume, without loss of generality, that $g_{\sigma''}^{\gamma''}=g_{\sigma''}^{(\iota_1,\iota_2)}$. Applying Corollary~\ref{cor:centralizer:cond:important:theorem:commutators} with $X\in\mathcal{F}$ such that $[X,g_{\sigma''}^{\gamma''}]\neq0$ gives $S^\neq(\gamma'')\cap S^\neq(\gamma)=\emptyset$. Hence, analogously to the previous subcase, where we assumed that $g_{\sigma''}^{\gamma''}$ is a two-mode-squeezing operator, one has without loss of generality that $g_{\sigma_0}^{\gamma_0}=g_{\sigma_0}^{(\iota_1,\iota_3)}$ and $g_\sigma^\gamma=g_\sigma^{(\iota_3,\iota_4)}$. One can now compute
            \begin{align*}
                [g_{\sigma''}^{\gamma''},g_{\sigma_0}^{\gamma_0}]=[g_{\sigma''}^{(\iota_1,\iota_2)},g_{\sigma_0}^{(\iota_1,\iota_3)}]=\hat{\epsilon}g_{-\sigma''\sigma_0}^{(\iota_2,\iota_3)},
            \end{align*}
            where $\hat{\epsilon}\in\{\pm\}$. Since we can choose $\sigma''\in\{\pm\}$, we also have $g_+^{(\iota_2,\iota_3)},g_-^{(\iota_2,\iota_3)}\in \g$. Similarly, computing
            $$
                [g_{\sigma''}^{(\iota_2,\iota_3)},g_{\sigma}^{(\iota_3,\iota_4)}]=\hat{\epsilon}' g_{-\sigma''\sigma}^{(\iota_2,\iota_4)}\; \text{ and }\;
                [g_{\sigma''}^{(\iota_2,\iota_3)},g_{\sigma'''}^{(\iota_2,\iota_4)}]=\hat{\epsilon}''g_{-\sigma''\sigma'''}^{(\iota_3,\iota_4)}
            $$
            with $\hat{\epsilon}',\hat{\epsilon}''\in\{\pm\}$
            reveals that $g_+^{\gamma},g_-^{\gamma}\in \g$, where $g_\sigma^\gamma$ does not commute with $g_{\hat{\sigma}}^{\hat{\gamma}}$. Corollary~\ref{cor:lemma:infinite:algbera:A2:A:perp} now implies that $\g$ is infinite-dimensional.
            \end{argcases}
        This concludes Case~\ref{case:core:cotransport-base-quadratic}.
        \end{argcases}
        Thus, we have established the base case and proceed with the induction step. That is, we assume that $g_{\sigma'}^{\gamma'}\in \mathcal{T}_\mathrm{co}^{(k)}$ with $[g_\sigma^\gamma,g_{\sigma'}^{\gamma'}]\neq0$ for some $g_\sigma^\gamma\in\mathcal{T}^{(0)}$ leads to an infinite-dimensional Lie algebra $\g$ for all $0\leq k\leq \ell$. Suppose now that $g_{\sigma'}^{\gamma'}=: g_{\sigma_{\ell+1}}^{\gamma_{\ell+1}}\in \mathcal{T}_\mathrm{co}^{(\ell+1)}$. Moreover, by construction, for every $0\leq k\leq \ell$, there exists a generator $g_{\sigma_k}^{\gamma_k}\in\mathcal{T}_\mathrm{co}^{(k)}$ such that $[g_{\sigma_{k+1}}^{\gamma_{k+1}},g_{\sigma_k}^{\gamma_k}]\neq0$ for all $0\leq k\leq \ell$, where $g_{\sigma_0}^{\gamma_0}$ does not commute with some element $g_{\sigma''}^{\gamma''}\in\mathcal{G}_\mathrm{co}$. However, by construction $[g_{\sigma''}^{\gamma''},g_{\sigma_k}^{\gamma_k}]=0$ for all $k\in\{1,\ldots,\ell+1\}$. Furthermore, analogous to the base case, we may assume without loss of generality that $g_{\sigma''}^{\gamma''}$ commutes with both $g_\sigma^\gamma$ and $g_{\hat{\sigma}}^{\hat{\gamma}}$. We can again distinguish the following possible cases:

        \begin{argcases}[resume]
            \item\label{case:core:cotransport-induction-perpendicular} $\boldsymbol{g_{\sigma''}^{\gamma''}\in\mathcal{G}_\mathrm{co}^\perp}$\textbf{.} In this case, we would violate condition~\conditionref{cond:core:no-perpendicular}, for which we have already shown that $\g$ is infinite-dimensional.

            \item\label{case:core:cotransport-induction-optomechanical} $\boldsymbol{g_{\sigma''}^{\gamma''}\in\mathcal{G}^\mathrm{om}=\mathcal{G}_\mathrm{co}^{\mathrm{om}}}$\textbf{.} As in the base case, we may assume without loss of generality that $S^\neq(\gamma_0)\cap S^\neq(\gamma'')\neq\emptyset=S^\neq(\gamma_0)\cap S^=(\gamma'')$, otherwise $\g$ would be, by the previous analysis, infinite-dimensional. Thus, we may further assume that $g_{\sigma''}^{\gamma''}=g_{\sigma''}^{(\iota_1,0)}a^{\tilde{\gamma}''}$ and $g_{\sigma_0}^{\gamma_0}=g_{\sigma_0}^{(\iota_1,\iota_2)}$, where $\tilde{\alpha}_2''=0=\tilde{\alpha}_1''$. By virtue of Corollary~\ref{cor:cor:important:theorem:commutators} and the assumption that $g_{\sigma_1}^{\gamma_1}$ and $g_{\sigma''}^{\gamma''}$ commute, one must have $S^\neq(\gamma_1)\subseteq S^0(\gamma'')$. Thus, we can assume without loss of generality that $g_{\sigma_1}^{\gamma_1}=g_{\sigma_1}^{(\iota_2,\iota_3)}$, so that the generators $g_{\sigma_1}^{\gamma_1}$ and $g_{\sigma_0}^{\gamma_0}$ fail to commute, while $\tilde{\alpha}_3''=0$. We then have
            \begin{align*}
                [g_{\sigma''}^{\gamma''},g_{\sigma_0}^{\gamma_0}]=[g_{\sigma''}^{(\iota_1,0)},g_{\sigma_0}^{(\iota_1,\iota_2)}]a^{\tilde{\gamma}''}=\hat{\epsilon}g_{-\sigma''\sigma_0}^{(\iota_2,0)}a^{\tilde{\gamma}''},
            \end{align*}
            with $\hat{\epsilon}\in\{\pm\}$. It is now clear that $g_{-\sigma''\sigma_0}^{(\iota_2,0)}a^{\tilde{\gamma}''}\in \g\cap \hat{A}_n^\mathrm{om}$.
            We append this generator to the set $\mathcal{G}$ to obtain the fixed set $\hat{\mathcal{G}}:=\mathcal{G}\cup \{g_{-\sigma''\sigma_0}^{(\iota_2,0)}a^{\tilde{\gamma}''}\}$, where $g_{-\sigma''\sigma_0}^{(\iota_2,0)}a^{\tilde{\gamma}''}\in \hat{\mathcal{G}}^\mathrm{om}$, and therefore, by virtue of Lemma~\ref{lemma:no:om:elements:centralizer:x}, $g_{-\sigma''\sigma_0}^{(\iota_2,0)}a^{\tilde{\gamma}''}\in \hat{\mathcal{G}}_\mathrm{co}$. Moreover, by virtue of Corollary~\ref{cor:cor:important:theorem:commutators}, the two generators $g_{-\sigma''\sigma_0}^{(\iota_2,0)}a^{\tilde{\gamma}''}$ and $g_{\sigma_1}^{\gamma_1}$ do not commute. Hence, Definition~\ref{def:transport:set} yields that $g_{\sigma_1}^{\gamma_1}\in \hat{\mathcal{T}}^{(0)}_\mathrm{co}$ and the remaining non-zero commutators $[g_{\sigma_k}^{\gamma_k},g_{\sigma_{k+1}}^{\gamma_{k+1}}]\neq 0$ for $k\in\{1,\ldots,\ell\}$ imply that
            \begin{align*}
                g_{\sigma_{k+1}}^{\gamma_{k+1}}\in \bigcup_{j=0}^k\hat{\mathcal{T}}^{(j)}_\mathrm{co}\qquad\text{ for all }k\in\{1,\ldots,\ell\}.
            \end{align*}
            In particular, it holds that $g_{\sigma'}^{\gamma'}=g_{\sigma_{\ell+1}}^{\gamma_{\ell+1}}\in \hat{\mathcal{T}}^{(j)}_\mathrm{co}$ for some $j\in\{0,1,\ldots,\ell\}$. Moreover, it follows from Lemma~\ref{lem:transport:set:inclusions:under:appending} that $g_\sigma^\gamma\in \hat{\mathcal{T}}^{(0)}$. Thus, the induction hypothesis applied to the fixed pair $(\hat{\mathcal{G}},\mathcal{F})$ shows that $\g$ is infinite-dimensional.

            \item\label{case:core:cotransport-induction-quadratic} $\boldsymbol{g_{\sigma''}^{\gamma''}\in \mathcal{G}^2_\mathrm{co}}$\textbf{.} We again distinguish the cases, where $g_{\sigma''}^{\gamma''}$ is a single-mode-squeezing operator, two-mode-squeezing operator, and a mode-mixing operator.

            \begin{argcases}

            \item\label{case:core:cotransport-induction-single-mode} \textbf{Single-mode squeezing.} If $g_{\sigma''}^{\gamma''}$ is a single-mode-squeezing operator, we may assume without loss of generality that $g_{\sigma''}^{\gamma''}=g_{\sigma''}^{(2\iota_1,0)}$ and $g_{\sigma_0}^{\gamma_0}=g_{\sigma_0}^{(\iota_1,\iota_2)}$ in order for these two elements not to commute (cf. Corollary~\ref{cor:important:theorem:commutators}). Since $g_{\sigma''}^{\gamma''}$ commutes with $g_{\sigma_1}^{\gamma_1}$, while $g_{\sigma_0}^{\gamma_0}$ does not, one can, using the usual reasoning, write without loss of generality $g_{\sigma_1}^{\gamma_1}=g_{\sigma_1}^{(\iota_2,\iota_3)}$. We have already seen that
            \begin{align*}
                [g_{\sigma''}^{\gamma''},g_{\sigma_0}^{\gamma_0}]=[g_{\sigma''}^{(2\iota_1,0)},g_{\sigma_0}^{(\iota_1,\iota_2)}]=2\hat{\epsilon}g_{-\sigma''\sigma_0}^{(\iota_1+\iota_2,0)},
            \end{align*}
            with $\hat{\epsilon}\in\{\pm\}$.
            Hence, $g_{-\sigma''\sigma_0}^{(\iota_1+\iota_2,0)}\in\g \cap\hat{A}_n^2$, and we append this two-mode squeezing generator to $\mathcal{G}$, i.e., we define $\hat{\mathcal{G}}:=\mathcal{G}\cup \{g_{-\sigma''\sigma_0}^{(\iota_1+\iota_2,0)}\}$. The generator $g_{-\sigma''\sigma_0}^{(\iota_1+\iota_2,0)}$ clearly belongs to $\hat{\mathcal{G}}_\mathrm{co}$, and, according to Corollary~\ref{cor:important:theorem:commutators}, does not commute with $g_{\sigma_1}^{\gamma_1}$. As in Case~\ref{case:core:cotransport-induction-optomechanical}, this implies that both
            \begin{align*}
                g_\sigma^\gamma\in \hat{\mathcal{T}}^{(0)},\qquad\text{ and }\qquad g_{\sigma'}^{\gamma'}=g_{\sigma_{\ell+1}}^{\gamma_{\ell+1}}\in \bigcup_{j=0}^\ell \hat{\mathcal{T}}^{(j)}_\mathrm{co}.
            \end{align*}
            It then follows from the induction hypothesis applied to the fixed pair $(\hat{\mathcal{G}},\mathcal{F})$ that $\g$ is infinite-dimensional.

            \item\label{case:core:cotransport-induction-two-mode} \textbf{Two-mode squeezing.} If $g_{\sigma''}^{\gamma''}$ is a two-mode-squeezing operator, one may write without loss of generality $g_{\sigma''}^{\gamma''}=g_{\sigma''}^{(\iota_1+\iota_2,0)}$. Analogously to the reasoning in the preceding case (and the corresponding subcase in the base case), one may write, without loss of generality, $g_{\sigma_1}^{\gamma_1}=g_{\sigma_1}^{(\iota_3,\iota_4)}$ and $g_{\sigma_0}^{\gamma_0}=g_{\sigma_0}^{(\iota_1,\iota_3)}$. We have already computed that
            \begin{align*}
                [g_{\sigma''}^{\gamma''},g_{\sigma_0}^{\gamma_0}]=[g_{\sigma''}^{(\iota_1+\iota_2,0)},g_{\sigma_0}^{(\iota_1,\iota_3)}]=\hat{\epsilon}g_{-\sigma''\sigma_0}^{(\iota_2+\iota_3,0)},
            \end{align*}
            where $\hat{\epsilon}\in\{\pm\}$. Employing the same reasoning as in the preceding subcase (with $g_{\sigma''}^{\gamma''}$ a single-mode-squeezing operator), it follows from the induction hypothesis that $\g$ is infinite-dimensional, since $[g_{-\sigma''\sigma_0}^{(\iota_2+\iota_3,0)},g_{\sigma_1}^{\gamma_1}]\neq0$ and $g_{-\sigma''\sigma_0}^{(\iota_2+\iota_3,0)}\in (\g\cap\hat{A}_n^2)\setminus C_{\hat{A}_n}(\mathcal{F})$.

            \item\label{case:core:cotransport-induction-mode-mixing} \textbf{Mode-mixing.} If $g_{\sigma''}^{\gamma''}$ is a mode-mixing operator, we may choose the mode labeling such that $g_{\sigma''}^{\gamma''}=g_{\sigma''}^{(\iota_1,\iota_2)}$.
            Furthermore, utilizing Lemma~\ref{obvious:lemma:first}, we have $g_+^{\gamma''},g_-^{\gamma''}\in\g\cap \hat{A}_n^2$.
            Using Corollary~\ref{cor:important:theorem:commutators} iteratively, together with the assumptions $[g_{\sigma_{k-1}}^{\gamma_{k-1}},g_{\sigma_k}^{\gamma_k}]\neq 0$ and $[g_{\sigma_k}^{\gamma_{k}},g_{\sigma''}^{\gamma''}]=0$ for all $k\in\{1,\ldots,\ell+1\}$, while $[g_{\sigma_k}^{\gamma_k},g_{\sigma_{k'}}^{\gamma_{k'}}]=0$ for all $k,k'\in\{0,\ldots,\ell+1\}$ with $|k-k'|\neq 1$, we may write $g_{\sigma_k}^{\gamma_k}=g_{\sigma_k}^{(\iota_{k+2},\iota_{k+3})}$. As in Case~\ref{case:core:cotransport-base-mode-mixing}, it follows from Corollary~\ref{cor:centralizer:cond:important:theorem:commutators} that $S^\neq(\gamma'')\cap S^\neq(\gamma_k)=\emptyset$ for $1\leq k\leq\ell+1$. Thus, we may assume without loss of generality that $g_{\sigma_1}^{\gamma_1}=g_{\sigma_1}^{(\iota_3,\iota_4)}$. Since $[g_{\sigma_0}^{\gamma_0},g_{\sigma''}^{\gamma''}]\neq0\neq[g_{\sigma_0}^{\gamma_0},g_{\sigma_1}^{\gamma_1}]$,  Corollary~\ref{cor:important:theorem:commutators} implies that, using a suitable labeling, $g_{\sigma_0}^{\gamma_0}=g_{\sigma_0}^{(\iota_2,\iota_3)}$. For $\ell\geq1$, the element $g_{\sigma_2}^{\gamma_2}$ must now commute with $g_{\sigma_0}^{\gamma_0}$. By virtue of Corollary~\ref{cor:important:theorem:commutators}, one has either $g_{\sigma_0}^{\gamma_0}=g_{\sigma_2}^{\gamma_2}$ or $S^\neq(\gamma_0)\cap S^\neq(\gamma_2)=\emptyset$. The former case would imply that $g_{\sigma_2}^{\gamma_2}\in\mathcal{T}_\mathrm{co}^{(0)}$. However, by construction $g_{\sigma_2}^{\gamma_2}\in \mathcal{T}_\mathrm{co}^{(2)}$ and  the sets $\mathcal{T}_\mathrm{co}^{(k)}$ are pairwise disjoint, i.e., $\mathcal{T}_\mathrm{co}^{(k)}\cap \mathcal{T}_\mathrm{co}^{(k')}=\emptyset$ if $k\neq k'$, so this is impossible. Thus, we are left with the second option, and can assume without loss of generality that $g_{\sigma_2}^{\gamma_2}=g_{\sigma_2}^{(\iota_4,\iota_5)}$. Repeating this logic for the remaining $g_{\sigma_k}^{\gamma_k}$ leads us to writing $g_{\sigma_k}^{\gamma_k}=g_{\sigma_k}^{(\iota_{k+2},\iota_{k+3})}$ for all $k\in\{0,1,\ldots,\ell+1\}$.

            We now observe that for $j<k<p$ one has
            \begin{align*}
                [g_{\sigma'''}^{(\iota_j,\iota_k)},g_{\sigma''''}^{(\iota_k,\iota_p)}]=\hat{\epsilon}g_{-\sigma'''\sigma''''}^{(\iota_j,\iota_p)},
            \end{align*}
            with $\hat{\epsilon}\in\{\pm\}$. Thus, we can start by computing $[g_{\sigma''}^{\gamma''},g_{\sigma_0}^{\gamma_0}]=\hat{\epsilon}_0g_{-\sigma''\sigma_0}^{(\iota_1,\iota_3)}$ and recall that we can choose $\sigma''\in\{\pm\}$. Hence, one has $g_+^{(\iota_1,\iota_3)},g_-^{(\iota_1,\iota_3)}\in \g$. We then proceed to compute iteratively the commutators
            \begin{align*}
                [[g_{\sigma''}^{\gamma''},g_{\sigma_0}^{\gamma_0}],g_{\sigma_1}^{\gamma_1}]&=\hat{\epsilon}_1 g_{\sigma''\sigma_0\sigma_1}^{(\iota_1,\iota_4)},\;&\; &\ldots,\;&\;[\ldots[[[g_{\sigma''}^{\gamma''},g_{\sigma_0}^{\gamma_0}],g_{\sigma_1}^{\gamma_1}],\ldots],g_{\sigma_{\ell+1}}^{\gamma_{\ell+1}}]&=\hat{\epsilon}_{\ell+1}g_{(-1)^{\ell+2}\sigma''\sigma_0\ldots\sigma_{\ell+1}}^{(\iota_1,\iota_{\ell+4})},
            \end{align*}
            for both $\sigma''=+1$ and $\sigma''=-1$. This shows that $$\{g_+^{(\iota_1,\iota_{k+1})},g_-^{(\iota_1,\iota_{k+1})}\,:\,k\in\{1,\ldots,\ell+3\}\}\subseteq\g.$$ We can then continue by computing iteratively the commutators
            \begin{align*}
                [g_{\sigma'''}^{(\iota_1,\iota_{\ell+4})},g_{\sigma''}^{\gamma''}]&=\hat{\epsilon}'_{-1}g_{-\sigma''\sigma'''}^{(\iota_2,\iota_{\ell+4})},\;&\;[[g_{\sigma'''}^{(\iota_1,\iota_{\ell+4})},g_{\sigma''}^{\gamma''}],g_{\sigma_0}^{\gamma_0}]&=\hat{\epsilon}'_0g_{\sigma''\sigma'''\sigma_0}^{(\iota_3,\iota_{\ell+4})},\\
                &\ldots,\;&\;[\ldots[[[g_{\sigma'''}^{(\iota_1,\iota_{\ell+4})},g_{\sigma''}^{\gamma''}],g_{\sigma_0}^{\gamma_0}],\ldots],g_{\sigma_\ell}^{\gamma_\ell}]&=\hat{\epsilon}'_\ell g_{(-1)^\ell \sigma''\sigma'''\sigma_0\ldots\sigma_\ell}^{(\iota_{\ell+3},\iota_{\ell+4})},
            \end{align*}
            for all possible choices of $\sigma'',\sigma'''\in\{\pm\}$. For $\ell=0$ each of the two iterations ends at the double commutator already displayed. This shows that $g_{+}^{\gamma_{\ell+1}},g_-^{\gamma_{\ell+1}}\in \g$.
            Since $[g_\sigma^\gamma, g_{\sigma_{\ell+1}}^{\gamma_{\ell+1}}]\neq 0$, the two mode-mixing generators $g_\sigma^\gamma$  and $g_{\sigma_{\ell+1}}^{\gamma_{\ell+1}}$ have the same pair of modes or exactly one mode in common, i.e., $2\geq|S^\neq(\gamma)\cap S^\neq(\gamma_{\ell+1})|\geq 1$. By virtue of Equation~\eqref{eqn:commutator:A2:elements} and Lemma~\ref{obvious:lemma:first}, we find that
            \begin{align*}
                [[g_+^{\gamma_{\ell+1}},g_-^{\gamma_{\ell+1}}],g_\sigma^\gamma]&=2\sigma\left(\x{\iota_{\ell+3}}{\gamma}-\x{\iota_{\ell+4}}{\gamma}\right)g_{-\sigma}^\gamma.
            \end{align*}
            The prefactor is non-zero, irrespective of the choice of $\sigma$. Hence, $g_+^\gamma, g_-^\gamma\in \g$. The original $g_{\hat{\sigma}}^{\hat{\gamma}}\in \mathcal{G}_\mathcal{F}^\perp$ satisfies $[g_\sigma^\gamma, g_{\hat{\sigma}}^{\hat{\gamma}}]\neq 0$. By virtue of Corollary~\ref{cor:lemma:infinite:algbera:A2:A:perp},  $\g$ therefore contains an infinite-dimensional subalgebra and is consequently itself also infinite-dimensional.
            \end{argcases}
        \end{argcases}
        This concludes Case~\ref{case:core:cotransport-induction-mode-mixing} and completes Cases~\ref{case:core:cotransport-induction-quadratic} and~\ref{case:core:base-cotransport}.
    \end{argcases}
    \argmarker{Conclusion of the base case.} Note that, by virtue of Lemma~\ref{obvious:lemma:first} and Definitions~\ref{definition:vector:spaces:A} and~\ref{definition:elements:a0}, one has $\mathcal{G}^=\cup\mathcal{F}\subseteq \mathcal{G}_\mathcal{F}'$ and, by assumption, $\mathcal{G}^0=\mathcal{G}^1=\emptyset$. Thus, none of these elements needed to be considered in the above analysis.

    \argpart{Induction step} Assume that whenever $g_{\sigma}^{\gamma}\in\mathcal{T}^{(j)}$ for some $0\leq j\leq k$, and $g_\sigma^\gamma$ fails to commute with a generator in $\mathcal{G}_\mathrm{co}\cup\mathcal{T}_\mathrm{co}(\mathcal{G}_\mathcal{F}^2)$, the Lie algebra $\g$ is infinite-dimensional. Let therefore $g_\sigma^\gamma=:g_{\sigma_{k+1}}^{\gamma_{k+1}}\in \mathcal{T}^{(k+1)}$ be from the next transport set. We first consider $k>0$ and treat $k=0$ separately below. By construction of the sets $\mathcal{T}^{(j)}$, for every and all $j\in\{0,1,\ldots,k\}$ there exists a generator $g_{\sigma_j}^{\gamma_j}\in \mathcal{T}^{(j)}$ such that $[g_{\sigma_{j+1}}^{\gamma_{j+1}},g_{\sigma_j}^{\gamma_j}]\neq 0$. Moreover, one has $[g_{\sigma_j}^{\gamma_j},g_{\sigma_{j'}}^{\gamma_{j'}}]=0$ for all $j,j'\in\{0,1,\ldots,k+1\}$ with $|j-j'|\neq 1$. Also, by construction, one has $g_{\sigma_{j+1}}^{\gamma_{j+1}}\in C_{\mathcal{T}(\mathcal{G}_\mathcal{F}^2)}(\mathcal{G}_\mathcal{F}^\perp)$ for all $j\in\{0,1,\ldots,k\}$, while for $g_{\sigma_0}^{\gamma_0}$ there exists at least one generator $g_{\hat{\sigma}}^{\hat{\gamma}}\in \mathcal{G}_\mathcal{F}^\perp$, such that $[g_{\sigma_0}^{\gamma_0},g_{\hat{\sigma}}^{\hat{\gamma}}]\neq 0$. Due to Corollary~\ref{cor:important:theorem:commutators}, one has $S^\neq(\gamma_0)\cap (S^\neq(\hat{\gamma})\cup S^=(\hat{\gamma}))\neq \emptyset$, while, by virtue of Proposition~\ref{prop:yyyyy2},  $S^\neq(\gamma_{j+1})\subseteq S^0(\hat{\gamma})$ for all $j\in\{0,1,\ldots,k\}$, otherwise $\g$ would already be infinite-dimensional. We may now choose, without loss of generality, a mode labeling such that $g_{\sigma_0}^{\gamma_0}=g_{\sigma_0}^{(\iota_1,\iota_2)}$. By virtue of Corollary~\ref{cor:important:theorem:commutators}, one must then have $S^\neq(\gamma_1)\cap S^\neq(\gamma_0)\neq \emptyset$. However, to satisfy $S^\neq(\gamma_1)\subseteq S^0(\hat{\gamma})$, one must have $|S^\neq(\gamma_0)\cap S^\neq(\gamma_1)|=1$, and we may therefore assume without loss of generality that  $g_{\sigma_1}^{\gamma_1}=g_{\sigma_1}^{(\iota_2,\iota_3)}$. Next, we can consider the generator $g_{\sigma_2}^{\gamma_2}$. This generator must commute with $g_{\sigma_0}^{\gamma_0}$ but cannot commute with $g_{\sigma_1}^{\gamma_1}$. Thus, by virtue of Corollary~\ref{cor:important:theorem:commutators}, there are two possibilities: either $g_{\sigma_2}^{\gamma_2}=g_{\sigma_0}^{\gamma_0}$, or $S^\neq(\gamma_2)\cap S^\neq (\gamma_0)=\emptyset$. The former option is clearly impossible, as it would imply that $g_{\sigma_2}^{\gamma_2}\in \mathcal{T}^{(0)}$, whereas by construction $g_{\sigma_2}^{\gamma_2}\in \mathcal{T}^{(2)}$. Since the sets $\mathcal{T}^{(k)}$ are pairwise disjoint by construction, this is impossible, and we are left with the second option. Thus, we may assume without loss of generality that $g_{\sigma_2}^{\gamma_2}=g_{\sigma_2}^{(\iota_3,\iota_4)}$. Clearly, we can repeat this reasoning for the remaining $g_{\sigma_j}^{\gamma_j}$ and write $g_{\sigma_j}^{\gamma_j}=g_{\sigma_j}^{(\iota_{j+1},\iota_{j+2})}$ for all $j\in\{0,1,\ldots,k+1\}$. Furthermore, $g_{\sigma_{k+1}}^{\gamma_{k+1}}$ does not commute with some $g_{\sigma'}^{\gamma'}\in\mathcal{G}_\mathrm{co}\cup \mathcal{T}_\mathrm{co}(\mathcal{G}_\mathcal{F}^2)$. We can assume, without loss of generality that $[g_{\sigma_j}^{\gamma_j},g_{\sigma'}^{\gamma'}]=0$ for all $j\in\{0,1,\ldots,k\}$, otherwise $\g$ would already be infinite-dimensional by the induction hypothesis. By virtue of Corollary~\ref{cor:important:theorem:commutators}, one must have $S^\neq(\gamma_{k+1})\cap (S^=(\gamma')\cup S^\neq (\gamma'))\neq\emptyset$. If $|S^\neq(\gamma_{k+1})\cap (S^=(\gamma')\cup S^\neq (\gamma'))|=2$, then it would follow that $S^\neq(\gamma_{k})\cap (S^=(\gamma')\cup S^\neq (\gamma'))\neq \emptyset$. Thus, by virtue of Theorem~\ref{important:theorem:commutators}, in order for $g_{\sigma_k}^{\gamma_k}$ to commute with $g_{\sigma'}^{\gamma'}$, one would need $g_{\sigma'}^{\gamma'}=g_{\sigma_k}^{\gamma_k}a^{\tilde{\gamma}'}$ for a suitable $\tilde{\gamma}'\in\N_=^{2n}$. If $\tilde{\gamma}'\neq 0$, then by virtue of Definition~\ref{definition:vector:spaces:A} one would have that $g_{\sigma'}^{\gamma'}\in\hat{A}_n^\perp$. However, since $g_{\sigma'}^{\gamma'}\in\mathcal{G}_\mathrm{co}\cup \mathcal{T}_\mathrm{co}(\mathcal{G}_\mathcal{F}^2)$ and $\mathcal{T}_\mathrm{co}(\mathcal{G}_\mathcal{F}^2)\subseteq\hat{A}_n^2$, this would imply $g_{\sigma'}^{\gamma'}\in \mathcal{G}_\mathrm{co}^\perp\neq\emptyset$. We have already shown that violating this condition (condition~\conditionref{cond:core:no-perpendicular}) leads to an infinite-dimensional Lie algebra $\g$. If instead $\tilde{\gamma}'=0$, one would have $g_{\sigma_k}^{\gamma_k}=g_{\sigma'}^{\gamma'}\in \mathcal{G}_\mathrm{co}\cup \mathcal{T}_\mathrm{co}(\mathcal{G}_\mathcal{F}^2)$. However, since $g_{\sigma_{k-1}}^{\gamma_{k-1}}$ does not commute with $g_{\sigma_k}^{\gamma_k}$, it would then follow from the induction hypothesis that $\g$ is infinite-dimensional. Hence, one must have that $|S^\neq(\gamma_{k+1})\cap (S^\neq(\gamma')\cup S^=(\gamma'))|=1$ and, by virtue of the same reasoning, also $S^\neq(\gamma_{k})\cap (S^\neq(\gamma')\cup S^=(\gamma'))=\emptyset$. Consequently, $S^\neq(\gamma_{k+1})\cap (S^\neq(\gamma')\cup S^=(\gamma'))=\{k+3\}$, while $\{k+1,k+2\}\subseteq S^0(\gamma')$. We now compute
    \begin{align*}
        [g_{\sigma_k}^{\gamma_k},g_{\sigma_{k+1}}^{\gamma_{k+1}}]=[g_{\sigma_k}^{(\iota_{k+1},\iota_{k+2})},g_{\sigma_{k+1}}^{(\iota_{k+2},\iota_{k+3})}]=\hat{\epsilon}g_{-\sigma_k\sigma_{k+1}}^{(\iota_{k+1},\iota_{k+3})},
    \end{align*}
    where $\hat{\epsilon}\in\{\pm\}$. By virtue of Corollary~\ref{cor:important:theorem:commutators}, the elements $g_{-\sigma_k\sigma_{k+1}}^{(\iota_{k+1},\iota_{k+3})}$ and $g_{\sigma'}^{\gamma'}$ do not commute.
    Since $g_{-\sigma_k\sigma_{k+1}}^{(\iota_{k+1},\iota_{k+3})}\in\g\cap\hat{A}_n^2$, we may append this generator to $\mathcal{G}$, obtaining $\hat{\mathcal{G}}:=\mathcal{G}\cup\{g_{-\sigma_k\sigma_{k+1}}^{(\iota_{k+1},\iota_{k+3})}\}$.
    Utilizing Lemma~\ref{obvious:lemma:first}, one must clearly have, for the components of the free Hamiltonians $X^{(\ell)}$, that $x_{k+1}^{(\ell)}=x_{k+2}^{(\ell)}=x_{k+3}^{(\ell)}$ for all $\ell\in \mathcal{L}$ in order for $g_{\sigma_k}^{\gamma_k},g_{\sigma_{k+1}}^{\gamma_{k+1}}\in \mathcal{G}_\mathcal{F}$ to hold. Thus, one has $g_{-\sigma_k\sigma_{k+1}}^{(\iota_{k+1},\iota_{k+3})}\in\hat{\mathcal{G}}_\mathcal{F}^2$.
    For $k>0$, Lemma~\ref{lem:transport:set:inclusions:under:appending} implies that $g_{\sigma_{k-1}}^{\gamma_{k-1}}\in\bigcup_{j=0}^{k-1}\hat{\mathcal{T}}^{(j)}$.
    Since clearly also $[g_{-\sigma_k\sigma_{k+1}}^{(\iota_{k+1},\iota_{k+3})},g_{\sigma_{k-1}}^{\gamma_{k-1}}]\neq 0$, Definition~\ref{def:transport:set} implies that $g_{-\sigma_k\sigma_{k+1}}^{(\iota_{k+1},\iota_{k+3})}\in \hat{\mathcal{T}}^{(j)}$ for some $j\in\{0,1,\ldots,k\}$. Moreover, Lemma~\ref{lem:transport:set:inclusions:under:appending} ensures that $g_{\sigma'}^{\gamma'}\in\hat{\mathcal{G}}_\mathrm{co}\cup\hat{\mathcal{T}}_\mathrm{co}(\hat{\mathcal{G}}_\mathcal{F}^2)$. It then follows from the induction hypothesis for the fixed pair $(\hat{\mathcal{G}},\mathcal{F})$, with transport index at most $k$, that $\g$ is infinite-dimensional.

    The preceding argument clearly only works for $k>0$, since otherwise $g_{\sigma_{k-1}}^{\gamma_{k-1}}$ would be ill-defined. Let us therefore now consider the case $k=0$, i.e., $k+1=1$. By virtue of the same argument as before, we may without loss of generality impose $g_{\sigma_0}^{\gamma_0}=g_{\sigma_0}^{(\iota_1,\iota_2)}$. In order for $g_{\sigma_1}^{\gamma_1}$ and $g_{\sigma_0}^{\gamma_0}$ not to commute, Corollary~\ref{cor:important:theorem:commutators}  requires that $S^\neq(\gamma_0)\cap S^\neq(\gamma_1)\neq\emptyset$. There are now two options for $[g_{\sigma_0}^{\gamma_0},g_{\sigma_1}^{\gamma_1}]\neq0$: either $\gamma_0=\gamma_1$, or $|S^\neq(\gamma_0)\cap S^\neq(\gamma_1)|=1$. In the former case,  Corollary~\ref{cor:important:theorem:commutators} implies that $g_{\sigma_1}^{\gamma_1}=g_{-\sigma_0}^{\gamma_0}$. However, since $g_{\sigma_0}^{\gamma_0}$ does not commute with some element $g_{\hat{\sigma}}^{\hat{\gamma}}\in\mathcal{G}_\mathcal{F}^\perp$, it follows from Corollary~\ref{cor:lemma:infinite:algbera:A2:A:perp} that $\g$ is infinite-dimensional. Thus, we can assume without loss of generality that $|S^\neq(\gamma_0)\cap S^\neq(\gamma_1)|=1$ and can consequently, by appropriate mode labeling, write $g_{\sigma_1}^{\gamma_1}=g_{\sigma_1}^{(\iota_2,\iota_3)}$.
    Now denote by $g_{\hat{\sigma}}^{\hat{\gamma}}$ the element from $\mathcal{G}_\mathcal{F}^\perp$ that does not commute with $g_{\sigma_0}^{\gamma_0}$ but commutes with $g_{\sigma_1}^{\gamma_1}$. By virtue of Theorem~\ref{important:theorem:commutators}, there are now two possibilities for the condition $[g_{\sigma_1}^{\gamma_1},g_{\hat{\sigma}}^{\hat{\gamma}}]=0$ to hold: either \proofbranchanchor{a}\label{case:core:transport-commutation-a}(a) $g_{\sigma_1}^{\gamma_1}$ is of the form such that $g_{\hat{\sigma}}^{\hat{\gamma}}=g_{\sigma_1}^{\gamma_1}a^{\tilde{\gamma}}$ for an appropriate $\tilde{\gamma}\in\N_=^{2n}$, or \proofbranchanchor{b}\label{case:core:transport-commutation-b}(b) $S^\neq(\gamma_1)\cap (S^\neq(\hat{\gamma})\cup S^=(\hat{\gamma}))=\emptyset$. Let us first consider alternative~(\ref{case:core:transport-commutation-a}). Here, Definition~\ref{definition:vector:spaces:A} implies that $\tilde{\gamma}\neq 0$. Then, by virtue of Proposition~\ref{prop:yyyyy3}, the Lie algebra $\g$ would be infinite-dimensional. Thus, we are left with alternative~(\ref{case:core:transport-commutation-b}), in which $S^\neq(\gamma_1)\subseteq S^0(\hat{\gamma})$. We must further assume that $g_{\sigma_1}^{\gamma_1}$ does not commute with some element $g_{\sigma'}^{\gamma'}\in\mathcal{G}_\mathrm{co}\cup \mathcal{T}_\mathrm{co}(\mathcal{G}_\mathcal{F}^2)$. We may assume that $g_{\sigma'}^{\gamma'}$ commutes with $g_{\sigma_0}^{\gamma_0}$, otherwise, $\g$ would already be infinite-dimensional by the base case. Except for Case~\ref{case:core:transport-identical} below, we may also assume $[g_{\sigma'}^{\gamma'},g_{\hat\sigma}^{\hat\gamma}]=0$. Otherwise, condition~\conditionref{cond:core:nonlinear-centralizing} fails for $g_{\sigma'}^{\gamma'}\in\mathcal{G}_{\mathrm{co}}$, while a co-transport mixer would belong to $\mathcal{T}^{(0)}$ and the base case would apply to it and its non-commuting predecessor. We now consider the following cases:
    \begin{argcases}
        \item\label{case:core:transport-identical} $\boldsymbol{g_{\sigma'}^{\gamma'}=g_{\sigma_0}^{\gamma_0}}$\textbf{.} Then $[g_{\sigma'}^{\gamma'},g_{\hat{\sigma}}^{\hat{\gamma}}]\neq0$, and consequently $g_{\sigma'}^{\gamma'}\in\mathcal{T}^{(0)}$. However, since we assume that $g_{\sigma'}^{\gamma'}\in\mathcal{G}_\mathrm{co}\cup\mathcal{T}_\mathrm{co}(\mathcal{G}_\mathcal{F}^2)$ and $g_{\sigma_0}^{\gamma_0}\in\mathcal{T}^{(0)}\subseteq\mathcal{T}(\mathcal{G}_\mathcal{F}^2)$, one must have $g_{\sigma'}^{\gamma'}\in\mathcal{T}_\mathrm{co}(\mathcal{G}_\mathcal{F}^2)$. By construction, there now exists a generator $g_{\sigma''}^{\gamma''}\in\mathcal{G}_\mathrm{co}\cup\mathcal{T}_\mathrm{co}(\mathcal{G}_\mathcal{F}^2)$ such that $[g_{\sigma'}^{\gamma'},g_{\sigma''}^{\gamma''}]\neq0$. Thus, we are in the base case, where we have already shown that $\g$ is infinite-dimensional.

        \item\label{case:core:transport-diagonal-factor} $\boldsymbol{g_{\sigma'}^{\gamma'}=g_{\sigma_0}^{\gamma_0}a^{\tilde{\gamma}}}$ \textbf{with} $\boldsymbol{\tilde{\gamma}\neq 0}$\textbf{.} Then, by virtue of Definition~\ref{definition:vector:spaces:A}, $g_{\sigma'}^{\gamma'}\in \mathcal{G}_\mathrm{co}$, since $g_{\sigma'}^{\gamma'}\in\mathcal{G}_\mathrm{co}\cup\mathcal{T}_\mathrm{co}(\mathcal{G}_\mathcal{F}^2)$, $\mathcal{T}_\mathrm{co}(\mathcal{G}_\mathcal{F}^2)\subseteq\hat{A}_n^2$, and $\deg(g_{\sigma'}^{\gamma'})=2+|\tilde{\gamma}|\geq 3$. However, one has $g_{\sigma_0}^{\gamma_0}\in\mathcal{G}_\mathcal{F}^2$ and consequently $0=\x{\vec{X}^{(\ell)}}{\gamma_0}=\x{\vec{X}^{(\ell)}}{\gamma_0+\tilde{\gamma}}=\x{\vec{X}^{(\ell)}}{\gamma'}$ for all $\ell\in\mathcal{L}$, where we employed Proposition~\ref{important:chi:map:proposition} to obtain the second equality. But then, according to Lemma~\ref{obvious:lemma:first}, one has $g_{\sigma'}^{\gamma'}\in C_{\hat{A}_n}(\mathcal{F})$, which leads to a contradiction, since this would imply $g_{\sigma'}^{\gamma'}\notin\mathcal{G}_\mathrm{co}$.

        \item\label{case:core:transport-disjoint-support} $\boldsymbol{g_{\sigma'}^{\gamma'}=g_{\sigma'}^{\gamma^\neq{}'}a^{\tilde{\gamma}'}}$ \textbf{and} $\boldsymbol{g_{\hat{\sigma}}^{\hat{\gamma}}=g_{\sigma'}^{\gamma^\neq{}'}a^{\tilde{\gamma}}}$\textbf{.} Employing Proposition~\ref{important:chi:map:proposition} and recalling that $g_{\hat{\sigma}}^{\hat{\gamma}}\in\mathcal{G}_\mathcal{F}^\perp$, one has $0=\x{\vec{X}^{(\ell)}}{\hat{\gamma}}=\x{\vec{X}^{(\ell)}}{\gamma^\neq{}'}=\x{\vec{X}^{(\ell)}}{\gamma'}$ for all $\ell\in\mathcal{L}$. Thus, by virtue of Lemma~\ref{obvious:lemma:first}, one has $g_{\sigma'}^{\gamma'}\in\mathcal{G}_\mathcal{F}$. Since $g_{\sigma'}^{\gamma'}\in\mathcal{G}_\mathrm{co}\cup\mathcal{T}_\mathrm{co}(\mathcal{G}_\mathcal{F}^2)$, one must have $g_{\sigma'}^{\gamma'}\in\mathcal{G}_\mathcal{F}^2$ and $\tilde{\gamma}'=0$. Without loss of generality, we may assume $g_{\sigma'}^{\gamma'}\neq g_{\sigma_0}^{\gamma_0}$, as this case is already covered in the preceding discussion. By virtue of Theorem~\ref{important:theorem:commutators}, one must consequently have $S^\neq(\gamma')\cap S^\neq(\gamma_0)=\emptyset$ in order to satisfy $[g_{\sigma'}^{\gamma'},g_{\sigma_0}^{\gamma_0}]=0$. To obey $[g_{\sigma'}^{\gamma'},g_{\sigma_1}^{\gamma_1}]\neq 0$, one can consequently choose a mode labeling such that, without loss of generality, $g_{\sigma'}^{\gamma'}=g_{\sigma'}^{(\iota_3,\iota_4)}$.
        But then, by virtue of Corollary~\ref{cor:important:theorem:commutators}, one has $[g_{\sigma_1}^{\gamma_1},g_{\hat{\sigma}}^{\hat{\gamma}}]\neq0\neq [g_{\sigma_1}^{\gamma_1},g_{\sigma'}^{\gamma'}]$, so we are again in the base case, now  with $g_{\sigma_1}^{\gamma_1}$ instead of $g_{\sigma_0}^{\gamma_0}$. This therefore leads to an infinite-dimensional Lie algebra $\g$.

    \end{argcases}
    \argmarker{Combining the cases.} This analysis allows us, using Theorem~\ref{important:theorem:commutators}, to assume that $S^\neq(\gamma')\subseteq S^0(\hat{\gamma})\cap S^0(\gamma_0)$ and $S^\neq(\hat{\gamma})\cup S^\neq(\gamma_0)\subseteq S^0(\gamma')$. We now again consider the possible cases for $g_{\sigma'}^{\gamma'}$ separately:
    \begin{argcases}
        \item\label{case:core:transport-perpendicular} $\boldsymbol{g_{\sigma'}^{\gamma'}\in \mathcal{G}_\mathrm{co}^\perp}$\textbf{.} This would violate condition~\conditionref{cond:core:no-perpendicular}, for which we have already shown that $\g$ is infinite-dimensional.

        \item\label{case:core:transport-optomechanical} $\boldsymbol{g_{\sigma'}^{\gamma'}\in\mathcal{G}^\mathrm{om}}$\textbf{.} As discussed before, we may assume that $g_{\sigma'}^{\gamma'}=g_{\sigma'}^{(\iota_3,0)}a^{\tilde{\gamma}'}$, where $\tilde{\alpha}_2'=\tilde{\alpha}_3'=0$. Moreover, due to the condition $S^\neq(\hat{\gamma})\cup S^\neq(\gamma_0)\subseteq S^0(\gamma')$, one also has $\tilde{\alpha}_1'=0$. We have seen that

        \begin{align*}
            [g_{\sigma_1}^{\gamma_1},g_{\sigma'}^{\gamma'}]=[g_{\sigma_1}^{(\iota_2,\iota_3)},g_{\sigma'}^{(\iota_3,0)}a^{\tilde{\gamma}'}]=\hat{\epsilon}g_{-\sigma_1\sigma'}^{(\iota_2,0)}a^{\tilde{\gamma}'}.
        \end{align*}
        Analogous to the previous cases (the subcase $g_{\sigma'}^{\gamma'}\in\mathcal{G}^\mathrm{om}$ in the base case, i.e., Case~\ref{case:core:base-optomechanical}), we append $g_{-\sigma_1\sigma'}^{(\iota_2,0)}a^{\tilde{\gamma}'}$ to $\mathcal{G}$, obtaining $\hat{\mathcal{G}}:=\mathcal{G}\cup \{g_{-\sigma_1\sigma'}^{(\iota_2,0)}a^{\tilde{\gamma}'}\}$. By virtue of Lemma~\ref{lemma:no:om:elements:centralizer:x}, the appended generator belongs to $\hat{\mathcal{G}}_\mathrm{co}^\mathrm{om}$, while Lemma~\ref{lem:transport:set:inclusions:under:appending} implies that $g_{\sigma_0}^{\gamma_0}\in \hat{\mathcal{T}}^{(0)}$.  However, by virtue of Corollary~\ref{cor:cor:important:theorem:commutators}, $[g_{-\sigma_1\sigma'}^{(\iota_2,0)}a^{\tilde{\gamma}'},g_{\sigma_0}^{\gamma_0}]\neq 0$. Thus, $\g$ is infinite-dimensional by virtue of Case~\ref{case:core:base-optomechanical}, applied to the fixed pair $(\hat{\mathcal{G}},\mathcal{F})$.

        \item\label{case:core:transport-quadratic} $\boldsymbol{g_{\sigma'}^{\gamma'}\in\mathcal{G}_\mathrm{co}^2}$\textbf{.} As before, we distinguish the three subcases that $g_{\sigma'}^{\gamma'}$ is a single-mode-squeezing operator, a two-mode-squeezing operator, or a mode-mixing operator.

        \begin{argcases}

        \item\label{case:core:transport-single-mode} \textbf{Single-mode squeezing.} If $g_{\sigma'}^{\gamma'}$ is a single-mode squeezer, one  has, by the usual reasoning, $g_{\sigma'}^{\gamma'}=g_{\sigma'}^{(2\iota_3,0)}$. We have shown that
        \begin{align*}
            [g_{\sigma_1}^{\gamma_1},g_{\sigma'}^{\gamma'}]=[g_{\sigma_1}^{(\iota_2,\iota_3)},g_{\sigma'}^{(2\iota_3,0)}]=2\hat{\epsilon}g_{-\sigma_1\sigma'}^{(\iota_2+\iota_3,0)},
        \end{align*}
        where $\hat{\epsilon}\in\{\pm\}$.
        As discussed before, we append $g_{-\sigma_1\sigma'}^{(\iota_2+\iota_3,0)}\in\g\cap\hat{A}_n^2$ to $\mathcal{G}$, obtaining $\hat{\mathcal{G}}$. This two-mode squeezing generator clearly belongs to $\hat{\mathcal{G}}_\mathrm{co}^2$, and Lemma~\ref{lem:transport:set:inclusions:under:appending} yields $g_{\sigma_0}^{\gamma_0}\in \hat{\mathcal{T}}^{(0)}$. However, by virtue of Corollary~\ref{cor:important:theorem:commutators}, $[g_{-\sigma_1\sigma'}^{(\iota_2+\iota_3,0)},g_{\sigma_0}^{\gamma_0}]\neq 0$. Thus, it follows from Case~\ref{case:core:base-two-mode}, applied to the fixed pair $(\hat{\mathcal{G}},\mathcal{F})$, that $\g$ is infinite-dimensional.

        \item\label{case:core:transport-two-mode} \textbf{Two-mode squeezing.} If $g_{\sigma'}^{\gamma'}$ is a two-mode-squeezing operator, we may write, by the previously stated assumptions, that $g_{\sigma'}^{\gamma'}=g_{\sigma'}^{(\iota_3+\iota_4,0)}$. Again, one has
        \begin{align*}
            [g_{\sigma_1}^{\gamma_1},g_{\sigma'}^{\gamma'}]=[g_{\sigma_1}^{(\iota_2,\iota_3)},g_{\sigma'}^{(\iota_3+\iota_4,0)}]=\hat{\epsilon}g_{-\sigma_1\sigma'}^{(\iota_2+\iota_4,0)},
        \end{align*}
        where $\hat{\epsilon}\in\{\pm\}$.
        Thus, as before, we append $g_{-\sigma_1\sigma'}^{(\iota_2+\iota_4,0)}$ to $\mathcal{G}$ to obtain $\hat{\mathcal{G}}$. This two-mode squeezing generator belongs to $\hat{\mathcal{G}}_\mathrm{co}^2$, and Lemma~\ref{lem:transport:set:inclusions:under:appending} yields $g_{\sigma_0}^{\gamma_0}\in \hat{\mathcal{T}}^{(0)}$. Since, by virtue of Corollary~\ref{cor:important:theorem:commutators}, $[g_{-\sigma_1\sigma'}^{(\iota_2+\iota_4,0)},g_{\sigma_0}^{\gamma_0}]\neq 0$, it follows from Case~\ref{case:core:base-two-mode} applied to the fixed pair $(\hat{\mathcal{G}},\mathcal{F})$, that $\g$ is infinite-dimensional.

        \item\label{case:core:transport-mode-mixing} \textbf{Mode-mixing.} If $g_{\sigma'}^{\gamma'}$ is a mode-mixing operator, we can write, by the initial assumption and without loss of generality, $g_{\sigma'}^{\gamma'}=g_{\sigma'}^{(\iota_3,\iota_4)}$. Moreover, by virtue of Lemmata~\ref{lemma:no:om:elements:centralizer:x} and~\ref{obvious:lemma:first}, we have $g_+^{\gamma'},g_-^{\gamma'}\in \g$, since $g_{\sigma'}^{\gamma'}\in\mathcal{G}_\mathrm{co}$. We may now compute
        \begin{align*}
            [[[[g_{+}^{\gamma'},g_{\sigma_1}^{\gamma_1}],g_{\sigma_0}^{\gamma_0}],g_{-}^{\gamma'}],g_{\sigma_1}^{\gamma_1}]=\hat{\epsilon}g_{-\sigma_0}^{\gamma_0},
        \end{align*}
        where $\hat{\epsilon}\in\{\pm\}$. By virtue of Corollary~\ref{cor:lemma:infinite:algbera:A2:A:perp}, it follows that $\g$ is infinite-dimensional, since now $g_+^{\gamma_0},g_-^{\gamma_0}\in\g$, where $g_{\sigma_0}^{\gamma_0}$ does not commute with some $g_{\hat{\sigma}}^{\hat{\gamma}}\in\mathcal{G}_\mathcal{F}^\perp$.
        \end{argcases}
        \item\label{case:core:transport-cotransport} $\boldsymbol{g_{\sigma'}^{\gamma'}\in\mathcal{T}_\mathrm{co}(\mathcal{G}_\mathcal{F}^2)}$\textbf{.} In this case, we may, assume, as before and without loss of generality, that $g_{\sigma'}^{\gamma'}=g_{\sigma'}^{(\iota_3,\iota_4)}$. One has
        \begin{align*}
            [g_{\sigma_1}^{\gamma_1},g_{\sigma'}^{\gamma'}]=[g_{\sigma_1}^{(\iota_2,\iota_3)},g_{\sigma'}^{(\iota_3,\iota_4)}]=\hat{\epsilon}g_{-\sigma_1\sigma'}^{(\iota_2,\iota_4)}\in\g,
        \end{align*}
        with $\hat{\epsilon}\in\{\pm\}$. Similar to before, we append $g_{-\sigma_1\sigma'}^{(\iota_2,\iota_4)}$ to $\mathcal{G}$, obtaining $\hat{\mathcal{G}}$. Since both operands $g_{\sigma_1}^{\gamma_1}$ and $g_{\sigma'}^{\gamma'}$ belong to the centralizer $C_{\hat{A}_n}(\mathcal{F})$, which is a Lie algebra, it follows that $g_{-\sigma_1\sigma'}^{(\iota_2,\iota_4)}\in C_{\hat{A}_n}(\mathcal{F})$, and therefore $g_{-\sigma_1\sigma'}^{(\iota_2,\iota_4)}\in \hat{\mathcal{G}}_\mathcal{F}^2$. By virtue of Lemma~\ref{lem:transport:set:inclusions:under:appending}, $g_{\sigma_0}^{\gamma_0}\in \hat{\mathcal{T}}^{(0)}$ and $g_{\sigma'}^{\gamma'}\in \mathcal{T}_\mathrm{co}(\hat{\mathcal{G}}_\mathcal{F}^2)$. By virtue of Corollary~\ref{cor:important:theorem:commutators}, one has $[g_{-\sigma_1\sigma'}^{(\iota_2,\iota_4)},g_{\sigma_0}^{\gamma_0}]\neq0\neq[g_{-\sigma_1\sigma'}^{(\iota_2,\iota_4)},g_{\sigma'}^{\gamma'}]$. The second bracket and Definition~\ref{def:transport:set} imply that $g_{-\sigma_1\sigma'}^{(\iota_2,\iota_4)}\in \mathcal{T}_\mathrm{co}(\hat{\mathcal{G}}_\mathcal{F}^2)$. It then follows from the Case~\ref{case:core:base-cotransport}, applied to the fixed pair $(\hat{\mathcal{G}},\mathcal{F})$ that $\g$ is infinite-dimensional, since $g_{-\sigma_1\sigma'}^{(\iota_2,\iota_4)}$ does not commute with $g_{\sigma_0}^{\gamma_0}$.
    \end{argcases}
    \argmarker{Conclusion of the induction step.} This concludes the inductive argument for the case $k+1=1$.

    \conditionitem{cond:core:quadratic-optomechanical}\label{case:core:negate-iv} We now assume that condition~\conditionref{cond:core:quadratic-optomechanical} does not hold, i.e., $[\mathcal{G}^2,\mathcal{G}^\mathrm{om}]\not\subseteq\hat{A}_n^\mathrm{om}$. By virtue of Proposition~\ref{consideration:04}, this is equivalent to the condition that $\Smax{\neq}{\mathcal{G}^2}\cap\Smax{=}{\mathcal{G}^\mathrm{om}}\neq\emptyset$. It then follows from Lemma~\ref{lem:g:infinite:dim:2:om:condition} that $\g$ contains an infinite-dimensional Lie subalgebra, which in turn forces $\g$ itself to be infinite-dimensional.

    \conditionitem{cond:core:optomechanical-bracket}\label{case:core:negate-v} Finally, we assume that condition~\conditionref{cond:core:optomechanical-bracket} does not hold. By virtue of Proposition~\ref{consideration:03}, this is equivalent to $\Smax{\neq}{\mathcal{G}^\mathrm{om}}\cap\Smax{=}{\mathcal{G}^\mathrm{om}}\neq\emptyset$. Hence, by virtue of Lemma~\ref{lem:om-pair-infinite}, $\g$ contains the infinite-dimensional Lie subalgebra $\lie{\mathcal{F}\cup\mathcal{G}^\mathrm{om}}$ and is therefore infinite-dimensional.

\end{argbranches}
This concludes the proof for the necessary direction. We now proceed to establish the sufficient direction.

\argpart{Proof of the sufficient direction}We now aim to provide a comprehensive proof of the sufficient direction. That is, we assume that conditions~\conditionref{cond:core:centralizer-finite}--\conditionref{cond:core:optomechanical-bracket} hold, together with the finiteness of $\mathcal{G}'$, and we show that $\g$ is finite dimensional. The idea of this proof is simple: we construct the full Lie algebra by means of linear combinations and commutators and verify that it decomposes into a vector sum of finite-dimensional Lie algebras.

We begin by recalling that we introduced the set $\mathcal{R}(\mathcal{G}_\mathcal{F}^2):=\mathcal{G}_\mathcal{F}^2\setminus(\mathcal{T}(\mathcal{G}_\mathcal{F}^2)\cup \mathcal{T}_\mathrm{co}(\mathcal{G}_\mathcal{F}^2))$ in Definition~\ref{def:transport:set}. By construction, every generator $g_{\sigma}^{\gamma}\in\mathcal{R}(\mathcal{G}_\mathcal{F}^2)$ commutes with every element in $\mathcal{F}\cup \mathcal{G}_\mathrm{co}\cup\mathcal{G}_\mathcal{F}^\perp\cup \mathcal{T}(\mathcal{G}_\mathcal{F}^2)\cup\mathcal{T}_\mathrm{co}(\mathcal{G}_\mathcal{F}^2)$. Moreover, condition~\conditionref{cond:core:centralizer-finite}, enforces that every generator $g_{\sigma}^{\gamma}\in\mathcal{R}(\mathcal{G}_\mathcal{F}^2)$ commutes with every element $g_+^{\tilde{\gamma}}\in\mathcal{G}_\mathcal{F}^=$, otherwise $\g_{\mathcal{G}_\mathcal{F}}$ would, according to Lemma~\ref{lem:non:com:A:equal:and:1:2:om} contain an infinite-dimensional subalgebra, which is clearly impossible. Thus, the set $\mathcal{R}(\mathcal{G}_\mathcal{F}^2)$ is self-centralizing under its complement, i.e., $$C_{\mathcal{R}(\mathcal{G}_\mathcal{F}^2)}(\mathcal{G}'\setminus \mathcal{R}(\mathcal{G}_\mathcal{F}^2))=\mathcal{R}(\mathcal{G}_\mathcal{F}^2).$$ By virtue of condition~\conditionref{cond:core:transport-centralizing} and Lemma~\ref{lem:iii:equivalent:to:comm:condition} below, $\mathcal{T}_{\mathrm{co}}(\mathcal{G}_{\mathcal{F}}^2)$ commutes with $\mathcal{G}_{\mathcal{F}}^\perp$, and by virtue of condition~\conditionref{cond:core:centralizer-finite} and Lemma~\ref{lem:non:com:A:equal:and:1:2:om} also with $\mathcal{G}_{\mathcal{F}}^=$. Thus, by construction and by assumptions~\conditionref{cond:core:nonlinear-centralizing} and~\conditionref{cond:core:transport-centralizing}, the set $\mathcal{G}_\mathcal{F}^{d>2}\cup \mathcal{T}(\mathcal{G}_\mathcal{F}^2)$ is self-centralizing under its complement, i.e., $$C_{\mathcal{G}_\mathcal{F}^{d>2}\cup \mathcal{T}(\mathcal{G}_\mathcal{F}^2)}(\mathcal{G}'\setminus(\mathcal{G}_\mathcal{F}^{d>2}\cup \mathcal{T}(\mathcal{G}_\mathcal{F}^2)))=\mathcal{G}_\mathcal{F}^{d>2}\cup \mathcal{T}(\mathcal{G}_\mathcal{F}^2).$$ Thus, by virtue of Lemma~\ref{lem:two:commuting:subsets:ideals:after:lieification}, one has:
\begin{align*}
    \g:=\lie{\mathcal{G}'}=\lie{\mathcal{F}\cup\mathcal{G}_\mathrm{co}\cup\mathcal{T}_\mathrm{co}(\mathcal{G}_\mathcal{F}^2)}+\lie{\mathcal{R}(\mathcal{G}_\mathcal{F}^2)}+\lie{\mathcal{G}_\mathcal{F}^{d>2}\cup \mathcal{T}(\mathcal{G}_\mathcal{F}^2)},
\end{align*}
where, by virtue of assumption~\conditionref{cond:core:centralizer-finite}, the Lie algebras $\g_2:=\lie{\mathcal{R}(\mathcal{G}_\mathcal{F}^2)}$ and $\g_3:=\lie{\mathcal{G}_\mathcal{F}^{d>2}\cup \mathcal{T}(\mathcal{G}_\mathcal{F}^2)}$, are, as subalgebras of the finite-dimensional Lie algebra $\g_{\mathcal{G}_\mathcal{F}}$, finite dimensional. We are then left with the task of investigating the Lie algebra $\g_1:= \lie{\mathcal{F}\cup\mathcal{G}_\mathrm{co}\cup\mathcal{T}_\mathrm{co}(\mathcal{G}_\mathcal{F}^2)}$. By virtue of condition~\conditionref{cond:core:no-perpendicular} and Lemma~\ref{lemma:no:om:elements:centralizer:x}, $\mathcal{G}_\mathrm{co}=\mathcal{G}_\mathrm{co}^2\cup\mathcal{G}^\mathrm{om}$, since diagonal generators commute with $\mathcal{F}$ and degree-one generators are excluded. Conditions~\conditionref{cond:core:quadratic-optomechanical} and~\conditionref{cond:core:optomechanical-bracket} therefore supply the two hypotheses of Lemma~\ref{lem:quadratic-om-finiteness} for $\mathcal{G}_\mathrm{co}^2\cup\mathcal{T}_\mathrm{co}(\mathcal{G}_\mathcal{F}^2)\subseteq\mathcal{G}^2$ and $\mathcal{G}^\mathrm{om}$. Thus $\tilde{\g}_1:=\lie{\{ia_k^\dag a_k\}_{k=1}^n\cup\mathcal{G}_\mathrm{co}^2\cup\mathcal{T}_\mathrm{co}(\mathcal{G}_\mathcal{F}^2)\cup\mathcal{G}^\mathrm{om}}$ is finite dimensional. Since every element of $\mathcal{F}$ is a linear combination of the $ia_k^\dag a_k$ with $k\in\{1,\ldots,n\}$, we have $\g_1\subseteq\tilde{\g}_1$. Consequently, as a sum of finite-dimensional Lie algebras, the Lie algebra $\g=\g_1+\g_2+\g_3$ is  also finite dimensional.
\end{proof}

We can now translate this structural result into the index-set notation introduced before. Before doing so, we first present the following useful auxiliary observation, which will streamline the translation step that follows.

\begin{lemma}\label{lem:iii:equivalent:to:comm:condition}
    Let $\mathcal{F}$ be a non-empty set of free Hamiltonians and let $\mathcal{G}\subseteq\hat{A}_n$ be a set of generators. Then the transport set $\mathcal{T}(\mathcal{G}_\mathcal{F}^2)$ is self-centralizing under $\mathcal{G}_\mathrm{co}\cup \mathcal{T}_\mathrm{co}(\mathcal{G}_\mathcal{F}^2)$ if and only if $[\mathcal{T}_\mathrm{co}(\mathcal{G}_\mathcal{F}^2),\mathcal{G}_\mathcal{F}^{\perp}]\subseteq\{0\}$.
\end{lemma}

\begin{proof}
    Assume first that $[\mathcal{T}_\mathrm{co}(\mathcal{G}_\mathcal{F}^2),\mathcal{G}_\mathcal{F}^{\perp}]\not\subseteq\{0\}$. Then, there exists a generator $g_\sigma^\gamma\in\mathcal{T}_\mathrm{co}(\mathcal{G}_\mathcal{F}^2)$ and a generator $g_{\sigma'}^{\gamma'}\in\mathcal{G}_\mathcal{F}^{\perp}$ such that $[g_\sigma^\gamma,g_{\sigma'}^{\gamma'}]\neq0$. By construction, it follows that $g_\sigma^\gamma\in\mathcal{T}^{(0)}\subseteq\mathcal{T}(\mathcal{G}_\mathcal{F}^2)$. Moreover, since $g_\sigma^\gamma\in\mathcal{T}_\mathrm{co}(\mathcal{G}_\mathcal{F}^2)$, there exists a third generator $g_{\sigma''}^{\gamma''}\in\mathcal{G}_\mathrm{co}\cup\mathcal{T}_\mathrm{co}(\mathcal{G}_\mathcal{F}^2)$ such that $[g_{\sigma''}^{\gamma''},g_\sigma^\gamma]\neq 0$. Hence, $\mathcal{T}(\mathcal{G}_\mathcal{F}^2)$ is not self-centralizing under $\mathcal{G}_\mathrm{co}\cup \mathcal{T}_\mathrm{co}(\mathcal{G}_\mathcal{F}^2)$. Therefore, by contraposition, if $\mathcal{T}(\mathcal{G}_\mathcal{F}^2)$ is self-centralizing under $\mathcal{G}_\mathrm{co}\cup \mathcal{T}_\mathrm{co}(\mathcal{G}_\mathcal{F}^2)$, then necessarily $[\mathcal{T}_\mathrm{co}(\mathcal{G}_\mathcal{F}^2),\mathcal{G}_\mathcal{F}^{\perp}]\subseteq\{0\}$.

    Conversely, suppose that $\mathcal{T}(\mathcal{G}_\mathcal{F}^2)$ is not self-centralizing under $\mathcal{G}_\mathrm{co}\cup \mathcal{T}_\mathrm{co}(\mathcal{G}_\mathcal{F}^2)$. Then there exists a generator $g_\sigma^\gamma\in\mathcal{T}(\mathcal{G}_\mathcal{F}^2)$ and a generator $g_{\sigma'}^{\gamma'}\in\mathcal{G}_\mathrm{co}\cup \mathcal{T}_\mathrm{co}(\mathcal{G}_\mathcal{F}^2)$ such that $[g_\sigma^\gamma,g_{\sigma'}^{\gamma'}]\neq 0$. By virtue of definition, this implies $g_\sigma^\gamma\in\mathcal{T}_\mathrm{co}(\mathcal{G}_\mathcal{F}^2)$. Since $g_\sigma^\gamma\in\mathcal{T}(\mathcal{G}_\mathcal{F}^2)$, there exists an integer $k\in\N_{\geq0}$ such that $g_\sigma^\gamma=:g_{\sigma_k}^{\gamma_k}\in\mathcal{T}^{(k)}$. By construction of the sets $\mathcal{T}^{(j)}$, there exist a generator $g_{\sigma_j}^{\gamma_j}\in\mathcal{T}^{(j)}$ for each $j\in\{0,1,\ldots,k-1\}$ such that, for all $j,j'\in\{0,1,\ldots,k\}$, $[g_{\sigma_j}^{\gamma_{j}},g_{\sigma_{j'}}^{\gamma_{j'}}]\neq 0$ if and only if $|j-j'|=1$. Moreover, there exists a generator $g_{\sigma''}^{\gamma''}\in\mathcal{G}_\mathcal{F}^{\perp}$ such that $[g_{\sigma''}^{\gamma''},g_{\sigma_0}^{\gamma_0}]\neq0=[g_{\sigma''}^{\gamma''},g_{\sigma_j}^{\gamma_j}]$ for all $j\in\{1,\ldots,k\}$. Since $g_\sigma^\gamma=g_{\sigma_k}^{\gamma_k}\in\mathcal{T}_\mathrm{co}(\mathcal{G}_\mathcal{F}^2)$, it follows from Definition~\ref{def:transport:set}, that $g_{\sigma_j}^{\gamma_j}\in\mathcal{T}_\mathrm{co}(\mathcal{G}_\mathcal{F}^2)$ for all $j\in\{0,1,\ldots,k\}$. Specifically $g_{\sigma_0}^{\gamma_0}\in\mathcal{T}_\mathrm{co}(\mathcal{G}_\mathcal{F}^2)$. Consequently, $[\mathcal{T}_\mathrm{co}(\mathcal{G}_\mathcal{F}^2),\mathcal{G}_\mathcal{F}^{\perp}]\not\subseteq\{0\}$. By contraposition, this shows that $[\mathcal{T}_\mathrm{co}(\mathcal{G}_\mathcal{F}^2),\mathcal{G}_\mathcal{F}^{\perp}]\subseteq\{0\}$ implies that $\mathcal{T}(\mathcal{G}_\mathcal{F}^2)$ is self-centralizing under $\mathcal{G}_\mathrm{co}\cup \mathcal{T}_\mathrm{co}(\mathcal{G}_\mathcal{F}^2)$, thereby completing this proof.
\end{proof}

\begin{corollary}\label{cor:core:result}
    Let $\mathcal{F}:=\{X^{(\ell)}:=\sum_{k=1}^{n} x^{(\ell)}_k(i a^\dag_k a_k)\}_{\ell\in\mathcal{L}}\subseteq\hat{A}_n^0$ be a non-empty set of free Hamiltonians for some index set $\mathcal{L}\subseteq\Np{}$. Set $\mathcal{G}':=\mathcal{F}\cup\mathcal{G}$, where
    \begin{equation*}
    \mathcal{G}:=\left\{g_{\sigma_p}^{\gamma_p} \text{ for } p \in \mathcal{P} \text{ with } \abs{\mathcal{P}} < \infty,\;g_{\sigma_p}^{\gamma_p}\notin\hat{A}_n^0\oplus\hat{A}_n^1, \text{ and } \gamma_p=(\alpha^{(p)},\beta^{(p)})\in\Np{2n}\right\}
    \end{equation*}
    is a finite set of generators. Furthermore, let $\mathfrak{g}:=\langle\mathcal{G}'\rangle_{\mathrm{Lie}}$ and $\mathfrak{g}_{\mathcal{G}_{\mathcal{F}}}:=\langle\mathcal{G}_{\mathcal{F}}\rangle_{\mathrm{Lie}}$ denote the Lie algebras generated by the sets of operators $\mathcal{G}'$ and $\mathcal{G}_{\mathcal{F}}$, respectively. \
    Then, $\mathfrak{g}$ is finite dimensional if and only if all of the following conditions are observed:
    \begin{argconditions}[start=0]
        \item\label{cond:core-index:0} $\mathfrak{g}_{\mathcal{G}_{\mathcal{F}}}$ is finite dimensional;
        \item\label{cond:core-index:1} $\mathcal{G}_{\mathrm{co}}^\perp=\emptyset$;
        \item\label{cond:core-index:2} $\Smax{\neq}{\mathcal{G}^\mathrm{om}\cup \mathcal{G}_\mathrm{co}^2\cup \mathcal{T}_\mathrm{co}(\mathcal{G}_\mathcal{F}^2)}\subseteq\Smin{0}{\mathcal{G}_\mathcal{F}^{d>2}\cup\mathcal{T}(\mathcal{G}_\mathcal{F}^2)\cup\mathcal{R}(\mathcal{G}_\mathcal{F}^2)}$;
        \item\label{cond:core-index:3} $\Smax{\neq}{\mathcal{G}_\mathcal{F}^{d>2}\cup\mathcal{T}(\mathcal{G}_\mathcal{F}^2)\cup\mathcal{R}(\mathcal{G}_\mathcal{F}^2)}\subseteq\Smin{0}{\mathcal{G}^\mathrm{om}\cup \mathcal{G}_\mathrm{co}^2\cup \mathcal{T}_\mathrm{co}(\mathcal{G}_\mathcal{F}^2)}$;
        \item\label{cond:core-index:4} $\Smax{\neq}{\mathcal{G}^\mathrm{om}\cup \mathcal{G}_\mathrm{co}^2\cup \mathcal{T}_\mathrm{co}(\mathcal{G}_\mathcal{F}^2)}\cap \Smax{=}{\mathcal{G}^\mathrm{om}}=\emptyset$.
    \end{argconditions}
\end{corollary}

\begin{proof}
    In the following, if $\mathcal{F}$ is infinite, choose a finite non-empty subset spanning the same real vector space $\vspan{\mathcal{F}}$ in $\hat A_n^0$. This leaves the generated Lie algebra and the common centralizer unchanged, hence also the transport sets. We can thus apply Theorem~\ref{core:result:initial:version} even for infinite $\mathcal{F}$. We can therefore proceed in two steps. First, we assume that $\g$ is finite dimensional. Then, by virtue of Theorem~\ref{core:result:initial:version}, the following conditions must hold:~\conditionref{cond:core:centralizer-finite}~$\mathfrak{g}_{\mathcal{G}_{\mathcal{F}}}$ is finite dimensional,~\conditionref{cond:core:no-perpendicular}~$\mathcal{G}_{\mathrm{co}}^\perp=\emptyset$,~\conditionref{cond:core:nonlinear-centralizing}~$\mathcal{G}_{\mathcal{F}}^{d>2}$ is self-centralizing under the set $\mathcal{G}_\mathrm{co}$,~\conditionref{cond:core:transport-centralizing}~$\mathcal{T}(\mathcal{G}_\mathcal{F}^2)$ is self-centralizing under $\mathcal{G}_\mathrm{co}\cup \mathcal{T}_\mathrm{co}(\mathcal{G}_\mathcal{F}^2)$,~\conditionref{cond:core:quadratic-optomechanical}~$[\mathcal{G}^2,\mathcal{G}^{\mathrm{om}}]\subseteq\hat{A}_n^{\mathrm{om}}$, and~\conditionref{cond:core:optomechanical-bracket}~$\PP{[\mathcal{G}^{\mathrm{om}},\mathcal{G}^{\mathrm{om}}]}{\hat{A}_{n}^\perp}\subseteq\{0\}$. These properties will allow us to show that the index-set conditions~\conditionref{cond:core-index:0}--\conditionref{cond:core-index:4} of the present corollary must also all hold. For the converse direction, we assume that conditions~\conditionref{cond:core-index:0}--\conditionref{cond:core-index:4} are satisfied and then show that $\g$ must be finite dimensional.

 \argpart{Necessary direction}   Suppose that condition~\conditionref{cond:core:centralizer-finite} and~\conditionref{cond:core:no-perpendicular}-\conditionref{cond:core:optomechanical-bracket} from Theorem~\ref{core:result:initial:version} are all satisfied, that is: $\mathfrak{g}_{\mathcal{G}_{\mathcal{F}}}$ is finite dimensional, $\mathcal{G}_{\mathrm{co}}^\perp=\emptyset$, $\mathcal{G}_{\mathcal{F}}^{d>2}$ is self-centralizing under the set $\mathcal{G}_\mathrm{co}$, $\mathcal{T}(\mathcal{G}_\mathcal{F}^2)$ is self-centralizing under $\mathcal{G}_\mathrm{co}\cup \mathcal{T}_\mathrm{co}(\mathcal{G}_\mathcal{F}^2)$,  $[\mathcal{G}^2,\mathcal{G}^{\mathrm{om}}]\subseteq\hat{A}_n^{\mathrm{om}}$, and $\PP{[\mathcal{G}^{\mathrm{om}},\mathcal{G}^{\mathrm{om}}]}{\hat{A}_{n}^\perp}\subseteq\{0\}$.

    We now begin by collecting index-set relations between the individual sets $\mathcal{G}^\mathrm{om}$, $\mathcal{G}_\mathrm{co}^2$, $ \mathcal{T}_\mathrm{co}(\mathcal{G}_\mathcal{F}^2)$, $ \mathcal{G}_\mathcal{F}^{d>2}$, $\mathcal{T}(\mathcal{G}_\mathcal{F}^2)$, and $\mathcal{R}(\mathcal{G}_\mathcal{F}^2)$, starting with the generator set $\mathcal{G}^\mathrm{om}$.

    By virtue of condition~\conditionref{cond:core:nonlinear-centralizing}, we have $C_{\mathcal{G}^\mathrm{om}}(\mathcal{G}_\mathcal{F}^{d>2})=\mathcal{G}^\mathrm{om}$. Thus, by virtue of Corollary~\ref{cor:cor:important:theorem:commutators}, this is equivalent to requiring that $S^\neq(\gamma)\subseteq S^0(\gamma')$ and $S^\neq(\gamma')\subseteq S^0(\gamma)$ holds for all $g_{\sigma}^{\gamma}\in\mathcal{G}^\mathrm{om}$ and $g_{\sigma'}^{\gamma'}\in\mathcal{G}_\mathcal{F}^{d>2}$. Hence, by virtue of Lemma~\ref{lem:single:to:multiple:set:condition}, we obtain
    \begin{align}\label{eqn:core:result:Gom:GFd2}
        \Smax{\neq}{\mathcal{G}^\mathrm{om}}\subseteq \Smin{0}{\mathcal{G}_\mathcal{F}^{d>2}}\quad\text{and}\qquad\Smax{\neq}{\mathcal{G}_\mathcal{F}^{d>2}}=\Smax{\neq}{\mathcal{G}_\mathcal{F}^\perp}\subseteq \Smin{0}{\mathcal{G}^\mathrm{om}}.
    \end{align}
    By virtue of condition~\conditionref{cond:core:quadratic-optomechanical}, one must have $[\mathcal{G}^2,\mathcal{G}^\mathrm{om}]\subseteq\hat{A}_n^\mathrm{om}$. Hence, by virtue of Proposition~\ref{consideration:04}, this is equivalent to
    \begin{align}\label{eqn:core:result:Gom:G2}
        \Smax{\neq}{\mathcal{G}^2}\cap \Smax{=}{\mathcal{G}^\mathrm{om}}=\emptyset.
    \end{align}
    Condition~\conditionref{cond:core:optomechanical-bracket} enforces that $\PP{[\mathcal{G}^{\mathrm{om}},\mathcal{G}^{\mathrm{om}}]}{\hat{A}_{n}^\perp}\subseteq\{0\}$ holds. According to Proposition~\ref{consideration:03} this is equivalent to
    \begin{align}\label{eqn:core:result:Gom:Gom}
        \Smax{\neq}{\mathcal{G}^\mathrm{om}}\cap \Smax{=}{\mathcal{G}^\mathrm{om}}=\emptyset.
    \end{align}
    By virtue of condition~\conditionref{cond:core:transport-centralizing} and construction of the set $\mathcal{R}(\mathcal{G}_\mathcal{F}^2)$, one must have $[g_{\sigma}^\gamma,g_{\sigma'}^{\gamma'}]=0$ for all generators $g_{\sigma}^\gamma\in\mathcal{G}^\mathrm{om}$ and $g_{\sigma'}^{\gamma'}\in\mathcal{T}(\mathcal{G}_\mathcal{F}^2)\cup\mathcal{R}(\mathcal{G}_\mathcal{F}^2)$. Corollary~\ref{cor:cor:important:theorem:commutators} then implies that $S^\neq(\gamma)\subseteq S^0(\gamma')$ and $S^\neq(\gamma')\subseteq S^0(\gamma)$ for all such pairs of generators. It follows now from Lemma~\ref{lem:single:to:multiple:set:condition} that
    \begin{align}\label{eqn:core:result:Gom:TGF2:RGF2}
        \Smax{\neq}{\mathcal{G}^\mathrm{om}}\subseteq\Smin{0}{\mathcal{T}(\mathcal{G}_\mathcal{F}^2)\cup\mathcal{R}(\mathcal{G}_\mathcal{F}^2)}\quad\text{and}\quad\Smax{\neq}{\mathcal{T}(\mathcal{G}_\mathcal{F}^2)\cup\mathcal{R}(\mathcal{G}_\mathcal{F}^2)}\subseteq\Smin{0}{\mathcal{G}^\mathrm{om}}.
    \end{align}
    Let us proceed with considering the set $\mathcal{G}_\mathrm{co}^2$. In this situation, every $g_{\sigma}^{\gamma}\in\mathcal{G}_\mathrm{co}^2$ must, by virtue of condition~\conditionref{cond:core:nonlinear-centralizing}, commute with every $g_{\sigma'}^{\gamma'}\in\mathcal{G}_\mathcal{F}^{d>2}$.
    By virtue of Corollary~\ref{cor:centralizer:cond:important:theorem:commutators}, this implies that $S^\neq(\gamma)\subseteq S^0(\gamma')$ and $S^\neq(\gamma')\subseteq S^0(\gamma)$ for all $g_{\sigma}^{\gamma}\in\mathcal{G}_\mathrm{co}^2$ and $g_{\sigma'}^{\gamma'}\in\mathcal{G}_\mathcal{F}^{d>2}$. Lemma~\ref{lem:single:to:multiple:set:condition} then yields
    \begin{align}\label{eqn:core:result:Gco2:GFd2}
        \Smax{\neq}{\mathcal{G}^2_\mathrm{co}}\subseteq \Smin{0}{\mathcal{G}_\mathcal{F}^{d>2}}\quad\text{and}\qquad\Smax{\neq}{\mathcal{G}_\mathcal{F}^{d>2}}=\Smax{\neq}{\mathcal{G}_\mathcal{F}^\perp}\subseteq \Smin{0}{\mathcal{G}^2_\mathrm{co}}.
    \end{align}
    By virtue of condition~\conditionref{cond:core:transport-centralizing} and by the construction of $\mathcal{R}(\mathcal{G}_\mathcal{F}^2)$, one must have that $C_{\mathcal{G}_\mathrm{co}^2}(\mathcal{T}(\mathcal{G}_\mathcal{F}^2)\cup\mathcal{R}(\mathcal{G}_\mathcal{F}^2))=\mathcal{G}_\mathrm{co}^2$. Using Corollary~\ref{cor:centralizer:cond:important:theorem:commutators}, this implies
    \begin{align}\label{eqn:core:result:Gco2:TGF2:RGF2}
        \Smax{\neq}{\mathcal{G}_\mathrm{co}^2}\subseteq\Smin{0}{\mathcal{T}(\mathcal{G}_\mathcal{F}^2)\cup\mathcal{R}(\mathcal{G}_\mathcal{F}^2)}\quad\text{and}\quad\Smax{\neq}{\mathcal{T}(\mathcal{G}_\mathcal{F}^2)\cup\mathcal{R}(\mathcal{G}_\mathcal{F}^2)}\subseteq\Smin{0}{\mathcal{G}_\mathrm{co}^2}.
    \end{align}
    Next, we consider the co-transport set $\mathcal{T}_\mathrm{co}(\mathcal{G}_\mathcal{F}^2)$ and show that conditions~\conditionref{cond:core:centralizer-finite}-\conditionref{cond:core:optomechanical-bracket} imply
    \begin{align}
        \label{eqn:core:result:TcoGF2:GFd2}
        \Smax{\neq}{\mathcal{T}_\mathrm{co}(\mathcal{G}_\mathcal{F}^2)}\subseteq \Smin{0}{\mathcal{G}_\mathcal{F}^{d>2}}\quad\text{and}\qquad\Smax{\neq}{\mathcal{G}_\mathcal{F}^{d>2}}=\Smax{\neq}{\mathcal{G}_\mathcal{F}^\perp}\subseteq \Smin{0}{\mathcal{T}_\mathrm{co}(\mathcal{G}_\mathcal{F}^2)}.
    \end{align}
    Recall that we assume that $\g$ is finite dimensional, and therefore, by virtue of Theorem~\ref{core:result:initial:version}, all conditions~\conditionref{cond:core:centralizer-finite}-\conditionref{cond:core:optomechanical-bracket} hold.
    We now begin by noting that Lemma~\ref{lem:iii:equivalent:to:comm:condition} implies that condition~\conditionref{cond:core:transport-centralizing} is equivalent to the requirement $[\mathcal{T}_\mathrm{co}(\mathcal{G}_\mathcal{F}^2),\mathcal{G}_\mathcal{F}^{\perp}]\subseteq \{0\}$. Furthermore, condition~\conditionref{cond:core:centralizer-finite} implies, according to Lemma~\ref{lem:non:com:A:equal:and:1:2:om}, that $[\mathcal{G}_\mathcal{F}^2,\mathcal{G}_\mathcal{F}^=]\subseteq\{0\}$. Indeed, a non-commuting quadratic/diagonal nonlinear pair would generate an infinite-dimensional subalgebra of the finite-dimensional algebra $\mathfrak{g}_{\mathcal{G}_\mathcal{F}}$. Hence, it must hold that $[\mathcal{T}_\mathrm{co}(\mathcal{G}_\mathcal{F}^2),\mathcal{G}_\mathcal{F}^{d>2}]\subseteq \{0\}$. Thus, for every $g_{\sigma}^{\gamma}\in\mathcal{T}_\mathrm{co}(\mathcal{G}_\mathcal{F}^2)$ and every $g_{\sigma'}^{\gamma'}\in\mathcal{G}_\mathcal{F}^{d>2}$, one must have $[g_\sigma^\gamma,g_{\sigma'}^{\gamma'}]=0$. If $g_{\sigma'}^{\gamma'}\in\mathcal{G}_\mathcal{F}^=$, then by virtue of Corollary~\ref{cor:cor:important:theorem:commutators} one must have that $S^\neq(\gamma)\subseteq S^0(\gamma')$. This leaves only the case $g_{\sigma'}^{\gamma'}\in\mathcal{G}_\mathcal{F}^\perp$, since $\mathcal{G}_\mathcal{F}^{d>2}=\mathcal{G}_\mathcal{F}^=\cup\mathcal{G}_\mathcal{F}^\perp$, due to Definitions~\ref{definition:vector:spaces:A},~\ref{def:more:sectors} and Lemma~\ref{lemma:no:om:elements:centralizer:x}. According to Theorem~\ref{important:theorem:commutators}, we are then in one of the following two situations: \proofbranchanchor{a}\label{alternative:cotransport-factorization:a}(a) $g_{\sigma'}^{\gamma'}=g_{\sigma}^{\gamma}a^{\tilde{\gamma}'}$ with $\tilde{\gamma}'\in\N_=^{2n}\setminus\{0\}$, or \proofbranchanchor{b}\label{alternative:cotransport-factorization:b}(b) $S^\neq(\gamma)\subseteq S^0(\gamma')$ and $S^\neq(\gamma')\subseteq S^0(\gamma)$. Suppose now we are in alternative (\ref{alternative:cotransport-factorization:a}). We will now show inductively that this assumption leads to an infinite-dimensional Lie algebra and is therefore not allowed. Since $g_{\sigma}^\gamma\in\mathcal{T}_\mathrm{co}(\mathcal{G}_\mathcal{F}^2)$, there exists an integer $k\in\N_{\geq0}$ such that $g_{\sigma}^\gamma\in \mathcal{T}_\mathrm{co}^{(k)}$. Thus:

        \argpart{Induction base case} Let us start with the base case $k=0$, i.e., $g_\sigma^\gamma\in \mathcal{T}_\mathrm{co}^{(0)}$. By construction, there exists a generator $g_{\sigma''}^{\gamma''}\in\mathcal{G}_\mathrm{co}$ such that $[g_{\sigma}^{\gamma},g_{\sigma''}^{\gamma''}]\neq0$. It follows from Lemma~\ref{cor:a:sigma:gamma:a:gamma:tilde:important:theorem:commutators} that $g_{\sigma''}^{\gamma''}$ and $g_{\sigma'}^{\gamma'}$ do not commute. Consequently, condition~\conditionref{cond:core:nonlinear-centralizing} would be violated, which, by virtue of Theorem~\ref{core:result:initial:version}, would lead to an infinite-dimensional Lie algebra $\g$. This concludes the base case.

    \argpart{Induction step} Let us now proceed with the induction step and suppose that for all $j\in\{0,\ldots,k\}$, the assumption of alternative~(a) with $g_{\sigma}^{\gamma}\in\mathcal{T}_\mathrm{co}^{(j)}$ leads to an infinite-dimensional Lie algebra $\g$. Let therefore $g_{\sigma}^{\gamma}=:g_{\sigma_{k+1}}^{\gamma_{k+1}}\in\mathcal{T}_\mathrm{co}^{(k+1)}$ be from the next co-transporting set. Then there exists an element $g_{\sigma_k}^{\gamma_k}\in\mathcal{T}^{(k)}_{\mathrm{co}}$ such that $[g_{\sigma_k}^{\gamma_k},g_{\sigma_{k+1}}^{\gamma_{k+1}}]\neq 0$. However, by virtue of Lemma~\ref{cor:a:sigma:gamma:a:gamma:tilde:important:theorem:commutators}, this implies $[g_{\sigma_k}^{\gamma_k},g_{\sigma'}^{\gamma'}]\neq0$, and therefore $g_{\sigma_k}^{\gamma_k}\in\mathcal{T}^{(0)}\subseteq\mathcal{T}(\mathcal{G}_\mathcal{F}^2)$. This leads to a violation of condition~\conditionref{cond:core:transport-centralizing} and thus, by virtue of Theorem~\ref{core:result:initial:version}, to an infinite-dimensional Lie algebra $\g$.

    Hence, one must have $S^\neq(\gamma)\subseteq S^0(\gamma')$ and $S^\neq(\gamma')\subseteq S^0(\gamma)$ for all $g_\sigma^\gamma\in\mathcal{T}_\mathrm{co}(\mathcal{G}_\mathcal{F}^2)$ and $g_{\sigma'}^{\gamma'}\in\mathcal{G}_\mathcal{F}^{d>2}$. Since $S^\neq(\gamma')=\emptyset$ for all $g_{\sigma'}^{\gamma'}\in\mathcal{G}_\mathcal{F}^=$, one is consequently, according to Lemma~\ref{lem:single:to:multiple:set:condition}, left with the requirement~\eqref{eqn:core:result:TcoGF2:GFd2}.

    Condition~\conditionref{cond:core:transport-centralizing} furthermore  implies that $[\mathcal{T}_\mathrm{co}(\mathcal{G}_\mathcal{F}^2),\mathcal{T}(\mathcal{G}_\mathcal{F}^2)]\subseteq\{0\}$. Let now $g_{\sigma}^\gamma\in \mathcal{T}_\mathrm{co}(\mathcal{G}_\mathcal{F}^2)$ and $g_{\sigma'}^{\gamma'}\in \mathcal{T}(\mathcal{G}_\mathcal{F}^2)$. These two generators must commute. By virtue of Theorem~\ref{important:theorem:commutators} and Definition~\ref{definition:vector:spaces:A}, we are consequently in either one of the following cases: \proofbranchanchor{a}\label{alternative:transport-remainder:a}(a) $g_{\sigma}^\gamma=g_{\sigma'}^{\gamma'}$, or \proofbranchanchor{b}\label{alternative:transport-remainder:b}(b) $S^\neq(\gamma)\subseteq S^0(\gamma')$ and $S^\neq(\gamma')\subseteq S^0(\gamma)$. The former alternative (\ref{alternative:transport-remainder:a}) is clearly impossible, as it would imply that $g_\sigma^\gamma\in \mathcal{T}(\mathcal{G}_\mathcal{F}^2)$. By construction, there exists an element $g_{\sigma''}^{\gamma''}\in\mathcal{G}_\mathrm{co}\cup\mathcal{T}_\mathrm{co}(\mathcal{G}_\mathcal{F}^2)$ such that $[g_{\sigma''}^{\gamma''},g_\sigma^\gamma]\neq 0$, which would violate condition~\conditionref{cond:core:transport-centralizing}. This would, by virtue of Theorem~\ref{core:result:initial:version}, lead to an infinite-dimensional Lie algebra $\g$, and is therefore forbidden. Hence, we are always in alternative (\ref{alternative:transport-remainder:b}), and by virtue of Lemma~\ref{lem:single:to:multiple:set:condition} we obtain the requirement that
    \begin{align}\label{eqn:core:result:TcoGF2:TGF2}
        \Smax{\neq}{\mathcal{T}_\mathrm{co}(\mathcal{G}_\mathcal{F}^2)}\subseteq\Smin{0}{\mathcal{T}(\mathcal{G}_\mathcal{F}^2)}\quad\text{and}\quad\Smax{\neq}{\mathcal{T}(\mathcal{G}_\mathcal{F}^2)}\subseteq\Smin{0}{\mathcal{T}_\mathrm{co}(\mathcal{G}_\mathcal{F}^2)}.
    \end{align}
    By construction, each generator $g_{\sigma}^\gamma\in\mathcal{T}_\mathrm{co}(\mathcal{G}_\mathcal{F}^2)$ must commute with every $g_{\sigma'}^{\gamma'}\in \mathcal{R}(\mathcal{G}_\mathcal{F}^2)$. By virtue of Theorem~\ref{important:theorem:commutators} and Definition~\ref{definition:vector:spaces:A}, there are only two possibilities: either \proofbranchanchor{a}\label{alternative:cotransport-remainder:a}(a) $g_\sigma^\gamma=g_{\sigma'}^{\gamma'}$, or \proofbranchanchor{b}\label{alternative:cotransport-remainder:b}(b) $S^\neq(\gamma)\subseteq S^0(\gamma')$ and $S^\neq(\gamma')\subseteq S^0(\gamma)$. The former alternative (\ref{alternative:cotransport-remainder:a}) is, by construction, impossible, as it would imply that $g_{\sigma'}^{\gamma'}\in \mathcal{R}(\mathcal{G}_\mathcal{F}^2)\cap\mathcal{T}_\mathrm{co}(\mathcal{G}_\mathcal{F}^2)=(\mathcal{G}_\mathcal{F}^2\setminus(\mathcal{T}(\mathcal{G}_\mathcal{F}^2)\cup\mathcal{T}_\mathrm{co}(\mathcal{G}_\mathcal{F}^2)))\cap\mathcal{T}_\mathrm{co}(\mathcal{G}_\mathcal{F}^2)=\emptyset$. Thus, only alternative (\ref{alternative:cotransport-remainder:b}) can occur. By virtue of Lemma~\ref{lem:single:to:multiple:set:condition}, we must therefore also have
    \begin{align}\label{eqn:core:result:TcoGF2:RGF2}
        \Smax{\neq}{\mathcal{T}_\mathrm{co}(\mathcal{G}_\mathcal{F}^2)}\subseteq\Smin{0}{\mathcal{R}(\mathcal{G}_\mathcal{F}^2)}\quad\text{and}\quad\Smax{\neq}{\mathcal{R}(\mathcal{G}_\mathcal{F}^2)}\subseteq\Smin{0}{\mathcal{T}_\mathrm{co}(\mathcal{G}_\mathcal{F}^2)}.
    \end{align}

    Finally, we can now combine these relations. By virtue of~\eqref{eqn:core:result:Gom:GFd2},~\eqref{eqn:core:result:Gco2:GFd2}, and~\eqref{eqn:core:result:TcoGF2:GFd2}, we have $\Smax{\neq}{\mathcal{G}^\mathrm{om}}\subseteq\Smin{0}{\mathcal{G}_\mathcal{F}^{d>2}}$, $\Smax{\neq}{\mathcal{G}_\mathrm{co}^2}\subseteq\Smin{0}{\mathcal{G}_\mathcal{F}^{d>2}}$, and $\Smax{\neq}{\mathcal{T}_\mathrm{co}(\mathcal{G}_\mathcal{F}^2)}\subseteq\Smin{0}{\mathcal{G}_\mathcal{F}^{d>2}}$, respectively. Thus, employing Definition~\ref{definition:index:sets:2}, we obtain
    \begin{align*}
        \Smax{\neq}{\mathcal{G}^\mathrm{om}}\cup \Smax{\neq}{\mathcal{G}_\mathrm{co}^2}\cup \Smax{\neq}{\mathcal{T}_\mathrm{co}(\mathcal{G}_\mathcal{F}^2)}=\Smax{\neq}{\mathcal{G}^\mathrm{om}\cup \mathcal{G}_\mathrm{co}^2\cup \mathcal{T}_\mathrm{co}(\mathcal{G}_\mathcal{F}^2)}\subseteq\Smin{0}{\mathcal{G}_\mathcal{F}^{d>2}}.
    \end{align*}
    By virtue of the same equations~\eqref{eqn:core:result:Gom:GFd2},~\eqref{eqn:core:result:Gco2:GFd2}, and~\eqref{eqn:core:result:TcoGF2:GFd2}, we also have $\Smax{\neq}{\mathcal{G}_\mathcal{F}^{d>2}}\subseteq\Smin{0}{\mathcal{G}^\mathrm{om}}$, $\Smax{\neq}{\mathcal{G}_\mathcal{F}^{d>2}}\subseteq\Smin{0}{\mathcal{G}^2_\mathrm{co}}$, and $\Smax{\neq}{\mathcal{G}_\mathcal{F}^{d>2}}\subseteq\Smin{0}{\mathcal{T}_\mathrm{co}(\mathcal{G}_\mathcal{F}^2)}$, respectively. Hence, by virtue of Definition~\ref{definition:index:sets:2}, we can combine these relations as
    \begin{align*}
        \Smax{\neq}{\mathcal{G}^{d>2}_\mathcal{F}}\subseteq \Smin{0}{\mathcal{G}^\mathrm{om}}\cap \Smin{0}{\mathcal{G}^2_\mathrm{co}}\cap \Smin{0}{\mathcal{T}_\mathrm{co}(\mathcal{G}_\mathcal{F}^2)}=\Smin{0}{\mathcal{G}^\mathrm{om}\cup \mathcal{G}^2_\mathrm{co}\cup \mathcal{T}_\mathrm{co}(\mathcal{G}_\mathcal{F}^2)}.
    \end{align*}
    The relations~\eqref{eqn:core:result:Gom:TGF2:RGF2},~\eqref{eqn:core:result:Gco2:TGF2:RGF2},~\eqref{eqn:core:result:TcoGF2:TGF2}, and~\eqref{eqn:core:result:TcoGF2:RGF2} yield similarly
    \begin{align*}
        \Smax{\neq}{\mathcal{G}^\mathrm{om}\cup \mathcal{G}_\mathrm{co}^2\cup \mathcal{T}_\mathrm{co}(\mathcal{G}_\mathcal{F}^2)}\subseteq\Smin{0}{\mathcal{T}(\mathcal{G}_\mathcal{F}^2)\cup\mathcal{R}(\mathcal{G}_\mathcal{F}^2)}\;\text{and}\;\Smax{\neq}{\mathcal{T}(\mathcal{G}_\mathcal{F}^2)\cup\mathcal{R}(\mathcal{G}_\mathcal{F}^2)}\subseteq\Smin{0}{\mathcal{G}^\mathrm{om}\cup \mathcal{G}_\mathrm{co}^2\cup \mathcal{T}_\mathrm{co}(\mathcal{G}_\mathcal{F}^2)}.
    \end{align*}
    Combined with the previous relations, this culminates in the requirements
    \begin{align}\label{eqn:core:result:cul:01}
        \Smax{\neq}{\mathcal{G}^\mathrm{om}\cup \mathcal{G}_\mathrm{co}^2\cup \mathcal{T}_\mathrm{co}(\mathcal{G}_\mathcal{F}^2)}\subseteq\Smin{0}{\mathcal{G}_\mathcal{F}^{d>2}\cup\mathcal{T}(\mathcal{G}_\mathcal{F}^2)\cup\mathcal{R}(\mathcal{G}_\mathcal{F}^2)}
    \end{align}
    and
    \begin{align}\label{eqn:core:result:cul:02}
        \Smax{\neq}{\mathcal{G}_\mathcal{F}^{d>2}\cup\mathcal{T}(\mathcal{G}_\mathcal{F}^2)\cup\mathcal{R}(\mathcal{G}_\mathcal{F}^2)}\subseteq\Smin{0}{\mathcal{G}^\mathrm{om}\cup \mathcal{G}_\mathrm{co}^2\cup \mathcal{T}_\mathrm{co}(\mathcal{G}_\mathcal{F}^2)}.
    \end{align}
    Moreover, equations~\eqref{eqn:core:result:Gom:Gom} and~\eqref{eqn:core:result:Gom:G2} now similarly  imply
    \begin{align}
        \Smax{\neq}{\mathcal{G}^\mathrm{om}\cup \mathcal{G}_\mathrm{co}^2\cup \mathcal{T}_\mathrm{co}(\mathcal{G}_\mathcal{F}^2)}\cap \Smax{=}{\mathcal{G}^\mathrm{om}}=\emptyset.
    \end{align}
    Thus, the conditions~\conditionref{cond:core:centralizer-finite}-\conditionref{cond:core:optomechanical-bracket} imply that the following must all hold:~\conditionref{cond:core-index:0}~$\g_{\mathcal{G}_\mathcal{F}}$ is finite dimensional;~\conditionref{cond:core-index:1}~$\mathcal{G}_\mathrm{co}^\perp=\emptyset$;~\conditionref{cond:core-index:2}~$\Smax{\neq}{\mathcal{G}^\mathrm{om}\cup \mathcal{G}_\mathrm{co}^2\cup \mathcal{T}_\mathrm{co}(\mathcal{G}_\mathcal{F}^2)}\subseteq\Smin{0}{\mathcal{G}_\mathcal{F}^{d>2}\cup\mathcal{T}(\mathcal{G}_\mathcal{F}^2)\cup\mathcal{R}(\mathcal{G}_\mathcal{F}^2)}$;~\conditionref{cond:core-index:3}~$\Smax{\neq}{\mathcal{G}_\mathcal{F}^{d>2}\cup\mathcal{T}(\mathcal{G}_\mathcal{F}^2)\cup\mathcal{R}(\mathcal{G}_\mathcal{F}^2)}\subseteq\Smin{0}{\mathcal{G}^\mathrm{om}\cup \mathcal{G}_\mathrm{co}^2\cup \mathcal{T}_\mathrm{co}(\mathcal{G}_\mathcal{F}^2)}$; and~\conditionref{cond:core-index:4}~$\Smax{\neq}{\mathcal{G}^\mathrm{om}\cup \mathcal{G}_\mathrm{co}^2\cup \mathcal{T}_\mathrm{co}(\mathcal{G}_\mathcal{F}^2)}\cap \Smax{=}{\mathcal{G}^\mathrm{om}}=\emptyset$, as claimed.

 \argpart{Sufficient direction} We now proceed to show the converse direction. Here, we assume that conditions~\conditionref{cond:core-index:0}-\conditionref{cond:core-index:4} of the corollary hold and aim to prove that $\g$ is finite dimensional.

    Note that, by assumption, one has $\mathcal{G}^0=\mathcal{G}^1=\emptyset$. Condition~\conditionref{cond:core-index:1} furthermore demands that $\mathcal{G}_\mathrm{co}^\perp=\emptyset$. By virtue of Lemma~\ref{lemma:no:om:elements:centralizer:x}, it follows that $\mathcal{G}_\mathrm{co}^==\emptyset$ and $\mathcal{G}_\mathcal{F}^\mathrm{om}=\emptyset$. By construction, we consequently have $$\mathcal{G}'=\mathcal{F}\cup \mathcal{G}^\mathrm{om}\cup \mathcal{G}_\mathrm{co}^2\cup \mathcal{T}_\mathrm{co}(\mathcal{G}_\mathcal{F}^2)\cup \mathcal{G}_\mathcal{F}^{d>2}\cup\mathcal{T}(\mathcal{G}_\mathcal{F}^2)\cup\mathcal{R}(\mathcal{G}_\mathcal{F}^2),$$ where $\mathcal{F}$ is self-centralizing under $\mathcal{G}_\mathcal{F}^{d>2}\cup\mathcal{T}(\mathcal{G}_\mathcal{F}^2)\cup\mathcal{R}(\mathcal{G}_\mathcal{F}^2)$. Let now $g_\sigma^\gamma\in \mathcal{G}^\mathrm{om}\cup \mathcal{G}_\mathrm{co}^2\cup \mathcal{T}_\mathrm{co}(\mathcal{G}_\mathcal{F}^2) $ and $g_{\sigma'}^{\gamma'}\in \mathcal{G}_\mathcal{F}^{d>2}\cup\mathcal{T}(\mathcal{G}_\mathcal{F}^2)\cup\mathcal{R}(\mathcal{G}_\mathcal{F}^2)$. Then, by virtue of conditions~\conditionref{cond:core-index:2} and~\conditionref{cond:core-index:3}, one has $S^\neq(\gamma)\subseteq S^0(\gamma')$ and $S^\neq(\gamma')\subseteq S^0(\gamma)$. Theorem~\ref{important:theorem:commutators}, now implies that $[g_\sigma^\gamma,g_{\sigma'}^{\gamma'}]=0$. Thus, $$C_{\mathcal{F}\cup \mathcal{G}^\mathrm{om}\cup \mathcal{G}_\mathrm{co}^2\cup \mathcal{T}_\mathrm{co}(\mathcal{G}_\mathcal{F}^2)}(\mathcal{G}_\mathcal{F}^{d>2}\cup\mathcal{T}(\mathcal{G}_\mathcal{F}^2)\cup\mathcal{R}(\mathcal{G}_\mathcal{F}^2))=\mathcal{F}\cup \mathcal{G}^\mathrm{om}\cup \mathcal{G}_\mathrm{co}^2\cup \mathcal{T}_\mathrm{co}(\mathcal{G}_\mathcal{F}^2).$$ It now follows from Lemma~\ref{lem:two:commuting:subsets:ideals:after:lieification} that

    \begin{align*}
        \g:=\lie{\mathcal{G}'}=\lie{\mathcal{F}\cup \mathcal{G}^\mathrm{om}\cup \mathcal{G}_\mathrm{co}^2\cup \mathcal{T}_\mathrm{co}(\mathcal{G}_\mathcal{F}^2)}+\lie{\mathcal{G}_\mathcal{F}^{d>2}\cup\mathcal{T}(\mathcal{G}_\mathcal{F}^2)\cup\mathcal{R}(\mathcal{G}_\mathcal{F}^2)},
    \end{align*}
    where $\g_4:= \lie{\mathcal{G}_\mathcal{F}^{d>2}\cup\mathcal{T}(\mathcal{G}_\mathcal{F}^2)\cup\mathcal{R}(\mathcal{G}_\mathcal{F}^2)}$ is, as a subalgebra of $\g_{\mathcal{G}_\mathcal{F}}$, finite dimensional by virtue of condition~\conditionref{cond:core-index:0}. This leaves us with the Lie algebra $\g_1:=\lie{\mathcal{F}\cup \mathcal{G}^\mathrm{om}\cup \mathcal{G}_\mathrm{co}^2\cup \mathcal{T}_\mathrm{co}(\mathcal{G}_\mathcal{F}^2)}$. From condition~\conditionref{cond:core-index:4} it clearly follows that: \proofbranchanchor{a}\label{alternative:core-index-consequences:a}(a) $\Smax{\neq}{\mathcal{G}_\mathrm{co}^2\cup\mathcal{T}_\mathrm{co}(\mathcal{G}_\mathcal{F}^2)}\cap \Smax{=}{\mathcal{G}^\mathrm{om}}=\emptyset$, and \proofbranchanchor{b}\label{alternative:core-index-consequences:b}(b) $\Smax{\neq}{\mathcal{G}^\mathrm{om}}\cap \Smax{=}{\mathcal{G}^\mathrm{om}}=\emptyset$. By virtue of Propositions~\ref{consideration:04} and~\ref{consideration:03}, respectively, (\ref{alternative:core-index-consequences:a}) and (\ref{alternative:core-index-consequences:b}) yield conditions~\conditionref{cond:quadratic-om-finite:1} and~\conditionref{cond:quadratic-om-finite:2} of Lemma~\ref{lem:quadratic-om-finiteness} for the non-diagonal quadratic family $\mathcal{G}_\mathrm{co}^2\cup\mathcal{T}_\mathrm{co}(\mathcal{G}_\mathcal{F}^2)$ and the optomechanical family $\mathcal{G}^\mathrm{om}$. The lemma thus provides a finite-dimensional Lie algebra $\tilde{\g}_1$ containing $\g_1$, since each element of $\mathcal{F}$ is a linear combination of the $ia_k^\dag a_k$ with $k\in\{1,\ldots,n\}$. Consequently, $\g$ is, as a sum of finite-dimensional Lie algebras, finite dimensional.
\end{proof}

\subsection{Extension of the core result}
In this subsection we extend the core finiteness criterion (Theorem~\ref{core:result:initial:version}) obtained in the previous subsection to the case where the generating set is enlarged by additional generators from $\hat{A}_n^1$ and $\hat{A}_n^0$. In both lemmata below, we start with the same restricted family of generators from $\hat{A}_n^2$, $\hat{A}_n^\mathrm{om}$, $\hat{A}_n^=$, and $\hat{A}_n^\perp$. We then consider the addition of linear generators from $\hat{A}_n^1$ in Lemma~\ref{main:thm:extension:1:elements} and, independently, the addition of diagonal degree-two generators from $\hat{A}_n^0$ in Lemma~\ref{main:thm:extension:0:elements}. Finally, Theorem~\ref{main:theorem} treats both extensions simultaneously.

\begin{lemma}\label{main:thm:extension:1:elements}
    Let $\mathcal{F}:=\{X^{(\ell)}:=\sum_{k=1}^{n} x^{(\ell)}_k(i a^\dag_k a_k)\}_{\ell\in\mathcal{L}}\subseteq\hat{A}_n^0$ be a non-empty set of free Hamiltonians for some index set $\mathcal{L}\subseteq\Np{}$, and let $\mathcal{G}':=\mathcal{F}\cup\mathcal{G}$ with $\mathcal{G}:=\left\{g_{\sigma_p}^{\gamma_p} \text{ for } p \in \mathcal{P} \text{ with } \abs{\mathcal{P}} < \infty,\;g_{\sigma_p}^{\gamma_p}\notin\hat{A}_n^0\oplus\hat{A}_n^1, \text{ and } \gamma_p=(\alpha^{(p)},\beta^{(p)})\in\Np{2n}\right\}$,
    where $\mathcal{G}$ is a finite set of generators. Moreover, let $\mathcal{E}^1\subseteq\hat{A}_n^1$ be a set of additional linear generators. The transport sets in the hypotheses are those of the fixed base pair $(\mathcal{G},\mathcal{F})$ before adjoining $\mathcal{E}^1$. Note that $\mathcal{G}^0=\mathcal{G}^1=\emptyset$.
    
    Then  the Lie algebra $\g:=\langle\mathcal{G}'\cup\mathcal{E}^1\rangle_\mathrm{Lie}$ is finite dimensional if and only if all of the conditions \setcounter{theoremcondition}{-1}\conditionmark\label{cond:linear-extension:0}~$\langle\mathcal{G}'\rangle_\mathrm{Lie}$ is finite dimensional, \conditionmark\label{cond:linear-extension:1}~ $[\mathcal{G}^{d>2}_{\mathcal{F}},\mathcal{E}^1]\subseteq\{0\}$, \conditionmark\label{cond:linear-extension:2}~$[\mathcal{T}(\mathcal{G}_\mathcal{F}^2),\mathcal{E}^1]\subseteq\{0\}$, and \conditionmark\label{cond:linear-extension:3}~$[\mathcal{G}^\mathrm{om},\mathcal{E}^1]\subseteq\hat{A}_n^0\oplus\hat{A}_n^=$ are observed.
\end{lemma}

\begin{proof}
    We now apply the usual strategy to prove this result. Namely, we first assume in turn that one of the conditions~\conditionref{cond:linear-extension:0}-\conditionref{cond:linear-extension:3} fails and show that, in each such case, the Lie algebra $\g$ must be infinite-dimensional. Afterwards, we assume that all conditions~\conditionref{cond:linear-extension:0}-\conditionref{cond:linear-extension:3} are satisfied and establish finiteness.

    \argpart{Proof of necessary direction} We start with negating each of the conditions.

    \begin{argbranches}
        \conditionitem{cond:linear-extension:0}\label{branch:linear-extension:0} Suppose condition~\conditionref{cond:linear-extension:0} does not hold. In this case, $\g$ contains the infinite-dimensional Lie algebra $\lie{\mathcal{G}'}$, which immediately implies that $\g$ is infinite-dimensional.

        \conditionitem{cond:linear-extension:1}\label{branch:linear-extension:1}  Suppose condition~\conditionref{cond:linear-extension:1} does not apply. Then there exists a generator $g_{\hat{\sigma}}^{\hat{\gamma}}\in\mathcal{G}_\mathcal{F}^{d>2}$ and a generator $g_\sigma^\gamma\in\mathcal{E}^1$ such that $[g_\sigma^\gamma,g_{\hat{\sigma}}^{\hat{\gamma}}]\neq 0$. By virtue of Lemma~\ref{lemma:no:om:elements:centralizer:x}\conditionref{cond:centralizer-support:3}, no generator in $\mathcal{E}^1$ commutes with any free Hamiltonian in $\mathcal{F}$. It then follows from Theorem~\ref{thm:infinite:dimensional:G:F:d:greater:2:G:co} that $\g$ contains an infinite-dimensional subalgebra and is therefore itself infinite-dimensional.

        \conditionitem{cond:linear-extension:2}\label{branch:linear-extension:2} Suppose condition~\conditionref{cond:linear-extension:2} is violated. Then there exists a generator $g_{\sigma}^\gamma\in\mathcal{E}^1$ and a generator $g_{\sigma'}^{\gamma'}\in\mathcal{T}(\mathcal{G}_\mathcal{F}^2)$ such that $[g_\sigma^\gamma,g_{\sigma'}^{\gamma'}]\neq 0$. We will now use a proof by induction on the level of the individual transport sets $\mathcal{T}^{(k)}$ to show that this necessarily leads to an infinite-dimensional Lie algebra. For this induction we may, without loss of generality, enlarge $\mathcal{E}^1$ to include every linear basis generator in $\g$, since this changes neither $\g$ nor the transport sets of the fixed family $\mathcal{F}\cup\mathcal{G}$.

            \argpart{Induction base case} Let us start with the base case. That is, we first consider the case where $g_{\sigma'}^{\gamma'}=:g_{\sigma_0}^{\gamma_0}\in\mathcal{T}^{(0)}$. Thus, there exists a generator $g_{\hat{\sigma}}^{\hat{\gamma}}\in\mathcal{G}^{\perp}_\mathcal{F}$ such that $[g_{\sigma_0}^{\gamma_0},g_{\hat{\sigma}}^{\hat{\gamma}}]\neq 0$. By virtue of Corollary~\ref{cor:important:theorem:commutators} and Definition~\ref{definition:vector:spaces:A}, one must then have that $S^\neq(\gamma_0)\cap (S^=(\hat{\gamma})\cup S^\neq(\hat{\gamma}))\neq \emptyset$. Without loss of generality, we may choose a mode labeling such that $g_\sigma^\gamma=g_\sigma^{(\iota_1,0)}$ and $g_{\sigma_0}^{\gamma_0}=g_{\sigma_0}^{(\iota_1,\iota_2)}$. It is straightforward to verify that
        \begin{align*}
            [g_{\sigma_0}^{\gamma_0},g_\sigma^\gamma]=[g_{\sigma_0}^{(\iota_1,\iota_2)},g_\sigma^{(\iota_1,0)}]=\hat{\epsilon}g_{-\sigma\sigma_0}^{(\iota_2,0)},
        \end{align*}
        where $\hat{\epsilon}\in\{\pm\}$. Hence $g_{-\sigma\sigma_0}^{(\iota_2,0)}\in\g$, and since $g_{-\sigma\sigma_0}^{(\iota_2,0)}\in\hat{A}_n^1$, it belongs to $\mathcal{E}^1$. However, because $S^\neq(\gamma_0)=\{1,2\}=S^\neq(\gamma)\cup S^\neq((\iota_2,0))$, it follows from Corollary~\ref{cor:cor:important:theorem:commutators} that at least one of the generators $g_\sigma^\gamma$ or $g_{-\sigma\sigma_0}^{(\iota_2,0)}$ does not commute with $g_{\hat{\sigma}}^{\hat{\gamma}}$. This, in turn, leads to a violation of condition~\conditionref{cond:linear-extension:1}. As we have already seen, a failure of condition~\conditionref{cond:linear-extension:1} implies that $\g$ is infinite-dimensional.

        \argpart{Induction step} Let us proceed with the induction step and assume that for some $k\in\Np{}$ the following holds: whenever $g_{\sigma'}^{\gamma'}\in \mathcal{T}^{(j)}$ for some $j\in\{0,1,\ldots,k\}$ and $[v,g_{\sigma'}^{\gamma'}]\neq0$ for some $v\in\mathcal{E}^1$, the Lie algebra $\g$ is necessarily infinite-dimensional. Now suppose $g_{\sigma'}^{\gamma'}=:g_{\sigma_{k+1}}^{\gamma_{k+1}}\in\mathcal{T}^{(k+1)}$. By construction of the transport sets, there exists a generator $g_{\sigma_j}^{\gamma_j}\in\mathcal{T}^{(j)}$ for every $j\in\{0,1,\ldots,k\}$ such that, for all $j,j'\in\{0,1,\ldots,k,k+1\}$,  $[g_{\sigma_j}^{\gamma_{j}},g_{\sigma_{j'}}^{\gamma_{j'}}]\neq 0$ if and only if $|j-j'|=1$. By virtue of Corollary~\ref{cor:important:theorem:commutators} and Definition~\ref{definition:vector:spaces:A}, one must now have that $S^\neq(\gamma_k)\cap S^\neq(\gamma_{k+1})\neq \emptyset$, since $S^=(\gamma'')=\emptyset$ for every generator $g_{\sigma''}^{\gamma''}\in\hat{A}_n^2$. Without loss of generality, we choose a mode labeling such that $g_\sigma^\gamma=g_\sigma^{(\iota_1,0)}$ and $g_{\sigma_{k+1}}^{\gamma_{k+1}}=g_{\sigma_{k+1}}^{(\iota_1,\iota_2)}$. As in the base case, we obtain $[g_\sigma^\gamma,g_{\sigma_{k+1}}^{\gamma_{k+1}}]=\hat{\epsilon}g_{-\sigma\sigma_{k+1}}^{(\iota_2,0)}$, with $\hat{\epsilon}\in\{\pm\}$. Hence, again, $g_{-\sigma\sigma_{k+1}}^{(\iota_2,0)}\in\mathcal{E}^1$. However, by virtue of Corollary~\ref{cor:cor:important:theorem:commutators}, the generator $g_{\sigma_k}^{\gamma_k}$ does not commute with at least one of the generators $g_\sigma^\gamma$ or $g_{-\sigma\sigma_{k+1}}^{(\iota_2,0)}$. Thus we can replace the role of $g_{\sigma'}^{\gamma'}=g_{\sigma_{k+1}}^{\gamma_{k+1}}$ by $g_{\sigma_k}^{\gamma_k}$. The induction hypothesis then implies that $\g$ is infinite-dimensional, which completes the proof by induction.

        \conditionitem{cond:linear-extension:3}\label{branch:linear-extension:3} Suppose condition~\conditionref{cond:linear-extension:3} fails. In this case, we can choose any free Hamiltonian $X\in\mathcal{F}$. By antisymmetry, there exist two generators $g_{\sigma'}^{\gamma'}\in\mathcal{E}^1$ and $g_\sigma^\gamma\in\mathcal{G}^\mathrm{om}$ such that $[g_{\sigma'}^{\gamma'},g_\sigma^\gamma]\notin\hat{A}_n^0\oplus\hat{A}_n^=$. Since $S^\neq(\gamma)\cap S^=(\gamma)=\emptyset$, Proposition~\ref{consideration:05} applies to the three singleton families $\{X\}$, $\{g_{\sigma'}^{\gamma'}\}$ and $\{g_\sigma^\gamma\}$. Thus the Lie subalgebra $\lie{\{X,g_{\sigma'}^{\gamma'},g_\sigma^\gamma\}}$ of $\g$ is infinite-dimensional, making also $\g$ infinite-dimensional.

    \end{argbranches}

    \argpart{Proof of sufficient direction} Let us now proceed with the converse direction and suppose that conditions~\conditionref{cond:linear-extension:0}-\conditionref{cond:linear-extension:3} hold. Then $\lie{\mathcal{G}'}$ is finite dimensional, which is, by virtue of Corollary~\ref{cor:core:result}, equivalent to the fact that all the following conditions are satisfied:~\conditionref{cond:core-index:0}~$\mathfrak{g}_{\mathcal{G}_{\mathcal{F}}}:=\lie{\mathcal{G}_\mathcal{F}}$ is finite dimensional;~\conditionref{cond:core-index:1}~$\mathcal{G}_{\mathrm{co}}^\perp=\emptyset$;~\conditionref{cond:core-index:2}~$\Smax{\neq}{\mathcal{G}^\mathrm{om}\cup \mathcal{G}_\mathrm{co}^2\cup \mathcal{T}_\mathrm{co}(\mathcal{G}_\mathcal{F}^2)}\subseteq\Smin{0}{\mathcal{G}_\mathcal{F}^{d>2}\cup\mathcal{T}(\mathcal{G}_\mathcal{F}^2)\cup\mathcal{R}(\mathcal{G}_\mathcal{F}^2)}$;~\conditionref{cond:core-index:3}~$\Smax{\neq}{\mathcal{G}_\mathcal{F}^{d>2}\cup\mathcal{T}(\mathcal{G}_\mathcal{F}^2)\cup\mathcal{R}(\mathcal{G}_\mathcal{F}^2)}\subseteq\Smin{0}{\mathcal{G}^\mathrm{om}\cup \mathcal{G}_\mathrm{co}^2\cup \mathcal{T}_\mathrm{co}(\mathcal{G}_\mathcal{F}^2)}$;~\conditionref{cond:core-index:4}~$\Smax{\neq}{\mathcal{G}^\mathrm{om}\cup \mathcal{G}_\mathrm{co}^2\cup \mathcal{T}_\mathrm{co}(\mathcal{G}_\mathcal{F}^2)}\cap \Smax{=}{\mathcal{G}^\mathrm{om}}=\emptyset$. Recall moreover that, in this situation, we have $$\mathcal{G}'=\mathcal{F}\cup \mathcal{G}^\mathrm{om}\cup\mathcal{G}_\mathrm{co}^2\cup \mathcal{T}_\mathrm{co}(\mathcal{G}_\mathcal{F}^2)\cup\mathcal{G}_\mathcal{F}^{d>2}\cup\mathcal{T}(\mathcal{G}_\mathcal{F}^2)\cup\mathcal{R}(\mathcal{G}_\mathcal{F}^2),$$ where $\mathcal{R}(\mathcal{G}_\mathcal{F}^2):=\mathcal{G}_\mathcal{F}^2\setminus(\mathcal{T}(\mathcal{G}_\mathcal{F}^2)\cup\mathcal{T}_\mathrm{co}(\mathcal{G}_\mathcal{F}^2))$. Conditions~\conditionref{cond:core-index:2} and~\conditionref{cond:core-index:3} imply, by virtue of Theorem~\ref{important:theorem:commutators}, that $$[\mathcal{F}\cup \mathcal{G}^\mathrm{om}\cup\mathcal{G}_\mathrm{co}^2\cup \mathcal{T}_\mathrm{co}(\mathcal{G}_\mathcal{F}^2),\mathcal{G}_\mathcal{F}^{d>2}\cup\mathcal{T}(\mathcal{G}_\mathcal{F}^2)\cup\mathcal{R}(\mathcal{G}_\mathcal{F}^2)]\subseteq\{0\}.$$ For more details, see the proof of Corollary~\ref{cor:core:result}. By virtue of conditions~\conditionref{cond:linear-extension:1} and~\conditionref{cond:linear-extension:2} of the present lemma we similarly obtain $[\mathcal{E}^1,\mathcal{G}_\mathcal{F}^{d>2}\cup\mathcal{T}(\mathcal{G}_\mathcal{F}^2)]\subseteq\{0\}$.

    By virtue of Definition~\ref{def:transport:set}, we also have $[\mathcal{R}(\mathcal{G}_\mathcal{F}^2),\mathcal{G}_\mathcal{F}^\perp\cup\mathcal{T}(\mathcal{G}_\mathcal{F}^2)]\subseteq\{0\}$. Moreover, condition~\conditionref{cond:linear-extension:0} together with Lemma~\ref{lem:non:com:A:equal:and:1:2:om} implies that $[\mathcal{R}(\mathcal{G}_\mathcal{F}^2),\mathcal{G}_\mathcal{F}^=]\subseteq\{0\}$, otherwise a non-commuting pair $(g_\sigma^\gamma,g_+^{\tilde{\gamma}})\in\mathcal{R}(\mathcal{G}_\mathcal{F}^2)\times\mathcal{G}_\mathcal{F}^=$ would generate an infinite-dimensional subalgebra $\lie{g_\sigma^\gamma,g_+^{\tilde{\gamma}}}$ of $\g_{\mathcal{G}_\mathcal{F}}$, contradicting condition~\conditionref{cond:linear-extension:0}. Thus $[\mathcal{R}(\mathcal{G}_\mathcal{F}^2),\mathcal{G}_\mathcal{F}^{d>2}\cup\mathcal{T}(\mathcal{G}_\mathcal{F}^2)]\subseteq\{0\}$.
    Hence, by virtue of Lemma~\ref{lem:two:commuting:subsets:ideals:after:lieification}, the Lie algebra $\g$ decomposes as

    \begin{align*}
        \g=\lie{\mathcal{F}\cup \mathcal{G}^\mathrm{om}\cup\mathcal{G}_\mathrm{co}^2\cup \mathcal{T}_\mathrm{co}(\mathcal{G}_\mathcal{F}^2)\cup\mathcal{R}(\mathcal{G}_\mathcal{F}^2)\cup\mathcal{E}^1}+\lie{\mathcal{G}_\mathcal{F}^{d>2}\cup\mathcal{T}(\mathcal{G}_\mathcal{F}^2)}.
    \end{align*}
    Denote $\g_4:=\lie{\mathcal{G}_\mathcal{F}^{d>2}\cup\mathcal{T}(\mathcal{G}_\mathcal{F}^2)}$. This Lie algebra is clearly a subalgebra of $\g_{\mathcal{G}_\mathcal{F}}$ and is therefore finite dimensional  by virtue of condition~\conditionref{cond:core-index:0}. Thus, it remains to analyze the Lie algebra $\g_5:=\lie{\mathcal{F}\cup \mathcal{G}^\mathrm{om}\cup\mathcal{G}_\mathrm{co}^2\cup \mathcal{T}_\mathrm{co}(\mathcal{G}_\mathcal{F}^2)\cup\mathcal{R}(\mathcal{G}_\mathcal{F}^2)\cup\mathcal{E}^1}$.
    We begin by noting that condition~\conditionref{cond:linear-extension:3} of the present lemma is, according to Proposition~\ref{consideration:05}, equivalent to the requirement $\Smax{\neq}{\mathcal{E}^1}\cap \Smax{=}{\mathcal{G}^\mathrm{om}}=\emptyset$. Combining this observation with conditions~\conditionref{cond:core-index:3} and~\conditionref{cond:core-index:4}, and using Definition~\ref{definition:index:sets:2}, we obtain $\Smax{\neq}{\mathcal{E}^1\cup\mathcal{G}^\mathrm{om}\cup\mathcal{G}_\mathrm{co}^2\cup\mathcal{T}_\mathrm{co}(\mathcal{G}_\mathcal{F}^2)\cup\mathcal{R}(\mathcal{G}_\mathcal{F}^2)}\cap \Smax{=}{\mathcal{G}^\mathrm{om}}=\emptyset$. It therefore follows from Corollary~\ref{cor:thm:G:0:G:1:G:2:G:Om:iso:schroedinger:sp:tnm:ds:R:finite:dimensional} that the Lie algebra $\g_5$ is finite dimensional whenever the set $\mathcal{G}^\mathrm{om}\cup\mathcal{G}_\mathrm{co}^2\cup \mathcal{T}_\mathrm{co}(\mathcal{G}_\mathcal{F}^2)\cup\mathcal{R}(\mathcal{G}_\mathcal{F}^2)\cup\mathcal{E}^1$ is non-empty. If the set $\mathcal{G}^\mathrm{om}\cup\mathcal{G}_\mathrm{co}^2\cup \mathcal{T}_\mathrm{co}(\mathcal{G}_\mathcal{F}^2)\cup\mathcal{R}(\mathcal{G}_\mathcal{F}^2)\cup\mathcal{E}^1$ is empty, it holds that $\g_5=\vspan{\mathcal{F}}\subseteq\hat{A}_n^0$ making it also finite dimensional, since $\dim(\hat{A}_n^0)=n+1$. Consequently, since $\g=\g_5+\g_4$ is a sum of finite-dimensional Lie algebras, the full Lie algebra $\g$ is itself finite dimensional.
\end{proof}

\begin{lemma}\label{main:thm:extension:0:elements}
     Let $\mathcal{F}:=\{X^{(\ell)}:=\sum_{k=1}^{n} x^{(\ell)}_k(i a^\dag_k a_k)\}_{\ell\in\mathcal{L}}\subseteq\hat{A}_n^0$ be a non-empty set of free Hamiltonians for some index set $\mathcal{L}\subseteq\Np{}$, and let $\mathcal{G}':=\mathcal{F}\cup\mathcal{G}$ with $\mathcal{G}:=\left\{g_{\sigma_p}^{\gamma_p} \text{ for } p \in \mathcal{P} \text{ with } \abs{\mathcal{P}} < \infty,\;g_{\sigma_p}^{\gamma_p}\notin\hat{A}_n^0\oplus\hat{A}_n^1, \text{ and } \gamma_p=(\alpha^{(p)},\beta^{(p)})\in\Np{2n}\right\}$, where $\mathcal{G}$ is a finite set of generators. Let $\mathcal{E}^0=\{g_+^{\tau_k}\}_{k\in\mathcal{K}}\subseteq\hat{A}_n^0$ be a set of additional diagonal degree-two generators. The transport set in the hypotheses is that of the fixed base pair $(\mathcal{G},\mathcal{F})$ before adjoining $\mathcal{E}^0$. Note that $\mathcal{G}^0=\mathcal{G}^1=\emptyset$.
    
    Then the Lie algebra $\g:=\langle\mathcal{G}'\cup\mathcal{E}^0\rangle_\mathrm{Lie}$ is finite dimensional if and only if the conditions \setcounter{theoremcondition}{-1}\conditionmark\label{cond:diagonal-extension:0}~$\langle\mathcal{G}'\rangle_\mathrm{Lie}$ is finite dimensional, \conditionmark\label{cond:diagonal-extension:1}~$[\mathcal{G}^{\perp}_{\mathcal{F}},\mathcal{E}^0]\subseteq\{0\}$, and \conditionmark\label{cond:diagonal-extension:2}~$[\mathcal{T}(\mathcal{G}_\mathcal{F}^2),\mathcal{E}^0]\subseteq\{0\}$ are observed.
\end{lemma}

\begin{proof}
    The proof proceeds in the usual manner: we first show that a violation of any of the conditions~\conditionref{cond:diagonal-extension:0}-\conditionref{cond:diagonal-extension:2} forces $\g$ to be infinite-dimensional, and then verify that, under these conditions, $\g$ is indeed finite dimensional.

    \argpart{Proof of necessary direction} We start by negating the conditions and evaluating the consequences.
    \begin{argbranches}
        \conditionitem{cond:diagonal-extension:0}\label{branch:diagonal-extension:0} If condition~\conditionref{cond:diagonal-extension:0} is not satisfied, then $\g=\langle\mathcal{G}'\cup\mathcal{E}^0\rangle_\mathrm{Lie}$ is infinite-dimensional, since $\langle\mathcal{G}'\rangle_\mathrm{Lie}$ is an infinite-dimensional Lie subalgebra.

        \conditionitem{cond:diagonal-extension:1}\label{branch:diagonal-extension:1} If condition~\conditionref{cond:diagonal-extension:1} does not hold, there exists an element $g_{\hat{\sigma}}^{\hat{\gamma}}\in\mathcal{G}_\mathcal{F}^{d>2}$ that does not commute with an element $g_+^{\tau_k}\in\mathcal{E}^0$. However, by virtue of Lemma~\ref{lemma:no:om:elements:centralizer:x} and Definition~\ref{definition:vector:spaces:A}, one has that $\mathcal{G}_\mathcal{F}^{d>2}=\mathcal{G}_\mathcal{F}^=\cup\mathcal{G}_\mathcal{F}^\perp$. By virtue of Definition~\ref{definition:vector:spaces:A}, Proposition~\ref{important:chi:map:proposition}, and Lemma~\ref{obvious:lemma:first}, it follows that in the present situation $g_{\hat{\sigma}}^{\hat{\gamma}}\in\mathcal{G}_\mathcal{F}^=$ is not possible, since $[\hat{A}_n^0,\hat{A}_n^=]=\{0\}$. Hence, we must have $g_{\hat{\sigma}}^{\hat{\gamma}}\in\mathcal{G}_\mathcal{F}^\perp$. Lemma~\ref{obvious:lemma:first} now implies that both $g_+^{\hat{\gamma}}$, and $g_-^{\hat{\gamma}}$ belong to $\g$. Thus, by virtue of Lemma~\ref{lem:g:pm:perp:infinite:dimensional}, the Lie algebra $\g$ contains an infinite-dimensional Lie algebra and is therefore itself also infinite-dimensional.

        \conditionitem{cond:diagonal-extension:2}\label{branch:diagonal-extension:2} If condition~\conditionref{cond:diagonal-extension:2} fails, there exists a generator $g_\sigma^\gamma\in\mathcal{T}(\mathcal{G}_\mathcal{F}^2)$ and a generator $g_+^{\tau_k}\in\mathcal{E}^0$ such that $[g_\sigma^\gamma,g_+^{\tau_k}]\neq 0$. We will now show, by a case distinction, that $\g$ is in this situation infinite-dimensional.
        \begin{argcases}
            \item\label{case:diagonal-extension:1} $\boldsymbol{g_\sigma^\gamma\in\mathcal{T}^{(0)}}$\textbf{.} In this case there exists an element $g_{\hat{\sigma}}^{\hat{\gamma}}\in \mathcal{G}_\mathcal{F}^\perp$ such that $[g_{\hat{\sigma}}^{\hat{\gamma}},g_\sigma^\gamma]\neq 0$. By virtue of Lemma~\ref{obvious:lemma:first}, one has $[g_+^{\tau_k},g_\sigma^\gamma]=2\hat{\epsilon}g_{-\sigma}^{\gamma}$ for some $\hat{\epsilon}\in\{\pm\}$ and consequently $g_{-\sigma}^{\gamma}\in\g$. Hence, by virtue of Corollary~\ref{cor:lemma:infinite:algbera:A2:A:perp}, the Lie algebra $\g$ contains an infinite-dimensional Lie subalgebra and is therefore itself infinite-dimensional.

            \item\label{case:diagonal-extension:2}  $\boldsymbol{g_{\sigma}^{\gamma}=:g_{\sigma_\ell}^{\gamma_\ell}\in\mathcal{T}^{(\ell)}}$\textbf{.} Now suppose $g_{\sigma}^{\gamma}=:g_{\sigma_\ell}^{\gamma_\ell}\in\mathcal{T}^{(\ell)}$ for some integer $\ell>0$. Then, by construction, there exists a generator $g_{\sigma_j}^{\gamma_j}\in\mathcal{T}^{(j)}$ for every $j\in\{0,1,\ldots,\ell\}$,  such that $[g_{\sigma_j}^{\gamma_j},g_{\sigma_{j+1}}^{\gamma_{j+1}}]\neq 0$ for all $j\in\{0,1,\ldots,\ell-1\}$, while $[g_{\sigma_j}^{\gamma_j},g_{\sigma_{j'}}^{\gamma_{j'}}]=0$ for all $j,j'\in\{0,1,\ldots,\ell\}$ with $|j-j'|\neq 1$. Moreover, there exists a generator $g_{\hat{\sigma}}^{\hat{\gamma}}\in\mathcal{G}_\mathcal{F}^\perp$ such that $[g_{\hat{\sigma}}^{\hat{\gamma}},g_{\sigma_0}^{\gamma_0}]\neq0$ and $[g_{\hat{\sigma}}^{\hat{\gamma}},g_{\sigma_{j}}^{\gamma_j}]=0$ for all $j\in\{1,\ldots,\ell\}$. Without loss of generality, we choose a mode labeling such that $g_{\sigma_0}^{\gamma_0}=g_{\sigma_0}^{(\iota_1,\iota_2)}$. Since $[g_{\sigma_0}^{\gamma_0},g_{\sigma_1}^{\gamma_1}]\neq 0$, one has by virtue of Definition~\ref{definition:vector:spaces:A} and Corollary~\ref{cor:important:theorem:commutators}, either $g_{\sigma_1}^{\gamma_1}=g_{-\sigma_0}^{\gamma_0}$ or, without loss of generality, $g_{\sigma_1}^{\gamma_1}=g_{\sigma_1}^{(\iota_2,\iota_3)}$. The former case would immediately yield an infinite-dimensional Lie algebra $\g$, since $\g$ would then, by virtue of Corollary~\ref{cor:lemma:infinite:algbera:A2:A:perp}, contain an infinite-dimensional subalgebra. Thus, let us consider the latter case, where $g_{\sigma_1}^{\gamma_1}=g_{\sigma_1}^{(\iota_2,\iota_3)}$.
        If $\ell=1$, Lemma~\ref{obvious:lemma:first} and $[g_{\sigma_1}^{\gamma_1},g_+^{\tau_k}]\neq0$ give both phases $g_+^{(\iota_2,\iota_3)}$ and $g_-^{(\iota_2,\iota_3)}$ in $\g$. Bracketing these with the supplied $g_{\sigma_0}^{(\iota_1,\iota_2)}$ gives both phases on $(\iota_1,\iota_3)$. Bracketing the latter with the supplied $g_{\sigma_1}^{(\iota_2,\iota_3)}$ then gives both phases on $(\iota_1,\iota_2)$. Since $[g_{\hat\sigma}^{\hat\gamma},g_{\sigma_0}^{\gamma_0}]\neq0$, Corollary~\ref{cor:lemma:infinite:algbera:A2:A:perp} implies that $\g$ is infinite-dimensional. This settles $\ell=1$. Henceforth assume $\ell\geq2$.
        The mixer $g_{\sigma_2}^{\gamma_2}$ must now satisfy $[g_{\sigma_1}^{\gamma_1},g_{\sigma_2}^{\gamma_2}]\neq 0$.

        By virtue of Corollary~\ref{cor:important:theorem:commutators}, there are again two possibilities: either $g_{\sigma_2}^{\gamma_2}=g_{-\sigma_1}^{\gamma_1}$, or $|S^\neq(\gamma_1)\cap S^\neq(\gamma_2)|=1$. The former case is impossible, as it would imply, according to Corollary~\ref{cor:important:theorem:commutators}, that $[g_{\sigma_0}^{\gamma_0},g_{\sigma_2}^{\gamma_2}]\neq 0$, which is prohibited by the conditions that $g_{\sigma_0}^{\gamma_0}\in\mathcal{T}^{(0)}$ and $g_{\sigma_2}^{\gamma_2}\in\mathcal{T}^{(2)}$. Thus, we are left with the case $|S^\neq(\gamma_1)\cap S^\neq(\gamma_2)|=1$. Since the conditions that $g_{\sigma_0}^{\gamma_0}\in\mathcal{T}^{(0)}$ and $g_{\sigma_2}^{\gamma_2}\in\mathcal{T}^{(2)}$ clearly prohibit that $g_{\sigma_2}^{\gamma_2}=g_{\sigma_0}^{\gamma_0}$, Corollary~\ref{cor:important:theorem:commutators} enforces that $g_{\sigma_2}^{\gamma_2}=g_{\sigma_2}^{(\iota_3,\iota_p)}$ for some $p>3$. We choose, without loss of generality, $p=4$. Repeating this logic for the remaining generators $g_{\sigma_j}^{\gamma_j}$ allows us to write $g_{\sigma_j}^{\gamma_j}=g_{\sigma_j}^{(\iota_{j+1},\iota_{j+2})}$ for all $j\in\{0,1,\ldots,\ell\}$. Because $[g_{\sigma_{\ell}}^{\gamma_{\ell}},g_+^{\tau_k}]\neq0$, Lemma~\ref{obvious:lemma:first} implies that $g_+^{\gamma_\ell},g_-^{\gamma_\ell}\in \g$. Now recall that for indices $p<q<r$ one has
        \begin{align*}
            [g_\sigma^{(\iota_p,\iota_q)},g_{\sigma'}^{(\iota_q,\iota_r)}]&=\hat{\epsilon}g_{-\sigma\sigma'}^{(\iota_p,\iota_r)}\;&\;[g_\sigma^{(\iota_p,\iota_r)},g_{\sigma'}^{(\iota_q,\iota_r)}]&=\hat{\epsilon}'g_{-\sigma\sigma'}^{(\iota_p,\iota_q)}
        \end{align*}
        where $\hat{\epsilon},\hat{\epsilon}'\in\{\pm\}$ (see proof of Lemma~\ref{lem:symplectic:modes}).
        Thus, by commuting $g_{\sigma_{\ell-1}}^{\gamma_{\ell-1}}$ with both $g_{-\sigma_{\ell-1}}^{\gamma_\ell}$ and $g_{\sigma_{\ell-1}}^{\gamma_{\ell}}$, we obtain that $g_+^{(\iota_\ell,\iota_{\ell+2})},g_-^{(\iota_\ell,\iota_{\ell+2})}\in\g$. Next, we commute $g_{\sigma_{\ell-2}}^{\gamma_{\ell-2}}$ with both $g_{-\sigma_{\ell-2}}^{(\iota_\ell,\iota_{\ell+2})}$ and $g_{\sigma_{\ell-2}}^{(\iota_\ell,\iota_{\ell+2})}$, and continue this process for all $g_{\sigma_j}^{\gamma_j}$. This yields, in particular, that $g_+^{(\iota_1,\iota_{\ell+2})}$ and $g_-^{(\iota_1,\iota_{\ell+2})}\in\g$. We then proceed by computing the commutator of $g_{\sigma_{\ell}}^{\gamma_{\ell}}$ with both $g_{-\sigma_{\ell}}^{(\iota_1,\iota_{\ell+2})}$ and $g_{\sigma_{\ell}}^{(\iota_1,\iota_{\ell+2})}$, which implies that $g_+^{(\iota_1,\iota_{\ell+1})},g_-^{(\iota_1,\iota_{\ell+1})}\in\g$. Iterating this procedure for the remaining $g_{\sigma_j}^{\gamma_j}$ finally reveals that $g_+^{(\iota_1,\iota_2)}=g_+^{\gamma_0}$ and $g_-^{(\iota_1,\iota_2)}=g_-^{\gamma_0}$ belong to $\g$. Hence, by virtue of Corollary~\ref{cor:lemma:infinite:algbera:A2:A:perp}, $\g$ contains an infinite-dimensional Lie algebra and is therefore also infinite-dimensional.
        This concludes Case~\ref{case:diagonal-extension:2}.
        \end{argcases}
    \end{argbranches}

    \argpart{Proof of sufficient direction} The converse direction follows analogously to the proof of the corresponding implication in Lemma~\ref{main:thm:extension:1:elements}. Let us discuss this in more detail.

    First observe that, by virtue of Lemma~\ref{obvious:lemma:first}, one has $[\mathcal{E}^0,\mathcal{E}^0]\subseteq\{0\}$ and $[\mathcal{E}^0,\mathcal{F}\cup\mathcal{G}^=]\subseteq\{0\}$. Next, we recognize that, by virtue of conditions~\conditionref{cond:diagonal-extension:1} and~\conditionref{cond:diagonal-extension:2}, $[\mathcal{E}^0,\mathcal{G}_\mathcal{F}^\perp\cup \mathcal{T}(\mathcal{G}_\mathcal{F}^2)]\subseteq\{0\}$. Now, suppose that $[\mathcal{E}^0,\mathcal{R}(\mathcal{G}_\mathcal{F}^2)]\not\subseteq\{0\}$. Then there exists a generator $g_+^{\tau_k}\in\mathcal{E}^0$ and a generator $g_{\sigma}^{\gamma}\in\mathcal{R}(\mathcal{G}_\mathcal{F}^2)$ such that $[g_+^{\tau_k},g_\sigma^\gamma]\neq 0$. Corollary~\ref{cor:cor:important:theorem:commutators} now implies that $k\in S^\neq(\gamma)$ and consequently $k\in\Smax{\neq}{\mathcal{R}(\mathcal{G}_\mathcal{F}^2)}$. Before we proceed, we briefly need to analyze again the commutation relation of the set $\mathcal{R}(\mathcal{G}_\mathcal{F}^2)$ with the remaining sets that comprise $\mathcal{G}$. By virtue of Definition~\ref{def:transport:set} and the observation that, according to Lemma~\ref{lemma:no:om:elements:centralizer:x}, one has $\mathcal{G}^1=\mathcal{G}^1_\mathrm{co}=\emptyset$ and $\mathcal{G}^\mathrm{om}=\mathcal{G}^\mathrm{om}_\mathrm{co}$, it follows that
    \begin{align*}
        [\mathcal{R}(\mathcal{G}_\mathcal{F}^2),\mathcal{F}\cup\mathcal{G}^2_\mathrm{co}\cup\mathcal{T}_\mathrm{co}(\mathcal{G}_\mathcal{F}^2)\cup\mathcal{G}^\mathrm{om}\cup \mathcal{G}_\mathcal{F}^\perp\cup\mathcal{T}(\mathcal{G}_\mathcal{F}^2)]\subseteq\{0\}.
    \end{align*}
    This only leaves covering the commutation relations of $\mathcal{R}(\mathcal{G}_\mathcal{F}^2)$ with $\mathcal{G}_\mathrm{co}^\perp$ and $\mathcal{G}_\mathcal{F}^==\mathcal{G}^=$. By virtue of condition~\conditionref{cond:diagonal-extension:0} of the present lemma and condition~\conditionref{cond:core-index:1} of Corollary~\ref{cor:core:result}, we have $\mathcal{G}_\mathrm{co}^\perp=\emptyset$. Now suppose that $[\mathcal{R}(\mathcal{G}_\mathcal{F}^2),\mathcal{G}_\mathcal{F}^=]\not\subseteq\{0\}$. Then, there exist generators $g_{\sigma'}^{\gamma'}\in \mathcal{R}(\mathcal{G}_\mathcal{F}^2)$ and $g_{\hat{\sigma}}^{\hat{\gamma}}\in\mathcal{G}_\mathcal{F}^=$ that do not commute. By virtue of Lemma~\ref{lem:non:com:A:equal:and:1:2:om}, the Lie algebra generated by these two elements is infinite-dimensional. Both belong to $\mathcal{G}_\mathcal{F}\setminus\mathcal{E}^0$, since $\mathcal{R}(\mathcal{G}_\mathcal{F}^2)\cup\mathcal{G}_\mathcal{F}^=\subseteq\mathcal{G}_\mathcal{F}$ and $\mathcal{G}\cap\mathcal{E}^0=\emptyset$. In particular, $\mathcal{G}_\mathcal{F}\setminus\mathcal{E}^0=\mathcal{G}_\mathcal{F}$. It follows that $$\lie{\{g_{\sigma'}^{\gamma'},g_{\hat{\sigma}}^{\hat{\gamma}}\}}\subseteq\lie{\mathcal{G}_\mathcal{F}\setminus\mathcal{E}^0}=\lie{\mathcal{G}_\mathcal{F}}\subseteq\lie{\mathcal{G}'},$$ contradicting condition~\conditionref{cond:diagonal-extension:0} of the present lemma. Hence,
    \begin{align*}
        [\mathcal{R}(\mathcal{G}_\mathcal{F}^2),\mathcal{F}\cup\mathcal{G}^2_\mathrm{co}\cup\mathcal{T}_\mathrm{co}(\mathcal{G}_\mathcal{F}^2)\cup\mathcal{G}^\mathrm{om}\cup \mathcal{G}_\mathcal{F}^\perp\cup\mathcal{T}(\mathcal{G}_\mathcal{F}^2)\cup\mathcal{G}_\mathcal{F}^=]\subseteq\{0\}.
    \end{align*}
    By virtue of conditions~\conditionref{cond:core-index:2} and~\conditionref{cond:core-index:3} of Corollary~\ref{cor:core:result}, one must now have that $\Smax{\neq}{\mathcal{R}(\mathcal{G}_\mathcal{F}^2)}\subseteq\Smin{0}{\mathcal{G}^2_\mathrm{co}\cup\mathcal{T}_\mathrm{co}(\mathcal{G}_\mathcal{F}^2)\cup\mathcal{G}^\mathrm{om}}$ and $\Smax{\neq}{\mathcal{G}^2_\mathrm{co}\cup\mathcal{T}_\mathrm{co}(\mathcal{G}_\mathcal{F}^2)\cup\mathcal{G}^\mathrm{om}}\subseteq\Smin{0}{\mathcal{R}(\mathcal{G}_\mathcal{F}^2)}$. It follows consequently from Theorem~\ref{important:theorem:commutators} that $g_+^{\tau_k}$ commutes with all elements in $\mathcal{F}\cup\mathcal{G}^2_\mathrm{co}\cup\mathcal{T}_\mathrm{co}(\mathcal{G}_\mathcal{F}^2)\cup\mathcal{G}^\mathrm{om}\cup \mathcal{G}_\mathcal{F}^\perp\cup\mathcal{T}(\mathcal{G}_\mathcal{F}^2)\cup\mathcal{G}_\mathcal{F}^=$. This motivates the definition of the following disjoint decomposition of the set $\mathcal{E}^0$:
    \begin{align*}
        \mathcal{E}_\mathcal{N}^0&:=\left\{g_+^{\tau_k}\in\mathcal{E}^0\,:\;k\notin\Smax{\neq}{\mathcal{R}(\mathcal{G}_\mathcal{F}^2)}\right\},\;&\;\mathcal{E}_\mathcal{R}^0&:=\left\{g_+^{\tau_k}\in \mathcal{E}^0\,:\;k\in\Smax{\neq}{\mathcal{R}(\mathcal{G}_\mathcal{F}^2)}\right\}.
    \end{align*}

    Hence, one has
    \begin{align*}
        [\mathcal{R}(\mathcal{G}_\mathcal{F}^2)\cup\mathcal{E}_\mathcal{R}^0,\mathcal{F}\cup\mathcal{E}_\mathcal{N}^0\cup\mathcal{G}^2_\mathrm{co}\cup\mathcal{T}_\mathrm{co}(\mathcal{G}_\mathcal{F}^2)\cup\mathcal{G}^\mathrm{om}\cup \mathcal{G}_\mathcal{F}^\perp\cup\mathcal{T}(\mathcal{G}_\mathcal{F}^2)\cup\mathcal{G}_\mathcal{F}^=]\subseteq\{0\},
    \end{align*}
    while, by virtue of the same argument as in the proof of Lemma~\ref{main:thm:extension:1:elements} and the previous observations,
    \begin{align*}
        [\mathcal{G}_\mathcal{F}^\perp\cup\mathcal{T}(\mathcal{G}_\mathcal{F}^2)\cup\mathcal{G}_\mathcal{F}^=,\mathcal{F}\cup\mathcal{E}_\mathcal{N}^0\cup\mathcal{G}^2_\mathrm{co}\cup\mathcal{T}_\mathrm{co}(\mathcal{G}_\mathcal{F}^2)\cup\mathcal{G}^\mathrm{om} \cup \mathcal{R}(\mathcal{G}_\mathcal{F}^2)\cup\mathcal{E}_\mathcal{R}^0]\subseteq\{0\}.
    \end{align*}
    Therefore, $\g$ decomposes as
    \begin{align*}
        \g=\lie{\mathcal{F}\cup\mathcal{E}_\mathcal{N}^0\cup\mathcal{G}^2_\mathrm{co}\cup\mathcal{T}_\mathrm{co}(\mathcal{G}_\mathcal{F}^2)\cup\mathcal{G}^\mathrm{om}}+\lie{ \mathcal{R}(\mathcal{G}_\mathcal{F}^2)\cup\mathcal{E}_\mathcal{R}^0}+\lie{\mathcal{G}_\mathcal{F}^\perp\cup\mathcal{T}(\mathcal{G}_\mathcal{F}^2)\cup\mathcal{G}_\mathcal{F}^=}.
    \end{align*}
    Since
    \begin{align*}
        \g_6:=\lie{\mathcal{G}_\mathcal{F}^\perp\cup\mathcal{T}(\mathcal{G}_\mathcal{F}^2)\cup\mathcal{G}_\mathcal{F}^=}\subseteq\lie{\mathcal{G}_\mathcal{F}\setminus\mathcal{E}^0}=\lie{\mathcal{G}_\mathcal{F}}\subseteq\lie{\mathcal{G}'},
    \end{align*}
    condition~\conditionref{cond:diagonal-extension:0} of the present lemma implies that $\g_6$ is finite dimensional. Similarly, one can also conclude, by virtue of the same reasoning as before, that $\g_8:=\lie{\mathcal{F}\cup\mathcal{E}_\mathcal{N}^0\cup\mathcal{G}^2_\mathrm{co}\cup\mathcal{T}_\mathrm{co}(\mathcal{G}_\mathcal{F}^2)\cup\mathcal{G}^\mathrm{om}}$ is finite dimensional due to Corollary~\ref{cor:thm:G:0:G:1:G:2:G:Om:iso:schroedinger:sp:tnm:ds:R:finite:dimensional}, provided that $\mathcal{G}^2_\mathrm{co}\cup\mathcal{T}_\mathrm{co}(\mathcal{G}_\mathcal{F}^2)\cup\mathcal{G}^\mathrm{om}$ is non-empty. Otherwise $\g_8$ is an abelian Lie subalgebra of $\hat{A}_n^0$ and therefore finite dimensional. Finally, the Lie algebra $\g_7:=\lie{ \mathcal{R}(\mathcal{G}_\mathcal{F}^2)\cup\mathcal{E}_\mathcal{R}^0}$ is finite dimensional, as its generating elements are all of degree two. By virtue of Lemma~\ref{lemma:weyl-degree}\conditionref{cond:weyl-degree:commutator}, it follows that all elements of $\g_7$ must be of degree two or smaller. As there are only finitely many such generators, $\g_7$ must be finite dimensional. Therefore, $\g$ is, as the sum of finite-dimensional Lie algebras, itself finite dimensional.
\end{proof}

\subsection{Main finiteness theorem}
In this subsection we combine the core criterion (Theorem~\ref{core:result:initial:version}) with its extensions (Lemma~\ref{main:thm:extension:1:elements} and Lemma~\ref{main:thm:extension:0:elements}) to obtain a single necessary-and-sufficient condition for the finite-dimensionality of the full Lie algebra $\g:=\lie{\mathcal{F}\cup\mathcal{G}}$, induced by a non-empty set of free Hamiltonians $\mathcal{F}$ and a finite set of generators $\mathcal{G}$\footnote{Here, the set $\mathcal{G}$ denotes a finite generic container of generators; the earlier exclusion of terms from $\hat{A}_n^0\oplus\hat{A}_n^1$ is no longer imposed.}.  In addition, we construct an explicit finite-dimensional encompassing Lie algebra that contains $\g$ whenever $\g$ is finite dimensional and determine its structural decomposition.

For readability, we furthermore adopt the conventions $\mathfrak{su}(0):=\{0\}$, $\mathfrak{sp}(0,\R):=\{0\}$, $\mathfrak{h}_0:=\R$,  $\ttn_m(\emptyset):=\{0\}$ for all $m\in\Np{}$, and $\R^0:=\{0\}$.

\begin{theorem}\label{main:theorem}
    Let $\mathcal{F}:=\{X^{(\ell)}:=\sum_{k=1}^{n} x^{(\ell)}_k(i a^\dag_k a_k)\}_{\ell\in\mathcal{L}}\subseteq\hat{A}_n^0$ be a non-empty set of free Hamiltonians for some index set $\mathcal{L}\subseteq\Np{}$, and let $\mathcal{G}':=\mathcal{F}\cup\mathcal{G}$ with $\mathcal{G}=\left\{g_{\sigma_p}^{\gamma_p} \text{ for } p \in \mathcal{P} \text{ with } \abs{\mathcal{P}} < \infty,\text{ and } \gamma_p=(\alpha^{(p)},\beta^{(p)})\in\Np{2n}\right\}$,
    where $\mathcal{G}$ is a finite set of generators. Furthermore, let $\mathfrak{g}:=\langle\mathcal{G}'\rangle_{\mathrm{Lie}}$ and $\mathfrak{g}_{\mathcal{G}_{\mathcal{F}}}:=\langle\mathcal{G}_{\mathcal{F}}\rangle_{\mathrm{Lie}}$ denote the Lie algebras generated by the sets of operators $\mathcal{G}'$ and $\mathcal{G}_{\mathcal{F}}:=\mathcal{G}\cap C_{\hat{A}_n}(\mathcal{F})$, respectively.
    Then, the Lie algebra $\mathfrak{g}$ is finite dimensional if and only if all of the following conditions are observed:
     \begin{argconditions}[start=0]
        \item\label{cond:finiteness:0}$\mathfrak{g}_{\mathcal{G}_{\mathcal{F}}}$ is finite dimensional;
        \item\label{cond:finiteness:1}$\mathcal{G}_{\mathrm{co}}^\perp=\emptyset$;
        \item\label{cond:finiteness:2}$\Smax{\neq}{\mathcal{G}^\mathrm{om}\cup \mathcal{G}_\mathrm{co}^2\cup \mathcal{T}_\mathrm{co}(\mathcal{G}_\mathcal{F}^2)\cup\mathcal{G}^1}\subseteq\Smin{0}{\mathcal{G}_\mathcal{F}^{d>2}\cup\mathcal{T}(\mathcal{G}_\mathcal{F}^2)}$;
        \item\label{cond:finiteness:3}$\Smax{\neq}{\mathcal{G}_\mathcal{F}^{d>2}\cup\mathcal{T}(\mathcal{G}_\mathcal{F}^2)}\subseteq\Smin{0}{\mathcal{G}^\mathrm{om}\cup \mathcal{G}_\mathrm{co}^2\cup \mathcal{T}_\mathrm{co}(\mathcal{G}_\mathcal{F}^2)\cup\mathcal{G}^1\cup\mathcal{G}^0}$;
        \item\label{cond:finiteness:4}$\Smax{\neq}{\mathcal{G}^\mathrm{om}\cup \mathcal{G}_\mathrm{co}^2\cup \mathcal{T}_\mathrm{co}(\mathcal{G}_\mathcal{F}^2)\cup\mathcal{G}^1}\cap \Smax{=}{\mathcal{G}^\mathrm{om}}=\emptyset$.
    \end{argconditions}

    Moreover, if $\g$ is finite dimensional, then $\g\subseteq \tilde{\g}+\mathfrak{h}$, where $\tilde{\g}\cap\mathfrak{h}\subseteq\mathcal{Z}(\tilde{\g})$, $[\tilde{\g},\mathfrak{h}]\subseteq\{0\}$, and $\tilde{\g}$ is a finite-dimensional Lie subalgebra of $\hat{A}_n$. In the notation of Definition~\ref{def:symplectic:modes},
    \begin{align*}
        \mathfrak{sp}(S_1)=\vspan*{g_\sigma^{(\iota_p,\iota_q)},g_\sigma^{(\iota_p+\iota_q,0)},g_\sigma^{(2\iota_r,0)},g_+^{\tau_r}+i\,:\,p,q,r\in S_1,\ p<q,\ \sigma\in\{\pm\}},
    \end{align*}
    where $S_1$ is specified below. The structural decomposition of $\tilde{\g}$ is
    \begin{align}
        \tilde{\g}&=\biggl[\biggl(\mathfrak{sp}(S_1)
        \ltimes\vspan*{g_\sigma^{(\iota_p,0)},g_+^{0}\;:\;\sigma\in\{\pm\},\,p\in S_1}\biggl)\nonumber\\
        &\qquad\qquad\qquad\ltimes\vspan*{g_\sigma^{(\iota_p,0)}a^{\tilde{\gamma}},g_+^{\tilde{\gamma}'}\,:\,\sigma\in\{\pm\},\,p\in S_1,\,\tilde{\gamma}\in\mathcal{M}^=(\mathcal{G}^\mathrm{om}),\,\tilde{\gamma}'\in\mathcal{M}_2^=(\mathcal{G}^\mathrm{om})\setminus\{0\}}\biggr]\nonumber\\
        &\qquad\oplus\operatorname{span}\left\{\sum_{k\in S_2}(ia_k^\dag a_k),\,X^{(\ell)}_\mathrm{red}:=\sum_{k\in S_3} x_k^{(\ell)}(ia_k^\dag a_k)\,:\,\ell\in\mathcal{L}\right\}\nonumber\\
        &\qquad\oplus \vspan*{g_+^{\tau_p}\,:\;p\in S_4}\nonumber\\
        &\qquad\oplus \vspan*{g_\sigma^{(\iota_p,\iota_q)},g_+^{\tau_p}-g_+^{\tau_q}\;:\;p,q\in S_2,\,p<q,\,\sigma\in\{\pm\}}\nonumber\\
        &\qquad\oplus\vspan*{\mathcal{G}_\mathcal{F}^=\setminus\left\{g_+^{\tilde{\gamma}'}\,:\,\tilde{\gamma}'\in\mathcal{M}_2^=(\mathcal{G}^\mathrm{om})\setminus\{0\}\right\}}\nonumber\\
        &\qquad\oplus\vspan*{C_{\mathcal{R}(\mathcal{G}_\mathcal{F}^2)}(\mathcal{R}(\mathcal{G}_\mathcal{F}^2)\cup\mathcal{G}^0)},
    \end{align}
    with
    \begin{align*}
        S_1&=\Smax{\neq}{\mathcal{G}^1\cup\mathcal{G}_\mathrm{co}^2\cup\mathcal{T}_\mathrm{co}(\mathcal{G}_\mathcal{F}^2)\cup\mathcal{G}^\mathrm{om}},\;&\;S_2&=\Smax{\neq}{\mathcal{R}(\mathcal{G}_\mathcal{F}^2)\setminus C_{\mathcal{R}(\mathcal{G}_\mathcal{F}^2)}(\mathcal{R}(\mathcal{G}_\mathcal{F}^2)\cup\mathcal{G}^0)},\\
        S_3&= \{1,\ldots,n\}\setminus (S_1\cup S_2\cup \Smax{=}{\mathcal{G}^0}\cup\Smax{=}{\mathcal{G}^\mathrm{om}}),\;&\;S_4&=\Smax{=}{\mathcal{G}^0}\setminus(S_1\cup S_2\cup\Smax{=}{\mathcal{G}^\mathrm{om}}),
    \end{align*}
    whereas $\mathfrak{h}=\lie{\mathcal{G}_\mathcal{F}^\perp\cup\mathcal{T}(\mathcal{G}_\mathcal{F}^2)}$. In other words,
    \begin{align}
        \tilde{\g}\cong \left[\left(\mathfrak{sp}(2m_1,\R)\ltimes\mathfrak{h}_{m_1}\right)\ltimes\ttn_{m_1}(\mathcal{M}^=(\mathcal{G}^\mathrm{om}))\right]\oplus\mathfrak{su}(m_2)\oplus\R^{m_3},
    \end{align}
    for suitable $m_1,m_2,m_3\in\Np{}$.
\end{theorem}

We leave it to the interested reader to verify that $\tilde{\g}\cap \mathfrak{h}\subseteq\mathcal{Z}(\tilde{\g})\cap(\hat{A}_n^0\oplus\hat{A}_n^=)$ holds.

\begin{remark}
    In the proof below, we begin by showing the necessary direction by assuming that $\g$ is finite-dimensional and then proving that conditions~\conditionref{cond:finiteness:0}-\conditionref{cond:finiteness:4} must all hold. Negating, for example, condition~\conditionref{cond:finiteness:1} gives a generator $g_\sigma^\gamma\in \mathcal{G}_\mathrm{co}^\perp$, which, by virtue of definition, does not commute with at least one free Hamiltonian $X\in \mathcal{F}$. Commuting $g_\sigma^\gamma$ with such an $X$ then produces, up to a non-zero prefactor, the complementary generator $g_{-\sigma}^\gamma$, which therefore also belongs to $\g$. The pair of complementary generators $g_+^\gamma,g_-^\gamma$ can then be used to construct a Commutator Chain of Type II whose elements have strictly increasing degree, contradicting the assumption that $\g$ is finite-dimensional. 
    
    The general idea of this part of the proof is to first apply the core criterion of Corollary~\ref{cor:core:result} to the set $\mathcal{F}\cup\bar{\mathcal{G}}$, where $\bar{\mathcal{G}}:=\mathcal{G}\setminus(\mathcal{G}^0\cup\mathcal{G}^1)$ satisfies the requirement of this corollary  that the control set does not contain generators from $\hat{A}_n^0\oplus\hat{A}_n^1$. We then add back the sets $\mathcal{G}^1$ and $\mathcal{G}^0$ separately and apply Lemmata~\ref{main:thm:extension:1:elements} and~\ref{main:thm:extension:0:elements}, respectively. The main difficulty arises when treating conditions~\conditionref{cond:finiteness:2} and~\conditionref{cond:finiteness:3}. Here, we must consider the possibility that a generator in $\mathcal{G}_\mathcal{F}^\perp$ may commute with all generators in $\mathcal{G}_\mathrm{co}$ but still be linked to one such generator via a sequence of consecutively non-commuting mode-mixers in $\mathcal{G}_\mathcal{F}^2$. The layers of the transport and co-transport sets $\mathcal{T}(\mathcal{G}_\mathcal{F}^2)$ and $\mathcal{T}_\mathrm{co}(\mathcal{G}_\mathcal{F}^2)$ record these links from the two ends. Adjoining the set $\mathcal{G}^1$ to the set $\bar{\mathcal{G}}$ can enlarge the corresponding co-transport set.

    For the sufficient direction, we assume that all five conditions~\conditionref{cond:finiteness:0}-\conditionref{cond:finiteness:4} hold. Here, we separate the elements from $\mathcal{F}\cup\mathcal{G}$ into three distinct mutually commuting families. By virtue of Lemma~\ref{lem:two:commuting:subsets:ideals:after:lieification}, the Lie algebra $\g$ is the vector-sum of the three commuting Lie algebras generated by these families. Condition~\conditionref{cond:finiteness:0} allows us to conclude that two of these families generate finite-dimensional Lie algebras because they are contained in $\g_{\mathcal{G}_\mathcal{F}}$, which is assumed to be finite-dimensional. For the remaining family, finite-dimensionality follows from Corollary~\ref{cor:thm:G:0:G:1:G:2:G:Om:iso:schroedinger:sp:tnm:ds:R:finite:dimensional} when there exists at least one element in this family that does not commute with a free Hamiltonian in $\mathcal{F}$. Otherwise, this family is contained in the finite-dimensional abelian Lie algebra $\hat{A}_n^0$ and therefore generates a finite-dimensional Lie algebra.

    Finally, we construct the encompassing algebra by adjoining suitable linear, quadratic and diagonal generators, together with specific optomechanical-type generators. We then confirm that the enlarged algebra $\tilde{\g}+\mathfrak{h}$ contains $\g$ and is still finite-dimensional. We furthermore confirm that $\tilde{\g}$ satisfies the claimed isomorphism property.
\end{remark}

\begin{proof}
    
    The proof proceeds in three steps. First, we assume that $\g$ is finite dimensional, and show that conditions~\conditionref{cond:finiteness:0}-\conditionref{cond:finiteness:4} must hold. For this implication, we apply the core finiteness criterion and the two extension lemmata separately to subalgebras of $\g$, taking account of the full co-transport set. For the converse direction, we assume that conditions~\conditionref{cond:finiteness:0}-\conditionref{cond:finiteness:4} are satisfied and prove that $\g$ is, in this case, finite dimensional. Finally, under finite-dimensionality of $\g$, we construct an explicit finite-dimensional encompassing Lie algebra and identify its structural decomposition.

    \argpart{Proof of necessary direction} Assume henceforth that $\g$ is finite dimensional.
    Replacing $\mathcal{F}$ by a spanning subfamily of $\vspan{\mathcal{F}}$ does not alter the generated algebra nor its centralizer. Consequently it leaves $\mathcal{G}_\mathcal{F}$, all its sectors, and the transport and co-transport sets unchanged. Since $\vspan{\mathcal{F}}\subseteq \hat{A}_n^0$ and $\dim(\hat{A}_n^0)=n+1$, the replacement spanning subfamily can be chosen to be finite. We may therefore assume, without loss of generality, that $\mathcal{F}$ is finite. In order to apply Corollary~\ref{cor:core:result}, Lemma~\ref{main:thm:extension:1:elements}, and Lemma~\ref{main:thm:extension:0:elements} separately, we have to decompose $\mathcal{G}$ into subsets satisfying the original assumptions of these results. That is, we define the set $$\Bar{\mathcal{G}}:=\mathcal{G}\setminus(\mathcal{G}^0\cup \mathcal{G}^1)$$ and apply Corollary~\ref{cor:core:result} to $\bar{\mathcal{G}}$. We apply Lemmata~\ref{main:thm:extension:1:elements} and~\ref{main:thm:extension:0:elements} separately to this base family with $\mathcal{E}^1=\mathcal{G}^1$ and $\mathcal{E}^0=\mathcal{G}^0\setminus\{g_+^0\}$, respectively. Each resulting Lie algebra $\lie{\mathcal{F}\cup\Bar{\mathcal{G}}}$, $\lie{\mathcal{F}\cup\Bar{\mathcal{G}}\cup\mathcal{G}^1}$, and $\lie{\mathcal{F}\cup\Bar{\mathcal{G}}\cup\mathcal{G}^0}$ is a Lie subalgebra of $\g$ and therefore finite dimensional. The scalar generator can be omitted from these applications because it is central. {Passing from $\mathcal{G}$ to $\Bar{\mathcal{G}}$ clearly leaves the sets $\mathcal{G}_\mathcal{F}^2$, $\mathcal{G}_\mathcal{F}^\perp$, $\mathcal{G}_\mathcal{F}^{d>2}$, and $\mathcal{T}(\mathcal{G}_\mathcal{F}^2)$ unchanged. However, the reduced non-central family $\mathcal{G}_\mathrm{co}$ does generally not coincide with $\bar{\mathcal{G}}_\mathrm{co}$, because any generator from $\hat{A}_n^1$ does by virtue of Lemma~\ref{lemma:no:om:elements:centralizer:x} not commute with every free Hamiltonian in $\mathcal{F}$. Instead $\mathcal{G}_\mathrm{co}$ is the disjoint union $\mathcal{G}_\mathrm{co}=\bar{\mathcal{G}}_\mathrm{co}\cup \mathcal{G}^1$, since $\mathcal{G}^0$ commutes with every $\mathcal{F}$. Thus, it is important to distinguish between the co-transport set $\bar{\mathcal{T}}_\mathrm{co}(\bar{\mathcal{G}}_\mathcal{F}^2)$ seeded by the set $\bar{\mathcal{G}}_\mathrm{co}$ and the co-transport set $\mathcal{T}_\mathrm{co}(\mathcal{G}_\mathcal{F}^2)$ constructed from the full supplied family $\mathcal{G}$.
    
    \begin{argbranches}
        \namedproofitem{\getrefnumber{cond:finiteness:0}}{Condition~\conditionref{cond:finiteness:0}.}\label{branch:nec:finiteness:0} The Lie algebra $\g_{\mathcal{G}_\mathcal{F}}$ is a Lie subalgebra of $\g$, so it is finite dimensional.
        \namedproofitem{\getrefnumber{cond:finiteness:1}}{Condition~\conditionref{cond:finiteness:1}.} Since $\bar{\mathcal{G}}_\mathrm{co}^\perp=\mathcal{G}_\mathrm{co}^\perp$, and because the Lie algebra $\lie{\mathcal{F}\cup \bar{\mathcal{G}}}$ is a subalgebra of $\g$ and must therefore be finite dimensional, condition~\conditionref{cond:core-index:1} of Corollary~\ref{cor:core:result} applied to $\mathcal{F}\cup \bar{\mathcal{G}}$ requires $\mathcal{G}_\mathrm{co}^\perp$ to be empty.
        \namedproofitem{\getrefnumber{cond:finiteness:2}}{Condition~\conditionref{cond:finiteness:2}.} {\normalcolor Since $\g$ is finite dimensional, its Lie subalgebra $\lie{\mathcal{F}\cup \bar{\mathcal{G}}\cup \mathcal{G}^1}$ must also be finite dimensional. Thus, we may apply Lemma~\ref{main:thm:extension:1:elements} to the set $\mathcal{F}\cup\bar{\mathcal{G}}\cup \mathcal{G}^1$.} There conditions~\conditionref{cond:linear-extension:1} and~\conditionref{cond:linear-extension:2} imply that $[\bar{\mathcal{G}}_\mathcal{F}^{d>2}\cup\bar{\mathcal{T}}(\bar{\mathcal{G}}_\mathcal{F}^2),\mathcal{G}^1]\subseteq \{0\}$. However, as noted before, it holds that $\bar{\mathcal{G}}_\mathcal{F}^{d>2}={\mathcal{G}}_\mathcal{F}^{d>2}$ and $\bar{\mathcal{T}}(\bar{\mathcal{G}}_\mathcal{F}^2)={\mathcal{T}}({\mathcal{G}}_\mathcal{F}^2)$. Thus, we have that
        \begin{align*}
            [\mathcal{G}_\mathcal{F}^{d>2}\cup\mathcal{T}(\mathcal{G}_\mathcal{F}^2),\mathcal{G}^1]\subseteq\{0\},
        \end{align*}
        where we used the equalities $\bar{\mathcal{G}}_\mathcal{F}^{d>2}=\mathcal{G}_\mathcal{F}^{d>2}$ and $\bar{\mathcal{T}}(\bar{\mathcal{G}}_\mathcal{F}^2)=\mathcal{T}(\mathcal{G}_\mathcal{F}^2)$ established above.
        We may now apply Corollary~\ref{cor:cor:important:theorem:commutators} and Lemma~\ref{lem:single:to:multiple:set:condition} to obtain the conditions
        \begin{align}\label{eqn:main:thm:nec:condition:ii:1}
            \Smax{\neq}{\mathcal{G}^1}\subseteq\Smin{0}{\mathcal{G}_\mathcal{F}^{d>2}\cup\mathcal{T}(\mathcal{G}_\mathcal{F}^2)},\qquad\text{and}\qquad \Smax{\neq}{\mathcal{G}_\mathcal{F}^{d>2}\cup\mathcal{T}(\mathcal{G}_\mathcal{F}^2)}\subseteq\Smin{0}{\mathcal{G}^1}.
        \end{align}
        Similarly, since furthermore $\bar{\mathcal{G}}^\mathrm{om}=\mathcal{G}^\mathrm{om}$ and $\bar{\mathcal{G}}_\mathrm{co}^2=\mathcal{G}_\mathrm{co}^2$, one has by virtue of conditions~\conditionref{cond:core-index:2} and~\conditionref{cond:core-index:3} of Corollary~\ref{cor:core:result} applied to the set $\mathcal{F}\cup\bar{\mathcal{G}}$ that
        \begin{align*}
            \Smax{\neq}{\mathcal{G}^\mathrm{om}\cup \mathcal{G}_\mathrm{co}^2\cup\bar{\mathcal{T}}_\mathrm{co}(\bar{\mathcal{G}}_\mathcal{F}^2)}&\subseteq \Smin{0}{\mathcal{G}_\mathcal{F}^{d>2}\cup\mathcal{T}(\mathcal{G}_\mathcal{F}^2)},\\
            \Smax{\neq}{\mathcal{G}_\mathcal{F}^{d>2}\cup\mathcal{T}(\mathcal{G}_\mathcal{F}^2)}&\subseteq\Smin{0}{\mathcal{G}^\mathrm{om}\cup \mathcal{G}_\mathrm{co}^2\cup\bar{\mathcal{T}}_\mathrm{co}(\bar{\mathcal{G}}_\mathcal{F}^2)},
        \end{align*}
        where $\bar{\mathcal{T}}_\mathrm{co}(\bar{\mathcal{G}}_\mathcal{F}^2)$ is the co-transport set seeded by $\bar{\mathcal{G}}_\mathrm{co}$. Since the sets $\Smin{K}{\mathcal{G}'}$ are defined as intersections of the sets $S^K(\gamma)$ with $\gamma\in \operatorname{mdeg}(\Pi(\mathcal{G}'))$, it holds that $\Smin{K}{\mathcal{G}'}\subseteq\Smin{K}{\mathcal{G}'\setminus \mathcal{G}''}$ for any two subsets $\mathcal{G}',\mathcal{G}''\subseteq\hat{A}_n$ and $K\in\{0,=,\neq\}$. Analogously, because $\Smax{K}{\mathcal{G}'}$ is defined as the union of the sets $S^K(\gamma)$ with $\gamma\in \operatorname{mdeg}(\Pi(\mathcal{G}'))$, one has that $\Smax{K}{\mathcal{G}'}\subseteq\Smax{K}{\mathcal{G}'\cup \mathcal{G}''}$ for any two subsets $\mathcal{G}',\mathcal{G}''\subseteq\hat{A}_n$ and $K\in\{0,=,\neq\}$.  Thus, it holds already that
        \begin{align}\label{eqn:main:thm:nec:condition:ii:2}
            \Smax{\neq}{\mathcal{G}^\mathrm{om}\cup \mathcal{G}_\mathrm{co}^2}\subseteq \Smin{0}{\mathcal{G}_\mathcal{F}^{d>2}\cup\mathcal{T}(\mathcal{G}_\mathcal{F}^2)},\qquad\text{and}\qquad\Smax{\neq}{\mathcal{G}_\mathcal{F}^{d>2}\cup\mathcal{T}(\mathcal{G}_\mathcal{F}^2)}\subseteq\Smin{0}{\mathcal{G}^\mathrm{om}\cup \mathcal{G}_\mathrm{co}^2}.
        \end{align}
        It remains to obtain the same two inclusions for the full co-transport set. The preceding discussion already treats $\bar{\mathcal{T}}_\mathrm{co}(\bar{\mathcal{G}}_\mathcal{F}^2)$. Let now $g_{\sigma_k}^{\gamma_k}\in \mathcal{T}_\mathrm{co}(\mathcal{G}_\mathcal{F}^2)\setminus \bar{\mathcal{T}}_\mathrm{co}(\bar{\mathcal{G}}_\mathcal{F}^2)$. By virtue of Definition~\ref{def:transport:set} and the observation that $\mathcal{G}_\mathrm{co}=\bar{\mathcal{G}}_\mathrm{co}\cup\mathcal{G}^1$, there must consequently exist a generator $g_{\hat{\sigma}}^{\hat{\gamma}}=g_{\hat{\sigma}}^{(\iota_r,0)}\in \mathcal{G}^1$ and a finite sequence of generators $g_{\sigma_j}^{\gamma_j}\in\mathcal{G}_\mathcal{F}^2=\bar{\mathcal{G}}_\mathcal{F}^2$, $j\in\{0,1,\ldots,k\}$, such that $[g_{\hat{\sigma}}^{\hat{\gamma}},g_{\sigma_0}^{\gamma_0}]\neq 0$ and $[g_{\sigma_{j}}^{\gamma_j},g_{\sigma_{j+1}}^{\gamma_{j+1}}]\neq 0$ for all $j\in\{0,1,\ldots,k-1\}$, whereas $[g_{\sigma_j}^{\gamma_{j}},g_{\sigma_{j'}}^{\gamma_{j'}}]=0$ for all $j,j'\in\{0,1,\ldots,k\}$ with $|j-j'|\neq 1$, and $[g_{\sigma_j}^{\gamma_j},g_{\hat{\sigma}}^{\hat{\gamma}}]=0$ for all $j\in\{1,\ldots,k\}$. Lemma~\ref{important:combination:diagonal:elements:implies:other:two:mode} now implies that every element in $\mathcal{G}_\mathcal{F}^2$ must be a mode-mixer, since the components of the free-Hamiltonian vectors $\vec{X}^{(\ell)}$ are all positive, i.e.,  $x_t^{(\ell)}>0$ for all $t\in\{1,2,\ldots,n\}$ and $\ell\in \mathcal{L}$. Thus, every $g_{\sigma_j}^{\gamma_j}$ is of the form $g_{\sigma_j}^{(\iota_{p_j},\iota_{q_j})}$ with $p_j<q_j$. Furthermore, it holds that
        \begin{align}\label{eqn:mode:mixer:displacement}
            [g_{\sigma}^{(\iota_p,\iota_q)},g_{\hat{\sigma}}^{(\iota_r,0)}]=\hat{\epsilon} \delta_{pr}g_{-\sigma\hat{\sigma}}^{(\iota_q,0)}+\hat{\epsilon}'\delta_{qr}g_{-\sigma\hat{\sigma}}^{(\iota_p,0)},
        \end{align}
        with $\hat{\epsilon},\hat{\epsilon}'\in\{\pm\}$. Thus, it must hold that $r\in \{p_0,q_0\}$, and for each $s\in S^\neq (\gamma_0)$, there exists a generator $g_{\sigma'}^{(\iota_s,0)}\in \g$ for some $\sigma'\in\{\pm\}$. We can now show inductively that there exists a generator $g_{\sigma'}^{(\iota_s,0)}\in \g$ with a suitable $\sigma'\in\{\pm\}$ for every $s\in \bigcup_{j=0}^{k'} S^\neq (\gamma_j)$ and $k'\in\{0,1,\ldots,k\}$. The base case has just been demonstrated, so we may move on to the induction step and assume that the claim holds for some $k'\in \{0,1,\ldots,k-1\}$. Hence, for every $s\in \bigcup_{j=0}^{k'} S^\neq (\gamma_j)$ there exists a generator $g_{\sigma'}^{(\iota_s,0)}\in \g$ with a suitable $\sigma'\in\{\pm\}$. Since $[g_{\sigma_{k'}}^{\gamma_{k'}},g_{\sigma_{k'+1}}^{\gamma_{k'+1}}]\neq 0$, it must hold by virtue of Corollary~\ref{cor:important:theorem:commutators} that $S^\neq(\gamma_{k'})\cap S^\neq(\gamma_{k'+1})$ is not empty. Choose an index $s'$ from this index set. This index belongs by construction also to the set $\bigcup_{j=0}^{k'} S^\neq (\gamma_j)$. Thus, $g_{\sigma'}^{(\iota_{s'},0)}$ lies in $\g$ for some $\sigma'\in\{\pm\}$. However, since $s'\in \{p_{k'+1},q_{k'+1}\}$, we have by virtue of Equation~\eqref{eqn:mode:mixer:displacement} that $g_{-\sigma_{k'+1}\sigma'}^{(\iota_{s''},0)}\in \g$ for $s''\in S^\neq(\gamma_{k'+1})\setminus\{s'\}$. Thus, for every $s\in \bigcup_{j=0}^{k'+1} S^\neq (\gamma_j)$ there exists a generator $g_{\sigma'}^{(\iota_s,0)}\in \g$ with a suitable $\sigma'\in\{\pm\}$. For each $s\in\bigcup_{j=0}^k S^\neq(\gamma_j)$, including the case $k=0$, choose such a generator $g_\sigma^{(\iota_s,0)}\in\g$. Then, the Lie algebra $\lie{\mathcal{F}\cup\bar{\mathcal{G}}\cup \{g_\sigma^{(\iota_s,0)}\}}$ must be finite dimensional as a subalgebra of $\g$. Applying conditions~\conditionref{cond:linear-extension:1} and~\conditionref{cond:linear-extension:2} of Lemma~\ref{main:thm:extension:1:elements} with $\mathcal{E}^1=\{g_\sigma^{(\iota_s,0)}\}$ yields
        \begin{align*}
            [\{g_\sigma^{(\iota_s,0)}\}, \mathcal{G}_\mathcal{F}^{d>2}\cup\mathcal{T}(\mathcal{G}_\mathcal{F}^2)]\subseteq\{0\}.
        \end{align*}
        Corollary~\ref{cor:cor:important:theorem:commutators} therefore implies that $s\in \Smin{0}{\mathcal{G}_\mathcal{F}^{d>2}\cup\mathcal{T}(\mathcal{G}_\mathcal{F}^2)}$ for every $s\in \bigcup_{j=0}^k S^\neq(\gamma_j)$. Since $S^=(\gamma_j)=\emptyset$ for all $j\in\{0,1,\ldots,k\}$, one also has $S^\neq(\gamma')\subseteq S^0(\gamma_j)$ for every $j\in\{0,1,\ldots,k\}$ and $g_{\sigma'}^{\gamma'}\in\mathcal{G}_\mathcal{F}^{d>2}\cup\mathcal{T}(\mathcal{G}_\mathcal{F}^2)$. Together with the inclusions for the restricted co-transport set, Lemma~\ref{lem:single:to:multiple:set:condition} yields
        \begin{align}\label{eqn:main:thm:nec:condition:ii:3}
            \Smax{\neq}{\mathcal{T}_\mathrm{co}(\mathcal{G}_\mathcal{F}^2)}\subseteq \Smin{0}{\mathcal{G}_\mathcal{F}^{d>2}\cup\mathcal{T}(\mathcal{G}_\mathcal{F}^2)},\qquad\text{and}\qquad\Smax{\neq}{\mathcal{G}_\mathcal{F}^{d>2}\cup\mathcal{T}(\mathcal{G}_\mathcal{F}^2)}\subseteq\Smin{0}{\mathcal{T}_\mathrm{co}(\mathcal{G}_\mathcal{F}^2)}.
        \end{align}
        Combining the requirements~\eqref{eqn:main:thm:nec:condition:ii:1},~\eqref{eqn:main:thm:nec:condition:ii:2} and~\eqref{eqn:main:thm:nec:condition:ii:3}, we find
        \begin{align*}
            \Smax{\neq}{\mathcal{G}^\mathrm{om}\cup \mathcal{G}_\mathrm{co}^2\cup \mathcal{T}_\mathrm{co}(\mathcal{G}_\mathcal{F}^2)\cup\mathcal{G}^1}\subseteq\Smin{0}{\mathcal{G}_\mathcal{F}^{d>2}\cup\mathcal{T}(\mathcal{G}_\mathcal{F}^2)},
        \end{align*}
        i.e., condition~\conditionref{cond:finiteness:2}, as well as the requirement
        \begin{align}\label{eqn:main:thm:nec:condition:ii:4}
            \Smax{\neq}{\mathcal{G}_\mathcal{F}^{d>2}\cup\mathcal{T}(\mathcal{G}_\mathcal{F}^2)}\subseteq\Smin{0}{\mathcal{G}^\mathrm{om}\cup \mathcal{G}_\mathrm{co}^2\cup \mathcal{T}_\mathrm{co}(\mathcal{G}_\mathcal{F}^2)\cup\mathcal{G}^1}.
        \end{align}
        \namedproofitem{\getrefnumber{cond:finiteness:3}}{Condition~\conditionref{cond:finiteness:3}.} {\normalcolor Here, similar to before, the Lie algebra $\lie{\mathcal{F}\cup \bar{\mathcal{G}}\cup \mathcal{G}^0}$ is likewise a finite-dimensional Lie subalgebra of $\g$. For the seed set $\mathcal{F}\cup \bar{\mathcal{G}}\cup \mathcal{G}^0$, we may apply Lemma~\ref{main:thm:extension:0:elements}}, namely conditions~\conditionref{cond:diagonal-extension:1} and~\conditionref{cond:diagonal-extension:2}, which imply that both $[\bar{\mathcal{G}}_\mathcal{F}^\perp, \mathcal{G}^0]\subseteq \{0\}$ and $[\bar{\mathcal{T}}(\bar{\mathcal{G}}_\mathcal{F}^2),\mathcal{G}^0]\subseteq\{0\}$ are observed. Thus, since the relevant barred and un-barred sets coincide, $\mathcal{G}_\mathcal{F}^{d>2}=\mathcal{G}_\mathcal{F}^\perp\cup \mathcal{G}_\mathcal{F}^=$, and $[\mathcal{G}_\mathcal{F}^=,\mathcal{G}^0]\subseteq\{0\}$ by virtue of Lemma~\ref{obvious:lemma:first}, we have that $[\mathcal{G}_\mathcal{F}^{d>2}\cup\mathcal{T}(\mathcal{G}_\mathcal{F}^2),\mathcal{G}^0]\subseteq \{0\}$. Corollary~\ref{cor:cor:important:theorem:commutators} and Lemma~\ref{lem:single:to:multiple:set:condition} imply therefore that
        \begin{align}\label{eqn:main:thm:nec:condition:ii:5}
            \Smax{\neq}{\mathcal{G}_\mathcal{F}^{d>2}\cup\mathcal{T}(\mathcal{G}_\mathcal{F}^2)}\subseteq\Smin{0}{\mathcal{G}^0}
        \end{align}
        holds. Combining the requirement~\eqref{eqn:main:thm:nec:condition:ii:5} with the previously obtained requirement~\eqref{eqn:main:thm:nec:condition:ii:4}, we finally find
        \begin{align*}
            \Smax{\neq}{\mathcal{G}_\mathcal{F}^{d>2}\cup\mathcal{T}(\mathcal{G}_\mathcal{F}^2)}\subseteq\Smin{0}{\mathcal{G}^\mathrm{om}\cup \mathcal{G}_\mathrm{co}^2\cup \mathcal{T}_\mathrm{co}(\mathcal{G}_\mathcal{F}^2)\cup\mathcal{G}^1\cup\mathcal{G}^0},
        \end{align*}
        i.e., condition~\conditionref{cond:finiteness:3}.
        \namedproofitem{\getrefnumber{cond:finiteness:4}}{Condition~\conditionref{cond:finiteness:4}.} Here, we recall that equation~\eqref{eqn:core:result:Gom:G2}, obtained in the necessary direction of Corollary~\ref{cor:core:result} by using Proposition~\ref{consideration:04} and considering a seed set of the form $\mathcal{F}\cup\bar{\mathcal{G}}$, yields $\Smax{\neq}{\mathcal{G}^2}\cap\Smax{=}{\mathcal{G}^\mathrm{om}}=\emptyset$ and since $\bar{\mathcal{G}}^2=\mathcal{G}^2$ and $\bar{\mathcal{G}}^\mathrm{om}=\mathcal{G}^\mathrm{om}$, we have that $\Smax{\neq}{\mathcal{G}^2}\cap \Smax{=}{\mathcal{G}^\mathrm{om}}=\emptyset$. Moreover, because $\mathcal{G}_\mathrm{co}^2\cup\mathcal{T}_\mathrm{co}(\mathcal{G}_\mathcal{F}^2)\subseteq\mathcal{G}^2$, we have already 
        \begin{align}\label{eqn:main:thm:nec:condition:ii:6}
            \Smax{\neq}{\mathcal{G}_\mathrm{co}^2\cup \mathcal{T}_\mathrm{co}(\mathcal{G}_\mathcal{F}^2)}\cap\Smax{=}{\mathcal{G}^\mathrm{om}}=\emptyset.
        \end{align}
         Condition~\conditionref{cond:core-index:4} of the same Corollary implies similarly
         \begin{align}\label{eqn:main:thm:nec:condition:ii:7}
             \Smax{\neq}{\mathcal{G}^\mathrm{om}}\cap\Smax{=}{\mathcal{G}^\mathrm{om}}=\emptyset.
         \end{align}
         Finally, condition~\conditionref{cond:linear-extension:3} of Lemma~\ref{main:thm:extension:1:elements}, applied to the set $\mathcal{F}\cup\bar{\mathcal{G}}\cup \mathcal{G}^1$ yields the requirement $[\mathcal{G}^\mathrm{om},\mathcal{G}^1]\subseteq\hat{A}_n^0\oplus\hat{A}_n^=$. Proposition~\ref{consideration:05} therefore yields
         \begin{align}\label{eqn:main:thm:nec:condition:ii:8}
             \Smax{\neq}{\mathcal{G}^1}\cap\Smax{=}{\mathcal{G}^\mathrm{om}}=\emptyset.
         \end{align}
         Combining the requirements~\eqref{eqn:main:thm:nec:condition:ii:6},~\eqref{eqn:main:thm:nec:condition:ii:7}, and~\eqref{eqn:main:thm:nec:condition:ii:8}, we have 
         \begin{align*}
              \Smax{\neq}{\mathcal{G}^\mathrm{om}\cup\mathcal{G}_\mathrm{co}^2\cup \mathcal{T}_\mathrm{co}(\mathcal{G}_\mathcal{F}^2)\cup\mathcal{G}^1}\cap\Smax{=}{\mathcal{G}^\mathrm{om}}=\emptyset,
         \end{align*}
         i.e., condition~\conditionref{cond:finiteness:4}.
    \end{argbranches}
    }

     This completes the necessity direction: if $\g$ is finite dimensional, then conditions~\conditionref{cond:finiteness:0}-\conditionref{cond:finiteness:4} must all hold simultaneously.

    \argpart{Proof of sufficient direction}
     Let us proceed with the converse direction and assume that conditions~\conditionref{cond:finiteness:0}-\conditionref{cond:finiteness:4} are satisfied. Here, we define the two sets $\mathcal{G}_\mathcal{N}^0:=C_{\mathcal{G}^0}(\mathcal{R}(\mathcal{G}_\mathcal{F}^2))$ and its complement $\mathcal{G}_\mathcal{R}^0:=\mathcal{G}^0\setminus\mathcal{G}_\mathcal{N}^0$.
    In this case, the full generating set can be written as the union of its constituent subsets, namely
     \begin{align*}
         \mathcal{G}'=\mathcal{F}\cup \mathcal{G}^0_\mathcal{N}\cup\mathcal{G}^0_\mathcal{R}\cup\mathcal{G}^1\cup\mathcal{G}_\mathrm{co}^2\cup\mathcal{T}(\mathcal{G}_\mathcal{F}^2)\cup\mathcal{T}_\mathrm{co}(\mathcal{G}_\mathcal{F}^2)\cup\mathcal{R}(\mathcal{G}_\mathcal{F}^2)\cup\mathcal{G}^\mathrm{om}\cup\mathcal{G}_\mathcal{F}^=\cup\mathcal{G}_\mathcal{F}^\perp.
     \end{align*}

     By virtue of conditions~\conditionref{cond:finiteness:2} and~\conditionref{cond:finiteness:3}, together with Theorem~\ref{important:theorem:commutators}, it is not difficult to verify that we obtain the commutativity relation
     \begin{align*}
         [\mathcal{G}^0\cup\mathcal{G}^1\cup\mathcal{G}_\mathrm{co}^2\cup \mathcal{T}_\mathrm{co}(\mathcal{G}_\mathcal{F}^2)\cup \mathcal{G}^\mathrm{om}, \mathcal{G}_\mathcal{F}^=\cup\mathcal{G}_\mathcal{F}^\perp \cup\mathcal{T}(\mathcal{G}_\mathcal{F}^2)]\subseteq\{0\}.
     \end{align*}
     Moreover, by virtue of definition of the set $\mathcal{G}_\mathcal{F}$ and by  Lemma~\ref{important:combination:diagonal:elements:implies:other:two:mode}, the set of free Hamiltonians commutes with the following sets:
     \begin{align*}
         [\mathcal{F},\mathcal{G}^0\cup\mathcal{T}(\mathcal{G}_\mathcal{F}^2)\cup\mathcal{T}_\mathrm{co}(\mathcal{G}_\mathcal{F}^2)\cup\mathcal{R}(\mathcal{G}_\mathcal{F}^2)\cup\mathcal{G}_\mathcal{F}^=\cup\mathcal{G}_\mathcal{F}^\perp]\subseteq\{0\}.
     \end{align*}

     (A) Generators from $\mathcal{R}(\mathcal{G}_\mathcal{F}^2)$ commute, by virtue of definition of $\mathcal{G}^0_\mathcal{N}$ and Definition~\ref{def:transport:set}, with all elements from the set $\mathcal{F}\cup \mathcal{G}^0_\mathcal{N}\cup\mathcal{G}^1\cup\mathcal{G}_\mathrm{co}^2\cup\mathcal{T}(\mathcal{G}_\mathcal{F}^2)\cup\mathcal{T}_\mathrm{co}(\mathcal{G}_\mathcal{F}^2)\cup\mathcal{G}^\mathrm{om}\cup\mathcal{G}_\mathcal{F}^\perp$.
     (B) Generators from $\mathcal{R}(\mathcal{G}_{\mathcal{F}}^2)$ also commute with generators from $\mathcal{G}_\mathcal{F}^=$, since otherwise Lemma~\ref{lem:non:com:A:equal:and:1:2:om} would contradict condition~\conditionref{cond:finiteness:0}.
     (C) Condition~\conditionref{cond:finiteness:3}, together with Theorem~\ref{important:theorem:commutators} and Lemma~\ref{important:combination:diagonal:elements:implies:other:two:mode}, implies that the set $\mathcal{G}_\mathcal{R}^0$ commutes with the set $\mathcal{F}\cup \mathcal{G}^0_\mathcal{N}\cup\mathcal{T}(\mathcal{G}_\mathcal{F}^2)\cup\mathcal{G}_\mathcal{F}^=\cup\mathcal{G}_\mathcal{F}^\perp$.

     By virtue of condition~\conditionref{cond:finiteness:1} and Lemma~\ref{lemma:no:om:elements:centralizer:x}, $\mathcal{G}_{\mathrm{co}}=\mathcal{G}^1\cup\mathcal{G}_{\mathrm{co}}^2\cup\mathcal{G}^{\mathrm{om}}$. We now show that
     \begin{align}\label{eq:main:residual-support}
         \Smax{\neq}{\mathcal{R}(\mathcal{G}_{\mathcal{F}}^2)}\subseteq
         \Smin{0}{\mathcal{G}_{\mathrm{co}}\cup\mathcal{T}_{\mathrm{co}}(\mathcal{G}_{\mathcal{F}}^2)}.
     \end{align}
     Let $g\in\mathcal{R}(\mathcal{G}_{\mathcal{F}}^2)$. By virtue of Proposition~\ref{prop:G:F:2:iso:su}, $g$ and all other generators in $\mathcal{G}_{\mathcal{F}}^2$ are mode mixers.
     For each $h\in\mathcal{G}_{\mathrm{co}}$, choose $X\in\mathcal{F}$ with $[X,h]\neq0$. Since $[X,g]=[g,h]=0$, Corollary~\ref{cor:centralizer:cond:important:theorem:commutators} shows that neither mode of $g$ occurs in $h$.
     Each $q\in\mathcal{T}_{\mathrm{co}}(\mathcal{G}_{\mathcal{F}}^2)$ is distinct from $g$ by virtue of Definition~\ref{def:transport:set}. As both mixers coincide with their active parts and $[g,q]=0$, Corollary~\ref{cor:important:theorem:commutators} shows that they have no mode in common. Lemma~\ref{lem:single:to:multiple:set:condition} now yields Equation~\eqref{eq:main:residual-support}. Finally, let $p\in\mathcal{G}_{\mathcal{R}}^0$.
     By virtue of definition, $[p,g]\neq0$ for some $g\in\mathcal{R}(\mathcal{G}_{\mathcal{F}}^2)$. Since $g_+^0$ is central, Definition~\ref{definition:vector:spaces:A} implies that $p=g_+^{\tau_k}$ for some $k$. By virtue of Lemma~\ref{obvious:lemma:first}~\conditionref{cond:free-commutators:1}, $k$ is one of the two modes in $S^\neq(\mdeg(g))$.
     Equation~\eqref{eq:main:residual-support} shows that mode~$k$ is absent from every generator in $\mathcal{G}_{\mathrm{co}}\cup\mathcal{T}_{\mathrm{co}}(\mathcal{G}_{\mathcal{F}}^2)$, so $p$ commutes with all of them. Combining these relations, we obtain
     \begin{align*}
         [\mathcal{R}(\mathcal{G}_\mathcal{F}^2)\cup\mathcal{G}_\mathcal{R}^0,\mathcal{F}\cup \mathcal{G}^0_\mathcal{N}\cup\mathcal{G}^1\cup\mathcal{G}_\mathrm{co}^2\cup\mathcal{T}(\mathcal{G}_\mathcal{F}^2)\cup\mathcal{T}_\mathrm{co}(\mathcal{G}_\mathcal{F}^2)\cup\mathcal{G}^\mathrm{om}\cup\mathcal{G}_\mathcal{F}^=\cup\mathcal{G}_\mathcal{F}^\perp]\subseteq\{0\}.
     \end{align*}
     Therefore Lemma~\ref{lem:two:commuting:subsets:ideals:after:lieification} yields the decomposition
     \begin{align*}
         \g=\lie{\mathcal{F}\cup\mathcal{G}_\mathcal{N}^0\cup\mathcal{G}^1\cup\mathcal{G}_\mathrm{co}^2\cup\mathcal{T}_\mathrm{co}(\mathcal{G}_\mathcal{F}^2)\cup\mathcal{G}^\mathrm{om}}+\lie{\mathcal{R}(\mathcal{G}_\mathcal{F}^2)\cup\mathcal{G}_\mathcal{R}^0}+\lie{\mathcal{G}_\mathcal{F}^=\cup\mathcal{G}_\mathcal{F}^\perp\cup\mathcal{T}(\mathcal{G}_\mathcal{F}^2)}.
     \end{align*}
     For later reference, denote these three Lie algebras by $\g_1:=\lie{\mathcal{F}\cup\mathcal{G}_\mathcal{N}^0\cup\mathcal{G}^1\cup\mathcal{G}_\mathrm{co}^2\cup\mathcal{T}_\mathrm{co}(\mathcal{G}_\mathcal{F}^2)\cup\mathcal{G}^\mathrm{om}}$, $\g_2:=\lie{\mathcal{R}(\mathcal{G}_\mathcal{F}^2)\cup\mathcal{G}_\mathcal{R}^0}$, and $\g_3':=\lie{\mathcal{G}_\mathcal{F}^=\cup\mathcal{G}_\mathcal{F}^\perp\cup\mathcal{T}(\mathcal{G}_\mathcal{F}^2)}$, respectively.

     Suppose that $\mathcal{G}^1\cup\mathcal{G}_\mathrm{co}^2\cup\mathcal{T}_\mathrm{co}(\mathcal{G}_\mathcal{F}^2)\cup\mathcal{G}^\mathrm{om}\neq \emptyset$. Then, by virtue of Definition~\ref{definition:index:sets:2}, it follows that $\Smax{\neq}{\mathcal{G}_\mathcal{N}^0\cup\mathcal{G}^1\cup\mathcal{G}_\mathrm{co}^2\cup\mathcal{T}_\mathrm{co}(\mathcal{G}_\mathcal{F}^2)\cup\mathcal{G}^\mathrm{om}}\neq \emptyset$. In this case we can invoke Corollary~\ref{cor:thm:G:0:G:1:G:2:G:Om:iso:schroedinger:sp:tnm:ds:R:finite:dimensional} to conclude that $\g_1$ is finite dimensional. If, on the other hand, $\mathcal{G}^1\cup\mathcal{G}_\mathrm{co}^2\cup\mathcal{T}_\mathrm{co}(\mathcal{G}_\mathcal{F}^2)\cup\mathcal{G}^\mathrm{om}= \emptyset$, then $\g_1=\lie{\mathcal{F}\cup\mathcal{G}_\mathcal{N}^0}$ is finite dimensional as well: the set $\mathcal{F}\cup\mathcal{G}_\mathcal{N}^0$ contains, by virtue of Lemma~\ref{obvious:lemma:first}, only mutually abelian elements. Thus, $\lie{\mathcal{F}\cup\mathcal{G}_\mathcal{N}^0}=\vspan{\mathcal{F}\cup\mathcal{G}_\mathcal{N}^0}$, which is a subspace of the finite-dimensional space $\hat{A}_n^0$ (so $\g_1$ is a finite-dimensional abelian Lie algebra).

     Moreover the two Lie algebras $\g_2$ and $\g_3'$ are subalgebras of $\g_{\mathcal{G}_\mathcal{F}}$, which is finite dimensional by virtue of condition~\conditionref{cond:finiteness:0}. Hence, both $\g_2$ and $\g_3'$ must be finite dimensional as well. It follows that $\g$ is, as a sum of finite-dimensional Lie algebras, itself finite dimensional.

     \argpart{Structural decomposition} In this final part of the proof, we determine an explicit finite-dimensional encompassing Lie algebra that contains $\g$ whenever $\g$ is finite dimensional, and we identify its structural decomposition. 
     
     First, note that by virtue of Lemma~\ref{lem:two:commuting:subsets:ideals:after:lieification} one may write $\g_3'=\lie{\mathcal{G}_\mathcal{F}^=}+\lie{\mathcal{G}_\mathcal{F}^\perp\cup\mathcal{T}(\mathcal{G}_\mathcal{F}^2)}$. Indeed, if $[\mathcal{G}_\mathcal{F}^=,\mathcal{G}_\mathcal{F}^\perp\cup\mathcal{T}(\mathcal{G}_\mathcal{F}^2)]\not\subseteq\{0\}$, then Lemma~\ref{lem:non:com:A:equal:and:1:2:om} would imply that $\g_3'$ contains an infinite-dimensional Lie algebra, which is prohibited. Thus,  $[\mathcal{G}_\mathcal{F}^=,\mathcal{G}_\mathcal{F}^\perp\cup\mathcal{T}(\mathcal{G}_\mathcal{F}^2)]\subseteq\{0\}$, and the previous sum decomposition of $\g_3'$ holds by virtue of Lemma~\ref{lem:two:commuting:subsets:ideals:after:lieification}.

     {
     We next analyze the Lie algebras $\g_1$, $\g_2$, and $\g_3'':=\lie{\mathcal{G}_\mathcal{F}^=}$ separately. We begin with the case in which neither the set $\mathcal{G}^1\cup\mathcal{G}_\mathrm{co}^2\cup\mathcal{T}_\mathrm{co}(\mathcal{G}_\mathcal{F}^2)\cup\mathcal{G}^\mathrm{om}$ nor the set $\mathcal{R}(\mathcal{G}_\mathcal{F}^2)$ is empty. Set
     \begin{align*}
         S_1^\neq :=\Smax{\neq}{\mathcal{G}_\mathcal{N}^0\cup\mathcal{G}^1\cup\mathcal{G}_\mathrm{co}^2\cup\mathcal{T}_\mathrm{co}(\mathcal{G}_\mathcal{F}^2)\cup\mathcal{G}^\mathrm{om}}=\Smax{\neq}{\mathcal{G}^1\cup\mathcal{G}_\mathrm{co}^2\cup\mathcal{T}_\mathrm{co}(\mathcal{G}_\mathcal{F}^2)\cup\mathcal{G}^\mathrm{om}},
     \end{align*}
     where the second equality uses the fact that $\Smax{\neq}{\mathcal{G}^0}=\emptyset$. In the current situation, Theorem~\ref{thm:G:0:G:1:G:2:G:Om:iso:schroedinger:sp:tnm:ds:R} and its proof imply that the Lie algebra $\g_1$ is a subalgebra of the Lie algebra
     \begin{align}\label{eqn:decomposition:structure:main:them:initial}
         \tilde{\g}_1':=[(\g_{1,1}\ltimes \g_{1,2})\ltimes \g_{1,3}]\oplus\g_{1,4}'\oplus\g_{1,5}
     \end{align}
     where the constituent subspaces are defined as follows:
     \begin{align*}
         \g_{1,1}&:=\mathfrak{sp}(S^\neq_1),\\
        \g_{1,2}&:=\vspan*{g_\sigma^{(\iota_p,0)},g_+^{0}\;:\;\sigma\in\{\pm\},\,p\in S^\neq_1}=\vspan*{g_\sigma^{(\iota_p,0)}\;:\;\sigma\in\{\pm\},\,p\in S^\neq_1}\oplus\vspan*{i},\\
        \g_{1,3}&:=\vspan*{g_\sigma^{(\iota_p,0)}a^{\tilde{\gamma}},g_+^{\tilde{\gamma}'}\,:\,\sigma\in\{\pm\},\,p\in S^\neq_1,\,\tilde{\gamma}\in\mathcal{M}^=(\mathcal{G}^\mathrm{om}),\,\tilde{\gamma}'\in\mathcal{M}_2^=(\mathcal{G}^\mathrm{om})\setminus\{0\}},\\
        \g_{1,4}'&:=\vspan*{\mathcal{F}_\mathrm{red}},\\
        \g_{1,5}&:=\vspan*{g_+^{\tau_p}\;:\;p\in \Smax{=}{\mathcal{G}_\mathcal{N}^0}\setminus (S_1^\neq\cup \Smax{=}{\mathcal{G}^\mathrm{om}})}.
     \end{align*}
     Here, we introduced the set
     \begin{align*}
         \mathcal{F}_\mathrm{red}:=\left\{X_\mathrm{red}^{(\ell)}:=\sum_{k\in S_5}x_k^{(\ell)} (ia_k^\dag a_k)\;:\;\ell\in\mathcal{L}\right\},\qquad\text{where}\qquad S_5:=\{1,\ldots,n\}\setminus (S_1^\neq \cup \Smax{=}{\mathcal{G}_\mathcal{N}^0}\cup\Smax{=}{\mathcal{G}^\mathrm{om}}).
     \end{align*}
     Indeed, condition~\conditionref{cond:finiteness:4} supplies the support assumption of Theorem~\ref{thm:G:0:G:1:G:2:G:Om:iso:schroedinger:sp:tnm:ds:R}. Moreover, for every $k\in\Smax{=}{\mathcal{G}^\mathrm{om}}$, there exists a diagonal multi-index $\tilde{\gamma}=(\tilde{\alpha},\tilde{\alpha})\in \mathcal{M}^=(\mathcal{G}^\mathrm{om})$ with $\tilde{\alpha}_k>0$. By construction of the set $\mathcal{M}_2^=(\mathcal{G}^\mathrm{om})$ in Definition~\ref{def:M:equal}, it holds then that for each such $k$, one has $\tau_k\in \mathcal{M}_2^=(\mathcal{G}^\mathrm{om})$ and therefore $ia_k^\dag a_k=g_+^{\tau_k}/2\in \g_{1,3}$. Since $S_1^\neq\cap\Smax{=}{\mathcal{G}^\mathrm{om}}=\emptyset$ by virtue of condition~\conditionref{cond:finiteness:4}, every free Hamiltonian from $\mathcal{F}$ decomposes as
     \begin{align}\label{eqn:first:decomposition:of:X:ell}
         X^{(\ell)}= X_\mathrm{red}^{(\ell)}+\sum_{k\in S_1^\neq}x_k^{(\ell)}(ia_k^\dag a_k)+\sum_{k\in \Smax{=}{\mathcal{G}^\mathrm{om}}}x_k^{(\ell)}(ia_k^\dag a_k)+\sum_{k\in \Smax{=}{\mathcal{G}_\mathcal{N}^0}\setminus (S_1^\neq \cup\Smax{=}{\mathcal{G}^\mathrm{om}})}x_k^{(\ell)}(ia_k^\dag a_k).
     \end{align}
     The first sum belongs to $\g_{1,1}+\g_{1,2}$, the second belongs to $\g_{1,3}$, and the third sum belongs to $\g_{1,5}$. Similarly, any generator from $\mathcal{G}_\mathcal{N}^0$ belongs to exactly one of these spaces. The operators in the spaces $\g_{1,4}'$ and $\g_{1,5}$ are linear combinations of diagonal degree-two operators on disjoint mode sets outside $S_1^\neq \cup\Smax{=}{\mathcal{G}^\mathrm{om}}$. Hence, they commute with the first block in equation~\eqref{eqn:decomposition:structure:main:them:initial} and have zero intersection with it. Moreover, by construction, the two spaces $\g_{1,4}'$ and $\g_{1,5}$ have zero intersection and also commute, since they are subspaces of the abelian Lie algebra $\hat{A}_n^0$. This proves the displayed direct-sum decomposition in equation~\eqref{eqn:decomposition:structure:main:them:initial}. Consequently, it follows from Theorem~\ref{thm:G:0:G:1:G:2:G:Om:iso:schroedinger:sp:tnm:ds:R} that
     \begin{align*}
         \tilde{\g}_1'\cong [(\mathfrak{sp}(2m_1,\R)\ltimes \mathfrak{h}_{m_1})\ltimes\ttn_{m_1}(\mathcal{M}^=(\mathcal{G}^\mathrm{om}))]\oplus\R^{d_1}\oplus\R^{d_2},
     \end{align*}
     where $m_1:=|S_1^\neq|$, $d_1:=\dim(\vspan{\mathcal{F}_\mathrm{red}})$, and $d_2:=|\Smax{=}{\mathcal{G}_\mathcal{N}^0}\setminus (S_1^\neq\cup \Smax{=}{\mathcal{G}^\mathrm{om}})|$.
     
     }

     {
     Next, we introduce the sets $\mathcal{R}_j(\mathcal{G}_\mathcal{F}^2)$ as follows: For every $g_\sigma^\gamma\in \mathcal{R}(\mathcal{G}_\mathcal{F}^2)$ construct the sets $R_\mathrm{nc}^{(0)}(g_\sigma^\gamma):=\{g_{\sigma'}^{\gamma'}\in\mathcal{R}(\mathcal{G}_\mathcal{F}^2)\,:\,[g_\sigma^\gamma, g_{\sigma'}^{\gamma'}]\neq 0\}$. That is the set of all generators in $\mathcal{R}(\mathcal{G}_\mathcal{F}^2)$ that do not commute with $g_\sigma^\gamma$. We extend this definition to the recursively defined sets $R_\mathrm{nc}^{(\ell)}(g_\sigma^\gamma)$ with $\ell \in \Np{}$ via
     \begin{align*}
         R_\mathrm{nc}^{(\ell+1)}(g_\sigma^\gamma):=\bigcup_{g_{\sigma'}^{\gamma'}\in R_\mathrm{nc}^{(\ell)}(g_\sigma^\gamma)}R_\mathrm{nc}^{(0)}(g_{\sigma'}^{\gamma'}),\qquad\text{ for all }\ell\in\Np{}.
     \end{align*}
     Now pick some $g_{\sigma_1}^{\gamma_1}\in \mathcal{R}(\mathcal{G}_\mathcal{F}^2)$ and define the set $\mathcal{R}_1(\mathcal{G}_\mathcal{F}^2)$ as follows:
     \begin{align*}
         \mathcal{R}_1(\mathcal{G}_\mathcal{F}^2):=\{g_{\sigma_1}^{\gamma_1}\}\cup\bigcup_{\ell=0}^\infty R_\mathrm{nc}^{(\ell)}(g_{\sigma_1}^{\gamma_1}).
     \end{align*}
     This set contains the generator $g_{\sigma_1}^{\gamma_1}$, all generators $g_{\sigma'}^{\gamma'}$ in $\mathcal{R}(\mathcal{G}_\mathcal{F}^2)$ that do not commute with $g_{\sigma_1}^{\gamma_1}$, as well as all generators $g_{\sigma''}^{\gamma''}\in \mathcal{R}(\mathcal{G}_\mathcal{F}^2)$ for which there exists a set of $p\in \N_{\geq 1}$ intermediate generators $g_{\hat{\sigma}_j}^{\hat{\gamma}_j}\in\mathcal{R}(\mathcal{G}_\mathcal{F}^2)$ such that $[g_{\sigma_1}^{\gamma_1}, g_{\hat{\sigma}_1}^{\hat{\gamma}_1}]\neq 0$, $[g_{\hat{\sigma}_j}^{\hat{\gamma}_j},g_{\hat{\sigma}_{j+1}}^{\hat{\gamma}_{j+1}}]\neq 0$ for all $j\in\{1,\ldots,p-1\}$, and $[g_{\hat{\sigma}_p}^{\hat{\gamma}_p}, g_{\sigma''}^{\gamma''}]\neq 0$. Next, one repeatedly picks generators $g_{\sigma_{j+1}}^{\gamma_{j+1}}\in \mathcal{R}(\mathcal{G}_\mathcal{F}^2)\setminus \bigcup_{k=1}^j \mathcal{R}_k(\mathcal{G}_\mathcal{F}^2)$ and defines
     \begin{align*}
         \mathcal{R}_{j+1}(\mathcal{G}_\mathcal{F}^2):=\{g_{\sigma_{j+1}}^{\gamma_{j+1}}\}\cup\bigcup_{\ell=0}^\infty R_\mathrm{nc}^{(\ell)}(g_{\sigma_{j+1}}^{\gamma_{j+1}}).
     \end{align*}
     Since $\mathcal{G}$ and therefore $\mathcal{R}(\mathcal{G}_\mathcal{F}^2)$ are assumed to be finite, this will yield a finite number of sets $\mathcal{R}_j(\mathcal{G}_\mathcal{F}^2)$ with $j\in\{1,\ldots, p\}$. Moreover, by construction, it is clear that these sets are pairwise disjoint and satisfy $\bigcup_{j=1}^p\mathcal{R}_j(\mathcal{G}_\mathcal{F}^2)=\mathcal{R}(\mathcal{G}_\mathcal{F}^2)$.  If $\mathcal{R}(\mathcal{G}_\mathcal{F}^2)=\emptyset$, we simply set $p=1$ and define $\mathcal{R}_1(\mathcal{G}_\mathcal{F}^2):=\emptyset$.
     }

     {By virtue of Proposition~\ref{prop:G:F:2:iso:su}, every generator from $\mathcal{G}_\mathcal{F}^2$ and therefore in $\mathcal{R}(\mathcal{G}_\mathcal{F}^2)$ is a mode-mixing generator. Theorem~\ref{important:theorem:commutators} then implies that two distinct generators $g_{\sigma}^{\gamma}, g_{\sigma'}^{\gamma'}\in \mathcal{R}(\mathcal{G}_\mathcal{F}^2)$ satisfying $|S^\neq(\gamma)\cap S^\neq(\gamma')|\geq 1$ do not commute. Consequently, for $j,j'\in\{1,\ldots,p\}$ such that $j\neq j'$ it holds that $\Smax{\neq}{\mathcal{R}_j(\mathcal{G}_\mathcal{F}^2)}\cap \Smax{\neq}{\mathcal{R}_{j'}(\mathcal{G}_\mathcal{F}^2)}=\emptyset$. We now define the three spaces
     \begin{align*}
         \g_{2,1}&:=\vspan*{g_\sigma^{(\iota_p,\iota_q)}, g_+^{\tau_p}-g_+^{\tau_q}\;:\;p,q\in S_2,\,p<q,\,\sigma\in\{\pm\}},\\
         \g_{2,2}&:=\vspan*{X_{\mathrm{a}}},\\
         \g_{2,3}&:=\vspan*{C_{\mathcal{R}(\mathcal{G}_\mathcal{F}^2)}(\mathcal{R}(\mathcal{G}_\mathcal{F}^2)\cup \mathcal{G}_\mathcal{R}^0)},
     \end{align*}
     where
     \begin{align*}
         S_2&:=\Smax{\neq}{\mathcal{R}(\mathcal{G}_\mathcal{F}^2)\setminus C_{\mathcal{R}(\mathcal{G}_\mathcal{F}^2)}(\mathcal{R}(\mathcal{G}_\mathcal{F}^2)\cup \mathcal{G}_\mathcal{R}^0)},
     \end{align*}
     and
     \begin{align*}
         X_{\mathrm{a}}:=\sum_{k\in S_2}(ia_k^\dag a_k).
     \end{align*}
     It is clear that by construction all three spaces are disjoint. Indeed, consider for example the pair $\g_{2,2}$ and $\g_{2,3}$. Here, it holds that $\g_{2,2}\subseteq \hat{A}_n^0$ while $\g_{2,3}\subseteq \hat{A}_n^2$. This implies that $\g_{2,2}\cap \g_{2,3}\subseteq\{0\}$.
     Since every element of $\mathcal{G}_{\mathcal{N}}^{0}$ commutes with every element of $\mathcal{R}(\mathcal{G}_{\mathcal{F}}^{2})$, we have
    \begin{align*}
        C_{\mathcal{R}(\mathcal{G}_{\mathcal{F}}^{2})}
        \bigl(\mathcal{R}(\mathcal{G}_{\mathcal{F}}^{2})\cup\mathcal{G}_{\mathcal{R}}^{0}\bigr)
        &=
        C_{\mathcal{R}(\mathcal{G}_{\mathcal{F}}^{2})}
        \bigl(\mathcal{R}(\mathcal{G}_{\mathcal{F}}^{2})\cup\mathcal{G}^{0}\bigr),
    \end{align*} 
    and therefore
    \begin{align*}
        \g_{2,3}&:=\vspan*{C_{\mathcal{R}(\mathcal{G}_\mathcal{F}^2)}(\mathcal{R}(\mathcal{G}_\mathcal{F}^2)\cup \mathcal{G}^0)}.
    \end{align*}

     We must now verify that $\g_2=\lie{\mathcal{R}(\mathcal{G}_\mathcal{F}^2)\cup\mathcal{G}_\mathcal{R}^0}\subseteq\tilde{\g}_2:=\g_{2,1}\oplus\g_{2,2}\oplus\g_{2,3}$. For this, we first observe that the three spaces $\g_{2,1}$, $\g_{2,2}$, and $\g_{2,3}$ are mutually commutative. Indeed, any $g_{\sigma}^{(\iota_p,\iota_q)}$ with $p,q\in S_2$ and $p<q$ commutes with $X_\mathrm{a}$ because $x_{\mathrm{a},p}=x_{\mathrm{a},q}=1$ and consequently $\x{\vec{X}_\mathrm{a}}{(\iota_p,\iota_q)}=0$. Hence, Lemma~\ref{obvious:lemma:first} implies that $[g_\sigma^{(\iota_p,\iota_q)},X_\mathrm{a}]=0$. Furthermore, any two elements in $\hat{A}_n^0$ commute. Thus, $[\g_{2,1},\g_{2,2}]\subseteq\{0\}$. Moreover, by construction $\g_{2,3}$ is abelian. Thus, $\g_{2,3}$ is spanned exactly by the generators $g_\sigma^\gamma\in C_{\mathcal{R}(\mathcal{G}_\mathcal{F}^2)}(\mathcal{R}(\mathcal{G}_\mathcal{F}^2)\cup \mathcal{G}_\mathcal{R}^0)$. These all commute with $X_\mathrm{a}$, since, by construction, $x_{\mathrm{a},p}=0$ for all $p\in\Smax{\neq}{C_{\mathcal{R}(\mathcal{G}_\mathcal{F}^2)}(\mathcal{R}(\mathcal{G}_\mathcal{F}^2)\cup \mathcal{G}_\mathcal{R}^0)}$. Consequently $[\g_{2,2},\g_{2,3}]\subseteq\{0\}$. The mode supports $S^\neq(\gamma)$ of any generator $g_\sigma^\gamma$ spanning $\g_{2,3}$ are disjoint from $S_2$. Hence, these generators commute with every generator spanning $\g_{2,1}$, by virtue of Theorem~\ref{important:theorem:commutators}, and therefore $[\g_{2,1},\g_{2,3}]\subseteq\{0\}$.

     If $S_2\neq \emptyset$, Proposition~\ref{prop:G:F:2:iso:su} identifies $\g_{2,1}$ with the special unitary Lie algebra $\mathfrak{su}(|S_2|)$. On the other hand, if $S_2=\emptyset$, then $\g_{2,1}=\g_{2,2}=\{0\}$ and therefore $\tilde{\g}_2=\g_{2,3}$, which is an abelian Lie algebra. Thus, $\tilde{\g}_2$ is closed under the commutator and consequently a Lie algebra. Any $g_\sigma^\gamma\in \mathcal{R}(\mathcal{G}_\mathcal{F}^2)$ belongs by virtue of definition of the spaces $\g_{2,1}$ and $\g_{2,3}$ exactly to one of those. Let now $g_+^{\tau_p}\in \mathcal{G}_\mathcal{R}^0$. Then $g_+^{\tau_p}$ does not commute with at least one generator in $\mathcal{R}(\mathcal{G}_\mathcal{F}^2)\setminus C_{\mathcal{R}(\mathcal{G}_\mathcal{F}^2)}(\mathcal{R}(\mathcal{G}_\mathcal{F}^2)\cup\mathcal{G}_\mathcal{R}^0)$. Then, by virtue of Theorem~\ref{important:theorem:commutators}, $p\in S_2$. For every such index $p$, one has
     \begin{align}\label{eqn:gplustaup:as:Xa:and:differences}
         g_+^{\tau_p}=\frac{2}{|S_2|}X_\mathrm{a}+\frac{1}{|S_2|}\sum_{q\in S_2}\left(g_+^{\tau_p}-g_+^{\tau_q}\right)\in \g_{2,1}+\g_{2,2}
     \end{align}
     Thus, $\g_2\subseteq\tilde{\g}_2$. In particular, one has
     \begin{align*}
         \tilde{\g}_2\cong \mathfrak{su}(|S_2|)\oplus\R^{d_3},\qquad \text{with}\qquad d_3:=\left\{\begin{matrix}
             1+\left|C_{\mathcal{R}(\mathcal{G}_\mathcal{F}^2)}(\mathcal{R}(\mathcal{G}_\mathcal{F}^2)\cup \mathcal{G}_\mathcal{R}^0)\right|&\text{, if $S_2\neq\emptyset$}\\
             \left|\mathcal{R}(\mathcal{G}_\mathcal{F}^2)\right|&\text{, otherwise}
         \end{matrix}\right.,
     \end{align*}
     where we use the convention that $\mathfrak{su}(0)=\{0\}$.

     To verify that the sum of the three spaces is direct, let $u_j\in \g_{2,j}$ for $j\in\{1,2,3\}$ and suppose $u_1+u_2+u_3=0$. Since any operator $u_3$ has only non-trivial support in modes different from $S_2$, linear independence yields $u_3=0$. If $S_2=\emptyset$, then $\g_{2,1}=\g_{2,2}=\{0\}$, and the claim follows immediately. Hence assume that $S_2\neq\emptyset$. In this case one has consequently $u_1=-u_2= c X_\mathrm{a}$ for some $c\in  \R$. Every proper generator is linearly independent and $X_\mathrm{a}\in \hat{A}_n^0$. Thus, for $c\neq 0$, the element $u_1$ must be a linear combination of the elements $g_+^{\tau_p}-g_+^{\tau_q}$ with $p,q\in S_2$ and $p<q$. However, it is easy to verify that no linear combination of these elements can generate $X_\mathrm{a}$. Thus, it must already hold that $u_1=u_2=0$. On the other hand, if $c=0$, one has similarly $u_1=u_2=0$, implying that the displayed direct-sum decomposition for $\tilde{\g}_2$ holds.
     }

     By virtue of Lemma~\ref{lemma:diagonal:monomials:commute}, the Lie algebra $\lie{\mathcal{G}_\mathcal{F}^=}$ is abelian. Hence we may write
     \begin{align*}
         \lie{\mathcal{G}_\mathcal{F}^=}=:\g_3''=\vspan*{\mathcal{G}_\mathcal{F}^=}=\bigoplus_{g_+^{\tilde{\gamma}}\in\mathcal{G}_\mathcal{F}^=}\vspan*{g_+^{\tilde{\gamma}}}\cong\mathbb{R}^{|\mathcal{G}_\mathcal{F}^=|}.
     \end{align*}
     We now need to investigate possible non-trivial intersections among the spaces introduced above. By virtue of Equation~\eqref{eq:main:residual-support}, no mode of a residual mixer belongs to $S_1^\neq$ or $\Smax{=}{\mathcal{G}^{\mathrm{om}}}$.
     Moreover, due to the definition of $\mathcal{G}_{\mathcal{N}}^0$ and Lemma~\ref{obvious:lemma:first}\conditionref{cond:free-commutators:1}, no such mode belongs to $\Smax{=}{\mathcal{G}_{\mathcal{N}}^0}$.
     Hence, by the definitions of $S_2$ and $S_5$, we have
     \begin{align*}
         S_2\subseteq\Smax{\neq}{\mathcal{R}(\mathcal{G}_{\mathcal{F}}^2)}\subseteq S_5.
     \end{align*}
     Moreover, by virtue of definition and construction, the coefficients of every free Hamiltonian $X_\mathrm{red}^{(\ell)}\in\mathcal{F}_\mathrm{red}$ satisfy $x_k^{(\ell)}=x_{k'}^{(\ell)}$ for all $k,k'\in\Smax{\neq}{\mathcal{R}_j(\mathcal{G}_\mathcal{F}^2)}$, $j\in\{1,\ldots,p\}$, and all $\ell\in\mathcal{L}$.

    {We now define the space
     \begin{align*}
         \g_{1,4}:=\vspan*{\mathcal{F}_\mathrm{red}'\cup\{X_{\mathrm{a}}\}},
     \end{align*}
     where
     \begin{align*}
         \mathcal{F}_\mathrm{red}':=\left\{ X'{}^{(\ell)}_\mathrm{red}:=\sum_{k\in S_3} x_k^{(\ell)}(ia_k^\dag a_k)\,:\,\ell\in\mathcal{L}\right\}\qquad\text{with}\qquad S_3:=\{1,\ldots,n\}\setminus\left(S_1^\neq \cup S_2\cup\Smax{=}{\mathcal{G}^\mathrm{om}}\cup\Smax{=}{\mathcal{G}_\mathcal{N}^0}\right)
     \end{align*}
     Here, one can again observe that, by construction, $S_3=S_5\setminus S_2$. Moreover, $\Smax{=}{\mathcal{G}_\mathcal{R}^0}\subseteq S_2$, so
     \begin{align*}
         S_3=\{1,\ldots,n\}\setminus\left(S_1^\neq \cup S_2\cup\Smax{=}{\mathcal{G}^\mathrm{om}}\cup\Smax{=}{\mathcal{G}^0}\right),
     \end{align*}}
     and
     \begin{align*}
         \g_{1,5}=\vspan{g_+^{\tau_p}\;:\:p \in S_4},\qquad \text{with}\qquad S_4:=\Smax{=}{\mathcal{G}^0}\setminus\left(S_1^\neq\cup S_2\cup\Smax{=}{\mathcal{G}^\mathrm{om}}\right).
     \end{align*}
     We may now observe, that for the component of any free Hamiltonian $X^{(\ell)}\in \mathcal{F}$, restricted solely to contributions on modes in $S_2$, provided $S_2\neq\emptyset$, one has
     \begin{align*}
         \sum_{k\in S_2}x_k^{(\ell)}(ia_k^\dag a_k)=\frac{1}{|S_2|}\sum_{k\in S_2} x_k^{(\ell)} X_\mathrm{a}+\frac{1}{2|S_2|}\sum_{p,q\in S_2}x_q^{(\ell)}\left(g_+^{\tau_q}-g_+^{\tau_p}\right),
     \end{align*}
     which is a direct consequence of equation~\eqref{eqn:gplustaup:as:Xa:and:differences}. The first sum in the expression above lies in the space $\g_{2,2}$, while the second sum belongs to $\g_{2,1}$.  For the decomposition of $X^{(\ell)}$ in equation~\eqref{eqn:first:decomposition:of:X:ell}, one has $ia_k^\dag a_k\in \g_{1,1}+\g_{1,2}$ for $k\in S_1^\neq$, $ia_k^\dag a_k \in \g_{1,3}$ for $k\in \Smax{=}{\mathcal{G}^\mathrm{om}}$, $ia_k^\dag a_k\in \g_{2,1}+\g_{2,2}$ for $k\in S_2$, and $ia_k^\dag a_k\in \g_{1,5}$ for $k\in S_4$, while the contribution from the modes in $S_3$ is $X_\mathrm{red}'{}^{(\ell)}\in \g_{1,4}$. Moreover, we have absorbed $\g_{2,2}$ in the space $\g_{1,4}$, since $\g_{2,2}=\vspan{ X_\mathrm{a}}\subseteq\g_{1,4}$. Let now $g_+^{\tau_k}\in \mathcal{G}^0\setminus\{g_+^0\}$. Then by the definition of the index set $S_4$, we have $k\in S_1^\neq \cup S_2\cup\Smax{=}{\mathcal{G}^\mathrm{om}}\cup S_4$. Since $g_+^{\tau_k}=2ia_k^\dag a_k$, the previous inclusions for the operators $ia_k^\dag a_k$ apply to every such generator $g_+^{\tau_k}\in \mathcal{G}^0$. The scalar generator $g_+^0=2i$, when contained in $\mathcal{G}^0$, belongs to $\g_{1,2}$. Consequently,
     \begin{align*}
         \vspan{\mathcal{F}\cup\mathcal{G}^0}\subseteq [(\g_{1,1}\ltimes\g_{1,2})\ltimes\g_{1,3}]\oplus\g_{1,4}\oplus\g_{1,5}\oplus\g_{2,1}.
     \end{align*}

     Next we consider the possibility that $\g_{1,3}\cap \g_{3}''\not\subseteq\{0\}$. By construction, any common element must belong to the center of $\g_{1,3}$, namely $\mathcal{Z}(\g_{1,3})=\vspan{g_+^{\tilde{\gamma}'}\,:\,\tilde{\gamma}'\in\mathcal{M}_2^=(\mathcal{G}^\mathrm{om})\setminus\{0\}}$. Hence, we may absorb the corresponding one-dimensional summands $\vspan{g_+^{\tilde{\gamma}}}\subseteq\g_3''$ into the space $\g_{1,3}$, and obtain a direct-sum decomposition $\g_{1,3}+\g_{3}''=\g_{1,3}\oplus\g_3$, where
     \begin{align*}
         \g_3:=\vspan*{\mathcal{G}_\mathcal{F}^=\setminus\left\{g_+^{\tilde{\gamma}'}\,:\,\tilde{\gamma}'\in\mathcal{M}_2^=(\mathcal{G}^\mathrm{om})\setminus\{0\}\right\}}.
     \end{align*}
     Collecting the above constructions, we obtain $\g\subseteq\tilde{\g}+\mathfrak{h}$, where
     \begin{align}\label{eqn:tilde:g:decomposition:direct}
         \tilde{\g}:=[(\g_{1,1}\ltimes\g_{1,2})\ltimes\g_{1,3}]\oplus\g_{1,4}\oplus\g_{1,5}\oplus\g_{2,1}\oplus\g_{2,3}\oplus\g_3,\qquad\text{and}\qquad\mathfrak{h}:=\lie{\mathcal{G}_\mathcal{F}^\perp\cup\mathcal{T}(\mathcal{G}_\mathcal{F}^2)}.
     \end{align}
     The construction above is furthermore chosen such that, for appropriately chosen sets $\mathcal{G}^0$, $\mathcal{G}^1$, $\mathcal{G}^2$, $\mathcal{G}^\mathrm{om}$, $\mathcal{G}^=$, and $\mathcal{G}^\perp$, the above inclusions are sharp, i.e., the spaces $\tilde{\g}_1'$ and $\tilde{\g}_2$ are minimal with the stated containment properties. 
     {
     We now need to confirm that the displayed sum above is indeed direct. Consider the sum
     \begin{align*}
         v_1+v_{1,4}+v_{1,5}+v_{2,1}+v_{2,3}+v_3=0,
     \end{align*}
     where $v_1\in (\g_{1,1}\ltimes\g_{1,2})\ltimes\g_{1,3}$, $v_{1,4}\in \g_{1,4}$, $v_{1,5}\in\g_{1,5}$, $v_{2,1}\in \g_{2,1}$, $v_{2,3}\in \g_{2,3}$, and $v_3\in \g_3$. The elements $v_{1,4}$, $v_{1,5}$, and $v_{3}$ belong to spaces that are only generated by terms from $\hat{A}_n^0\oplus\hat{A}_n^=$, and therefore by generators $g_\sigma^\gamma$ with $S^\neq(\gamma)=\emptyset$, i.e., generators with no unequal multi-indices. Every generator with unequal multi-indices occurring in $v_1$ has its unequal mode support in $S_1^\neq$, while every such generator potentially occurring in $v_{2,1}$ has its unequal support contained in $S_2$. Moreover, for every generator spanning $\g_{2,3}$, i.e., generators $g_\sigma^\gamma\in C_{\mathcal{R}(\mathcal{G}_\mathcal{F}^2)}(\mathcal{R}(\mathcal{G}_\mathcal{F}^2)\cup\mathcal{G}_\mathcal{R}^0)$, one has $S^\neq(\gamma)\cap(S_1^\neq \cup S_2)=\emptyset$, while $S^=(\gamma)=\emptyset$. Hence, the linear independence of generators yields $v_{2,3}=0$. This, together with the observation that $S_1^\neq\cap S_2=\emptyset$ implies furthermore that
     \begin{align*}
         v_1&\in \vspan{i}+\vspan*{g_+^{\tau_p}\;:\;p\in S_1^\neq}+\vspan*{g_+^{\tilde{\gamma}'}\;:\;\tilde{\gamma}'\in \mathcal{M}_2^=(\mathcal{G}^\mathrm{om})\setminus\{0\}},\\
         v_{2,1}&\in\vspan*{g_+^{\tau_p}-g_+^{\tau_q}\::\;p,q\in S_2,\,p<q},
     \end{align*}
     since the remaining elements are spanned by generators that have equal multi-indices, and the unequal multi-indices from $(\g_{1,1}\ltimes\g_{1,2})\ltimes\g_{1,3}$ and $\g_{2,1}$ occupy distinct modes. By construction, every generator spanning $\g_3$ has degree greater than two and does not belong to $\{g_+^{\tilde{\gamma}'},\;:\;\tilde{\gamma}'\in \mathcal{M}_2^=(\mathcal{G}^\mathrm{om})\setminus\{0\}\}$. Since the terms $v_{1,4}$, $v_{1,5}$, and $v_{2,1}$ belong to $\hat{A}_n^0$, comparing the coefficients of the generators $g_+^{\tilde{\gamma}}\in \hat{A}_n^=$ in the expansions of $v_1$ and $v_3$ implies that $v_3=0$ and $v_1\in \vspan{i}+\vspan{g_+^{\tau_p}\;:\;p\in S_1^\neq\cup\Smax{=}{\mathcal{G}^\mathrm{om}}}$. Similarly, the terms $v_{2,1}$, $v_{1,4}$, and $v_{1,5}$ belong to the space $\vspan{g_+^{\tau_p}\;:\;p\in\{1,\ldots,n\}}$. Thus $v_1$ cannot have any non-trivial component from $\vspan{i}$, showing that $v_1\in \vspan{g_+^{\tau_p}\;:\;p\in S_1^\neq\cup\Smax{=}{\mathcal{G}^\mathrm{om}}}$. Since $S_2\subseteq S_5$ and $S_3=S_5\setminus S_2$, the definitions of $S_4$ and $S_5$ yield
     \begin{align*}
         (S_2\cup S_3\cup S_4)\cap\bigl(S_1^\neq\cup\Smax{=}{\mathcal{G}^{\mathrm{om}}}\bigr)=\emptyset.
     \end{align*}
     Because $v_{2,1},v_{1,4}\in \vspan{g_+^{\tau_p}\;:\;p\in S_2\cup S_3}$, $v_{1,5}\in \vspan{g_+^{\tau_p}\;:\; p \in S_4},$ and $v_1\in \vspan{g_+^{\tau_p}\;:\; p\in S_1^\neq\cup\Smax{=}{\mathcal{G}^\mathrm{om}}}$, it must already hold that $v_1=0$. Similarly, since $S_4\cap (S_2\cup S_3)=\emptyset$, it must hold that $v_{1,5}=0$ which leaves us with $v_{1,4}+v_{2,1}=0$. Here, we observe that $S_3\cap S_2=\emptyset$. This implies therefore that $v_{1,4}\in \vspan{X_\mathrm{a}}$.  We have seen before that $\vspan{X_\mathrm{a}}\cap \g_{2,1}\subseteq\{0\}$. Hence, it must hold that also $v_{1,4}=0= v_{2,1}$. Thus all six elements in the original sum are identically zero, which proves that the sum for $\tilde{\g}$ in equation~\eqref{eqn:tilde:g:decomposition:direct}, seen as a vector space, is indeed direct. We now verify that distinct summands in Equation~\eqref{eqn:tilde:g:decomposition:direct} commute. By the support separation just proved, the first summand has no mode in common with the next four. By virtue of condition~\conditionref{cond:finiteness:2}, the diagonal generators spanning $\g_3$ avoid modes indexed by elements from $S_1^\neq$. They can therefore share modes with the first summand only in diagonal factors, which commute by virtue of Lemma~\ref{lemma:diagonal:monomials:commute}.
     By observation (B) preceding Equation~\eqref{eq:main:residual-support} and Corollary~\ref{cor:cor:important:theorem:commutators}\conditionref{cond:noncommuting-special:1}, these generators avoid both modes of every residual mode mixer and hence all of $S_2$. Thus $\g_3$ also commutes with $\g_{2,1}$ and $\g_{2,3}$, as well as with the diagonal spaces $\g_{1,4}$ and $\g_{1,5}$.
     For each mode mixer $g_\sigma^{(\iota_p,\iota_q)}$ in the spanning set of $\g_{2,3}$, both modes $p$ and $q$ lie in $S_5$ and outside $S_2$, hence in $S_3$. By observation (A) preceding Equation~\eqref{eq:main:residual-support}, $[X^{(\ell)},g_\sigma^{(\iota_p,\iota_q)}]=0$ for every $\ell\in\mathcal{L}$. Lemma~\ref{obvious:lemma:first}\conditionref{cond:free-commutators:1} and linearity therefore imply that $x_p^{(\ell)}=x_q^{(\ell)}$. Restriction to $S_3$ retains both coefficients, so $[X_\mathrm{red}'{}^{(\ell)},g_\sigma^{(\iota_p,\iota_q)}]=0$.
     All remaining mixed brackets vanish by bilinearity, since $S_2,S_3,S_4$ are pairwise disjoint and we have already shown that $X_\mathrm{a}\in\g_{2,2}$ commutes with $\g_{2,1}$ and $\g_{2,3}$.

     In a next step, we want to verify that the enlargement does preserve commutation of $\tilde{\g}$ with the residual algebra $\mathfrak{h}$. Conditions~\conditionref{cond:finiteness:2} and~\conditionref{cond:finiteness:3} imply that $S_1^\neq\subseteq\Smin{0}{\mathcal{G}_\mathcal{F}^\perp\cup\mathcal{T}(\mathcal{G}_\mathcal{F}^2)}$ and $\Smax{\neq}{\mathcal{G}_\mathcal{F}^\perp\cup\mathcal{T}(\mathcal{G}_\mathcal{F}^2)}\cap\Smax{=}{\mathcal{G}^\mathrm{om}}=\emptyset$. It follows therefore from Theorem~\ref{important:theorem:commutators} that the block $(\g_{1,1}\ltimes\g_{1,2})\ltimes\g_{1,3}$ commutes with the Lie algebra $\mathfrak{h}$. Let now $g_{\sigma}^{(\iota_p,\iota_q)}\in \mathcal{R}(\mathcal{G}_\mathcal{F}^2)\setminus C_{\mathcal{R}(\mathcal{G}_\mathcal{F}^2)}(\mathcal{R}(\mathcal{G}_\mathcal{F}^2)\cup\mathcal{G}_\mathcal{R}^0)$ be a mode-mixing generator from $\g_{2,1}$. If a generator $g_{\sigma'}^{\gamma'}\in\mathcal{G}_\mathcal{F}^\perp\cup\mathcal{T}(\mathcal{G}_\mathcal{F}^2)$ obeys $\{p,q\}\cap(S^\neq(\gamma')\cup S^=(\gamma'))\neq\emptyset$, due to Theorem~\ref{important:theorem:commutators}, it must hold that $g_{\sigma'}^{\gamma'}= g_\sigma^{(\iota_p,\iota_q)}a^{\tilde{\gamma}'}$. However, by construction, at least one generator in $\mathcal{R}(\mathcal{G}_\mathcal{F}^2)\cup\mathcal{G}_\mathcal{R}^0$, does not commute with $g_{\sigma}^{(\iota_p,\iota_q)}$ and would therefore by virtue of Lemma~\ref{cor:a:sigma:gamma:a:gamma:tilde:important:theorem:commutators} also not commute with $g_{\sigma'}^{\gamma'}$, contradicting the commutation established between the spaces $\g_2$ and $\g_3'$ established in the proof of the sufficient direction. Consequently, it holds that $S_2\subseteq\Smin{0}{\mathcal{G}_\mathcal{F}^\perp\cup\mathcal{T}(\mathcal{G}_\mathcal{F}^2)}$, and $[\g_{2,1}+\g_{2,2},\mathfrak{h}]\subseteq\{0\}$. Moreover, in the beginning of the proof of the structural decomposition, we have also seen that $[\mathcal{G}_\mathcal{F}^=,\mathcal{G}_\mathcal{F}^\perp\cup\mathcal{T}(\mathcal{G}_\mathcal{F}^2)]\subseteq\{0\}$. Then, the observation, that $\g_3$ is spanned by a subset of $\mathcal{G}_\mathcal{F}^=$ and Lemma~\ref{lem:two:commuting:subsets:ideals:after:lieification} imply that also $[\g_3,\mathfrak{h}]\subseteq\{0\}$. Similarly, since $\g_{2,3}$ is spanned by a subset of $\mathcal{R}(\mathcal{G}_\mathcal{F}^2)$, Lemma~\ref{lem:two:commuting:subsets:ideals:after:lieification} and the known commutation relation between $\g_2$ and $\g_{3}'$ implies that $[\g_{2,3},\mathfrak{h}]\subseteq\{0\}$. The space $\g_{1,5}$ is spanned by generators from $\mathcal{G}^0$. Thus condition~\ref{cond:finiteness:3}, Corollary~\ref{cor:cor:important:theorem:commutators}, and Lemma~\ref{lem:two:commuting:subsets:ideals:after:lieification} show that $\g_{1,5}$ commutes with $\mathfrak{h}$. Finally, the decomposition of every $X^{(\ell)}\in \mathcal{F}$ in equation~\ref{eqn:first:decomposition:of:X:ell}, together with the restriction to the modes from $S_2$ obtained from equation~\ref{eqn:gplustaup:as:Xa:and:differences}, yields (the restriction is zero if $S_2=\emptyset$)
     \begin{align*}
         \mathcal{F}_\mathrm{red}'\subseteq\vspan{\mathcal{F}}+\g_{1,1}+\g_{1,2}+\g_{1,3}+\g_{1,5}+\g_{2,1}+\g_{2,2}.
     \end{align*}
     Thus, the preceding commutations and the fact that, by construction, $[\vspan{\mathcal{F}},\mathfrak{h}]\subseteq\{0\}$ show that $\vspan{\mathcal{F}_\mathrm{red}'}$ commutes with $\mathfrak{h}$. Since $X_\mathrm{a}\in \g_{2,2}$, it follows finally that $[\g_{1,4},\mathfrak{h}]\subseteq\{0\}$, and therefore $[\tilde{\g},\mathfrak{h}]\subseteq\{0\}$ and $\tilde{\g}\cap\mathfrak{h}\subseteq \mathcal{Z}(\tilde{\g})$.
     }

     Finally, Theorem~\ref{thm:G:0:G:1:G:2:G:Om:iso:schroedinger:sp:tnm:ds:R} and Proposition~\ref{prop:G:F:2:iso:su} identify the non-abelian building blocks of $\tilde{\g}$, and we use the fact that any real $k$-dimensional abelian Lie algebra is isomorphic to $\R^k$. Therefore:
     \begin{align*}
         \tilde{\g}&\cong\left[\left(\mathfrak{sp}(2m_1,\R)\ltimes\mathfrak{h}_{m_1}\right)\ltimes\ttn_{m_1}(\mathcal{M}^=(\mathcal{G}^\mathrm{om}))\right]\oplus\R^{m_3'}\oplus\R^{m_4'}\oplus\mathfrak{su}(m_2)\oplus\R^{m_5'}\oplus\R^{m_6'}
    \end{align*}
    and hence, upon collecting the abelian summands,
    \begin{align*}
         \tilde{\g}&\cong\left[\left(\mathfrak{sp}(2m_1,\R)\ltimes\mathfrak{h}_{m_1}\right)\ltimes\ttn_{m_1}(\mathcal{M}^=(\mathcal{G}^\mathrm{om}))\right]\oplus\mathfrak{su}(m_2)\oplus\R^{m_3}.
     \end{align*}
     Here, the parameters are given by $m_1:=|S^\neq_1|\leq n$, $m_2:=|S_2|\leq n$, $m_3':=\dim(\vspan{\mathcal{F}_\mathrm{red}'\cup\{X_\mathrm{a}\}})\leq n$, $m_4':=|\Smax{=}{\mathcal{G}^0}\setminus(S_1^\neq\cup S_2\cup\Smax{=}{\mathcal{G}^\mathrm{om}})|\leq n$, $m_5':=|\mathcal{G}_\mathcal{F}^=\setminus\{g_+^{\tilde{\gamma}'}\,:\,\tilde{\gamma}'\in\mathcal{M}_2^=(\mathcal{G}^\mathrm{om})\setminus\{0\}\}|\leq|\mathcal{G}_\mathcal{F}^=|$, $m_6':=|C_{\mathcal{R}(\mathcal{G}_\mathcal{F}^2)}(\mathcal{R}(\mathcal{G}_\mathcal{F}^2)\cup\mathcal{G}_\mathcal{R}^0)|$ and $m_3:=m_3'+m_4'+m_5'+m_6'$. To obtain the dimension bound obtained in the main text, when discussing Theorem~\ref{thm:mt:structural:encompassing:algebra}, let $d$ be the maximal degree of an element of $\mathcal{F}\cup\mathcal{G}$ and set $s:=\lfloor d/2\rfloor$. The $m_6'$ distinct commuting mode mixing generators spanning $\g_{2,3}$ have pairwise disjoint mode pairs by virtue of Theorem~\ref{important:theorem:commutators}.
     As established above, the spaces $\g_{1,4}$ and $\g_{1,5}$ commute with $\g_{2,3}$. Hence, according to Lemma~\ref{obvious:lemma:first}\conditionref{cond:free-commutators:1} and linearity, every $\sum_{k=1}^n c_k ia_k^\dag a_k\in\g_{1,4}\oplus\g_{1,5}$ satisfies $c_p=c_q$ for each such pair $p,q$. Since the pairs are disjoint, these $m_6'$ equations are independent on $\R^n$, so $m_3'+m_4'\leq n-m_6'$. The $m_5'$ remaining diagonal generators have distinct indices $\tilde{\gamma}=(\alpha,\alpha)\in \N_=^{2n}$ with $2\leq|\alpha|\leq s$. Including the $n$ indices with $|\alpha|=1$ yields finally
     \begin{align*}
         m_3\leq n+m_5'\leq
         \left|\left\{\alpha\in\Np{n}:1\leq|\alpha|\leq s\right\}\right|
         =\binom{n+s}{s}-1.
     \end{align*}
     This proves the bound stated after Theorem~\ref{thm:mt:structural:encompassing:algebra}.

     In case the set $\mathcal{G}^1\cup\mathcal{G}_\mathrm{co}^2\cup\mathcal{T}_\mathrm{co}(\mathcal{G}_\mathcal{F}^2)\cup\mathcal{G}^\mathrm{om}$ is empty, we have $S^\neq_1=\emptyset$, so Theorem~\ref{thm:G:0:G:1:G:2:G:Om:iso:schroedinger:sp:tnm:ds:R} does not apply. Nevertheless, we still obtain a finite-dimensional encompassing algebra for $\g_1$:
     \begin{align*}
         \g_1\subseteq\tilde{\g}_1:=\vspan*{i}\oplus\vspan{g_+^{\tau_p}\,:\;p\in S_4}\oplus\vspan*{\mathcal{F}_\mathrm{red}'\cup\{X_\mathrm{a}\}}\oplus\g_{2,1},
     \end{align*}
     where $X_\mathrm{a}=0$ if also $S_2=\emptyset$. Moreover, if $\mathcal{R}(\mathcal{G}_\mathcal{F}^2)=\emptyset$, then by virtue of definition $\mathcal{G}_\mathcal{R}^0=\emptyset$ and therefore $\g_2=\{0\}$. A direct inspection of the spaces $\g_{1,1}$, $\g_{1,2}$, $\g_{1,3}$, $\g_{1,4}$, $\g_{1,5}$, $\g_{2,1}$, $\g_{2,3}$, and $\g_{3}$ reveals that the same global containment $\g\subseteq\tilde{\g}+\mathfrak{h}$, with $\tilde{\g}:=[(\g_{1,1}\ltimes\g_{1,2})\ltimes\g_{1,3}]\oplus\g_{1,4}\oplus\g_{1,5}\oplus\g_{2,1}\oplus\g_{2,3}\oplus\g_3$ continues to hold, and so does the structural identification
     \begin{align*}
         \tilde{\g}\cong\left[\left(\mathfrak{sp}(2m_1,\R)\ltimes\mathfrak{h}_{m_1}\right)\ltimes\ttn_{m_1}(\mathcal{M}^=(\mathcal{G}^\mathrm{om}))\right]\oplus\mathfrak{su}(m_2)\oplus\R^{m_3},
     \end{align*}
     even if $m_1=0=m_2$, when interpreted 
     with the conventions $\mathfrak{su}(0):=\{0\}$, $\mathfrak{sp}(0,\R):=\{0\}$, $\mathfrak{h}_0:=\R$,  $\ttn_0(\emptyset):=\{0\}$, and $\R^0:=\{0\}$. This completes the proof.
\end{proof}

\subsection{Structural interpretation of finite-dimensional realizations}
We now turn to the structural content of Theorem~\ref{main:theorem}. Beyond its role as a necessary-and-sufficient criterion for finite-dimensionality, the theorem identifies Lie-theoretic building blocks that can occur in finite-dimensional realizations inside $\hat{A}_n$, provided that these are generated by a non-empty set of free Hamiltonians $\mathcal{F}$ and a finite set of generators $\mathcal{G}\subseteq\Pi(\hat{A}_n)$. This is useful both conceptually and practically: it clarifies which sectors correspond to linear symplectic dynamics, displacements, mode-mixing symmetries, and higher-order contributions, thereby placing the finiteness criterion in a broader Lie-algebraic context. To be more precise, according to Theorem~\ref{main:theorem}, the finite-dimensional Lie algebra $\g:=\lie{\mathcal{F}\cup\mathcal{G}}$ generally decomposes into two mutually commuting Lie subalgebras whose intersection is contained in the center, with one component isomorphic to a Lie subalgebra of
\begin{align*}
    \left[\left(\mathfrak{sp}(2m_1,\R)\ltimes\mathfrak{h}_{m_1}\right)\ltimes\ttn_{m_1}(\mathcal{M}^=)\right]\oplus\mathfrak{su}(m_2)\oplus\R^{m_3},
\end{align*}
for suitable integers $m_1,m_2,m_3\in \Np{}$ and an appropriate set $\mathcal{M}^=$. This decomposition reveals several well-known Lie algebras such as the Jacobi algebra $\mathfrak{sp}(2m,\R)\ltimes\mathfrak{h}_m$~\cite{Neeb:2000,Berceanu:2012}, which is an important structure in quantum mechanics, geometric quantization, and optics~\cite{Berceanu:2006,Berceanu:2008,Yang:2009}. It is also discussed in the literature under the names symplectic oscillator algebra~\cite{Khare:2005}, $\mathfrak{wsp}(2,\R)$-algebra~\cite{Quesne:1988}, or, in the single-mode, as Schrödinger algebra~\cite{Heib:A1:2025,Yang:2018}, since for $m=1$, $\mathfrak{sp}(2\cdot1,\R)\ltimes\mathfrak{h}_1\cong \mathfrak{sl}(2,\R)\ltimes\mathfrak{h}_1$~\cite{helgason2024differential}. The Jacobi algebra splits into the factor $\mathfrak{sp}(2m_1,\R)$, which captures the linear symplectic sector~\cite{Arvind:1995,Adesso:Ragy:2014}, and the semidirect factor $\mathfrak{h}_{m_1}$, which accounts for displacement-type contributions~\cite{Yuen:1976,Adesso:Ragy:2014}. The Lie algebra $\tilde{tn}_{m_1}(\mathcal{M}^=)$ encodes the optomechanical-type extension associated with the generators from $\hat{A}_n^\mathrm{om}$~\cite{Bose:Jacobs:1997,Bruschi:Xuereb:2017,Qvarfort:Serafini:2019,Bruschi:2019,Bruschi:2020,Qvarfort:Serafini:2020}. The factor $\mathfrak{su}(m_2)$ describes compact mode-mixing symmetries~\cite{Koniorczyk:2002}; more generally, Lie algebras of $\mathfrak{su}(m)$-type arise throughout physics, for example in the description of spin systems and in quantum-information settings~\cite{Woit:2017,Hayashi:2016}. Finally, the Lie algebra $\R^{m_3}$ collects commuting abelian contributions arising from elements in $\hat{A}_n^0\oplus\hat{A}_n^=$ and the isolated commuting mode-mixing generators in $C_{\mathcal{R}(\mathcal{G}_\mathcal{F}^2)}(\mathcal{R}(\mathcal{G}_\mathcal{F}^2)\cup\mathcal{G}^0)$.

To illustrate this structural interpretation, we now consider an example that exhibits the main features of the decomposition furnished by virtue of Theorem~\ref{main:theorem}.

\begin{tcolorbox}[breakable, colback=orange!3!white,colframe=ForestGreen!85!black,title=Example: Structural decomposition of a finite-dimensional multimode bosonic Lie algebra]
\begin{example}[Dynamical and encompassing Lie algebras of a four-mode system]
    Consider the Hamiltonian
    \begin{align*}
        iH(t)&=\omega \sum_{k=1}^4(i a_k^\dag a_k)+u_{\mathrm{d}}(t)\left(a_1 -a_1^\dag\right)+iu_{\mathrm{sms}}(t)\left(a_1^2+(a_1^\dag)^2\right)+ u_{\mathrm{om}}(t)\left(a_1-a_1^\dag\right)a_2^\dag a_2\\
        &\qquad+iu_{\mathrm{bs},1}(t)\left(a_3a_4^\dag +a_3^\dag a_4\right)+ u_{\mathrm{bs},2}(t)\left(a_3a_4^\dag -a_3^\dag a_4\right)+2iu_{\mathrm{Kerr},1}(t)(a_2^\dag)^3 a_2^3 + 2iu_{\mathrm{Kerr},2}(t)(a_2^\dag)^4 a_2^4
    \end{align*}
    of a four-mode bosonic system. To obtain the setting of Theorem~\ref{main:theorem}, we may choose the set of free Hamiltonians $\mathcal{F}=\{X:=2\sum_{k=1}^4(i a_k^\dag a_k)\}$, together with the finite set of generators
    \begin{align*}
        \mathcal{G}:=\left\{g_+^{(2\iota_1,0)},g_-^{(\iota_1,0)},g_-^{(\iota_1+\iota_2,\iota_2)},g_+^{(\iota_3,\iota_4)},g_-^{(\iota_3,\iota_4)},g_+^{3\tau_2},g_+^{4\tau_2}\right\}.
    \end{align*}
    It is straightforward to verify that all conditions of Theorem~\ref{main:theorem} are satisfied, and hence the Lie algebra $\g:=\lie{\mathcal{F}\cup\mathcal{G}}$ is finite dimensional. Moreover, since $\mathcal{G}^\perp=\emptyset$, it follows in particular that $\lie{\mathcal{G}_\mathcal{F}^\perp\cup\mathcal{T}(\mathcal{G}_\mathcal{F}^2)}=\{0\}$. Therefore, Theorem~\ref{main:theorem} dictates that $\g$ is a subalgebra of
    \begin{align}\label{eqn:example:decomposition}
        \tilde{\mathfrak{g}}_\mathrm{enc}=[(\mathfrak{v}_1\ltimes\mathfrak{v}_2)\ltimes\mathfrak{v}_3]\oplus\mathfrak{v}_4\oplus\mathfrak{v}_5\cong\left[\left(\mathfrak{sl}(2,\R)\ltimes\mathfrak{h}_{1}\right)\ltimes\ttn_{1}(\{\tau_2\})\right]\oplus\mathfrak{su}(2)\oplus\R^{3},
    \end{align}
    where we used the standard isomorphism $\mathfrak{sp}(2\cdot1,\R)\cong\mathfrak{sl}(2,\R)$~\cite{helgason2024differential}.
    The constituent subspaces $\mathfrak{v}_j\subseteq\hat{A}_4$ are given by
    \begin{align*}
        &\mathfrak{v}_1:=\vspan*{g_+^{(2\iota_1,0)},g_-^{(2\iota_1,0)},g_+^{\tau_1}+i}&&\cong\mathfrak{sl}(2,\R),\;&\;
        &\mathfrak{v}_2:=\vspan*{g_+^{(\iota_1,0)},g_-^{(\iota_1,0)},i}&\cong\mathfrak{h}_1,\\
        &\mathfrak{v}_3:=\vspan*{g_+^{(\iota_1+\iota_2,\iota_2)},g_-^{(\iota_1+\iota_2,\iota_2)},g_+^{\tau_2},g_+^{2\tau_2}}&&\cong \ttn_{1}(\{\tau_2\}),\\
        &\mathfrak{v}_4:=\vspan*{g_+^{(\iota_3,\iota_4)},g_-^{(\iota_3,\iota_4)},g_+^{\tau_3}-g_+^{\tau_4}}&&\cong\mathfrak{su}(2),\;&\;
        &\mathfrak{v}_5:=\vspan*{g_+^{\tau_3}+g_+^{\tau_4},g_+^{3\tau_2},g_+^{4\tau_2}}&\cong\R^3.
    \end{align*}
    It is furthermore obvious that $\ttn_{1}(\{\tau_2\})\cong \mathfrak{h}_1\oplus\R$.
    The sixteen-dimensional Lie algebra $\tilde{\g}_\mathrm{enc}$  can be visualized using the method of associated labeled directed graphs proposed in~\cite{Heib:Graphs:2026}, see Figure~\ref{fig:example_lie_algebra_sl2R_h1_tn1MGom}.
    \begin{figure}[H]
        \centering
        \includegraphics[width=0.95\linewidth]{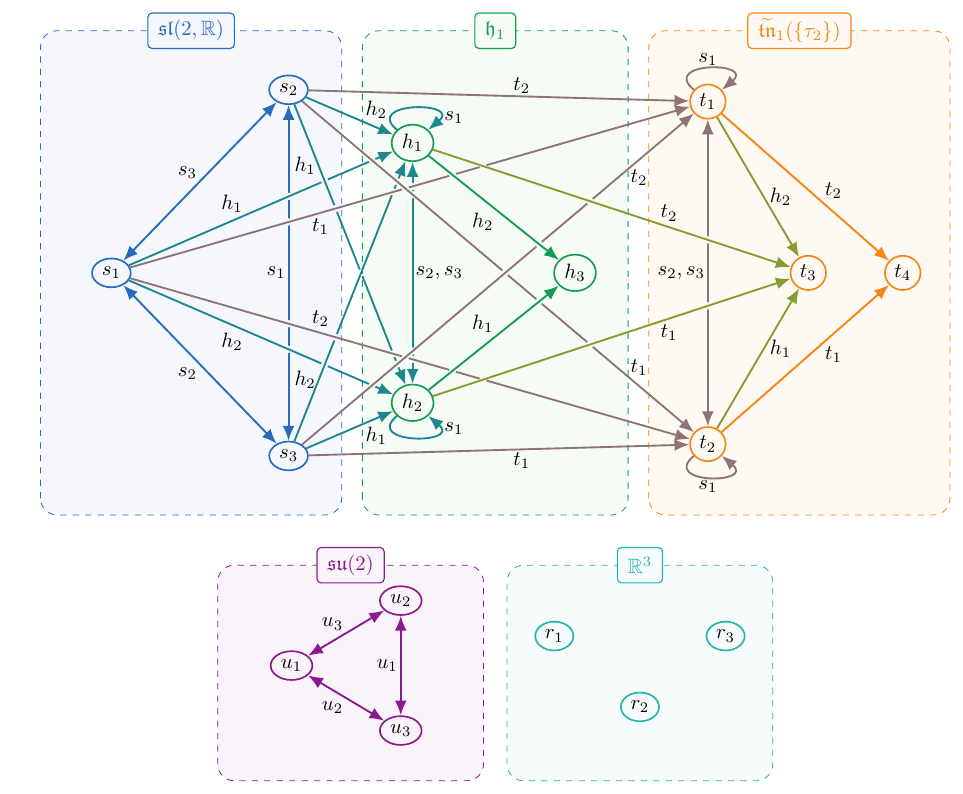}%
        \caption{Graphical illustration of the Lie algebra $(\mathfrak{sl}(2,\R)\ltimes\mathfrak{h}_1)\ltimes\ttn_1(\{\tau_2\})\oplus \mathfrak{su}(2)\oplus\R^3$ using the method described in~\cite{Heib:Graphs:2026} and recalled in Definition~\ref{def:assocaited:graph}.}
        \label{fig:example_lie_algebra_sl2R_h1_tn1MGom}
    \end{figure}
    It is now natural to compare the actual Lie algebra $\g$ with the encompassing algebra $\tilde{\g}_\mathrm{enc}$ by computing $\g$ explicitly. A direct calculation yields
    \begin{align*}
        \g&=[(\mathfrak{v}_1\ltimes\mathfrak{v}_2)\ltimes(\mathfrak{v}_3'\oplus\vspan{g_+^{\tau_2}})]\oplus\mathfrak{v}_4\oplus\mathfrak{v}_5'\\
        &\cong\left[\left(\mathfrak{sl}(2,\R)\ltimes\mathfrak{h}_{1}\right)\ltimes(\mathfrak{h}_1\oplus\R)\right]\oplus\mathfrak{su}(2)\oplus\R^{3}\\
        &\cong \left[\left(\mathfrak{sl}(2,\R)\ltimes\mathfrak{h}_{1}\right)\ltimes\ttn_{1}(\{\tau_2\})\right]\oplus\mathfrak{su}(2)\oplus\R^{3}
    \end{align*}
    where
    \begin{align*}
        \mathfrak{v}_3'&=\vspan*{g_+^{(\iota_1+\iota_2,\iota_2)},g_-^{(\iota_1+\iota_2,\iota_2)},g_+^{2\tau_2}+g_+^{\tau_2}}\cong\mathfrak{h}_1,\;&\;\mathfrak{v}_5'&=\vspan*{\frac{1}{2}\left(g_+^{\tau_2}-g_+^{2\tau_2}\right)+g_+^{\tau_3}+g_+^{\tau_4},g_+^{3\tau_2},g_+^{4\tau_2}}.
    \end{align*}
    Thus, in this example, $\tilde{\g}_\mathrm{enc}$ does not differ from $\g$. Indeed, as vector spaces, $\mathfrak{v}_1\oplus\mathfrak{v}_2\oplus\mathfrak{v}_3=\mathfrak{v}_1\oplus\mathfrak{v}_2\oplus\mathfrak{v}_3'\oplus\vspan{g_+^{\tau_2}}$ and $\mathfrak{v}_3\oplus \mathfrak{v}_5=\mathfrak{v}_3\oplus\mathfrak{v}_5'$, since the difference between the first generator of $\mathfrak{v}_5'$ and $g_+^{\tau_3}+g_+^{\tau_4}$ belongs to $\mathfrak{v}_3$. Moreover, it holds that $\ttn_1(\{\tau_2\})\cong \mathfrak{v}_3=\mathfrak{v}_3'\oplus\vspan{g_+^{\tau_2}}\cong \mathfrak{h}_1\oplus\R$, where $g_+^{\tau_2}\in [(\mathfrak{v}_1\ltimes\mathfrak{v}_2)\ltimes\mathfrak{v}_3,(\mathfrak{v}_1\ltimes\mathfrak{v}_2)\ltimes\mathfrak{v}_3]$.

    This example shows therefore that the subalgebra relation of $\g\subseteq\tilde{\g}$ appearing in Theorem~\ref{main:theorem} can be an equality, although it may also be a proper inclusion. To see the latter, one can consider the two-mode Hamiltonian
    \begin{align*}
        iH_2(t)=\omega\left(ia_1^\dag a_1+ia_2^\dag a_2\right)+ u(t)\left(a_1-a_1^\dag\right)(a_2^\dag)^2a_2^2,
    \end{align*}
    where we take $\mathcal{F}_2=\{ia_1^\dag a_1+ia_2^\dag a_2\}$ and $\mathcal{G}_2=\{(a_1-a_1^\dag)(a_2^\dag)^2a_2^2\}$. Theorem~\ref{main:theorem} then implies that $\g_2:=\lie{\mathcal{F}_2\cup\mathcal{G}_2}$ is a subalgebra of the twelve-dimensional Lie algebra
    \begin{align*}
        \tilde{\g}_{\mathrm{enc},2}&=\vspan*{g_+^0,g_+^{\tau_1},g_+^{\tau_2},g_+^{2\tau_2},g_+^{3\tau_2},g_+^{4\tau_2}, g_+^{(\iota_1,0)+2\tau_2},g_-^{(\iota_1,0)+2\tau_2}, g_+^{(\iota_1,0)},g_-^{(\iota_1,0)},g_+^{(2\iota_1,0)},g_-^{(2\iota_1,0)}}\\
        &\cong\left[\left(\mathfrak{sl}(2,\R)\ltimes\mathfrak{h}_1\right)\ltimes(\mathfrak{h}_1\oplus\R)\right]\oplus\R^2
    \end{align*}
    whereas $\g_2$ is the four-dimensional Lie algebra
    \begin{align*}
        \g_2=\vspan*{g_+^{\tau_1}+g_+^{\tau_2},g_+^{(\iota_1,0)+2\tau_2},g_-^{(\iota_1,0)+2\tau_2}, 2i(a^{2\tau_2})^2}\cong\mathfrak{wh}_2.
    \end{align*}
     In this example, the twelve-dimensional encompassing algebra $\tilde{\g}_{\mathrm{enc},2}$ is obtained from $\g_2$ by adding suitable linear, quadratic, and specific diagonal generators. More generally, we observe that any elements of a finite-dimensional encompassing algebra can be added to the original Hamiltonian as extra controls without making the resulting Lie algebra infinite-dimensional.

    Lastly, it is instructive to interpret the Lie algebra $\tilde{\g}_\mathrm{enc}$ from equation~\eqref{eqn:example:decomposition} through the lens of the Levi-Mal'tsev theorem, according to which every finite-dimensional Lie algebra $\mathfrak{G}$ over a field of characteristic zero can be written as the semidirect sum $\mathfrak{G}=\mathfrak{s}\ltimes\mathfrak{r}$ of its semisimple component $\mathfrak{s}$ and its radical $\mathfrak{r}$~\cite{Levi:1905,Kuzmin:1977}. In the present example, the semisimple part is $\mathfrak{sl}(2,\R)\oplus\mathfrak{su}(2)$, whereas the radical, i.e., the largest solvable ideal~\cite{Knapp:1996}, is given by $(\mathfrak{h}_1\ltimes(\mathfrak{h}_1\oplus\R))\oplus\R^3$. However, this decomposition makes less transparent how the linear symplectic and mode-mixing sectors couple to the non-semisimple displacement, optomechanical, and higher-order contributions. In contrast, the decomposition provided in~\eqref{eqn:example:decomposition} makes the coupling structure explicit. It shows that the symplectic sector, whose single-mode generators consist of single-mode-squeezing operators $g_\sigma^{(2\iota_1,0)}$ together with the self-interaction term $g_+^{\tau_1}+i$, couples non-trivially, via the commutator, only to the displacement operators as well as the optomechanical operators, but not with the mode-mixing sector $\mathfrak{v}_4\cong\mathfrak{su}(2)$, nor the abelian sector $\mathfrak{v}_5\cong \R^3$, whose contributions are also independent. This is seen directly from the semidirect sum and direct sum structure, since the representations defining the semidirect sums are precisely those induced by the commutator in the skew-hermitian Weyl algebra. 
\end{example}
\end{tcolorbox}

\section{Implications of the main results}\label{app:implications}

In this appendix, we discuss several consequences and useful specializations of Theorem~\ref{main:theorem}. In particular, we consider extensions of the theorem to Hamiltonians with polynomial control terms, the important case in which the free Hamiltonians span the full space $\vspan{ia_k^\dag a_k\,:\,k\in\{1,\ldots,n\}}$, and the physically common situation of a single free Hamiltonian.

\subsection{Hamiltonians with polynomial control terms (no generators)}\label{app:sub:not:generator:resolved}

Given the assumptions of Theorem~\ref{main:theorem}, i.e., that the Hamiltonian whose induced dynamical Lie algebra is to be classified as finite dimensional or infinite-dimensional is assumed to be of the form
\begin{align*}
    iH(t)=iH_0(t)+iH_\mathrm{I}(t)=\sum_{\ell\in\mathcal{L}} \omega_\ell(t)\sum_{k=1}^nx_k^{(\ell)}(ia_k^\dag a_k)+\sum_{p\in\mathcal{P}}u_p(t) g_{\sigma_p}^{\gamma_p},
\end{align*}
where, loosely speaking, $iH_0$ denotes the collection of free-Hamiltonian contributions, $iH_\mathrm{I}$ denotes the interaction part of the Hamiltonian. Equivalently, one works with a set of free Hamiltonians $\mathcal{F}=\{X^{(\ell)}:=\sum_{k=1}^nx_k^{(\ell)}(ia_k^\dag a_k)\}_{\ell\in \mathcal{L}}$, together with a finite set of generators $\mathcal{G}=\{g_{\sigma_p}^{\gamma_p}\,:\;p\in\mathcal{P}\}$. Here, it is natural to point out that this setup does not cover every physically relevant Hamiltonian. In many situations, see for example the time-dependent two-mode Bose-Hubbard Hamiltonian in~\cite{Soares:2025}, one instead encounters Hamiltonians of the form
\begin{align*}
    iH(t)=iH_0(t)+iH_\mathrm{I}(t)=\sum_{\ell\in\mathcal{L}} \omega_\ell(t)\sum_{k=1}^nx_k^{(\ell)}(ia_k^\dag a_k)+\sum_{p\in\mathcal{P}}u_p(t)\sum_{q\in \mathcal{Q}_p}c_{pq} g_{\sigma_{pq}}^{\gamma_{pq}}.
\end{align*}
That is, the set $\mathcal{G}$ is no longer a set of individual generators $g_{\sigma_p}^{\gamma_p}$, but rather a set of arbitrary polynomials of the form $\sum_{q\in \mathcal{Q}_p}c_{pq} g_{\sigma_{pq}}^{\gamma_{pq}}\in\hat{A}_n$. However, employing Definition~\ref{definition:index:sets:extended:2}, we can still extract from Theorem~\ref{main:theorem} a useful sufficient condition in this more general setting.

\begin{repcorollary}[Finiteness with polynomial control terms]{cor:polynomial:control}
    Let $\mathcal{F}:=\{X^{(\ell)}:=\sum_{k=1}^{n} x^{(\ell)}_k(i a^\dag_k a_k)\}_{\ell\in\mathcal{L}}\subseteq\hat{A}_n^0$ be a non-empty set of free Hamiltonians for some index set $\mathcal{L}\subseteq\Np{}$, and let $\mathcal{G}':=\mathcal{F}\cup\mathcal{G}$, with
    \begin{equation*}
    \quad\mathcal{G}=\left\{\sum_{q\in\mathcal{Q}_p}c_{pq}g_{\sigma_{pq}}^{\gamma_{pq}} \text{ for } p \in \mathcal{P}\text{ with } \abs{\mathcal{P}} < \infty,\,\abs{\mathcal{Q}_p}<\infty,\text{ and } \gamma_{pq}=(\alpha^{(pq)},\beta^{(pq)})\in\Np{2n}\right\},
    \end{equation*}
    where $\mathcal{G}$ is a finite set of elements from $\hat{A}_n$. 
    Then, the Lie algebra $\mathfrak{g}:=\lie{\mathcal{G}'}$ is finite dimensional if the Lie algebra $\lie{\mathcal{F}\cup\Pi(\mathcal{G})}$ is finite dimensional.
\end{repcorollary}

\begin{proof}
    This is immediate. If $\lie{\mathcal{F}\cup\Pi(\mathcal{G})}$ is finite dimensional, then $\g$ must also be finite dimensional, since, by construction (see Definition~\ref{def:lie:closure}), $\vspan{\mathcal{F}\cup\mathcal{G}}\subseteq\vspan{\mathcal{F}\cup\Pi(\mathcal{G})}$, and consequently $\lie{\mathcal{F}\cup\mathcal{G}}\subseteq\lie{\mathcal{F}\cup\Pi(\mathcal{G})}$.
\end{proof}

Corollary~\ref{cor:polynomial:control} therefore provides, via application of Theorem~\ref{main:theorem} to the set $\mathcal{F}\cup\Pi(\mathcal{G})$, a sufficient condition for the finiteness of the Lie algebra $\g:=\lie{\mathcal{F}\cup\mathcal{G}}$. Note that this already requires $\Pi(\mathcal{G})$ to be finite, since otherwise $\lie{\mathcal{F}\cup\Pi(\mathcal{G})}$ would be immediately infinite-dimensional: by virtue of Definition~\ref{definition:index:sets:extended:1}, the set $\Pi(\mathcal{G})$ consists only of linearly independent generators. Furthermore, observe that this is only a sufficient, not a necessary, condition. In general, a Lie algebra $\g=\lie{\mathcal{G}'}$ generated by a set of polynomials $\mathcal{G}'$ may be finite dimensional, even if the Lie algebra $\lie{\Pi(\mathcal{G})}$ is infinite-dimensional. For an intuitive presentation of this subtlety, see Example~\ref{exa:pi:g:lie:algebra:discussion}.

\begin{tcolorbox}[breakable, colback=orange!3!white,colframe=ForestGreen!85!black,title=Example: Infinite-dimensional Lie closure after projection]

\begin{example}\label{exa:pi:g:lie:algebra:discussion}
    Consider the three elements $b:=a_1a_2^\dag-a_1^\dag a_2$, $x:=a_1-a_1^\dag$, $y:=a_2-a_2^\dag$. These satisfy
    \begin{align*}
        [b,x]&=y,\;&\;[b,y]&=-x,\;&\;[x,y]&=0.
    \end{align*}
    Clearly, the set $\mathcal{G}:=\{b,x^3,x^2y,xy^2,y^3\}\subseteq\hat{A}_2$ spans a Lie algebra $\g:=\vspan{\mathcal{G}}$ that is closed under the commutator, and hence $\g$ is a finite-dimensional Lie algebra. However, since $x^3=g_-^{(3\iota_1,0)}-3g_-^{(2\iota_1,\iota_1)}-3g_-^{(\iota_1,0)}$, one has $g_-^{(3\iota_1,0)},g_-^{(2\iota_1,\iota_1)}\in \Pi(\mathcal{G})$. By virtue of Theorem~44 from~\cite{Heib:A1:2025}, the Lie algebra $\lie{\{g_-^{(3\iota_1,0)},g_-^{(2\iota_1,\iota_1)}\}}\subseteq\lie{\Pi(\mathcal{G})}$ is infinite-dimensional, and consequently so is $\lie{\Pi(\mathcal{G})}$. 

\end{example}
\end{tcolorbox}
Nevertheless, not applying the operation $\Pi$ to the set of free Hamiltonians yields a stronger condition. In the single-mode case, for instance, it follows directly from Theorem~56 of~\cite{Heib:A1:2025} that Corollary~\ref{cor:polynomial:control} provides both a sufficient and a necessary condition, provided that the initial generating set is non-abelian. It is therefore natural to ask whether an analogous statement remains valid in the multimode case. The following Example~\ref{exa:pi:g:lie:algebra:discussion:second} shows that such a statement fails in general if the non-abelianity assumption on $\mathcal{G}$ is dropped. 
\begin{tcolorbox}[breakable, colback=orange!3!white,colframe=ForestGreen!85!black,title=Example: A second infinite-dimensional Lie closure after projection]

\begin{example}\label{exa:pi:g:lie:algebra:discussion:second}
    Consider the free Hamiltonian $X=ia_1^\dag a_1+ia_2^\dag a_2\in\hat{A}_2^0$, together with the two elements
    \begin{align*}
        x&=\frac{1}{2}\left(a_1a_2^\dag-a_1^\dag a_2\right)=\frac{1}{2}g_-^{(\iota_1,\iota_2)},\\
        y&=\frac{i}{4}\left(\left(a_1^\dag a_1-a_2^\dag a_2\right)^2+\left(a_1a_2^\dag+a_1^\dag a_2\right)^2\right)=\frac{1}{8}\left(g_+^{2\tau_1}+g_+^{2\tau_2}+2g_+^{\tau_1}+2g_+^{\tau_2}+2g_+^{(2\iota_1,2\iota_2)}\right)
    \end{align*}
    It is easy to verify that all three elements $X$, $x$, and $y$ commute, and hence $\lie{\{X,x,y\}}\cong\R^3$. However, if one instead considers the projected generator-resolved set and its induced dynamical Lie algebra $\lie{\{X\}\cup\Pi(\{x,y\})}$, the resulting Lie closure is infinite-dimensional. Indeed, the projection $\Pi(\{x,y\})$ contains the two generators $g_+^{\tau_1}$ and $g_+^{(2\iota_1,2\iota_2)}$ that do not commute according to Corollary~\ref{cor:important:theorem:commutators}. Moreover, Lemmata~\ref{obvious:lemma:first} and~\ref{lem:g:pm:perp:infinite:dimensional} directly imply that these two elements generate an infinite-dimensional Lie closure.

    We may now extend this example by considering an additional third mode and taking $\mathcal{F}=\{X+ ia_3^\dag a_3\}$ and $\mathcal{G}=\{x,y,ia_3^\dag a_3, i(a_3+a_3^\dag), a_3-a_3^\dag\}$. The third mode operators $\{ia_3^\dag a_3, i(a_3+a_3^\dag), a_3-a_3^\dag\}$ commute with $X,x,y$ and generate a copy of the four-dimensional non-abelian Wigner-Heisenberg algebra of the second kind $\vspan{i,ia_3^\dag a_3, i(a_3+a_3^\dag), a_3-a_3^\dag}\cong\mathfrak{wh}_2$~\cite{Heib:A1:2025}. Hence, one has
    \begin{align*}
        \lie{\mathcal{F}\cup \mathcal{G}}\cong \R^3\oplus\mathfrak{wh}_2,
    \end{align*}
    which is a non-abelian seven-dimensional Lie algebra. Nevertheless, its generator-resolved enlargement remains infinite-dimensional due to the observation discussed above, as it contains the projected pair from the original seed set $\{X,x,y\}$.

\end{example}
\end{tcolorbox}

Example~\ref{exa:pi:g:lie:algebra:discussion:second} illustrates two points. First, when applying the projection to polynomial terms of an initial generating set $\mathcal{G}$, the free-Hamiltonian components should be treated differently: rather than projecting such components into individual skew-hermitian number-operator-type generators inside $\Pi(\mathcal{G})$, they should be absorbed into the initial set of free Hamiltonians $\mathcal{F}$. Second, if one wants the projected generator-resolved criterion to be necessary, and not merely sufficient, an additional non-abelianity assumption on the initial generating set does not suffice in the genuine multimode case. Even a non-abelian polynomial-generated Lie algebra may be finite dimensional even though its generator-resolved projection generates an infinite-dimensional Lie algebra.

Finally, it should be emphasized that the Lie algebra generated by the set $\mathcal{F}\cup\mathcal{G}$ will, in general, be a proper Lie subalgebra of $\lie{\mathcal{F}\cup\Pi(\mathcal{G})}$, and in any case a Lie subalgebra thereof.

\subsection{The case of \texorpdfstring{$n$}{n} linearly independent free Hamiltonians}\label{app:sub:old:setting}

We now want to examine the situation in which the set $\mathcal{F}$ contains $n$ linearly independent free Hamiltonians, as, in this situation, the setting reduces to the framework considered in~\cite{Bruschi:Xuereb:2024}, where one assumes that $\mathcal{F}=\{ia_k^\dag a_k\,:\;k\in\{1,\ldots,n\}\}$. We now demonstrate that Theorem~\ref{main:theorem}, with this restriction, not only provides a broader version of the main theorem of~\cite{Bruschi:Xuereb:2024} (Theorem~54), since generators from $\hat{A}_n^1$ no longer need to be excluded, but also leads to substantially simplified finiteness conditions. Since the free Hamiltonians span the space generated by the $n$ skew-hermitian number operators $ia_k^\dag a_k\in \hat{A}_n^0$, only diagonal generators commute with all of them. Consequently, conditions~\conditionref{cond:finiteness:0} and~\conditionref{cond:finiteness:3} of Theorem~\ref{main:theorem} are automatically satisfied, while conditions~\conditionref{cond:finiteness:2} and~\conditionref{cond:finiteness:4} can be combined into a single index-set condition. In addition, we obtain an explicit encompassing Lie algebra that provides additional structural insight whenever the induced dynamical Lie algebra is finite dimensional.

\begin{corollary}\label{cor:original:setting}
    Let $\mathcal{F}:=\{X^{(\ell)}:=\sum_{k=1}^{n} x^{(\ell)}_k(i a^\dag_k a_k)\}_{\ell\in\mathcal{L}}\subseteq\hat{A}_n^0$ be a non-empty set of free Hamiltonians for some index set $\mathcal{L}\subseteq\Np{}$ such that $\dim(\vspan{\mathcal{F}})=n$.
    For a finite set of generators $\mathcal{G}$, let
    $$\mathcal{G}':=\mathcal{F}\cup\mathcal{G} \,\text{ where }\, \mathcal{G}=\left\{g_{\sigma_p}^{\gamma_p} \text{ for } p \in \mathcal{P} \text{ with } \abs{\mathcal{P}} < \infty,\text{ and } \gamma_p=(\alpha^{(p)},\beta^{(p)})\in\Np{2n}\right\}.$$
  Furthermore, let $\mathfrak{g}:=\langle\mathcal{G}'\rangle_{\mathrm{Lie}}$ denote the Lie algebra generated by the set of operators $\mathcal{G}'$.
    Then, the Lie algebra $\mathfrak{g}$ is finite dimensional if and only if all of the conditions \setcounter{theoremcondition}{0}\conditionmark\label{cond:control:1} $\mathcal{G}^\perp=\emptyset$, and \conditionmark\label{cond:control:2} $\Smax{\neq}{\mathcal{G}^1\cup\mathcal{G}^2\cup\mathcal{G}^\mathrm{om}}\cap\Smax{=}{\mathcal{G}^\mathrm{om}\cup\mathcal{G}^=}=\emptyset$ are observed.
    If $\g$ is finite dimensional, then $\g\subseteq \tilde{\g}$. Recall that in the notation of Definition~\ref{def:symplectic:modes},
    \begin{align*}
        \mathfrak{sp}(S_1)=\vspan*{g_\sigma^{(\iota_p,\iota_q)},g_\sigma^{(\iota_p+\iota_q,0)},g_\sigma^{(2\iota_r,0)},g_+^{\tau_r}+i\,:\,p,q,r\in S_1,\ p<q,\ \sigma\in\{\pm\}},
    \end{align*}
    where $S_1$ is specified below. The structural decomposition of $\tilde{\g}$ is
    \begin{align}
        \tilde{\g}&=\biggl[\biggl(\mathfrak{sp}(S_1)\ltimes\vspan*{g_\sigma^{(\iota_p,0)},g_+^{0}\;:\;\sigma\in\{\pm\},\,p\in S_1}\biggl)\nonumber\\
        &\qquad\qquad\qquad\ltimes\vspan*{g_\sigma^{(\iota_p,0)}a^{\tilde{\gamma}},g_+^{\tilde{\gamma}'}\,:\,\sigma\in\{\pm\},\,p\in S_1,\,\tilde{\gamma}\in\mathcal{M}^=(\mathcal{G}^\mathrm{om}),\,\tilde{\gamma}'\in\mathcal{M}_2^=(\mathcal{G}^\mathrm{om})\setminus\{0\}}\biggr]\nonumber\\
        &\qquad\oplus \vspan*{g_+^{\tau_p}\,:\;p\in S_2,\, \tau_p\notin \mathcal{M}_2^=(\mathcal{G}^\mathrm{om})}\oplus\vspan*{\mathcal{G}_\mathcal{F}^=\setminus\{g_+^{\tilde{\gamma}'}\,:\,\tilde{\gamma}'\in\mathcal{M}_2^=(\mathcal{G}^\mathrm{om})\setminus\{0\}\}},
    \end{align}
    with
    \begin{align*}
        S_1&=\Smax{\neq}{\mathcal{G}^1\cup\mathcal{G}^2\cup\mathcal{G}^\mathrm{om}},\;&\;S_2&=\{1,\ldots,n\}\setminus S_1.
    \end{align*}
    In other words,
    \begin{align}
        \tilde{\g}\cong \left[\left(\mathfrak{sp}(2m_1,\R)\ltimes\mathfrak{h}_{m_1}\right)\ltimes\ttn_{m_1}(\mathcal{M}^=(\mathcal{G}^\mathrm{om}))\right]\oplus\mathfrak{su}(m_2)\oplus\R^{m_3},
    \end{align}
    for suitable $m_1,m_2,m_3\in\Np{}$. Note that if $S_1=\emptyset$, one has $\tilde{\g}=\hat{A}_n^0\oplus\vspan{\mathcal{G}_\mathcal{F}^=}$.
\end{corollary}

This corollary shows that conditions~(ii)-(iv) from Theorem~54 in~\cite{Bruschi:Xuereb:2024} can elegantly be expressed with a single index-set condition, which is much simpler to check compared to computing several commutators and projections as previously necessary.

\begin{proof}
As done before, we prove the two directions independently.

\argpart{Proof of necessary direction} We begin by proving necessity, and therefore assume that $\g$ is finite dimensional. Since $\vspan{\mathcal{F}}$ is $n$-dimensional, one has $ia_k^\dag a_k=\frac{1}{2} g_+^{\tau_k}\in \g$ for all $k\in\{1,\ldots,n\}$. Thus, one may assume that $g_+^{\tau_k}\in \mathcal{G}^0$ for all $k\in \{1,\ldots,n\}$. Condition~\conditionref{cond:finiteness:1} in Theorem~\ref{main:theorem} requires $\mathcal{G}^\perp_\mathrm{co}=\emptyset$. On the other hand, since, for each $k\in\{1,\ldots,n\}$, $ia_k^\dag a_k\in \vspan{\mathcal{F}}$, one must have that $[ia_k^\dag a_k,g_\sigma^\gamma]=0$ for all $g_\sigma^\gamma\in \mathcal{G}^\perp$. It follows from Lemma~\ref{important:combination:diagonal:elements:implies:other:two:mode} that $\x{\iota_k}{\gamma}=0$ for all $k\in\{1,\ldots,n\}$ and all $g_\sigma^\gamma\in \mathcal{G}^\perp$. Hence $\alpha_k=\beta_k$ for all $k\in \{1,\ldots,n\}$, which, by virtue of definition, is prohibited for any generator $g_\sigma^\gamma\in \mathcal{G}^\perp$. Consequently, $\mathcal{G}_\mathcal{F}^\perp=\emptyset$ and $\mathcal{G}_\mathrm{co}^\perp=\mathcal{G}^\perp$, so condition~\conditionref{cond:finiteness:1} from Theorem~\ref{main:theorem} reduces to the requirement $\mathcal{G}^\perp=\emptyset$, i.e., condition~\conditionref{cond:control:1} from the claim above. Furthermore, Lemma~\ref{lemma:diagonal:monomials:commute} implies that $[\mathcal{G}^=,\mathcal{F}]\subseteq\{0\}$ irrespective of the exact generators populating the two sets $\mathcal{G}^=$ and $\mathcal{F}$. Thus, there is no need to relabel $\mathcal{G}^=$ to $\mathcal{G}_\mathcal{F}^=$, as done before, since $\mathcal{G}_\mathrm{co}^==\emptyset$ in any case. Moreover, the exact same argument that yields  $\mathcal{G}_\mathcal{F}^\perp=\emptyset$ also shows that $\mathcal{G}_\mathcal{F}^2=\emptyset$. Therefore $\mathcal{G}^2=\mathcal{G}_\mathrm{co}^2$, while $\mathcal{T}(\mathcal{G}_\mathcal{F}^2)=\mathcal{T}_\mathrm{co}(\mathcal{G}_\mathcal{F}^2)=\mathcal{R}(\mathcal{G}_\mathcal{F}^2)=\emptyset$.

    Condition~\conditionref{cond:finiteness:2} of Theorem~\ref{main:theorem} implies that $\Smax{\neq}{\mathcal{G}^\mathrm{om}\cup \mathcal{G}_\mathrm{co}^2\cup \mathcal{T}_\mathrm{co}(\mathcal{G}_\mathcal{F}^2)\cup\mathcal{G}^1}\subseteq\Smin{0}{\mathcal{G}_\mathcal{F}^{d>2}\cup\mathcal{T}(\mathcal{G}_\mathcal{F}^2)}$, which, in the present setting, reduces to $\Smax{\neq}{\mathcal{G}^\mathrm{om}\cup \mathcal{G}^2\cup \mathcal{G}^1}\subseteq\Smin{0}{\mathcal{G}^=}$. This implies
    \begin{align}\label{eqn:help:cor:n:free:hamiltonians:01}
        \Smax{\neq}{\mathcal{G}^\mathrm{om}\cup \mathcal{G}^2\cup \mathcal{G}^1}\cap\Smax{=}{\mathcal{G}^=}=\emptyset.
    \end{align}
    Indeed, by construction, $\Smin{0}{\mathcal{G}^=}=\{1,\ldots,n\}\setminus(\Smax{\neq}{\mathcal{G}^=}\cup\Smax{=}{\mathcal{G}^=})$. Moreover, by virtue of definition, $\Smax{\neq}{\mathcal{G}^=}=\emptyset$. Hence one obtains the inclusion $\Smax{\neq}{\mathcal{G}^\mathrm{om}\cup \mathcal{G}^2\cup \mathcal{G}^1}\subseteq\{1,\ldots,n\}\setminus\Smax{=}{\mathcal{G}^=}$ which is equivalent to the requirement in~\eqref{eqn:help:cor:n:free:hamiltonians:01}. 
    
    Condition~\conditionref{cond:finiteness:4} of Theorem~\ref{main:theorem} further requires $\Smax{\neq}{\mathcal{G}^\mathrm{om}\cup \mathcal{G}_\mathrm{co}^2\cup \mathcal{T}_\mathrm{co}(\mathcal{G}_\mathcal{F}^2)\cup\mathcal{G}^1}\cap \Smax{=}{\mathcal{G}^\mathrm{om}}=\emptyset$, which here reduces to
    \begin{align}\label{eqn:help:cor:n:free:hamiltonians:02}
        \Smax{\neq}{\mathcal{G}^\mathrm{om}\cup \mathcal{G}^2\cup \mathcal{G}^1}\cap\Smax{=}{\mathcal{G}^\mathrm{om}}=\emptyset.
    \end{align}
    Combining conditions~\eqref{eqn:help:cor:n:free:hamiltonians:01} and~\eqref{eqn:help:cor:n:free:hamiltonians:02} yields, together with Definition~\ref{definition:index:sets:2}, the requirement
    \begin{align}
        \Smax{\neq}{\mathcal{G}^\mathrm{om}\cup \mathcal{G}^2\cup \mathcal{G}^1}\cap\Smax{=}{\mathcal{G}^\mathrm{om}\cup\mathcal{G}^=}=\emptyset,
    \end{align}
    which is precisely condition~\conditionref{cond:control:2} from the statement of the corollary. This proves necessity.

\argpart{Proof of sufficient direction}
    We now show sufficiency. Thus, we suppose that condition~\conditionref{cond:control:1} $\mathcal{G}^\perp=\emptyset$, and condition~\conditionref{cond:control:2} $\Smax{\neq}{\mathcal{G}^\mathrm{om}\cup \mathcal{G}^2\cup \mathcal{G}^1}\cap\Smax{=}{\mathcal{G}^\mathrm{om}\cup\mathcal{G}^=}=\emptyset$ are both observed. Then, due to condition~\conditionref{cond:control:1}, one has $\mathcal{G}'=\mathcal{F}\cup\mathcal{G}^0\cup\mathcal{G}^1\cup\mathcal{G}^2\cup\mathcal{G}^\mathrm{om}\cup\mathcal{G}^=$. By virtue of Lemma~\ref{lemma:diagonal:monomials:commute}, one has $[\mathcal{G}^0\cup\mathcal{F},\mathcal{G}^=]\subseteq\{0\}$. Let now $g_\sigma^\gamma\in\mathcal{G}^1\cup\mathcal{G}^2\cup\mathcal{G}^\mathrm{om}$ and $g_+^{\tilde{\gamma}}\in\mathcal{G}^=$, condition~\conditionref{cond:control:2} then implies that $S^\neq(\gamma)\cap S^=(\tilde{\gamma})=\emptyset$. Henceforth Corollary~\ref{cor:important:theorem:commutators} yields $[g_\sigma^\gamma,g_+^{\tilde{\gamma}}]=0$, and consequently $[\mathcal{G}^1\cup\mathcal{G}^2\cup\mathcal{G}^\mathrm{om},\mathcal{G}^=]\subseteq\{0\}$. %
    Since $\dim(\vspan{\mathcal{F}})=n$, each generator $g_+^{\tau_k}=2ia_k^\dag a_k$ belongs to $\vspan{\mathcal{F}}$. We may therefore adjoin all such number generators to $\mathcal{G}^0$ without altering $\g$ or conditions~\conditionref{cond:control:1} and~\conditionref{cond:control:2}. This allows us to partition the set $\mathcal{G}^0\setminus\{g_+^0\}$ into the disjoint subsets
    \begin{align*}
        \mathcal{G}_\mathrm{c}:=\left\{g_+^{\tau_k}\,:\;k\in\{1,\ldots,n\}\setminus\Smax{\neq}{\mathcal{G}^1\cup\mathcal{G}^2\cup\mathcal{G}^\mathrm{om}}\right\},\qquad\text{and}\qquad \mathcal{G}_\mathrm{nc}:=\left\{g_+^{\tau_k}\,:\;k\in\Smax{\neq}{\mathcal{G}^1\cup\mathcal{G}^2\cup\mathcal{G}^\mathrm{om}}\right\},
    \end{align*}
    where we define, as usual, $\mathcal{G}_\mathrm{c}^0:=\mathcal{G}_\mathrm{c}\cap \hat{A}_n^0$ and $\mathcal{G}_\mathrm{nc}^0:=\mathcal{G}_\mathrm{nc}\cap\hat{A}_n^0$.

    Repeating the exact same argument as before, one obtains $[\mathcal{G}^1\cup\mathcal{G}^2\cup\mathcal{G}^\mathrm{om},\mathcal{G}_\mathrm{c}^0]\subseteq\{0\}$. Moreover, Lemma~\ref{lemma:diagonal:monomials:commute} also gives $[\mathcal{G}_\mathrm{nc}^0\cup\mathcal{F},\mathcal{G}_\mathrm{c}^0]\subseteq\{0\}$. Therefore, Lemma~\ref{lem:two:commuting:subsets:ideals:after:lieification} implies that
    \begin{align*}
        \g=\vspan*{\mathcal{G}^0\cap \vspan{i}}+\lie{\mathcal{G}_\mathrm{c}}+\lie{\mathcal{F}\cup\mathcal{G}_\mathrm{nc}^0\cup\mathcal{G}^1\cup\mathcal{G}^2\cup\mathcal{G}^\mathrm{om}}+\lie{\mathcal{G}^=}.
    \end{align*}
    The two Lie algebras $\lie{\mathcal{G}_\mathrm{c}}$ and $\lie{\mathcal{G}^=}$ are both finite dimensional, because they are generated by commuting elements (Lemma~\ref{lemma:diagonal:monomials:commute}), and because the generating sets $\mathcal{G}_\mathrm{c}^0$ and $\mathcal{G}^=$ respectively are, by assumption, finite.  Finally, the remaining Lie algebra $\lie{\mathcal{F}\cup\mathcal{G}_\mathrm{nc}^0\cup\mathcal{G}^1\cup\mathcal{G}^2\cup\mathcal{G}^\mathrm{om}}$ is finite dimensional, when $\mathcal{G}^1\cup\mathcal{G}^2\cup\mathcal{G}^\mathrm{om}\neq\emptyset$, by virtue of Theorem~\ref{thm:G:0:G:1:G:2:G:Om:iso:schroedinger:sp:tnm:ds:R}, since the support condition~\conditionref{cond:control:2} yields the required optomechanical compatibility conditions. If $\mathcal{G}^1\cup\mathcal{G}^2\cup\mathcal{G}^\mathrm{om}=\emptyset$, this remaining Lie algebra is instead a subalgebra of the finite-dimensional abelian algebra $\hat{A}_n^0$. Hence $\g$ is a vector sum of finite-dimensional Lie algebras and is therefore itself finite dimensional.

    The structural decomposition claimed in the corollary follows directly from Theorem~\ref{main:theorem} and by recalling that $\mathcal{G}_\mathrm{co}^\perp=\mathcal{T}(\mathcal{G}_\mathcal{F}^2)=\mathcal{T}_\mathrm{co}(\mathcal{G}_\mathcal{F}^2)=\mathcal{R}(\mathcal{G}_\mathcal{F}^2)=\emptyset$, $\mathcal{G}_\mathcal{F}^==\mathcal{G}^=$, and $\mathcal{G}_\mathrm{co}^2=\mathcal{G}^2$, while, without loss of generality, $\mathcal{G}^0\setminus\{g_+^0\}=\{g_+^{\tau_k}\,:\,k\in\{1,\ldots,n\}\}$.
    
\end{proof}

\subsection{The maximal-support regime}\label{app:sub:max:support:regime}
We now consider a second specialization of Theorem~\ref{main:theorem} that highlights the limitations of finite-dimensionality when $\Smax{\neq}{\mathcal{G}^1\cup \mathcal{G}_\mathrm{co}^2\cup\mathcal{T}_\mathrm{co}(\mathcal{G}_\mathcal{F}^2)}=\{1,\ldots,n\}$. Since every mode is already contained in the full index support $\{1,\ldots,n\}$, conditions~\conditionref{cond:finiteness:1}, \conditionref{cond:finiteness:2}, and~\conditionref{cond:finiteness:4} of Theorem~\ref{main:theorem} together exclude all generators of degree three or higher. In this maximal-support regime, the encompassing algebra therefore reduces to the full Jacobi algebra $\mathfrak{sp}(2n,\R)\ltimes\mathfrak{h}_n$.

\begin{repcorollary}[Maximal-support Jacobi algebra]{cor:max:s:neq:jacobi:algebra}
    Let $\mathcal{F}:=\{X^{(\ell)}:=\sum_{k=1}^{n} x^{(\ell)}_k(i a^\dag_k a_k)\}_{\ell\in\mathcal{L}}\subseteq\hat{A}_n^0$ be a non-empty set of free Hamiltonians for some index set $\mathcal{L}\subseteq\Np{}$.
    For a finite set of generators $\mathcal{G}$, let
    $$\mathcal{G}':=\mathcal{F}\cup\mathcal{G} \,\text{ where }\, \mathcal{G}=\left\{g_{\sigma_p}^{\gamma_p} \text{ for } p \in \mathcal{P} \text{ with } \abs{\mathcal{P}} < \infty,\text{ and } \gamma_p=(\alpha^{(p)},\beta^{(p)})\in\Np{2n}\right\}.$$
    Assume further that $\Smax{\neq}{\mathcal{G}^1\cup\mathcal{G}_\mathrm{co}^2\cup\mathcal{T}_\mathrm{co}(\mathcal{G}_\mathcal{F}^2)}=\{1,\ldots,n\}$. Then the Lie algebra $\mathfrak{g}:=\lie{\mathcal{G}'}$ is finite dimensional if and only if \setcounter{theoremcondition}{0}\conditionmark\label{cond:max-support:controls}~$\mathcal{G}\subseteq\hat{A}_n^0\oplus\hat{A}_n^1\oplus\hat{A}_n^2$, or, equivalently, if and only if \conditionmark\label{cond:max-support:augmented}~$\mathcal{G}'\subseteq\hat{A}_n^0\oplus\hat{A}_n^1\oplus\hat{A}_n^2$.
    Moreover, if $\g$ is finite dimensional, then $\g\subseteq\hat{A}_n^0\oplus\hat{A}_n^1\oplus\hat{A}_n^2\cong\mathfrak{sp}(2n,\R)\ltimes \mathfrak{h}_n$. The symplectic factor is realized by $\mathfrak{sp}(\{1,\ldots,n\})$ from Definition~\ref{def:symplectic:modes}.
\end{repcorollary}

\begin{proof}
    The claims~\conditionref{cond:max-support:controls} and~\conditionref{cond:max-support:augmented} are equivalent since $\mathcal{G}'=\mathcal{F}\cup\mathcal{G}$ and $\mathcal{F}\subseteq\hat{A}_n^0$. First suppose that $\mathcal{G}'\subseteq\hat{A}_n^0\oplus\hat{A}_n^1\oplus\hat{A}_n^2$. Then $\deg(x)\leq 2$ for all $x\in \mathcal{G}'$. By virtue of Lemma~\ref{lemma:weyl-degree}~\conditionref{cond:weyl-degree:commutator}, the Lie closure of $\mathcal{G}'$ cannot contain elements of degree larger than two. Hence every element $z\in \g=\lie{\mathcal{G}'}$ satisfies $\deg(z)\leq 2$, and therefore $z\in \hat{A}_n^0\oplus\hat{A}_n^1\oplus\hat{A}_n^2$. By virtue of the same argument, $\lie{\hat{A}_n^0\oplus\hat{A}_n^1\oplus\hat{A}_n^2}=\hat{A}_n^0\oplus\hat{A}_n^1\oplus\hat{A}_n^2$. Because $\dim(\hat{A}_n^0\oplus\hat{A}_n^1\oplus\hat{A}_n^2)=2n^2+3n+1<\infty$, it follows that $\g$ is finite dimensional.

    Conversely, suppose that $\g$ is finite dimensional. Then all conditions~\conditionref{cond:finiteness:0}-\conditionref{cond:finiteness:4} of Theorem~\ref{main:theorem} must hold. In addition, by assumption, $\Smax{\neq}{\mathcal{G}^1\cup\mathcal{G}_\mathrm{co}^2\cup\mathcal{T}_\mathrm{co}(\mathcal{G}_\mathcal{F}^2)}=\{1,\ldots,n\}$. We will now show that these conditions force $\mathcal{G}^\perp=\mathcal{G}^==\mathcal{G}^\mathrm{om}=\emptyset$. Indeed, condition~\conditionref{cond:finiteness:1} of Theorem~\ref{main:theorem} yields the requirement $\mathcal{G}_\mathrm{co}^\perp=\emptyset$. Moreover, condition~\conditionref{cond:finiteness:2} of the same theorem implies that $\Smax{\neq}{\mathcal{G}^\mathrm{om}\cup \mathcal{G}_\mathrm{co}^2\cup \mathcal{T}_\mathrm{co}(\mathcal{G}_\mathcal{F}^2)\cup\mathcal{G}^1}\subseteq\Smin{0}{\mathcal{G}_\mathcal{F}^{d>2}\cup\mathcal{T}(\mathcal{G}_\mathcal{F}^2)}$ holds. By the maximal-support assumption, $\{1,\ldots,n\}= \Smax{\neq}{\mathcal{G}^1\cup\mathcal{G}_\mathrm{co}^2\cup\mathcal{T}_\mathrm{co}(\mathcal{G}_\mathcal{F}^2)}\subseteq \Smax{\neq}{\mathcal{G}^\mathrm{om}\cup \mathcal{G}_\mathrm{co}^2\cup \mathcal{T}_\mathrm{co}(\mathcal{G}_\mathcal{F}^2)\cup\mathcal{G}^1}$. Since all these sets are subsets of $\{1,\ldots,n\}$, the previous two inclusions imply that $\Smin{0}{\mathcal{G}_\mathcal{F}^{d>2}\cup\mathcal{T}(\mathcal{G}_\mathcal{F}^2)}=\{1,\ldots,n\}$. By virtue of definition, $\Smin{0}{\mathcal{G}_\mathcal{F}^{d>2}\cup\mathcal{T}(\mathcal{G}_\mathcal{F}^2)}=\{1,\ldots,n\}\setminus(\Smax{\neq}{\mathcal{G}_\mathcal{F}^{d>2}\cup\mathcal{T}(\mathcal{G}_\mathcal{F}^2)}\cup \Smax{=}{\mathcal{G}_\mathcal{F}^{d>2}\cup\mathcal{T}(\mathcal{G}_\mathcal{F}^2)})$. Hence $\Smax{\neq}{\mathcal{G}_\mathcal{F}^{d>2}\cup\mathcal{T}(\mathcal{G}_\mathcal{F}^2)}=\Smax{=}{\mathcal{G}_\mathcal{F}^{d>2}\cup\mathcal{T}(\mathcal{G}_\mathcal{F}^2)}=\emptyset$. It follows that $\mathcal{G}_\mathcal{F}^\perp=\mathcal{G}_\mathcal{F}^==\mathcal{T}(\mathcal{G}_\mathcal{F}^2)=\emptyset$. Condition~\conditionref{cond:finiteness:4} of Theorem~\ref{main:theorem} requires that $\Smax{\neq}{\mathcal{G}^\mathrm{om}\cup \mathcal{G}_\mathrm{co}^2\cup \mathcal{T}_\mathrm{co}(\mathcal{G}_\mathcal{F}^2)\cup\mathcal{G}^1}\cap \Smax{=}{\mathcal{G}^\mathrm{om}}=\emptyset$. By the maximal-support assumption, the first factor is equal to $\{1,\ldots,n\}$. Therefore, $\{1,\ldots,n\}\cap\Smax{=}{\mathcal{G}^\mathrm{om}}=\emptyset$, which implies that $\Smax{=}{\mathcal{G}^\mathrm{om}}=\emptyset$. Since for every generator $g_\sigma^\gamma\in \mathcal{G}^\mathrm{om}$ one has that $S^=(\gamma)\neq\emptyset$, this forces $\mathcal{G}^\mathrm{om}=\emptyset$.
    Therefore, since $\mathcal{G}^\perp=\mathcal{G}_\mathrm{co}^\perp\cup\mathcal{G}_\mathcal{F}^\perp$, and we know from Lemma~\ref{lemma:diagonal:monomials:commute} that $\mathcal{G}_\mathcal{F}^==\mathcal{G}^=$, we conclude that $\mathcal{G}^\perp=\mathcal{G}^==\mathcal{G}^\mathrm{om}=\emptyset$. Consequently,  $\mathcal{G}'\subseteq\hat{A}_n^0\oplus\hat{A}_n^1\oplus\hat{A}_n^2$.
    Finally, Theorem~\ref{main:theorem} also implies that $\g$ is contained in the finite-dimensional Lie algebra
    \begin{align}
        \tilde{\g}&=\mathfrak{sp}(\{1,\ldots,n\})
        \ltimes\vspan*{g_\sigma^{(\iota_p,0)},g_+^{0}\;:\;\sigma\in\{\pm\},\,p\in \{1,\ldots,n\}}\nonumber\\
        &=\hat{A}_n^0\oplus\hat{A}_n^1\oplus\hat{A}_n^2\cong \mathfrak{sp}(2n,\R)\ltimes\mathfrak{h}_n,
    \end{align}
    as claimed.
\end{proof}

\subsection{Single free Hamiltonian and resonances}\label{app:sub:single:free:Hamiltonian}

Finally, we discuss the physically most common specialization of Theorem~\ref{main:theorem}, namely the case in which the set of free Hamiltonians consists of a single term. In many applications~\cite{Schirmer:2002,Wu:Tarn:2006}, one considers a Hamiltonian of the form
\begin{align*}
    iH(t)=iH_0(t)+iH_\mathrm{I}(t),\qquad\text{with}\qquad iH_0(t)=\sum_{k=1}^n\omega_k(ia_k^\dag a_k),
\end{align*}
where all frequencies $\omega_k$ are positive, while $iH_\mathrm{I}(t)$ is an interaction Hamiltonian and hence has no component in $\hat{A}_n^0$. Thus the set of free Hamiltonians is typically of the simple form $\mathcal{F}=\{X\}$, with $X=\sum_{k=1}^{n} x_k(ia_k^\dag a_k)$. This restriction has a direct impact on the finiteness criterion for the induced dynamical Lie algebra $\g$, as, for example, a generator $g_\sigma^\gamma\in\mathcal{G}^\perp$ can occur in a finite-dimensional Lie algebra $\g=\lie{\{X\}\cup\mathcal{G}}$ only if it belongs to $\mathcal{G}_\mathcal{F}^\perp$, i.e., only if it commutes with $X$. By virtue of Lemma~\ref{important:combination:diagonal:elements:implies:other:two:mode}, this condition is equivalent to $\x{\vec{X}}{\gamma}=0$. Thus, in the single-free-Hamiltonian case, a central question is to determine which generators commute with the free Hamiltonian $X$. In Lemma~\ref{lemma:no:om:elements:centralizer:x}, we have already seen that the generators in $\mathcal{G}^1\cup\mathcal{G}^\mathrm{om}$ never commute with a free Hamiltonian. The same argument employed in the corresponding proof shows that any $g_\sigma^\gamma$ with $\alpha\neq0$ and $\beta=0$ also fails to commute with such an $X$. We therefore analyze the constraint
\begin{align}\label{eqn:investigate:ratio:rule}
    \x{\vec{X}}{\gamma}=\sum_{k=1}^n x_k(\alpha_k-\beta_k)=0,
\end{align}
where $\alpha_k,\beta_k\in\Np{}$ and $x_k\in \R_{>0}$
for all $k\in\{1,\ldots,n\}$.
Since $\alpha_k-\beta_k=0$ for all $k\in S^0(\gamma)\cup S^=(\gamma)$, equation~\eqref{eqn:investigate:ratio:rule} is equivalently written as $\sum_{k\in S^\neq(\gamma)} x_k(\alpha_k-\beta_k)=0$. If $S^\neq(\gamma)=\emptyset$ the generator $g_\sigma^\gamma$ commutes according to Lemma~\ref{obvious:lemma:first} with $X$, as then $\x{\vec{X}}{\gamma}=0$. Otherwise, let furthermore ${k}_1:=\min\{ S^\neq(\gamma)\}$ denote the smallest mode index for which $\alpha_k\neq\beta_k$. Dividing by $x_{k_1}>0$, equation~\eqref{eqn:investigate:ratio:rule} becomes
\begin{align*}
    \alpha_{k_1}-\beta_{k_1}=-\sum_{k\in S^\neq(\gamma)\setminus\{{k}_1\}} \frac{x_k}{x_{k_1}}(\alpha_k-\beta_k).
\end{align*}
Because $\gamma>\gamma^\dag$, the first non-zero difference satisfies $\alpha_{k_1}-\beta_{k_1}>0$. Consequently, the right-hand side of the equation above must be a positive integer. Now, for each $k\in S^\neq(\gamma)\setminus\{k_1\}$, define $r_k=\operatorname{sgn}(\beta_k-\alpha_k) x_k/x_{k_1}\in\R^*$ and $n_k=|\alpha_k-\beta_k|\in\N_{>0}$. Then the commutation condition $\x{\vec{X}}{\gamma}=0$ is equivalent to the arithmetic requirement
\begin{align*}
    \sum_{k\in S^\neq(\gamma)\setminus\{{k}_1\}}  r_k n_k= \alpha_{k_1}-\beta_{k_1}.
\end{align*}

This formulation shows explicitly that commutation with a single free Hamiltonian is governed by an integer relation among the frequency ratios $x_k/x_{k_1}$, weighted by the occupation-number imbalance $\alpha_k-\beta_k$.

Let us now consider the two-mode case where $S^\neq(\gamma)=\{k_1,k_2\}$ and $|S^\neq(\gamma)|=2$. Then the condition above reduces to $r_{k_2} n_{k_2}=\alpha_{k_1}-\beta_{k_1}$. If the question is formulated more broadly and instead asks whether such commuting generators exist, the positive integer imbalance may vary. Since $n_{k_2}\in\N_{>0}$, this is possible if and only if $r_{k_2}\in \Q_{>0}$, i.e., $\beta_{k_2}>\alpha_{k_2}$ and $x_{k_2}/ x_{k_1}\in \Q_{>0}$. Thus, in the two-mode case, the existence of a commuting generator $g_\sigma^\gamma$ requires a rational ratio between the two relevant frequencies.

In contrast, if $S^\neq(\gamma)=\{k_1,k_2,k_3\}$ contains three distinct mode indices, then the pairwise frequency ratios need not be rational. For example, take $\gamma=(\iota_{k_1},\iota_{k_2}+\iota_{k_3})$. Then $\x{\vec{X}}{\gamma}=x_{k_1}-x_{k_2}-x_{k_3}$, so the commutation condition is simply $x_{k_1}=x_{k_2}+x_{k_3}$. This condition holds even when the pairwise frequency ratios are irrational. For instance, choosing $x_{k_1}=2$, $x_{k_2}={1}/{\sqrt{2}}$, and $x_{k_3}=(2-{1}/{\sqrt{2}})$ yields $\x{\vec{X}}{\gamma}=0$. In terms of the normalized variables introduced before, this corresponds to $r_{k_2}={1}/{\sqrt{8}}$, $r_{k_3}=(1-{1}/{\sqrt{8}})$, $n_{k_2}=n_{k_3}=1$, and therefore $r_{k_2} n_{k_2}+ r_{k_3} n_{k_3}=1\in \N_{>0}$.

This discussion raises a natural question related to perturbation of the ``resonant'' scenarios. Suppose that the frequency vector $\vec{X}$ is replaced by a nearby vector $\vec{X}'$ such that a previously non-commuting generator $g_\sigma^\gamma$ becomes an element of the centralizer $C_{\hat{A}_n}(X')$ with respect to the modified free Hamiltonian $X'$. In other words assume that $\x{\vec{X}}{\gamma}\neq 0$, whereas $\x{\vec{X}'}{\gamma}=0$ and that $\|\vec{X}-\vec{X}'\|\ll 1$. This implies $g_\sigma^\gamma\in\mathcal{G}_{\mathcal{F}'}$ for $\mathcal{F}'=\{X'\}$. It is then natural to ask what dynamical error is introduced by the replacement $X\mapsto X'$, and how can this error be quantified in terms of the detuning $|\x{\vec{X}-\vec{X}'}{\gamma}|=|\x{\vec{X}}{\gamma}|$? This is precisely the point at which the present finiteness criterion connects to resonance theory and, in particular, to discussions of the validity of the rotating-wave approximation~\cite{Heib:2025:RWA,Richter:2026,Burgarth:2026}. 
In this context, and especially in the two-mode case, Diophantine approximation may provide a useful quantitative tool~\cite{Schmidt:1980}, especially when the relevant frequency ratios are irrational.

Generally, one may encounter situations in which an approximating frequency vector $\vec{X}'$ satisfies an exact resonance condition and induces a finite-dimensional Lie algebra, whereas the original frequency vector $\vec{X}$ does not. This raises the further question of how reliable the corresponding time evolution is when it is obtained by applying the Wei-Norman method to the finite-dimensional Lie algebra associated with the approximating Hamiltonian. A particularly instructive example is provided by spontaneous parametric-down-conversion~\cite{Couteau:2018}. As discussed below, for a special resonant choice of frequencies, the dynamics can be treated within a finite-dimensional Lie algebra and can therefore be approached by the Wei-Norman factorization. For generic detuned frequencies, however, the induced dynamical Lie algebra becomes infinite-dimensional. This example illustrates how the finiteness criteria of Theorem~\ref{main:theorem} are tied to the physical meaning of resonance.

\begin{tcolorbox}[breakable, colback=orange!3!white,colframe=ForestGreen!85!black,title=Example: Resonance in the spontaneous parametric-down-conversion Hamiltonian]

\begin{example}\label{exa:s:p:d:c}
    Spontaneous parametric-down-conversion can be modeled by the effective Hamiltonian
    \begin{align*}
        iH(t)=\omega_1(ia_1^\dag a_1)+\omega_2(ia_2^\dag a_2)+\omega_3(ia_3^\dag a_3)+iu(t) \left(a_1a_2a_3^\dag+a_1^\dag a_2^\dag a_3\right),
    \end{align*}
    see~\cite{Couteau:2018}. Let therefore $\mathcal{F}=\{X:=\sum_{k=1}^3\omega_k(ia_k^\dag a_k)\}$ and $\mathcal{G}=\{g_+^{(\iota_1+\iota_2,\iota_3)}\}$. The induced dynamical Lie algebra is then $\g:=\lie{\mathcal{F}\cup\mathcal{G}}$. By virtue of Theorem~\ref{main:theorem}, finiteness requires the interaction generator to commute with the free Hamiltonian. Equivalently, one must have $\x{\vec{X}}{(\iota_1+\iota_2,\iota_3)}=\omega_1+\omega_2-\omega_3=0$. Thus the finiteness criterion reproduces the familiar resonance condition $\omega_3=\omega_1+\omega_2$, see~\cite{Couteau:2018}. Away from resonance, the same interaction is detuned from the free dynamics and $\g$ is infinite-dimensional.
\end{example}
\end{tcolorbox}

\section{A visual algorithm for deciding finiteness of dynamical Lie algebras}\label{app:algorithm}
Building on the necessary-and-sufficient criteria established in Theorem~\ref{main:theorem}, we now translate these abstract conditions into a concrete, visual, and easy-to-follow algorithm. This graphical procedure decides whether a given finite non-empty set of free Hamiltonians $\mathcal{F}$, together with a finite set of additional generators, induces a finite- or infinite-dimensional Lie algebra, provided that a suitable terminating test for a potential residual algebra is available in the post-processing step. The algorithm is simple in the following sense: it reduces the finiteness conditions to a mode-wise bookkeeping problem. For moderately large numbers of modes $n$, this procedure can be carried out by hand, while for large $n$ it is readily implemented and efficient in code. In this way, the algorithm bridges the gap between the structural theory developed before and practical applications.

As a preparatory step, it is convenient to collect all commutation checks with the free Hamiltonians into a single vector-valued map. To this end, we extend the map $\x{\vec{X}}{\cdot}$ introduced in Definition~\ref{definition:basic:maps} to the following multi-component form:
\begin{align*}
    \vec{\chi}_\mathcal{F}:\Np{2n}\to \R^{m},\;\gamma\mapsto\vec{\chi}_\mathcal{F}(\gamma):=\left(\x{\vec{X}^{(1)}}{\gamma},\ldots,\x{\vec{X}^{(m)}}{\gamma}\right)^{\mathrm{Tp}},
\end{align*}
where $\mathcal{F}=\{X^{(\ell)}\}_{\ell\in\mathcal{L}}\subseteq\hat{A}_n^0$ denotes a finite set of $m:=|\mathcal{L}|<\infty$ free Hamiltonians. This vector encodes, in a compact way, whether a given generator commutes with all free Hamiltonians in $\mathcal{F}$.

\begin{algo}\label{alg:main:alg}
Suppose one is given a finite non-empty set of free Hamiltonians $\mathcal{F}=\{X^{(\ell)}=\sum_{k=1}^nx_k^{(\ell)}(ia_k^\dag a_k)\;:\;\ell\in\mathcal{L}\}$ together with a finite set of generators $\mathcal{G}=\left\{g_{\sigma_p}^{\gamma_p} \text{ for } p \in \mathcal{P} \text{ with } \abs{\mathcal{P}} < \infty,\text{ and } \gamma_p=(\alpha^{(p)},\beta^{(p)})\in\Np{2n}\right\}$.
We proceed with the following three-step algorithm to determine whether $\g:=\lie{\mathcal{F}\cup\mathcal{G}}$ is finite dimensional or infinite-dimensional, provided that a terminating test for a potential residual algebra is available for the post-processing step. {If the preprocessing and visual mode-matching steps complete without a conflict but the post-processing step remains inconclusive, the procedure still separates the Lie algebra $\g$ into a sum of a finite-dimensional Lie algebra $\g_1$ contained in an encompassing algebra of the form described in Theorem~\ref{thm:mt:structural:encompassing:algebra} and a commuting residual Lie algebra $\g_2$ of undetermined dimension. Every element of such a residual Lie algebra commutes with each free Hamiltonian in $\mathcal{F}$ and with every element in $\g_1$. It hence describes a symmetry of the dynamics of the system characterized by $\g_1$.}

\begin{argsteps}
\item\label{step:algorithm:1} \argmarker{Preprocessing.}

Decompose the set $\mathcal{G}$ into the six disjoint subsets $\mathcal{G}^0$, $\mathcal{G}^1$, $\mathcal{G}^2$, $\mathcal{G}^\mathrm{om}$, $\mathcal{G}^=$, and $\mathcal{G}^\perp$, as introduced in Definition~\ref{def:sector:families}. Then:

\begin{argsteps}
    \item\label{step:algorithm:1:1} (Basis reduction of free Hamiltonians). Replace $\mathcal{F}$ by a basis $\mathcal{F}'$ of the real vector space $\vspan{\mathcal{F}}$, chosen such that all basis elements are free Hamiltonians. This replacement does not change the induced dynamical Lie algebra $\lie{\mathcal{F}\cup\mathcal{G}}$, and hence does not affect the finiteness analysis.
    \item\label{step:algorithm:1:2} (Verification of $\mathcal{G}_\mathrm{co}^\perp=\emptyset$). For each $g_\sigma^\gamma\in\mathcal{G}^\perp$, compute the vector $\vec{\chi}_{\mathcal{F}'}(\gamma)$.
    
    If $\vec{\chi}_{\mathcal{F}'}(\gamma)\neq0$ (in the vectorial sense), then $\g$ is infinite-dimensional, and the algorithm terminates.
    However, if, on the other hand, $\vec{\chi}_{\mathcal{F}'}(\gamma)=0$ for all $g_\sigma^\gamma\in\mathcal{G}^\perp$, rename the set $\mathcal{G}^\perp$ as $\mathcal{G}_\mathcal{F}^\perp$, emphasizing that these generators commute with all elements from $\mathcal{F}$, i.e., $\mathcal{G}^\perp\subseteq C_{\hat{A}_n}(\mathcal{F})$. Likewise, rename $\mathcal{G}^=$ as $\mathcal{G}^=_\mathcal{F}$. Here the inclusion $\mathcal{G}^=\subseteq C_{\hat{A}_n}(\mathcal{F})$ follows directly from Proposition~\ref{important:chi:map:proposition} and Lemma~\ref{obvious:lemma:first} (since $\x{\vec{X}}{\tilde{\gamma}}=0$ for all $\tilde{\gamma}\in\N_=^{2n}$). Note that $C_{\hat{A}_n}(\mathcal{F})=C_{\hat{A}_n}(\mathcal{F}')$. 
    \item\label{step:algorithm:1:3} (Splitting $\mathcal{G}^2$). For each $g_\sigma^\gamma\in\mathcal{G}^2$, compute $\vec{\chi}_{\mathcal{F}'}(\gamma)$. Collect those generators $g_\sigma^\gamma$ with $\vec{\chi}_{\mathcal{F}'}(\gamma)=0$ into the set $\mathcal{G}_\mathcal{F}^2$. Collect the remaining generators, i.e., those $g_\sigma^\gamma\in\mathcal{G}^2\setminus\mathcal{G}_\mathcal{F}^2$ with $\vec{\chi}_{\mathcal{F}'}(\gamma)\neq0$, into the set $\mathcal{G}_\mathrm{co}^2$.

\end{argsteps}

\item\label{step:algorithm:2} \argmarker{Visual mode-matching.}

This, the graphical bookkeeping procedure that encodes the compatibility constraints imposed by the conditions~\conditionref{cond:finiteness:2}-\conditionref{cond:finiteness:4} from Theorem~\ref{main:theorem}, is the core of the algorithm. Here, construct a table with $n$ columns (labeled by the mode indices $1,\ldots,n$) and seven rows, labeled (from top to bottom) by the sets $\mathcal{G}^0$, $\mathcal{G}^1$, $\mathcal{G}^2_\mathrm{co}$, $\mathcal{G}^\mathrm{om}$, $\mathcal{G}_\mathcal{F}^=$, $\mathcal{G}_\mathcal{F}^2$, and $\mathcal{G}_\mathcal{F}^\perp$.
The algorithm places colored dots (data) and colors cell backgrounds (constraints). A color conflict signals the presence of an infinite-dimensional subalgebra and thus allows for early termination.
\begin{argsteps}
    \item\label{step:algorithm:2:1} (Processing $\mathcal{G}_\mathcal{F}^\perp$). For each generator  $g_\sigma^\gamma\in\mathcal{G}_\mathcal{F}^\perp$, compute the two sets $S^\neq(\gamma)$ and $S^=(\gamma)$ as introduced in Definition~\ref{definition:index:sets:1}. For every $j\in S^\neq(\gamma)$, place a green dot in the table at position $(\mathcal{G}_\mathcal{F}^\perp,j)$. Subsequently, color the background of the fields $(\mathcal{G}^0,j)$, $(\mathcal{G}^1,j)$, $(\mathcal{G}_\mathrm{co}^2,j)$, $(\mathcal{G}^\mathrm{om},j)$, and $(\mathcal{G}^=_\mathcal{F},j)$ red, the background of the field $(\mathcal{G}_\mathcal{F}^2,j)$ orange, and the background of field $(\mathcal{G}_\mathcal{F}^\perp,j)$ green, whenever these fields are still uncolored (white). If, during this process, a green dot is ever placed on a blue background, the algorithm terminates: the Lie algebra $\g$ is infinite-dimensional.

    Similarly, for every $j\in S^=(\gamma)$, place a blue dot in the table at position $(\mathcal{G}_\mathcal{F}^\perp,j)$. Then color the background of the fields $(\mathcal{G}^1,j)$, $(\mathcal{G}_\mathrm{co}^2,j)$, $(\mathcal{G}^\mathrm{om},j)$, $(\mathcal{G}^=_\mathcal{F},j)$, $(\mathcal{G}_\mathcal{F}^2,j)$, and $(\mathcal{G}_\mathcal{F}^\perp,j)$ blue, whenever they are still white. If, by this process, a blue dot is placed on a field with green background, the algorithm terminates since this implies that the Lie algebra $\g$ is infinite-dimensional.

    \item\label{step:algorithm:2:2} (Processing $\mathcal{G}^1$, $\mathcal{G}_\mathrm{co}^2$, $\mathcal{G}^\mathrm{om}$, $\mathcal{G}_\mathcal{F}^=$). Next, consider the sets $\mathcal{G}^1$, $\mathcal{G}^2_\mathrm{co}$, $\mathcal{G}^\mathrm{om}$, and $\mathcal{G}_\mathcal{F}^=$. For each generator $g_\sigma^\gamma$ belonging to any of these sets, compute the associated sets $S^\neq(\gamma)$ and $S^=(\gamma)$. For every $j\in S^\neq(\gamma)$, place a green dot in the $j$-th column of the row corresponding to the set containing $g_\sigma^\gamma$. If the background of this field is blue or red, the algorithm terminates, since in this case the Lie algebra $\g$ is necessarily infinite-dimensional. Otherwise, color the fields $(\mathcal{G}^1,j)$, $(\mathcal{G}^2_\mathrm{co},j)$, $(\mathcal{G}^\mathrm{om},j)$, $(\mathcal{G}_\mathcal{F}^=,j)$ and $(\mathcal{G}_\mathcal{F}^2,j)$ green, if they are not already green.

    Similarly, for every $j\in S^=(\gamma)$, place a blue dot in the $j$-th column of the corresponding row. If the background of this field is red or green, the algorithm terminates, as this again implies that $\g$ is infinite-dimensional. Otherwise, color the fields $(\mathcal{G}^1,j)$, $(\mathcal{G}^2_\mathrm{co},j)$, $(\mathcal{G}^\mathrm{om},j)$, $(\mathcal{G}_\mathcal{F}^=,j)$ and $(\mathcal{G}_\mathcal{F}^2,j)$ blue, if they are not already blue.

    \item\label{step:algorithm:2:3} (Processing $\mathcal{G}^0$). Next analyze the set $\mathcal{G}^0$. For each generator $g_\sigma^\gamma\in\mathcal{G}^0\setminus\{g_+^{0}=2i\}$ determine the singleton $\{j\}=S^=(\gamma)$. (By virtue of Definition~\ref{definition:vector:spaces:A}, for any non-zero generator $g_\sigma^\gamma\in\hat{A}_n^0\setminus\{g_+^{0}=2i\}$, one has $S^\neq(\gamma)=\emptyset$ and $|S^=(\gamma)|=1$.)
    
    If the field $(\mathcal{G}^0,j)$ is colored red, the algorithm terminates, since the Lie algebra $\g$ is infinite-dimensional. Otherwise, place a blue dot in the field $(\mathcal{G}^0,j)$. In addition, check whether the field $(\mathcal{G}_\mathcal{F}^2,j)$ is still colored white. If so, color this field green. Otherwise leave it unchanged and proceed with the next generator $g_\sigma^\gamma\in\mathcal{G}^0$.

    \item\label{step:algorithm:2:4} (Processing $\mathcal{G}_\mathcal{F}^2$). Finally, consider the set $\mathcal{G}_\mathcal{F}^2$, which consists exclusively of mode-mixing operators of the form $g_\sigma^{(\iota_p,\iota_q)}$ with $p<q$. For each such generator $g_\sigma^\gamma\in\mathcal{G}_\mathcal{F}^2$, one has $S^=(\gamma)=\emptyset$ and $S^\neq(\gamma)=\{p,q\}$. For every generator in $\mathcal{G}_\mathcal{F}^2$, place a green dot in the fields $(\mathcal{G}_\mathcal{F}^2,p)$ and $(\mathcal{G}_\mathcal{F}^2,q)$. If either one of these two fields has a blue background, the algorithm terminates, since  the Lie algebra $\g$ is infinite-dimensional. Otherwise, connect the two dots by a line. If a green dot already exists at one of the two positions but not at the other, connect the newly added dot to the already existing one. If both dots already exist but are not yet connected, add a connection between them.

    After processing all generators in $\mathcal{G}_\mathcal{F}^2$, check whether there exists a pair of connected dots (possibly connected through intermediate dots), such that one dot is on an orange background and the other on a green background. If so, the algorithm terminates, as the Lie algebra $\g$ is infinite-dimensional. Otherwise, proceed to the next step.
\end{argsteps}

At any point, if a dot of a given color is to be placed at a position that already contains a dot of the same color, this placement may be omitted.

At this point, all mode-wise compatibility constraints implied by virtue of Theorem~\ref{main:theorem} have been exhaustively checked.

\item\label{step:algorithm:3} \argmarker{Post-processing.}

In the final step, consider the set $\mathcal{G}_\mathcal{F}^\perp$, together with all generators $g_\sigma^\gamma\in \mathcal{G}_\mathcal{F}^2$ that either resulted in a green dot on an orange background, or are connected (possibly via intermediate dots) to a dot on an orange background. For these generators, investigate whether they generate an infinite-dimensional Lie algebra. This verification can be carried out using, for example, Lemma~\ref{lem:non:com:A:perp:equal:part:and:1:2:om}, Lemma~\ref{lem:g:pm:perp:infinite:dimensional} or Corollary~\ref{cor:lemma:infinite:algbera:A2:A:perp}, depending on the structure of the remaining generators.

\end{argsteps}
\end{algo}

A justification for this algorithm is provided by virtue of Theorem~\ref{thm:justification:for:alg} in the subsequent Subsection~\ref{app:subsec:justifying:the:main:alg}, while a Python-based implementation of this algorithm is provided in~\cite{Heib:2026:DFA:Alg}. We emphasize, however, that the procedure in its present form is not optimized, and that several straightforward modifications can improve its efficiency when the need arises.

\argpart{Refinement I} A particularly simple refinement is to replace the sets $\mathcal{G}^1$, $\mathcal{G}_\mathrm{co}^2$, and $\mathcal{G}^\mathrm{om}$ by the modified sets
\begin{align*}
    \tilde{\mathcal{G}}^1&:=\left\{g_+^{\gamma}\;:\;g_\sigma^\gamma\in\mathcal{G}^1\right\},\;&\;\tilde{\mathcal{G}}^2_\mathrm{co}&:=\left\{g_+^{\gamma}\;:\;g_\sigma^\gamma\in\mathcal{G}_\mathrm{co}^2\right\},\;&\;\tilde{\mathcal{G}}^\mathrm{om}&:=\left\{g_+^{\gamma}\;:\;g_\sigma^\gamma\in\mathcal{G}^\mathrm{om}\right\},
\end{align*}
respectively. This is justified by virtue of Lemma~\ref{obvious:lemma:first}, and Lemma~\ref{lemma:no:om:elements:centralizer:x} together with the defining property of the set $\mathcal{G}_\mathrm{co}^2$: generators $g_\sigma^\gamma$ in $\mathcal{G}^1$, $\mathcal{G}_\mathrm{co}^2$, and $\mathcal{G}^\mathrm{om}$ do not belong to the centralizer $C_{\hat{A}_n}(\mathcal{F})$, and consequently $g_+^\gamma\in \g$ if and only if $g_-^\gamma\in \g$. Therefore, without loss of generality, one may use only the generator $g_+^\gamma$ in the modified set whenever either $g_+^\gamma\in\mathcal{G}^1\cup\mathcal{G}_\mathrm{co}^2\cup\mathcal{G}^\mathrm{om}$ or $g_-^\gamma\in\mathcal{G}^1\cup\mathcal{G}_\mathrm{co}^2\cup\mathcal{G}^\mathrm{om}$. This can also be directly seen from the algorithm, as these elements are only analyzed in Step~\ref{step:algorithm:2:2}, where one computes the index sets $S^=(\gamma)$ and $S^\neq(\gamma)$ for every such generator $g_\sigma^\gamma\in\mathcal{G}^1\cup\mathcal{G}_\mathrm{co}^2\cup\mathcal{G}^\mathrm{om}$. By virtue of Definition~\ref{definition:index:sets:1}, these sets do not depend on the sign label $\sigma$.

\argpart{Refinement II} Another possible refinement is to employ a strategy that chooses a more efficient order in which the elements of $\mathcal{G}^1$, $\mathcal{G}_\mathrm{co}^2$, $\mathcal{G}^\mathrm{om}$, $\mathcal{G}_\mathcal{F}^=$  are processed in Step~\ref{step:algorithm:2:2}. Intuitively, the element $g_+^{\tau_1+\tau_2+\tau_3+\tau_4+\tau_5}=2ia_1^\dag a_1 a_2^\dag a_2 a_3^\dag a_3 a_4^\dag a_4 a_5^\dag a_5$, or the element $g_-^{(\iota_1,0)+\tau_3+\tau_5+\tau_7}=(a_1-a_1^\dag)a_3^\dag a_3 a_5^\dag a_5 a_7^\dag a_7$ is more likely to lead to a violation of the coloring rules than, for example, the element $g_+^{(\iota_2,0)}=i(a_2+a_2^\dag)$ or the element $g_+^{2\tau_3}=2i(a_3^\dag)^2a_3^2$, since the generators with support on more modes typically produce more dots and induce more background coloring.

\begin{figure}[t]
    \centering
    \includegraphics[width=0.75\linewidth]{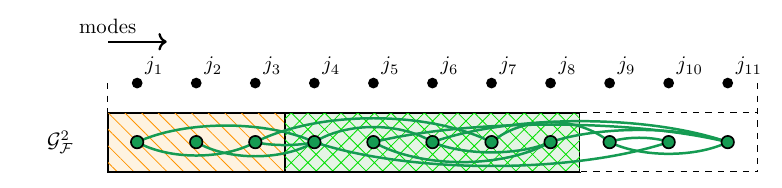}%
    \caption{Sketch of the visually cluttered dot configuration in the row associated with the set $\mathcal{G}_\mathcal{F}^2$. When $\mathcal{G}_\mathcal{F}^2$ contains many generators, the direct connection procedure from Step~\ref{step:algorithm:2:4} yields numerous links between green dots, which can obscure the underlying connectivity structure.}
    \label{fig:example:visual:clutter:alg:simplification}
\end{figure}

\argpart{Refinement III} A final improvement concerns Step~\ref{step:algorithm:2:4}. In this step one considers generators of the form $g_\sigma^{(\iota_p,\iota_q)}$ with $p,q\in\{1,\ldots,n\}$ and $p< q$, and one places green dots at the positions $(\mathcal{G}_\mathcal{F}^2,p)$ and $(\mathcal{G}_\mathcal{F}^2,q)$, connecting them whenever appropriate. If both dots are newly placed, one adds both dots and connects them. If exactly one of the two dots already exists, one places the missing dot and connects the two. If both dots are already present but not yet directly connected, one simply adds the connection. In general, and especially when the set $\mathcal{G}_\mathcal{F}^2$ contains many elements, this procedure leads to substantial visual clutter; see, for example Figure~\ref{fig:example:visual:clutter:alg:simplification}.

A cleaner but equivalent procedure is the following. Given an element $g_\sigma^{(\iota_p,\iota_q)}\in\mathcal{G}_\mathcal{F}^2$ with $p,q\in\{1,\ldots,n\}$ and $p<q$, place green dots at the positions $(\mathcal{G}_\mathcal{F}^2,p)$ and $(\mathcal{G}_\mathcal{F}^2,q)$, if they are not already present. If these two dots are not yet connected, even through intermediate dots, compute the two sets $\mathcal{C}(p)$ and $\mathcal{C}(q)$, which are defined via
\begin{align*}
    \mathcal{C}(k):=\{k\}\cup\bigl\{j\in\{1,\ldots,n\}\,:\,&\;\text{the dot at position }(\mathcal{G}_\mathcal{F}^2,j)\text{ is connected, possibly through} \\
    &\;\text{ intermediate dots, to the dot at position }(\mathcal{G}_\mathcal{F}^2,k)\bigr\}.
\end{align*}
Then choose the pair $(p',q')\in\mathcal{C}(p)\times\mathcal{C}(q)$ that minimizes $|p'-q'|$ and connect the dots in columns $p'$ and $q'$. If multiple such pairs exist, one may choose the pair with the smallest $p'$; if this still does not determine the pair uniquely, one may choose the pair with the smallest $q'$, given the previously determined $p'$. Note that $|p'-q'|>0$ for all $(p',q')\in\mathcal{C}(p)\times\mathcal{C}(q)$, since we assume that the dots at positions $(\mathcal{G}_\mathcal{F}^2,p)$ and $(\mathcal{G}_\mathcal{F}^2,q)$ are not connected, even through intermediate dots.

A direct justification of this modification is already implicit in Step~\ref{step:algorithm:2:4}: the connected-dot structure is employed to identify pairs of green dots in the row associated with the set $\mathcal{G}_\mathcal{F}^2$ such that one lies on an orange background, whereas the other lies on a green background, and the two dots are connected, possibly through intermediate dots. It is therefore clear that the procedure described above does not alter the relevant connectivity information. Since this operational argument is not especially illuminating, we now discuss the same point more conceptually on the level of generators in Example~\ref{exa:alg:simplification}.

\begin{tcolorbox}[breakable, colback=orange!3!white,colframe=ForestGreen!85!black,title=Example: Simplification of the connectivity pattern in Algorithm~\ref{alg:main:alg}]
To make the previous observation more transparent, let us consider a simple example in which two different sets produce the same Lie-algebraic information but yield different levels of visual complexity in the table considered in the second step of Algorithm~\ref{alg:main:alg}.
\begin{example}\label{exa:alg:simplification}
    Consider the case $\mathcal{G}_\mathcal{F}^2=\{g_-^{(\iota_2,\iota_4)},g_-^{(\iota_2,\iota_6)}\}$. This situation produces three green dots in the row associated with the set $\mathcal{G}_\mathcal{F}^2$, namely in columns 2, 4, and 6. Moreover, the dots at positions $(\mathcal{G}_\mathcal{F}^2,2)$ and $(\mathcal{G}_\mathcal{F}^2,4)$ are connected, as are the dots at position $(\mathcal{G}_\mathcal{F}^2,2)$ and $(\mathcal{G}_\mathcal{F}^2,6)$, see the left-hand side of Figure~\ref{fig:exa:improve:alg}. On the other hand, we may compute $[g_-^{(\iota_2,\iota_4)},g_-^{(\iota_2,\iota_6)}]=g_-^{(\iota_4,\iota_6)}$, and $[g_-^{(\iota_4,\iota_6)},g_-^{(\iota_2,\iota_4)}]=g_-^{(\iota_2,\iota_6)}$. This shows that, regardless of whether we start from the set $\mathcal{G}_\mathcal{F}^2=\{g_-^{(\iota_2,\iota_4)},g_-^{(\iota_2,\iota_6)}\}$ or from the set $\tilde{\mathcal{G}}_\mathcal{F}^2=\{g_-^{(\iota_2,\iota_4)},g_-^{(\iota_4,\iota_6)}\}$, we obtain $\{g_-^{(\iota_2,\iota_4)},g_-^{(\iota_4,\iota_6)},g_-^{(\iota_2,\iota_6)}\}\subseteq\g$, so $\mathcal{G}_\mathcal{F}^2$ may be replaced by $\tilde{\mathcal{G}}_\mathcal{F}^2$ without altering the induced dynamical Lie algebra $\g$. Nevertheless, the direct connections are now between the dots at positions $(\mathcal{G}_\mathcal{F}^2,2)$ and $(\mathcal{G}_\mathcal{F}^2,4)$, and between the dots at positions $(\mathcal{G}_\mathcal{F}^2,4)$ and $(\mathcal{G}_\mathcal{F}^2,6)$, see the right-hand side of Figure~\ref{fig:exa:improve:alg}. This representation is visually less cluttered.
    \begin{figure}[H]
        \centering
        \includegraphics[width=0.65\linewidth]{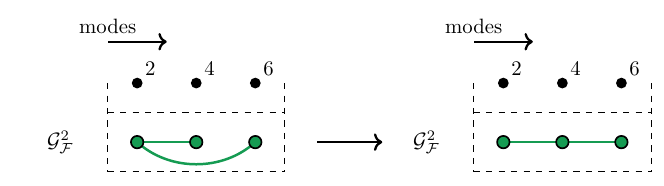}%
        \caption{Sketch of the two connectivity patterns discussed in Example~\ref{exa:alg:simplification}. The left-hand side corresponds to the set $\mathcal{G}_\mathcal{F}^2=\{g_-^{(\iota_2,\iota_4)},g_-^{(\iota_2,\iota_6)}\}$, whereas the right-hand side corresponds to the set $\tilde{\mathcal{G}}_\mathcal{F}^2=\{g_-^{(\iota_2,\iota_4)},g_-^{(\iota_4,\iota_6)}\}$. Both configurations encode the same information, but the right-hand side is visually less cluttered.}
        \label{fig:exa:improve:alg}
    \end{figure}
\end{example}
\end{tcolorbox}

Clearly, analogous strategies can be employed to simplify the connectivity pattern even further.

Finally, we want to discuss which dot-patterns generators from the different classes $\mathcal{G}^0$, $\mathcal{G}^1$, $\mathcal{G}^2$, $\mathcal{G}^\mathrm{om}$, $\mathcal{G}^=$, and $\mathcal{G}^\perp$ can produce. A generator $g_+^\gamma$ from $\mathcal{G}^0$ is either $g_+^0$ or $g_+^{\tau_k}$. The former does not produce any dot, while the latter produces exactly one blue dot in the row associated with the set $\mathcal{G}^0$. A generator from the set $\mathcal{G}^1$ is of the form $g_\sigma^{(\iota_k,0)}$. Thus, it will produce exactly one green dot. Generators $g_\sigma^\gamma$ from $\mathcal{G}^2$ are non-diagonal degree-two operators. Thus, one has either $|S^\neq(\gamma)|=1$, in the case of single-mode-squeezing operators $g_{\sigma}^{(2\iota_k,0)}$ with $k\in\{1,\ldots,n\}$, or $|S^\neq(\gamma)|=2$, in the case of two-mode-squeezing operators $g_\sigma^{(\iota_j+\iota_k,0)}$ or mode-mixing operators $g_\sigma^{(\iota_j,\iota_k)}$ with $j\neq k$ and $j,k\in\{1,\ldots,n\}$. The former case produces exactly one green dot, while the latter produces exactly two green dots. A generator $g_\sigma^\gamma\in \mathcal{G}^\mathrm{om}$ is of the form $g_\sigma^{(\iota_k,0)}a^{\tilde{\gamma}}$ with $|\tilde{\gamma}|\geq 2$. Thus, it will produce exactly one green dot and between one and $n-1$ blue dots, all in columns different from that containing the green dot. Generators from $\mathcal{G}^=$ are diagonal operators of degree at least four. Thus, they will produce at least one, but at most $n$ blue dots. A generator $g_\sigma^\gamma\in \mathcal{G}_\mathcal{F}^\perp$ is non-diagonal and does commute with all free Hamiltonians in $\mathcal{F}$. Thus, by Lemma~\ref{lemma:no:om:elements:centralizer:x}, it will produce at least two green dots. Apart from this restriction, it may produce any combination of green and blue dots at up to $n$ distinct positions.

\subsection{Exemplary application of Algorithm~\ref{alg:main:alg}}\label{app:sub:examples:alg}
In this subsection, we illustrate the use of Algorithm~\ref{alg:main:alg} by means of two representative examples. The first example shows how the algorithm can be applied to verify finite-dimensionality for a concrete Hamiltonian and how additional generators may violate the color-matching rules. The second example highlights the special role of the generators in $\mathcal{G}_\mathcal{F}^2$ and the structure of the post-processing step.

\begin{figure}[htpb]
    \centering
    \includegraphics[width=1\linewidth]{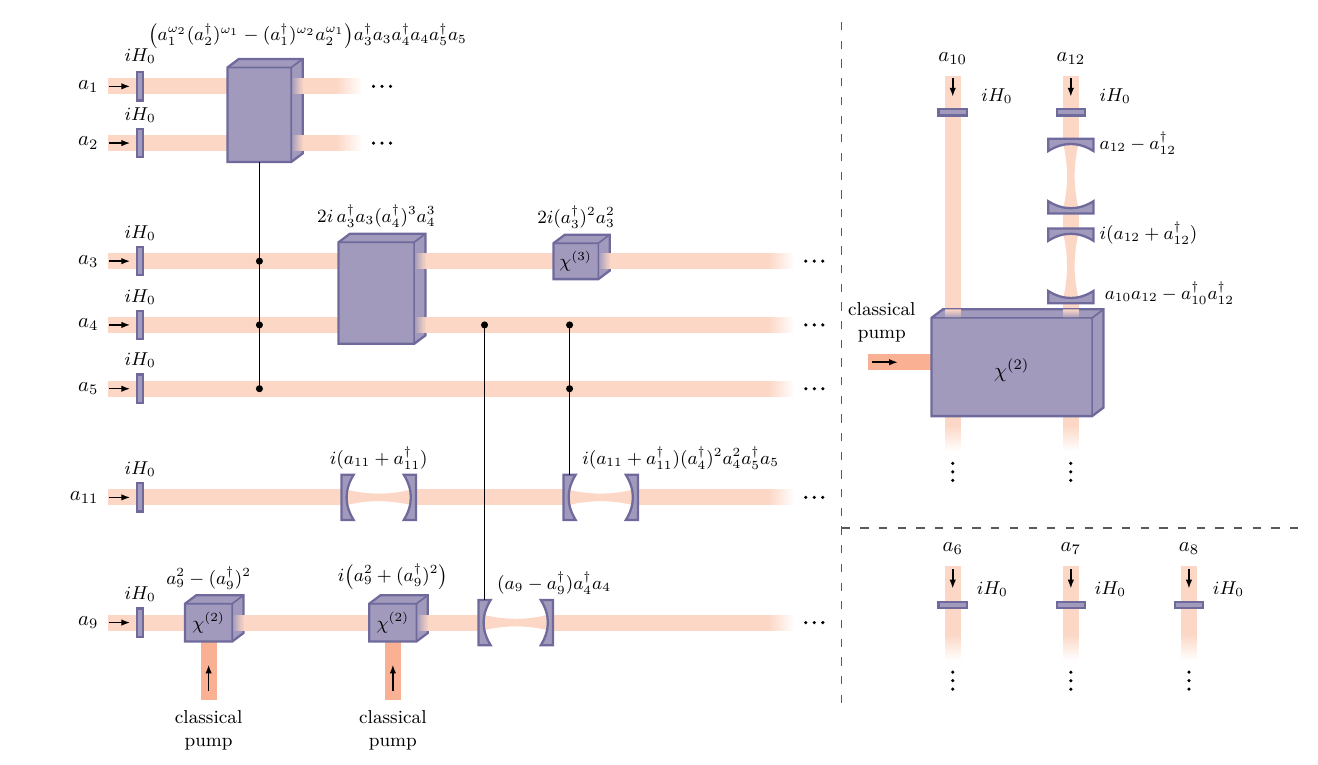}%
    \caption{Illustration of the Hamiltonian $iH_1(t)$ from equation~\eqref{eqn:example:hamiltonian:for:alg} using sketches of optical elements introduced in Figure~\ref{fig:bosonic:sectors}. Here, the free Hamiltonian $iH_0$ is for example represented by wave plates, while degree-one operators such as $i(a_{11}+a_{11}^\dag)$ are shown using cavities which induce displacements. Optomechanical and generalized optomechanical elements such as $(a_9-a_9^\dag)a_4^\dag a_4$ can be seen as displacements on mode $9$ conditioned on the excitation number of the $4$-th mode. Thus, this operator is illustrated by a cavity in the $9$-th mode conditioned on the 4-th mode.}
    \label{fig:alg:example:1:illustration}
\end{figure}

\argpart{\proofcasefont Example 1} Consider the Hamiltonian
\begin{align}\label{eqn:example:hamiltonian:for:alg}
    i{H}_1(t)&=\sum_{j=1}^{12}\omega_j(ia_j^\dag a_j)+iu_{\mathrm{d},1}(t)\left(a_{11}+a_{11}^\dag\right)+u_{\mathrm{d},2}(t)\left(a_{12}-a_{12}^\dag\right)+iu_{\mathrm{d},3}(t)\left(a_{12}+a_{12}^\dag\right)\nonumber\\
    &\qquad+u_\mathrm{sms,1}(t)\left(a_9^2-(a_9^\dag)^2\right)+iu_\mathrm{sms,2}(t)\left(a_9^2+(a_9^\dag)^2\right)+u_\mathrm{tms}(t)\left(a_{10}a_{12}-a_{10}^\dag a_{12}^\dag\right)\nonumber\\
    &\qquad+u_{\mathrm{om},1}(t)\left(a_9-a_9^\dag\right)a_4^\dag a_4  +iu_{\mathrm{om},2}(t)\left(a_{11}+a_{11}^\dag\right)(a_4^\dag)^2a_4^2a_5^\dag a_5+2iu_{\mathrm{Kerr},1}(t)(a_3^\dag)^2a_3^2\nonumber\\
    &\qquad+2iu_{\mathrm{Kerr},2}(t)a_3^\dag a_3(a_4^\dag)^3a_4^3+u_{\perp}(t)\left(a_1^{\omega_2}(a_2^\dag)^{\omega_1}-(a_1^\dag)^{\omega_2} a_2^{\omega_1}\right)a_3^\dag a_3 a_4^\dag a_4 a_5^\dag a_5,
\end{align}
where $\omega_j\in\N_{\geq1}$ are positive frequencies that are pairwise distinct, i.e., $\omega_j=\omega_{j'}$ if and only if $j=j'$. An illustration of the Hamiltonian $iH_1(t)$ can be found in Figure~\ref{fig:alg:example:1:illustration}.

We now observe that we work with the singleton set $\mathcal{F}=\{\sum_{j=1}^{12}\omega_j(ia_j^\dag a_j)\}$ which contains the free Hamiltonian $X_\omega:=\sum_{j=1}^{12}\omega_j(ia_j^\dag a_j)$. Note that $X_\omega$ coincides with the drift term in the present Hamiltonian $i H_1(t)$. Moreover, the sets $\mathcal{G}^K,$ for $K\in\{0,1,2,\mathrm{om},=,\perp\}$, are given by
\begin{align*}
    \mathcal{G}^1=\left\{g_+^{(\iota_{11},0)},g_-^{(\iota_{12},0)},g_+^{(\iota_{12},0)}\right\},\qquad\mathcal{G}^2=\left\{ g_-^{(2\iota_{9},0)}, g_+^{(2\iota_{9},0)},g_-^{(\iota_{10}+\iota_{12},0)}\right\},
\end{align*}
\begin{align*}
    \mathcal{G}^\mathrm{om}=\left\{g_-^{(\iota_9,0)+\tau_4},g_+^{(\iota_{11},0)+\tau(\langle 4,4,5\rangle)}\right\},
\end{align*}
\begin{align*}
    \mathcal{G}^==\left\{g_+^{2\tau_3},g_+^{\tau(\langle3,4,4,4\rangle)}\right\},\qquad\mathcal{G}^\perp=\left\{g_-^{(\omega_2\iota_1,\omega_1\iota_2)+\tau(\langle 3,4,5 \rangle)}\right\},
\end{align*}
while $\mathcal{G}^0=\emptyset$.

\argpart{Preprocessing step} Following Algorithm~\ref{alg:main:alg}, we begin with the preprocessing step. Thus, we first analyze the set $\mathcal{G}^\perp$, since $\mathcal{F}$ is already a basis of the space $\vspan{\mathcal{F}}$. In the present case, this set contains only the single generator $g_-^{(\omega_2\iota_1,\omega_1\iota_2)+\tau(\langle 3,4,5 \rangle)}$. We therefore compute the vector $\vec{\chi}_\mathcal{F}((\omega_2\iota_1,\omega_1\iota_2)+\tau(\langle 3,4,5 \rangle))$, which in this case is a real scalar since $|\mathcal{F}|=1$. One clearly has
\begin{align*}
    \vec{\chi}_\mathcal{F}((\omega_2\iota_1,\omega_1\iota_2)+\tau(\langle 3,4,5 \rangle))=(\x{\vec{\omega}}{(\omega_2\iota_1,\omega_1\iota_2)+\tau(\langle 3,4,5 \rangle)})=(\omega_2\omega_1-\omega_1\omega_2)=0,
\end{align*}
where we introduced the Hamiltonian vector $\vec{\omega}=(\omega_1,\ldots,\omega_n)^\mathrm{Tp}\in\Np{12}$ associated to $X_\omega$. Therefore, $\mathcal{G}_\mathrm{co}^\perp=\emptyset$ while $\mathcal{G}_\mathcal{F}^\perp=\mathcal{G}^\perp=\{g_-^{(\omega_2\iota_1,\omega_1\iota_2)+\tau(\langle 3,4,5 \rangle)}\}$. 

Next, we proceed to the analysis of the set $\mathcal{G}^2$. Computing $\vec{\chi}_\mathcal{F}(\gamma)$ for each $g_\sigma^\gamma\in\mathcal{G}^2$ reveals that none of these values vanishes. Hence, $\mathcal{G}_\mathcal{F}^2=\emptyset$ while $\mathcal{G}_\mathrm{co}^2=\mathcal{G}^2=\{g_-^{(2\iota_{9},0)}, g_+^{(2\iota_{9},0)},g_-^{(\iota_{10}+\iota_{12},0)}\}$. Moreover, employing Lemma~\ref{obvious:lemma:first}, one clearly has $\mathcal{G}^==\mathcal{G}_\mathcal{F}^=$.

\argpart{Visual mode-matching step}  This allows us to proceed with the second step of the algorithm, namely the visual mode-matching part. We therefore prepare a table with twelve columns, since $iH_1(t)\in \hat{A}_{12}$ for all $t\in\R$, and seven rows corresponding to the sets $\mathcal{G}^0$, $\mathcal{G}^1$, $\mathcal{G}^2_\mathrm{co}$, $\mathcal{G}^\mathrm{om}$, $\mathcal{G}_\mathcal{F}^=$, $\mathcal{G}_\mathcal{F}^2$, and $\mathcal{G}_\mathcal{F}^\perp$. Following the prescription of the algorithm, we begin with processing the set $\mathcal{G}_\mathcal{F}^\perp$. Since this set contains only the sole generator $g_-^{(\omega_2\iota_1,\omega_1\iota_2)+\tau(\langle 3,4,5 \rangle)}$, we only need to compute the sets
\begin{align*}
    S^\neq((\omega_2\iota_1,\omega_1\iota_2)+\tau(\langle 3,4,5 \rangle))=\{1,2\},\qquad\text{and}\qquad S^=((\omega_2\iota_1,\omega_1\iota_2)+\tau(\langle 3,4,5 \rangle))=\{3,4,5\}.
\end{align*}
Thus, we place green dots at the positions $(\mathcal{G}_\mathcal{F}^\perp,1)$ and $(\mathcal{G}_\mathcal{F}^\perp,2)$, and blue dots at the positions $(\mathcal{G}_\mathcal{F}^\perp,3)$, $(\mathcal{G}_\mathcal{F}^\perp,4)$, and $(\mathcal{G}_\mathcal{F}^\perp,5)$. We then apply the corresponding coloring rule. That is, we color the backgrounds of the entries in columns 1 and 2 red in the rows corresponding to the sets $\mathcal{G}^0$, $\mathcal{G}^1$, $\mathcal{G}^2_\mathrm{co}$, $\mathcal{G}^\mathrm{om}$, and $\mathcal{G}_\mathcal{F}^=$, while we color the fields $(\mathcal{G}_\mathcal{F}^2,1)$ and $(\mathcal{G}_\mathcal{F}^2,2)$ orange, and the fields $(\mathcal{G}_\mathcal{F}^\perp,1)$ and $(\mathcal{G}_\mathcal{F}^\perp,2)$ green. Similarly, we color all fields in the columns 3,4 and 5, and rows corresponding to the sets $\mathcal{G}^1$, $\mathcal{G}_\mathrm{co}^2$, $\mathcal{G}^\mathrm{om}$, $\mathcal{G}^=_\mathcal{F}$, $\mathcal{G}_\mathcal{F}^2$, and $\mathcal{G}_\mathcal{F}^\perp$, blue.

\begin{figure}[t]
     \centering
     \subfloat[Initial output of Algorithm~\ref{alg:main:alg} for the initial Hamiltonian~\eqref{eqn:example:hamiltonian:for:alg}.\label{fig:algorithm:example:01:01}]{\begin{minipage}[b]{0.475\textwidth}
         \centering
         \includegraphics{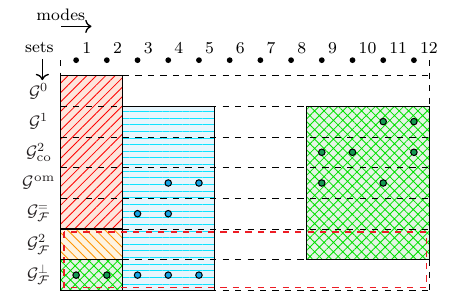}%
     \end{minipage}}
     \hfill
     \subfloat[Typical violations of the color-matching rules caused by additional generators.\label{fig:algorithm:example:01:02}]{\begin{minipage}[b]{0.475\textwidth}
         \centering
         \includegraphics{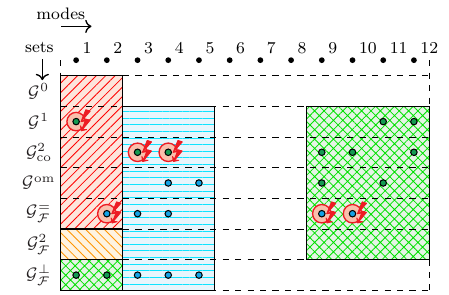}%
     \end{minipage}}\par
     \subfloat[Illustration of the rules for generators in $\mathcal{G}^0$.\label{fig:algorithm:example:01:03}]{\begin{minipage}[b]{0.475\textwidth}
         \centering
         \includegraphics{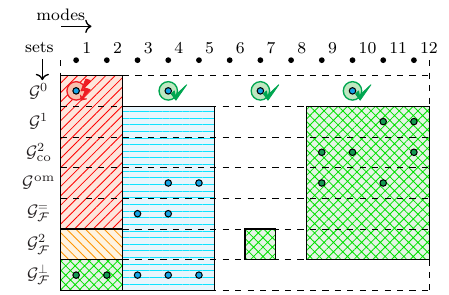}%
     \end{minipage}}
    \caption{Three sketches associated with the first example of analyzing the finiteness of the Lie algebra $\g$ induced by the Hamiltonian~\eqref{eqn:example:hamiltonian:for:alg}.}
    \label{fig:algorithm:example:01}
\end{figure}

In the subsequent Step~\ref{step:algorithm:2:2}, we continue with processing the set $\mathcal{G}^1$, which results in placing green dots at positions $(\mathcal{G}^1,11)$ and $(\mathcal{G}^1,12)$. These do not violate any color-matching rule, as they are placed on white background, respectively. The coloring rule now implies that we must color in the background of the fields in columns 11 and 12, and the rows corresponding to the sets $\mathcal{G}^1$, $\mathcal{G}^2_\mathrm{co}$, $\mathcal{G}^\mathrm{om}$, $\mathcal{G}_\mathcal{F}^=$, and $\mathcal{G}_\mathcal{F}^2$, green. We may now proceed with the remaining elements in the set $\mathcal{G}$ and find that none of the placed dots violates any color-matching rule, as can be seen from the resulting table shown in Figure~\ref{fig:algorithm:example:01:01}.

\argpart{Post-processing step}  This leaves us with the final step, namely the post-processing. Here, one checks whether the generators corresponding to dots in the last two rows, as indicated by the red dashed encircling rectangle in Figure~\ref{fig:algorithm:example:01:01}, generate an infinite-dimensional Lie algebra. In the present situation, this simply corresponds to analyzing the singleton set  $\{g_-^{(\omega_2\iota_1,\omega_1\iota_2)+\tau(\langle 3,4,5 \rangle)}\}$, which clearly generates an abelian and one-dimensional Lie algebra. Thus, we conclude that the Lie algebra $\g:=\lie{\mathcal{F}\cup\mathcal{G}}$ induced by the Hamiltonian $i H_1(t)$ is finite dimensional, and that the Wei-Norman approach is applicable to determine a time evolution of the system governed by $i H_1(t)$ provided the actions of the corresponding unitary operators are well-defined on the states of interest.

Now suppose that Hamiltonian $iH_1(t)$ is only the first part of a total Hamiltonian $iH(t)=iH_1(t)+iH_2(t)$, and that we need to add more generators to the sets $\mathcal{G}^K$, for $K\in\{0,1,2,\mathrm{om},=,\perp\}$. We now list several examples of generators that would lead to violations of the color-matching rules stated above in Algorithm~\ref{alg:main:alg}. The generator $g_+^{(\iota_1,0)}$ would prompt us to place a green dot at position $(\mathcal{G}^1,1)$, which already has a red background. Thus, the resulting Lie algebra $\g$ would be infinite-dimensional. Similarly, the generator $g_+^{2\tau_2}$ would correspond to a blue dot at position $(\mathcal{G}_\mathcal{F}^=,2)$, which also has a red background and would therefore again imply an infinite-dimensional Lie algebra $\g$. Other possible violations of the color-matching rules would arise from either adding the generator $g_+^{\tau_9+\tau_{10}}$ or $g_-^{(\iota_3,\iota_4)}$, since these would correspond, respectively, to at least one blue dot on a green background, or at least one green dot on a blue background. Illustrations of these situations can be found in Figure~\ref{fig:algorithm:example:01:02}.

Let us also briefly mention that generators $g_+^{\tau_j}$ correspond to $2i$ multiples of the number operators $a_j^\dag a_j$ for some mode $j\in\{1,\ldots,12\}$. These operators always contribute exactly one blue dot in the first row and $j$-th column. If we were now to add, for instance, the generator $g_+^{\tau_1}$ to the set of generators of interest $\mathcal{G}$, this would correspond to placing a blue dot at the position $(\mathcal{G}^0,1)$, and therefore on a red background, so the induced dynamical Lie algebra $\g$ would be infinite-dimensional. By contrast, it is admissible to add the elements $g_+^{\tau_4}$, $g_+^{\tau_7}$, or $g_+^{\tau_{10}}$, since they correspond to placing blue dots on white background. In the case of $g_+^{\tau_7}$, this would correspond to placing a dot at the position $(\mathcal{G}^0,7)$, so the field $(\mathcal{G}_\mathcal{F}^2,7)$ must also be colored green, since previously it would still be colored white. An illustration of the resulting table after adding all these dots to the table can be found in Figure~\ref{fig:algorithm:example:01:03}.

\begin{figure}[t]
     \centering
     \subfloat[Initial output of Algorithm~\ref{alg:main:alg} for the initial Hamiltonian~\eqref{eqn:example:hamiltonian:for:alg:2}.\label{fig:algorithm:example:02:01}]{\begin{minipage}[b]{0.475\textwidth}
         \centering
         \includegraphics{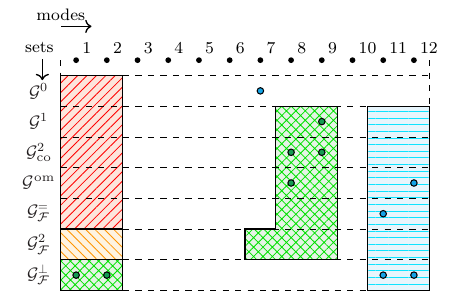}%
     \end{minipage}}
     \hfill
     \subfloat[Violations of the color-matching rules induced by additional generators from $\mathcal{G}_\mathcal{F}^2$.\label{fig:algorithm:example:02:02}]{\begin{minipage}[b]{0.475\textwidth}
         \centering
         \includegraphics{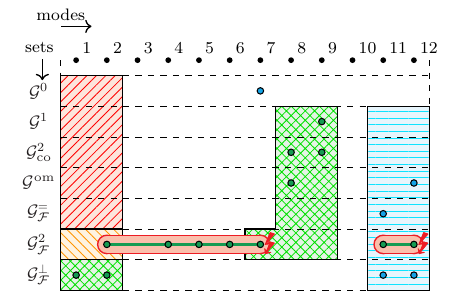}%
     \end{minipage}}\par
     \subfloat[Elements relevant for the post-processing are highlighted.\label{fig:algorithm:example:02:03}]{\begin{minipage}[b]{0.475\textwidth}
         \centering
         \includegraphics{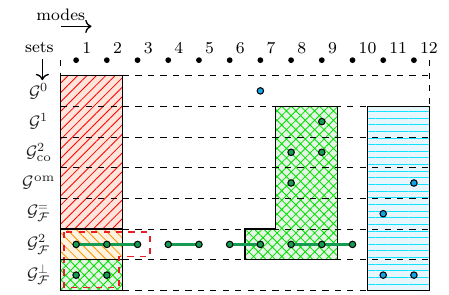}%
     \end{minipage}}
    \caption{Three sketches associated with the second example of analyzing the finiteness of the Lie algebra $\g$ induced by the Hamiltonian~\eqref{eqn:example:hamiltonian:for:alg:2} in panel~(a) and by its two different mode-mixing extensions in panels~(b) and~(c).}
    \label{fig:algorithm:example:02}
\end{figure}

\argpart{\proofcasefont Example 2} We now highlight the rules associated with the generators in $\mathcal{G}_\mathcal{F}^2$. To this end, let us start with the Hamiltonian
\begin{align}\label{eqn:example:hamiltonian:for:alg:2}
    iH_1(t)&=\omega \sum_{j=1}^{12}(ia_j^\dag a_j)+2i u_0(t)a_7^\dag a_7+iu_\mathrm{d}(t)\left(a_9+a_9^\dag\right)+u_\mathrm{tms}(t)\left(a_8a_9-a_8^\dag a_9^\dag\right)+iu_\mathrm{om}(t)\left(a_8+a_8^\dag\right)a_{12}^\dag a_{12}\nonumber\\
    &\qquad+2i u_{\mathrm{Kerr}}(t) (a_{11}^\dag)^2 a_{11}^2+u_\perp(t) \left(a_1^\dag a_1^2 (a_2^\dag)^2 a_2-(a_1^\dag)^2 a_1 a_2^\dag a_2^2\right) a_{11}^\dag a_{11} a_{12}^\dag a_{12},
\end{align}
where $\omega\in\R_{>0}$ is a positive frequency that is the same for all modes.
Thus, all twelve modes under consideration are on resonance. In this special case, every mode-mixing (beam-splitting) operator $g_\sigma^{(\iota_p,\iota_q)}$, with $p<q$, commutes with the free Hamiltonian $X_1:=\omega \sum_{j=1}^{12}(ia_j^\dag a_j)$. We may now carry out the first step of Algorithm~\ref{alg:main:alg} along with Steps~\ref{step:algorithm:2:1},~\ref{step:algorithm:2:2}, and~\ref{step:algorithm:2:3} and obtain the table illustrated in Figure~\ref{fig:algorithm:example:02}.

\begin{figure}[htpb]
    \centering
    \includegraphics[width=1\linewidth]{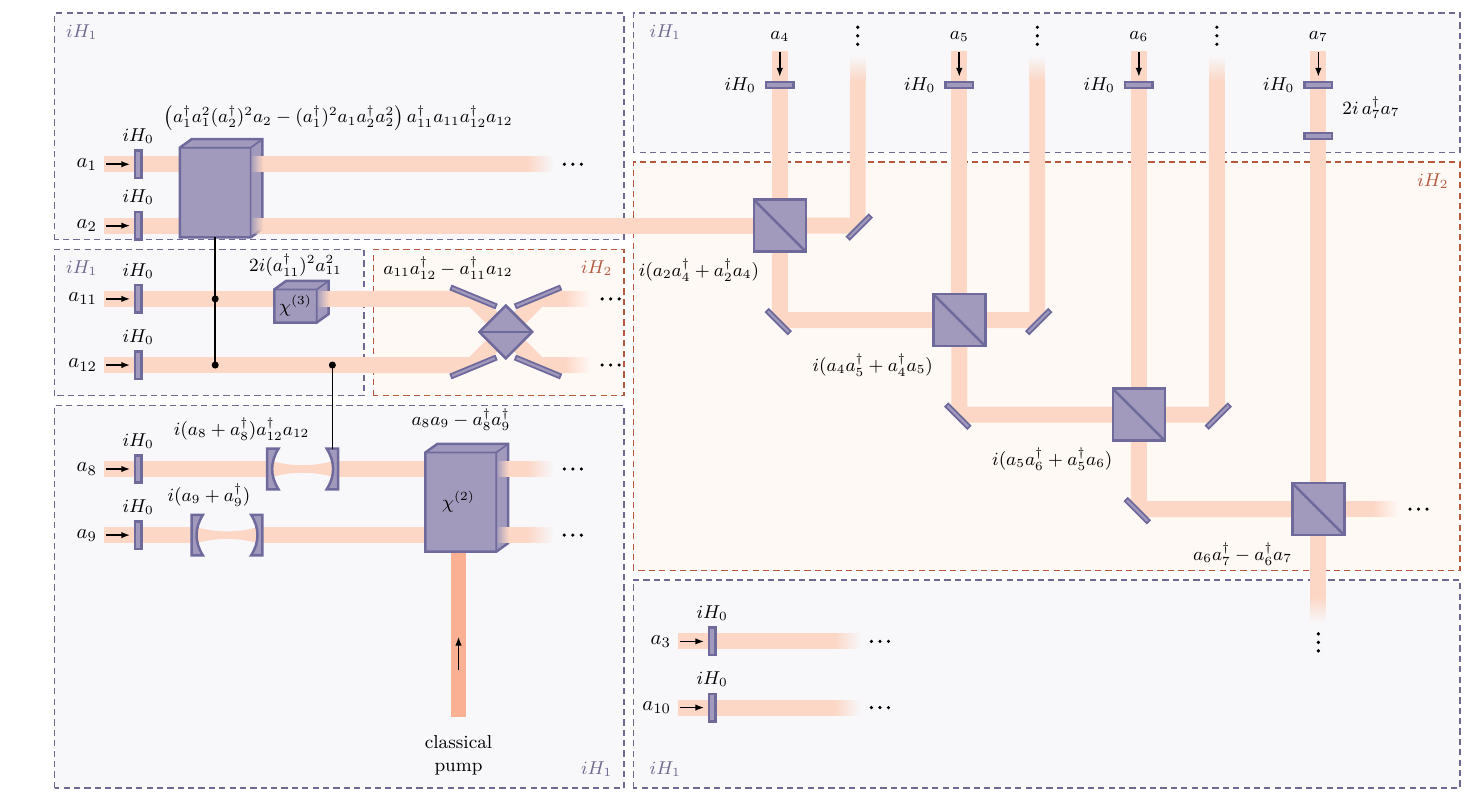}%
    \caption{Illustration of the Hamiltonian $iH(t)$ obtained from the sum of the Hamiltonians $iH_1(t)$ and $iH_2(t)$ displayed in equations~\eqref{eqn:example:hamiltonian:for:alg:2} and~\eqref{eqn:hamiltonian:h:2:first}, respectively. The blue dashed boxes show the contributions from the first Hamiltonian $iH_1(t)$, while the orange dashed boxes indicate operators from the second Hamiltonian $iH_2(t)$.}
    \label{fig:alg:example:2:first:setup}
\end{figure}

However, let us again assume that we are in fact working with a total Hamiltonian $iH(t)=iH_1(t)+iH_2(t)$. Suppose that
\begin{align}\label{eqn:hamiltonian:h:2:first}
    iH_2(t)&=iu_{\mathrm{mm},1}(t)\left(a_2a_4^\dag+a_2^\dag a_4\right)+iu_{\mathrm{mm},2}(t)\left(a_4 a_5^\dag+a_4^\dag a_5\right)+iu_{\mathrm{mm},3}(t)\left(a_5a_6^\dag+a_5^\dag a_6\right)\nonumber\\
    &\qquad+u_{\mathrm{mm},4}(t)\left(a_6a_7^\dag-a_6^\dag a_7\right)+u_{\mathrm{mm},5}(t)\left(a_{11}a_{12}^\dag-a_{11}^\dag a_{12}\right).
\end{align}
An illustration of the corresponding combined Hamiltonian $iH(t)$ can be found in Figure~\ref{fig:alg:example:2:first:setup}.

In this case, one has
\begin{align*}
    \mathcal{G}_\mathcal{F}^2=\left\{g_+^{(\iota_2,\iota_4)},g_+^{(\iota_4,\iota_5)},g_+^{(\iota_5,\iota_6)},g_-^{(\iota_6,\iota_7)},g_-^{(\iota_{11},\iota_{12})}\right\}.
\end{align*}
Let us begin by considering the generator $g_+^{(\iota_2,\iota_4)}$. Here, one has $S^\neq((\iota_2,\iota_4))=\{2,4\}$, while $S^=((\iota_2,\iota_4))=\emptyset$, where the latter must occur for all such generators due to Definition~\ref{definition:vector:spaces:A}. Thus, we place two green dots at the positions $(\mathcal{G}_\mathcal{F}^2,2)$ and $(\mathcal{G}_\mathcal{F}^2,4)$, respectively. Since this is a generator from $\mathcal{G}_\mathcal{F}^2$, these dots must also be connected. Next, we consider the generator $g_+^{(\iota_4,\iota_5)}$. Here, we must place green dots at the positions $(\mathcal{G}_\mathcal{F}^2,4)$ and $(\mathcal{G}_\mathcal{F}^2,5)$. However, there is already a green dot at the position $(\mathcal{G}_\mathcal{F}^2,4)$, so we need only place the second one. We then connect the dots at the positions $(\mathcal{G}_\mathcal{F}^2,4)$ and $(\mathcal{G}_\mathcal{F}^2,5)$, which also establishes, through the existing connection from the dot at position $(\mathcal{G}_\mathcal{F}^2,2)$ with the dot at position $(\mathcal{G}_\mathcal{F}^2,4)$, a connection between the dots at $(\mathcal{G}_\mathcal{F}^2,2)$ and $(\mathcal{G}_\mathcal{F}^2,5)$ through the intermediate dot at position $(\mathcal{G}_\mathcal{F}^2,4)$. Continuing in this way, we obtain the table illustrated in Figure~\ref{fig:algorithm:example:02:02}. However, as indicated there, this results in two separate violations of the color-matching rules: at the positions $(\mathcal{G}_\mathcal{F}^2,11)$ and $(\mathcal{G}_\mathcal{F}^2,12)$, green dots are placed on a blue background. Furthermore, the green dot at position $(\mathcal{G}_\mathcal{F}^2,2)$ is connected (through intermediate dots) to the green dot at position $(\mathcal{G}_\mathcal{F}^2,7)$. The former lies on an orange background, whereas the latter lies on a green background. We therefore conclude that the induced dynamical Lie algebra $\g$ is infinite-dimensional.

\begin{figure}[htpb]
    \centering
    \includegraphics[width=1\linewidth]{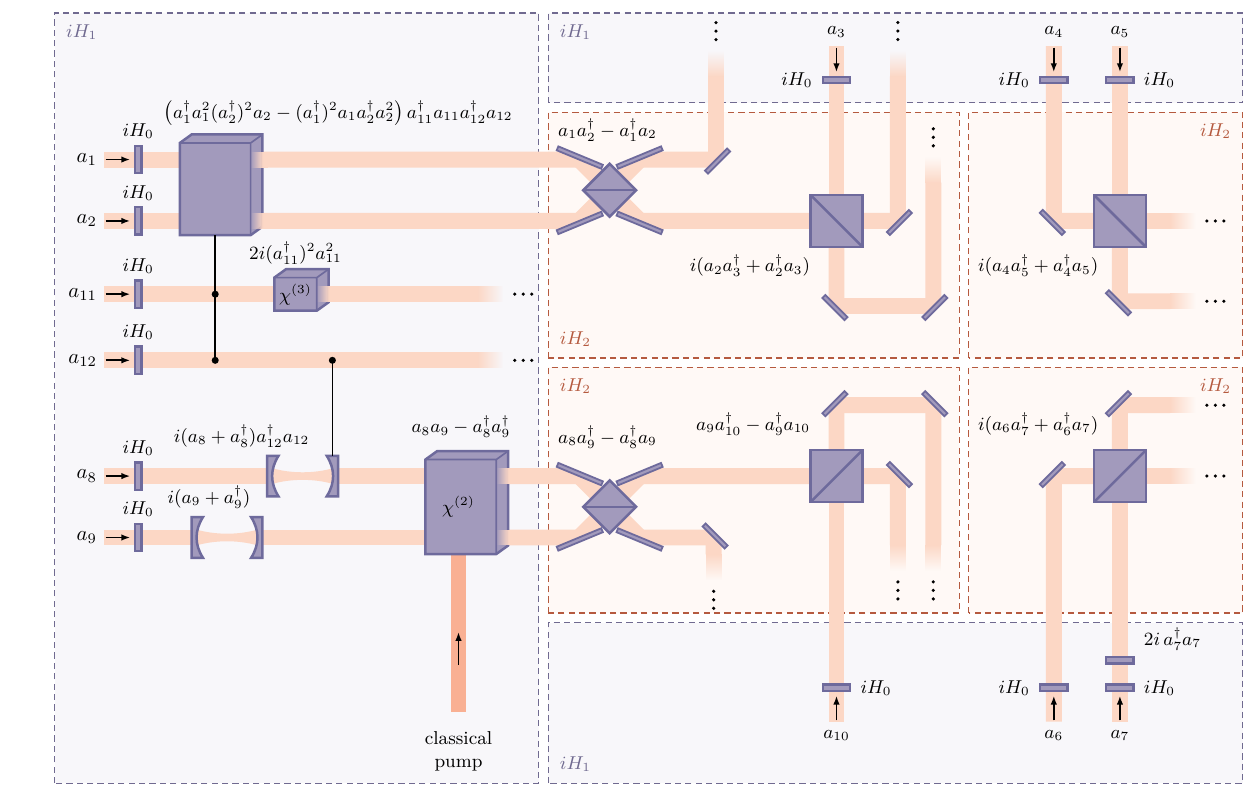}%
    \caption{Illustration of the Hamiltonian $iH(t)$ obtained from the sum of the Hamiltonians $iH_1(t)$ and $iH_2(t)$ displayed in equations~\eqref{eqn:example:hamiltonian:for:alg:2} and~\eqref{eqn:hamiltonian:h:2:second}, respectively. The blue dashed boxes show the contributions from the first Hamiltonian $iH_1(t)$, while the orange dashed boxes indicate operators from the second Hamiltonian $iH_2(t)$.}
    \label{fig:alg:example:2:second:setup}
\end{figure}

Finally, let us assume that we work with the total Hamiltonian $iH(t)=iH_1(t)+iH_2(t)$, where 
\begin{align}\label{eqn:hamiltonian:h:2:second}
    iH_2(t)&=u_{\mathrm{mm},1}(t)\left(a_1a_2^\dag-a_1^\dag a_2\right)+iu_{\mathrm{mm},2}(t)\left(a_2a_3^\dag+a_2^\dag a_3\right)+iu_{\mathrm{mm},3}(t)\left(a_4a_5^\dag+a_4^\dag a_5\right)\nonumber\\
    &\qquad+iu_{\mathrm{mm},4}(t)\left(a_6a_7^\dag+a_6^\dag a_7\right)+u_{\mathrm{mm},5}(t)\left(a_8a_9^\dag-a_8^\dag a_9\right)+u_{\mathrm{mm},6}(t)\left( a_9a_{10}^\dag-a_9^\dag a_{10}\right).
\end{align}
An illustration of the corresponding combined Hamiltonian $iH(t)$ can be found in Figure~\ref{fig:alg:example:2:second:setup}, while the resulting table is illustrated in Figure~\ref{fig:algorithm:example:02:03}. Since no rule violations occur, one must proceed with the post-processing part of Algorithm~\ref{alg:main:alg}. To this end, one must consider the generators corresponding to the dots in the area enclosed by the red dashed line, as prescribed by the algorithm. These are all generators from the set $\mathcal{G}_\mathcal{F}^\perp$, together with all generators from $\mathcal{G}_\mathcal{F}^2$ that correspond to at least one dot that is connected, possibly through intermediate dots, to a dot on an orange background.

Note that the tables produced by Algorithm~\ref{alg:main:alg} make it easy to identify additional generators that can be added to the initial set while preserving the finite-dimensionality of the resulting dynamical Lie algebra, provided that the algorithm has determined that the original Lie closure is finite dimensional. Clearly, one may add any generator whose dots would all be placed on backgrounds that are already colored in the corresponding colors, provided that the preprocessing yields no violation and that the enlarged Lie algebra considered in the post-processing step is finite dimensional. Consider, for example, the table in Figure~\ref{fig:algorithm:example:01:03}. Here, one may add the generator $g_-^{(\iota_{10},0)}a^{\tau_3}\in\mathcal{G}^\mathrm{om}$, as this would produce a green dot at position $(\mathcal{G}^\mathrm{om},10)$ and a blue dot at position $(\mathcal{G}^\mathrm{om},3)$, both of which already have the appropriate background colors.

However, a generator from any row other than $\mathcal{G}_\mathcal{F}^2$ and $\mathcal{G}_\mathcal{F}^\perp$ may also be added if all its dots would be placed on white backgrounds in columns where no dot is placed in the corresponding $\mathcal{G}_\mathcal{F}^2$ field, provided that propagating the corresponding background-color constraints does not produce a conflict. For example, again in the setting of the table in Figure~\ref{fig:algorithm:example:01:03}, one may add the generator $g_+^{(2\iota_6,0)}$, as processing this generator leads to no violation of the conditions checked in Algorithm~\ref{alg:main:alg}. A generator $g_\sigma^\gamma\in\mathcal{G}^\perp$ may likewise be added if it satisfies $\vec{\chi}_{\mathcal{F}'}(\gamma)=0$, so that it belongs to $\mathcal{G}_\mathcal{F}^\perp$, and all its corresponding dots would be placed solely in columns with completely white backgrounds and no dots in the $\mathcal{G}^2_\mathcal{F}$ row. In this case, it commutes with every generator of the original dynamical Lie algebra and therefore contributes at most an additional one-dimensional abelian component. Adding generators from $\mathcal{G}_\mathcal{F}^2$ requires in general more care.

Adding several generators whose dots would initially be placed on white backgrounds requires more care. Indeed, the background colors induced by a specific newly added generator may impose constraints that are violated by another. The generators must therefore be considered simultaneously, and Steps~\ref{step:algorithm:2} and~\ref{step:algorithm:3} of Algorithm~\ref{alg:main:alg} must be repeated for the enlarged generating set.

\subsection{Verifying the validity of the mode-matching algorithm}\label{app:subsec:justifying:the:main:alg}
This subsection justifies the correctness of the visual mode-matching algorithm (Algorithm~\ref{alg:main:alg}) introduced in the main text for deciding whether the dynamical Lie algebra generated by a set of free Hamiltonians and finitely many additional generators is finite dimensional or infinite-dimensional. The emphasis here is on showing that its procedural checks faithfully implement the necessary-and-sufficient conditions established in the main theorem (Theorem~\ref{main:theorem}). More precisely, preprocessing checks condition~\conditionref{cond:finiteness:1}, visual mode-matching checks conditions~\conditionref{cond:finiteness:2}--\conditionref{cond:finiteness:4}, and post-processing completes the verification of condition~\conditionref{cond:finiteness:0}. For reference and ease of implementation, a pseudocode version is provided in the supplementary Subsection~\ref{app:subsection:app:pseudocode}.

\begin{theorem}\label{thm:justification:for:alg}
    Suppose one is given a finite non-empty set of free Hamiltonians $\mathcal{F}=\{X^{(\ell)}=\sum_{k=1}^nx_k^{(\ell)}(ia_k^\dag a_k)\;:\;\ell\in\mathcal{L}\}$ together with a finite set of generators $$\mathcal{G}=\left\{g_{\sigma_p}^{\gamma_p} \text{ for } p \in \mathcal{P} \text{ with } \abs{\mathcal{P}} < \infty,\text{ and } \gamma_p=(\alpha^{(p)},\beta^{(p)})\in\Np{2n}\right\}.$$
    Then Algorithm~\ref{alg:main:alg} correctly decides whether the Lie algebra $\g:=\lie{\mathcal{F}\cup\mathcal{G}}$ is finite dimensional or infinite-dimensional, provided that the post-processing step correctly determines the dimensionality of the potential residual Lie algebra.
\end{theorem}

\begin{proof}
    We prove the correctness of Algorithm~\ref{alg:main:alg} in two parts. In Part~\ref{part:algorithm:violations}, we analyze the possible rule violations by cases and show that each implies infinite-dimensionality of $\g$. In Part~\ref{part:algorithm:no-violations}, we establish a hierarchy of claims showing that, if no rule violation occurs, the conditions of Theorem~\ref{main:theorem} hold and $\g$ is finite dimensional.

    \argdivision{Rule violations imply infinite-dimensionality}\label{part:algorithm:violations} Let us begin with showing that violating any of the conditions appearing in Algorithm~\ref{alg:main:alg} necessarily yields an infinite-dimensional Lie algebra. To do so, we proceed chronologically through the algorithm and analyze, one by one, all instances in which a rule violation may occur. Thus, let $\mathcal{F}:=\{X^{(\ell)}:=\sum_{k=1}^n x^{(\ell)}_k(i a^\dag_k a_k)\}_{\ell\in\mathcal{L}}\subseteq\hat{A}_n^0$ be a non-empty set of free Hamiltonians, indexed by some index set $\mathcal{L}\subseteq\Np{}$, and let
    \begin{equation*}
        \mathcal{G}':=\mathcal{F}\cup\mathcal{G}\quad\text{with}\quad\mathcal{G}=\left\{g_{\sigma_p}^{\gamma_p} \text{ for } p \in \mathcal{P} \text{ with } \abs{\mathcal{P}} < \infty,\text{ and } \gamma_p=(\alpha^{(p)},\beta^{(p)})\in\Np{2n}\right\},
    \end{equation*}
    where $\mathcal{G}$ is a finite set of generators. 
    We first remark that replacing the set $\mathcal{F}$ by a basis $\mathcal{F}'$ of the vector space $\vspan{\mathcal{F}}$ does, by virtue of Theorem~\ref{main:theorem},
    not change the Lie algebra $\g:=\lie{\mathcal{G}'}$, since $C_{\hat{A}_n}(\mathcal{F})= C_{\hat{A}_n}(\mathcal{F}')$. Indeed, let $x\in C_{\hat{A}_n}(\mathcal{S})$ for some set $\mathcal{S}=\{e_p\}_{p\in\mathcal{P}}\subseteq\hat{A}_n$. Then $[x,e_p]=0$ for all $p\in \mathcal{P}$. Consequently, $[x,e]=0$ for all $e\in\vspan{\mathcal{S}}$. Conversely, let $x\in C_{\hat{A}_n}(\vspan{\mathcal{S}})$, then $[x,e]=0$ for all $e\in \vspan{\mathcal{S}}$. In particular, $[x,e_p]=0$ for all $p\in\mathcal{P}$. Hence, $x\in C_{\hat{A}_n}({\mathcal{S}})$, and therefore $C_{\hat{A}_n}(\mathcal{F})=C_{\hat{A}_n}(\vspan{\mathcal{F}})=C_{\hat{A}_n}(\vspan{\mathcal{F}'})=C_{\hat{A}_n}(\mathcal{F}')$. Hence, for the remainder of the proof, we may assume for simplicity and without loss of generality, $\mathcal{F}$ itself is already a basis. In particular, we may interchange $\mathcal{F}$ and $\mathcal{F}'$ whenever convenient.
    
    The first possible violation occurs in the preprocessing Step~\ref{step:algorithm:1:2}, namely when, for some generator $g_\sigma^\gamma\in\mathcal{G}^\perp$ the condition $\vec{\chi}_\mathcal{F}(\gamma)=0$ fails. In this case, it follows that there exists a free Hamiltonian $X\in\mathcal{F}$ such that $\x{\vec{X}}{\gamma}\neq0$. Lemma~\ref{important:combination:diagonal:elements:implies:other:two:mode} therefore implies that $[g_{\sigma}^{\gamma},X]\neq0$. Hence $g_\sigma^\gamma\in \mathcal{G}_\mathrm{co}^\perp$, and condition~\conditionref{cond:finiteness:1} from Theorem~\ref{main:theorem} is violated. It follows immediately that resulting Lie algebra $\g$ is infinite-dimensional. Conversely, every generator $g_\sigma^\gamma\in\mathcal{G}^\perp$ satisfying $\vec{\chi}_\mathcal{F'}(\gamma)=0$ belongs to the set $\mathcal{G}_\mathcal{F}^\perp$, exactly by virtue of the same reasoning and as claimed by the algorithm. By virtue of the same argument, one verifies that Steps~\ref{step:algorithm:1:2} and~\ref{step:algorithm:1:3} also compute the sets $\mathcal{G}_\mathcal{F}^=$, $\mathcal{G}_\mathcal{F}^2$, and $\mathcal{G}_\mathrm{co}^2$ correctly.

    We now turn to the visual mode-matching step of the algorithm, where one prepares a table with $n$ columns and seven rows, which are indexed by the mode indices $j\in\{1,\ldots,n\}$ and the seven sets $\mathcal{G}^0$, $\mathcal{G}^1$, $\mathcal{G}_\mathrm{co}^2$, $\mathcal{G}^\mathrm{om}$, $\mathcal{G}_\mathcal{F}^=$, $\mathcal{G}_\mathcal{F}^2$, and $\mathcal{G}_\mathcal{F}^\perp$, respectively. In Step~\ref{step:algorithm:2:1}, the algorithm begins by placing dots and coloring the corresponding table entries according to the sets $S^\neq(\gamma)$ and $S^=(\gamma)$ for each generator $g_\sigma^\gamma\in\mathcal{G}_\mathcal{F}^\perp$. The first possible violation at this stage occurs when a green dot is placed in the row $\mathcal{G}_\mathcal{F}^\perp$ on a blue background.
    Before analyzing this case, it is useful to recognize that, for a fixed generator $g_{\sigma'}^{\gamma'}$, the placement  of the corresponding dots cannot itself create two differently colored dots at the same position. Indeed, this is ruled out by virtue of Definition~\ref{definition:index:sets:1}, since the sets $S^\neq(\gamma')$ and $S^=(\gamma')$ are disjoint. Therefore, the previously described color conflict can only arise from the interaction of two generators. More precisely, such a situation occurs only if there exist generators $g_{\sigma'}^{\gamma'}$ and $g_{\hat{\sigma}}^{\hat{\gamma}}$ with $S^\neq(\gamma')\cap S^=(\hat{\gamma})\neq \emptyset$. Thus, Corollary~\ref{cor:important:theorem:commutators} implies that the corresponding generators do not commute. Hence, by virtue of Lemma~\ref{lem:non:com:A:perp:equal:part:and:1:2:om}, the induced dynamical Lie algebra $\g$ must be infinite-dimensional, as it contains the infinite-dimensional Lie subalgebra $\lie{\{g_{\sigma'}^{\gamma'},g_{\hat{\sigma}}^{\hat{\gamma}}\}}$. Exactly the same reasoning applies if, in Step~\ref{step:algorithm:2:1}, a blue dot is placed on a green background. In either case, the occurrence of the color conflict forces the dynamical Lie algebra $\g$ to be infinite-dimensional.
    
    We next consider Step~\ref{step:algorithm:2:2} of the algorithm, in which the sets $\mathcal{G}^1,\mathcal{G}^2_\mathrm{co},\mathcal{G}^\mathrm{om}$, and $\mathcal{G}_\mathcal{F}^=$ are processed. At this point, it is again important to recall that Lemma~\ref{lemma:no:om:elements:centralizer:x} yields the inclusion $\mathcal{G}^1\cup\mathcal{G}^\mathrm{om}\subseteq\mathcal{G}_\mathrm{co}$. The possible rule violations in this step are of three types: placing any colored dot on a red background, placing a blue dot on a green background, or placing a green dot on a blue background. Let us analyze these cases separately.
    \begin{argcases}
        \item\label{case:algorithm-colors:1} \textbf{A colored dot is placed on a red background.} This implies that there exists a generator $g_\sigma^\gamma\in \mathcal{G}^1\cup\mathcal{G}_\mathrm{co}^2\cup\mathcal{G}^\mathrm{om}\cup\mathcal{G}_\mathcal{F}^=$ and a generator $g_{\hat{\sigma}}^{\hat{\gamma}}\in \mathcal{G}_\mathcal{F}^\perp$ such that either $S^\neq(\gamma)\cap S^\neq(\hat{\gamma})\neq\emptyset$ or $S^=(\gamma)\cap S^\neq(\hat{\gamma})\neq\emptyset$. We subdivide this into the following subcases:
        \begin{argcases}
            \item\label{case:algorithm-red:1} $\boldsymbol{g_\sigma^\gamma\in\mathcal{G}^1}$\textbf{.} By virtue of Definition~\ref{definition:vector:spaces:A}, one always has $S^=(\gamma)=\emptyset$. Hence the only possible conflict occurs if $S^\neq(\gamma)\cap S^\neq(\hat{\gamma})\neq\emptyset$. This is precisely a violation of condition~\conditionref{cond:finiteness:2} in Theorem~\ref{main:theorem}. Therefore, the induced dynamical Lie algebra $\g$ must be infinite-dimensional.
            \item\label{case:algorithm-red:2} $\boldsymbol{g_\sigma^\gamma\in\mathcal{G}_\mathrm{co}^2}$\textbf{.} Similar to the previous situation, Definition~\ref{definition:vector:spaces:A} implies $S^=(\gamma)=\emptyset$, so again $S^\neq(\gamma)\cap S^\neq(\hat{\gamma})\neq\emptyset$. Corollary~\ref{cor:centralizer:cond:important:theorem:commutators} then yields $[g_\sigma^\gamma,g_{\hat{\sigma}}^{\hat{\gamma}}]\neq0$. Consequently,  Theorem~\ref{thm:infinite:dimensional:G:F:d:greater:2:G:co} shows that $\g$ is infinite-dimensional, since it contains the infinite-dimensional Lie subalgebra $\lie{\mathcal{F}\cup\{g_\sigma^\gamma,g_{\hat{\sigma}}^{\hat{\gamma}}\}}$.
            \item\label{case:algorithm-red:3} $\boldsymbol{g_\sigma^\gamma\in \mathcal{G}^\mathrm{om}}$\textbf{.} In  this case, Corollary~\ref{cor:cor:important:theorem:commutators} implies that $[g_\sigma^\gamma,g_{\hat{\sigma}}^{\hat{\gamma}}]\neq 0$. It follows therefore from Lemma~\ref{lemma:infinite:algbera:Aom:A:perp} that $\g$ is infinite-dimensional, as it contains the infinite-dimensional Lie subalgebra $\lie{\mathcal{F}\cup\{g_\sigma^\gamma,g_{\hat{\sigma}}^{\hat{\gamma}}\}}$.
            \item\label{case:algorithm-red:4} $\boldsymbol{g_\sigma^\gamma\in\mathcal{G}_\mathcal{F}^=}$. Here the relevant conflict must be $S^=(\gamma)\cap S^\neq(\hat{\gamma})\neq\emptyset$, since, by virtue of Definition~\ref{definition:vector:spaces:A}, $S^\neq(\gamma)=\emptyset$. Corollary~\ref{cor:cor:important:theorem:commutators} then gives $[g_\sigma^\gamma,g_{\hat{\sigma}}^{\hat{\gamma}}]\neq 0$. In turn, Lemma~\ref{lem:non:com:A:equal:and:1:2:om} implies that $\g$ must be infinite-dimensional, since it contains the infinite-dimensional Lie subalgebra $\lie{\{g_\sigma^\gamma,g_{\hat{\sigma}}^{\hat{\gamma}}\}}$.
        \end{argcases}
        \item\label{case:algorithm-colors:2} \textbf{A green dot is placed on a blue background.} This implies that there exist two generators $g_\sigma^\gamma\in \mathcal{G}$ and $g_{\hat{\sigma}}^{\hat{\gamma}}\in \mathcal{G}$ such that $S^\neq(\gamma)\cap S^=(\hat{\gamma})\neq\emptyset$. Hence, individually, $S^\neq(\gamma)\neq\emptyset$ and $S^=(\hat{\gamma})\neq\emptyset$.  Using Definitions~\ref{definition:vector:spaces:A} and~\ref{definition:index:sets:1}, together with the facts that in Step~\ref{step:algorithm:2:2} the green dot must arise from a generator in one of the sets $\mathcal{G}^1$, $\mathcal{G}_\mathrm{co}^2$, $\mathcal{G}^\mathrm{om}$, or $\mathcal{G}_\mathcal{F}^=$, and the blue background must arise from a generator in one  of the sets $\mathcal{G}^1$, $\mathcal{G}_\mathrm{co}^2$, $\mathcal{G}^\mathrm{om}$, $\mathcal{G}_\mathcal{F}^=$, or $\mathcal{G}_\mathcal{F}^\perp$, we conclude that $g_\sigma^\gamma\in \mathcal{G}^1\cup\mathcal{G}_\mathrm{co}^2\cup \mathcal{G}^\mathrm{om}$, and $g_{\hat{\sigma}}^{\hat{\gamma}}\in\mathcal{G}^\mathrm{om}\cup\mathcal{G}_\mathcal{F}^=\cup\mathcal{G}_\mathcal{F}^\perp$. If $g_{\hat{\sigma}}^{\hat{\gamma}}\in\mathcal{G}_\mathcal{F}^\perp\cup\mathcal{G}_\mathcal{F}^=$, then Corollary~\ref{cor:centralizer:cond:important:theorem:commutators} yields $[g_\sigma^\gamma, g_{\hat{\sigma}}^{\hat{\gamma}}]\neq0$. Therefore, by virtue of Theorem~\ref{thm:infinite:dimensional:G:F:d:greater:2:G:co}, $\g$ must be infinite-dimensional, as it contains the infinite-dimensional subalgebra $\lie{\mathcal{F}\cup\{g_\sigma^\gamma,g_{\hat{\sigma}}^{\hat{\gamma}}\}}$.
        It remains to consider the case $g_{\hat{\sigma}}^{\hat{\gamma}}\in\mathcal{G}^\mathrm{om}$, with $g_\sigma^\gamma\in\mathcal{G}^1\cup\mathcal{G}^2_\mathrm{co}\cup\mathcal{G}^\mathrm{om}$. This situation leads to a violation of condition~\conditionref{cond:finiteness:4} from Theorem~\ref{main:theorem}, and therefore it implies that $\g$ is an infinite-dimensional Lie algebra.
        \item\label{case:algorithm-colors:3} \textbf{A blue dot is placed on a green background.} As before, this implies that there exist two generators $g_\sigma^\gamma,g_{\hat{\sigma}}^{\hat{\gamma}}\in\mathcal{G}$ such that $S^=(\gamma)\cap S^\neq(\hat{\gamma})\neq\emptyset$. Therefore, in particular, $S^=(\gamma)\neq\emptyset$ and $S^\neq(\hat{\gamma})\neq\emptyset$. Employing Definitions~\ref{definition:vector:spaces:A} and~\ref{definition:index:sets:1}, together with the facts that in Step~\ref{step:algorithm:2:2} the blue dot must arise from a generator in one of the sets $\mathcal{G}^1$, $\mathcal{G}_\mathrm{co}^2$, $\mathcal{G}^\mathrm{om}$, or $\mathcal{G}_\mathcal{F}^=$, while the green background must arise from a generator in the same sets, we conclude that $g_\sigma^\gamma\in \mathcal{G}^\mathrm{om}\cup\mathcal{G}_\mathcal{F}^=$, while $g_{\hat{\sigma}}^{\hat{\gamma}}\in\mathcal{G}^1\cup\mathcal{G}_\mathrm{co}^2\cup\mathcal{G}^\mathrm{om}$. First, suppose that $g_\sigma^\gamma\in\mathcal{G}_\mathcal{F}^=$. Then Corollary~\ref{cor:cor:important:theorem:commutators} implies that $[g_\sigma^\gamma, g_{\hat{\sigma}}^{\hat{\gamma}}]\neq0$. Lemma~\ref{lem:non:com:A:equal:and:1:2:om} therefore yields that $\g$ is infinite-dimensional, since it contains the infinite-dimensional Lie subalgebra $\lie{g_\sigma^\gamma,g_{\hat{\sigma}}^{\hat{\gamma}}}$.
        It remains to consider the case $g_{\sigma}^{\gamma}\in\mathcal{G}^\mathrm{om}$ and $g_{\hat{\sigma}}^{\hat{\gamma}}\in\mathcal{G}^1\cup\mathcal{G}^2_\mathrm{co}\cup\mathcal{G}^\mathrm{om}$. Here, the condition $S^=(\gamma)\cap S^\neq(\hat{\gamma})\neq\emptyset$ yields a direct violation of condition~\conditionref{cond:finiteness:4} from Theorem~\ref{main:theorem}, and therefore forces $\g$ to be an infinite-dimensional Lie algebra.
    \end{argcases}
    This exhausts all possible violations arising in Step~\ref{step:algorithm:2:2}, and we may now continue with Step~\ref{step:algorithm:2:3}, where we analyze the set $\mathcal{G}^0$. More precisely, we consider the set $\mathcal{G}^0\setminus \{g_+^0=2i\}$, since $i$ belongs trivially to the center $\mathcal{Z}(\hat{A}_n)$ and therefore commutes with every element of $\g$. By definition, for any $g_\sigma^\gamma\in \mathcal{G}^0\setminus \{g_+^0\}$, one has $S^\neq(\gamma)=\emptyset$ and $S^=(\gamma)=\{j\}$ for exactly one $j\in\{1,\ldots,n\}$. The only violation that can occur in this step is that a blue dot is placed in a field with a red background. This implies that there exists a generator $g_\sigma^\gamma\in \mathcal{G}^0\setminus \{g_+^0\}$ and a generator $g_{\hat{\sigma}}^{\hat{\gamma}}\in\mathcal{G}_\mathcal{F}^\perp$ such that $S^=(\gamma)\cap S^\neq(\hat{\gamma})\neq \emptyset$. Corollary~\ref{cor:cor:important:theorem:commutators} then implies that $[g_\sigma^\gamma,g_{\hat{\sigma}}^{\hat{\gamma}}]\neq 0$. By virtue of Lemma~\ref{obvious:lemma:first}, it follows that $g_+^{\hat{\gamma}},g_-^{\hat{\gamma}}\in\g$. Lemma~\ref{lem:g:pm:perp:infinite:dimensional} therefore yields that $\g$ is infinite-dimensional.

    Finally, we turn to Step~\ref{step:algorithm:2:4}, where we process the elements from the set $\mathcal{G}_\mathcal{F}^2$. As noted in the proof of Proposition~\ref{prop:G:F:2:iso:su}, every generator $g_\sigma^\gamma\in\mathcal{G}_\mathcal{F}^2$ must be a mode-mixing operator of the form $g_\sigma^{(\iota_p,\iota_q)}$ with $p<q$. Hence, $S^=(\gamma)=\emptyset$ and $S^\neq(\gamma)=\{p,q\}$, as claimed in the algorithm, and therefore only green dots are placed in this step. The first possible rule violation mentioned in Step~\ref{step:algorithm:2:4} occurs whenever a green dot is placed on blue background. That is, if there exist generators $g_\sigma^\gamma\in \mathcal{G}_\mathcal{F}^2$ and $g_{\hat{\sigma}}^{\hat{\gamma}}\in\mathcal{G}^1\cup\mathcal{G}_\mathrm{co}^2\cup\mathcal{G}^\mathrm{om}\cup\mathcal{G}_\mathcal{F}^=\cup\mathcal{G}_\mathcal{F}^\perp$ such that $S^\neq(\gamma)\cap S^=(\hat{\gamma})\neq\emptyset$. By definition, one has $S^=(\hat{\gamma})=\emptyset$ for every generator $g_{\hat{\sigma}}^{\hat{\gamma}}\in\mathcal{G}^1\cup\mathcal{G}_\mathrm{co}^2$, so these cases can immediately be excluded for this consideration. A generator in $\mathcal{G}_\mathcal{F}^\perp$ can create a blue background through its equal support in Step~\ref{step:algorithm:2:1}. We therefore retain it and consider the following three possibilities.

    \begin{argcases}
        \item\label{case:algorithm-blue:1} $\boldsymbol{g_{\hat{\sigma}}^{\hat{\gamma}}\in\mathcal{G}^\mathrm{om}}$\textbf{.} In this case, one has $\Smax{\neq}{\mathcal{G}^2}\cap \Smax{=}{\mathcal{G}^\mathrm{om}}\neq \emptyset$. Hence, according to Lemma~\ref{lem:g:infinite:dim:2:om:condition}, $\g$ contains the infinite-dimensional Lie subalgebra $\lie{\mathcal{F}\cup\mathcal{G}^2\cup\mathcal{G}^\mathrm{om}}$, rendering $\g$ itself infinite-dimensional.
        \item\label{case:algorithm-blue:2} $\boldsymbol{g_{\hat{\sigma}}^{\hat{\gamma}}\in\mathcal{G}_\mathcal{F}^=}$\textbf{.} Here, Corollary~\ref{cor:important:theorem:commutators} implies that $[g_\sigma^\gamma,g_{\hat{\sigma}}^{\hat{\gamma}}]\neq 0$. Then, similar to before, $\g$ is infinite-dimensional, as it contains, according to Lemma~\ref{lem:non:com:A:equal:and:1:2:om}, the infinite-dimensional Lie subalgebra $\lie{\{g_\sigma^\gamma,g_{\hat{\sigma}}^{\hat{\gamma}}\}}$.
        \item\label{case:algorithm-blue:3} $\boldsymbol{g_{\hat{\sigma}}^{\hat{\gamma}}\in\mathcal{G}_\mathcal{F}^\perp}$. The overlap $S^\neq(\gamma)\cap S^=(\hat\gamma)\neq\emptyset$ implies $[g_\sigma^\gamma,g_{\hat\sigma}^{\hat\gamma}]\neq0$ by Corollary~\ref{cor:important:theorem:commutators}. Lemma~\ref{lem:non:com:A:perp:equal:part:and:1:2:om} therefore gives an infinite-dimensional subalgebra $\lie{\{g_\sigma^\gamma,g_{\hat\sigma}^{\hat\gamma}\}}\subseteq\g$.
     \end{argcases}
     The second possible rule violation in this step occurs when there exists a chain of connected green dots in the row corresponding to the set $\mathcal{G}_\mathcal{F}^2$, such that at least one of the dots lies on an orange background and at least one lies on a green background. Thus, there exists a chain $C:=((\mathcal{G}_\mathcal{F}^2,\ell_0),(\mathcal{G}_\mathcal{F}^2,\ell_1),\ldots,(\mathcal{G}_\mathcal{F}^2,\ell_{m-1}),(\mathcal{G}_\mathcal{F}^2,\ell_m))$ of $m+1$ connected green dots, such that the dot at position $(\mathcal{G}_\mathcal{F}^2,\ell_m)$ lies on an orange background, whereas the dot at position $(\mathcal{G}_\mathcal{F}^2,\ell_0)$ lies on a green background (see sketch in Figure~\ref{fig:sketch:chain:algo:proof} for an exemplary illustration). Moreover, by construction, the set $\mathcal{G}_\mathcal{F}^2$ contains the generators $g_{\sigma_j}^{\gamma_j}$ for all $j\in\{1,\ldots,m\}$, where, for convenience, we have defined  $\gamma_j:=\Theta((\iota_{\ell_{j-1}},\iota_{\ell_{j}}))$. Without loss of generality, we may choose the chain $C$ such that it contains no loops, i.e., that no position $(\mathcal{G}_\mathcal{F}^2,\ell_j)$ appears twice. Indeed, if loops occur, they can be removed by cutting the chain accordingly. Furthermore, we may relabel the mode numbers such that $\gamma_j=(\iota_{j},\iota_{j+1})$ for all $j\in\{1,\ldots,m\}$.
     In this labeling, the field $(\mathcal{G}_\mathcal{F}^2,1)$ is colored green, whereas the field $(\mathcal{G}_\mathcal{F}^2,m+1)$ is colored orange. Consequently, there exists either a generator $g_\sigma^\gamma\in\mathcal{G}^1\cup\mathcal{G}_\mathrm{co}^2\cup\mathcal{G}^\mathrm{om}$ such that $1\in S^\neq(\gamma)$, or a generator $g_\sigma^\gamma\in\mathcal{G}^0$ such that $S^=(\gamma)=\{1\}$, and, in addition, a generator $g_{\hat{\sigma}}^{\hat{\gamma}}\in\mathcal{G}_\mathcal{F}^\perp$ such that $m+1\in S^\neq(\hat{\gamma})$.
     \begin{figure}[t]
         \centering
         \includegraphics[width=0.8\linewidth]{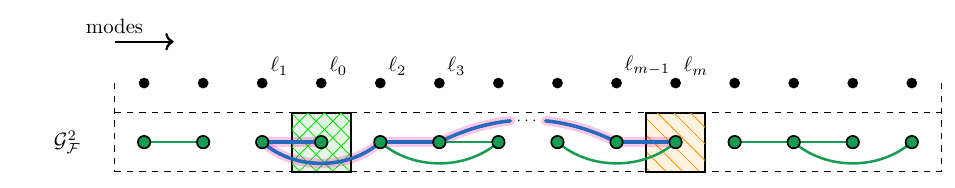}%
         \caption{Schematic illustration of a chain of connected green dots in the row $\mathcal{G}_\mathcal{F}^2$, connecting a field on a green background to a field on an orange background.}
         \label{fig:sketch:chain:algo:proof}
     \end{figure}
     We now consider these possibilities separately.
     
     \begin{argcases}
         \item\label{case:algorithm-chain:1} $\boldsymbol{g_\sigma^\gamma\in\mathcal{G}^0}$\textbf{.} In this situation, one must have $g_\sigma^\gamma=g_+^{\tau_1}$. Consequently,
         Lemma~\ref{obvious:lemma:first} implies that $g_+^{\gamma_1},g_-^{\gamma_1}\in\g$. For $m=1$ these are already both endpoint phases. For $m\geq2$, the quadratic commutator identities give
         \begin{align*}
             [[\ldots[[g_{\sigma_1}^{\gamma_1},[[\ldots[[g_{\sigma_1'}^{\gamma_1},g_{\sigma_2}^{\gamma_2}],g_{\sigma_3}^{\gamma_3}],\ldots], g_{\sigma_m}^{\gamma_m}]],g_{\sigma_2}^{\gamma_2}],\ldots],g_{\sigma_{m-1}}^{\gamma_{m-1}}]=\hat\epsilon g_{\sigma_1\sigma_1'\sigma_m}^{\gamma_m}\in\g,
         \end{align*}
         for all $\sigma_1,\sigma_1'\in\{\pm\}$,
         where $\hat\epsilon\in\{\pm1\}$ may depend on the phases and the path length.
         Allowing both products $\sigma_1\sigma_1'\in\{\pm1\}$ therefore gives $g_+^{\gamma_m},g_-^{\gamma_m}\in\g$, as in the separate $m=1$ case. Since $m+1\in S^\neq(\gamma_m)$ and $m+1\in S^\neq(\hat{\gamma})$, Corollary~\ref{cor:important:theorem:commutators} implies that at least one of the generators $g_+^{\gamma_m}$ and $g_-^{\gamma_m}$ does not commute with $g_{\hat{\sigma}}^{\hat{\gamma}}$. Therefore, Corollary~\ref{cor:lemma:infinite:algbera:A2:A:perp} shows that $\g$ is infinite-dimensional, since it contains the infinite-dimensional Lie subalgebra $\lie{\{g_+^{\gamma_m},g_-^{\gamma_m},g_{\hat{\sigma}}^{\hat{\gamma}}\}}$.
         \item\label{case:algorithm-chain:2} $\boldsymbol{g_\sigma^\gamma\in\mathcal{G}^1}$\textbf{.} Here, one must have $g_\sigma^\gamma=g_\sigma^{(\iota_1,0)}$, and therefore
         \begin{align*}
             [[\ldots[[g_\sigma^\gamma,g_{\sigma_1}^{\gamma_1}],g_{\sigma_2}^{\gamma_2}],\ldots],g_{\sigma_m}^{\gamma_m}]=\hat{\epsilon}g_{\sigma'}^{(\iota_{m+1},0)}\in\g,
         \end{align*}
         where $\hat{\epsilon}\in\{\pm\}$ and $\sigma'=(-1)^m \sigma\prod_{j=1}^m\sigma_j\in\{\pm\}$. Corollary~\ref{cor:cor:important:theorem:commutators} now implies that $[g_{\sigma'}^{(\iota_{m+1},0)},g_{\hat{\sigma}}^{\hat{\gamma}}]\neq0$. According to Corollary~\ref{corollary:no:one:mode:elements:centralizer:x}, one has $g_{\sigma'}^{(\iota_{m+1},0)}\notin C_{\hat{A}_n}(\mathcal{F})$. Hence, Theorem~\ref{thm:infinite:dimensional:G:F:d:greater:2:G:co} implies that $\g$ contains the infinite-dimensional Lie subalgebra $\lie{\mathcal{F}\cup \{g_{\sigma'}^{(\iota_{m+1},0)},g_{\hat{\sigma}}^{\hat{\gamma}}\}}$, rendering $\g$ itself therefore infinite-dimensional.
    
         \item\label{case:algorithm-chain:3} $\boldsymbol{g_\sigma^\gamma\in\mathcal{G}_\mathrm{co}^2}$\textbf{.} In this case, we distinguish three subcases according to whether $g_{\sigma}^{\gamma}$ is a single-mode-squeezing operator, a two-mode-squeezing operator, or a mode-mixing operator.
        
        \argmarker{Single-mode squeezing.} In this situation, one must have $g_{\sigma}^\gamma=g_\sigma^{(2\iota_1,0)}$. Therefore,
        \begin{align*}
             [[\ldots[[g_\sigma^\gamma,g_{\sigma_1}^{\gamma_1}],g_{\sigma_2}^{\gamma_2}],\ldots],g_{\sigma_m}^{\gamma_m}]=2\hat{\epsilon}g_{\sigma'}^{(\iota_1+\iota_{m+1},0)}\in\g,
         \end{align*}
         where $\hat{\epsilon}\in\{\pm\}$ and $\sigma'=(-1)^m \sigma\prod_{j=1}^m\sigma_j\in\{\pm\}$. The element $g_{\sigma'}^{(\iota_1+\iota_{m+1},0)}$ does not belong to $C_{\hat{A}_n}(\mathcal{F})$, as it is a two-mode-squeezing operator (cf. the proof of Proposition~\ref{prop:G:F:2:iso:su}). Therefore, Corollary~\ref{cor:centralizer:cond:important:theorem:commutators} implies that $[g_{\sigma'}^{(\iota_1+\iota_{m+1},0)},g_{\hat{\sigma}}^{\hat{\gamma}}]\neq 0$, because $m+1\in S^\neq((\iota_1+\iota_{m+1},0))\cap S^\neq(\hat{\gamma})$. Thus, as before, Theorem~\ref{thm:infinite:dimensional:G:F:d:greater:2:G:co} yields that $\g$ is infinite-dimensional.

         \argmarker{Two-mode squeezing.} In this case, one may assume without loss of generality that $g_{\sigma}^\gamma=g_\sigma^{(\iota_1+\iota_p,0)}$ with $p>2$. Indeed, the only other possibility is $p=2$. If $m=1$, one would have $2=m+1\in S^\neq(\gamma)\cap S^\neq(\hat{\gamma})$. However, this case has already been treated earlier (cf. Step~\ref{step:algorithm:2:2}). Hence $m>1$. In that case, one may instead start with $g_{\sigma_2}^{\gamma_2}$ rather than $g_{\sigma_1}^{\gamma_1}$, and relabel the modes according to $1\mapsto n$, $2\mapsto 1$, $\ldots$, $n\mapsto n-1$, so that $S^\neq(\gamma)\cap S^\neq(\gamma_2)=\{1\}$ and $p=n$.

         We now distinguish three subcases.
         \begin{argcases}
             \item\label{case:algorithm-chain-squeezing:1} $\boldsymbol{p>m+1}$\textbf{.} Here, we compute
             \begin{align*}
                [[\ldots[[g_\sigma^\gamma,g_{\sigma_1}^{\gamma_1}],g_{\sigma_2}^{\gamma_2}],\ldots],g_{\sigma_m}^{\gamma_m}]=\hat{\epsilon}g_{\sigma'}^{(\iota_{m+1}+\iota_p,0)}\in\g,
            \end{align*}
            where $\hat{\epsilon}\in\{\pm\}$ and $\sigma'=(-1)^m \sigma\prod_{j=1}^m\sigma_j\in\{\pm\}$. The same reasoning as in the previous single-mode squeezing case shows that $\g$ is infinite-dimensional.
            \item\label{case:algorithm-chain-squeezing:2} $\boldsymbol{p=m+1}$\textbf{.} As in the case $p=2$ and $m=1$, this is impossible, since it would have already been treated in an earlier step, namely Step~\ref{step:algorithm:2:2}.
            \item\label{case:algorithm-chain-squeezing:3} $\boldsymbol{p<m+1}$\textbf{.} In this situation, we may compute
            \begin{align*}
                [[\ldots[[g_\sigma^\gamma,g_{\sigma_1}^{\gamma_1}],g_{\sigma_2}^{\gamma_2}],\ldots],g_{\sigma_{p-2}}^{\gamma_{p-2}}]=\hat{\epsilon}_0 g_{\sigma'}^{(\iota_{p-1}+\iota_p,0)},
            \end{align*}
            and
            \begin{align*}
                [g_{\sigma'}^{(\iota_{p-1}+\iota_p,0)}, g_{\sigma_{p-1}}^{\gamma_{p-1}}]&=\hat{\epsilon}_1 g_{\sigma''}^{(2\iota_{p-1},0)}+\hat{\epsilon}_2 g_{\sigma''}^{(2\iota_p,0)},\;&\;[[g_{\sigma'}^{(\iota_{p-1}+\iota_p,0)}, g_{\sigma_{p-1}}^{\gamma_{p-1}}],g_{\sigma_p}^{\gamma_p}]&=2\hat{\epsilon}_3 g_{\sigma'''}^{(\iota_{p}+\iota_{p+1},0)},
            \end{align*}
            where $\hat{\epsilon}_0,\hat{\epsilon}_1,\hat{\epsilon}_2,\hat{\epsilon}_3\in\{\pm\}$, and $\sigma',\sigma'',\sigma'''\in\{\pm\}$. Hence
            \begin{align*}
                [[\ldots[[g_\sigma^\gamma,g_{\sigma_1}^{\gamma_1}],g_{\sigma_2}^{\gamma_2}],\ldots],g_{\sigma_m}^{\gamma_m}]=2\hat{\epsilon}g_{\sigma''''}^{(\iota_{p}+\iota_{m+1},0)}\in\g,
            \end{align*}
            where $\hat{\epsilon},\sigma''''\in\{\pm\}$. Again, the same reasoning as in the case $p>m+1$ applies, and $\g$ is infinite-dimensional.

         \end{argcases}

         \argmarker{Mode-mixing.} Without loss of generality, we have $g_\sigma^\gamma=g_\sigma^{(\iota_1,\iota_p)}$ with $p>1$, since $g_\sigma^\gamma$ is a mode mixer and must therefore satisfy $|S^\neq(\gamma)|=2$. Moreover, since $g_\sigma^\gamma\notin C_{\hat{A}_n}(\mathcal{F})$, one has, by virtue of Lemma~\ref{obvious:lemma:first}, that $g_+^\gamma,g_-^\gamma\in \g$. We now distinguish two cases:
         \begin{argcases}[resume]
             \item\label{case:algorithm-chain-mixing:1} $\boldsymbol{p>m+1}$\textbf{.} In this situation, we compute:
             \begin{align*}
                [[\ldots[[g_\sigma^\gamma,g_{\sigma_1}^{\gamma_1}],g_{\sigma_2}^{\gamma_2}],\ldots],g_{\sigma_m}^{\gamma_m}]=\hat{\epsilon}g_{\sigma'}^{(\iota_{m+1},\iota_p)}\in\g,
            \end{align*}
            where $\hat{\epsilon}\in\{\pm\}$ and $\sigma'=(-1)^m \sigma\prod_{j=1}^m\sigma_j\in\{\pm\}$. Thus, choosing $\sigma=+$ and $\sigma=-$ yields $g_+^{(\iota_{m+1},\iota_p)}, g_-^{(\iota_{m+1},\iota_p)}\in \g$. Since $m+1\in S^\neq((\iota_{m+1},\iota_p))\cap S^\neq(\hat{\gamma})$, at least one of the two generators $g_+^{(\iota_{m+1},\iota_p)}, g_-^{(\iota_{m+1},\iota_p)}$ does, according to Corollary~\ref{cor:important:theorem:commutators}, not commute with $g_{\hat{\sigma}}^{\hat{\gamma}}$. Hence, $\g$ is infinite-dimensional, as it contains, due to Corollary~\ref{cor:lemma:infinite:algbera:A2:A:perp}, the infinite-dimensional subalgebra $\lie{\{g_+^{(\iota_{m+1},\iota_p)}, g_-^{(\iota_{m+1},\iota_p)},g_{\hat{\sigma}}^{\hat{\gamma}}\}}$.
             \item\label{case:algorithm-chain-mixing:2} $\boldsymbol{p\leq m+1}$\textbf{.}
             This case is impossible. Indeed, every generator $g_{\sigma_j}^{\gamma_j}=g_{\sigma_j}^{(\iota_j,\iota_{j+1})}\in\mathcal{G}_{\mathcal{F}}^2$, with $j\in\{1,\ldots,m\}$, commutes with every free Hamiltonian $X^{(\ell)}\in\mathcal{F}$. By Lemma~\ref{obvious:lemma:first}, it follows that $x_1^{(\ell)}=x_2^{(\ell)}=\cdots=x_{m+1}^{(\ell)}$ for every $\ell\in\mathcal{L}$. In particular, one has $x_1^{(\ell)}=x_p^{(\ell)}$ for every $\ell\in\mathcal{L}$. Applying Lemma~\ref{obvious:lemma:first} once more, we obtain $g_\sigma^\gamma=g_\sigma^{(\iota_1,\iota_p)}\in C_{\hat{A}_n}(\mathcal{F})$,
             contradicting the assumption that $g_\sigma^\gamma\in\mathcal{G}_\mathrm{co}^2$.
         \end{argcases}
         This concludes Case~\ref{case:algorithm-chain:3}.
         
         \item\label{case:algorithm-chain:4} $\boldsymbol{g_\sigma^\gamma\in \mathcal{G}^\mathrm{om}}$\textbf{.} This case is handled exactly as in the case $g_\sigma^\gamma\in \mathcal{G}^1$. Indeed, by virtue of Lemma~\ref{lemma:decomposition:generator:equal:unequal} and the requirement $1\in S^\neq(\gamma)$, we may factorize $g_\sigma^\gamma =g_\sigma^{(\iota_1,0)}a^{\tilde{\gamma}}$, where $\tilde{\alpha}_1=0$. Moreover, we may assume without loss of generality that $\tilde{\alpha}_j=0$ for all $j\in\{2,\ldots,m+1\}$, since otherwise the corresponding configuration would already have been covered in an earlier step of the argument (Step~\ref{step:algorithm:2:4}---placing a green dot on a blue background). Consequently,
         \begin{align*}
             [[\ldots[[g_\sigma^\gamma,g_{\sigma_1}^{\gamma_1}],g_{\sigma_2}^{\gamma_2}],\ldots],g_{\sigma_m}^{\gamma_m}]=\hat{\epsilon}g_{\sigma'}^{(\iota_{m+1},0)}a^{\tilde{\gamma}}\in\g,
         \end{align*}
         where $\hat{\epsilon}\in\{\pm\}$ and $\sigma'=(-1)^m \sigma\prod_{j=1}^m\sigma_j\in\{\pm\}$. From here the same reasoning as in the case $g_\sigma^\gamma\in \mathcal{G}^1$ applies. Namely, by virtue of Corollary~\ref{cor:cor:important:theorem:commutators}, one has $[g_{\sigma'}^{(\iota_{m+1},0)}a^{\tilde{\gamma}},g_{\hat{\sigma}}^{\hat{\gamma}}]\neq 0$, while Lemma~\ref{lemma:no:om:elements:centralizer:x} implies that $g_{\sigma'}^{(\iota_{m+1},0)}a^{\tilde{\gamma}}\notin  C_{\hat{A}_n}(\mathcal{F})$. Hence, Theorem~\ref{thm:infinite:dimensional:G:F:d:greater:2:G:co} yields that $\lie{\mathcal{F}\cup \{g_{\sigma'}^{(\iota_{m+1},0)}a^{\tilde{\gamma}},g_{\hat{\sigma}}^{\hat{\gamma}}\}}\subseteq \g$ is infinite-dimensional. Therefore $\g$ itself must be infinite-dimensional. 
     \end{argcases}

     \argmarker{Post-processing.} We now consider the set $\mathcal{G}_\mathcal{F}^\perp$ together with all generators from $\mathcal{G}_\mathcal{F}^2$ that either generate green dots on an orange background, or generate green dots that are connected to green dots on an orange background. Clearly, if the corresponding elements generate an infinite-dimensional Lie algebra, then $\g$ is infinite-dimensional.

    Thus, in any instance where a rule violation occurs, the Lie algebra $\g$ is infinite-dimensional. This completes the proof of the statement that whenever Algorithm~\ref{alg:main:alg} identifies the Lie algebra $\g$ as infinite-dimensional, this identification is correct.
    
    \argdivision{Absence of rule violations implies finite-dimensionality}\label{part:algorithm:no-violations} We now proceed with the converse direction. Thus, we analyze the outcome of the algorithm under the assumption that no rule violation has occurred. The goal of this part of the proof is to show that all conditions~\conditionref{cond:finiteness:0}-\conditionref{cond:finiteness:4} of Theorem~\ref{main:theorem} are satisfied, and hence that the Lie algebra $\g$ is finite dimensional.

    No violation in the first step of the algorithm implies, in particular, that $\mathcal{G}_\mathrm{co}^\perp=\emptyset$, as required by condition~\conditionref{cond:finiteness:1} of Theorem~\ref{main:theorem} in order for $\g$ to be finite dimensional.

    The absence of any violation in the mode-matching steps (Step~\ref{step:algorithm:2}) allows for the following conclusions.
    
    \begin{argclaims}
        \item\label{claim:algorithm:step-2-1} {\proofcasefont Consequences of Step~\ref{step:algorithm:2:1}.} No violation in this step means that, in the row corresponding to the set $\mathcal{G}_\mathcal{F}^\perp$, one can neither place a green dot on a blue background nor a blue dot on a green background. Thus, there exist no generators $g_\sigma^\gamma,g_{\hat{\sigma}}^{\hat{\gamma}}\in\mathcal{G}_\mathcal{F}^\perp$ such that $S^\neq(\gamma)\cap S^=(\hat{\gamma})\neq\emptyset$. Hence, $S^\neq(\gamma)\cap S^=(\hat{\gamma})=\emptyset$ for all $g_\sigma^\gamma,g_{\hat{\sigma}}^{\hat{\gamma}}\in\mathcal{G}_\mathcal{F}^\perp$. By virtue of Lemma~\ref{lem:single:to:multiple:set:condition:second} it follows that
        \begin{align*}
            \Smax{\neq}{\mathcal{G}_\mathcal{F}^\perp}\cap \Smax{=}{\mathcal{G}_\mathcal{F}^\perp}=\emptyset.
        \end{align*}
        
        \item\label{claim:algorithm:step-2-2} {\proofcasefont Consequences of Step~\ref{step:algorithm:2:2}.} No violations in this step imply that  all of the following hold.
        \begin{argclaims}
            \item\label{claim:algorithm:red-backgrounds} {\proofcasefont Red backgrounds.} In the rows corresponding to the sets $\mathcal{G}^1$, $\mathcal{G}_\mathrm{co}^2$, $\mathcal{G}^\mathrm{om}$, and $\mathcal{G}_\mathcal{F}^=$, one can neither place a green nor a blue dot on a red background. Thus, there do not exist generators $g_\sigma^\gamma\in \mathcal{G}^1\cup\mathcal{G}_\mathrm{co}^2\cup\mathcal{G}^\mathrm{om}\cup\mathcal{G}_\mathcal{F}^=$ and $g_{\hat{\sigma}}^{\hat{\gamma}}\in \mathcal{G}_\mathcal{F}^\perp$ such that $S^\neq(\gamma)\cap S^\neq(\hat{\gamma})\neq\emptyset$ or $S^=(\gamma)\cap S^\neq(\hat{\gamma})\neq \emptyset$. Hence, $S^=(\gamma)\cap S^\neq(\hat{\gamma})=\emptyset$ and $S^\neq(\gamma)\cap S^\neq(\hat{\gamma})=\emptyset$ for all $g_\sigma^\gamma\in \mathcal{G}^1\cup\mathcal{G}_\mathrm{co}^2\cup\mathcal{G}^\mathrm{om}\cup\mathcal{G}_\mathcal{F}^=$ and $g_{\hat{\sigma}}^{\hat{\gamma}}\in \mathcal{G}_\mathcal{F}^\perp$. Therefore, by virtue of Lemma~\ref{lem:single:to:multiple:set:condition:second}, we have
            \begin{align}\label{eqn:alg:proof:help:2}
                \Smax{\neq}{\mathcal{G}^1\cup\mathcal{G}_\mathrm{co}^2\cup\mathcal{G}^\mathrm{om}\cup\mathcal{G}_\mathcal{F}^=}\cap \Smax{\neq}{\mathcal{G}_\mathcal{F}^\perp}=\emptyset,\qquad\text{and}\qquad\Smax{=}{\mathcal{G}^1\cup\mathcal{G}_\mathrm{co}^2\cup\mathcal{G}^\mathrm{om}\cup\mathcal{G}_\mathcal{F}^=}\cap\Smax{\neq}{\mathcal{G}_\mathcal{F}^\perp}=\emptyset.
            \end{align}
            \item\label{claim:algorithm:green-on-blue} {\proofcasefont Green dots on blue backgrounds.} In the rows corresponding to the sets $\mathcal{G}^1$, $\mathcal{G}_\mathrm{co}^2$, $\mathcal{G}^\mathrm{om}$, and $\mathcal{G}_\mathcal{F}^=$, one cannot place a green dot on a blue background. Thus, there exist no generators $g_\sigma^\gamma\in \mathcal{G}^1\cup\mathcal{G}_\mathrm{co}^2\cup\mathcal{G}^\mathrm{om}$ and $g_{\hat{\sigma}}^{\hat{\gamma}}\in \mathcal{G}^\mathrm{om}\cup\mathcal{G}_\mathcal{F}^=\cup\mathcal{G}_\mathcal{F}^\perp$ such that $S^\neq(\gamma)\cap S^=(\hat{\gamma})\neq\emptyset$. (Here we disregarded the cases $g_\sigma^\gamma\in \mathcal{G}_\mathcal{F}^=$ and $g_{\hat{\sigma}}^{\hat{\gamma}}\in \mathcal{G}^1\cup\mathcal{G}_\mathrm{co}^2$, as they yield $S^\neq(\gamma)=\emptyset$ and $S^=(\hat{\gamma})=\emptyset$, respectively.) The same reasoning as in the preceding case yields
            \begin{align}\label{eqn:alg:proof:help:3}
                \Smax{\neq}{\mathcal{G}^1\cup\mathcal{G}_\mathrm{co}^2\cup\mathcal{G}^\mathrm{om}}\cap \Smax{=}{\mathcal{G}^\mathrm{om}\cup\mathcal{G}_\mathcal{F}^=\cup\mathcal{G}_\mathcal{F}^\perp}=\emptyset.
            \end{align}
            \item\label{claim:algorithm:blue-on-green} {\proofcasefont Blue dots on green backgrounds.} In the rows corresponding to the sets $\mathcal{G}^1$, $\mathcal{G}_\mathrm{co}^2$, $\mathcal{G}^\mathrm{om}$, and $\mathcal{G}_\mathcal{F}^=$, one cannot place a blue dot on a green background. Thus, there do not exist generators $g_\sigma^\gamma\in \mathcal{G}^\mathrm{om}\cup\mathcal{G}_\mathcal{F}^=$ and $g_{\hat{\sigma}}^{\hat{\gamma}}\in \mathcal{G}^1\cup\mathcal{G}_\mathrm{co}^2\cup\mathcal{G}^\mathrm{om} $ such that $S^=(\gamma)\cap S^\neq(\hat{\gamma})\neq\emptyset$. (Here, again, we disregarded the cases $g_\sigma^\gamma\in \mathcal{G}^1\cup\mathcal{G}_\mathrm{co}^2$ and $g_{\hat{\sigma}}^{\hat{\gamma}}\in \mathcal{G}_\mathcal{F}^=$, since they imply $S^=(\gamma)=\emptyset$ and $S^\neq(\hat{\gamma})=\emptyset$, respectively.) Applying exactly the same reasoning as above, one obtains
            \begin{align*}
                \Smax{=}{\mathcal{G}^\mathrm{om}\cup\mathcal{G}_\mathcal{F}^=}\cap \Smax{\neq}{\mathcal{G}^1\cup\mathcal{G}_\mathrm{co}^2\cup\mathcal{G}^\mathrm{om}}=\emptyset.
            \end{align*}
            However, this condition is already covered by the requirement~\eqref{eqn:alg:proof:help:3}.
        \end{argclaims}
        
        \item\label{claim:algorithm:step-2-3} {\proofcasefont Consequences of Step~\ref{step:algorithm:2:3}.} No violation in this step implies that, in the row corresponding to the set $\mathcal{G}^0$, one cannot place a blue dot on a red background. Thus, there exist no generators $g_\sigma^\gamma\in\mathcal{G}^0$ and $g_{\hat{\sigma}}^{\hat{\gamma}}\in\mathcal{G}_\mathcal{F}^\perp$ such that $S^=(\gamma)\cap S^\neq(\hat{\gamma})\neq\emptyset$. Again, by virtue of Lemma~\ref{lem:single:to:multiple:set:condition:second}, this yields
        \begin{align}\label{eqn:alg:proof:help:4}
            \Smax{=}{\mathcal{G}^0}\cap \Smax{\neq}{\mathcal{G}_\mathcal{F}^\perp}=\emptyset.
        \end{align}
        
        \item\label{claim:algorithm:step-2-4} {\proofcasefont Consequences of Step~\ref{step:algorithm:2:4}.} The absence of any rule violation in this step yields the following conclusions.
        \begin{argclaims}
            \item\label{claim:algorithm:quadratic-blue-backgrounds} {\proofcasefont Blue backgrounds.} In the row corresponding to the set $\mathcal{G}_\mathcal{F}^2$, one cannot place a green dot on a blue background. Hence, there do not exist generators $g_\sigma^\gamma\in\mathcal{G}_\mathcal{F}^2$ and $g_{\hat{\sigma}}^{\hat{\gamma}}\in \mathcal{G}^\mathrm{om}\cup\mathcal{G}_\mathcal{F}^=\cup \mathcal{G}_\mathcal{F}^\perp$ such that $S^\neq(\gamma)\cap S^=(\hat{\gamma})\neq\emptyset$. (Again, we discard the possibilities $g_{\hat{\sigma}}^{\hat{\gamma}}\in\mathcal{G}^1$ and $g_{\hat{\sigma}}^{\hat{\gamma}}\in\mathcal{G}_\mathrm{co}^2$, since these would imply $S^=(\hat{\gamma})=\emptyset$.) The same reasoning as before implies
            \begin{align}\label{eqn:alg:proof:help:5}
                \Smax{\neq}{\mathcal{G}_\mathcal{F}^2}\cap\Smax{=}{\mathcal{G}^\mathrm{om}\cup\mathcal{G}_\mathcal{F}^=\cup \mathcal{G}_\mathcal{F}^\perp}=\emptyset.
            \end{align}
            
            \item\label{claim:algorithm:connected-backgrounds} {\proofcasefont Connected orange and green backgrounds.} In the row corresponding to the set $\mathcal{G}_\mathcal{F}^2$, one cannot place a green dot on an orange background that is connected to a green dot on a green background, or vice versa. However, because the connections do not contain any directional information, the first case is equivalent to the second one. For convenience, we now introduce the following three auxiliary sets:
            \begin{argitems}
                \item Define the set $T(\mathcal{G}_\mathcal{F}^2)$ to be the set of generators $g_\sigma^{(\iota_p,\iota_q)}\in\mathcal{G}_\mathcal{F}^2$ such that the dot at position $(\mathcal{G}_\mathcal{F}^2,p)$ is either on an orange background or connected to a dot on an orange background. Note that we do not need to consider the dot at position $(\mathcal{G}_\mathcal{F}^2,q)$: if the dot at position $(\mathcal{G}_\mathcal{F}^2,p)$ is on an orange background or connected to such a dot, then, by construction, the dot at position $(\mathcal{G}_\mathcal{F}^2,q)$ satisfies the same requirement.
                \item Define the set $T_\mathrm{co}(\mathcal{G}_\mathcal{F}^2)$ to be the set of generators $g_\sigma^{(\iota_p,\iota_q)}\in\mathcal{G}_\mathcal{F}^2$ such that the dot at position $(\mathcal{G}_\mathcal{F}^2,p)$ is either \proofbranchanchor{a}\label{alternative:cotransport-dots:a}(a) on a green background and, in at least one of the fields $(\mathcal{G}^1,p)$, $(\mathcal{G}_\mathrm{co}^2,p)$, and $(\mathcal{G}^\mathrm{om},p)$, there is another green dot, or \proofbranchanchor{b}\label{alternative:cotransport-dots:b}(b) connected (also via intermediate dots) to a dot with property (\ref{alternative:cotransport-dots:a}).
                \item Define $R(\mathcal{G}_\mathcal{F}^2):= \mathcal{G}_\mathcal{F}^2\setminus(T(\mathcal{G}_\mathcal{F}^2)\cup T_\mathrm{co}(\mathcal{G}_\mathcal{F}^2))$.
            \end{argitems}
            Recall that $\mathcal{G}_{\mathcal{F}}^2$ consists solely of mode mixing generators. By Definition~\ref{definition:vector:spaces:A} and Corollary~\ref{cor:important:theorem:commutators}, two distinct such mode mixers fail to commute exactly when they share at least one mode. Thus a chain of successively non-commuting mode mixers provides connected dots in the row for $\mathcal{G}_{\mathcal{F}}^2$ by Step~\ref{step:algorithm:2:4}. Conversely, each line joining two dots represents at least one supplied mode mixing generator on those modes.
            We can now make the following observations.\footnote{The sets $T(\mathcal{G}_\mathcal{F}^2)$, $T_\mathrm{co}(\mathcal{G}_\mathcal{F}^2)$, and $R(\mathcal{G}_\mathcal{F}^2)$ have just been defined by the dot connectivity of the row associated with $\mathcal{G}_\mathcal{F}^2$. In contrast, the sets $\mathcal{T}(\mathcal{G}_\mathcal{F}^2)$, $\mathcal{T}_\mathrm{co}(\mathcal{G}_\mathcal{F}^2)$, and $\mathcal{R}(\mathcal{G}_\mathcal{F}^2)$ have been introduced in Definition~\ref{def:transport:set} and are based on the explicit commutation behaviour of the elements within $\mathcal{G}_\mathcal{F}^2$ with the remaining elements in $\mathcal{G}$. The inclusions and equality below relate these two constructions.}
            \begin{argclaims}
            \item\label{claim:algorithm:residual-inclusion} {\proofcasefont Residual-set inclusion.} We show that $R(\mathcal{G}_\mathcal{F}^2)\subseteq\mathcal{R}(\mathcal{G}_\mathcal{F}^2)$. Indeed, let $g_\sigma^\gamma\in R(\mathcal{G}_\mathcal{F}^2)$. Here we recall that $\mathcal{G}_{\mathrm{co}}=\mathcal{G}^1\cup\mathcal{G}_{\mathrm{co}}^2\cup\mathcal{G}^{\mathrm{om}}$ since $\mathcal{G}_{\mathrm{co}}^\perp=\emptyset$ and Lemma~\ref{lemma:no:om:elements:centralizer:x} applies. No dot in the connected component of $g_\sigma^\gamma$ lies on an orange background or satisfies~(\ref{alternative:cotransport-dots:a}). By Equation~\eqref{eqn:alg:proof:help:5}, a mode mixer meeting a mode of a generator in $\mathcal{G}_{\mathcal{F}}^\perp$ or $\mathcal{G}_{\mathrm{co}}$ must meet a mode of unequal multiplicities. Such a mode provides an orange background or a dot satisfying~(\ref{alternative:cotransport-dots:a}), respectively. Thus no mode mixer of this component belongs to either initial layer. By Definition~\ref{def:transport:set}, every mode mixer in a later layer is connected to one in its initial layer. Consequently $g_\sigma^\gamma\in\mathcal{R}(\mathcal{G}_{\mathcal{F}}^2)$.

            \item\label{claim:algorithm:cotransport-equality} {\proofcasefont Co-transport-set equality.} We show that $T_\mathrm{co}(\mathcal{G}_{\mathcal{F}}^2)=\mathcal{T}_\mathrm{co}(\mathcal{G}_{\mathcal{F}}^2)$. First, suppose $g_\sigma^\gamma\in T_\mathrm{co}(\mathcal{G}_{\mathcal{F}}^2)$. If $g_\sigma^\gamma$ corresponds to a green dot on a green background such that, in the same column, at least one of the rows corresponding to one of the sets $\mathcal{G}^1$, $\mathcal{G}_\mathrm{co}^2$, or $\mathcal{G}^\mathrm{om}$ contains another green dot, then there exists a generator $g_{\hat{\sigma}}^{\hat{\gamma}}\in \mathcal{G}^1\cup\mathcal{G}_\mathrm{co}^2\cup\mathcal{G}^\mathrm{om}$ such that $S^\neq(\gamma)\cap S^\neq(\hat{\gamma})\neq\emptyset$. (Note that the second green dot in the same column is essential, since Step~\ref{step:algorithm:2:3} can also produce a green background.) Since, by construction and Lemma~\ref{lemma:no:om:elements:centralizer:x}, $g_{\hat{\sigma}}^{\hat{\gamma}}\notin C_{\hat{A}_n}(\mathcal{F})$, whereas $g_\sigma^\gamma \in C_{\hat{A}_n}(\mathcal{F})$, it follows from Corollary~\ref{cor:centralizer:cond:important:theorem:commutators} that $[g_\sigma^\gamma, g_{\hat{\sigma}}^{\hat{\gamma}}]\neq 0$. Thus, by virtue of Definition~\ref{def:transport:set}, $g_\sigma^\gamma\in \mathcal{T}_\mathrm{co}^{(0)}\subseteq \mathcal{T}_\mathrm{co}(\mathcal{G}_{\mathcal{F}}^2)$.

                If $g_\sigma^\gamma$ does not correspond to such a green dot, then it corresponds to a green dot that is connected to one of the type considered before. In this case, we can choose a shortest path from a dot satisfying~(\ref{alternative:cotransport-dots:a}) to either endpoint of the given mode mixer and append the mode mixer itself. The other endpoint cannot already occur on the path, by minimality. This gives a chain $C=((\mathcal{G}_\mathcal{F}^2,\ell_0),\ldots,(\mathcal{G}_\mathcal{F}^2,\ell_{m}))$ with $m\geq 2$, chosen without repeated dots, where $g_\sigma^\gamma=:g_{\sigma_m}^{\gamma_m}$ corresponds to a green dot at position $(\mathcal{G}_\mathcal{F}^2,\ell_{m})$, and where at position $(\mathcal{G}_\mathcal{F}^2,\ell_0)$ there is a green dot, corresponding to the generator $g_{\sigma_1}^{\gamma_1}$, which is placed on a green background such that, in the same column, at least one of the rows corresponding to one of the sets $\mathcal{G}^1$, $\mathcal{G}_\mathrm{co}^2$, or $\mathcal{G}^\mathrm{om}$ contains another green dot. Thus, as in the previous case, $[g_{\sigma_1}^{\gamma_1},g_{\hat{\sigma}}^{\hat{\gamma}}]\neq 0$ for at least one generator $g_{\hat{\sigma}}^{\hat{\gamma}}\in \mathcal{G}^1\cup\mathcal{G}_\mathrm{co}^2\cup\mathcal{G}^\mathrm{om}$. By construction, there exist generators $g_{\sigma_j}^{\gamma_j}\in\mathcal{G}_\mathcal{F}^2$ such that $\gamma_j=\Theta((\iota_{\ell_{j-1}},\iota_{\ell_j}))$ for all $j\in \{2,\ldots,m-1\}$. Moreover, $\gamma_1=\Theta((\iota_{\ell_0},\iota_{\ell_1}))$ and $\gamma_m=\Theta((\iota_{\ell_{m-1}},\iota_{\ell_{m}}))$. Therefore, $S^\neq(\gamma_j)\cap S^\neq(\gamma_{j+1})=\{\ell_j\} $ for all $j\in\{1,\ldots,m-1\}$.  Hence, by virtue of Corollary~\ref{cor:important:theorem:commutators}, $[g_{\sigma_j}^{\gamma_j}, g_{\sigma_{j+1}}^{\gamma_{j+1}}]\neq 0$ for all $j\in\{1,\ldots,m-1\}$. Thus, by virtue of Definition~\ref{def:transport:set}, $g_\sigma^\gamma\in \mathcal{T}_\mathrm{co}(\mathcal{G}_\mathcal{F}^2)$. Consequently, $T_\mathrm{co}(\mathcal{G}_\mathcal{F}^2)\subseteq \mathcal{T}_\mathrm{co}(\mathcal{G}_\mathcal{F}^2)$.

                We next consider the converse inclusion. Assume $g_\sigma^\gamma\in \mathcal{T}_\mathrm{co}(\mathcal{G}_\mathcal{F}^2)$. If $g_\sigma^\gamma \in \mathcal{T}_\mathrm{co}^{(0)}$, then there exists a generator $g_{\hat{\sigma}}^{\hat{\gamma}}\in \mathcal{G}^1\cup\mathcal{G}_\mathrm{co}^2\cup\mathcal{G}^\mathrm{om} $ such that $[g_\sigma^\gamma, g_{\hat{\sigma}}^{\hat{\gamma}}]\neq 0$. Corollary~\ref{cor:centralizer:cond:important:theorem:commutators} then implies that $S^\neq(\gamma)\cap (S^=(\hat{\gamma})\cup S^\neq(\hat{\gamma}))\neq \emptyset$. This will consequently produce a situation where $g_\sigma^\gamma$ corresponds to either \proofbranchanchor{a}\label{alternative:algorithm-background:a}(a) a green dot on a blue background, or \proofbranchanchor{b}\label{alternative:algorithm-background:b}(b) a green dot on a green background, where in the same column, at least one of the rows corresponding to the sets $\mathcal{G}^1$, $\mathcal{G}_\mathrm{co}^2$, and $\mathcal{G}^\mathrm{om}$ contains a green dot. Since situation (\ref{alternative:algorithm-background:a}) is prohibited in Step~\ref{step:algorithm:2:4}, it follows that $g_\sigma^\gamma \in T_\mathrm{co}(\mathcal{G}_\mathcal{F}^2)$.

                If $g_\sigma^\gamma=:g_{\sigma_k}^{\gamma_k}\in \mathcal{T}_\mathrm{co}^{(k)}$ for some $k\geq 1$, then there exist generators $g_{\sigma_j}^{\gamma_j}\in \mathcal{T}_\mathrm{co}^{(j)}$ for all $j\in\{0,1,\ldots,k-1\}$ such that $[g_{\sigma_j}^{\gamma_j},g_{\sigma_{j'}}^{\gamma_{j'}}]\neq 0$ whenever $|j-j'|=1$, and $[g_{\sigma_j}^{\gamma_j},g_{\sigma_{j'}}^{\gamma_{j'}}]=0$ otherwise. Furthermore, $g_{\sigma_0}^{\gamma_0}$ does not commute with at least one generator $g_{\hat{\sigma}}^{\hat{\gamma}}\in \mathcal{G}^1\cup\mathcal{G}_\mathrm{co}^2\cup\mathcal{G}^\mathrm{om} $. By the preceding case, one of the dots of $g_{\sigma_0}^{\gamma_0}$ satisfies~(\ref{alternative:cotransport-dots:a}). Consecutive mode mixers share a mode, so both dots of $g_{\sigma_k}^{\gamma_k}$ lie in the same connected component as that dot. This also covers two consecutive mode mixers on the same pair of modes. Accordingly, $g_\sigma^\gamma\in T_\mathrm{co}(\mathcal{G}_\mathcal{F}^2)$, and hence $\mathcal{T}_\mathrm{co}(\mathcal{G}_\mathcal{F}^2)\subseteq T_\mathrm{co}(\mathcal{G}_\mathcal{F}^2)$. This finally shows $\mathcal{T}_\mathrm{co}(\mathcal{G}_\mathcal{F}^2)= T_\mathrm{co}(\mathcal{G}_\mathcal{F}^2)$, as claimed.

                \item\label{claim:algorithm:transport-inclusion} {\proofcasefont Transport-set inclusion.} We show that $\mathcal{T}(\mathcal{G}_\mathcal{F}^2)\subseteq T(\mathcal{G}_\mathcal{F}^2)$. Here, it holds that if $g_\sigma^\gamma\in \mathcal{T}(\mathcal{G}_\mathcal{F}^2)$, then $g_\sigma^\gamma\notin \mathcal{T}_\mathrm{co}(\mathcal{G}_\mathcal{F}^2)\cup\mathcal{R}(\mathcal{G}_\mathcal{F}^2)$. Indeed, by Definition~\ref{def:transport:set}, one has $\mathcal{T}(\mathcal{G}_\mathcal{F}^2)\cap \mathcal{R}(\mathcal{G}_\mathcal{F}^2)=\emptyset$. Moreover, if $\mathcal{T}(\mathcal{G}_\mathcal{F}^2)\cap \mathcal{T}_\mathrm{co}(\mathcal{G}_\mathcal{F}^2)\neq \emptyset$, then, as in the proof of Lemma~\ref{lem:iii:equivalent:to:comm:condition}, there would exist a generator $g_\sigma^\gamma\in \mathcal{T}^{(0)}$ which would also belong to $\mathcal{T}_\mathrm{co}(\mathcal{G}_\mathcal{F}^2)$. By equation~\eqref{eqn:alg:proof:help:5} and Step~\ref{step:algorithm:2:1}, this would have generated a green dot on an orange background. According to Claim~\ref{claim:algorithm:cotransport-equality}, this dot would be connected to a green dot on a green background, contrary to Step~\ref{step:algorithm:2:4}. Hence, also $\mathcal{T}(\mathcal{G}_\mathcal{F}^2)\cap \mathcal{T}_\mathrm{co}(\mathcal{G}_\mathcal{F}^2)=\emptyset$. By virtue of Claims~\ref{claim:algorithm:residual-inclusion} and~\ref{claim:algorithm:cotransport-equality}, ${T}_\mathrm{co}(\mathcal{G}_\mathcal{F}^2)\cup{R}(\mathcal{G}_\mathcal{F}^2)\subseteq \mathcal{T}_\mathrm{co}(\mathcal{G}_\mathcal{F}^2)\cup\mathcal{R}(\mathcal{G}_\mathcal{F}^2)$. Hence, $g_\sigma^\gamma\notin {T}_\mathrm{co}(\mathcal{G}_\mathcal{F}^2)\cup{R}(\mathcal{G}_\mathcal{F}^2)$. By construction, this only leaves $g_\sigma^\gamma\in T(\mathcal{G}_\mathcal{F}^2)$ as the sole remaining possibility.
            \end{argclaims}
        \end{argclaims}
        We now move on and note that, by construction as well as the usual reasoning based on Lemma~\ref{lem:single:to:multiple:set:condition:second}, one has
        \begin{equation}\label{eqn:alg:proof:help:11}
        \left\{
        \begin{aligned}
             \Smax{\neq}{T_\mathrm{co}(\mathcal{G}_\mathcal{F}^2)}\cap \Smax{\neq}{\mathcal{G}_\mathcal{F}^\perp\cup T(\mathcal{G}_\mathcal{F}^2)}=&\emptyset,\\
             \Smax{\neq}{T(\mathcal{G}_\mathcal{F}^2)}\cap\Smax{\neq}{\mathcal{G}^1\cup\mathcal{G}_\mathrm{co}^2\cup\mathcal{G}^\mathrm{om} \cup T_\mathrm{co}(\mathcal{G}_\mathcal{F}^2)}=&\emptyset.
        \end{aligned}
        \right.
        \end{equation}
        The observations $\mathcal{T}(\mathcal{G}_\mathcal{F}^2)\subseteq T(\mathcal{G}_\mathcal{F}^2)$ and $\mathcal{T}_\mathrm{co}(\mathcal{G}_\mathcal{F}^2)= T_\mathrm{co}(\mathcal{G}_\mathcal{F}^2)$ finally yield the requirements
        \begin{equation}\label{eqn:alg:proof:help:6}
        \left\{
        \begin{aligned}
             \Smax{\neq}{\mathcal{T}_\mathrm{co}(\mathcal{G}_\mathcal{F}^2)}\cap \Smax{\neq}{\mathcal{G}_\mathcal{F}^\perp\cup \mathcal{T}(\mathcal{G}_\mathcal{F}^2)}=&\emptyset,\\
             \Smax{\neq}{\mathcal{T}(\mathcal{G}_\mathcal{F}^2)}\cap\Smax{\neq}{\mathcal{G}^1\cup\mathcal{G}_\mathrm{co}^2\cup\mathcal{G}^\mathrm{om} \cup \mathcal{T}_\mathrm{co}(\mathcal{G}_\mathcal{F}^2)}=&\emptyset.
        \end{aligned}
        \right.
        \end{equation}
        Moreover, the set $T(\mathcal{G}_\mathcal{F}^2)$ is constructed in such a way that, by following the usual reasoning, one has $\Smax{\neq}{T(\mathcal{G}_\mathcal{F}^2)}\cap \Smax{=}{\mathcal{G}^0}=\emptyset$. Consequently,
        \begin{align}\label{eqn:alg:proof:help:1}
            \Smax{\neq}{\mathcal{T}(\mathcal{G}_\mathcal{F}^2)}\cap \Smax{=}{\mathcal{G}^0}=\emptyset.
        \end{align}
        Lastly, by the construction of the set $R(\mathcal{G}_\mathcal{F}^2)$ and the usual logic, one has
        \begin{equation}\label{eqn:alg:proof:help:12}
        \left\{
        \begin{aligned}
             \Smax{\neq}{R(\mathcal{G}_\mathcal{F}^2)}\cap \Smax{\neq}{\mathcal{G}_\mathcal{F}^\perp\cup T(\mathcal{G}_\mathcal{F}^2)}=&\emptyset,\\
             \Smax{\neq}{R(\mathcal{G}_\mathcal{F}^2)}\cap\Smax{\neq}{\mathcal{G}^1\cup\mathcal{G}_\mathrm{co}^2\cup\mathcal{G}^\mathrm{om} \cup T_\mathrm{co}(\mathcal{G}_\mathcal{F}^2)}=&\emptyset.
        \end{aligned}
        \right.
        \end{equation}
    \end{argclaims}
    In the following, we will use without further mention the fact that, by definition, $\Smax{\neq}{\mathcal{G}^0\cup\mathcal{G}_\mathcal{F}^=}=\emptyset=\Smax{=}{\mathcal{G}^1\cup\mathcal{G}^2}$. We can now combine the requirements~\eqref{eqn:alg:proof:help:2}-\eqref{eqn:alg:proof:help:5},~\eqref{eqn:alg:proof:help:6} and~\eqref{eqn:alg:proof:help:1} to obtain the conditions
    \begin{equation*}
        \left\{
        \begin{aligned}
             \Smax{\neq}{\mathcal{G}^0\cup \mathcal{G}^1\cup\mathcal{G}_\mathrm{co}^2\cup\mathcal{G}^\mathrm{om}\cup\mathcal{T}_\mathrm{co}(\mathcal{G}_\mathcal{F}^2)}\cap \Smax{\neq,=}{\mathcal{G}_\mathcal{F}^{d>2}\cup\mathcal{T}(\mathcal{G}_\mathcal{F}^2)}=&\emptyset,\\
              \Smax{\neq,=}{\mathcal{G}^0\cup\mathcal{G}^1\cup\mathcal{G}_\mathrm{co}^2\cup\mathcal{G}^\mathrm{om}\cup\mathcal{T}_\mathrm{co}(\mathcal{G}_\mathcal{F}^2)}\cap \Smax{\neq}{\mathcal{G}_\mathcal{F}^{d>2}\cup\mathcal{T}(\mathcal{G}_\mathcal{F}^2)}=&\emptyset,
        \end{aligned}
        \right.
    \end{equation*}
    where, by virtue of Lemma~\ref{lemma:no:om:elements:centralizer:x}, we have $\mathcal{G}_\mathcal{F}^{d>2}=\mathcal{G}_\mathcal{F}^=\cup\mathcal{G}_\mathcal{F}^\perp$. Corollary~\ref{cor:single:to:multiple:set:condition:third} consequently  yields the requirements
    \begin{subequations}
        \begin{equation}\label{eqn:alg:proof:help:7}
             \Smax{\neq}{\mathcal{G}^1\cup\mathcal{G}_\mathrm{co}^2\cup\mathcal{G}^\mathrm{om}\cup\mathcal{T}_\mathrm{co}(\mathcal{G}_\mathcal{F}^2)}\subseteq \Smin{0}{\mathcal{G}_\mathcal{F}^{d>2}\cup\mathcal{T}(\mathcal{G}_\mathcal{F}^2)},
        \end{equation}
        \begin{equation}\label{eqn:alg:proof:help:8}
              \Smax{\neq}{\mathcal{G}_\mathcal{F}^{\perp}\cup\mathcal{T}(\mathcal{G}_\mathcal{F}^2)}\subseteq \Smin{0}{\mathcal{G}^0\cup\mathcal{G}^1\cup\mathcal{G}_\mathrm{co}^2\cup\mathcal{G}^\mathrm{om}\cup\mathcal{T}_\mathrm{co}(\mathcal{G}_\mathcal{F}^2)}.
        \end{equation}
    \end{subequations}
    Combining conditions~\eqref{eqn:alg:proof:help:3} and~\eqref{eqn:alg:proof:help:5} furthermore yields
    \begin{align}\label{eqn:alg:proof:help:9}
        \Smax{\neq}{\mathcal{G}^1\cup\mathcal{G}_\mathrm{co}^2\cup\mathcal{T}_\mathrm{co}(\mathcal{G}_\mathcal{F}^2)\cup\mathcal{G}^\mathrm{om}}\cap\Smax{=}{\mathcal{G}^\mathrm{om}}=\emptyset.
    \end{align}
    We can now recognize that conditions~\eqref{eqn:alg:proof:help:7},~\eqref{eqn:alg:proof:help:8}, and~\eqref{eqn:alg:proof:help:9} are equivalent to conditions~\conditionref{cond:finiteness:2},~\conditionref{cond:finiteness:3}, and~\conditionref{cond:finiteness:4} of Theorem~\ref{main:theorem}, respectively. Moreover, we have already seen that the absence of a violation in the first step of the algorithm requires $\mathcal{G}_\mathrm{co}^\perp=\emptyset$, which is precisely condition~\conditionref{cond:finiteness:1} of Theorem~\ref{main:theorem}. Thus, it remains only to show that condition~\conditionref{cond:finiteness:0} holds, namely that $\g_{\mathcal{G}_\mathcal{F}}=\lie{\mathcal{G}_\mathcal{F}}$ is finite dimensional. Recall that $\mathcal{G}_\mathcal{F}=\mathcal{G}^0\cup\mathcal{G}_\mathcal{F}^2\cup\mathcal{G}_\mathcal{F}^=\cup\mathcal{G}_\mathcal{F}^\perp$, where $\mathcal{G}_\mathcal{F}^2=T(\mathcal{G}_\mathcal{F}^2)\cup T_\mathrm{co}(\mathcal{G}_\mathcal{F}^2)\cup R(\mathcal{G}_\mathcal{F}^2)$, and all unions are disjoint. Conditions~\eqref{eqn:alg:proof:help:2} and~\eqref{eqn:alg:proof:help:5} further imply that $\Smax{\neq}{\mathcal{G}_\mathcal{F}^2\cup \mathcal{G}_\mathcal{F}^\perp}\cap \Smax{=}{\mathcal{G}_\mathcal{F}^=}=\emptyset$. Hence, by virtue of Corollary~\ref{cor:important:theorem:commutators}, $[\mathcal{G}_\mathcal{F}^=,\mathcal{G}_\mathcal{F}^2\cup \mathcal{G}_\mathcal{F}^\perp]\subseteq\{0\}$. Moreover, by virtue of Lemma~\ref{lemma:diagonal:monomials:commute}, $[\mathcal{G}_\mathcal{F}^=,\mathcal{G}^0]\subseteq\{0\}$. Also, by virtue of conditions~\eqref{eqn:alg:proof:help:5} and~\eqref{eqn:alg:proof:help:11}, and Corollary~\ref{cor:single:to:multiple:set:condition:third}, one has
    \begin{equation*}
        \left\{
        \begin{aligned}
             \Smax{\neq}{T_\mathrm{co}(\mathcal{G}_\mathcal{F}^2)}\subseteq\Smin{0}{\mathcal{G}_\mathcal{F}^\perp\cup T(\mathcal{G}_\mathcal{F}^2)},\\
              \Smax{\neq}{\mathcal{G}_\mathcal{F}^\perp\cup T(\mathcal{G}_\mathcal{F}^2)}\subseteq\Smin{0}{T_\mathrm{co}(\mathcal{G}_\mathcal{F}^2)}.
        \end{aligned}
        \right.
    \end{equation*}
    Similarly, conditions~\eqref{eqn:alg:proof:help:5} and~\eqref{eqn:alg:proof:help:12}, together with Corollary~\ref{cor:single:to:multiple:set:condition:third}, yield
    \begin{equation*}
        \left\{
        \begin{aligned}
             \Smax{\neq}{R(\mathcal{G}_\mathcal{F}^2)}\subseteq\Smin{0}{\mathcal{G}_\mathcal{F}^\perp\cup T(\mathcal{G}_\mathcal{F}^2)},\\
              \Smax{\neq}{\mathcal{G}_\mathcal{F}^\perp\cup T(\mathcal{G}_\mathcal{F}^2)}\subseteq\Smin{0}{R(\mathcal{G}_\mathcal{F}^2)}.
        \end{aligned}
        \right.
    \end{equation*}
    Consequently, Theorem~\ref{important:theorem:commutators} implies that $[T_\mathrm{co}(\mathcal{G}_\mathcal{F}^2)\cup R(\mathcal{G}_\mathcal{F}^2),\mathcal{G}_\mathcal{F}^\perp\cup T(\mathcal{G}_\mathcal{F}^2)]\subseteq\{0\}$.
    
    Finally, condition~\eqref{eqn:alg:proof:help:4}, together with condition~\eqref{eqn:alg:proof:help:1}, yields $\Smax{=}{\mathcal{G}^0}\cap\Smax{\neq}{\mathcal{G}_\mathcal{F}^\perp\cup T(\mathcal{G}_\mathcal{F}^2)}=\emptyset$. Corollary~\ref{cor:important:theorem:commutators} then yields $[\mathcal{G}^0,\mathcal{G}_\mathcal{F}^\perp\cup T(\mathcal{G}_\mathcal{F}^2)]\subseteq\{0\}$. Thus, Lemma~\ref{lem:two:commuting:subsets:ideals:after:lieification} implies
    \begin{align*}
        \g_{\mathcal{G}_\mathcal{F}}=\lie{\mathcal{G}_\mathcal{F}^=}+\lie{\mathcal{G}^0\cup T_\mathrm{co}(\mathcal{G}_\mathcal{F}^2)\cup R(\mathcal{G}_\mathcal{F}^2)}+\lie{\mathcal{G}_\mathcal{F}^\perp\cup T(\mathcal{G}_\mathcal{F}^2)}.
    \end{align*}

    Since the generators in $\mathcal{G}_\mathcal{F}^=$ are diagonal, they commute by Lemma~\ref{lemma:diagonal:monomials:commute}. Consequently, the Lie algebra $\lie{\mathcal{G}_\mathcal{F}^=}$ is abelian and coincides with the real linear span of $\mathcal{G}_\mathcal{F}^=$, which is finite dimensional because $\mathcal{G}_\mathcal{F}^=$ is finite. Clearly, $\lie{\mathcal{G}^0\cup T_\mathrm{co}(\mathcal{G}_\mathcal{F}^2)\cup R(\mathcal{G}_\mathcal{F}^2)}$ is a subalgebra of $\lie{ \{g_\sigma^\gamma\in \hat{A}_n\,:\;|\gamma|\in\{0,2\}\}}$, which, by virtue of Proposition~\ref{prop:G:2:iso:sp}, is isomorphic to the $(2n^2+n+1)$-dimensional Lie algebra $\mathfrak{sp}(2n,\R)\oplus\R$~\cite{Arvind:1995}, and is therefore finite dimensional. Finally, the post-processing step guarantees that $\lie{\mathcal{G}_\mathcal{F}^\perp\cup T(\mathcal{G}_\mathcal{F}^2)}$ is finite dimensional. Hence, $\g_{\mathcal{G}_\mathcal{F}}$, as a vector-space sum of finite-dimensional Lie algebras, is itself finite dimensional. This completes the proof.

\end{proof}

\subsection{Supplementary pseudocode for Algorithm~\ref{alg:main:alg}}\label{app:subsection:app:pseudocode}
This subsection only provides a pseudocode formulation of Algorithm~\ref{alg:main:alg}, summarized in the main text, under the assumption that a terminating test for the residual algebra is available for the post-processing step in line~\ref{line:algorithm:residual-test}. Its purpose is purely auxiliary: the pseudocode serves as a precise and implementation-ready reference.

We make the assumption that such a terminating decision procedure is available to simplify the presentation of the pseudocode and, in particular, to simplify the subsequent runtime analysis in Section~\ref{app:sub:runtime:comparison}, where we derive a worst-case upper bound on the runtime of a direct implementation of the pseudocode. This assumption allows us to present the procedure as a binary decision algorithm and to account for the computational cost of the residual test through a single term, without having to specify which partial tests are performed, in which order they are applied, or how each of them contributes to the overall runtime. In practice, however, the available criteria for determining whether the residual Lie algebra is finite-dimensional are currently limited to specific cases. Accordingly, as discussed in the main text and illustrated in Figure~\ref{fig:visual:mode:matching:algorithm}, the post-processing step may remain inconclusive, leaving the dimensionality of the residual Lie algebra, and therefore also the dimensionality of the induced dynamical Lie algebra, undetermined. This possibility is also accounted for in the Python implementation of the algorithm in~\cite{Heib:2026:DFA:Alg}.

\begin{breakablealgorithm}
\caption{Visual mode-matching algorithm for deciding finiteness of $\langle\mathcal{F}\cup\mathcal{G}\rangle_{\mathrm{Lie}}$.}\label{alg:pseudocode}
\begin{algorithmic}[1]
\Require A finite non-empty set of free Hamiltonians $\mathcal{F}=\{X^{(\ell)}=\sum_{k=1}^nx_k^{(\ell)}(ia_k^\dagger a_k)\}_{\ell\in\mathcal{L}}$, a finite set of generators $\mathcal{G}=\{g_{\sigma_p}^{\gamma_p}\}_{p\in\mathcal{P}}\subseteq\hat{A}_n$, and access to a terminating decision procedure for determining whether the residual Lie algebra encountered in Step~\ref{step:pseudocode:3} is finite dimensional.
\Ensure A decision whether $\mathfrak{g}:=\langle\mathcal{F}\cup\mathcal{G}\rangle_{\mathrm{Lie}}$ is finite dimensional or infinite-dimensional.

\Statex
\proofbranchanchor{\getrefnumber{step:algorithm:1}}\label{step:pseudocode:1}\Statex \argmarker{Step~\ref{step:algorithm:1}. Preprocessing.}
\Statex

\lForEach{$K\in\{0,1,2,\mathrm{om},=,\perp\}$}{
    $\mathcal{G}^K \gets \mathcal{G}\cap\hat{A}_n^K$}

\Statex
\proofbranchanchor{\getrefnumber{step:algorithm:1:1}}\label{step:pseudocode:1:1}\Statex\Comment{\argmarker{Step~\ref{step:algorithm:1:1}. Basis reduction of free Hamiltonians.} Replace $\mathcal{F}$ by a basis $\mathcal{F}'$ of $\mathrm{span}(\mathcal{F})$ consisting solely of free Hamiltonians. }
\Statex Exemplary procedure to obtain such a basis $\mathcal{F}'$:
\State $\mathcal{F}'\gets\emptyset$
\ForAll{$\ell\in\mathcal{L}$}
    \lIf{$X^{(\ell)}\notin \vspan{\mathcal{F}'}$}{
    $\mathcal{F}'\gets \mathcal{F}'\cup\{X^{(\ell)}\}$}
    \Comment{Convention: $\vspan{\emptyset}:=\{0\}$}
\EndFor

\Statex
\proofbranchanchor{\getrefnumber{step:algorithm:1:2}}\label{step:pseudocode:1:2}\Statex\Comment{\argmarker{Step~\ref{step:algorithm:1:2}. Verification of $\boldsymbol{\mathcal{G}_\mathrm{co}^\perp=\emptyset}$.}}
\ForAll{$g_\sigma^\gamma\in \mathcal{G}^\perp$}
    \lIf{$\vec{\chi}_{\mathcal{F}'}(\gamma)\neq 0$}{\Return \enquote{\textsf{$\mathfrak{g}$ is infinite-dimensional}}}
\EndFor

\State $\mathcal{G}_\mathcal{F}^\perp\gets \mathcal{G}^\perp,\quad
       \mathcal{G}_\mathcal{F}^{=}\gets \mathcal{G}^{=}$

\Statex
\proofbranchanchor{\getrefnumber{step:algorithm:1:3}}\label{step:pseudocode:1:3}\Statex\Comment{\argmarker{Step~\ref{step:algorithm:1:3}. Splitting $\boldsymbol{\mathcal{G}^2}$.}}
\State $\mathcal{G}_\mathcal{F}^{2}\gets\emptyset,\quad
       \mathcal{G}_{\mathrm{co}}^{2}\gets\emptyset$
\ForAll{$g_\sigma^\gamma\in\mathcal{G}^2$}
    \leIf{$\vec{\chi}_{\mathcal{F}'}(\gamma)=0$}{$\mathcal{G}_\mathcal{F}^{2}\gets\mathcal{G}_\mathcal{F}^{2}\cup\{g_\sigma^\gamma\}$}{$\mathcal{G}_{\mathrm{co}}^{2}\gets\mathcal{G}_{\mathrm{co}}^{2}\cup\{g_\sigma^\gamma\}$}
\EndFor

\Statex
\proofbranchanchor{\getrefnumber{step:algorithm:2}}\label{step:pseudocode:2}\Statex \argmarker{Step~\ref{step:algorithm:2}. Visual mode-matching.}
\Statex
\Statex \Comment{Construct a table with columns $j\in\{1,\ldots,n\}$ and rows $\mathcal{G}^0$, $\mathcal{G}^1$, $\mathcal{G}^{2}_{\mathrm{co}}$, $\mathcal{G}^{\mathrm{om}}$, $\mathcal{G}^{=}_{\mathcal{F}}$, $\mathcal{G}^{2}_{\mathcal{F}}$, $\mathcal{G}^{\perp}_{\mathcal{F}}$.}

\State Rows
$R\in\{\mathcal{G}^0,\mathcal{G}^1,\mathcal{G}^{2}_{\mathrm{co}},\mathcal{G}^{\mathrm{om}},\mathcal{G}^{=}_{\mathcal{F}},\mathcal{G}^{2}_{\mathcal{F}},\mathcal{G}^{\perp}_{\mathcal{F}}\}$,
columns $j\in\{1,\ldots,n\}$.

\ForAll{$(R,j)\in\{\mathcal{G}^0,\mathcal{G}^1,\mathcal{G}^{2}_{\mathrm{co}},\mathcal{G}^{\mathrm{om}},\mathcal{G}^{=}_{\mathcal{F}},\mathcal{G}^{2}_{\mathcal{F}},\mathcal{G}^{\perp}_{\mathcal{F}}\}\times\{1,\ldots,n\}$}
    \State $\mathrm{Bg}(R,j)\gets\mathrm{white}$ \Comment{Initialize background matrix $\mathrm{Bg}\in\{\mathrm{white},\mathrm{green},\mathrm{blue},\mathrm{orange},\mathrm{red}\}^{7\times n}$}
    \State $\mathrm{Dot}_{\mathrm{g}}(R,j)\gets 0$ \Comment{Initialize green-dot-matrix $\mathrm{Dot}_{\mathrm{g}}\in\{0,1\}^{7\times n}$}
    \State $\mathrm{Dot}_{\mathrm{b}}(R,j)\gets 0$ \Comment{Initialize blue-dot-matrix $\mathrm{Dot}_{\mathrm{b}}\in\{0,1\}^{7\times n}$}
\EndFor

\State $E\gets\emptyset$ \Comment{Initialize edge list}

\Statex
\proofbranchanchor{\getrefnumber{step:algorithm:2:1}}\label{step:pseudocode:2:1}\Statex\Comment{\argmarker{Step~\ref{step:algorithm:2:1}. Processing $\boldsymbol{\mathcal{G}_\mathcal{F}^\perp}$.}}
\ForAll{$g_\sigma^\gamma\in \mathcal{G}_\mathcal{F}^\perp$}
    \ForAll{$j\in S^\neq(\gamma)$}
        \lIf{$\mathrm{Bg}(\mathcal{G}_\mathcal{F}^\perp,j)=\mathrm{blue}$}{\Return \enquote{\textsf{$\mathfrak{g}$ is infinite-dimensional}}}
        \State $\mathrm{Dot}_{\mathrm{g}}(\mathcal{G}^{\perp}_{\mathcal{F}},j)\gets 1$
        \ForAll{$\mathcal{S}\in\{\mathcal{G}^0,\mathcal{G}^1,\mathcal{G}^{2}_{\mathrm{co}},\mathcal{G}^{\mathrm{om}},\mathcal{G}^{=}_{\mathcal{F}}\}$}
            \lIf{$\mathrm{Bg}(\mathcal{S},j)=\mathrm{white}$}{$\mathrm{Bg}(\mathcal{S},j)\gets \mathrm{red}$}
        \EndFor
        \lIf{$\mathrm{Bg}(\mathcal{G}_\mathcal{F}^{2},j)=\mathrm{white}$}{$\mathrm{Bg}(\mathcal{G}_\mathcal{F}^{2},j)\gets \mathrm{orange}$}
        \lIf{$\mathrm{Bg}(\mathcal{G}_\mathcal{F}^{\perp},j)=\mathrm{white}$}{$\mathrm{Bg}(\mathcal{G}_\mathcal{F}^{\perp},j)\gets \mathrm{green}$}
    \EndFor

    \ForAll{$j\in S^=(\gamma)$}
        \lIf{$\mathrm{Bg}(\mathcal{G}_\mathcal{F}^\perp,j)=\mathrm{green}$}{\Return \enquote{\textsf{$\mathfrak{g}$ is infinite-dimensional}}}
        \State $\mathrm{Dot}_{\mathrm{b}}(\mathcal{G}^{\perp}_{\mathcal{F}},j)\gets 1$
        \ForAll{$\mathcal{S}\in\{\mathcal{G}^1,\mathcal{G}^{2}_{\mathrm{co}},\mathcal{G}^{\mathrm{om}},\mathcal{G}^{=}_{\mathcal{F}},\mathcal{G}_\mathcal{F}^{2},\mathcal{G}_\mathcal{F}^{\perp}\}$}
            \lIf{$\mathrm{Bg}(\mathcal{S},j)=\mathrm{white}$}{$\mathrm{Bg}(\mathcal{S},j)\gets \mathrm{blue}$}
        \EndFor
    \EndFor
\EndFor

\Statex
\proofbranchanchor{\getrefnumber{step:algorithm:2:2}}\label{step:pseudocode:2:2}\Statex\Comment{\argmarker{Step~\ref{step:algorithm:2:2}. Processing $\boldsymbol{\mathcal{G}^1}$, $\boldsymbol{\mathcal{G}_\mathrm{co}^2}$, $\boldsymbol{\mathcal{G}^\mathrm{om}}$, $\boldsymbol{\mathcal{G}_\mathcal{F}^=}$.}}
\ForAll{$\mathcal{S}\in\{\mathcal{G}^1,\mathcal{G}^{2}_{\mathrm{co}},\mathcal{G}^{\mathrm{om}},\mathcal{G}^{=}_{\mathcal{F}}\}$}
    \ForAll{$g_\sigma^\gamma\in \mathcal{S}$}
        \ForAll{$j\in S^\neq(\gamma)$}
            \lIf{$\mathrm{Bg}(\mathcal{S},j)=\mathrm{blue}\ \lor\ \mathrm{Bg}(\mathcal{S},j)=\mathrm{red}$}{\Return \enquote{\textsf{$\mathfrak{g}$ is infinite-dimensional}}}
            \State $\mathrm{Dot}_{\mathrm{g}}(\mathcal{S},j)\gets 1$
            \ForAll{$\mathcal{S}'\in\{\mathcal{G}^1,\mathcal{G}^{2}_{\mathrm{co}},\mathcal{G}^{\mathrm{om}},\mathcal{G}^{=}_{\mathcal{F}},\mathcal{G}_\mathcal{F}^{2}\}$}
                \lIf{$\mathrm{Bg}(\mathcal{S}',j)=\mathrm{white}$}{$\mathrm{Bg}(\mathcal{S}',j)\gets \mathrm{green}$}
            \EndFor
        \EndFor

        \ForAll{$j\in S^=(\gamma)$}
            \lIf{$\mathrm{Bg}(\mathcal{S},j)=\mathrm{green}\ \lor\ \mathrm{Bg}(\mathcal{S},j)=\mathrm{red}$}{\Return \enquote{\textsf{$\mathfrak{g}$ is infinite-dimensional}}}
            \State $\mathrm{Dot}_{\mathrm{b}}(\mathcal{S},j)\gets 1$
            \ForAll{$\mathcal{S}'\in\{\mathcal{G}^1,\mathcal{G}^{2}_{\mathrm{co}},\mathcal{G}^{\mathrm{om}},\mathcal{G}^{=}_{\mathcal{F}},\mathcal{G}_\mathcal{F}^{2}\}$}
                \lIf{$\mathrm{Bg}(\mathcal{S}',j)=\mathrm{white}$}{$\mathrm{Bg}(\mathcal{S}',j)\gets \mathrm{blue}$}
            \EndFor
        \EndFor
    \EndFor
\EndFor

\Statex
\proofbranchanchor{\getrefnumber{step:algorithm:2:3}}\label{step:pseudocode:2:3}\Statex\Comment{\argmarker{Step~\ref{step:algorithm:2:3}. Processing $\boldsymbol{\mathcal{G}^0}$.}}
\ForAll{$g_\sigma^\gamma\in \mathcal{G}^0\setminus\{g_+^0=2i\}$}
    \State $\{j\}\gets S^=(\gamma)$
    \lIf{$\mathrm{Bg}(\mathcal{G}^0,j)=\mathrm{red}$}{\Return \enquote{\textsf{$\mathfrak{g}$ is infinite-dimensional}}}
    \State $\mathrm{Dot}_{\mathrm{b}}(\mathcal{G}^0,j)\gets 1$
    \lIf{$\mathrm{Bg}(\mathcal{G}_\mathcal{F}^{2},j)=\mathrm{white}$}{$\mathrm{Bg}(\mathcal{G}_\mathcal{F}^{2},j)\gets \mathrm{green}$}
\EndFor

\Statex
\proofbranchanchor{\getrefnumber{step:algorithm:2:4}}\label{step:pseudocode:2:4}\Statex\Comment{\argmarker{Step~\ref{step:algorithm:2:4}. Processing $\boldsymbol{\mathcal{G}_\mathcal{F}^2}$.}}
\ForAll{$g_\sigma^\gamma\in \mathcal{G}_\mathcal{F}^{2}$}
    \State $\{p,q\}\gets S^\neq(\gamma)$
    \lIf{$\mathrm{Bg}(\mathcal{G}_\mathcal{F}^{2},p)=\mathrm{blue}\ \lor\ \mathrm{Bg}(\mathcal{G}_\mathcal{F}^{2},q)=\mathrm{blue}$}{\Return \enquote{\textsf{$\mathfrak{g}$ is infinite-dimensional}}}
    \State $\mathrm{Dot}_{\mathrm{g}}(\mathcal{G}_\mathcal{F}^{2},p)\gets 1,\quad
           \mathrm{Dot}_{\mathrm{g}}(\mathcal{G}_\mathcal{F}^{2},q)\gets 1$
    \lIf{$\{p,q\}\notin E$}{$E\gets E\cup\{\{p,q\}\}$}
\EndFor

\lIf{$\exists\,m\in\mathbb{N}_{>0}$ and
    $\{\{p_j,q_j\}\in E:\; p_{j+1}=q_j,\ \forall j\in\{1,\ldots,m-1\}\}_{j=1}^{m}$ such that $\mathrm{Bg}(\mathcal{G}_\mathcal{F}^{2},p_1)=\mathrm{green}$ and $\mathrm{Bg}(\mathcal{G}_\mathcal{F}^{2},q_m)=\mathrm{orange}$}{\Return \enquote{\textsf{$\mathfrak{g}$ is infinite-dimensional}}}

\Statex
\proofbranchanchor{\getrefnumber{step:algorithm:3}}\label{step:pseudocode:3}\Statex \argmarker{Step~\ref{step:algorithm:3}. Post-processing.}
\Statex

\State $\mathcal{S}\gets\emptyset$
\ForAll{$g_\sigma^\gamma\in \mathcal{G}_\mathcal{F}^{2}$}
    \State $\{p,q\}\gets S^\neq(\gamma)$
    \State \algorithmicif\ $\exists\,m\in\mathbb{N}_{>0}$ and $\{\{p_j,q_j\}\in E:\; p_{j+1}=q_j,\ \forall j\in\{1,\ldots,m-1\}\}_{j=1}^{m}$ such that $p_1\in\{p,q\}$ and $\mathrm{Bg}(\mathcal{G}_\mathcal{F}^{2},q_m)=\mathrm{orange}$
        \algorithmicthen\ $\mathcal{S}\gets \mathcal{S}\cup\{g_\sigma^\gamma\}$
\EndFor

\lIf{\proofbranchanchor{\arabic{ALG@line}}\label{line:algorithm:residual-test}$\lie{\mathcal{G}_\mathcal{F}^{\perp}\cup\mathcal{S}}$ is infinite-dimensional}{\Return \enquote{\textsf{$\mathfrak{g}$ is infinite-dimensional}}}

\State \Return \enquote{\textsf{$\mathfrak{g}$ is finite dimensional}}
\end{algorithmic}
\end{breakablealgorithm}

\subsection{Runtime analysis}\label{app:sub:runtime:comparison}

In this subsection, we want to derive a detailed runtime estimate for Algorithm~\ref{alg:pseudocode}. Note that the purpose of this analysis is not to determine an optimal or asymptotically tight bound. Instead, we derive a simple and conservative worst-case upper bound for a direct implementation of the pseudocode provided in the text above. A software implementation of Algorithm~\ref{alg:pseudocode} is provided by the software package \textsc{bosonic-dla-finiteness}~\cite{Heib:2026:DFA:Alg}, subject to the limitation that, in Step~\ref{step:pseudocode:3}, only partial criteria for determining whether the residual Lie algebra is finite dimensional are available in place of the assumed terminating decision procedure. However, the following discussion concerns only the pseudocode itself and does not depend on the concrete implementation choices made in that software.

Let us begin by recalling the asymptotic notation employed for this purpose, and let $\varphi,\psi:\Np{}\to\R$ be two functions. Then, $\varphi(n)\in\mathcal{O}(\psi(n))$ if and only if there exists a positive real constant $C>0$ and a non-negative integer $n_0\in\Np{}$ such that $|\varphi(n)|\leq C|\psi(n)|$ for all $n\geq n_0$~\cite{Cormen:2009}. Thus, $\mathcal{O}(\psi(n))$ provides an asymptotic upper bound for $\varphi$. In the following, we use the analogous notation for functions depending on several input-size parameters.

For the subsequent runtime discussion, we employ a unit-cost computational model in which elementary operations on the stored scalar quantities, such as addition, multiplication, comparison, access to and modification of table entries, or insertion into and membership tests in a finite set, require $\mathcal{O}(1)$ time. Moreover, we assume that a generator $g_\sigma^\gamma$ is stored as a tuple $(\sigma,\gamma=(\alpha,\beta))$. Thus, computing the degree of a generator $g_\sigma^\gamma$, determining to which one of the six classes $\mathcal{G}^K$ with $K\in\{0,1,2,\mathrm{om},=,\perp\}$ it belongs, or computing either one of the sets $S^\neq(\gamma)$ and $S^=(\gamma)$ requires a scan of at most $n$ mode positions and therefore at most $\mathcal{O}(n)$ elementary operations. Likewise, the computation of $\x{\vec{X}}{\gamma}$ requires $\mathcal{O}(n)$ elementary operations. The costs of parsing the input Hamiltonian $iH(t)$ and of constructing the free Hamiltonians and generators are not included in the following estimate.

For a well-defined runtime estimate, we assume that the input set of free Hamiltonians $\mathcal{F}$ is supplied as a finite set. Moreover, we define the quantities $f:=|\mathcal{F}|$, $g:=|\mathcal{G}|$, and $f_\mathrm{red}:=|\mathcal{F}'|$, where $\mathcal{F}'$ denotes the basis obtained in Step~\ref{step:pseudocode:1:1} of Algorithm~\ref{alg:pseudocode}. Identifying every free Hamiltonian with its coefficient vector in $\R^n$, one has $f_\mathrm{red}=\dim(\vspan{\mathcal{F}})\leq \min\{f,n\}$, because, for $n$ modes, there can only exist at most $n$ linearly independent free Hamiltonians.

In order to state a more explicit runtime estimate, we further define the quantities
\begin{align*}
    g_0&:=|\mathcal{G}^0|,\;&\; g_1&:=|\mathcal{G}^1|,\;&\;g_2&:=|\mathcal{G}^2|,\;&\; g_{\mathrm{om}}&:=|\mathcal{G}^{\mathrm{om}}|,\;&\;g_{=}&:=|\mathcal{G}^=|,\;&\;g_\perp&:=|\mathcal{G}^\perp|.
\end{align*}
Since the sets $\mathcal{G}^K$ with $K\in\{0,1,2,\mathrm{om},=,\perp\}$ are pairwise disjoint, it holds that $g=g_0+g_1+g_2+g_{\mathrm{om}}+g_{=}+g_\perp$. Motivated by splitting the set $\mathcal{G}^2$ into the two disjoint sets $\mathcal{G}_\mathcal{F}^2$ and $\mathcal{G}_\mathrm{co}^2$, we likewise define the quantities $g_{2,\mathcal{F}}:=|\mathcal{G}_{\mathcal{F}}^2|$ and $g_{2,\mathrm{co}}:=|\mathcal{G}_{\mathrm{co}}^2|$, which consequently satisfy $g_2=g_{2,\mathcal{F}}+g_{2,\mathrm{co}}$. Finally, let $e:=|E|$ denote the number of distinct edges created in Step~\ref{step:pseudocode:2:4}. Since every generator from $\mathcal{G}_{\mathcal{F}}^2$ contributes at most one edge between two distinct mode indices, and there can be at most $n$ distinct dots these edges connect, one has $e\leq \min\{g_{2,\mathcal{F}},n(n-1)/2\}$.

Before deriving the runtime estimate, we need to clarify how the graph-theoretic conditions in the pseudocode are to be evaluated. We assume that the edge set $E$ is stored using adjacency lists, and charge the membership test in Step~\ref{step:pseudocode:2:4} $\mathcal{O}(1)$ time under the stated unit-cost model. The test for the existence of a walk is understood as an ordinary reachability test in the undirected graph $G(\{1,\ldots,n\},E)$. Such a test requires $\mathcal{O}(n+e)$ elementary operations~\cite{Cormen:2009}.

Finally, the test whether $\lie{\mathcal{G}_{\mathcal{F}}^\perp\cup\mathcal{S}}$ is infinite-dimensional in Step~\ref{step:pseudocode:3} is not specified by a concrete subroutine. We therefore define the set $\mathcal{R}:=\mathcal{G}_{\mathcal{F}}^\perp\cup\mathcal{S}$ and denote the runtime of a procedure carrying out this final investigation by $T_{\mathrm{res}}(\mathcal{R})$. Thus, the runtime estimate below separates the explicitly stated operations in Algorithm~\ref{alg:pseudocode} from the cost of this residual Lie-algebraic investigation.

\begin{proposition}\label{prop:runtime:alg:visual:mode:matching}
    The runtime $\mathrm{Rt}(\text{Alg.~\ref{alg:pseudocode}},\mathcal{F},\mathcal{G})$ of a direct implementation of Algorithm~\ref{alg:pseudocode} satisfies
    \begin{align*}
        \mathrm{Rt}(\text{Alg.~\ref{alg:pseudocode}},\mathcal{F},\mathcal{G})&\in\mathcal{O}\left(ng + nf_\mathrm{red}(ff_\mathrm{red}+g_\perp+g_2)+eg_{2,\mathcal{F}}+T_\mathrm{res}(\mathcal{R})\right),
    \end{align*}
    where both
    \begin{align*}
        \mathcal{O}\left(ng + nf_\mathrm{red}(ff_\mathrm{red}+g_\perp+g_2)+eg_{2,\mathcal{F}}+T_\mathrm{res}(\mathcal{R})\right)&\subseteq \mathcal{O}\left(n^2(nf+g)+T_\mathrm{res}(\mathcal{R})\right),\\
        \mathcal{O}\left(ng + nf_\mathrm{red}(ff_\mathrm{red}+g_\perp+g_2)+eg_{2,\mathcal{F}}+T_\mathrm{res}(\mathcal{R})\right)&\subseteq\mathcal{O}\left(n g^2+n^2(nf+g)+T_\mathrm{res}(\mathcal{R})\right)
    \end{align*}
    hold.
\end{proposition}

\begin{proof}
    Algorithm~\ref{alg:pseudocode} first decomposes $\mathcal{G}$ into the six pairwise disjoint components $\mathcal{G}^0$, $\mathcal{G}^1$, $\mathcal{G}^2$, $\mathcal{G}^{\mathrm{om}}$, $\mathcal{G}^=$, and $\mathcal{G}^\perp$. For every generator, determining its class requires at most a constant number of scans of the $n$ mode positions. Thus, the decomposition requires at most $\mathcal{O}(ng)$ elementary operations. Note that for the proof we assume that $g\neq 0$, unless stated otherwise.

    We proceed with the basis reduction from Step~\ref{step:pseudocode:1:1}. We assume that the exemplary procedure stated in the pseudocode is implemented. Let $r_\ell$, with $0\leq r_\ell\leq f_\mathrm{red}\leq n$, denote the number of free Hamiltonians $X^{(\ell')}\in\mathcal{F}'$ that have already been obtained before the $\ell$-th free Hamiltonian in $\mathcal{F}$ is considered. Determining whether $X^{(\ell)}\in\vspan{\mathcal{F}'}$ is equivalent to determining whether the set $\mathcal{F}'\cup\{X^{(\ell)}\}$ is linearly dependent. This amounts to a row-reduction of the $n\times (r_\ell+1)$ matrix whose columns are the coefficient vectors of the elements of $\mathcal{F}'\cup\{X^{(\ell)}\}$. Standard Gaussian elimination of an $n\times k$ matrix requires $\mathcal{O}(nk\cdot\min\{n,k\})\subseteq\mathcal{O}(nk^2)$ elementary operations~\cite{Golub:2013}. Consequently, checking whether $X^{(\ell)}$ is linearly dependent on the elements of $\mathcal{F}'$ requires at most $\mathcal{O}(n(r_\ell+1)^2)$ time. The complete basis reduction therefore has runtime

    \begin{align*}
        \mathcal{O}\left(n\sum_{\ell=1}^f(r_\ell+1)^2\right)\subseteq\mathcal{O}\left(nf (f_\mathrm{red}+1)^2\right)=\mathcal{O}\left(nf f_\mathrm{red}^2\right),
    \end{align*}
    because $r_\ell\leq f_\mathrm{red}$ for all $\ell\in\{1,\ldots,f\}$ and $f_\mathrm{red}\geq 1$.

    In Step~\ref{step:pseudocode:1:2}, the algorithm computes $\vec{\chi}_{\mathcal{F}'}(\gamma)$ for every generator $g_\sigma^\gamma\in\mathcal{G}^\perp$. The vector $\vec{\chi}_{\mathcal{F}'}(\gamma)$ has $f_\mathrm{red}$ components, each of which requires, by the discussion at the beginning of this subsection, $\mathcal{O}(n)$ elementary operations. Hence, one such computation requires $\mathcal{O}(nf_\mathrm{red})$ time, and all computations in Step~\ref{step:pseudocode:1:2} require at most $\mathcal{O}(nf_\mathrm{red}g_\perp)$ elementary operations. The same computation is subsequently carried out for every generator in $\mathcal{G}^2$ to construct $\mathcal{G}_{\mathcal{F}}^2$ and $\mathcal{G}_{\mathrm{co}}^2$ in Step~\ref{step:pseudocode:1:3}, which contributes another $\mathcal{O}(nf_\mathrm{red}g_2)$ elementary operations. Therefore, the complete preprocessing step has runtime
    \begin{align*}
        \mathcal{O}\left(ng+nff_\mathrm{red}^2+nf_\mathrm{red}(g_\perp+g_2)\right).
    \end{align*}

    We now proceed with the visual mode-matching part, i.e., the second step. Initializing the three arrays $\mathrm{Bg}$, $\mathrm{Dot}_{\mathrm{g}}$, and $\mathrm{Dot}_{\mathrm{b}}$, each of which has seven rows and $n$ columns, requires $\mathcal{O}(n)$ elementary operations. Initializing the empty edge set $E$ requires $\mathcal{O}(1)$ time.

    In Step~\ref{step:pseudocode:2:1}, the algorithm computes $S^\neq(\gamma)$ and $S^=(\gamma)$ for every generator in $\mathcal{G}_{\mathcal{F}}^\perp$. Computing either set requires at most $\mathcal{O}(n)$ time. For every mode index contained in either set, only a fixed number of table entries are inspected or modified, since the respective inner loops range over a fixed number of rows. Hence, Step~\ref{step:pseudocode:2:1} contributes at most $\mathcal{O}(ng_\perp)$ elementary operations.

    Similarly, Step~\ref{step:pseudocode:2:2} considers all generators from $\mathcal{G}^1$, $\mathcal{G}_{\mathrm{co}}^2$, $\mathcal{G}^{\mathrm{om}}$, and $\mathcal{G}_{\mathcal{F}}^=$. For each such generator, the two sets $S^\neq(\gamma)$ and $S^=(\gamma)$ are computed, while every mode index contained in either set leads to a fixed number of table operations. The runtime of this step is therefore bounded by $\mathcal{O}(n(g_1+g_{2,\mathrm{co}}+g_{\mathrm{om}}+g_{\mathrm{=}}))$.
    
    In Step~\ref{step:pseudocode:2:3}, computing $S^=(\gamma)$ and processing the resulting mode indices for every generator from $\mathcal{G}^0$ requires analogously at most $\mathcal{O}(ng_0)$ further operations.

    In Step~\ref{step:pseudocode:2:4}, the set $S^\neq(\gamma)=\{p,q\}$ is computed for every generator from $\mathcal{G}_{\mathcal{F}}^2$. Computing this set requires at most $\mathcal{O}(n)$ time, while inspecting the two relevant table fields and adding the corresponding edge to $E$ requires only $\mathcal{O}(1)$ additional time under the assumed unit-cost model. This loop therefore contributes at most $\mathcal{O}(ng_{2,\mathcal{F}})$ elementary operations. After processing all generators from $\mathcal{G}_{\mathcal{F}}^2$, the algorithm determines whether a vertex with green background is connected to a vertex with orange background. As discussed above, this requires one graph search and therefore at most $\mathcal{O}(n+e)$ further operations. Consequently, the complete visual mode-matching part has runtime
    \begin{align*}
        &\mathcal{O}\bigl(n+ng_\perp+n(g_1+g_{2,\mathrm{co}}+g_{\mathrm{om}}+g_{=})+ng_0+ng_{2,\mathcal{F}}+n+e\bigr)\subseteq\mathcal{O}(n(g+1)+e),
    \end{align*}
    where $\mathcal{O}(n(g+1)+e)=\mathcal{O}(ng+e)$ if $\mathcal{G}\neq\emptyset$.

    It remains to discuss the third step of the algorithm, i.e., the post-processing step. Here, the algorithm loops first over all $g_{2,\mathcal{F}}$ generators from $\mathcal{G}_{\mathcal{F}}^2$. For every such generator, it first computes $S^\neq(\gamma)=\{p,q\}$, which requires $\mathcal{O}(n)$ time. It then determines whether either $p$ or $q$ is connected to a vertex with orange background. A direct implementation performs a constant number of graph searches for every generator, and each search requires at most $\mathcal{O}(n+e)$ elementary operations. Thus, the construction of $\mathcal{S}$ contributes a runtime scaling with
    \begin{align*}
        \mathcal{O}\left(g_{2,\mathcal{F}}(n+n+e)\right)=\mathcal{O}\left(g_{2,\mathcal{F}}(n+e)\right).
    \end{align*}
    The final investigation determining whether $\lie{\mathcal{R}}$ is finite dimensional contributes, by definition, $T_{\mathrm{res}}(\mathcal{R})$ further operations.

    Combining all contributions yields
    \begin{align*}
        \mathrm{Rt}(\text{Alg.~\ref{alg:pseudocode}},\mathcal{F},\mathcal{G})&\in\mathcal{O}\left(ng+nf f_\mathrm{red}^2+nf_\mathrm{red}(g_\perp+g_2)+ng+e+g_{2,\mathcal{F}}(n+e)+T_\mathrm{res}(\mathcal{R})\right)\\
        &\subseteq\mathcal{O}\left(ng + nf_\mathrm{red}(ff_\mathrm{red}+g_\perp+g_2)+eg_{2,\mathcal{F}}+T_\mathrm{res}(\mathcal{R})\right).
    \end{align*}
    Since $e\leq\min\{g_{2,\mathcal{F}},n(n-1)/2\}$, it holds both that
    \begin{align*}
        \mathrm{Rt}(\text{Alg.~\ref{alg:pseudocode}},\mathcal{F},\mathcal{G})\in\mathcal{O}\left(ng + nf_\mathrm{red}(ff_\mathrm{red}+g_\perp+g_2)+g_{2,\mathcal{F}}^2+T_\mathrm{res}(\mathcal{R})\right)\subseteq\mathcal{O}\left(ng^2 + nf_\mathrm{red}(ff_\mathrm{red}+g)+T_\mathrm{res}(\mathcal{R})\right),
    \end{align*}
    and
    \begin{align*}
        \mathrm{Rt}(\text{Alg.~\ref{alg:pseudocode}},\mathcal{F},\mathcal{G})\in\mathcal{O}\left(ng + nf_\mathrm{red}(ff_\mathrm{red}+g_\perp+g_2)+n^2g_{2,\mathcal{F}}+T_\mathrm{res}(\mathcal{R})\right)\subseteq \mathcal{O}\left(n^2g + nf_\mathrm{red}(ff_\mathrm{red}+g)+T_\mathrm{res}(\mathcal{R})\right).
    \end{align*}
    The inequality $f_\mathrm{red}\leq\min\{f,n\}$  yields therefore
    \begin{align*}
        \mathrm{Rt}(\text{Alg.~\ref{alg:pseudocode}},\mathcal{F},\mathcal{G})\in\mathcal{O}\left(ng^2 + n^2(nf+g)+T_\mathrm{res}(\mathcal{R})\right),
    \end{align*}
    as well as
    \begin{align*}
        \mathrm{Rt}(\text{Alg.~\ref{alg:pseudocode}},\mathcal{F},\mathcal{G})\in \mathcal{O}\left(n^2g + n^2(nf+g)+T_\mathrm{res}(\mathcal{R})\right)\subseteq \mathcal{O}\left(n^2(nf+g)+T_\mathrm{res}(\mathcal{R})\right),
    \end{align*}
    as claimed. Every early return in the preprocessing or visual mode-matching steps can only decrease this worst-case runtime.

    Finally, consider the case $g=0$, i.e., the case $\mathcal{G}=\emptyset$. In this case, no computations must be performed in Steps~\ref{step:pseudocode:1:2},~\ref{step:pseudocode:1:3},~\ref{step:pseudocode:2:1}-\ref{step:pseudocode:2:4}, and~\ref{step:pseudocode:3}. Thus, by the discussion above, the runtime of Algorithm~\ref{alg:pseudocode} reduces to
    \begin{align*}
        \mathrm{Rt}(\text{Alg.~\ref{alg:pseudocode}},\mathcal{F},\mathcal{G})&\in\mathcal{O}\left(nf f_\mathrm{red}^2+n\right)\subseteq\mathcal{O}\left(nf f_\mathrm{red}^2\right)\subseteq\mathcal{O}\left(ng + nf_\mathrm{red}(ff_\mathrm{red}+g_\perp+g_2)+eg_{2,\mathcal{F}}+T_\mathrm{res}(\mathcal{R})\right).
    \end{align*}
    Thus, the claim is correct for all $g\geq 0$.
\end{proof}

No unconditional bound on $T_{\mathrm{res}}(\mathcal{R})$ follows from the pseudocode alone, because the final instruction in Step~\ref{step:pseudocode:3} does not prescribe how the remaining Lie-algebraic investigation is to be carried out. In particular, a direct generation of iterated commutators need not terminate when the resulting Lie algebra is infinite-dimensional. Thus, if this investigation is not treated as an oracle, the runtime of the complete binary decision additionally depends on the concrete procedure chosen for this purpose. The remaining operations explicitly described in the pseudocode nevertheless have polynomial runtime in $n$, $f$, and $g$.

We want to emphasize that these estimates are deliberately conservative worst-case upper bounds for a direct implementation of the pseudocode. Their purpose is only to demonstrate that all explicitly specified preprocessing, visual mode-matching, graph-search, and post-processing steps terminate after a polynomial number of elementary operations in the sizes of the supplied sets and the number of modes; no claim of asymptotic optimality is made.

At last, we want to discuss the runtime of the algorithm in the case in which $\vspan{\mathcal{F}}=\vspan{g_+^{\tau_k}\,:\,k\in\{1,\ldots,n\}}$ and $|\mathcal{F}|=n$, equivalent to the situation considered in~\cite{Bruschi:Xuereb:2024}. In this situation, the coefficient vectors of the elements of $\mathcal{F}$ form a basis of $\R^n$. Hence, one may assume that $\mathcal{F}'=\mathcal{F}$, and no basis reduction is required. Moreover, as discussed in the proof of Corollary~\ref{cor:original:setting}, for every multi-index $\gamma=(\alpha,\beta)\in\Np{2n}$, one has $\vec{\chi}_\mathcal{F}(\gamma)=0$ if and only if $\alpha=\beta$. Consequently, $\mathcal{G}_\mathcal{F}^2=\emptyset$, $\mathcal{G}^\perp=\mathcal{G}_\mathrm{co}^\perp$ and $\mathcal{G}^2=\mathcal{G}_\mathrm{co}^2$. After decomposing $\mathcal{G}$ into its six classes, Step~\ref{step:pseudocode:1:2} therefore reduces to checking whether $\mathcal{G}^\perp$ is non-empty. If it is, the algorithm immediately terminates, as it determines that the induced Lie algebra is infinite-dimensional. Otherwise, $\mathcal{G}_\mathcal{F}^\perp=\emptyset$. The splitting of $\mathcal{G}^2$ in Step~\ref{step:pseudocode:1:3} can likewise be performed without evaluating $\vec{\chi}_\mathcal{F}$.

Thus, if the algorithm reaches the visual mode-matching step, both $\mathcal{G}_\mathcal{F}^\perp$ and $\mathcal{G}_\mathcal{F}^2$ are consequently empty. Therefore, Step~\ref{step:pseudocode:2:1} and Step~\ref{step:pseudocode:2:4} can both be skipped. This further implies that Step~\ref{step:pseudocode:2:3} can be omitted, since no red fields have been produced and its only remaining modification of the table concerns the irrelevant row associated with $\mathcal{G}_\mathcal{F}^2$.  Moreover, the post-processing step need not be performed because $\mathcal{R}\subseteq\mathcal{G}_\mathcal{F}^\perp\cup\mathcal{G}_\mathcal{F}^2=\emptyset$. Retaining the $\mathcal{O}(ng)$ cost of the initial decomposition of $\mathcal{G}$, but omitting the aforementioned unnecessary steps, therefore yields, for $\mathcal{G}\neq\emptyset$,
\begin{align*}
    \mathrm{Rt}(\text{Alg.~\ref{alg:pseudocode}},\mathcal{F},\mathcal{G})&\in\mathcal{O}\left(ng +n+n(g_1+g_{2,\mathrm{co}}+g_\mathrm{om}+g_=)\right)\subseteq\mathcal{O}(ng).
\end{align*}

\section{Specific commutation relations}\label{app:commutation:table}

In this appendix, we collect explicit commutation relations and identify vertex elements of selected graphs displayed earlier with elements of the skew-hermitian Weyl algebra $\hat{A}_n$.

\subsection{The symplectic Lie algebra \texorpdfstring{$\mathfrak{sp}(2\cdot 2,\R)$}{sp(2 x 2, R)}}

In Appendix~\ref{app:sub:realizations:of:algebras}, we discussed the real symplectic Lie algebra $\mathfrak{sp}(2m,\R)$ and visualized the case $m=2$, since the symplectic Lie algebra plays an important role in the main result of this work. Here we present the correspondence between the vertex elements of the graph and the generators $g_\sigma^\gamma\in \hat{A}_n^0\oplus\hat{A}_n^2$, and we list the corresponding commutation relations explicitly.

The vertex elements of the graph displayed in Figure~\ref{fig:sympletic:algebra} may be identified as follows, where the symbol \enquote{$\leftrightarrow$} denotes the chosen identification of a graph vertex with the displayed element of $\hat{A}_n$.

\begin{argbranches}
    \item[Mode-mixers.] The mode-mixing, or beam-splitting, operators $bs_\pm$ are
\begin{align*}
    bs_+&\leftrightarrow i\left(a_1a_2^\dag +a_1^\dag a_2\right)=g_+^{(\iota_1,\iota_2)},\\
    bs_-&\leftrightarrow a_1a_2^\dag-a_1^\dag a_2=g_-^{(\iota_1,\iota_2)}.
\end{align*}
     \item[Two-mode squeezers.] The two-mode-squeezing operators $t_\pm$ are
\begin{align*}
    t_+&\leftrightarrow i\left(a_1a_2+a_1^\dag a_2^\dag\right)=g_+^{(\iota_1+\iota_2,0)},\\
    t_-&\leftrightarrow a_1a_2-a_1^\dag a_2^\dag=g_-^{(\iota_1+\iota_2,0)}.
\end{align*}
    \item[Single-mode squeezers.] The single-mode-squeezing operators are
\begin{align*}
    s_{++}&\leftrightarrow i\left(a_1^2+(a_1^\dag)^2\right)+i\left(a_2^2+(a_2^\dag)^2\right)=g_+^{(2\iota_1,0)}+g_+^{(2\iota_2,0)},\\
    s_{+-}&\leftrightarrow i\left(a_1^2+(a_1^\dag)^2\right)-i\left(a_2^2+(a_2^\dag)^2\right)=g_+^{(2\iota_1,0)}-g_+^{(2\iota_2,0)},\\
    s_{-+}&\leftrightarrow \left(a_1^2-(a_1^\dag)^2\right)+\left(a_2^2-(a_2^\dag)^2\right)=g_-^{(2\iota_1,0)}+g_-^{(2\iota_2,0)},\\
    s_{--}&\leftrightarrow \left(a_1^2-(a_1^\dag)^2\right)-\left(a_2^2-(a_2^\dag)^2\right)=g_-^{(2\iota_1,0)}-g_-^{(2\iota_2,0)},
\end{align*}
    \item[Number operators.] The remaining two operators are
\begin{align*}
    c_+&\leftrightarrow i\left(a_1^\dag a_1+a_2^\dag a_2+1\right)=\frac{1}{2}\left(g_+^{\tau_1}+g_+^{\tau_2}+g_+^0\right),\\
    c_-&\leftrightarrow i\left(a_1^\dag a_1-a_2^\dag a_2\right)=\frac{1}{2}\left(g_+^{\tau_1}-g_+^{\tau_2}\right).
\end{align*}
\end{argbranches}
The explicit commutation relations between these elements are listed in Table~\ref{tab:Full:Commutator:Two:mode:symplectic:algebra}.
\begin{table}[t]
    \centering
    \large
    \begin{tabular}{ |c||c|c||c|c|c|c||c|c||c|c|  }
        \hline
        \multicolumn{11}{|c|}{full commutator algebra of $\mathfrak{sp}(2\cdot 2,\mathbb{R})$} \\
        \hline
        \hline
        $[\downarrow,\rightarrow]$   & $c_+$ & $c_-$ & $s_{++}$  & $s_{+-}$  & $s_{-+}$  & $s_{--}$ & $bs_+$ & $bs_-$ & $t_+$  & $t_-$\\
        \hline
        \hline
        $c_+$    &  0  &  0  & $2s_{-+}$ & $2s_{--}$ & $-2s_{++}$ & $-2s_{+-}$ &  0 & 0 & $2t_-$ & $-2t_+$ \\
        \hline
        $c_-$   &  0  &  0  &  $2s_{--}$ & $2s_{-+}$ & $-2s_{+-}$ & $-2s_{++}$ & $2bs_-$ & $-2bs_+$ & 0 & 0 \\
        \hline
        \hline
        $s_{++}$   &   &   &  0 & 0 & $-8c_+$ & $-8c_-$ & & & & \\
        \hline
        $s_{+-}$ &  &  & 0 & 0 & $-8c_-$ & $-8c_+$ & & & &\\
        \hline
        $s_{-+}$ &  &  &  & & 0 & 0 & & & &\\
        \hline
        $s_{--}$ &  &  &  & & 0 & 0 & & & &\\
        \hline
        \hline
        $bs_+$ &  &  & $4t_-$ & 0 & $-4t_+$ & 0 & 0 & $2c_-$ & $s_{-+}$ & $-s_{++}$\\
        \hline
        $bs_-$ &  &  & 0  & $4t_+$ & 0  & $4t_-$ & $-2c_-$ & 0 & $-s_{+-}$ & $-s_{--}$\\
        \hline
        \hline
        $t_+$ &  &  & 0 & $4bs_-$ & $-4bs_+$ & 0 & & & 0 & $-2c_+$ \\
        \hline
        $t_-$ &  &  & $4bs_+$ & 0 & 0 & $4bs_-$ & & & $2c_+$ & 0\\
        \hline
    \end{tabular}
    \caption{All commutators of the basis $\mathcal{B}=\{c_+,c_-,s_{++},s_{+-},s_{-+},s_{--},bs_+,bs_-,t_+,t_-\}$ of the Lie algebra $\mathfrak{sp}(2\cdot2,\mathbb{R})$. All omitted entries follow by antisymmetry $[A,B]=-[B,A]$ of the commutator.}
    \label{tab:Full:Commutator:Two:mode:symplectic:algebra}
\end{table}
Finally, it is worth observing that the basis $\mathcal{B}$ displayed in Table~\ref{tab:Full:Commutator:Two:mode:symplectic:algebra} determines a fine group grading of $\mathfrak{sp}(2\cdot2,\R)$. Indeed, let $e_1,\ldots,e_4$ denote the canonical generators of $\Z_2^4$ and assign the grading assignments
\begin{align*}
    \operatorname{gr}(c_+)&:=e_1,\;&\;\operatorname{gr}(c_-)&:=e_1+e_2+e_3,\;&\;
    \operatorname{gr}(s_{++})&:=e_2,\;&\;\operatorname{gr}(s_{+-})&:=e_3,\\
    \operatorname{gr}(s_{-+})&:=e_1+e_2,\;&\;\operatorname{gr}(s_{--})&:=e_1+e_3,\;&\;
    \operatorname{gr}(bs_+)&:=e_1+e_2+e_4,\;&\;\operatorname{gr}(bs_-)&:=e_3+e_4,\\
    \,&\,\;&\;\operatorname{gr}(t_+)&:=e_4,\;&\;\operatorname{gr}(t_-)&:=e_1+e_4. \,&\,\;&\;
\end{align*}
For every non-zero commutator $[x,y]=\lambda z$ appearing in Table~\ref{tab:Full:Commutator:Two:mode:symplectic:algebra}, with $x,y,z\in\mathcal{B}$ and $\lambda\in\R\setminus\{0\}$, one then has $\operatorname{gr}(z)=\operatorname{gr}(x)+\operatorname{gr}(y)$. Consequently, the decomposition
\begin{align*}
    \mathfrak{sp}(2\cdot2,\R)=\bigoplus_{x\in\mathcal{B}}\vspan{x}
\end{align*}
defines a $\Z_2^4$-group grading. Since the ten grading assignments are pairwise distinct, all non-zero homogeneous subspaces are one-dimensional. Hence, this grading cannot be properly refined and is therefore fine. In fact, $\Z_2^4$ is the universal abelian grading group of this grading. For the general theory of Lie gradings, see~\cite{Patera:Zassenhaus:1989}; fine group gradings of $\mathfrak{sp}(2\cdot2,\C)$ and its real forms are discussed in detail in~\cite{Jiri:2001,Patera:Pelantova:Svobodova:2007,Svobodova:2008}.

\subsection{The two-step nilpotent Lie algebra \texorpdfstring{$\tn_2(\{\tau_3,2\tau_4\})$}{tn\_2(\{tau\_3, 2 tau\_4\})}}
The two-step nilpotent Lie algebra was also discussed in Appendix~\ref{app:sub:realizations:of:algebras}, as this finite-dimensional Lie algebra can be realized within the skew-hermitian Weyl algebra through optomechanical and optomechanical-like generators of the form $g_\sigma^{(\iota_p,0)}a^{\tilde{\gamma}}$. There, we illustrated with Figure~\ref{fig:tnmm:algebra} the general Lie algebra $\tn_m(\mathcal{M}^=)$ for the case $m=2$ and $\mathcal{M}^==\{\tau_3,2\tau_4\}$ using the associated-graph formalism developed in~\cite{Heib:Graphs:2026} and recalled in Definition~\ref{def:assocaited:graph}. Here we provide an explicit identification of the graph vertex elements with a suitable combination of Weyl-algebra generators and list the corresponding non-trivial commutation relations.

The vertex elements of the graph depicted in Figure~\ref{fig:tnmm:algebra} may be identified as follows.

\begin{argbranches}
    \item[Non-central vertex elements.] The non-central optomechanical-like operators are
    \begin{align*}
        x_1^{\tau_3}&\leftrightarrow g_-^{(\iota_1,0)}a^{\tau_3},\;&\; x_2^{\tau_3}\leftrightarrow g_-^{(\iota_2,0)}a^{\tau_3},\;&\; x_1^{2\tau_4}\leftrightarrow g_-^{(\iota_1,0)}a^{2\tau_4},\;&\; x_2^{2\tau_4}\leftrightarrow g_-^{(\iota_2,0)}a^{2\tau_4},\\
        y_1^{\tau_3}&\leftrightarrow g_+^{(\iota_1,0)}a^{\tau_3},\;&\; y_2^{\tau_3}\leftrightarrow g_+^{(\iota_2,0)}a^{\tau_3},\;&\; y_1^{2\tau_4}\leftrightarrow g_+^{(\iota_1,0)}a^{2\tau_4},\;&\; y_2^{2\tau_4}\leftrightarrow g_+^{(\iota_2,0)}a^{2\tau_4},
    \end{align*}
    \item[Central vertex elements.] The central Kerr- and free-type operators are
    \begin{align*}
        z_{\tau_3}^{\tau_3}&\leftrightarrow g_+^{2\tau_3}+g_+^{\tau_3},\qquad z_{\tau_3}^0\leftrightarrow g_+^{\tau_3},\;&\; z_0^0&\leftrightarrow g_+^0,\;&\;z_{\tau_3}^{2\tau_4}&\leftrightarrow g_+^{\tau_3+2\tau_4},\;&\;z_{\tau_3}^{\tau_4}&\leftrightarrow g_+^{\tau_3+\tau_4},\\
        z_{2\tau_4}^{2\tau_4}&\leftrightarrow g_+^{4\tau_4}+4 g_+^{3\tau_4}+2 g_+^{2\tau_4},\;&\;
        z_{2\tau_4}^{\tau_4}&\leftrightarrow g_+^{3\tau_4},\;&\; z_{\tau_4}^{\tau_4}&\leftrightarrow g_+^{2\tau_4},\;&\; z_{\tau_4}^0&\leftrightarrow g_+^{\tau_4}.
    \end{align*}
\end{argbranches}

With this identification, the only non-trivial commutators are
\begin{align*}
    [x_j^{\tau(S)},y_k^{\tau(T)}]=\delta_{jk}z_{\tau(S)}^{\tau(T)},\qquad\text{for all }j,k\in\{1,2\},\text{ and }\tau(S),\tau(T)\in\{\tau_3,2\tau_4\}.
\end{align*}
All remaining brackets either vanish or follow from antisymmetry. This exhibits the two-step nilpotent structure: the commutator of two non-central generators is central, and all further commutators with central elements vanish.

\subsection{The reduced two-step nilpotent Lie algebra \texorpdfstring{$\ttn_1(\{\tau_1+\tau_2\})$}{tn-tilde\_1(\{tau\_1 + tau\_2\})}}
We also visualized an exemplary case of the reduced Lie algebra $\ttn_m(\mathcal{M}^=)$ in Appendix~\ref{app:sub:realizations:of:algebras}, namely in Figure~\ref{fig:tnmM:reduced:algebra}. Here we report the explicit identification of the vertices of the corresponding graph with elements of the skew-hermitian Weyl algebra. This identification can be chosen as
\begin{align*}
    x&\leftrightarrow g_-^{(\iota_3,0)}a^{\tau_1+\tau_2},\;&\; y&\leftrightarrow g_+^{(\iota_3,0)}a^{\tau_1+\tau_2},\;&\; z_2^2&\leftrightarrow g_+^{2\tau_1+2\tau_2}+g_+^{2\tau_1+\tau_2}+g_+^{\tau_1+2\tau_2}+g_+^{\tau_1+\tau_2},\;&\; z_2^1&\leftrightarrow g_+^{2\tau_1+\tau_2},\\
    z_1^2&\leftrightarrow g_+^{\tau_1+2\tau_2},\;&\; z_2^0&\leftrightarrow g_+^{2\tau_1},\;&\; z_0^2&\leftrightarrow g_+^{2\tau_2},\;&\;z_1^1&\leftrightarrow g_+^{\tau_1+\tau_2}, \\ &\;&\;z_1^0&\leftrightarrow g_+^{\tau_1},\;&\; z_0^1&\leftrightarrow g_+^{\tau_2},\;&\; &
\end{align*}
where the gray vertex associated with $z_0^0\leftrightarrow g_+^0$ is removed from the reduced algebra $\ttn_1(\{\tau_1+\tau_2\})$.

\end{appendices}

\clearpage

\bibliography{DecHamBiblio}

\end{document}